\pdfoutput=1
\documentclass[11pt,fleqn]{article}
\usepackage[T1]{fontenc}
\usepackage{lmodern,mathtools,amssymb,amsthm,mathrsfs,bm,booktabs}
\usepackage[margin=1in]{geometry}
\usepackage{microtype}

\usepackage[hidelinks]{hyperref}
\hypersetup{pdftitle={An n to the O(log log n)-Time Algorithm for Strongly Regular Graph Isomorphism},
  pdfauthor={Rana Dbouk, Joe Germany, Amer E. Mouawad, Sara Najem}}
\renewcommand{\epsilon}{\varepsilon}
\renewcommand{\phi}{\varphi}
\newtheorem{theorem}{Theorem}[section]
\newtheorem{lemma}[theorem]{Lemma}
\newtheorem{proposition}[theorem]{Proposition}
\newtheorem{corollary}[theorem]{Corollary}

\theoremstyle{definition}
\newtheorem{definition}[theorem]{Definition}
\newtheorem{hypothesis}[theorem]{Hypothesis}

\newcommand{\topic}[1]{\par\smallskip\noindent\textbf{#1}\enspace}
\newcommand{\E}{\mathbb E}

\newcommand{\Aut}{\operatorname{Aut}}
\newcommand{\Sym}{\operatorname{Sym}}
\newcommand{\F}{\mathbb F}
\title{An $n^{O(\log\log n)}$-Time Algorithm for\\
Strongly Regular Graph Isomorphism}
\author{Rana Dbouk$^{1,2}$, Joe Germany$^{1,3,*}$, Amer E. Mouawad$^{1,2,*}$ and Sara Najem$^{1,4,*}$ \\ 
\normalsize $^1$Complexity and Network Science Cluster, CAMS, American University of Beirut, Lebanon \\
\normalsize $^2$Department of Computer Science, American University of Beirut, Lebanon \\
\normalsize $^3$Department of Mathematics, American University of Beirut, Lebanon \\
\normalsize $^4$Department of Physics, American University of Beirut, Lebanon \\
\normalsize $^*$jmg15@mail.aub.edu, aa368@aub.edu.lb, sn62@aub.edu.lb}
\date{December 29, 2026}
\begin{document}
\maketitle
\begin{abstract}
We propose a deterministic algorithm for deciding isomorphism of
strongly regular graphs on $n$ vertices in time $n^{O(\log\log n)}$.
This improves upon the $n^{O(\log n)}$ bound we obtained in our
resolution of two conjectures of Babai. Remarkably, both structural
bounds underlying our earlier algorithm are asymptotically tight.

The binary symplectic graphs $G$ have $n^{\Theta(\log n)}$
automorphisms. For isomorphic inputs our algorithm returns an
isomorphism and generators of the automorphism group of the first
graph in time $n^{O(\log\log n)}$. On this family we can therefore
compute generators in time $|\Aut(G)|^{o(1)}$.
At the opposite extreme, there are
rigid strongly regular graphs of Weisfeiler--Leman dimension
$\Theta(\log n)$. On these graphs the new running time is smaller
than the number of tuples colored in the first round of refinement
at the required dimension.

A central problem is to find the column permutations carrying one
multiset of rows to another. Suppose a strongly regular graph and
its complement are both dense and connected. The $n$ columns of
the adjacency matrix, centered and normalized, are nearly orthogonal.
Yet a uniformly chosen row carries at most $\log_2 n$ bits of
information. How many columns must we examine together before we
can tell two sets of the same size apart?

We use an idea from statistical mechanics. We draw two independent
rows subject to the same observations and measure their overlaps
on $m$ blocks of remaining columns. Our entropy lemma shows that,
under the conditions of the search, if the joint overlap tests on
up to $2s$ blocks depend only on the number of blocks tested, the
remaining word has conditional entropy $\Omega(s\log m)$. Thus
we can try all $m^s$ choices of $s$ block images in polynomial time.

Our main structural tool is a dichotomy we call
\emph{Restriction-or-Linear-Structure}, in the spirit of Babai's
\emph{Split-or-Johnson}. Our local search either singles out a set
of blocks of intermediate size or partitions a large set of blocks
into classes of size at most $\sqrt m$ whose labels move under a
single linear map. A key step is to recognize equal differences from
correlations among four columns before we even know the characteristic
of the field. We compare the members of the classes before deciding
how the classes move.

The linear problem seems to bring back the original difficulty.
Even a vector space of $n$ elements can have $n^{\Theta(\log n)}$
ordered bases. We encode sparse sets of vectors by pairwise
independent binary columns whose joint distribution with a fixed
tag determines all linear relations among the vectors. The space
of labels may be larger than the set of columns. Our bound on its
size nevertheless ensures that each successive sparse comparison
reduces the logarithm of the ambient space size by a fixed factor.

For sparse graphs we try to recover an incidence structure.
If we succeed, the same dichotomy applies, with the logarithm of
the growth factor of a generated subsystem in place of conditional
entropy. Otherwise we use overlapping lists of neighbors to grow
a large connected component in $O(\log\log n)$ rounds.
\end{abstract}
\section{Introduction}

In~\cite{DGMN} we resolved two conjectures of Babai~\cite{BabaiSRG}
by showing that every nontrivial, nongraphic strongly regular graph
on $n$ vertices has at most $n^{O(\log n)}$ automorphisms. We also
showed that $O(\log n)$-dimensional Weisfeiler--Leman (WL) refinement
identifies every strongly regular graph. This gave a deterministic
$n^{O(\log n)}$ isomorphism test.

Both structural bounds are sharp. Consider two copies of the binary symplectic
graph on $n=2^{2m}-1$ vertices, $m\ge3$. There are
$n^{(1/2+o(1))\log_2 n}$ isomorphisms between them~\cite{DGMN}.
Fix any tuple of vertices whose images determine an isomorphism
uniquely. Even if we could discard all unsuccessful choices of
images for free, an enumeration would still have to list this many
tuples.

At the other extreme, there are strongly regular graphs whose only
automorphism is the identity and whose WL dimension is
$(1/4+o(1))\log_2 n$~\cite{DGMN}. Thus even on rigid graphs we
cannot reduce the dimension to $o(\log n)$.

How much time do we need to find \emph{one} isomorphism?

\begin{theorem}[Proposed bound]\label{thm:main}
Given the adjacency matrices of two strongly regular graphs on $n$ vertices, one can deterministically decide whether they are isomorphic in time $n^{O(\log\log n)}$. In the affirmative case one can return an isomorphism and generators of the automorphism group of the first graph within the same time bound.
\end{theorem}

Write $d=\lceil\log n\rceil$, with logarithms to base two. The
improvement is from $2^{O(d^2)}$ to $2^{O(d\log d)}$. On the
symplectic graphs the new running time is $|\Aut(G)|^{o(1)}$.
On the rigid examples it is smaller than the number of tuples
colored in the first round of WL in the dimension required for
identification. The algorithm compares whole sets of vertices
before it has distinguished their individual members.

In his 2016 paper Babai~\cite{BabaiGI} showed that for general
graphs the exponent of $n$ can be bounded by a fixed power of
$\log n$. Recent algorithms~\cite{GI,HJ} give an exponent
of $o(\log n)$.
For strongly regular graphs, Theorem~\ref{thm:main} brings the
exponent below \emph{every fixed positive power} of $\log n$.

\subsection{Why a logarithmic exponent is natural}

Babai~\cite[Conjecture~1.1]{BabaiSRG} asked whether the order of the
automorphism group of a strongly regular graph is quasipolynomially
bounded, apart from two types of exceptions. The \emph{trivial} graphs
are the disjoint unions of cliques of equal size and their complements.
The \emph{graphic} graphs are the triangular graphs, the square lattice
graphs and their complements.

The proof in~\cite{DGMN} gives more than a bound on the order of the
group. In every graph outside these families one can prescribe
$r=O(\log n)$ vertices, called \emph{pins}, so that every vertex is
uniquely definable in counting logic with a bounded number of variable
names in addition to the pins. The crucial point is that the
\emph{same} pins work for every vertex.

Consider first an automorphism fixing all the pins. It must fix the
unique solution of each of the defining formulas. The pins therefore
form a \emph{base}, a set whose pointwise stabilizer is trivial.
There are at most $n^r$ choices for their images, giving the group
bound. Now use $r$ variable names for the pins themselves. We can
express that the formulas specify distinct vertices exhausting the
graph and that all adjacencies among them are as prescribed. Quantifying
the pins gives an identification of the graph with $r+O(1)$ variable
names. By the connection between counting logic and WL refinement
developed by Immerman and Lander~\cite{IL} and Cai, F\"urer and
Immerman~\cite{CFI}, this gives the logarithmic bound on WL
dimension. The exceptional families can be handled in bounded
dimension. The usual implementation of $k$-WL refines colors on
$n^k$ ordered $k$-tuples in time $n^{O(k)}$. This is how the same pins
give the bound $n^{O(\log n)}$ on the running time.

Novotn\'y~\cite{Novotny} independently obtained the logarithmic
bounds on base size and WL dimension. For nontrivial, nongraphic
graphs he showed that after individualizing $O(\log n)$ vertices
even ordinary color refinement suffices to distinguish every vertex.

The distinction between a base and a system of definitions matters
here. In a rigid graph the empty set is a base. Yet the rigid examples
above require logarithmically many pins if only a bounded number of
additional variable names are allowed. There is a useful indication
in~\cite{DGMN} of how one might do better algorithmically. Isomorphism
\emph{within that family} can be decided in polynomial time. One can
describe the maps on parts of the graph and express their compatibility
by linear equations over $\F_2$.

The bounds for general graphs~\cite{GI,HJ} and for quasigroups
in~\cite{Q} do not give Theorem~\ref{thm:main} directly. To see
what is needed, consider just the cost of trying all images of
the pins. Our earlier bound allowed $O(\log n)$ pins. The new
bound allows $O(\log\log n)$, and a polynomial bound would
allow only $O(1)$. What can we learn from so few pins?

\subsection{Restriction-or-Linear-Structure}

In~\cite{DGMN} we asked how many vertices we had to prescribe to
distinguish all the others. Here we ask which sets we can already use
in a comparison while their members can still be permuted. Consider
again the example that makes the group bound sharp.

The vertices of the binary symplectic graph are the nonzero vectors
of $\F_2^{2m}$, and its adjacency matrix has entries $B(x,y)$ for
a nondegenerate alternating form $B$. A set of vertices is a base
precisely when it spans the space~\cite{DGMN}. Thus determining all
vertices by their adjacencies to pins requires at least
$2m=\log(n+1)$ pins.

Now write $C_x$ for the adjacency column of $x$. For distinct vertices
$x,y$ we have, over $\F_2$,
\[
                          C_x+C_y=C_{x+y}.
\]
Given just the graph, we can find the third vertex by adding the
first two columns. This works for \emph{all} pairs at once. We can
therefore use the entire addition table before we have chosen the
image of a single vertex. Every isomorphism must respect
addition and hence be linear. We still have to test which linear
maps preserve the alternating form.

What can replace addition in a graph in which two columns no longer
determine a third? Our answer has a parallel in Babai's \emph{Split-or-Johnson} paradigm~\cite[Section~10]{BabaiICM}.

Given a primitive coherent configuration of rank at least three,
one seeks a useful coloring or equipartition. The other outcome
is a nontrivial Johnson scheme on a dominant color class, canonically
embedded relative to the choices made. The points of the class can
then be regarded as the $t$-subsets of a set of size $a$, where
$2\le t<a/2$. If the configuration has $m$ points, then
$\binom a2\le\binom at\le m$. Thus the permissible maps on the class
come from permutations of a set of size only $O(\sqrt m)$.

Our analogue arises in comparing families of columns and, again,
in comparing incidence structures. We call it
\emph{Restriction-or-Linear-Structure}. To describe the alternatives, suppose we have
$m$ indices left to compare. An index may stand for a whole set of
columns. Fix a small $\alpha>0$ and
choose $\kappa>0$ sufficiently small in terms of $\alpha$. We give
the two outcomes of the local search (Proposition~\ref{mk:search}).
The proposition applies when the table of small sets has stabilized
and we have either a minimally dependent triple over fixed arguments
or one of the two spectral matrices of Section~\ref{sec:marks}.

\begin{enumerate}
\item \emph{Restriction.} We find a set $B$ of indices with
\[
                       m^\kappa\le |B|\le m^{1-\kappa}.
\]
We compare $B$ first. The upper bound makes this a smaller problem.
The lower bound ensures that we have learned enough when we return
to the remaining indices.

\item \emph{Linear structure.} On a set $B$ of at least $m^\kappa$
indices we find a partition into classes of size at most $\sqrt m$.
The classes have distinct names in a vector space $V$. A name may
itself be a set of vectors. A single linear map must carry all the
names to their images.
\end{enumerate}

The search makes choices. For each isomorphism some trial transports
the chosen set and, in the second case, the classes and their names.
We have no such guarantee for two choices made independently on the
two inputs.

There is a significant difference from the Johnson case. Our space
$V$ can be \emph{larger} than the set of indices. Our bound is
\[
                        |V|\le m^{1+\alpha/10}.
\]
Even when $|V|=m$, trying all images of a basis over $\F_2$ would
cost $m^{\Theta(\log m)}$. How, then, does the second outcome help?
There are two parts to the answer. We can compare the members of
each class before deciding how the classes move. Moreover, the
exponent in the last display is sufficiently close to one to let us
reduce the linear problem to a comparison on a \emph{smaller} scale.

\subsection{How the dichotomy is obtained}

\topic{From heat diffusion to correlations.}
One source of our approach was the use of heat diffusion to compare
graphs by Najem and Mouawad~\cite{NM}, followed by the vertex probes
of Germany, Al Sayed, Dbouk, Mouawad and Najem~\cite{GADMN}.
Strongly regular graphs present a precise difficulty for diffusion.
If $A$ is the adjacency matrix of a $k$-regular graph of this type,
then $A^2$ is a linear combination of $I,A,J$, where $J$ is the
all-ones matrix. Consequently the heat kernel $e^{-t(kI-A)}$ belongs
to the same span for every $t$. All its rows have the same multiset
of entries, even when every vertex is in an orbit of its own.

What happens if we perturb the graph first? In the experiments
of~\cite{GADMN}, deleting neighborhoods distinguished orbits that
the original spectral tests left together. A useful interpretation
of this probe emerged in~\cite{DGMN}. Deleting the closed
neighborhoods of $u,p,q$ in the complement leaves exactly the
common neighbors of $u,p,q$ in the original graph. For a uniform
vertex $x$ their number is
\[
 |N(u)\cap N(p)\cap N(q)|
       =\sum_{x\in N(q)} A_{xu}A_{xp}
       =n\,\E_x A_{xu}A_{xp}A_{xq}.
\]
The middle expression counts walks of length two from $u$ to $p$
whose intermediate vertex lies in $N(q)$. It led us to the
restricted walks of~\cite{DGMN}. The last expression suggests a
different use of the same observation. It is a three-point
correlation of the random row. Here we keep the whole distribution
of that row. We can then ask how a correlation changes when some
of the entries have already been observed.

\topic{Comparing row distributions.}
Suppose the rows of a binary matrix are given as an unordered list
with repetitions. We seek the column permutations carrying this list
to a second such list. Think of a uniformly chosen row as a random
word. For an adjacency matrix the joint distribution of any two
columns is specified by their degrees and their number of common
neighbors. In the symplectic example even the latter number is the
same for every pair of distinct columns. Yet the joint distribution
of three columns detects the addition displayed above.

How many columns might we have to examine together before we learn
anything? How can a distinction between two triples, say, help us
compare the entire list? These are the two main questions of
Section~\ref{sec:marks}.

\topic{An entropy bound for the first distinction.}
Suppose the columns already compared give the word $Y$, and group
the remaining columns into $m$ sets. Write $X_i$ for the word on
set $i$. The two parameters we keep track of are
\[
        u=\log m,\qquad v=H(X_1,\ldots,X_m\mid Y).
\]
Here $H(\cdot\mid\cdot)$ denotes conditional Shannon entropy
in bits~\cite{Shannon} and
$X_B=(X_i)_{i\in B}$. Even when there are polynomially many columns,
$v$ is at most the logarithm of the number of rows, hence $O(d)$
in our applications.

\topic{Conditional replicas and overlaps.}
How can we detect a relation among columns when we have no preferred
order on the rows or on the columns within a set? A useful idea
from statistical mechanics is to hold the observations fixed,
draw two independent configurations subject to them and measure
their agreement. In the terminology of spin glasses the two draws
are \emph{replicas} and the statistic is an \emph{overlap}
(see, for example, Panchenko~\cite{Panchenko}).

In our setting fix an observed word $Y=y$. Take two independent
rows $x,x'$ from the conditional distribution. In the binary case
write $f_j$ for the centered and normalized column $j$. On a set
$i$ of columns the overlap is
\[
       Q_i(x,x')=\frac1{|i|}\sum_{j\in i} f_j(x)f_j(x').
\]
Permuting the columns within $i$ leaves $Q_i$ unchanged. The
reason to take two rows becomes apparent on multiplying two such
overlaps. Conditional independence gives
\[
 \E[Q_i Q_{i'}\mid Y=y]
  =\frac{1}{|i|\,|i'|}\sum_{j\in i,\ k\in i'}
     \big(\E[f_j f_k\mid Y=y]\big)^2 .
\]
Correlations of opposite signs can cancel in an average. Here they
both contribute, even though we have yet to match the individual
columns.

After the preliminary reductions we use a common threshold
$\lambda$ drawn uniformly from a finite grid. For a set $I$ of
indices we record, for every $y$, the conditional probability that
$Q_i\ge\lambda$ for all $i\in I$. We compute these numbers exactly
by counting row pairs and grid points. For the real scores introduced
below we use the same construction with sign vectors, as specified
in Section~\ref{sec:marks}.

Suppose that on a sufficiently large set $B$ of indices the record
depends only on $|I|$ for every $I\subseteq B$ of size at most $2s$.
Under the hypotheses of Lemma~\ref{mk:entropy} this forces
\[
                       H(X_B\mid Y)=\Omega(s\log |B|).
\]
The intuition is a counting argument. If the entropy is low, a
short list of words accounts for most of the conditional probability.
Pairs from these lists and the possible thresholds can produce only
a limited number of patterns of test outcomes. On the other hand,
agreement of the records through size $2s$ makes the moments through
order $2s$ of any linear combination of the test bits unchanged by
permuting their indices. The sampling estimate of
Hoeffding~\cite{Hoeffding}, applied after this permutation,
makes any particular pattern with many zeros and many ones unlikely.
The analytic part of the argument shows that the retained pairs
produce such patterns often enough.

We double the number of arguments tested, looking also for
dependencies among the indices. At each scale $g$ reached we have
$gu=O(v)$ (Lemma~\ref{mk:doubling}). Thus we can afford to try
images of $O(g)$ indices. Explicitly, $m^{O(g)}=2^{O(v)}$,
at most $2^{O(d)}$ at this stage. We cannot afford this expense
on every row of a large matrix. For a varying record we fix a common prefix
once. Each row of the resulting matrix can then be specified by
at most two further indices.

\topic{From one witness to many.}
Why should the absence of a useful restriction give structure?
Fix a set $P$ of arguments. We keep a set $D(P)$ of indices that
we can already locate in small sets given $P$. For each of the
prescribed tests, put a small set of solutions into $D(P)$ and
use an intermediate set for recursion. Repeat until the table
stops changing. Now a \emph{single} solution outside $D(P)$
implies that there are at least $m^{1-\kappa}$ solutions. For a
test on a bounded tuple we ask at each position which choices admit
an independent completion. One independent witness of length $j$
then gives at least $m^{j(1-\kappa)}$ witnesses. Independence here
means that each new entry lies outside the set determined by the
preceding entries and the fixed parameters. Within the tested arity,
look for a minimal dependency among representatives of distinct
nonloop parallel classes. It has at least three entries. Fixing all but three
leaves a triple in which any two put the third in a small set.
This is the counterpart of $x,y,x+y$.

\topic{Recovering arithmetic.}
There are two routes from the local relations to arithmetic.
When the incidences supply enough points on lines, we adapt
the local projective construction of Chen and
Li~\cite[Sections~5.3--5.6]{Q}. Here the field comes from the
geometry (Lemma~\ref{mk:grid}).

In the other route, spectral calculations give either an
intermediate subset or a family of nearly orthogonal functions.

Look at the mean of the product of four such functions.
With the thresholds of Section~\ref{sec:marks}, a large mean on a
quadruple of rank three gives a dependency in which any three
indices put the fourth in a small set. In the absence of such a product, taking
tensor powers gives the bounds needed to find a restriction by
prescribing a few rows (Lemma~\ref{mk:probe}).

In the other case a single witness supplies many quadruples.
We use them to compare directed segments. In the symplectic example
the relation $x+y=z+w$ can be read as equality of two differences.
Here we have to recover a meaning for equality of differences
\emph{before} we have a group in which to subtract. We certify
matches between segments, choose a common origin and use segments
from that origin as addresses. Many paths between the same endpoints
give the same difference of addresses. Counting these representations
bounds the number of distinct differences.

To test equality of short sums we adapt the cycle test of
Chen and Li~\cite[Proposition~5.5]{Q}. Here the input to this
test consists of signed segments. We still have to find the
characteristic. We form successive multiples of the addresses,
compressing the table while preserving the earlier equalities. Unless a restriction intervenes,
a collision count forces a multiple to be constant on a large set.
The least prime divisor of the first such multiplier supplies the
characteristic.
This leads to a table of short sums and differences over a prime field
(Proposition~\ref{gg:arithmetic}). For the resulting alphabet $A$ we
control the excess
\[
                         K=\log\frac{|A-A|}{|A|}.
\]
This is a small-doubling problem with an additional constraint.
Only equalities between sums of bounded length are available.
We use the minimum-growth argument of Petridis~\cite{Petridis}
to control short sums. To reduce $K$ we use entropic Ruzsa
distance, following the approach of Gowers, Green, Manners and
Tao~\cite{GGMT}. Chen and Li~\cite[Section~6]{Q} already use
ideas of Correia~\cite{Correia} in this setting. Our version of
the shear and projection argument searches a finite grid. The
difficulty is to keep enough of the original indices and, at
each step, to restore a table supporting sums of the \emph{same}
bounded length. At a nonterminal step either
we obtain a restriction or the new excess is at most $0.03K$
(Proposition~\ref{ar:step}). Each step adds at
most $O(K)$ to the log size at its current value of $K$. Thus for
the initial alphabet $A_0$ and initial value $K_0$ we have
\[
 \log|V|\le\log|A_0|+O(K_0),\qquad
 |A_0|\le m^{1+\epsilon},\qquad K_0\le\epsilon\log m .
\]
Choosing $\epsilon$ sufficiently small gives the exponent
$1+\alpha/10$ in the bound on the space of names.

\subsection{How the two outcomes save time}

\topic{Using a set whose elements can still move.}
Suppose, for example, that we know the possible maps on a set $X$ of vertices
and that $v$ is the unique common neighbor of $x,y\in X$. The image
of $v$ is determined once we know the images of $x$ and $y$. We can
adjoin the answers for \emph{every} pair in $X$, recording failures
and identifying repeated answers. We need to know how the possible
maps permute $X$. At this stage we need never choose one of them.

More generally, we say that we have \emph{obtained} a set when we
have computed all maps on it allowed by the tests so far, together
with their lifts to the earlier data. In a successful comparison
we store one map and generators of a group, representing the whole
coset. We can now adjoin an unordered list at each index already
obtained. Initially all bijections of corresponding lists are allowed.
If the same vertex occurs in several lists, the maps must give it
the same image in all of them. This is one test of the equality
relation on pairs of occurrences. A vertex reached in two different
ways thus restricts the possible maps even if we do not know its image.

Put $L=\lceil\log(d+2)\rceil$
and $H=\lceil\sqrt{dL}\rceil$. Trying all images of $b$ arbitrary
vertices costs $n^b$, allowing us $O(L)$ such choices. Starting
from prescribed images, the group algorithm of Ye, Chu and Lin~\cite{Y} allows us to adjoin lists of length $t$ repeatedly at
a cost of
\[
                  2^{O(\log^2(t+2))}
\]
times a polynomial in the total explicit size
(Lemma~\ref{lem:lists}). We can afford lists of length $2^{O(H)}$.
The restriction is on the length of \emph{each} list. The union of
the lists may consist of the entire graph.

\topic{Comparing a class and continuing.}
In the linear outcome we compute, for each proposed pair of classes,
all allowed maps between their members together with the corresponding
maps on the earlier data. We then let the names move. Even for a
fixed permutation of the names, the sets of earlier maps allowed
by the individual matches can all be nonempty and have empty
intersection. We require a common map. For words we also impose
the \emph{joint} distribution. The separate distributions alone could miss precisely
such relations as $C_x+C_y=C_z$.

In either outcome we compare the remaining indices just once per
trial, using the entire answer on $B$. The cost of preparing
this answer and the cost of continuing are added. This distinction
is essential in counting trials. In the local search we spend
$O((g+L)u)$ bits on choices of images. On entering the restriction,
$u$ drops to at most $(1-\kappa)u$. On entering a class, it drops
to at most $u/2$. On continuing, the number of indices may scarcely
have changed. For words, however, $v$ has decreased by exactly $H(X_B\mid Y)$,
which is $\Omega(gu)$ at this scale. This accounts for the lower
bound on $|B|$ in \emph{both} outcomes. The calculation
in~\eqref{mk:potential} combines these savings to bound the total
number of trials by $2^{O(dL)}$.

\topic{The tagged encoding.}
It remains to explain how we avoid enumerating images of a basis.
In Section~\ref{sec:groups} we reduce part of the group computation
to the following problem.
Given a sparse set of vectors in a quotient of a vector space,
compute the maps in a specified classical group carrying the set
to another such set, with the required lifts. Write $w$ for the
logarithm of the size of the ambient space. The sparsity and field
size conditions are given in~\eqref{gr:sparse}.

We turn this problem back into a comparison of columns. Evaluate a
random linear functional on the vectors. Over $\F_q$ we encode the
value at each vector by an ordered block of $q$ bits, using a common
random shift and additional field elements recorded in a fixed tag
(Lemma~\ref{gr:encoding}). Every two distinct binary columns are
independent. Yet decoding the blocks at the zero tag gives the entire
space of evaluations of linear functionals. Its orthogonal complement
over $\F_q$ recovers \emph{all} linear relations among the vectors.
Matrix coset intersection imposes the remaining conditions on lifts.

This appears circular. Comparing the words may introduce another
linear group, and we allow up to $2^{4w}$ rows in the encoding.
The saving is in the number of columns, at most $2^{(1-19\alpha/20)w}$.
Thus the log size of each space of names is at most
$(1+\alpha/10)(1-19\alpha/20)w$. The minimum permutation degree
bound of Lemma~\ref{gr:degree} now gives
\[
                    w'\le (1-\alpha/2)w
\]
for every new sparse request of width $w'$ once $w$ is sufficiently
large. A constant factor loss in the bound on the log size of the
space of names could destroy this decrease. Summing the costs in
the exponent over decreasing widths gives $O(w\log(w+2))$.

\topic{A common lift.}
To impose the conditions on different classes we take full preimages
in the original permutation group. In particular we retain the kernel
whenever we pass to an induced action. The need for a common lift
also arises in the proof of the running time. Bounds verified separately
on two actions need not control the action on a new kernel. In the
simultaneous estimates we take the lifts together, before projecting
to the individual actions. For example, when lifting a product of cyclic
groups of order prime to $p$ through a normal $p$-subgroup, we
choose one complement over the product and use its projections
on all the coordinates. This is needed both for the
words and for the incidence structures below.

\subsection{Where strong regularity enters}

After dealing with disconnected graphs and disconnected complements,
let $k$ be the smaller of the two complementary degrees. Write
\[
                p=k/n,\qquad h=1/p,\qquad \ell=\log h.
\]
For a fixed set $X$ and a uniform vertex $v$ we have
$\E|N(v)\cap X|=|X|/h$. Thus $h$ is the size of a set in which
we expect to see one neighbor. As $h$ grows, it becomes harder to
learn about $v$ by looking at a few entries of its column. At the
same time, outside the incidence case below, fewer of its neighbors
suffice to distinguish $v$ from the other vertices.

\topic{Comparing the adjacency columns.}
The spectral input is the restricted eigenvalue bound
from~\cite[Lemma~2.3]{DGMN}. Its proof uses the two-distance
argument behind the absolute bound of Delsarte, Goethals and
Seidel~\cite{DGS}. For $\ell\le d/L$ it implies that
distinct centered and normalized adjacency columns have inner
products at most $2^{-\Omega(d)}$ in absolute value
(Lemma~\ref{gg:coherence}). For $\ell\le H$ this suffices to apply
the binary word comparison directly. Permuting the columns so as
to preserve the multiset of rows might allow a different permutation
on the rows. We impose adjacency on ordered pairs under the resulting
column action to require the same permutation on both sides.

The intermediate range $H<\ell\le d/L$ extends beyond the reach
of the binary comparison. The columns are still nearly orthogonal,
but the frequency of a $1$ can be too small. A simple calculation suggests how to
replace the entries. If $c_0\le p|B_a|\le 1/2$, then the score
\[
                    z_i(a)=|N(i)\cap B_a|-p|B_a|
\]
has absolute value at least $c_0$, since the first term is an
integer. We want to use $a$ as a row index. We must therefore
construct a whole family of sets which isomorphisms carry to the
corresponding family, control how often vertices occur in the sets,
and keep the number of indices down to $2^{O(d)}$ even though the
time available is $2^{O(dL)}$.

Section~\ref{sec:graphs} searches for such sets by examining products
of three and four normalized columns, always averaging over
\emph{all} rows. One step explains how arithmetic can arise here.
For the centered and normalized columns $g_i$ the matrix on
pairs with entries
\[
                 \big(\E g_i g_j g_k g_l\big)^2
\]
is positive semidefinite. In the stable case with many large fourth
products of rank three, Lemma~\ref{gg:pairing} supplies, apart from
a controlled set of exceptions, many pairs which correlate with
both halves of the quadruple in each of its three pairings.
These are the witnesses used to certify that matched segments
represent equal differences. Thus the arithmetic construction
described above applies to the actual adjacency columns as well
as to the auxiliary functions of the local search.

\topic{The fourth moment and the choice of independent coordinates.}
The second construction of scores uses another idea from statistical
mechanics. In a centered Gaussian fourth moment there are three pairings
of the four positions, as in the Isserlis--Wick formula~\cite{Isserlis,Wick}.
Our columns can have genuine four-point correlations. Indeed, we
have just used some of them to recover arithmetic. How can we make
the contribution of four distinct indices small when we need a
moment estimate?

In the remaining case of the search, let $S$ be one of the sets it
supplies. For the moment calculation take a sufficiently large fixed
even number $J$ of independent uniform vertices $x_1,\ldots,x_J$ and put
\[
                Z=\frac{1}{\sqrt{|S|}}
                     \sum_{v\in S}\prod_{j=1}^J g_v(x_j).
\]
Fixing $x_1=i$ gives the score of column $i$ on this auxiliary row.
In the expansion of $\E Z^4$, the correlation of four distinct
columns now occurs to the power $J$. This is the point of using
\emph{independent} vertices. Lemma~\ref{gg:cross} bounds the total
contribution of these terms in this case. Estimating the repeated
indices separately gives
$\E Z^2=1+o(1)$ and $\E Z^4=3+o(1)$. We need only these two estimates
to bound $\E|Z|$ away from zero. The argument makes no Gaussian
assumption on the row law.

The choice of a fixed $J$ has an algorithmic consequence. The extra
coordinates increase the number of rows by at most $n^{J-1}$,
so the entropy bound on a row remains $O(d)$. In both constructions
we regularize the scores and select columns with separated signs
for Theorem~\ref{mk:comparison}(ii). We keep the original adjacency
bits with the scores. They allow us to recover the remaining vertices
and finally to test adjacency.

\topic{Quadratic growth of components.}
For $\ell>d/L$ we first try to recover a Steiner or transversal
design with $N$ points and block size $r$ satisfying $N\ge r^4$.
If recognition fails, the number of common neighbors of any two
distinct vertices is $O(k/\sqrt h)$ (Lemma~\ref{lem:recognize}).
Suppose we have already obtained at least half the neighbors of
$v$. Choose $b$ of these independently and uniformly. The expected
number of other vertices adjacent to all $b$ is at most
\[
                         n(C/\sqrt h)^b .
\]
Thus $b=O(d/\ell)=O(L)$ suffices to single out $v$. We can just
use all tuples of obtained vertices and adjoin their unique common
neighbors whenever these exist.

How do we obtain enough vertices to start this process?
Babai, Chen, Sun, Teng and Wilmes~\cite[Sections~VI--VII]{BCSTW}
used neighborhood intersections to distinguish vertices in
strongly regular graphs. In~\cite[Sections~6--8]{DGMN}
we used them to control which vertices could occur together in
a sample. The appendix adapts those estimates to control even
the probability of including the two ends of an edge. Here we
need the samples to connect vertices while their images are still
undetermined. Section~\ref{sec:sparse} constructs sets of size
about $ht$, with $\log t=\Theta(H)$, and joins one such set
to successive fresh sets by the edges of the graph. We discard
edges at vertices of excessive degree so that we can explore a
component from one prescribed vertex by the short-list procedure.
The point of using fresh sets is that the sizes of parts already
joined can grow at least quadratically up to a threshold. This gives
a large component in $O(L)$ rounds. Repetitions and the common
neighbor test then give enough vertices for the process to continue
to the whole graph. Where a single round uses several pins, we
reuse overlapping portions of the same tuples. The total number
of prescriptions is $O(L+d/\ell)$. Random choices establish the
existence of a successful construction. We search for one on the
first graph and try all images of its pins on the second.

\topic{Incidence structures.}
When recognition succeeds we recover a Steiner or transversal design
whose blocks are the vertices of the graph, two blocks being adjacent
when they meet. The quasipolynomial test for transversal designs
goes back to Miller~\cite{Miller,BCSTW}. For Steiner $2$-designs on $N$ points,
Babai and Wilmes~\cite{BW} and, independently, Chen, Sun and
Teng~\cite{CST} obtained the bound $N^{O(\log N)}$ even with
unbounded block size. In~\cite{DGMN} we used the fact that
individualizing $O(\log N)$ suitably chosen points suffices for
the refinement of Babai and Wilmes. Here we need to use the lines while
their points can still be permuted.

Consider a Steiner design. Two points specify a line. If the lines are short, we can adjoin them as unordered lists.
For long lines we build sets meeting the lines in increasing numbers
of points and use intersections to single out their members.

The connection with the column problem becomes particularly close
when this procedure gives a proper subdesign $P$. We partition
almost all exterior points into sets called atoms. Each atom lies
in the closure of $P$ and two suitably chosen members under intersections
of distinct secants. There is a relation on triples of atoms for which the closure
of $P$ and any two atoms contains every related third atom
(Lemma~\ref{ds:atomslemma}). Here the counterpart of conditional
entropy has a simple form. If the current closed system has weight
$W$ and adjoining a set of indices brings its weight to $W'$, the
gain is $\log(W'/W)$. These gains add under successive extensions,
just as the entropies do. This way of accounting for growth comes from the quasigroup
comparison of Chen and Li~\cite{Q}. There, two letters in a
multiplication triple determine the third, although two orbits of
letters can have several completions. The difficulty for designs
is to find suitable objects to take the place of the letters.
The recovery of an atom from two of its points over $P$ and the
bounds on the weights of completions in~\eqref{ds:marg} make
the same search for dependencies possible.

Section~\ref{sec:designs} carries this out while requiring a common
map on $P$ across all the incidences. For Steiner triple systems
and transversal designs we use the same comparison on the operations
constructed in Section~\ref{sec:end}.
For the latter we choose three ordered groups and one block.
This identifies the row, column and symbol sets of the resulting
Latin square with one alphabet, so that a single map acts on all
three. We compare the other groups as an unordered collection of
partitions under that same action.

\subsection{Strong regularity and the isomorphism problem}

\topic{Regularity and symmetry.}
Consider a strongly regular graph of degree $0<k<n-1$.
For the relation between the parameters, the spectrum and the
geometry of these graphs, see Brouwer and Van Maldeghem~\cite{BVM}.
In the language of Bose~\cite{Bose} and Higman~\cite{Higman},
the diagonal, ordered adjacent pairs and ordered pairs of distinct
nonadjacent vertices form a symmetric association scheme of rank
three. In algorithmic terms, these are precisely the initial colors
of ordered pairs in the refinement of Weisfeiler and Leman~\cite{WL}.
The parameters already determine every count used to refine these
colors. Thus two strongly regular graphs with the same parameters
are indistinguishable by pair refinement.

If a permutation group acts transitively on each of the three
relations, the common-neighbor conditions follow at once. The
converse fails even at the level of vertex transitivity.
Adel'son-Vel'skii, Weisfeiler, Leman and Faradzhev~\cite{AWLF}
gave a strongly regular graph on 26 vertices with an intransitive
automorphism group. The question of how much symmetry is compatible
with strong regularity also has a group-theoretic history.
Cameron's description of large primitive groups~\cite{Cameron}
motivated Babai's conjectures. Using Mar\'oti's order bound~\cite{Maroti},
Babai~\cite[Theorem~1.11]{BabaiSRG} showed that if $G$ is a
sufficiently large nontrivial, nongraphic strongly regular graph
and $H\le\Aut(G)$ acts primitively on its vertices, then
$|H|\le n^{1+\log n}$. The theorem of Duyan, Halasi and
Mar\'oti~\cite{DHM} on Pyber's base size conjecture then gives a
logarithmic base for such an action. The graph and its complement
may both be connected even when the automorphism group is
intransitive. This is why the hypothesis on the action matters.

\topic{When a graph reveals a design.}
Bose~\cite{Bose} showed how partial geometries give strongly regular
graphs. The reverse question is algorithmically important. Can one
recover the lines from the graph alone? Seidel's classification
for least eigenvalue $-2$~\cite{Seidel} singles out the triangular
and square lattice graphs among the primitive examples, apart
from finitely many exceptions. For each fixed integer $r\ge2$,
Neumaier~\cite{Neumaier} showed that all but finitely many primitive
strongly regular graphs with least eigenvalue $-r$ are block graphs
of Steiner or transversal designs. For sharper parameter bounds
see Koolen, Lv, Markowsky and Park~\cite{KLMP}. In the algorithm
$r$ may grow. We need both an effective recognition test and
control of the common-neighbor counts when it fails. This is the
point of Lemma~\ref{lem:recognize}, which builds on the geometric
reduction in~\cite{DGMN}.

\topic{Isomorphism of strongly regular graphs.}
Babai~\cite{Babai80} obtained a canonical labeling in time
$\exp(O(\sqrt n\log^2 n))$. Spielman~\cite{Spielman} brought
Neumaier's classification into the isomorphism problem and obtained
an $\exp(O(n^{1/3}\log^2 n))$ test. The distinction between finding
all maps explicitly and finding generators is already visible in
the work of Babai, Chen, Sun, Teng and Wilmes~\cite{BCSTW}. For
nontrivial, nongraphic graphs the algorithm of Chen, Sun and
Teng~\cite[Section~VIII]{BCSTW} lists all isomorphisms in time
$\exp(\widetilde O(n^{9/37}))$. The five-author paper combines
refinement with group algorithms to obtain a canonical form in
time $\exp(\widetilde O(n^{1/5}))$ for all strongly regular graphs.
Here $\widetilde O$ suppresses polylogarithmic factors.

The number of graphs with given parameters alone tells us little
about the dimension needed to distinguish them. Cai, Guo, Gavrilyuk and
Ponomarenko~\cite{CGGP} showed that, for infinitely many $n$, there
are $n^{\Omega(n^{2/3})}$ strongly regular graphs with the same
parameters identified by $4$-WL. On the other hand, Novotn\'y~\cite{Novotny}
and Chen and Li~\cite{CLCounting} obtained logarithmic lower bounds
on the WL dimension of Latin square graphs of groups. The examples
in~\cite{DGMN} give logarithmic lower bounds even under rigidity.

\topic{Group algorithms for graph isomorphism.}
The idea of retaining a whole coset of possible maps is central to
Luks's polynomial-time algorithm for graphs of bounded
valence~\cite{Luks}. There, after a root edge has been fixed, the next
layer can be compared under a group whose composition factors
are controlled by the degree. The early general algorithms combined
this group-theoretic approach with Zemlyachenko's reduction of
color valence by individualization~\cite{ZKT,BL}. Luks obtained
the bound $\exp(O(\sqrt{n\log n}))$ for general graph
isomorphism~\cite[Corollary~9.2]{BKL}. Babai's quasipolynomial
algorithm~\cite{BabaiGI,BabaiICM} addressed the large alternating
quotients that obstruct the recursion. The analogy with our local
search concerns the structural alternatives that make further
recursion possible.

There is a more direct connection through the cost of comparing
strings. Grohe, Neuen and Schweitzer~\cite{GNS} obtained a bound
of $N^{\operatorname{polylog} t}$ on a domain of size $N$ when
every composition factor of the group embeds in $\Sym(t)$.
In Lemma~\ref{lem:lists} we use the quotient comparison of Ye,
Chu and Lin~\cite{Y}. The distinction between the parameter $t$
and the size of the domain is essential here. A vertex may be
reached in many different lists, but the parameter controlling the
group calculation is the length of a single list.

For general graphs Hajiaghayi and JafariRaviz~\cite{HJFirst}
obtained a deterministic $n^{O(\log n)}$ bound. The subsequent
algorithms of Chen and Li~\cite{GI} and Hajiaghayi and
JafariRaviz~\cite{HJ} both give $n^{o(\log n)}$. Both address a
question we also face. When the pieces of a partition can move,
which choices inside the pieces can be realized simultaneously?
Chen and Li study common extensions of local bijections.
Hajiaghayi and JafariRaviz express the freedom in a lift by affine
displacements. We use specific group reductions from both
papers~\cite{GI,HJ} and the matrix coset intersection algorithm
of Chen and Li~\cite[Corollary~9.13]{Q}. In our comparisons we
must preserve the full joint distribution or all the incidence
relations over one common action. The resulting group, including
its kernel on the earlier data, must again admit the operations
required for the next comparison.

\subsection{Organization of the proof}

Section~\ref{sec:end} assembles the proof of Theorem~\ref{thm:main}.
Once disconnected graphs and their complements have been dealt
with, the algorithm has three cases.

\begin{center}
\begin{tabular}{@{}lll@{}}
\toprule
Case & Comparison & Result \\
\midrule
$\ell\le d/L$ & Adjacency columns & Proposition~\ref{gg:graph} \\
$\ell>d/L$, recognition fails & Lists of neighbors & Proposition~\ref{sp:comparison} \\
$\ell>d/L$, recognition succeeds & Recovered designs & Theorem~\ref{ds:comparison} and Section~\ref{sec:end} \\
\bottomrule
\end{tabular}
\end{center}

Here $d=\lceil\log n\rceil$, $L=\lceil\log(d+2)\rceil$ and
$\ell=\log(n/k)$ for the smaller complementary degree $k$.
In Section~\ref{sec:designs} the size parameter is the number $N$
of points of the incidence structure. Section~\ref{sec:end}
translates the cost back to the number $n$ of vertices.

\topic{Order of the reductions.}
The proof starts with the group computations needed for comparing
columns. To make the dependence in the other direction explicit,
we first count each sparse request as one operation. With this
convention Proposition~\ref{gr:marked} gives the group computations
and Proposition~\ref{jw:actual} verifies their use in the word
comparison. Lemmas~\ref{mk:entropy} and~\ref{mk:doubling} control
how many indices the search can afford to examine together.
The local search of Proposition~\ref{mk:search} uses
the arithmetic construction of Proposition~\ref{gg:arithmetic}.
Its bound on each individual linear action gives the strict decrease
in the proof of Proposition~\ref{gr:marked}. Only then do we apply
the comparison to graphs. The incidence calculation also uses the
separate intersection algorithm of Proposition~\ref{gr:wide}.

Hypothesis~\ref{mk:operations} lists the operations used in the common
reduction. Hypothesis~\ref{jw:source} specifies the inputs used
in comparing words. Proposition~\ref{jw:actual} verifies the
operations for the two graph laws and the fixed tag.
For generated systems Proposition~\ref{ic:result} verifies
Hypothesis~\ref{ds:source} and Lemma~\ref{ds:jointlemma} supplies
the operations. We make no assertion about arbitrary laws with an
unrelated group acting on their rows. Theorem~\ref{hyp:Y} states
the quotient comparison we use from Ye, Chu and Lin. Lemmas~\ref{gg:models}
and~\ref{ic:external} derive the precise forms of the other group
algorithms from the cited results, including the lifts we need.

\clearpage
\phantomsection
\pdfbookmark[1]{Contents}{proofcontents}
\begingroup
  \small
  \setcounter{tocdepth}{2}
  \tableofcontents
  \clearpage
  \setcounter{tocdepth}{3}
\endgroup

\makeatletter
\def\ps@proofpages{%
  \def\@oddhead{\normalfont\small\itshape\rightmark\hfil
    \upshape\hyperlink{proofcontents.1}{Contents}}%
  \let\@evenhead\@oddhead
  \def\@oddfoot{\normalfont\hfil\thepage\hfil}%
  \let\@evenfoot\@oddfoot
  \def\sectionmark##1{\markboth{}{\thesection\quad ##1}}%
  \def\subsectionmark##1{\markright{\thesubsection\quad ##1}}%
}
\makeatother
\pagestyle{proofpages}

\section{Preliminaries}\label{sec:prelim}

A strongly regular graph with parameters $(n,k,\lambda,\mu)$ is a simple $k$-regular graph on $n$ vertices in which adjacent vertices have $\lambda$ common neighbors and distinct nonadjacent vertices have $\mu$ common neighbors. We use $A$ for its adjacency matrix, $J$ for the all-ones matrix and $N(X)=\bigcup_{v\in X}N(v)$ for the open neighborhood union. Counting walks of length two gives
\begin{equation}\label{eq:square}
 A^2=(k-\mu)I+(\lambda-\mu)A+\mu J,\qquad
 (n-k-1)\mu=k(k-1-\lambda).
\end{equation}
For the second identity, fix the first vertex of a walk and require
the last vertex to be a nonneighbor distinct from the first. Counting
by the last vertex gives the left side, and counting by the middle
vertex gives the right side.

\topic{Choosing the degree.}
Complementing both inputs preserves the set of isomorphisms. We use
the graph of smaller degree, so that in the primitive case
$p=k/n\le 1/2$. We write $h=n/k$ and $\ell=\log h$ throughout
the graph comparison.
Test the parameters and use the same complementary orientation on both sides, keeping the original orientation in a tie. Empty and complete graphs are immediate. A disconnected strongly regular graph has $\mu=0$, so its components are cliques of the same size. Their internal permutations and exchanges of components generate the automorphism group. This also treats disconnected complements. Henceforth both graphs and their complements are connected. Such graphs are called primitive.

\subsection{Keeping the possible maps}

A successful comparison will usually be followed by another test.
A particular map that passes the first test may fail the second
even though a different choice passes both. The group in the
answer records exactly how we can change our choice.

Maps act on the left. For a permutation group $G$ given by generators, a bijection $\sigma$ and two colorings $f,f'$ of the respective domains, a comparison asks for
\[
                 \{\sigma g:g\in G,\ f'(\sigma gx)=f(x)
                            \text{ for every }x\}.
\]
If nonempty this is a coset of the stabilizer of $f$ in $G$. We require a representative and generators of the stabilizer. The same convention applies to auxiliary actions. Whenever a subsequent test refers to the original domain, we retain preimages there, including the kernel. We use polynomial-time permutation group operations on explicit domains, in particular point stabilizers, images and kernels of specified actions~\cite{Seress}.

In the next theorem there are two sizes to keep apart.
A permutation representation contributes to the explicit size $B$.
The parameter $t$ measures the degree needed to represent the
individual composition factors of the quotient. In the application
to lists, $t$ will depend on the maximum list length even when
there are many lists.

\begin{theorem}[Ye, Chu and Lin, Corollary 24.12]\label{hyp:Y}
We use the following form of Ye, Chu and Lin~\cite[Corollary 24.12]{Y}. Let $D\triangleleft G\le\Sym(\Omega)$ and suppose every composition factor of $G/D$ embeds in $\Sym(t)$, $t\ge5$. For an explicitly given action of $G/D$, the above comparison, including a lift and generators of the full preimage of the stabilizer, takes time
$2^{O(\log^2(t+2))}B^{O(1)}$, where $B$ includes $t$, the permutation cover and the explicit input and action sizes.
\end{theorem}
Their group acts on the right. To translate their convention
to ours, use the right action $x\cdot g=g^{-1}x$ and invert the
returned transporters. In particular a right-action answer $Kz$
becomes $z^{-1}K$. First pull the target coloring back along
the specified bijection between domains. This does not require
faithfulness on the colored domain.

\topic{Occurrences and objects.}
Suppose two lists have a vertex in common. At first we may match
its two occurrences independently. Requiring equal occurrences to
have equal images then ties the two choices together. This is how
we can use overlapping lists without first fixing their members.

\begin{lemma}\label{lem:lists}
Suppose we start with prescribed vertex images. Repeatedly perform either of the following operations.
\begin{enumerate}
\item For each index in an action already obtained, adjoin a list of at most $t$ unordered objects.
\item For each such index, adjoin the unique output of a rule if it exists, recording failure otherwise.
\end{enumerate}
We may require agreement on equal objects, including previously obtained ones, and test any given relations on the resulting explicit domains. By Theorem~\ref{hyp:Y} the cost is $2^{O(\log^2(t+2))}$ times a polynomial in the total explicit size, with $t\ge5$. The same holds starting with a group all of whose composition factors embed in $\Sym(t)$.
\end{lemma}
\begin{proof}
Compare the list lengths and failure flags first. Above each remaining map allow all bijections of matching lists. Arbitrary lifts of the generators, together with the independent symmetric groups on the lists, generate precisely these possibilities. Compare the equality relation on the disjoint union of the occurrences and the old objects as a coloring of ordered pairs. The resulting maps descend to the distinct objects. A unique output is a list of length one. Tests on tuples use the induced action. We may retain all old domains and generators for lifts, reducing generator lists by ordinary permutation group algorithms after each operation.

To see why the degree bound persists, consider a simple quotient of a subgroup of $\Sym(t)$. Follow a point stabilizer chain to the identity until its image in the quotient first decreases. The resulting proper subgroup has index at most $t$. Simplicity makes its coset action faithful. For an extension, intersect a subgroup with the normal subgroup and project to the quotient. Any simple quotient of the subgroup comes from one of these two groups. Induction down a composition series proves the assertion for all subgroups and sections, and hence for every comparison above.
\end{proof}

\topic{Combining different trials.}
A \emph{pin} is a vertex whose image we prescribe. A source construction may choose its pins by any successful search. We try every target image of these pins and transport the instructions unchanged. In particular, we never require an isomorphism to take one independently selected successful tuple to another. If the successful trials give cosets $\sigma_i G_i$ of genuine isomorphisms covering all solutions, choose any representative $\sigma_0$. The full source group is
\begin{equation}\label{eq:merge}
        \left\langle\,G_i,\ \sigma_0^{-1}\sigma_i:\ i\text{ successful}\,\right\rangle .
\end{equation}
Indeed all the displayed generators are automorphisms, and multiplication by $\sigma_0^{-1}$ takes every solution into this group.

\subsection{Recognizing the incidence problem}\label{sec:recognition}
There are two uses of the spectrum. In Section~\ref{sec:graphs}
we need a bound valid for every primitive input. In
Section~\ref{sec:sparse} we use bounds in terms of $h$ that
follow when the recognition test fails.

Let $\rho$ be the largest absolute value of an eigenvalue of $A$ on the space perpendicular to the constants. We will use
\begin{equation}\label{eq:norm}
 \rho\le |\lambda-\mu|+\sqrt k,\qquad \rho=O(n^{1/4}\sqrt k).
\end{equation}
The first assertion follows from~\eqref{eq:square}. For the second, the orthogonal projector onto either restricted eigenspace lies in the span of $I,A,J$. If its rank is $f$, its normalized columns give $n$ unit vectors in $\mathbb R^f$ with at most two inner products between distinct vectors. Indeed equality of two columns would propagate along edges or nonedges by the two off-diagonal entries of the projector, contradicting primitivity and orthogonality to the constants. For each vector a polynomial of degree at most two in its inner product with the argument selects that vector alone. Hence $n\le\binom{f+2}{2}$. Now use $\operatorname{tr}(A^2)=nk$.
Indeed, the eigenspace contributing $\rho$ has dimension
$f=\Omega(\sqrt n)$, so $f\rho^2\le nk$ gives the second bound
in~\eqref{eq:norm}.

\topic{Changing the objects being compared.}
In the geometric case we will use a second description of the
graph. Its vertices will be blocks, and certain cliques of vertices
will correspond to points. We must recover these points in a way
that respects every graph isomorphism.

A Steiner $2$-$(N,r,1)$ design consists of $N$ points and blocks of size $r$, each pair of points belonging to exactly one block. In a transversal design the points are partitioned into $r$ equal groups. Each block meets each group once and each pair from different groups belongs to exactly one block. Its groups are unordered. In either case two distinct blocks are adjacent in the block graph if they meet.

\begin{lemma}\label{lem:recognize}
There is a polynomial-time test, invariant under relabeling, recovering a design of one of the two types above with $N\ge r^4$ and block graph the given graph. The test may fail. Every graph isomorphism between successful inputs induces a design isomorphism, and conversely. On primitive inputs with $h\to\infty$ on which the test fails,
\[
        \lambda=O(k/\sqrt h),\quad \mu\sim k/h,\quad \rho=O(k/\sqrt h).
\]
\end{lemma}
\begin{proof}
We first identify a regime in which the test must succeed.
This will give the bound on $\lambda$ for unsuccessful inputs by
contradiction. The test itself, described below, only uses finite
counts and checks of the design axioms.

Suppose along a subsequence $\lambda\sqrt h/k\to\infty$. By the geometric reduction of~\cite[Lemma 5.3 and Appendix B]{DGMN} the graph eventually has lines of size $s+1$, with $r$ lines through each vertex, one through each adjacent pair, and precisely $\alpha\in\{r-1,r\}$ neighbors on a line from a point outside it. Here $s/r^2\to\infty$. We have
\[
 k=sr,\qquad \mu=r\alpha,\qquad
 \lambda=s-1+(r-1)(\alpha-1),\qquad n=(s+1)(1+s(r-1)/\alpha).
\]
These follow by counting neighbors on the lines through a point and then using~\eqref{eq:square}. In particular $r\ge2$, $\lambda\sim s$, $n=\Theta(s^2)$ and $\lambda^2 h/k^2=\Theta(s/r^3)$. Thus $s/r^3\to\infty$, a stronger conclusion needed here.

The intermediate geometry has graph vertices as points. We recover
its lines first and then interchange the roles of points and lines.
Thus the $r$ lines through one vertex will form a block of size $r$
in the output. The inequality $s/r^3\to\infty$ will give the size
requirement on that output.

For every integer candidate $2\le r\le n$ and every edge $ab$ form the set of vertices $z$ such that
\[
                |N[a]\cap N[b]\cap N[z]|>r^2+r ,
\]
where brackets denote closed neighborhoods. For the correct $r$ the points of the line $ab$ pass this test. A point outside sees at most $r$ points on the line, and at most $(r-1)^2$ common neighbors of $a,b$ lie off it. Thus these sets recover the lines.

Make the distinct lines the new points and the sets of lines through old vertices the new blocks. If $\alpha=r$, all lines meet. If $\alpha=r-1$, through a point outside a line there is exactly one disjoint line. Hence disjointness or equality is an equivalence relation, each class partitions the vertices, and each block meets every class once. This gives the asserted designs, with $N=nr/(s+1)=\Theta(sr)\ge r^4$ eventually.

Check all axioms, distinctness of the blocks, the size requirement and the original adjacency relation. Choose the first successful parameters and type in a fixed order, requiring agreement on both graphs. The construction and all tests commute with every isomorphism. On failure the ratio $\lambda\sqrt h/k$ must therefore be bounded. The remaining bounds follow from~\eqref{eq:square}, \eqref{eq:norm} and $n\le1+k^2$ by diameter two.
\end{proof}

For $r=2$ the two designs are the edge sets of a complete graph and of a balanced complete bipartite graph. Their point actions and hence their induced block actions are immediate. These give the triangular and square lattice graphs referred to as graphic, together with their complements.

\section{Restricted permutation groups}\label{sec:groups}

There are two places where an order estimate matters. In comparing a
family of subsets, the difficult actions may occur on vector spaces
nearly as large as the family. In comparing the occurrences of points
on lines, there may be many independent groups of small order. We give
separate reductions for the two cases. We state the restrictions on the actions before
giving the algorithms. In particular the bound on a single simple group in
Proposition~\ref{gr:wide} would give an insufficient bound on the
order of the group acting on all the occurrences.

Put $M=dL$ and $A=\sqrt M$. Call a number \emph{short} if it is at
most $2^{O(A)}$. Thus a group of short logarithmic order may have
order much greater than $2^M$. Constants in the thresholds are fixed
independently of the depth of a recursion.

\topic{The cost of choosing a map.}
Recall that $d=\lceil\log n\rceil$ and $L=\lceil\log(d+2)\rceil$.
We can afford $O(M)$ bits of choices along a branch. Even one
unrestricted choice of a linear map on a binary space of dimension
$d$ can require $d^2$ bits. Proposition~\ref{gr:marked}
gives the comparisons we use when such spaces occur. Its input
conditions are in Section~\ref{gr:inputs}. For the many independent
actions in Section~\ref{sec:designs}, Proposition~\ref{gr:wide}
uses the separate condition~\eqref{gr:types}.

The proof of Proposition~\ref{gr:marked} uses two levels of recursion.
Within a group comparison we restrict the action, keeping track
of the orders of the large simple factors and the widths of their
natural modules. We first count a request to compare sparse sets
of vectors as one operation. To implement this operation we pass
to a word comparison in Section~\ref{sec:marks}, which itself uses
group comparisons. We close the recursion at the end of the proof
of Proposition~\ref{gr:marked} by showing that, above a fixed
cutoff, every nested sparse request has width smaller by a fixed
fraction than its parent.

\subsection{Which maps are required?}

Represent a group by generators on $2^{O(d)}$ points, allowing a
specified quotient with effective projection and lifting. Specify the
allowed maps between two copies by a coset. A successful answer consists
of one allowed map and generators for the whole group of solutions of
the corresponding problem from the source to itself. We use the
following problems.
\begin{enumerate}
\item Intersect two cosets in the given group. In a \emph{named}
comparison a permutation action on positions is given and two strings
are to be carried one to the other.
\item In a \emph{compatible table} the action on rows is given. For
each pair $i,j$ there is an empty entry or a coset $T_{ij}$, including
the condition that $i$ goes to $j$. One wants $g\in T_{i,g(i)}$
for every $i$. Compatibility means the rectangle condition
$T_{i l}T_{ij}^{-1}T_{kj}\subseteq T_{k l}$ with the factors read
from right to left, from $k$ to $j$ to $i$ to $l$.
\item In an \emph{occupied} comparison the objects present on each
side have positive integral multiplicities. The input gives all
single-object transporters on both sides and between sides, including
identities, inverses and compositions. Find the maps carrying the
first multiset onto the second. There is no list of the unoccupied
objects in an orbit.
\item An affine comparison asks for the maps sending one vector to
another under a specified affine action $x\mapsto g x+b(g)$ on a
prime-field module, including the cocycle $b$.
\end{enumerate}
In the first three problems all lists and row sets have length
$2^{O(d)}$. Products of maps below use ordinary function composition.
An entry for a prescribed row is intersected with its row condition
before doing any comparison.

The distinction between a named and an occupied comparison is
useful even for binary rows. If a group permutes the column
positions, it acts on all binary words of that length. A multiset
of rows gives a multiplicity function on this domain. Writing out
that function, including its zeros, could take exponential time in
the number of columns. In an occupied comparison we describe only
the rows that occur and the maps between them.

\topic{Combining local maps.}
For example, suppose each local map on an occurrence projects to an
old map and the movement of the occurrences is given by the old action.
Project the complete local cosets to the old group and solve the
compatible table. For one answer in the projection, choose a lift at
every occurrence. Do the same for every homogeneous generator. Adjoin
the generators of the local kernels over the identity individually.
On disjoint copies these maps generate the whole inverse image. Indeed,
after multiplying by the inverse of the appropriate word in the lifts,
an arbitrary map in the inverse image is in the product of the kernels.
If the occurrences have common members one must still impose equality
on their copies. This last test can be made on ordered pairs by a named
comparison, provided the \emph{new} group is allowed for that operation.
The argument also explains why a table of individual representatives
would be insufficient.

\subsection{The groups used with a marked family}\label{gr:inputs}

A matrix of degree $m$ over a field of order $q$ has natural width
$w=m\log q$, the logarithm of the size of its vector space. Use the
matrix field also in unitary type. Throughout we use nonsingular
polar or sesquilinear forms. In even characteristic the odd-dimensional
orthogonal action is represented in its symplectic model on the
quotient by the polar radical. This changes the dimension by one. We specify the following inputs to
the first reduction.
\begin{enumerate}
\item A subgroup of a product of linear groups of total natural width
$O(d)$, possibly with a central kernel of logarithmic order $O(d)$.
\item A group of short logarithmic order with a specified projection
as in the first case. Each nonabelian simple factor in the kernel
has a short faithful permutation representation, is a section of a
linear group of dimension $O(L)$, or has logarithmic order $O(d)$.
Use the actual permutation representations and their specified lifts.
One may first pass to a subgroup of index $2^{O(M)}$ with such data,
provided all its cosets are handled.
\end{enumerate}
The affine inputs have short dimension. They must come from the given
permutation action, as in \cite[Definition~7.14]{Y}, including
subquotients of elementary abelian sections acted on by conjugation.
A repeated section must use the given repeated permutation action.
For the first input the elementary numerators and denominators
are taken in the indicated matrix group with its central kernel,
before passing to subquotients and copies. An elementary source
in a larger cover requires the source tests of the second input.
The following additional conditions are part of the second input.
We include them since a bound on the composition factors alone would
omit an essential restriction on the modules.

\topic{Why keep the source of a module?}
Later we will read vectors by linear functionals and compare the
resulting lists of values. For this method to work we need the
orbit of a reading, up to scalars, to be small enough to list.
In Lemma~\ref{me:line} we obtain this bound by controlling the
total weight of the blocks on which a single character can be
nontrivial. To do this after restricting the group we keep track
of where the action on the module came from.

We specify the order of restriction in the source condition.
A parent source is an elementary conjugation section $U/V$ with
both $U$ and $V$ normal in the original group giving the action,
as in~\cite[Definition~7.14]{Y}. When restricting the action or
passing through an image, retain the lifted acting group and
the corresponding preimages of $U,V$. On restriction keep the
action on $U/V$ without intersecting its ends with the acting
subgroup. For a homomorphism $\theta:H\to G$ to the original
group use
\[
               \{(h,u\theta(h)): h\in H,\ u\in U\}.
\]
This is a group by normality of $U$. The normal section
$(1\times U)/(1\times V)$ has the pulled-back action, since
$U$ acts trivially on $U/V$. For two sources keep the same $h$
and both coordinate maps, allowing the two numerator adjustments
independently. The projection to $H$ is onto. This realizes the
actions on the parents. It gives no independent choices of
solution maps. We allow copies,
duals, scalar changes and invariant subquotients, also of the
tensor of the two sources.

For a test, take the preimage of the enclosing product of
large supported special linear groups in this acting group.
Each enclosing support uses at least a fixed positive fraction
of the natural dimension, with the paired action in form type.
When the full classical factors are available, take the
enclosing groups inside them before choosing the small blocks.
It normalizes the numerator and denominator of each parent.
The particular module on which we test a product of differences
need only be a subquotient for the preimage of the indicated
blocks, with the specified block action there. In particular
the elements of this preimage over the identity of the block
product act trivially on that subquotient whenever we use
descent to the block product. Thus we may
estimate characters on the parents before taking this last
subquotient. We make no inference from normalization by small
blocks alone to normalization by an enclosing group.

In characteristic $p$
consider simultaneous classical factors in characteristic $p$ of
dimensions $m_i>C L$ and widths $w_i>C A$, of total width $O(d)$.
Use the action of their supported special linear subgroups on disjoint
blocks of five axes, with the paired inverse action on their partners
in a form space. A support leaves spare axes and so embeds modulo the
center. On a module on which these actions descend, require
\begin{equation}\label{gr:weights}
       \prod_{B}(g_B-1)=0
       \quad\text{if}\quad
       \sum_i j_iw_i>C' dL .
\end{equation}
Here the $g_B$ belong to the indicated blocks and $j_i$ counts the
blocks in factor $i$. For the retained factors $m_iw_i>C''M$ require
the same test with $C'd$ in place of $C'dL$. The tests include
the corresponding actions through the actual perfect lifts on the
elementary sections and their subquotients, with a specified action of the
product of the supported groups on each tested subquotient. If
that action does not descend, we must handle
the section separately within the same cost. The constants for retention are chosen
after the constants in the tests. When a new kernel is added the
tests concern the new extension. Even a faithful action on its
quotient alone would give no such test on the kernel.

For example, suppose a common eigenvector of the commuting
block elements $g_B$ has eigenvalues $\lambda_B$. The product
in~\eqref{gr:weights} acts on this vector by
$\prod_B(\lambda_B-1)$. If every $\lambda_B$ differs from one,
the sum of the corresponding block weights must therefore be at
most the threshold.

\topic{Joining the slots.}
We shall also use one operation with many new coordinates. The old
group, of the second type, acts on the indices of disjoint sets of
columns called slots. The input gives a law with multiplicities on
$2^{O(d)}$ rows, the measured old coordinates with their allowed
action, and $2^{O(d)}$ new columns. It gives the complete local
transporters of each slot together with the old coordinates, including
both self tables, preserving the respective marginal laws. The private
kernel at a slot fixes the old coordinates and acts faithfully on the
slot. One must impose the \emph{joint} law and all local conditions
over a single old map. In the binary application the common mean is
$p\le1/2$, $\log(1/p)=O(A)$, and distinct standardized columns have
absolute correlation at most $2^{-\Omega(d)}$. We use the two
graph laws and the fixed tagged law. Proposition~\ref{jw:actual}
supplies the operations on their attained groups. For the scored
graph law we use constant sign disagreement in the width
calculation. Each map permutes columns, preserving the letters, scores
and tags. A row of a given word contributes its multiplicity only. The law is imposed with its original letters.

Here and below, an assertion on the running time includes a fixed
polynomial in the explicit input length. Normalized recursive inputs
will have their own absolute size bounds.

\subsection{A sparse comparison}

Fix a small constant $\alpha>0$. A request of width $w=m\log q$
specifies a classical action on $V=\mathbb F_q^m$, a subspace $D$,
a set $S\subset V/D$ and the corresponding target data. A field
identification is prescribed. Require
\begin{equation}\label{gr:sparse}
          \log(1+|S|)\le(1-\alpha)w,\qquad
          \log q\le\alpha w/20 .
\end{equation}
The answer must include all lifts preserving the specified flag and
carrying $S$ onto its mate. The request includes no restrictions from
earlier comparisons. It has length $2^{O(w)}$.

The saving in this reduction concerns the number of columns.
We can afford to use all linear functionals as rows. The issue is
how to make their values visible in binary columns that satisfy
the correlation hypotheses of the word comparison.

\begin{lemma}\label{gr:encoding}
A sparse request reduces to one comparison of a binary law with a fixed
tag, and matrix coset intersections. The number of rows is at most
$2^{4w}$, and the number of binary columns is at most
$2^{(1-19\alpha/20)w}$. Every two different columns are independent
and their common mean is in $[1/3,1/2]$.
\end{lemma}
\begin{proof}
The tag will have two uses. We use its randomness to obtain
pairwise independence of the columns. Conditioning on one value, the
zero tag, lets us read off the linear relations.

Check sizes and dimensions on both sides. Put $U=\langle S\rangle$
in the quotient and write $K=\mathbb F_q$. For each $j\in K$ take
a subset $B_j$ of size $\lfloor q/2\rfloor$ so that the incidence
words of all the elements of $K$ are different. Use all cyclic
intervals of this length in a fixed ordering. The starts of the
intervals containing one element form an interval with a unique
first position, which determines that element.

Use one slot of $q$ ordered columns per $v\in S$. For uniform
$(x,t,a,b)\in U^*\times K^3$ the entry in position $j$ of that slot is
\[
             {\bf1}\{x(v)+t+a+jb\in B_j\}.
\]
Keep $(t,a,b)$ as a fixed measured tag. Within one slot use the
independence of $a+jb$ and $a+j'b$ for $j\ne j'$. Between slots
condition on $a,b$ and use the independence of $(v,1),(v',1)$ as
linear forms on $U^*\times K$. This includes proportional vectors and
the zero vector. The sizes follow from \eqref{gr:sparse}. The only
possible map at a prescribed slot match respects the ordering. Test
it directly on the singleton law with the tag, on both self tables
as well as the cross table.

At the zero tag the incidence words recover the whole space of
evaluations $(x(v))_{v\in S}$. Its orthogonal complement in $K^S$
is exactly the space of linear relations among the elements of $S$.
Every slot bijection preserving the law therefore extends uniquely to
a linear isomorphism of the spans. Conversely its inverse dual
transports all the rows with their tags. Recover the matrices for a
representative and generators by evaluating them on a basis from $S$.

For the lift, take bases adapted to
$0\le D\le \widetilde U\le V$, where $\widetilde U$ is the inverse
image of $U$. In these bases the full linear answer consists of upper
block triangular matrices with the computed middle diagonal block
coset, arbitrary invertible outside diagonal blocks and arbitrary
upper off-diagonal blocks. Elementary shears and diagonal generators
give the kernel and lifts explicitly. The same construction works for
empty sets and zero spans, which can be handled directly. Intersect
this coset with the required classical coset and any further flag
conditions by \cite[Corollary~9.13]{Q}, after restriction of scalars
if necessary. Each further subspace condition is itself a translate
of a block triangular group. This costs $2^{O(w)}$ with the matrix
intersection bound, and avoids any assumption that an isometry of
a quotient automatically lifts.
\end{proof}

Why should a bound on the number of columns limit the width of
the next sparse request? The connection is the least degree of
a faithful permutation action. We need the leading coefficient
one in the following bound, since the saving in the exponent
of Lemma~\ref{gr:encoding} can be small.

\begin{lemma}\label{gr:degree}
Let $\mu(T)$ be the least faithful permutation degree of a nonabelian
simple group $T$. For the simple central quotient of an elementary
classical group of sufficiently large natural dimension $m$ over its matrix
field of order $q$,
\[
                       \log\mu(T)\ge(m-7)\log q .
\]
For any subgroup section $T$ of a permutation group of degree $h$
one has $\mu(T)\le h$.
\end{lemma}
\begin{proof}
For the second assertion follow a pointwise stabilizer chain of a
subgroup mapping onto $T$ to the first proper drop in its image. The
index there is at most $h$, and the coset action of $T$ is faithful
by simplicity.

For the first assertion restrict a faithful permutation representation
over $\mathbb C$ to the unipotent group $U$ described below. It embeds
modulo scalars. A nontrivial $U$-orbit contributes a nontrivial linear
character. Indeed its point stabilizer lies in a maximal subgroup of
the $p$-group $U$, of index $p$, where $p$ is the characteristic.
All conjugates of this character by the normalizer occur as well.
In linear type use the additions from a complement into a fixed axis.
The complementary special linear group has an orbit of $q^{m-1}-1$
nontrivial characters.

In a form space take a hyperbolic pair $e,f$ with $B(e,f)=1$ and
orthogonal complement $W$. Write the pairing linearly in its first
variable. Use
\[
 e\mapsto e,\qquad z\mapsto z-B(z,v)e\quad(z\in W),\qquad
 f\mapsto f+v+ce .
\]
In orthogonal type $c=-Q(v)$ for the quadratic form $Q$, in unitary
type $c+\bar c=-B(v,v)$ and in symplectic type $c$ is arbitrary.
These are the elementary unipotent transformations at $e$.
In orthogonal type $U$ is additive on $W$. These maps belong to
the derived group since commutators with the complementary elementary
group span $W$ by irreducibility and nontriviality. In the other two types
the subgroup $Z$ where $v=0$ is central and $U/Z$ is additive on
$W$. The correction to $c+c'$ in multiplication is $-B(v',v)$,
so commutators fill $Z$ in unitary and odd symplectic type.
Characters trivial on $Z$ thus suffice except possibly in even
symplectic type.

Via the trace pairing each nonzero additive character on $W$
corresponds to a nonzero vector. The elementary group of $W$ has
orbits of size at least $q^{m-6}$ there. Indeed in symplectic type
it is transitive on nonzero vectors. In the other cases fix one
coordinate equal to one in a further hyperbolic pair, prescribe the
orthogonal remainder freely and solve for the last coordinate at
fixed norm, using surjectivity of trace in unitary type. Apply Witt
extension to obtain at least $q^{m-4}$ vectors in the full orbit.
The elementary subgroup has index at most four in the orthogonal
group and at most $\sqrt q+1$ in the unitary group.

Finally in even symplectic type $U$ is elementary abelian. With
nontrivial central character given by $\lambda\ne0$, the characters are
\[
              (-1)^{\operatorname{Tr}_{K/\mathbb F_2}
                         (\lambda(c+Q(v)))} ,
              \qquad K=\mathbb F_q ,
\]
as $Q$ ranges over quadratic refinements of $B$ on $W$. This follows
from the multiplication rule and the fact that the squares of linear
forms, followed by this trace, give all additive characters. For each
nonzero singular $u$ of $Q$ the transvection
$z\mapsto z+B(u,z)u$ changes $Q(z)$ by $B(u,z)^2$. Distinct $u$
give distinct changes even after the trace, since the square of a nonzero linear form takes every field value. The same hyperbolic-pair count gives
at least $q^{m-4}$ choices. The additional dimension in the stated
bound allows for passing from odd orthogonal dimension in
characteristic two to the symplectic quotient. This proves the assertion.
\end{proof}

\subsection{A test on the natural modules}

We give the local calculation which determines the width in
\eqref{gr:sparse}. We first specify the reduction needed before the induction on $w$.

For a factor of dimension $m_i$ and width $w_i$, the logarithm
of the number of possible vector images is at most $w_i$. In the
range at issue, the logarithm of the order of the simple group
is $\Theta(m_iw_i)$. We seek restrictions that cost little
to specify and still remove a fixed fraction of this logarithm.

\begin{definition}[Requirements on the reduction]\label{gr:reduction}
We will use the following cost and progress requirements for
the four comparisons on the inputs of Section~\ref{gr:inputs}.
\begin{enumerate}
\item Every sparse request must be on a retained output factor of that
local comparison, whose simple central quotient is a section of
the actual group. Counting each
such request and each local test below as one call, the work and
the number of calls are $2^{O(M)}$, apart
from branching over the image choices in these tests. More precisely,
if the branches at each such choice are given equal shares, the sum
over all elementary steps and calls of the products of the shares on their paths
is $2^{O(M)}$. This includes extraction of matrix factors, restrictions
to subgroups, affine and elementary sections, and reconstruction of
the cosets in the original action. There is no invocation of graph
or design comparison. The reduction must have this bound on failures
as well as on successes.
\item At a local test one has elementary classical factors with
\[
    w_i=m_i\log q_i,\qquad
    \sum_i w_i=O(d),\qquad m_iw_i>C''M .
\]
Their simple central quotients are sections of the groups under
comparison. The test uses boundedly many factors, each contributing a
fixed positive fraction of the current sum of logarithms of simple
orders. Linear type has two directions, the natural space and its dual.
Other types use the natural space. A necessary restriction is imposed
with full inverse images. If the subgroup acting on one factor alone
has log index $\Omega(m_iw_i)$ there, the sum of logarithms drops
by a fixed fraction. The sum starts at $O(d^2)$ and never increases
on a path of unresolved choices. All retained rows on any such path form one forest with
total root width $O(d)$, also across changes to subproducts or new
comparisons. An unchanged occurrence is carried forward once.
Assign every child to an actual parent flag, with the sum of
immediate child widths at most the sum of bit dimensions of its
diagonal pieces after omitting those fixed pointwise. Count each
occurrence once even under diagonal identifications. No fresh roots
outside this budget are allowed.
\item The local task is to prove invariance of a table on vector tuples,
or a lower bound $31/32$ times the raw tuple width for the logarithm of
the number of positive tuples in a nonempty list independent in each direction.
It suffices instead to reject or impose a covering family of necessary
restrictions as above. Tuples have total width $O(d)$ counting
repetitions. For the list version one may stop at the first prefix
exceeding twice a given $O(d)$ upper bound on the logarithm of the
number of positive prefixes. The reduction accepts a deterministic
restriction to a nonzero small invariant subspace or to a quadratic
refinement, with all such restarts included in part~1.
\end{enumerate}
\end{definition}

Two ways of getting a restriction will recur. We can exhibit a
subspace or a sparse set that every solution must transport.
Alternatively, we can distinguish enough individual cosets of a
subspace to prescribe the map on a large part of the quotient.
Lemma~\ref{gr:support} will certify progress in both cases.
Lemma~\ref{gr:order} gives a way to obtain the second restriction
from estimates on second and fourth moments.

If the loss of log order were too small, the surviving group
would still have the following freedom to move vectors.

\begin{lemma}[Support]\label{gr:support}
Consider a sequence of elementary classical groups of natural
dimensions $m\to\infty$ over matrix fields of orders $q$, and write
$w=m\log q$. A subgroup of log index $o(mw)$ contains an elementary
group on a summand of dimension $m-o(m)$, fixing a complementary
space pointwise. In form type the summand can be taken hyperbolic,
using an orthogonal refinement in even characteristic for a
symplectic group. On this summand the natural action is irreducible
over the prime field and has endomorphism field the matrix field.
In linear type the natural and dual actions are inequivalent even
over the prime field.
\end{lemma}
\begin{proof}
Write $q=p^f$ and let $e$ be the log index to base $p$. Then
$e=o(fm^2)$. Theorem~E.2.5 of Chen and Li~\cite{GI} gives the
asserted group after deleting $O(1+e/(fm))=o(m)$ dimensions,
uniformly in the field. For a subgroup in a central quotient one
applies this to its full preimage.

Here are the module details. On $K^r$ for $K=\F_q$ and $r\ge3$,
$\operatorname{SL}_r(K)$ is transitive on nonzero vectors, and
the common fixed space of the stabilizer of $e_1$ is $Ke_1$.
Thus the module is irreducible over $\F_p$ and a commuting
endomorphism is determined by its value on $e_1$, hence is scalar.
On the dual the same stabilizer fixes no nonzero vector, as is
seen by using the shears adding multiples of $e_1$ to $e_j$ for
$j>1$ and the special linear group on the remaining axes.
This proves inequivalence, also after a field conjugation on the
dual since coordinatewise conjugation is prime-linear.

On a hyperbolic summand take the special linear group on one half
and its inverse adjoint on the other. The two halves are therefore
inequivalent simple prime-field modules for this subgroup. Every
invariant subspace for it is a sum of some of the halves, and its
commuting endomorphisms are separate field scalars on them. The
elementary isometries include linear changes mixing the halves
in both directions. For example use elementary shears on the
totally singular axes obtained after interchanging one hyperbolic
pair, with the corresponding inverse adjoints on the partners.
These embedded special linear groups lie in the elementary group
by perfection. This forces irreducibility and equality of the two
scalars, as required.
\end{proof}

In a local test $m_i=\Omega(L)$ and $w_i=\Omega(A)$. Failure of a
uniform lower bound on the relative log index would thus give a
sequence to which Lemma~\ref{gr:support} applies. In particular
prescribing a subspace of dimension and codimension $\Omega(m_i)$
costs log index $\Omega(m_iw_i)$. The same conclusion holds for
a set in \eqref{gr:sparse} spanning $\Omega(m_i)$ dimensions
modulo a prescribed subspace of dimension at most $m_i/4$.
Indeed that subspace must lie in the fixed complement, since
differences under the supported group would otherwise span the
supported summand. By the orbit count of Lemma~\ref{gr:degree},
a point with nonzero projection there has orbit size
$2^{w_i-o(w_i)}$, too large for the set. The fixed complement
alone cannot supply the stated rank.

\subsubsection{Ordering labels by a short list of outcomes}

We will use an array of functions of a random outcome. Choosing
one outcome gives one value for each label. The following argument
makes a long list of functions of the labels by using the same two
new outcomes for every pair of old functions. A last step names
individual labels by predicting their original functions.

\begin{lemma}\label{gr:order}
Fix $c,C>0$. For sufficiently small $\delta>0$ and sufficiently
large $w$, let $2^{w/2}\le h\le2^w$. Suppose a real random vector
$P$ on $h$ labels with at most $2^{Cw}$ outcomes satisfies
\[
 \E PP^{\mathsf T}=I,\qquad
 |P_i|^2\le 2^{\delta w},\qquad
 \|\E ZZ^{\mathsf T}\|_{\rm op}\le 2^{\delta w},
                 \qquad Z=(P_iP_j)_{i\ne j}.
\]
Let $C_0$ be a real matrix on the labels, with $B_{ij}=(C_0)_{ij}^2$
doubly stochastic, $B_{ij}\le 2^{\delta w}/h$ and
$\|C_0\|_{\rm op}^2\le h2^{-cw}$. The allowed maps transport
the labels, the outcome law, the values and the matrix.
After prescribing $O(\log(w+2))$ outcome images one can prescribe
distinct images on at least $h2^{-.01w}$ labels. The trials cover
all the allowed maps and take $2^{O(w\log(w+2))}$ arithmetic
operations and comparisons. This is also a bit bound for the
character arrays used below.
\end{lemma}
\begin{proof}
Choose $0<\epsilon<\min(10^{-6},c/10000)$ and put
\[
 Q=\lfloor\epsilon w\rfloor,\quad K=2^{100Q},\quad
 l=\lceil 20(C+1)w/Q\rceil,\quad E=\lceil\delta w\rceil .
\]
Choose $\delta$ so small that $l(E+1)<.001Q$.
Write $\pi$ for uniform measure on the labels, so $\pi B=\pi$.
Use only outcomes of positive probability throughout.

Think of the array as having one row per outcome and one column
per label. We can afford to prescribe very few row images.
We first use rows to distinguish large sets of columns
from one another. We then use sums over each such set to sort
the rows more finely. Once the rows have been sorted, the mean
of a column on each row class will often suffice to identify it.

\topic{The tests.}
Keep $n$ functions $x_j(i)$ of a label $i$, of modulus at most $K$,
and nonnegative weights $\lambda_i$ with
$1\le\pi\lambda<4$, $\max_i\lambda_i\le2^{2Q}$.
For an array $D$ equal to $\mathbf 1$ or to a draw of $P$, put
\[
 \begin{split}
 G_i(D)_{jk}&=\sum_s B_{is}D_s^2x_j(s)x_k(s),&
 \Lambda_i(D)&=\sum_s B_{is}D_s^2\lambda_s,\\
 r_i(D)&=\max_{j,k}|G_i(D)_{jk}-\Lambda_i(D)\mathbf1_{j=k}|,&
 \nu_i&=\Lambda_i(\mathbf1).
 \end{split}
\]
The quantity to control is
\[
            \omega=\sum_i\pi_i\big(r_i(\mathbf1)+\E r_i(P)\big).
\]
The last expectation is computed from the whole law. Its use
does not prescribe an outcome.

To start with $n=2$, take a draw $D$, set
$x_1(i)=\sqrt{|D_i|}$, $x_2(i)=\operatorname{sgn}(D_i)x_1(i)$
and $\lambda_i=x_1(i)^2$. In either test with a fixed array $R$
the diagonal entries are exact. The off-diagonal entry has
second moment over $D$ at most
\[
        \sum_s B_{is}^2R_s^4\le 2^{3E}/h
\]
by the identity Gram hypothesis. The expected mass $\pi\lambda$
is at least $2^{-E/2}$ since $\E D_i^2=1$. The mass is at most
$2^{E/2}$, so with probability at least $2^{-E-1}$ it reaches
$2^{-E/2-1}$. By averaging take such a draw with
$\omega\le 2^{E+2}(2^{3E}/h)^{1/2}$. Rounding the square roots
down to multiples of $2^{-\lceil 2w\rceil}$ before defining the
weights changes the mass and both discrepancies by at most
$2^{-2w+O(E+1)}$. Multiply both functions by a common power of two
and the weights by its square to bring the mass into $[1,4)$.
We obtain the required caps and $\omega\le2^{-90Q}$.

The reason for keeping two tests is that the next list is built
from randomly weighted copies of the current one. The constant
test measures the present discrepancy. The other test anticipates
the weights introduced in passing to the next list.

\topic{Squaring the list.}
While $n<2^{Q+1}$, call a row $i$ good if
\[
       \nu_i\ge 2^{-100Q},\qquad r_i(\mathbf1)\le\nu_i/2,\qquad
                         \E r_i(P)\le\nu_i .
\]
The discarded mass in $\nu$ is at most $2^{-100Q}+3\omega$.
On good rows choose the least power of two $a_i\ge1/\sqrt{\nu_i}$.
Draw independent copies $D,D'$ of $P$ and put
\[
 \begin{split}
 f_{ij}&=\sum_s (C_0)_{is}D_s x_j(s),&
 f'_{ik}&=\sum_s (C_0)_{is}D'_s x_k(s),\\
 y_{jk}(i)&=a_i f_{ij} f'_{ik},&
 \lambda'_i&=a_i^2\Lambda_i(D)\Lambda_i(D').
 \end{split}
\]
Use zero functions and weights off the good rows. Replace any
$y_{jk}(i)$ of modulus greater than $K/4$ by zero, leaving the
weights unchanged. Denote the resulting discrepancy by $\omega'$
and the mass by $m'=\pi\lambda'$. Independence gives
\[
 \E m'\ge1-2^{-100Q}-3\omega,\qquad
 \lambda'_i\le 4\cdot 2^{2E}\nu_i,\qquad
              \nu_i\le 2^E\pi\lambda\le 4\cdot 2^E .
\]
We claim, with an absolute $C_1$, that
\begin{equation}\label{gr:propagate}
               \E\omega'\le C_1\omega+2^{-85Q}.
\end{equation}

We separate three sources of error. The terms with matching
indices in both draws carry forward the previous discrepancy.
For the other terms we use the bound on the Gram matrix of
unequal pairs. Finally we estimate the effect of clipping.

For this estimate fix a test $R$, either constant one or an
independent draw. Expand an unclipped Gram entry at row $t$
for the two pairs $(j,k),(j',k')$. Keeping only terms with
equal indices in each draw gives
\[
            \sum_{i\ {\rm good}} B_{ti} R_i^2 a_i^2
                       G_i(D)_{jj'} G_i(D')_{kk'} .
\]
Replacing both $G_i$ by their scalar matrices gives the desired
diagonal test value. Before the factor $B_{ti}R_i^2$ the maximum
error in this replacement is bounded by
\[
 \frac4{\nu_i}\big(r_i(D)\Lambda_i(D')
       +r_i(D')\Lambda_i(D)+r_i(D)r_i(D')\big).
\]
Its expectation is at most $12\E r_i(P)$ since the row is good,
$\E\Lambda_i(P)=\nu_i$ and the draws are independent. Averaging
also over the test, with $\E R_i^2=1$, and over $t$ by stationarity
gives at most $24\omega$ for the two tests together. Taking the
maximum before this averaging avoids a factor depending on $n$.

We bound the terms omitted from that expansion. On good rows
$G_i(\mathbf1)_{jj}\le 3\nu_i/2$. In $f_{ij}^2$ the equal-index
terms have sum at most $2^E G_i(\mathbf1)_{jj}$ and the remaining
sum has second moment at most $2^E G_i(\mathbf1)_{jj}^2$ by the
hypothesis on $Z$. Thus
\[
        \E f_{ij}^4\le 2^{2E+5}\nu_i^2,\qquad
        \E y_{jk}(i)^4\le 2^{4E+14}\nu_i^2 .
\]
In replacing $f_{ij}f_{ij'}$ by $G_i(D)_{jj'}$ first, condition on
$D'$ and take $b_i=R_i^2a_i^2 f'_{ik}f'_{ik'}$ on good rows, zero
elsewhere. Then $\E_{D'} b_i^2\le 2^{4E+10}$ by Cauchy--Schwarz.
Only the unequal pairs of $D$ occur in the difference. Its
conditional second moment is at most
\[
 \begin{split}
 &2^E K^4\big\|C_0^{\mathsf T}
          \operatorname{diag}(B_{ti}b_i)C_0\big\|_F^2\\
 &\hspace{2em}\le
 2^E K^4\|C_0\|_{\rm op}^2\sum_i B_{ti}^2 b_i^2 .
 \end{split}
\]
Here the factor $K^4$ bounds the squares of the two old function
values and the rows of $C_0$ have norm one. For the second
replacement condition on $D$ and use
$b_i=R_i^2a_i^2G_i(D)_{jj'}$ on good rows. Its modulus is at most
$6\cdot 2^{2E}$ by Cauchy--Schwarz. Since
$\sum_i B_{ti}^2\le 2^E/h$, both unconditional second moments
are at most $2^{-cw+400Q+6E+10}$.

Finally, for two raw entries $Y,Y'$ in the same row, the clipping
error in their product is bounded by
$16(|Y|^4+|Y'|^4)/K^2$ on the event of a clipping and is zero
otherwise. This follows by taking the larger modulus. The fourth
moment estimates and the bound on $\nu_i$ give expected error at
most $2^{-190Q}$ per Gram entry, including the test weight.
Summing these bounds and the square roots of the preceding second
moments over at most $2^{4Q+4}$ entries and both tests proves
\eqref{gr:propagate}.

Suppose $\omega\le2^{-60Q}$. The expectation of $m'$ on the
event $m'\ge1/2$, counting it as zero off that event, is at least
$.49$. Hence there is a draw on the event with
\[
             \omega'\le4m'(C_1\omega+2^{-85Q}).
\]
Scale by a common power of two as before. Its square is at most
$4/m'$ and the multiplier is at most two. The bounds on $\lambda'_i$
and $\nu_i$ give the weight cap, and clipping gives the function
cap. The error is at most $16(C_1\omega+2^{-85Q})$. There are
only $O(\log(w+2))$ squarings, so the error stays below $2^{-60Q}$.

\topic{From rank to ordered sets.}
At termination $2^{Q+1}\le n\le2^{2Q+2}$. The Gram matrix of the
functions in uniform measure is $\sum_i\pi_iG_i(\mathbf1)$.
Each entry differs from that of $(\pi\lambda)I$ by at most
$\omega$, so its least eigenvalue is at least $1/2$. Order the
cells of equal function lists lexicographically. Put $s=h2^{-300Q}$.
If at least $2^Q$ cells have size at least $s$, take the first
$2^Q$. Otherwise greedily group the smaller cells, in their order,
into unions of sizes in $[s,2s)$ until fewer than $s$ labels remain.
If fewer than $2^Q$ unions result, the small cells together have
size below $2^{Q+1}s$. Removing them costs at most
$2^{Q+1}s nK^2/h<1/4$ in Gram trace. The remaining matrix would
have full rank although there are fewer than $2^Q$ distinct lists.
Thus we always have $2^Q$ disjoint ordered sets of size at least $s$.

\topic{Predicting the columns.}
We now use the order on sets of labels to obtain an order on
classes of outcomes. At this stage we return to the original
columns of the array, even though the sets were obtained from
the much longer list of functions.

Write $p_i(z)$ for the original entry $P_i$ at outcome $z$.
Start with all labels of each ordered set. At each of $l$ independent
draws $D$ record, as functions of $z$, the sums
\[
                    \sum_{i\in U} p_i(z)D_i
\]
for the current sets $U$, and then keep in each set only those
labels with $|D_i|\ge1/2$. Each label survives a draw with
probability at least $2^{-E-1}$ by its second moment and amplitude.
Put $J=l(E+1)$. With probability at least $2^{-J-1}$ the average
surviving fraction over the original sets reaches $2^{-J-1}$.
In this event at least $2^{Q-J-2}$ sets have surviving fraction
at least $2^{-J-2}$. Call these sets successful.

Fix two outcomes $z,z'$ and put $b_i=p_i(z)-p_i(z')$. Just before
a draw set $B_U=\sum_{i\in U}b_i^2$. The statistic
\[
        \sum_{U:B_U>0}\frac1{B_U}
                      \sum_{\substack{i,j\in U\\i\ne j}} b_ib_jD_iD_j
\]
has conditional second moment at most $2^{Q+E}$ by disjointness
and the bound on $Z$. Thus its modulus exceeds $2^{.8Q}$ with
conditional probability at most $2^{-.5Q}$. The probability that
some outcome pair exceeds this threshold at every draw is at most
$2^{2Cw-.5Ql}<2^{-J-1}$. Fix draws giving the survival bound and
avoiding all such simultaneous violations.

Put equal mass on the successful sets and distribute it uniformly
among their final survivors in each set. For two outcomes tied in
all records, the weighted mean of $b_i^2$ is below $1/100$.
Indeed otherwise, since $b_i^2\le4\cdot 2^E$, at least
$2^{.98Q}$ successful sets have final mean at least $1/200$.
In each, the final sum of squares is at least $2^{-.01Q}$ of its
initial sum, by the survival fraction and $J<.001Q$. On a tie the
statistic equals the negative sum of the diagonal contributions
$\sum_{i\in U} b_i^2D_i^2/B_U$ over all nonzero denominators.
Each of the indicated sets contributes at least $2^{-.01Q}/4$
at every step by the final survivors. This would exceed the
threshold at every step, a contradiction.

Order the record classes of outcomes lexicographically. Predict
each column by its conditional means on these classes with the
original outcome probabilities. The weighted mean squared prediction
error is at most $1/200$, by taking half the mean squared difference
of two conditionally independent outcomes in a class. At least
half the weight is on labels with error in norm below $1/3$.
Their lists of conditional means are distinct since the original
columns have pairwise distance $\sqrt2$. Each label has weight
at most $2^{J+2}/s$. We have named at least $h2^{-400Q}$ labels,
as desired.

\topic{Implementation.}
All choices can be scanned on the source. Keep one successful
history and try all images of its prescribed outcomes. The ordered
record classes including their values and probabilities, and the
distinct names just obtained, must agree on the two sides.
Every genuine map occurs on its own image trial and carries each
named label to the prescribed label there. Every step for fixed
outcomes takes polynomially many operations in $2^{O(w)}$.

For the arrays below, the phases lie in a cyclotomic field of
conductor at most $2^{O(w)}$, including the fourth roots of unity.
The probes have
one common positive normalization, the square root of a positive
field element. The matrix also has one such common normalization.
Only products of two entries of the matrix and products of two
probe entries occur after expansion, including in the prediction
records. Conditional means share the probe normalization. Initial
absolute values and the dyadic roundings can be tested by squaring
and checking signs. Thus one may work throughout in the cyclotomic
field with the specified embedding. Store common denominators for
each array. The only repeated divisions in the squaring rounds are
dyadic scalings with exponents $O(w)$, by the good row and mass
bounds. Each round uses bounded multiplication depth, so coefficient
bit lengths grow by at most a fixed factor plus $2^{O(w)}$ per
round. The final conditional means use rational class probabilities.
All bit lengths stay within $2^{O(w)}$. Equality is checked modulo
the cyclotomic polynomial. For sign, the product of the conjugates
of a nonzero algebraic integer is a nonzero integer. Bounding all
other conjugates by the coefficient sum after clearing denominators
shows that $2^{O(w)}$ bits of precision suffice for real comparisons.
This precision for the specified roots is obtained by the usual
power series for sine and cosine, using for example the arctangent
series at $1/5$ and $1/239$ for $\pi$. The scan therefore meets
the asserted bit bound.
\end{proof}

\subsubsection{A split within a geometric class}

The vector test below closes spaces and colors on short tuples.
We give the Fourier calculation separately, specifying the additional
records it needs. A direction is the natural or dual space in linear
type and the natural space otherwise. Its paired direction is the
other one in linear type and itself otherwise. Write $V=K^m$ for
the current direction, $q=|K|$, $w=m\log q$ and $N=2^w$. Work on
a trial with fixed field identifications.

\begin{lemma}\label{gr:split}
Work at a local test of Definition~\ref{gr:reduction} with
$mw>C''dL$ for the current factor.
Suppose tuples of total width $O(d)$, sorted by increasing factor
width, have colors recording the geometry, subtuple colors and
counts of extensions by each color. At a prefix $b$ ending at or
before the current factor, let $S,S^*$ be the ordinary spans of
the earlier entries in the current and paired directions. Suppose
each extension color in either direction outside its span has size
greater than $N2^{-2\alpha w}$. Use the same conditions for the
prefixes in this proof, including two combined prefixes reordered
by factor and a bounded number of additional entries, and include
the predicates specified below in the colors.

If two different outside colors occur in a single orbit of the
pointwise prefix stabilizer in the elementary group, then either
there is a deterministically transported quadratic refinement or
one obtains the data of Lemma~\ref{gr:order} on the cosets of $S$.
Here $\alpha$ is a sufficiently small fixed positive constant. The
additional records and construction cost $2^{O(dL)}$ and the
latter alternative requires $O(d)$ bits of image choices before
ordering.
\end{lemma}
\begin{proof}
Unless we find a quadratic refinement, we must convert a
distinction between two colors into a fourth moment estimate
for the array in Lemma~\ref{gr:order}.
The array will be built from translates of a centered color
indicator. In each term surviving the character average in the
fourth moment, the four arguments form a parallelogram. We therefore
seek a bound on the correlation at its four corners.

In this factor the bit size of each span used is
$O((1+d/w)\log q)=o(w)$ by $mw>C''dL$ and $m\to\infty$.
In particular $q=2^{o(w)}$. A recorded predicate on a single
additional vector, of size at most $N2^{-2\alpha w}$, is
supported on the ordinary span in its direction, since it is a
union of extension colors.

Let $G$ be the class defined by the pairings with earlier entries
and the given quadratic or Hermitian value when present. Include
even the vectors in $S$ satisfying those conditions. For the smaller
$A_1$ of two outside colors in $G$ put
\[
       F=1_{A_1}-(|A_1|/|G|)1_G,\qquad
       2^{-2\alpha w}/2\le\|F\|_2^2
                   =(|A_1|/N)(1-|A_1|/|G|)\le1.
\]
Use uniform averages for all function norms and Fourier coefficients.
The tests below are recorded for each eligible color, prior to
choosing a witness. Thus ties in choosing $A_1$ have no effect.

\topic{First derivatives.}
Fix $0<\sigma<1/100$ and take $\alpha$ sufficiently small after
$\sigma$. Write $p$ for the characteristic, $\zeta=\exp(2\pi\mathrm i/p)$
and $\operatorname{Tr}$ for the absolute field trace. Identify
characters with the paired space by the trace of evaluation or
of the form. In form type use $x\mapsto\operatorname{Tr}B(x,t)$
for parameter $t$, with the form linear in the first argument.
Record which coefficients of $F$ have modulus at least
$2^{-\sigma w}$. By Parseval there are at most $2^{2\sigma w}$
such parameters, hence they belong to $S^*$. Each of these characters
is constant on $G$, so the coefficients there vanish and
$\|\widehat F\|_\infty\le 2^{-\sigma w}$.

For each $\Delta$ record in the same way the coefficients of
$h_\Delta(x)=F(x)F(x+\Delta)$ of modulus at least
$2^{-\sigma w/2}$. There are at most $2^{\sigma w}$ of them.
At the prefix with $\Delta$ adjoined their parameters therefore
lie in $S^*$ in linear type and in $S+K\Delta$ in form type.
The part of a character from $S^*$ is constant on the support
of $h_\Delta$. It remains to bound
\begin{equation}\label{gr:twist}
    \E_\Delta\left|\E_x F(x)F(x+\Delta)
                         \zeta^{b_\lambda(\Delta,x)}\right|^2
                              \le 2^{-2\sigma w},
\end{equation}
where $b_\lambda(v,x)=\operatorname{Tr}(\lambda B(x,v))$ for
$\lambda\in K$, with only the zero twist in linear type.

If $b_\lambda$ is the polar difference of a function $Q_0$ to
$\F_p$ that is constant on $G$, the inner sum is, up to phase,
the autocorrelation of $F\zeta^{Q_0}$. Its squared mean is the
sum of fourth powers of the Fourier moduli, at most
$2^{-2\sigma w}\|F\|_2^2$ by Parseval. This covers zero twists,
orthogonal forms using the trace of $\lambda$ times the given
quadratic form, and Hermitian forms for $\lambda=\bar\lambda$.
In the last case take the trace from the fixed field to $\F_p$
of $\lambda B(x,x)$.

In odd symplectic type with $\lambda\ne0$, and in unitary type
with $\lambda\ne\bar\lambda$, the alternating difference
$b_\lambda(v,x)-b_\lambda(x,v)$ is nonsingular. The coefficients
in the trace pairing are respectively $2\lambda$ and
$\lambda-\bar\lambda$. On complex functions on $V$ put
\[
 U_v f(x)=\zeta^{b_\lambda(v,x)}f(x+v),\qquad
             T=\E_v (U_vF)(U_vF)^* ,
\]
where the adjoint uses uniform measure. By bilinearity $U_tU_v$
is a scalar times $U_{t+v}$, so $T$ commutes with every $U_t$.
On any nonzero eigenspace of $T$ the restrictions of the $U_v$
are nonzero eigenvectors for joint conjugation by the $U_t$.
Their characters are distinct by the nonsingular alternating
difference. Thus the endomorphism space there has dimension at
least $N$, so each such eigenspace has dimension at least $\sqrt N$.
Since $T$ is positive with trace at most one, the left side of
\eqref{gr:twist} is $\langle TF,F\rangle\le N^{-1/2}$.

\topic{Even symplectic type.}
The obstacle here is the choice of a quadratic refinement.
There may be several refinements with a large correlation.
We compare whole lists of them at different prefixes.
Whenever a mark occurs, the recorded colors determine one
refinement on each side. Every solution transports the source
refinement to the target refinement.

For a nonzero $\lambda$ consider all $K$-valued quadratic
refinements $Q_0$ of the alternating form. Their phases
$\zeta^{\operatorname{Tr}(\lambda Q_0)}$ are any one such phase
times all additive characters. Indeed the differences of refinements
are $B(x,t)^2$ for unique $t$, and
$\operatorname{Tr}(\lambda z^2)=\operatorname{Tr}(\sqrt\lambda z)$.
Mark the refinements whose phase has inner product with $F$ of
modulus at least $2^{-\sigma w}$ for some $\lambda\ne0$.
There are at most $q2^{2\sigma w}$ of them for this prefix and
color. If no marks occur, every Fourier coefficient of $F$ times
any such phase has modulus at most $2^{-\sigma w}$, and the
autocorrelation proof again gives \eqref{gr:twist}.

We justify a deterministic restriction if some marks occur. Regard
the refinements as an affine space with translations indexed by
$t\in V$ as above. Record nonemptiness of each list of marks at
its prefix. At two combined prefixes, for each pair of indicated
colors, record as a unary predicate the differences of the two
lists, including comparisons within one list. At most
$q^2 2^{4\sigma w}$ vectors occur per predicate. Thus each
difference lies in the sum of the two ordinary spans. In
particular every nonempty list lies in a single affine coset of
its span and all these cosets meet pairwise.

Fix one nonempty list type, prescribing the prefix color and
the extension color. There are realizations of this type whose
spans are independent of any fixed sum of boundedly many of
the indicated spans, in the sense of zero intersection. To see
this, realize the prefix color one entry at a time. The prescribed
next color always occurs by the extension counts. Whenever a
current-direction entry is independent of the preceding ones,
choose it outside the sum of their span and the fixed sum. This
is possible since the excluded set has size $2^{o(w)}$, whereas
the color has size greater than $N2^{-2\alpha w}$. Dependent
steps preserve independence of the two spaces. The final list
is nonempty by the recorded test.

Choose two such realizations with disjoint spans. Their affine
cosets meet in a unique point. For any three realizations with
spans in direct sum the three pairwise meeting points coincide,
since the differences around the triangle sum to zero and lie in
the three respective spaces. For any further coset choose two
auxiliary realizations with spans in direct sum over all three
previous spans. Their unique meeting point belongs to each of
the three previous cosets by the triangle argument. Hence every
coset contains the original unique point. Intersecting the entire
family therefore selects a transported refinement without choosing
any images. Its correspondence can be imposed by a point transporter
on the $N$ refinements.

\topic{Parallelograms.}
Return to the case of \eqref{gr:twist}. The set of $\Delta$ with
any indicated twisted average of modulus at least $2^{-\sigma w/2}$
has size at most $qN2^{-\sigma w}$. Record this unary predicate
at $b$. It is supported on $S$, so for $\Delta\notin S$ the
preceding parameter calculation gives
$\|\widehat h_\Delta\|_\infty\le2^{-\sigma w/2}$.
The squared mean over $t$ of
$\E_x h_\Delta(x)h_\Delta(x+t)$ is at most $2^{-\sigma w}$.
Record the predicate that its absolute value exceeds
$2^{-\sigma w/4}$ at the prefix with $\Delta$ adjoined. Its
size is at most $N2^{-\sigma w/2}$. It follows that
\[
 \left|\E_x F(x)F(x+\Delta)F(x+t)F(x+\Delta+t)\right|
           \le 2^{-\sigma w/4}
 \qquad\text{if $\Delta,t$ are independent modulo $S$.}
\]

\topic{The array and matrix.}
Put $s=|S|$ and $h=N/s$. Choose independently a uniform $a\in V$,
an additive character $\chi$ of $V$ and a fifth root of unity
$\theta$. For each actual coset $j$ of $S$ take
\[
     P_j^0=\frac{\sqrt2}{\sqrt{s}\|F\|_2}
                  \sum_{x\in j}\Re(\theta\chi(x))F(x+a).
\]
The fifth root forces equal numbers of positive and negative signs
in both second and fourth moments. Character orthogonality then gives
$\E P^0(P^0)^{\mathsf T}=I$ after averaging $a$, and
$|P_j^0|\le 2\sqrt{s}\,2^{\alpha w}$.
In a fourth moment for two unequal pairs of cosets $(i,j),(k,l)$,
a surviving term has four representatives forming a parallelogram
in some order. If the four cosets are not all on the affine
$K$-line through $i,j$, the two steps are independent modulo $S$.
Averaging over $a$ and summing over the $s^4$ choices of
representatives bounds the absolute entry by
\[
        16s^2 2^{4\alpha w-\sigma w/4}\le2^{-\sigma w/5}.
\]
At most $q^2$ pairs in this row are on the line. Multiply the
arrays entrywise for $J>100/\sigma$ independent draws, with $J$
fixed. The Gram is still the identity. The unequal-pair Gram
has operator norm at most $2^{O(J\alpha w)+o(w)}$ by absolute
row sums, using the last bound to the power $J$ off the line.
The same bound applies to squared amplitudes. The law has at
most $2^{3Jw}$ outcomes for large $w$.

For an additive character $\gamma$ form
$H_\gamma(j)=s^{-1}\sum_{x\in j}F(x)\gamma(x)$.
Orthogonality gives $\E_\gamma\|H_\gamma\|_2^2=\|F\|_2^2/s$.
Choose one character and the real or imaginary part $H$ with
$\|H\|_2^2\ge\|F\|_2^2/(2s)$. Its Fourier moduli on the quotient
are at most $2^{-\sigma w}$, since averaging over $S$ restricts
the spectrum of the modulated function. Hence
\[
 (C_0)_{ij}=\frac{H(i-j)}{\sqrt h\|H\|_2},\qquad
 \|C_0\|_{\rm op}^2=h\|\widehat H\|_\infty^2/\|H\|_2^2
                                             \le h2^{-\sigma w}.
\]
The entrywise square is doubly stochastic and its entries are at
most $2^{2\alpha w+o(w)}/h$. This gives Lemma~\ref{gr:order}
with $c=\sigma$, taking $J$ first, then $\delta$ and then
$\alpha$ small enough.

The only image choices needed for the construction are the prefix
and one character, transported by composition with the inverse map.
The phase and the choice of real or imaginary part remain fixed.
All tests preceding these choices use complete predicates computed
from the previous records, including the tests on paired prefixes.
Each takes polynomial work in $2^{O(w)}$ per parameter tuple by
explicit summation, with the arithmetic of Lemma~\ref{gr:order}.
One may take rational fixed exponents and compare by raising to a
fixed power. Combining boundedly many prefixes leaves the total
width $O(d)$, so these tests fit the claimed cost.
\end{proof}

\subsubsection{The remaining input and the vector test}

Two checks of the source hypotheses from Section~\ref{gr:inputs}
will be needed in the word comparison. The first concerns the
action on elementary sections. The second identifies the groups
obtained from the tagged columns themselves.

\begin{lemma}[Elementary sections of matrix actions]\label{gr:matrixsource}
For a subgroup of a product of natural linear actions of total
width $O(d)$ and a permutation action of short degree, the
conjugation sections in Section~\ref{gr:inputs} satisfy
\eqref{gr:weights}, including the stronger bound on the retained
factors. The simultaneous factors are taken on the acting group.
The action on the tested subquotient must descend through the
preimage of the blocks. In testing cyclic lifts one may keep a
specified quotient of this acting group covering the supported
product with $p$-group kernel. This only specifies the choices of
acting elements. Every elementary numerator and denominator must
come from the stated matrix and short permutation coordinates.
The assertion gives no weight bound on elementary sections of an
additional kernel in a cover. Take the cutoff on widths sufficiently
large after the constant in the short degree.
\end{lemma}
\begin{proof}
We give the verification since an elementary section need not itself
be presented as a space of matrices. Work in characteristic $p$.
Inside each of the simultaneous classical factors take a supported
$S_i=\operatorname{SL}_{b_i}(q_i)$ containing the indicated disjoint
five-axis blocks, with $b_i$ a fixed positive fraction of $m_i$ or
larger. Enlarge the set of axes if necessary, retaining a spare axis
outside the support, and use the inverse adjoint action on the
partners. This gives an actual product $S=\prod S_i$ in the stated
quotient. Its preimage acts on the underlying sections. We need
only the action of the preimage of the blocks on the final tested
subquotient.

For each of at most two underlying elementary sections $U/V$
take a Sylow $p$-subgroup $P$ of $U$. It surjects onto $U/V$.
We may lift the acting group so that it normalizes each chosen
$P$. Indeed in a separate copy of each source, allow multiplication
of the original action by an arbitrary member of $U$. This does
not change the action on $U/V$, and Sylow conjugacy in $U$ gives
a lift normalizing $P$. The simultaneous normalizers still map
onto the acting group. Use these actual coordinates and the
projection to $S$, keeping any prescribed covering action as well.
All groups needed here have short log order. For a quotient use the
full preimage of its numerator and denominator before this argument.

\topic{The simultaneous lift.}
We want one group acting on the parents so that we can
compare characters on the same lifts of the block elements.
The first step is to control the kernel of a lift of the
enclosing group $S$.

In this group choose a subgroup $D$ minimal mapping onto $S$. It
is perfect. Its kernel $N$ is nilpotent, since the normalizer in
$D$ of every Sylow subgroup of $N$ still maps onto $S$ by the
Frattini argument. For $r\ne p$ the action on the Frattini quotient
of the Sylow $r$-subgroup of $N$ factors through $S$. This action
is trivial. Indeed a nontrivial representation of $S_i$ in
characteristic different from $p$ has dimension at least
$q_i^{b_i-1}-1$, by the characters of the additive last column
and conjugation by the complementary special linear group. The
last column normally generates $S_i$ and the representation
dimension here is short. The remaining automorphisms trivial
on a Frattini quotient of an $r$-group form an $r$-group, so
perfection gives trivial action on the Sylow subgroup itself.
Thus $N$ is the product of its Sylow $p$-subgroup $N_p$ and a
central group of order prime to $p$.

Every nontrivial image of $D$ has some
$\operatorname{PSL}_{b_i}(q_i)$ as a section. Indeed a nontrivial
perfect group is insoluble and the kernel $N$ is soluble.
In particular $D$ acts trivially in the short permutation action
by Lemma~\ref{gr:degree}. It acts trivially also on all natural
rows of characteristic other than $p$. To check this, take a
nontrivial simple constituent $X$ of such a representation over
an algebraic closure, which would exist by perfection. Central
elements act by scalars. If $N_p$ acts by scalars too,
$\operatorname{End}(X)$ is a nontrivial $S$-module, contrary to
the same dimension bound. Otherwise in the projective image of
$N_p$ choose a minimal nontrivial subgroup normal in the whole
projective image. This is elementary abelian. Its characters
occurring in $\operatorname{End}(X)$ span its dual by faithfulness
and coprimality. The induced permutation action on these characters
is nontrivial. Otherwise the elementary abelian group is central
in the projective image. Conjugating each representative matrix
then changes it only by scalars, giving a homomorphism trivial by
perfection, in contradiction to Schur's lemma. But the resulting
permutation action has degree at most $(\dim X)^2=O(d^2)$, again
impossible.

\topic{Counting the active blocks.}
In $D/N_p$ take the stable derived subgroups of the preimages of
the individual five-axis groups. They are perfect central extensions
of those groups and commute pairwise, since the cross commutators
are central and each group is perfect. Choose in each block a
noncentral cycle of length three or five prime to $p$ and lift it
in this perfect central extension. The lifts have order prime to $p$.
Lift their abelian product simultaneously to $D$ by
Schur--Zassenhaus. If an action through a prescribed $p$-cover is
retained, the projected cyclic lifts agree up to conjugation in
its $p$-kernel with any prescribed simultaneous lifts, by the
same theorem. Thus we may count characters on this abelian group,
calling a block active when its chosen lift acts nontrivially on
the character.

Consider the sum of the natural rows of characteristic $p$, over
the prime field, of total bit dimension $O(d)$. For each direction
$i$ complete the blocks to $k=\lfloor b_i/5\rfloor$ disjoint
blocks. The multiset of active block sets of the simple factors
for the preimage of their product is invariant under all block
permutations. Here a block is counted on a simple factor if its
perfect central extension acts nontrivially. Indeed $N_p$ acts
trivially on simple factors, and block permutations lift from
$S_i$, correcting determinant by a diagonal matrix. A simple
prime-field factor with $j$ active blocks has dimension at least
$2^j$. Over a splitting field the simple constituents are Frobenius
conjugate and have the same active blocks. Their restrictions to
the product of the perfect central extensions remain simple,
since modulo $N_p$ the block preimage is generated by that product
and a central subgroup, which acts by scalars. Pulling back to
the direct product gives a tensor product of simple modules, each
nontrivial factor of dimension at least two. The original
prime-field factor with an active block also has bit dimension at least
$(\log q_i)/2$ over the prime field. Indeed a lift of
$\operatorname{diag}(z,z^{-1},1,1,1)$ for a primitive element $z$
has image of order at least $q_i-1$, since the kernel on the
perfect central extension is central. An element of order prime
to $p$ in dimension $a$ over $\F_p$ has order at most $p^a$ by
multiplying the orders of the multiplicative groups of its distinct
eigenvalue fields. The assertion for $q_i=2$ is immediate.

By increasing the rank cutoff, $2^{k-1}$ exceeds the total dimension.
If $2\le j\le k-2$, the block permutations therefore force bit
dimension at least
\[
             \tfrac12(\log q_i)\binom{k}{j}
                  =\Omega(m_iw_i).
\]
For a retained factor this is impossible. Thus every simultaneous
character on the natural rows is active at most once per retained
factor. In the general test at most $O(L)$ blocks in total are
active, since the same $2^j$ bound applies on the joint product
over all directions. Both conclusions pass from composition factors
to characters by semisimplicity on the lifted abelian group.

So far we have counted blocks on the natural rows. To reach a
section of $P$ we must allow an action on maps between two
pieces of those rows. This accounts for the first doubling
of the weight bound below.

Finally project $P$ first to the coordinates on which $D$ acts
trivially. The kernel acts faithfully on the characteristic-$p$
rows. Use there the $D$-invariant flag of successive fixed spaces
of $P$, which exhausts the module since $P$ is a $p$-group.
Intersect the kernel with the unitriangular subgroups vanishing
on successive upper diagonals of this flag. Each additive layer
embeds equivariantly in a sum of Hom spaces between flag factors,
by reading the first remaining diagonal. This filtration, projected
onto $U/V$, accounts for every nontrivial character there. It
doubles the bounds on active sets, and a tensor of two sources
at most doubles them once more. Duals and scalar extensions obey
the same bounds. Hence the total active weight is $O(dL)$ in
general and at most $4\sum_i w_i=O(d)$ in the retained test.

On a module carrying the indicated block action this proves
\eqref{gr:weights} for the chosen generators. Indeed every
simultaneous character is trivial on at least one of them once
the indicated threshold is exceeded. To replace them by
arbitrary elements, the image of the product of all other
differences is invariant under the remaining block. Its pointwise
kernel there is normal and contains the chosen noncentral element,
so contains the entire special linear block. Repeat for each block.
\end{proof}

\begin{lemma}[The tagged sources]\label{gr:tagsource}
In the word comparison of Section~\ref{sec:marks} for the law of
Lemma~\ref{gr:encoding}, keep whole original slots in every acquired
set and preserve their internal order. A completed action, after
discarding temporary coordinates, is a subgroup of a natural
linear group of width at most $w$. With the temporary linear
actions of total width $O(w)$ and a short symmetric action, it
satisfies the source conditions of Section~\ref{gr:inputs} for the
named, occupied and compatible comparisons. Each private group
at a prescribed class also has such a linear representation.
\end{lemma}
\begin{proof}
If $I$ is any set of original slots, the zero-tag marginal is the
space of all evaluations on $I$, each with the same multiplicity,
since restriction from the dual of the original span onto
$\langle I\rangle^*$ is surjective. Thus the proof of
Lemma~\ref{gr:encoding} identifies every allowed map on $I$ with
a unique linear map on its span. This includes any acquired set
of old slots, and any prescribed class together with that set.
The tag is fixed. A map on the old words is induced by its
permutation of the old columns, so adds no independent choices.
Use the given order in each original slot to recover its index map
and obtain matrices on bases from $I$. Conversely the matrices
determine the actual maps. This works on the homogeneous generators
and on a representative for every restriction, even if further
conditions cut down the group.

After dropping temporary coordinates, refreshing a prescribed
singleton when the old set grows uses only matrix intersection.
On the span of the enlarged old set and the singleton extend
the coset of the enlarged old maps, and separately the original
singleton coset with its former old set. For each extension check
the dimensions first, then allow arbitrary complementary diagonal
blocks and shears as in Lemma~\ref{gr:encoding}. Intersect the
two resulting cosets on the common span. This imposes agreement
even on any extra intersection of the spans, precisely what is
required for a linear map of their sum. Such a map transports the
new joint marginal by the inverse dual action, and conversely
every transporter gives such a map. The cost is $2^{O(w)}$
without a sparse request.

Keep temporary linear coordinates as separate factors, with the
supplied lifts. The kernel of projection to the linear coordinates
is contained in the short symmetric group. Its simple sections
have short degree by Lemma~\ref{gr:degree} and the total group
has short log order. Lemma~\ref{gr:matrixsource} gives the
conjugation tests on these sources. All occupied comparisons and
tables are pulled back to these actual actions. In particular the
linear reconstruction on a span is always used with its actual
column group, which acts faithfully on the indicated original
slots. It introduces no free action on all vectors of the span
into a recursive request.
This verifies the entering and singleton conditions only. Imposing
a joint law for many classes still requires the joint reduction.
\end{proof}

\begin{definition}[Relative cost for the tagged law]\label{gr:law}
In the comparison of the law of Lemma~\ref{gr:encoding} use parameter
$\lceil w\rceil$. Count only normalized sparse requests at unit
cost. Charge all other work, including the use of compressed answers.
Allow the four comparisons under the reduction above, with these
relative costs, and the independent intersections of
Proposition~\ref{gr:wide}, which use no sparse requests.
Every sparse request anywhere in this algorithm, including inside
auxiliary operations, must have its simple central quotient supplied
by the following sources. Apart from solvable and short permutation
actions these are built by
subgroups, quotients, products and extensions from the actual column
actions and individual chart actions of degree at most
$2^{(1+\alpha/10)u_*}$, where $u_*=\log(q|S|)$ for $S\ne\varnothing$.
The tag is fixed. No additional free action on the row set is allowed.
\end{definition}
This source condition concerns only the relative cost model. In applying
the marked argument of Theorem~\ref{mk:comparison} one must in
particular check this individual chart bound. A bound of $O(w)$ on the
sum of chart widths would lose the strict decrease below.

\topic{How the local test works.}
At a prefix $b$ of a tuple we know the spans of the vectors
already present. A small color class of possible next vectors can
reveal a further subspace, namely its span modulo the known one.
We keep adjoining such information. If a space grows large we
can restrict the group. The harder case is that all the spaces
stay small. Then we ask whether adjoining one vector ever reveals
more than the line it contributes by itself.

\paragraph{The records.}
Sort the arguments by increasing width, keeping paired directions
together. On prefixes $b$ keep spaces $S_b^i$ in each direction,
starting with the spans of the arguments in that direction. Refine
tuple colors by the tables, linear relations, pairings and forms,
membership in the spaces, their dimensions, all subtuple
colors in every order and counts of extensions in every position.
For instance at $(b,y)$ count, for each color of $(b,x)$, the
extensions $x$ in that color with $y$ in the indicated space at
$(b,x)$. Use auxiliary tuples of a fixed larger width for these
counts even if the insertion changes the order of the arguments. Propagate spaces from subtuples and identify the spaces
at tuples generating the same coordinatewise spans. In direction $i$
adjoin the inverse image of the span of each one-point extension
color with at most $2^{(1-2\alpha)w_i}$ distinct projections modulo
$S_b^i$. Include the predicates of Lemma~\ref{gr:split} and those below before repeating, always using
the preceding records. Undefined tests give a blank. The process
stops since partitions refine and spaces increase.

Use a fixed multiple of $d$ for the width limit, allowing a bounded
number of extra arguments for joint counts. The number of records
and operations is $2^{O(dL)}$, including linear substitutions, since
$(1+d/w_i)^2\log q_i=O(d)$ for each tested factor.

Take $t_i=\lfloor\eta m_i\rfloor$, with $0<\eta\ll\alpha$.
At a first crossing of $t_i$ prescribe the prefix images at cost
$O(d)$ bits. If one projected set already has rank at least $t_i$,
use \eqref{gr:sparse} on that set. The slack allows for the extra
one in the logarithm and $\log q_i=o(w_i)$. Otherwise accumulate
contributions until the first crossing, obtaining a space of
dimension between $t_i$ and $5t_i$. The contributions are specified
by colors or positions in the tuple and linear substitutions, so the
same partial sum is prescribed after the prefix images are given.

Use common color names at each round on the two sides. Record the
round, supplying tuple positions, color and linear substitution
for each contribution. When a partial sum is chosen on one side,
transport those same instructions to the other side. No second
choice of a first crossing is made there. The same convention
applies to the energy calculation below.

These tests give the required index loss by the support property.
A nonzero space at the empty prefix gives the deterministic
restriction. Henceforth $S_\varnothing^i=0$ and $\dim S_b^i<t_i$.

\paragraph{An extra increment.}
Let $x$ be uniform in a nonempty extension color $P$ outside
$S=S_b^i$ in $V=V_i$, and let $a$ be a direction in the same or a
later factor. Write $w=w_i\le w_a$, $N=2^w$, $W=V_a/S_b^a$ and
$D_x=S_{b,x}^a/S_b^a$. For each nonzero $y\in W$,
\[
             \Pr(y\in D_x)\le 2^{-(1-2\alpha-\eta)w_a}.
\]
Indeed the probability is constant on the color of any lift by the
joint counts. That color has more than $2^{(1-2\alpha)w_a}$
distinct projections, while $|D_x|\le2^{\eta w_a}$.

The ordinary increment is $L_x=K_i(x+S)$ for the same direction and
zero otherwise, where $K_i$ is the matrix field. If $D_x$ is larger,
the excess occurs throughout $P$. Form
\[
      \Gamma=\{(x,y):x\in P,\ y\in D_x\setminus L_x\}.
\]
A nonzero member occurs with probability at least $1/|P|$, whence
$w_a\le2w$ by the preceding membership bound. Thus
\[
 N2^{-2\alpha w}\le|\Gamma|\le N2^{2\eta w},
                   \qquad \max_x|\Gamma_x|\le2^{2\eta w}.
\]
Count ordered solutions $z_1+z_4=z_2+z_3$ in $\Gamma$, writing
$\mathcal E$ for their number. Fix $\tau>0$ sufficiently small, and take $\alpha,\eta$ sufficiently
small after $\tau$.

The two energy ranges yield different kinds of information.
With many additive coincidences we study the subgroup generated
by the differences of a suitable subset of $\Gamma$. With few
coincidences we can construct the array and matrix of
Lemma~\ref{gr:order} and use them to prescribe images of
individual cosets.

\paragraph{Large additive energy.}
Suppose $\mathcal E\ge N^3 2^{-\tau w}$. We give a restriction
of log index $\Omega(m_aw_a)$ in the output factor using $O(d)$
bits of image choices. In this argument all constants in $O(\tau w)$
are absolute for $\alpha,\eta\le\tau$ and sufficiently large $w$.

We first extract a set $B$ with few differences and a large first
projection. We need to be able to specify the set by prescribing
very few images. To do this we choose just one vertex of a
bipartite graph and count walks between its neighbors.

Write $r(u)$ for the number of representations of $u$ as a
difference of members of $\Gamma$. Put $h_0=|\Gamma|$ and retain
the differences with
\[
                    r(u)\ge N2^{-(\tau+4\eta)w}/2 .
\]
The discarded terms of $\sum_u r(u)^2=\mathcal E$ sum to at most
$N^3 2^{-\tau w}/2$, by $\sum_u r(u)=h_0^2$. The retained set $F$
has size at most $N2^{O(\tau w)}$. Join two copies of $\Gamma$ by
an edge when the left minus the right endpoint lies in $F$.
Since $r(u)\le h_0$, the edge density satisfies
$\rho\ge N^3 2^{-\tau w}/(2h_0^3)\ge 2^{-O(\tau w)}$.

Call an ordered pair of left vertices bad if it has fewer than
$\rho^2h_0/1000$ common neighbors. For the neighborhood $T$ of a
uniform right vertex, the expected value of $|T|^2$ is at least
$\rho^2h_0^2$, and the expected number of bad pairs in $T$ is
at most $\rho^2h_0^2/1000$. Choose one right vertex for which
$|T|^2$ minus a hundred times this count is at least
$9\rho^2h_0^2/10$. Let $B$ consist of those vertices in $T$ having
at most $|T|/4$ bad partners there. Then $|B|\ge 9|T|/10$.
Each pair in $B$ has at least $|T|/2$ possible intermediate left
vertices good with both endpoints, hence at least
\[
                (|T|/2)(\rho^2h_0/1000)^2
                     \ge N^3 2^{-O(\tau w)}
\]
walks of length four between them. For each difference in $B-B$ fix
one pair realizing it. The four edge differences recover the endpoint
difference by alternating addition, and from the fixed first endpoint
recover the walk. Thus the total number of these walks over the
chosen pairs is at most $|F|^4$. Writing $A_0$ for the first
projection of $B$, we obtain
\[
       \kappa=\log(|B-B|/|B|)=O(\tau w),\qquad
       e=\log(N/|A_0|)=O(\tau w),
\]
using $|A_0|\ge |B|2^{-2\eta w}$. Only the chosen right vertex,
besides the earlier data, is needed to specify $B$.

\topic{When can the same input give different outputs?}
Two sums of $n$ members of $B$ with equal first coordinates
can differ only in the second coordinate. We call their
difference vertical. We shall bound the number of new vertical
values at each doubling, counting them modulo the space already
obtained. This allows for the possibility that the dimension of
that space jumps from very small to very large in one step.

Write $K_a$ for the output field. For positive integers $n$ put
\[
 E(n)=\{y:(0,y)\in nB-nB\},\qquad
 U(n)=\langle E(n)\rangle_{K_a}\le W ,
\]
where $nB$ denotes the sum of $n$ copies of $B$. We claim
\begin{equation}\label{gr:vertical}
 \log|E(16)|\le 33\kappa+2\eta w,\qquad
 \log|(E(2n)+U(n))/U(n)|\le4e
                 \quad(n\ge16\text{ a power of two}).
\end{equation}
To prove the first bound choose a nonempty $C\subseteq B$ minimizing
$\lambda=|C-B|/|C|$. Then $\lambda\le2^\kappa$ and
$|C+T'-B|\le\lambda|C+T'|$ for every finite $T'$. Indeed add the
translates $C+t$ successively. If $C_0+t$ is the portion already
covered, the new contribution after subtracting $B$ is at most
$|C-B|-|C_0-B|\le\lambda(|C|-|C_0|)$. Iteration gives
$|C-jB|\le\lambda^j|C|$. For each $z\in17B-16B$ fix one expression
$z=x-y$ from these two sumsets. Then $(z,c)\mapsto(c-x,c-y)$
for $c\in C$ is injective, giving $|17B-16B|\le2^{33\kappa}|B|$.
This set contains $B+(\{0\}\times E(16))$, where the multiplicity
of addition is at most $2^{2\eta w}$ by the fiber bound.

For the second bound, maximal disjoint translates of $A_0$ in $V$
give at most $2^e$ centers whose translates of $A_0-A_0$ cover $V$.
Assign each point to one covering translate. For each coset in
the second bound of \eqref{gr:vertical} choose one representative
$y\in E(2n)$. Split a sum for $(0,y)$ into five pieces, four in
$(n/2-1)B-(n/2-1)B$ and the last in $4B-4B$. Record the covering
translates assigned to the first projections of the first four
pieces. If the records for two representatives agree, each of the
first four differences of corresponding pieces can be corrected
by subtracting a member of $2B-2B$ to make it vertical. Each
corrected difference then lies in $\{0\}\times E(n)$, since
$2(n/2-1)+2=n$. The last difference plus all four corrections is
vertical too and uses at most $8+8=16$ terms on each side. Thus the
representatives agree modulo $U(n)$, proving the bound.

Compute the difference sets by successive doubling from $B-B$.
Once $n\ge |V\oplus W|$ the set $nB-nB$ equals
$H=\langle B-B\rangle_{\rm add}$, since a shortest path in the
difference generators has no repeated vertices and can be padded
by zero. All these computations cost $2^{O(d)}$ per set of parameters.
The minimizing set, packing and decompositions in the proof of
\eqref{gr:vertical} need never be transported.

Take $\tau$ small enough that both bounds in \eqref{gr:vertical}
and $e$ are at most $w/100$. Prescribe images of $b$ and of the
chosen right vertex, using an input vector and a lift of its output.
Use the whole construction with these images on the other side,
discarding incompatible trials. If some $U(n)$ for dyadic $n\ge16$
has dimension between $t_a$ and $\dim W-t_a$, impose correspondence
of its inverse image in $V_a$. If the dimensions jump over this
interval from $n$ to $2n$, impose correspondence of the whole image
of $E(2n)$ modulo $U(n)$. If already $\dim U(16)>\dim W-t_a$,
use $E(16)$ itself. In these last two cases the denominator in $V_a$
has dimension at most $2t_a$ and the set spans at least
$\dim W-2t_a$ dimensions. By \eqref{gr:vertical}, $w\le w_a$ and
$\log q_a=o(w_a)$ this is a request of type \eqref{gr:sparse}.
As at a first crossing, all these tests give the stated index loss.

It remains that the final space $U(\infty)$, the field span of the
vertical part of $H$, has dimension below $t_a$. Impose correspondence
of $H$ and the defining subspaces of the quotients. In equal
characteristics take the inverse image of $H$ in $V\oplus V_a$
as a prime-field subspace and intersect its transporter with the
given matrix action, keeping the two actions linked if they come
from the same factor. In distinct characteristics the additive
subgroup is the product of its projections, by multiplication by
integers that are one modulo one characteristic and zero modulo the
other. Use the two subspace conditions separately. These are the
matrix intersections of Lemma~\ref{gr:encoding}.

In $H$ the first coordinate determines the second modulo the
vertical part. If the stabilizer of $H$ has too small an index,
a large supported group still acts on the resulting function.
We show that after removing a possible scalar multiple of the
input, the outputs then meet a fixed small space too often.

Suppose along a sequence the resulting log index on the output
factor alone were $o(m_aw_a)$. By Lemma~\ref{gr:support}
there is a supported elementary group on $m_a-o(m_a)$ dimensions.
Both $S_b^a$ and the inverse image of $U(\infty)$ lie in the fixed
complement. Indeed otherwise differences under this group would
span the supported module inside the small invariant space. Hence
projecting the second coordinate of $H$ onto the supported module
gives a well-defined additive equivariant function of the first
coordinate. For a different input factor this function is zero
since the input is fixed. For the same factor the first projection
of $H$ has at least $|A_0|$ elements, by subtraction of one fixed
point of $B$. It cannot lie in the fixed complement of the input
module, of size $2^{o(w)}$. Taking differences and using prime-field
irreducibility shows that it contains the supported input summand.
The function is zero on its fixed part. On the supported summand
it is zero for the paired dual direction and a field scalar for the
identical direction, by the same lemma.

Consequently, for some $\lambda\in K_i$ in the identical direction,
the space
\[
       R_\lambda=\left\langle y-\lambda(x+S):(x,y)\in H
                         \right\rangle_{K_a}\le W
\]
has dimension $o(m_a)$. In all other directions omit the subtracted
term throughout. Include the following rule in the records above.
At the prefix extended by the right vertex with its lifted output,
adjoin the inverse images of all these spaces of dimension at most
$t_a$, testing every scalar. Use the preceding records to form
$\Gamma,B,H$ for each extension color and admissible right vertex.
This rule is transported and costs $2^{O(d)}$ per parameter tuple.
Its contributions are subject to the same first crossing test.

Extend this prefix further by one fixed $(x_0,y_0)\in B$, again
lifting the output, and call the resulting tuple $b'$. For every
$(x,y)\in B$, subtraction of $(x_0,y_0)$ shows that the residual
$y-\lambda(x+S)$ belongs to $S_{b'}^a/S_b^a$ for the scalar just
obtained. It is also a nonzero member of $D_x$ by the definition
of $\Gamma$. With $x$ uniform on the original $P$ the probability
of such a nonzero intersection is therefore at least
$|A_0|/|P|\ge 2^{-e}$. Yet for this fixed $b'$ the membership
estimate summed over $S_{b'}^a/S_b^a$ gives an upper bound
$2^{-(1-2\alpha-2\eta)w_a}$. This contradiction proves a uniform
positive relative log index loss. The additional prefix arguments
are bounded in number and all image choices together cost $O(d)$
bits.

\paragraph{Small additive energy.}
Suppose now $\mathcal E<N^3 2^{-\tau w}$.

To apply Lemma~\ref{gr:order}, we use the same count of
additive coincidences twice. We first separate the parallelograms
according to two of their steps to control fourth moments of the
array. Later we use their total number to bound the Fourier
coefficients needed for the matrix.

For $\Delta,t\in V$ let $R(\Delta,t)$ count these solutions with
first coordinates $v,v+\Delta,v+t,v+\Delta+t$, summed over $v$.
Also use $R'( \Delta,t)=R(t,\Delta-t)$. Each table sums to
$\mathcal E$. In either, fewer than $N2^{-\tau w/3}$ rows can
have at least $N2^{-\tau w/3}$ entries above $N2^{-\tau w/3}$.
Record the exceptional row predicate and the exceptional entry
predicate at $b$ and $(b,\Delta)$ respectively, indexed by the
extension color and both directions. Small sets are
absorbed into the spans, so
\[
 \Delta\notin S,\quad t\notin S_{b,\Delta}^i
 \quad\Longrightarrow\quad
 R(\Delta,t),R'(\Delta,t)\le N2^{-\tau w/3}.
\]

Write $s=|S|$, $h=N/s$ and $\gamma=|\Gamma|/N$. On the labels
$j\in V/S$ take the real random vector
\[
 P_j^0=\frac{\sqrt2}{\sqrt{s\gamma}}
 \sum_{\substack{x\in j\\ (x+v,y)\in\Gamma}}
        \Re\big(\chi(x)\psi(y)\exp(2\pi\mathrm{i}c/5)\big),
\]
where $v\in V$, additive characters $\chi,\psi$ of $V,W$ and
$c\bmod 5$ are independent uniform choices. The fifth root forces
equal numbers of positive and negative signs in the second and
fourth moments, even in different characteristics. Character
orthogonality then gives identity Gram after averaging $v$.
For an unequal pair of labels fix representatives $x_1,x_2$,
so $\Delta=x_2-x_1\notin S$. In a surviving fourth moment term
the two positions are a side or a diagonal of a parallelogram,
giving respectively $R$ or $R'$ on averaging $v$, divided by $N$.
Here $t$ is a difference from $x_1$ to a third point, interchanging
the last two if necessary. The fourth point is determined. Thus
for this row at most $O(s^2 2^{\eta w})$ other pairs can occur with
$t\in S_{b,\Delta}^i$. For all remaining pairs the absolute Gram
entry is at most
\[
               O(s^2\gamma^{-2}2^{-\tau w/3})\le 2^{-\tau w/4}
\]
by counting at most $s^4$ choices of representatives. Since
$|P_j^0|\le\sqrt{2s/\gamma}\,2^{2\eta w}$, taking the product on
$J>100/\tau$ independent rows gives a vector $P$ as in
Lemma~\ref{gr:order} by absolute row sums. The one-letter Gram
remains the identity.

For the required matrix put
$F_\psi(x)=\sum_{y:(x,y)\in\Gamma}\psi(y)$. With uniform averages
in the Fourier transform and norm, character orthogonality gives
\[
 \mathbb E_\psi\|F_\psi\|_2^2=\gamma,\qquad
 \mathbb E_\psi\sum_\chi|\widehat F_\psi(\chi)|^4
                   =\mathcal E/N^3 .
\]
As $\|F_\psi\|_\infty\le2^{2\eta w}$, some choice has squared norm
at least $\gamma/2$ and fourth-power sum at most $2^{-\tau w/2}$.
Multiply by a character and average over $S$. The mean squared norm
over this modulation is $\|F_\psi\|_2^2/s$ by orthogonality. Thus
some real or imaginary part $H$ on $V/S$ has squared norm at least
$\gamma/(4s)$. Its Fourier coefficients are bounded by $2^{-\tau w/8}$
since modulation shifts the coefficients and averaging restricts them.
Set
\[
     (C_0)_{jk}=H(j-k)/(\sqrt h\|H\|_2).
\]
Its entrywise square is doubly stochastic, with entries bounded by
$2^{O((\alpha+\eta)w)}/h$. Fourier diagonalization gives
$\|C_0\|_{\rm op}^2=h\|\widehat H\|_\infty^2/\|H\|_2^2
\le h2^{-\tau w/5}$. The character choices take $O(w)$ image bits.
Carry each chosen character by composition with the inverse map,
retaining the phase and transporting uniform translations. This
transports the entire law and the chosen matrix. The entries use
roots of unity of order dividing five times the product of the two
characteristics and boundedly many square roots, so arithmetic here
has cost $2^{O(w)}$ by the field degree and coefficient bounds.
This verifies the hypotheses of the ordering step, taking
$\tau$ first, then $J$, then the tolerance for $c=\tau/5$
in Lemma~\ref{gr:order}, and finally $\alpha,\eta$ sufficiently small in that
order with $1-2\alpha>31/32$. All alternatives are required with
these same constants.

\paragraph{Consequence of the test.}
An ordering prescribes cosets spanning at least $\log h-.01w$
bits in $V/S$. Imposing their images fixes that span pointwise in
the homogeneous group. The outside pieces of the invariant flag have
total width at most $(\eta+.01)w$. The kernel on the diagonal
pieces is solvable by triangularity. Hence the sum of all retained
widths assigned to this parent is at most $w/2$. The support property
also gives the required log index loss, since a supported summand
of codimension $o(m_i)$ cannot act trivially on this large section.
Prescribed images are matrix constraints as in
Lemma~\ref{gr:encoding}.

In the absence of a restriction, induction on sorted prefixes gives
the ordinary spans in the current and later factors. An independent
entry adds just its own line and a dependent entry adds nothing by
substitution. In the list problem multiply extension counts on a
positive tuple. Each next point is outside its ordinary span and
contributes at least $(1-2\alpha)w_i$ bits. The stored counts
guarantee continuation at every prefix of the same color. This
proves the required bound, or contradicts the upper bound already
at the stopping prefix. For ordinary tables, compare a tuple with
its image in order. The orbit data over a fixed prefix are the
linear relations, pairings and form values by basis or Witt extension.
The elementary group has the same orbits by adjustment on spare axes
since the number of entries is $O(d/w_i)=o(m_i)$. If each such orbit
has just one color, extension counts give that same color over every
prefix of its color. Thus a first change requires a split as in
Lemma~\ref{gr:split}. In applying that lemma include in the earlier
tests its two combined prefixes and the bounded extensions used
there. First establish ordinary increments at this enlarged width.
The small-space and energy calculations for these increments require
only a bounded number of further arguments, with no use of the
split lemma on those arguments.

This completes the local test of
Definition~\ref{gr:reduction}(3). We next describe the group
calculations that call it. Section~\ref{sec:medium} treats the
comparisons left when no large factor needs a vector test.
Section~\ref{gr:extraction} identifies the factors we have to
retain. Sections~\ref{pu:sec} and~\ref{mx:start} give the recursions
for the two inputs of Section~\ref{gr:inputs}.

\subsection{The comparison at the order cutoff}\label{sec:medium}

Here we allow a larger order for an individual simple factor than
in~\eqref{gr:types}, but bound the logarithm of the order of the
\emph{whole} acting group. The distinction matters when a calculation
on one factor has to be completed before passing to the next factor.

We use the following bounds for a medium quotient $H$. Its cover
has degree $2^{O(d)}$, $\log|H|$ is short, and its nonabelian
composition factors satisfy
\begin{equation}\label{me:types}
 \text{alternating degree short},\qquad
 \log|T|=O(M)\quad\text{for nonalternating }T .
\end{equation}
The denominator of the cover is arbitrary. We always take subgroups
and do the comparisons in the quotient, retaining lifts on the
given cover. These bounds pass to sections. Indeed a simple section
of a group of short permutation degree has short minimum degree by
the point stabilizer argument of Lemma~\ref{lem:lists}, and hence
log order $O(A^2)$ if nonalternating by~\cite[(4.16)]{Y}. For a
section of a factor of log order $O(M)$ use order directly, also
bounding any alternating degree by $O(M+1)$. Intersect with the
terms of a composition series and project to get the assertion.
Products of a short number of these groups and wreath products with
a short permutation top satisfy the same bounds for a bounded number
of constructions. The additional covers use disjoint copies.

In particular all the kernel types of Section~\ref{gr:inputs}
and all factors of log order at most a fixed multiple of $M$
meet~\eqref{me:types}. To check the matrix option let a simple
section come from matrices of dimension $r=O(L)$. Any alternating
section in these matrices has degree $O(r)$. Indeed take a Sylow
$l$-group for $l=3$ or $5$ different from the characteristic.
In the monomial basis used in the proof of Lemma~\ref{gr:frames}
its diagonal part has rank at most $r$ and its permutation part
has log order $O(r)$. Consequently any elementary abelian
$l$-section has rank $O(r)$, by taking Sylow preimages and
intersecting with the diagonal kernel. Apply this to the disjoint
$l$-cycles in an alternating group. The same bound forces classical
natural dimension $O(r+1)$, since the even permutation matrices
on a positive fraction of the axes, paired with inverse adjoints
in form type, embed modulo the center. Now $\log\mu(T)=O(d)$ by
the given cover. The estimates~\cite[(5.6) and Proposition 5.7]{Y}
give $\log|T|=O((r+1)\log\mu(T))=O(M)$ in all nonalternating
cases. This argument is for the order bound, before listing $T$.

\begin{proposition}\label{me:terminal}
In a medium group the following operations take deterministic time
$2^{O(M)}$, including reconstruction of the full cosets.
\begin{enumerate}
\item Intersect cosets, solve compatible tables and compare strings
in supplied actions on up to $2^{O(M)}$ positions.
\item Solve an affine point comparison on a short-dimensional
module with permutation source of degree $2^{O(d)}$ as in
Section~\ref{gr:inputs}.
\item Compare two unordered lists of up to $2^{O(d)}$ binary rows
on up to $2^{O(M)}$ positions with a given action on the positions.
Row multiplicities and fixed row colors are allowed.
\item Solve occupied comparison on lists of length $2^{O(d)}$,
including a restriction to an arbitrary subgroup and twist. Here
require~\eqref{gr:weights} with threshold $C'dL$ on the pairs
of sources of elementary conjugation sections of subgroups,
as specified in Section~\ref{gr:inputs}.
\end{enumerate}
The same affine and occupied calculations allow subgroups acting
through a given image, taking the indicated section and module
conditions on actual lifts. The degree bound is on the initial
permutation cover. A large auxiliary action is kept separately.
\end{proposition}

\topic{Order of proof.}
Parts 1 and 2 supply the basic table and affine comparisons.
We then develop two tools for part 4. Lemma~\ref{me:line} lets
us read a vector through a manageable family of linear
functionals. Part 3 lets us check which readings occur
\emph{together} on the same vector, even though the list of
vectors is unordered. The proof of part 3 uses a separate
linear comparison, Lemma~\ref{me:cross}.

\topic{Increasing the number of rows of a table.}
We isolate the part of the calculation that works even when the
kernel on the rows has much larger simple factors.

\begin{lemma}\label{me:relative}
Let the row action of $H$ on at most $2^{O(M)}$ rows satisfy
\eqref{me:types}. For compatible tables it suffices to solve
intersections and compatible tables on a short number of rows
in sections of $H\times Z$, where $Z$ is given on a short
permutation domain. The number of requests and the additional
work are $2^{O(M)}$. Only one copy of $H$ is needed.
\end{lemma}
\begin{proof}
The main point is to keep the kernel on the rows throughout.
Even if the action on a set of children can be listed, a
permutation of those children may have many lifts, and the
entries below them can still distinguish these lifts.

Include the mandatory arrow in each entry. Store full cosets at
pairs of nodes of the primitive subdivision of the row action
as in~\cite[Proposition 6.18]{Y}. For each orbit subdivide into
blocks with primitive action on the children, then continue in
the block stabilizer, transporting each subdivision to the
translates. The entry at a pair requires the arrow on the blocks
and all conditions on their leaves. It satisfies the rectangle
law by composition on each leaf. Align the target block by an
orbit transporter and work in the source stabilizer. The only
remaining problem at this pair is a compatible table on children,
with entries from the preceding level.

For primitive degree $b$ lift a chief series of the primitive
image. Use~\cite[Lemma 6.9]{Y} on the successive orbit partitions.
At an abelian layer of order $h$, after prescribing one child
image use its $h$ translates as rows with the higher conjugation
action. The visit bound there uses
$\prod_{\rm abelian}(1+h^3)\le b^{16}$, by
\cite[Lemma 4.12]{Y}. It applies to arbitrary compatible entries
in the original group. All multiplicities of simple factors at
one chief layer are at most $3\log b$. In particular all row
sets, visits and ordinary intersections outside the nonabelian
steps have the required bound.

At a nonalternating layer follow the subset calculation
of~\cite[Lemma 6.17]{Y}. On $t$ children delete the trivial
factors, leaving $T^k$ with $2^k\le t$. For each subset and each
orbit of its subproduct store the comparison with each possible
image. On deleting one factor, the orbits inside the old orbit
form a partition on which the deleted factor is transitive and
normal in the action fixing its tag. For a nontrivial partition
on $l$ parts the row image has order at most $l|\Aut(T)|$,
since the centralizer of a transitive group is semiregular.
For~\eqref{me:types} enumerate this image by traversal, using
$|\Aut(T)|\le |T|^2$ from a generating pair. For each permutation
intersect its full preimage with all prescribed entries. Merge
successful pieces by~\eqref{eq:merge}. This is the complete tag
entry. Combining the tags needs at most $4^k$ subset pairs and
polynomially many intersections per pair, by prescribing the next
tag image and using the answer on the smaller subsets. The
enumerations at different nodes are added, since one compressed
answer per pair is stored.

At an alternating layer use~\cite[(6.14)--(6.17)]{Y}. To make
explicit the role of the kernel, let $D/D'=\operatorname{Alt}(v)^a$
be the layer, $H_B$ the parent stabilizer and $J$ a child stabilizer
there. We have $H_B=DJ$. In left action notation take pairs $(h,l)$
with $h\in H_B$, $l\in J$, $hl^{-1}\in D$. On $D/D'$ use
\[
                     x\longmapsto h x l^{-1}\pmod {D'} .
\]
Only the joint image $(h,\text{action on }D/D')$ is required.
Generate it from the diagonal of $J$ and $D\times1$. No two
independent preimages in $H$ need to be compared. Pull back
each child entry under the first projection, retaining the
whole kernel. The second projection carries the child labels
$x((D\cap J)D'/D')$ by the actual child motion. For $v\ge7$
its action on each coordinate is a letter isomorphism acting by
conjugation followed by a translation. Represent this on two
columns of $v$ letters by moving the graph of a bijection,
with a sign pair on each column. Thus the second projection $Z$
has short degree $O(av)$ and the joint group is a subgroup of
$H_B\times Z$. Small alternating exceptions use the listed case.

For clarity, the number of visits in this last calculation does
not involve $2^v$. By~\cite[Lemma 6.11]{Y} each of the $4a$
clusters initially has $O(1+\log t)$ active points distinguishing
the labels under all motions. Use the cluster and point splits
of~\cite[Proposition 6.6]{Y}. The natural weight in (6.6) there
is $O(a+1+\log t)$, so the node and row counts of (6.7) are
$2^{O(a)}(t+2)^{O(1)}$ times a polynomial in the short domain
size. At a one-point terminal restore the dummy rows and compare
a whole column, using a short table on $v$ letters or a sign pair
in the aligned cluster stabilizer as in (6.30) there. The cluster
subset calculation uses at most $4^{4a}$ pairs. This is the
only substitution needed at that terminal. Project the answer
to $H_B$ and discard the auxiliary action before the next merge.
Actions of sections are treated by full preimages. All series,
kernels and lifts outside the indicated requests use the elementary
algorithms of~\cite[Proposition 4.17]{Y}. This proves the claim.
\end{proof}

\begin{proof}[Proof of Proposition~\ref{me:terminal}, parts 1 and 2]
Here is the precise change to Lemma~\ref{gr:frames} needed for
parts 1 and 2 of Proposition~\ref{me:terminal}. Use only its
short-logarithmic-order proof. Replace~\eqref{gr:types} throughout
that proof by
\[
      \mu(T)\le 2^{C_0 A}\quad\text{or}\quad
      T\text{ nonalternating with }\log|T|\le C_1M .
\]
This follows from~\eqref{me:types} with enlarged constants. There
is no requirement to pass only $2^{O(d)}$ intersection requests
to a smaller permutation degree in this use.

Indeed, at an individually fixed matrix position the bound used
in~\eqref{gr:frameinv} is $U_i=O(M)$, which holds also initially
under the new assumption. The passive width bound still follows
from the minimum degree, and the new positions are sections of
the original simple groups. The argument with temporary passive
positions, including the bound $O(Md/r_0)$, and the proof of the
decrease of $U$ use exactly these inequalities. Thus the entire
fixed-position comparison is still local work of cost $2^{O(M)}$.
In the reductions to fixed positions, all nonalternating simple
groups and their automorphisms can be listed in this time
by~\cite[Proposition 4.18]{Y}, using type recognition followed by
the generating-pair search in its proof. Alternating groups use
the natural letters. The bound on the sum of widths uses the
permutation source and~\cite[Proposition 7.18]{Y}, independently
of the individual orders. The comparison of the conjugations at
simple positions uses matrix dimension $O(A)$, still valid since
$A^2=M$. In particular the chain bound for~\cite[Proposition A.7]{HJ}
is unchanged. A single position enumeration now costs $2^{O(M)}$,
still an allowed local cost. The linear and affine comparisons
and all combining tables can use $2^{O(M)}$ rows and operations
once the required intersections have been supplied.

The order of these substitutions is important. The irreducible
image intersection in the proof of Lemma~\ref{gr:frames} first
solves intersection in sections of $(\Lambda\times Z)\wr S_q$ for
a faithful short-dimensional irreducible image $\Lambda$, short
$q$ and short-domain $Z$. It uses only the comparisons of
conjugations and scalar transitions, also in the present bounds.
By~\cite[Proposition 4.24]{Y} this gives the short tables
in sections of $\Lambda\times Z$, and Lemma~\ref{me:relative}
gives the longer ones there, with a further short permutation
coordinate absorbed into $Z$. On a simple affine quotient with
trivial translation image of the linear kernel, the remaining
problem factors through exactly such an irreducible image.
With nontrivial translation image all translations are available
and the correction uses linear algebra. Thus the simple
comparisons in the linear and affine reduction are finished
\emph{before} the descent through the chief series for general
intersection. That descent uses only these affine comparisons
and the conjugation comparisons. Its elementary modules have
dimension at most $\log|H|$ and the two-copy permutation source
of the given cover. This proves intersection and part 2. Only
now apply intersection to sections of $(H\times Z)\wr S_q$,
themselves medium, and use~\cite[Proposition 4.24]{Y} and
Lemma~\ref{me:relative} again. This proves part 1.
In particular these parts need no elementary weight test.
\end{proof}

\topic{Scalar equations.}
We record also the scalar operation used below. On a prescribed
line arrow suppose a scalar changes by $z\mapsto c z+b$ over a
finite extension of degree at most $2^{O(d)}$ of a prime field
of characteristic at most $2^{O(d)}$. Both the arrow and the
transition must come from the actual action. After aligning
the arrow solve a point equation in the source line stabilizer.
The image on scalars is solvable. Homogenize over the prime field,
compute the kernel on the cover and take a supplement meeting
it nilpotently by~\cite[Proposition 4.17]{Y}. The supplement is
solvable. Apply~\cite[Theorem 1.4]{LM} to its linear action,
padding the permutation degree to the characteristic if needed.
For transport, stabilize a pair of vectors under independent
copies and an interchange. An element in this stabilizer with
interchange exists precisely for a transport, and the subgroup
without interchange gives the individual stabilizers. Restore
the entire original kernel. This computation takes polynomial
time in the permutation degree, extension degree and prime by
value, including the case $b=0$.

\subsubsection{A line with a small orbit}

For a single vector we can ask for its image under an affine
action by part 2 of Proposition~\ref{me:terminal}. For an
unordered list, choosing a target for each vector separately
would leave us with the problem of making the choices agree.
Instead we seek a small family of readings permuted up to
scalars. It suffices to find one line of functionals with a
small orbit, since the module here is simple.

\begin{lemma}\label{me:line}
Let $V$ be a nonzero simple prime-field module of short dimension
for a group satisfying the bounds of Proposition~\ref{me:terminal}.
Suppose $V$ or its dual has a permutation source on $2^{O(d)}$
points as in~\cite[Definition 7.14]{Y}, with the test
\eqref{gr:weights} at threshold $C'dL$ on the corresponding
pair of sources. One can find a line in the extended dual with
orbit of size $2^{O(M)}$. The restrictions to $V$ of the
functionals on these lines separate vectors. The field extension
has short degree. Construction takes $2^{O(M)}$ time.
\end{lemma}
\begin{proof}
We choose the line one tensor factor at a time. The logarithms
of the orbit sizes can add, so even the bound $O(M)$ for the
log order of each nonalternating factor would by itself be
insufficient. The main issue will be to sum the costs for
classical groups of large dimension.

Write $u$ for the prime dimension, $p$ for the characteristic.
Pass to the endomorphism field on the simple dual. At each
inhomogeneous split of~\cite[Lemma 7.6]{Y} follow one summand,
passing to its stabilizer. A split of index $z$ divides the
dimension by $z$ and increases the field degree by at most $z$.
The product of the indices and the resulting field degree are
each at most $u$. The final summand is absolutely simple for
its stabilizer. Work in the tensor decomposition there
of~\cite[Lemmas 7.7--7.8 and Proposition 7.9]{Y}. Use $f$ for
the tensor dimensions of active elementary layers and $h_i\ge2$
for the dimensions of individual nonabelian simple positions
$T_i$. Thus $\prod f\prod_i h_i\le u$.

We recall two features of this decomposition. First, after
restriction to the stabilizer fixing all positions, projective
transitions act separately on tensor factors. For a nonabelian
position they are determined by automorphisms of $T_i$. All
nonabelian positions together have permutation cost at most
$\log(\lceil\log(u+1)\rceil!)=O(M)$ bits. For an elementary
layer the $f^2$ lifts of elements give a basis of the matrix
algebra. The action permutes the corresponding lines by
automorphisms of the layer of order $f^2$. In the kernel the
multipliers are a character, since products of lifts differ
from the lift of the product by a scalar. Hence the whole
projective image costs $O((\log f)^2)$ bits, using that the
basis determines the conjugation. Taking arbitrary lines on all
these elementary factors costs $O((\log u)^2)=O(M)$ bits in
log orbit size.

Second, the positions have
\begin{equation}\label{me:mu}
                   \sum_i\log\mu(T_i)=O(d)
\end{equation}
by~\cite[Proposition 7.18]{Y}. This bound applies on the dual
as well. Indeed in the proof of Lemma~7.15 there the endomorphism
algebra on a dual subquotient comes from copies of the same
elementary section tensored with its dual, interchanging the
two factors. Endomorphisms linear over a commuting field are
a submodule of the prime endomorphisms. Upon extending scalars
the relevant summands are obtained by the field embeddings, so
the same subquotient assertion holds. The proof of (7.21) there
uses one constituent of these endomorphisms, and the cost for
the omitted positions is $O(\log u)$. We shall need also the
simultaneous action in this proof.

For an alternating position of degree $v\ge7$ use
\cite[Proposition 7.11]{Y}, dualizing the local representation
if necessary. A line is fixed projectively by the alternating
group off $O(\log h_i)$ letters. Its orbit under the attained
automorphism group has log size $O(A\log h_i)$ by the short
degree. Small exceptions cost a constant. For all other positions
list the simple group and apply~\cite[Proposition 5.7]{Y}.
In the case $\log|T_i|=O(\log\mu(T_i))$ use arbitrary lines,
charging full automorphism orders by~\eqref{me:mu}. In the
remaining case let $m_i,Q_i$ denote natural dimension and matrix
field size, and let $w_i=m_i\log Q_i$. Then
\[
        \sum w_i=O(d),\qquad \log|\Aut(T_i)|=O(m_iw_i)
\]
by~\cite[(5.6)]{Y}. Dimensions $m_i=O(L)$ therefore have total
log cost $O(M)$.

\topic{A calculation in one classical position.}
In the natural linear action a vector supported on few axes
is fixed by the group on the remaining axes. Here the
representation is projective and need not be the natural one.
We use eigenvalues on disjoint blocks to obtain a line with
a comparably large stabilizer whenever few blocks are active.

Take disjoint blocks of five axes in a basis in linear type or
in a hyperbolic half in the form cases, with inverse adjoint
action on partner axes. Use $\lfloor m_i/20\rfloor$ blocks
so that spare axes remain. We need only growing dimensions.
Each block contains an alternating group on five letters.
Use its cycle of length $l=5$, or $3$ for $p=5$, and an even
permutation inverting the cycle. The lifts $U,B$ of the two
projective matrices satisfy
\[
 U^l=cI,\qquad B^{-1}UB=bU^{-1},\qquad b^l=c^2.
\]
Replace $U$ by $b^{(l-1)/2}U/c$ to obtain $U^l=I$ and exact
inversion. Disjoint blocks commute on the lifts, since a scalar
commutator gives a character of a perfect group. The same holds
for any disjoint complementary elementary group. All these
cycles split over a common extension of degree at most four.
Find the joint eigenspaces by successive splittings, retaining
only nonzero spaces. There are at most $h_i$ at any step.

Choose an eigencharacter with a maximum number $j_i$ of nonidentity
entries. Independent inversions imply $2^{j_i}\le h_i$. If
$j_i\ge\lfloor m_i/20\rfloor/2$, one can charge the entire
automorphism order at cost $O((1+j_i)w_i)$. Otherwise prescribe
only the eigenvalues on the $j_i$ active blocks. On this nonzero
space every unused cycle acts as the identity by maximality.
The elementary group on the complement of the prescribed axes
and partners preserves this space. Its projective kernel there
contains an unused noncentral cycle, so it contains that entire
group by perfection and simplicity modulo the center. Choose
any line in the space. The index of this complementary subgroup
has logarithm $O((1+j_i)w_i)$ by fixing the removed basis
vectors and corresponding coordinate projections in linear type,
or the removed hyperbolic pairs in form type. In the latter case
the passage to the elementary group costs $O(1+\log Q_i)$ more
by the isometry group orders. Include the outer automorphisms,
of order $O(\log\mu(T_i))$ by~\cite[Lemma 4.20]{Y}.
This proves the same orbit bound in both cases. In particular
for $w_i=O(A)$ its sum is $O(A\log u)=O(M)$.

\topic{The simultaneous estimate.}
It remains to deal with $m_i>C L$ and $w_i>C A$, increasing
$C$ for the constant in the short bound on $u$. Here $p$ is
the defining prime. Otherwise the faithful conjugation
representation on the matrix algebra of dimension $h_i^2$
would give $w_i=O(\log(h_i+2))$ by~\cite[Lemma 21.3]{Y}.
Every such position belongs to a selected layer of
\cite[Definition 7.16]{Y}. Indeed by the proof of Lemma~7.17
there an omitted factor is a section of a permutation group
on at most $\log u$ letters, contradicting
$\log\mu(T_i)=\Omega(w_i)$.

By (7.20) there is a subgroup acting as the product of the
independent inner actions on the selected layers. Set all the
other selected coordinates to the identity. On the tensor
product of the exceptional matrix algebras this gives the
action of the full product $\prod_i T_i$. This tensor is
itself a subalgebra of the endomorphism algebra of the summand,
by multiplication of the commuting full matrix algebras, as
in the proof of~\cite[Proposition 7.18]{Y}. Thus it is a
subquotient of the indicated pair of sources on the actual
preimage. In particular the required product of supported
blocks acts on this subquotient, even if unrelated elementary
sections have no such action.

In the $i$th algebra take a map from the weight space with all
the chosen eigenvalues inverted to the original weight space,
zero on the other weight spaces. Such a nonzero map exists by
the independent inverters. Its character for conjugation is
the square of the chosen character, still active on the same
$j_i$ cycles since $l$ is odd. Tensor these maps. The product
of the differences of all the active cycle matrices from the
identity, acting by conjugation, is nonzero on this tensor.
Consequently~\eqref{gr:weights} gives
\[
                         \sum_i j_i w_i=O(dL).
\]
It is essential to use a single tensor in this argument, since
a separate $O(dL)$ allowance for each position would not suffice.

Multiply the chosen lines and restore the position and summand
indices. The estimates give orbit size $2^{O(M)}$, with all
choices made by the listed local groups and linear algebra.
In passing from endomorphism-field coordinates to the extended
prime dual, one can equivalently take a constituent for one
embedding of the commuting field in the scalar extension.
It embeds in the extended dual and the nonzero reading restricts
nontrivially to the original vectors, which span after extension.
Traverse the whole line orbit with the original generators,
normalizing representatives. Its common kernel on $V$ is proper
and invariant, thus zero. This proves the claim.
\end{proof}

For the original matrix products we use the polynomial dimension
argument in Section~\ref{pu:sec} below. In the present calculation
take a simple constituent of the tensor algebra as a module for
the product of the selected simple groups on which the simultaneous
character occurs. Such a constituent exists by semisimplicity
on the commuting cycles. When the source terms have
polynomial dimension, so does this constituent by the pair description.
The independent inverters give at least $2^{\sum_i j_i}$ characters
there, whence $\sum_i j_i=O(L)$ and the required estimate follows
from~\eqref{me:mu}.

\topic{Two sources in a restricted product.}
We give the transfer used also in Section~\ref{mx:start}. The tensor
algebra in the proof of Lemma~\ref{me:line} carries the action of
the entire exceptional product. In general only the two parents
need carry the enclosing action of Section~\ref{gr:inputs}. The
last subquotient may be invariant only under the preimage of the
blocks being tested. We assume the tests on the individual source
groups under restriction, with the stronger test on both sources
when that bound is required.

\topic{Choosing compatible lifts.}
We must compare the blocks active on the two parents. To add
their weights it matters that a given cycle on one parent and
its counterpart on the other come from the same acting element.
We will first choose the lifts together and only then pass to
the individual source coordinates.

Work in characteristic $p$. Use the supplied enclosing support
in each direction, with $s_i\ge\alpha m_i$ available axes for
a fixed $\alpha>0$, using the paired action in form type. Within
that support set $b_i=\min\{\lfloor m_i/3\rfloor,s_i-1\}$.
Partition the disjoint five-axis blocks into batches of at most
$\lfloor(b_i-2)/5\rfloor$ blocks, filling each batch except
possibly the last. Take the first batch in every direction
together, then the second, and so on. The number of batches
is bounded in terms of $\alpha$. For each batch use a supported
$S_i=\operatorname{SL}_{b_i}(q_i)$ containing its blocks over
the original matrix field of size $q_i$. There are two spare
axes inside and one outside. In the line argument above one
can use $b_i=\lfloor m_i/3\rfloor$ for the
$\lfloor m_i/20\rfloor$ chosen blocks. Restrict the actual
enclosing preimage and any prescribed cover to these supports.
This only restricts the actors on the parents. If a product of all the differences
is nonzero then so is each subproduct, since the block actions
commute. Sum the bounds over the batches. We allow these fixed
fractions in the rank, width and retention cutoffs, so
$b_i\log q_i\asymp w_i$ and $b_i^2\log q_i\asymp m_iw_i$.
More explicitly let $\delta>0$ be a fixed lower bound on
$(b_i-1)/m_i$, allowing also the fixed support losses in the
application. If the individual test requires rank and width
above $CL,CA$ and uses $C''M$ for retention, it suffices here
to start above $CL/\delta,CA/\delta$ and, for the stronger
test, $C''M/\delta^2$. Here $C$ is large enough also for the
joint log order and index degree bounds below. Choose the extraction
cutoff after these constants. We apply the individual test to the original
source coordinate each time, so there is no iteration of
these losses along a chain of restrictions.

For one batch put $S=\prod_i S_i$. At each quotient take full
preimages of the acting elements and of both ends of each parent.
Retain the simultaneous image on $S$, the actual source
coordinates for both parents, the index permutations of the
copies and any prescribed intermediate $p$-cover of short log
order over $S$. Call this image $H$. Each parent action is
determined by this image. Its log order is short since we have
a short number of groups of short log order and the permutation
degree on the copies is short. This count does not include an
arbitrary denominator in a permutation presentation.

Take the kernel in $H$ of all the index actions. It still maps
onto $S$, since every nontrivial quotient of $S$ has some
$\operatorname{PSL}_{b_i}(q_i)$ as a section, impossible on the
short index set by Lemma~\ref{gr:degree}. In this kernel take a
subgroup $D$ minimal mapping onto $S$. It is perfect, and
$N=\ker(D\to S)$ is nilpotent by the Sylow normalizer argument of
Lemma~\ref{gr:matrixsource}. For each $r\ne p$ the action on the
Frattini quotient of the Sylow $r$-subgroup of $N$ factors
through $S$. The last-column bound excludes a nontrivial action
in its short dimension, choosing the width cutoff after the
short bound. The remaining automorphism kernel is an $r$-group,
so $D$ acts trivially by perfection. Thus $D/N_p$, for $N_p$
the Sylow $p$-subgroup of $N$, is a perfect central extension
of $S$. Each $S_i$ is centrally closed in these ranks
by~\cite[Lemma~6.3]{GKKL}. The perfect lifts of distinct factors
commute since their cross commutators are central, and generate
by perfection. Hence $D/N_p\simeq S$ and $N=N_p$.

In the blocks take the cycles of order five, or three for $p=5$.
For their product $C$ take \emph{one} complement over $C$ in $D$
by Schur--Zassenhaus. If an intermediate $p$-cover was specified,
this complement projects injectively onto a complement over $C$
there. One conjugation by an element of the intermediate kernel
matches all its generators to the prescribed ones, since the two
elements over each $c\in C$ are then equal. This compares the
actions on invariant parents whenever they factor through that
cover. For exact agreement in a prescribed quotient of $H$,
lift the conjugator to $H$ and conjugate the entire $D$ and
its complement. This keeps $D$ in the index kernel and leaves
its projection to $S$ unchanged.

\topic{Passing to one coordinate.}
Filter each elementary parent $U/V$ separately. For a permuted
product let $K$ be the kernel of the permutation of copies in
the source group. The term $U/((U\cap K)V)$ is fixed by $D$,
since its actors fix the indices and normalize $U$. Refine this
term into trivial lines. On $U\cap K$ use the successive kernels
of projection on the coordinates, always taking images modulo
$V$. For successive kernels $R\ge R'$ the term is
\[
             (U\cap R)/\bigl((V\cap R)(U\cap R')\bigr).
\]
Indeed the denominator is $(U\cap R)\cap V(U\cap R')$.
Projection realizes the term as an elementary section in the
next coordinate. Both ends there are normalized by the projected
actors. They are normal in the group generated by these actors
and the projected numerator. Thus they supply a parent in that
coordinate, even when the actors have been restricted. For
repeated direct sums take the individual summands. Dualize by
reversing the filtration. After extension to a splitting field
refine the terms by simple $D$-modules, using the same argument
on each field embedding in a scalar restriction.

Let $X$ be one such simple factor from a coordinate, and $H_X$
the image of $D$ on that source coordinate. The kernel of
$D\to H_X$ acts trivially on $X$. Also $N$ acts trivially,
since a normal $p$-group fixes a nonzero vector in characteristic
$p$ and its fixed space is invariant. Write $\sigma_X$ for
the resulting representation of $S$. The center of $S$ acts
by scalars. Consequently the projective image is the product
of the $\operatorname{PSL}_{b_i}(q_i)$ on a subset $I_X$, since
normal subgroups of a direct product of nonabelian simple groups
are subproducts. The factors outside $I_X$ act trivially by
perfection. In particular the given map from $D$ onto this visible
projective product factors through $H_X$.

Here is why the single-coordinate test gives the estimate for
the very cycles chosen above. Inside each visible $S_i$ take the
supported special linear group on $b_i-1$ axes containing all the
blocks of the batch there. Write $R_X$ for their product. It
embeds in the visible projective product by the unused axes.
In $H_X$ take the full preimage of $R_X$ and its stable derived
subgroup $J_X$. On $X$ the image of the preimage contains
$\sigma_X(R_X)$ by surjectivity of $D\to S$, and every element
agrees projectively with one of these matrices. The stable
derived image is therefore exactly $\sigma_X(R_X)$, since
$R_X$ is perfect and the ambiguity is scalar. The restriction of
$\sigma_X$ to $R_X$ is faithful even projectively by the
choice of the visible factors and the spare axes.

Write $U_X/V_X$ for the projected elementary parent of $X$.
In the source coordinate use the group $U_X J_X$. Both ends
of the parent are normal there. Since $U_X$ acts trivially on
$U_X/V_X$, it also acts trivially on $X$. Thus $U_X\cap J_X$
lies in the kernel of $J_X\to R_X$. This surjection extends to
$U_XJ_X$ by killing $U_X$, and the action on $X$ descends to
$R_X$ along it. The original cyclic lifts in $D$ act on $X$
by precisely the corresponding matrices of $\sigma_X$, since
$N$ and the invisible factors act trivially. Apply the
individual test \eqref{gr:weights} in this coordinate to $X$,
using the remaining spare axis in each factor of $R_X$.
The weight of the blocks active on any one
character of $C$ on $X$ is $O(dL)$, or $O(d)$ in the retained
test. Indeed a product of differences on its active generators
is nonzero on the character space. A trivial term needs no test.

\topic{Returning to the tensor.}
Finally let a character of $C$ occur on the tested subquotient.
It occurs on the tensor of the parents, since restriction to the
chosen complement is semisimple. Tensor the two filtrations.
Exactness of restriction and coprime semisimplicity give a pair
of factors $X,Y$ on whose tensor the character occurs. Thus it is
the product of two characters of the \emph{same named} $C$.
Its active blocks lie in the union of their active sets, so their
weight bounds add. For polynomial-dimensional source terms the
weak estimate follows already on one pair by the independent
inverters in $S$ acting on $X\otimes Y$. No factor for the
number of copies is incurred. This argument uses no action of
$D$ on the last subquotient. On that subquotient the specified
block action agrees with the chosen lifts. The difference identity
for the cycles therefore holds there, and the normal generation
argument of Lemma~\ref{gr:matrixsource} replaces them one at a
time by arbitrary elements of the blocks.

A bound on the orbit of a line still leaves open how many
different readings on that line one may have to consider.
We can bound the extra cost using the original permutation
degree.

\begin{corollary}\label{me:vector}
In Lemma~\ref{me:line} one can also choose a nonzero prime-field
functional with orbit of size $2^{O(M)}$.
\end{corollary}
\begin{proof}
On a permutation source of degree $n_0$ every eigenvalue of an
acting element on the underlying elementary section $N/K$ has
order at most $n_0^2$. To see this take a Sylow $p$-subgroup
$Q$ of $N$. Multiply a lift of the acting element by a member
of $N$ to normalize $Q$, without changing its action on $N/K$.
The permutation module over $\F_p$ has a filtration by successive
$Q$-fixed spaces in quotients, preserved by this lift. It exhausts
the module since $Q$ is a $p$-group. Its action is therefore
upper unitriangular in blocks. Filter $Q$ by the distance of the
first possible nonzero block above the diagonal. Each grade
embeds additively and equivariantly into a sum of Hom spaces
between filtration grades by taking that block diagonal. The
lift acts there with eigenvalues ratios of permutation eigenvalues,
whose individual orders divide cycle lengths. The filtration
passes to $N/K$ since $Q$ maps onto it. The bound persists on
copies, restriction, subquotients, duals and extension of scalars.
Applying it to a preimage of a generator of the cyclic scalar
image on the chosen line bounds the extra index by $n_0^2$.
Take any nonzero prime-field component of the resulting reading.
Its orbit is no larger than that of the reading.
\end{proof}

\subsubsection{Unordered rows}

Here we are free to choose the characteristic for the row
comparison. We choose it larger than the permutation degree of
the cover. This will allow us to work on a space of fourth
moments with no need to realize that space as an elementary
section of a permutation group.

\begin{lemma}\label{me:cross}
In a medium quotient on a permutation cover of degree $n_0$, let
$p>n_0$ be prime, $p\le2^{O(d)}$. For any given genuine linear
action in prime dimension $2^{O(d)}$ over $\F_p$, one can compare
two vectors in time $2^{O(M)}$ without a module source hypothesis.
\end{lemma}
\begin{proof}
The group order is prime to $p$. Reduce along simple quotients as
in~\cite[Lemma 7.3]{Y}. Each affine action in a residual equation
has a fixed point by averaging, found by solving the generator
equations. Thus it suffices to solve linear comparison on simple
modules. Take endomorphism-field coordinates and split as in
\cite[Lemma 7.6]{Y}. At an index $z$ there are $z^2$ comparisons
of dimension divided by $z$ and one compatible table on the
summands. The sum of cubes of child dimensions is at most half the
parent cube. Field degrees increase by at most the same factor
by which the dimension decreases. The total number of comparisons
is polynomial in the prime dimension, and all combining tables
use part 1 of Proposition~\ref{me:terminal} already proved.

For a homogeneous summand $X$ of dimension $m$ use the decomposition
of~\cite[Lemmas 7.7--7.8 and Proposition 7.9]{Y} again. We construct
a spanning family of lines in $(X^*)^{\otimes4}$, permuted by the
stabilizer, of size $2^{O(M)}$. We use no estimate on the sum of
minimum degrees here. For each elementary layer of tensor dimension
$f$, the fourth tensor power of the dual has a permuted basis of
lines by~\cite[Lemma 7.10]{Y}. As shown after that lemma a common
extension of degree at most $m$ suffices, since the least common
multiple of the corresponding primes divides the product of
the $f$. Treat each nonabelian simple position of tensor dimension
$h$ in the following way.

For $\operatorname{Alt}(v)$, $v\ge7$, use~\cite[Proposition 7.11]{Y}
to find a dual line invariant under the alternating group off $s$
letters, with
\[
                   s+\log\binom vs\le 32\log h .
\]
Its orbit under the attained stabilizer has size at most
$2\binom vs s!$ and spans by absolute irreducibility. Take all
ordered fourth products. The logarithm of their number is
$O(\log h\log(2+\log h))$. For a classical model of natural
dimension at least twenty use~\cite[Corollary 23.15]{Y}. Its
hypotheses hold since the defining prime divides the simple group
order and the inner action is projectively faithful and absolutely
irreducible. The stabilizer action on the position, between the
inner and automorphism groups, and lifts for the matrices can be
listed as in the proof of~\cite[Lemma 23.16]{Y}. These computations
are polynomial in the simple group lists, matrix data and prime
by value. The resulting family already spans the fourth dual tensor
power, with at most $(h+2)^{O(1)}$ lines.

For any remaining position of simple type $T$ we have
$\log|T|=O(\log h)$. In fact conjugation on its matrix algebra
is a nontrivial ordinary representation of dimension $h^2$. It
has a characteristic-zero lift of that same dimension. The
bounded-rank estimate~\cite[(5.8)]{Y} now gives the bound, since
the least nontrivial complex degree is at most $h^2$. This includes
natural dimensions sixteen through nineteen, with a constant
also covering the finite exceptions. Take the orbit of any dual
line under the attained group and all its fourth products, again
spanning and numbering at most $h^{O(1)}$.

For completeness, the lift used for the degree estimate is an
existence statement. Work over a complete unramified ring with
the given finite residue field, obtained by lifting a monic
irreducible polynomial to the $p$-adic integers. For lifts $L_g$
modulo $p^{j+1}$ of a representation modulo $p^j$ write
$L_gL_h=(1+p^j C(g,h))L_{gh}$, with $C$ over the residue field.
Associativity gives
\[
 C(g,h)+C(gh,k)=g\cdot C(h,k)+C(g,hk)
\]
for the conjugation action. Put $B(g)=|T|^{-1}\sum_k C(g,k)$.
Averaging gives $C(g,h)=B(g)+g\cdot B(h)-B(gh)$, so replacing
$L_g$ by $(1-p^j B(g))L_g$ solves the equation at the next
precision. The inverse limit remains nontrivial. Its finitely
generated field of entries embeds in $\mathbb C$ by choosing a
transcendence basis and extending algebraically.

Transport the families from one position to every translate by
fixed transporters. Invariance under the attained stabilizer
makes every transition preserve these families. Regroup tensor
factors and take their Cartesian product. The log of its size is
$O(\log(m+2)\log(2+\log(m+2)))=O(M)$ since the tensor dimensions
multiply to $m$. It spans, and all generator transitions can be
computed on the actual fourth tensor power, including the scalars
left undetermined by the separate projective actions.

On the line labels use a compatible table, requiring equality
of the two evaluations on the given fourth powers of vectors,
with the actual scalar transitions. For each pair align the line
arrow by orbit search and use the scalar equation above, including
zero evaluations. The entries are full transporters of a line
with its evaluation, hence compatible. Their solution gives
exact equality of the fourth powers by spanning. For nonzero
vectors this implies proportionality, as seen by contracting
three positions against a functional nonzero on one vector.
Solve the remaining scalar equation on this original line.
A zero input is immediate. This gives the full answer.
\end{proof}

\begin{proof}[Proof of Proposition~\ref{me:terminal}, part 3]
Each column is a function on the rows. If we could transport the
whole algebra of such functions, the individual rows would be
recovered from its primitive idempotents. We construct the algebra
in stages. The fourth moment at one stage gives precisely the
Gram matrix of the products needed at the next.

Group equal pairs of binary row and original color, adding their
multiplicities. Give each resulting row the fixed color consisting
of its original color and this total count. Use the union of the
two color dictionaries, appending one fixed indicator column for
each color and a fixed column of ones. Reject unequal numbers of
distinct augmented rows and handle the empty list directly.
The number of additional columns is bounded by one plus the two
list lengths. The augmented rows now have unit weight.
For $m$ distinct augmented rows form on either side, initially over the
rationals, the evaluation spaces
\[
 V_0=\operatorname{span}\{\mathbf 1,c_i\},\qquad
 V_{j+1}=\operatorname{span}\{fh:f,h\in V_j\},
\]
where $c_i$ are the columns and multiplication is pointwise.
Choose bases among columns, then among products of preceding
basis elements. They consist of zero-one vectors. After
$O(1+\log m)$ steps both spaces are full function algebras, since
an indicator of a single row is a product of at most $m-1$ columns
or their complements, one distinguishing that row from each other
row.

Choose a prime $p$ larger than $m$ and the original cover degree
for which the Gram matrices of all these bases on both sides
are nonsingular modulo $p$. Their determinants are positive
integers, with product of bit length polynomial in $m+2$ by the
determinant expansion. The elementary bound
$\pi(x)=\Omega(x/\log x)$ thus permits a prime polynomially
bounded in $m$ and the cover degree, found by trial division and
determinant tests. All bases remain bases modulo $p$, since larger
minors vanishing over the integers still vanish and these Gram
matrices ensure independence. In particular the ordinary dot
product is nondegenerate on each space.

Compare the Gram matrices on the \emph{whole} column lists by
part 1 on ordered pairs. Every success induces an isometry on
$V_0$, since the kernel of the Gram matrix consists exactly of
the column relations. Store the matrices on the chosen bases
for one witness and the homogeneous generators. At $V_j$ impose
the fourth moment form
\[
                 (f_1,f_2,f_3,f_4)\longmapsto
                 \sum_x f_1(x)f_2(x)f_3(x)f_4(x).
\]
Use the witness to pull the target form back. The comparison
on $(V_j^*)^{\otimes4}$ has dimension at most $m^4$ and uses
Lemma~\ref{me:cross}. The form on $V_j\otimes V_j$ is the
pullback of the Gram form on $V_{j+1}$ by multiplication. Its
radical is therefore exactly the kernel of multiplication.
Each surviving map induces an isometry on $V_{j+1}$ carrying
$fh$ to the product of the images. These maps extend the
preceding ones since $\mathbf 1$ is fixed. Compute the generator
matrices from the basis products.

Perform the fourth moment comparison once more on the full
algebra. This forces preservation of multiplication there,
since the induced map again extends the old one. A unital
algebra isomorphism of products of $m$ copies of $\F_p$ permutes
the primitive idempotents, the indicators of the individual rows.
Hence the accepted column maps give exactly the required row
matches. All true matches have passed every test. The initial
Gram table may use $2^{O(M)}$ positions but the later vector
dimensions depend only on $m$, and the permutation cover has
not changed. This proves part 3.
\end{proof}

\subsubsection{The occupied positions}

\topic{Affine lists.}
Let $V$ be an elementary chief section of a subgroup of $H$.
Suppose we must match two lists in $V$, of length at most
$2^{O(d)}$, by a given affine action whose linear part is
the chief action or a restriction thereof. Apply
Lemma~\ref{me:line} to the simple module \emph{before}
restricting. Choose a functional on each line of the orbit.
If a map $x\mapsto gx+b$ sends the line of $\lambda$ to that
of $\nu$ in the dual action, the readings satisfy
\[
                     \nu(gx+b)=c\lambda(x)+\nu(b)
\]
with known $c\ne0$. These are genuine affine transitions with
the line as label.

A reading tells us which scalars occur on its line and with
what multiplicities. These data alone lose the association
between readings of a single vector. We use them first to limit
the domain of the comparison, then recover the association by
one binary row per vector.

First require the marginal lists to agree at every line. On a
given line arrow align the labels and prescribe the images of
two distinct occupied scalar values, or of the only one if
there is just one. Solve the scalar equations in succession,
then check the whole marginal, since the map on the occupied
set is determined. Merge successes to obtain the full
transporter on the marginal. Empty lists are immediate. The
resulting compatible table on the lines uses part 1 of
Proposition~\ref{me:terminal}. After alignment the occupied pairs
of a line and a value have an explicit action, with at most
$2^{O(M)}$ positions. Encode each vector by the incidence row of
its readings at these pairs. This is injective by separation,
and part 3 enforces equality of the full lists, with multiplicities.
The comparison retains all lifts and admits any initial witness
twist. In particular the algorithm never enumerates the entire
vector space or the extension field.

\begin{proof}[Proof of Proposition~\ref{me:terminal}, part 4]
We detail the refinement of~\cite[Lemma A.11]{HJ}, since
independent choices of transporters between objects need not
agree. Normalize any initial twist. In each class joined by
the supplied single-object maps choose a reference, its self
group $L$, and a bridge $x$ taking the reference to each
listed occurrence. Its label is the left coset $xL$ in $H$.
Indeed two bridges to that occurrence differ on the right by
$L$, and $g$ is a transporter to $yL$ exactly when
$y^{-1}gx\in L$. Keep the class as a fixed color and merge
equal labels with multiplicities. Process these colors in
succession, restricting the allowed coset throughout. The
labels may continue to use the original $H$ when the unknown
map is restricted to a subgroup.

Think of a coset $xC$ with $L\le C\le H$ as the part of the
label $xL$ seen so far. As $C$ decreases, these prefixes split.
We need to choose each step so that we can compare all occupied
children of a prefix at once.

For fixed $L$ construct a descending chain from $C=H$ to $L$.
For $C>L$ choose consecutive terms $D>E$ in a chief series of
$C$ such that $LD=C$ and $LE<C$. Put
\[
                   S=D/E,\qquad K=(L\cap D)E/E<S .
\]
For an $L$-invariant subgroup $K\le P<S$ let $\widetilde P$
be its preimage in $D$ and take $C'=L\widetilde P$ as the
next member. It is a subgroup, with $C'\cap D=\widetilde P$,
hence proper. Over a prefix $aC$ its children are indexed by
$xP$ in $S$, representing $a\widetilde x C'$ for a lift
$\widetilde x$ of $x$. For an arrow $g:aC\to bC$ write
$b^{-1}ga=u l$ with $u\in D$, $l\in L$. Its action is
\begin{equation}\label{me:child}
                   xP\longmapsto \bar u(lxl^{-1})P .
\end{equation}
Changing the decomposition uses an element of $L\cap D$ and
preserves this action. Decompositions are computed by lifting
from $C/D$ through $L$. All intersections and subgroup lifts
needed for the construction are already available by part 1.

At every level record the distinct occupied prefixes and their
total weights. Start at the root with equal total weights, or
reject. After alignment at a level the current group acts on
the occupied source prefixes. For each possible prefix pair
take an actual transporter and move the target children back
by it. In the source prefix stabilizer, expressed in $C$ by
the representative $a$, compute the complete comparison on
its children. Restoring the transporter yields a compatible
table entry including the prefix arrow, because it tests a
genuine action on a prefix with its entire child list. Applying
part 1 to this table imposes one common map at the new level.

If $S$ is elementary abelian, $K$ is trivial since it is
normalized by $L$ and centralized by $D$ in this section.
Take $P=1$. Equation~\eqref{me:child} is affine with linear
part conjugation on the $C$-chief module, so the preceding
affine list calculation supplies the comparisons. Its source
is obtained by taking the numerator and denominator on the
preimage of $C$ in the original cover. The required pair test
is exactly the assumption in part 4.

\topic{A nonabelian chief section.}
Write $S=\prod_i T_i$ with all factors of one simple type.
Use the projections of $K$ to one and two factors. On the
coordinates with full projection the joint projection is a
product of diagonally linked groups on disjoint sets of
coordinates, by~\cite[Proposition 4.4]{Y}. Include singleton
sets. On each remaining coordinate write $U_i<T_i$ for the
proper projection. Keep the diagonal groups and independently
use the $U_i$ on the remaining coordinates, subject to the
enlargement below for alternating groups. This gives a subgroup
$P$ containing $K$ and normalized by $L$ since the projections
and the links are transported. It is proper if a proper
coordinate remains proper or some diagonal links at least two
coordinates. Otherwise all projections are full with singleton
diagonals and $K=S$, impossible.

The need for pair symbols is easiest to see for a diagonal in
$T\times T$. Both projections are full, so the individual coset
coordinates tell us nothing. For the ordinary diagonal the
relative element $x_2x_1^{-1}$ determines the coset. We use
the same observation for each diagonal link, allowing for the
isomorphism identifying the two factors.

Write $\phi_{ij}:T_i\to T_j$ for the isomorphism on a linked
pair. A coset $xP$ is specified exactly by the symbols
\[
     x_i P_i \quad\text{on proper coordinates},\qquad
     s_{ij}=x_j\phi_{ij}(x_i)^{-1}\quad\text{on linked pairs},
\]
where $P_i$ is the chosen enlargement of $U_i$ or $U_i$ itself.
Indeed equality of the pair symbols says that $x^{-1}x'$ has
linked entries. A move of coordinates $i\mapsto i'$ induced
by $l$ gives isomorphisms $\alpha_i$ with
$x'_{i'}=\bar u_{i'}\alpha_i(x_i)$. Thus the pair symbol goes to
\[
           \bar u_{j'}\alpha_j(s_{ij})
                         \phi_{i'j'}(\bar u_{i'})^{-1}.
\]
The coordinate and pair labels move by the factor permutation.
Each displayed symbol at a tag is attained by some tuple, so
the induced symbol maps are well defined by the action on the
actual cosets. They can be computed using any decomposition in
\eqref{me:child}.

For listed simple groups take $P_i=U_i$. On each prescribed tag
arrow enumerate the image in the action on that symbol, aligning
the arrow first. The image uses at most one automorphism and two
translations, so has order $2^{O(M)}$. Use generator images and
traversal, retaining preimages. Compare the occupied marginal of
that tag with weights, merging successful pieces. These complete
entries give a compatible table on the tags. After imposing it
there is an explicit action on all occupied tag and symbol pairs.
Encode each child by its incidence row on these pairs.

For $\operatorname{Alt}(v)$ of sufficiently large degree let
$P_i$ consist of the even permutations preserving each $U_i$-orbit
on ordered eight-tuples of distinct letters. This is proper by
the transitivity bound for a group missing the alternating group
used in the proof of~\cite[Appendix~A.10, Lemma~A.11, p.~49]{HJ}.
Bounded exceptions use the
listed case. The orbit coloring and its stabilizer in the
alternating group are computable by traversal and short-degree
string comparison~\cite[Lemma A.5]{HJ}. This choice is preserved
by every transported identification of the $U_i$.

Represent $x_iP_i$ by the graph on tuples of
\[
                   z\longmapsto [x_i^{-1}z]_{U_i},
\]
where the brackets denote the orbit name. Equality of graphs
is precisely equality of the cosets. On linked coordinates let
$\delta_{ij}$ be the unique letter bijection inducing $\phi_{ij}$
by conjugation, and encode the graph of
$x_j\delta_{ij}x_i^{-1}$. Write $\alpha_i$ as conjugation by
$\sigma_i$ and put $\tau_i=\bar u_{i'}\sigma_i$. The tuple
argument moves by $\tau_i$, the orbit name by $\sigma_i$.
The graph of a linked pair moves by $\tau_i,\tau_j$, since
$\delta_{i'j'}=\sigma_j\delta_{ij}\sigma_i^{-1}$ by uniqueness.
Changing the decomposition by an element of $L\cap D$ leaves
$\tau_i$ unchanged and multiplies $\sigma_i$ on the left by
an element of $U_{i'}$ at a proper coordinate. Thus the graph
positions themselves have genuine transitions. Use the full
graph domains with their tags. Their size is short, since so
are the number of coordinates and $v$.

In each case the binary rows representing the occupied children
are injective and transported. Part 3 compares their joint list
with weights. This finishes the entry for the chosen prefix
pair and thus the entire next level. There are at most $\log|H|$
strict steps per color, and only polynomially many entries in the
original list length at each step. Each stage works on the current
compressed group. No subsequent step branches on the earlier
enumerations. At $C=L$ the prefixes are the original labels,
which proves the required occupied comparison and completes
Proposition~\ref{me:terminal}.
\end{proof}

\subsection{Extracting the large matrix factors}\label{gr:extraction}

A restriction can change both the number of large matrix factors
and the spaces on which they act. We therefore extract the factors
again from the subgroup that survives. Two issues will recur.
A factor seen on several spaces may represent just one choice of map.
Even if each extraction has small index, the product of the
indices over many restrictions has to fit the running time.

We give the extraction and its cumulative index bound. Fix a bound
$B d$ on total natural width. Put $s_0=c_{\rm ret}M$ with $c_{\rm ret}$ sufficiently
large after $B$ and the constants in the two inputs of
Section~\ref{gr:inputs}. A retained row will be an elementary
classical group $C_i$ on its actual natural space with
\[
       T_i=C_i/Z(C_i),\quad s_i=\log |T_i|>s_0,\quad
       m_i=\dim_{K_i} V_i,\quad w_i=m_i\log |K_i|.
\]
Call a nonabelian simple group omitted if it has one of the three
kernel types of Section~\ref{gr:inputs}, or has log order at most
$s_0$. In this definition take the constants in the kernel types
fixed before choosing $c_{\rm ret}$. By Section~\ref{sec:medium}
these three types meet~\eqref{me:types}. In using the medium
operations below, keep the more precise information that the
nonabelian factors of the omitted group have these specified
types or log order at most $s_0$.

Two quotients occur in the statement. Factoring out the full
kernel $K$ gives the independent matrix coordinates of $C$.
When the objects being compared are fixed by the commutator
subgroup $P=[D,K]\le K$, we can work modulo $P$ and keep
track of the remaining kernel action. In this quotient the
two groups $W$ and $F$ commute, though their intersection
need not be trivial.

\begin{proposition}\label{gr:extract}
Given the specified projection of either input to its matrix rows,
one can pass to cosets with a surjection onto an independent
product $C=\prod_i C_i$ of retained rows. In each coset the group
$\Gamma$ has
\[
  K=\ker(\Gamma\longrightarrow C),\qquad
  \Gamma=DK,\qquad P=[D,K],\qquad
  \Gamma/P=WF,\qquad W=D/P,\quad F=K/P ,
\]
where all nonabelian factors of $K$ are omitted, $D$ is perfect
with soluble kernel over $C$,
$P$ is nilpotent, and $W$ is a perfect central cover of $C$ commuting
with $F$. The kernel of $W\to C$ has log order $O(d)$. In particular
$W$ is a central product of perfect directional covers $W_i$.
For any $J\le\Gamma$ projecting onto $C$, the image of $J$ modulo
$P$ is $WF'$ with $F'\le F$.

Suppose after extraction that further comparisons use subgroups
of the current product, possibly omitting some factors, with the
given lifts. Each newly extracted row can be assigned to a parent
on which it occurs on a flag, with dimension no greater than the
parent's. The sum of the assigned widths is at most the parent
width, and the sum of their log orders is at most the parent log
order. A fixed flag section may be omitted from the width bound if
the subgroup acts trivially there. The sum of the log indices paid
by extraction along any such succession of restrictions is
$O(dL)$. Local work at an extraction takes $2^{O(d)}$ times
a polynomial in the explicit input size.
\end{proposition}

\begin{proof}
\topic{Thresholds.}
The omitted types are hereditary for simple sections, with fixed
bounds. For the short degree case use Lemma~\ref{gr:degree}. For
the other two criteria use transitivity of taking sections and
monotonicity of order. For a group extension a nonabelian simple
section comes from the kernel or the quotient, by intersecting its
numerator with the kernel and taking images.

For classical rows in the large ranks used here
\[
      s_i\asymp m_iw_i,\qquad s_i\le m_iw_i,\qquad
      m_i>c_{\rm ret}L/B,\qquad w_i>\sqrt{c_{\rm ret}}\,A .
\]
The first two bounds follow already from the full linear order
bound and an embedded special linear group on a fixed fraction of
the axes. The latter two use $w_i\le Bd$ and $m_i\le w_i$.
No $T_i$ is omitted. The short degree exclusion follows from
Lemma~\ref{gr:degree}. To see the small matrix dimension exclusion,
$T_i$ contains an alternating group on $\Omega(m_i)$ letters,
using permutation matrices in the supported special linear group.
By the Sylow argument of Section~\ref{sec:medium}, an alternating
section of a linear group of dimension $a$ has degree $O(a)$.
This gives the exclusion on taking $c_{\rm ret}$ large enough.

\topic{Primitive images.}
In each row restrict scalars to the prime field. Take a composition
flag, refining any prescribed invariant flag, and in each irreducible
factor find a finest permuted direct decomposition. The summands
are permuted transitively and the action of each summand stabilizer
on it is primitive and irreducible. A proper invariant subspace
there would sum with its translates to a proper invariant subspace.
For the direct algorithm of~\cite[Section~9.1.6]{Q}, proper cyclic
spans give the flag. For every starting vector of an irreducible
factor take a basis in its orbit. A separation of the orbit into
parts spanning complementary spaces is determined by the induced
separation of the basis. Test all subsets of the basis. The
projections from such separations commute on the orbit, so their
common parts give a direct decomposition. A start in one summand
of any candidate decomposition recovers a refinement. Maximize
the number of summands over starts.

On a primitive summand of dimension $a$ over $\F_p$ use the
induced stabilizer $B_1$. By~\cite[Proposition~9.3]{Q}, either
$|B_1|\le p^{40a}$ or $B_1$ has a normal quasisimple subgroup
$R$ with $[B_1:R]\le p^{5a}$ and a natural, form or deleted
permutation constituent. Restriction to $R$ is homogeneous by
Clifford theory and primitivity. The deleted action has at most
$a+2$ letters, so its log order is $O(dL)$. Since $a\log p\le Bd$,
only a classical constituent with $\log|R/Z(R)|>s_0$ can be
retained. One can test this directly by the order cutoff on the
composition factors of $B_1$. The smallest normal subgroup with
all quotient composition factors of log order at most $s_0$ is
then exactly $R$, since the quotient over $R$ passes the test
and every proper normal subgroup of $R$ is central. In all
other cases it is trivial. We use the quotient operations
of~\cite[Section~9.1.1]{Q} for this computation. The cutoff is
on the primitive image separately. No bound on the order of
the combined discarded images is required.

For each retained $R$ we have $|R|>p^{100a}$ for large $d$.
Thus the simple copy and its actual matrix field and form are
obtained as in~\cite[Sections~9.1.4 and 9.1.6]{Q}, before any
restriction to a split space. In particular the rank is greater
than $35$, since a copy in rank $t$ satisfies
$\log_p |R|\le ta$. In these ranks the quasisimple group is the
elementary group by the commutator description in that proposition
and perfection. For clarity the field can be found as the commuting
field of a simple copy, by enumerating possible images of a cyclic
vector and extending additively. The pairing is obtained by testing
the image of the cyclic vector in the dual as in that construction.
In symplectic characteristic two one can enumerate the quadratic
refinements with a given polar form to test invariance. These
operations, including enumerating vectors and masks, take
$p^{O(a)}$ per primitive block up to polynomial factors in the
input. We use no subsequent rank truncation.

\topic{Making the independent product.}
First fix only the retained summands in the block permutation
actions. Retention is constant on a transitive system, so this
is a normal kernel. There are $O(d/A)$ retained summands even
counting repetitions, and the log index is $O((d/A)L)=O(d)$.
In the stabilizer of each such summand the new image is normal
and its quotient has log order $O(d)$. Thus it contains $R$,
since $R$ has no nontrivial image of such order. Now impose
membership in $R$ simultaneously on the retained summands,
at additional log index at most $\sum 5a\log p=O(d)$.
The same normality argument shows that the image on each retained
summand is exactly $R$. These restrictions can use explicit coset
traversals and Schreier generators. Discarded summands incur no
such index.

Modulo centers the joint image on these summands is a subdirect
product of nonabelian simple groups, hence a product of diagonals.
Indeed each new coordinate either has its full group over the
old identity or is an epimorphic image of the preceding product
and so uses just one of its factors. Determine the links by
the two-coordinate image orders. Choose one ordinary $R$ per
diagonal. Their image is the whole ordinary product because a
subgroup surjecting modulo the center of a perfect group is the
whole group. On a linked coordinate the kernel over the chosen
product has only central image. Thus the new kernel $K$ has,
in addition to the entering kernel, only sections from central
groups, the unipotent flag kernels, discarded block permutations
of degree $O(d)$, and the discarded primitive images. This follows
by taking the block permutation kernels first and projecting their
intersection with the actual group to the individual blocks.
All their nonabelian factors are omitted. In particular this step need not
preserve the original, smaller log order cutoff $O(d)$.

The linked ordinary representations agree on a perfect lift up
to additive change of basis and duality. For different defining
primes an identification of the projective groups is impossible.
Indeed pull the opposite natural projective action back to a
supported special linear group on a fixed fraction of the axes.
On the endomorphisms it gives a nontrivial representation in
different characteristic of dimension $O(d^2)$, impossible by
the last-column character argument of Lemma~\ref{gr:matrixsource}.
For one prime use~\cite[Proposition~9.4]{Q} on the actual
projective identification. Its hypotheses $|R|>|U|^{35}$ on
the simple copies $U$ hold by the preceding order bound. The
commuting scalar discrepancy is trivial on a perfect lift.
A needed additive intertwiner can be found by linear equations,
or by enumerating the image of a cyclic vector. Only a central
kernel has been allowed in passing to the representatives.

\topic{The lift over the omitted factors.}
In the group $\Gamma$ of the current trial take $D$ to be the
smallest normal subgroup with only omitted nonabelian factors
in the quotient. It exists by closure
under subdirect products. We have $DK=\Gamma$, since there
is no nontrivial quotient of $C$ of this kind. Also $D=D'$ by
minimality, as passing to $D'$ adds only abelian factors.

In a $\Gamma$-chief series through $K$, $D$ centralizes the
nonabelian layers inside $K$. Their inner actions have only omitted nonabelian factors,
the outer actions are soluble up to permutations of a short
number of simple components by the Schreier theorem, and the
component count is bounded by $\log|\Gamma|$. For the last use
choose the retention cutoff also above the short degree constant
of these component permutations. The image on the layer modulo
the image of $K$ is a quotient of the retained product. Every
nontrivial such quotient has a retained simple section, excluded
in the outer and component actions just bounded. Thus the entire
image is the image of $K$, with only omitted factors. By the
defining minimality of $D$ its action here is trivial.
Intersecting the series with $D$ proves
that $D\cap K$ is soluble, since on each nonabelian layer its
image lies in the center.

This gives a construction avoiding any recognition of the omitted
types. Intersect the kernels of the actions on the nonabelian
chief factors inside $K$, using~\cite[Section~9.1.1]{Q}, and take
the last derived subgroup $D_0$ of this intersection. It contains
$D$ and $D_0\cap K$ is soluble by the same argument. Since
$D_0=D(D_0\cap K)$ and $D_0$ is perfect we get $D_0=D$.

We now know that the kernel on $D$ is soluble. For the comparisons
we need to remove the part of the kernel that interferes with
the action of $D$. We show separately in each retained direction
that the corresponding commutators form a group of prime power
order, with the prime prescribed by the matrix field.

Let $D_i$ be the stable derived subgroup of the preimage of $C_i$
in $D$. These normal perfect groups cover the factors and generate
$D$ since the quotient by their product is both soluble and
perfect. For $p$ the characteristic of $C_i$ we claim that
$D_i\cap K$ is central modulo a normal $p$-subgroup of $D_i$
contained in $K$. Here is the argument including the possible
different primes in the soluble kernel. Induct on its order and
take a minimal normal subgroup $U$ in it, elementary abelian of
prime $r$. Modulo $U$ the assertion supplies a normal $p$-group
$\bar N$ with the remaining kernel central. If $r=p$, its full
preimage works. If $r\ne p$, the action of $D_i/U$ on $U$ is
trivial. In fact the dimension is short, and any nontrivial
simple constituent over an algebraic closure would contradict
the following argument.

If $\bar N$ acts by scalars, conjugation on the endomorphism space
of that constituent factors through $C_i$. Indeed elements of the
kernel over $C_i$ commute modulo $\bar N$, also with the whole
acting group, and projectively central matrices are scalar by
perfection and Schur's lemma. A nontrivial representation of
$C_i$ on this endomorphism space is impossible by restricting
to a supported special linear group on a fixed fraction of the
axes, using the last-column characters again. Such a subgroup
normally generates $C_i$. If $\bar N$ does not act by scalars,
a minimal normal subgroup inside its projective image gives a
nontrivial permutation of characters in the endomorphism space
as in Lemma~\ref{gr:matrixsource}. Its degree is short whereas
any nontrivial image of the perfect group has $T_i$ as a section.
Increase $c_{\rm ret}$ after the short bounds, also for their squares.
This proves the claim of trivial action since a group acting
trivially on all constituents has soluble image.

Thus $U$ is central in $D_i$. The inverse image of $\bar N$ has
a characteristic Sylow $p$-subgroup mapping onto $\bar N$, since
it is the direct product of $U$ and any such Sylow subgroup.
Modulo that $p$-subgroup the kernel over $C_i$ is central modulo
the central $U$, hence central by perfection. This proves the
induction. We can use the largest normal $p$-subgroup of
$D_i\cap K$ in the conclusion, so it is normal in $\Gamma$.
Modulo it the commutator with a fixed element of $K$ is a
homomorphism from $D_i$ to a central subgroup of $D_i$, hence
trivial. It follows that $[D_i,K]$ is a normal $p$-group. Their
product $P=[D,K]$ is nilpotent.

Now $W=D/P$ and $F=K/P$ commute. In $W$ the images $W_i$ of
$D_i$ are perfect central covers of $C_i$ and commute pairwise,
since their cross commutators are central. By the large-rank
universal central extensions in~\cite[Lemma~6.3]{GKKL} each
$W_i$ has center of order at most $\max(4,m_i)$, and the
aggregate log order of the kernel is $O(d)$. If $J$ projects
onto $C$, the product preimage of its image modulo $P$ in
$W\times F$ projects onto $W$ by perfection. Its intersection
with $W$ is normal there with quotient a section of $F$.
There is no such nontrivial quotient, proving the assertion
about $J$.

\topic{Flags and assignment.}
The action of $D$ on discarded primitive systems is trivial on
the associated graded spaces. Any nontrivial image of $D$ has
a retained simple section, excluded on these systems.
On every old row the resulting prime-field flag thus has, under
$D$, only trivial and natural or dual constituents of the new factors.
This also describes the action on linked copies by the projective
calculation above. Assign each child to a parent exhibiting a
copy. The widths of the assigned copies sum to at most the bit
dimension of that parent, ignoring pointwise fixed flag factors.

Projecting the parent action on these copies exhibits the full
product assigned to it, proving the order bound. When the parent
is itself an elementary row one may equally take projective log
orders. The projection of the parent center to each assigned
factor is central on elements of the projecting subgroup, since
the action there is onto. In particular for a subgroup $H$ of a
parent product $C$, the new product of simple quotients is an
image of a subgroup of $HZ(C)/Z(C)$. If $H<C$, this last group
is proper in $C/Z(C)$ by perfection, giving a drop of at least
one bit in the sum of projective log orders.

For the dimension assertion, let $f$ and $f'$ be the parent and
child field degrees over their common prime. The old field acts
on each isotypic part of a socle filtration for the action of $D$
on the parent, since it commutes with this action. On a part of
multiplicity $r$ for the indicated child it embeds in
$\operatorname{Mat}_r(\F_{p^{f'}})$ by the commuting field
calculation. Thus $f\le rf'$ by acting on one column and
$rf'm'\le fm$ by the dimensions, giving $m'\le m$.

For a pure input let $\pi$ be the projection on the original
matrix rows, with central kernel $Z$. We give two filtrations
of $P$ at the current extraction. The first estimates constituents
under $D$. The second supplies the series used by the algorithm
under the whole current group $\Gamma$.

Keep the actual subgroups on restriction. If $D_{\rm old}$ was
the residual in an earlier group $\Gamma_{\rm old}$, then
$D\le D_{\rm old}$. Indeed the image of $D$ in
$\Gamma_{\rm old}/D_{\rm old}$ has only omitted
nonabelian factors by heredity. Any nontrivial image of $D$ is
perfect and remains nontrivial after factoring out the image
of its soluble kernel $D\cap K$. The resulting quotient of $C$
has a retained simple section. This proves the containment.

At the step creating a link, after the additive identification
and possible duality, the two actions differ by a commuting
scalar. The discrepancy is thus a homomorphism to an abelian
group and vanishes on the perfect residual at that step, hence
on $D$. Refine the old representative rows by the current flags
and transfer the refinements to linked grades, taking annihilator
flags in reverse order for duals. Previously discarded grades
remain trivial under $D$. Inductively the original rows thus
have $D$-invariant prime-field flags with trivial, natural or
dual grades for the current $C$. A transferred flag need not be
$\Gamma$-invariant. Since $P\le D\cap K$, it fixes every grade
pointwise.

Filter $P$ by the kernels on successive original rows. On a row
with flag $(V_j)$ over $\F_p$ put $X_j=V_j/V_{j-1}$ and take
$V_j=0$ for $j\le0$. Among the elements $x\in P$ fixing the preceding
rows let $R_a$ consist of those with $(x-1)V_j\subseteq V_{j-a}$
for all $j$, starting at $a=1$. Taking the induced maps of $x-1$
gives a $D$-equivariant embedding
\[
             R_a/R_{a+1}\ \longrightarrow\
             \bigoplus_{j>a}\operatorname{Hom}_{\F_p}(X_j,X_{j-a}).
\]
Indeed the cross term in a product lowers the flag by at least
$2a$. At the end refine $P\cap Z$ into elementary sections with
trivial action.

Independently intersect the computed $\Gamma$-chief series with
$P$ and discard repetitions. For consecutive terms $H>H'$ with
$A=H\cap P>B=H'\cap P$, the inclusion induces an isomorphism
$A/B\to H/H'$, since its image is nontrivial and normal in
$\Gamma/H'$. As a nontrivial normal subgroup of the
nilpotent group $P/B$, $A/B$ meets its center nontrivially. This
intersection is $\Gamma$-invariant, so $A/B$ is central in $P/B$
and elementary abelian by minimality. This gives a $\Gamma$-invariant
elementary central series of length at most $\log |P|=O(d^2)$.

Keep a generator of $A$ exactly when it lies outside the group
generated by $B$ and the previously kept generators. Their
images form a basis of $A/B$. Use constructive membership to
write each conjugated basis representative in these generators
and generators of $B$. Dropping the latter and collecting the
exponents modulo the grade prime gives the action matrices.
Testing generators
of the $D_i$ identifies the active directions.

The two filtrations serve different purposes here. The matrices
we compute on a chief factor must describe the action of all of
$\Gamma$. To bound the number of directions that can act on it,
we may restrict to $D$ and use the finer information from the
original rows.

For each such $A/B$ take $(A\cap R)B/B$ for the successive terms
$R$ of the first filtration. This is a $D$-filtration with factors
that are subquotients of the corresponding Hom sums or trivial.
On $A/B$ the action factors through $\Gamma/P=WF$. The translates
of a simple $W$-submodule by the commuting $F$ are isomorphic
$W$-submodules and span by $\Gamma$-simplicity. Hence $A/B$ is
isotypic on $W$, with type trivial or occurring in one Hom space.
In particular at most two retained directions act. A product of
differences on three disjoint five-axis blocks vanishes on each
Hom space, since each natural or dual argument splits into
individual block modules and a fixed part.

The same vanishing holds on any elementary subquotient of $P$
on which the indicated block action through the lifts in $D$
descends. Intersect its numerator with the central series and
take images modulo its denominator. The augmentation ideal of
a perfect group equals its square, since $g\mapsto g-1$ modulo
the square is additive. The product of the three commuting
ideals is idempotent. It kills each induced grade, so a power
kills the whole subquotient and the product itself does too.
For a general entering kernel the argument on the matrix rows
supplies no such description on that kernel.

For a pure source the initial central kernel also causes no
problem in applying Lemma~\ref{gr:matrixsource} to the medium
operations. On any elementary section $U/V$ the map to
$\pi U/\pi V$ has kernel $(U\cap Z)/(V\cap Z)$, with trivial
conjugation action. Filter duals and tensor products by these
two parts. Where the given action descends
to a subquotient, intersect its numerator and denominator with the
filtration and apply the same idempotent ideal argument. Thus one
needs no new estimate on a noncentral extension.

\topic{Summing the indices.}
The first extraction costs $O(d)$ index bits. In subsequent
extractions, a parent of dimension $m$, width $w$ and field log
size $\ell=w/m$ ordinarily pays $O(w)$ bits. Indeed on this
parent the permutations of the $O(w/A)$ retained blocks cost
$O((w/A)L)$ and the indices above their elementary groups cost
$O(w)$. This includes all occurrences, also those assigned to
different parents.

Paying this estimate every time would be expensive even for a
single chain of rows whose dimensions drop by one at each step.
We separate the case where one child accounts for almost all the
width and dimension. There we estimate the cost in terms of the
width lost and the normalizer of the surviving group.

Call an assigned child near if both its dimension $m'$ and its
width $w'$ exceed $.9$ times the corresponding parent quantities.
There is at most one. Its primitive block is alone in its
permuted system and its simple natural copy has multiplicity
one, since two copies would exceed the available width. The
centralizer on this block is the multiplicative group of the
child field. Modulo that centralizer and the elementary group
the normalizer embeds in the outer automorphism group of the
simple quotient, by perfection. The classical outer automorphism
bound gives log order $O(\log q'+\log(d+2))$ for field order $q'$.
Here one may also use~\cite[Lemma~4.20]{Y} on the simple group,
since $\log\mu(T')\le w'$. Thus the parent pays only
\[
                O(w-w'+\ell+L)
\]
when there is a near child, including its other blocks. In fact
the fields on the near edge agree. In the preceding isotypic
argument $r=1$, so $f\mid f'$ and $f'\le fm/m'<f/.9$.

At equal dimension and field the new elementary group has order
at most that of the parent. If they are equal the projection is
the entire parent group, with no index paid there. Otherwise
strict changes at fixed dimension and field have bounded run
length, by the finite list of classical types.

Use the assignment forest along the indicated succession of calls.
The total width at any antichain is $O(d)$. Mark parents without
a near child, including terminal parents. On every path leaving
a marked parent the product of dimension and width decreases by
a factor at most $.9$, and it never increases elsewhere. Hence
there are $O(L)$ marks per path, with total marked width $O(dL)$
by grouping vertices by their number of preceding marks.
The sum of $w-w'$ on near edges is $O(dL)$ as well. The part
lost outright sums to $O(d)$, and every side child has width
at most $.1w$, so side children form $O(L)$ antichains by the
same argument.

There are $O(d)$ near edges with a dimension decrease. A unary
decrease discards at least one bit, while the number of branching
vertices is bounded by the number of leaves, at most $O(d/A)$.
The field term on each such decrease is at most $w-w'$.
Bounded runs of equal-dimension strict changes charge their
$O(\ell+L)$ costs to the next decrease or to the next marked
vertex. Unchanged full projections require no charge. The
total is $O(dL)$, independently of how many completed calls gave
the subgroup restrictions. This estimate counts only indices.
Costs for other image trials and for the number of children in
a recursion require separate bounds.
\end{proof}

\subsubsection{Supports in the retained product}

In a transitive action of degree at most $2^D$ we want elements
of a point stabilizer that move just one matrix coordinate.
Projection to that coordinate tells us which motions are possible
if other coordinates can move with it. The last step of the next
proof shows why the supported groups found in the projections
can in fact move independently.

\begin{lemma}\label{gr:shortsupport}
Let $D=O(d)$ be a log length bound. In a product of retained
elementary groups or their perfect central covers, a subgroup
of log index at most $D$ contains independent perfect lifts
of supported elementary groups on all but $O(1+D/w_i)$ axes
in each direction, allowing the orthogonal refinement in
even symplectic type. The sum of their log indices is $O(D)$.
More precisely if the projection at $i$ has log index $b_i$,
the corresponding support can have log index at most $K_0 b_i$
for an absolute constant $K_0$. The assertion holds for a central
product by taking its direct product preimage.
\end{lemma}
\begin{proof}
The sum of the $b_i$ is at most the full log index. A proper
projection of a subgroup in a perfect cover cannot supplement
the center, so $b_i=\Omega(w_i)$ for such a projection by
Lemma~\ref{gr:degree}. For a full projection take the entire
factor. Otherwise apply~\cite[Theorem~E.2.5]{GI} to the image
in the elementary group. The hypothesis holds uniformly since
$D=o(\min_i s_i)$. The deletion bound is $O(1+b_i/w_i)$
and the log index is $O(w_i+b_i)=O(b_i)$. Indeed one may
prescribe a basis of the removed space and in linear type
its dual retractions, as well as a quadratic refinement on the
retained symplectic summand if necessary. The elementary group
there has bounded index in the full orthogonal group. The lift
costs at most the log order of the center by
\cite[Lemma~6.3]{GKKL}. The supported perfect group lifts inside
the projection, since a supplement to a central kernel contains
the last derived subgroup. Now the pure intersection in this
factor is normal in the projection with log index at most $D$.
The supported perfect lift has no nontrivial quotient of this
size, since its simple log order is $s_i-O(D)>D$. It therefore
lies in the pure intersection, proving independence.
\end{proof}

For occupied lists, only part of an orbit may be visible. We
shall need subspaces that travel with a name under every allowed
map. A choice of support need not do so. The sums of small cyclic
spans below are intrinsic, and their dimensions control how much
of the space we must leave out of a support.

\begin{lemma}\label{gr:sharpen}
Let $J\trianglelefteq H\le C_i$, and suppose $J$ contains a
supported elementary group deleting $r\le m_i/100$ dimensions,
as in Lemma~\ref{gr:support}. For each natural direction let $A$
be the sum of the cyclic $H$-spans of dimension at most $m_i/3$,
and in linear type let $A^*$ be the corresponding dual sum.
These spaces have dimension at most $r$ and $J$ contains a
supported elementary group deleting
$O(1+\dim A+\dim A^*)$ dimensions, omitting the dual term in form
type. The hypothesis on $r$ holds when $\log[C_i:J]\le c_1m_iw_i$
for a sufficiently small absolute $c_1$ and sufficiently large $d$.
\end{lemma}
\begin{proof}
The last assertion follows by contradiction along a sequence with
relative index logarithm tending to zero, using
Lemma~\ref{gr:support}. Write $V=U\oplus U_0$ with $U$ the initial
support, and take the orthogonal decomposition in form type.
Each small invariant space lies in the fixed complement by taking
differences, so the sums have the indicated bounds. They can be
found by enumerating vectors and closing spans under generators.
Conversely each invariant space of dimension at most $r$ is
included in the corresponding sum.

In linear type put
\[
 X=\sum_{g\in H} gU,\qquad Y=\sum_{g\in H}(gU_0)^\circ ,
\]
where $\circ$ denotes annihilator. Then $X^\circ\subseteq A^*$
and $Y^\circ\subseteq A$. Fix $e\in U,\ \phi\in U_0^\circ$
with $\phi(e)=1$. We show that $J$ contains the shears
\[
       1+x\phi\quad(x\in X\cap\ker\phi),\qquad
       1+e\xi\quad(\xi\in Y,\ \xi(e)=0).
\]
For each $g$ choose $e'\in U\cap gU$ and
$\phi'\in U_0^\circ\cap(gU_0)^\circ$ with $\phi'(e')=1$,
possible by the codimensions. By normality the conjugate support
supplies $1+(u-\phi'(u)e')\phi'$ for each $u\in gU$.
An elementary change on $U$ carries $e',\phi'$ to $e,\phi$.
It changes the vector parameter by a vector in $U$, so a further
shear with functional $\phi$ from $U$ corrects the parameter to
$u-\phi(u)e$. Such shears add their parameters, proving the
first assertion. Apply the dual argument for the second.

Take mutually paired bases for a maximal nonsingular minor of
the pairing between $X,Y$ containing $e,\phi$ as its first pair.
Its dimension is at least $\dim V-\operatorname{codim}X-
\operatorname{codim}Y$. The indicated shears and their commutators
through the first axis give the supported special linear group
on this minor.

In form type put $X=\sum_{g\in H}gU$, so $X^\perp\subseteq A$.
Fix a hyperbolic pair $e,f$ in $U$, singular also for the
retained refinement when present, and write
$V_0=\langle e,f\rangle^\perp$. Use the elementary transformations
at $e$ of Lemma~\ref{gr:degree}, with vector parameter $x\in V_0$
and scalar parameter $c$. For each $g$ take a hyperbolic pair
$e',f'$ in $U\cap gU$ for both supports. In even symplectic
type two refinements agree on the kernel of the square root of
their difference, of codimension at most one. The intersection
after this restriction still has a nonsingular part of dimension
at least $\dim V-4r-2$, hence supplies such a pair.

By~\cite[Lemma~E.2.2]{GI} move this pair onto $e,f$ in the
elementary group of $U$. Conjugating the transformations on $gU$
now supplies an element at $e$ for the projection of each
$u\in gU$ onto $V_0$, up to an additive correction in $U\cap V_0$.
Indeed first subtract the component on $e',f'$ and note that
the change of pair acts trivially modulo $U$. Correct by an
element at $e$ from the original support. The vector parameters
add, giving all $x\in X\cap V_0$ with some scalar, at both $e$
and $f$.

For an orthogonal group the scalar is forced. In Hermitian and
odd symplectic type the initial support gives all central
adjustments. In even symplectic type, if a nonzero central
adjustment occurs at $e$, all occur by scaling $e,f$ by reciprocal
scalars and using surjectivity of squaring. Otherwise $c=c(x)$
is unique. The product law gives $c(x+y)=c(x)+c(y)+B(x,y)$
and conjugating by the same scalings gives $c(ax)=a^2c(x)$.
These scalings lie in the initial elementary group by adjusting
on another hyperbolic pair. Thus $c$ is a refinement extending
the one on $U\cap V_0$. Declare $e,f$ singular to extend it to
$X$. An elementary motion interchanging $e,f$ on $U$ preserves
the refinement throughout $X=U\oplus(X\cap U^\perp)$, so the
same scalar rule holds at $f$. When all adjustments occur one
can use any extending refinement.

Finally take a hyperbolic subspace in $X$ containing $e,f$ after
deleting at most $2\operatorname{codim} X+2$ dimensions of $V$,
allowing for the radical and the anisotropic remainder. The
transformations just obtained include all short root groups
between the first pair and any other coordinate pair. They
give the special linear changes on one half with inverse adjoints
on the partners, so conjugation gives the roots between any two
pairs. These generate the required elementary group by
\cite[Lemma~E.2.3]{GI}.
\end{proof}

\subsubsection{Splitting a list fixed by the nilpotent kernel}

The next calculation is for the first input of
Section~\ref{gr:inputs}. Write $S=\sum_i s_i$. In this calculation
$D=C_Dd$ denotes a length parameter. We partition the perfect
lifts of Proposition~\ref{gr:extract} into products $W,E$, and
keep $F$ for the medium group. Thus the group on the comparison
is $WEF$. This includes the case of a current subgroup still
projecting onto $C$, with the restricted medium group.

\begin{proposition}\label{gr:discount}
Suppose the nilpotent kernel $P$ fixes each object of an occupied
comparison of length at most $m$ on either side, $1\le m\le 2^D$.
Use the medium operations, the two direct tests of
Section~\ref{gr:direct} and completed occupied comparisons on
proper subproducts of the retained directions, possibly including
$F$. Then one can solve the comparison or reject, or impose a
necessary proper restriction on $C$, allowing the trials of the
direct tests and also $2^{O(D)}$ trials losing $\Omega(S)$ bits
of log order each. Apart from these operations the cost is
$2^{O(M)}$. For a subproduct of parameter $0<S'<S$ the number of
completed calls is at most
\[
               2^{O(L+D\log(S/S'))}.
\]
All have length at most $2^D$. Those with $S'>(1-\delta)S$
have length at most $m$, for a fixed $\delta>0$.
\end{proposition}
\begin{proof}
The plan is to remove a set of directions $W$ and compare rows
under the remaining group. The cost is sensitive to the number
of rows, since we may have to compare every pair. If $W$ accounts
for little of $S$, we must find a correspondingly economical
choice of $W$. We first use projections of the occupied list
to estimate this number.

Use the direct product $\prod_i W_i\times F$ over $WEF$, where
$W_i$ is the directional cover in Proposition~\ref{gr:extract}.
Take full inverse images of all stabilizers. A tuple in the
kernel of this product map has each high coordinate in
$Z_i=\ker(W_i\to C_i)$, and its $F$ coordinate compensates for
their product. In particular any $z\in Z_i$ can be paired with
$z^{-1}$ in $F$. When restricting to subproducts take the actual
subgroups they generate modulo $P$ and their preimages in the
current group. They are subgroups of the original matrix source,
with the omitted matrix directions fixed. All comparisons on them
below respect their internal kernel relations. The subproduct
including $F$ just imposes identity on the omitted matrix
coordinates. A comparison omitting $F$ can also be made on the
smaller group of perfect lifts alone.

If $S\le C_*M$ enumerate the perfect product and compare under
$F$ for each element. The kernel bound in Proposition~\ref{gr:extract}
makes this $2^{O(M)}$ trials. Merge the answers by taking their
homogeneous generators and differences of witnesses. Choose $C_*$
sufficiently large after $\delta$ below and the retention and
medium constants. Otherwise a direction of $s_i\ge\delta S$
will be called dominant. A supported simple group there of
log order $s_i-O(D)$ as in Lemma~\ref{gr:shortsupport} cannot
be a section of $F$. Indeed it exceeds the order cutoff and still
has rank $\Omega(m_i)$ and width $\Omega(w_i)$, so the two other
exclusions in Proposition~\ref{gr:extract} apply.

Test invariance of the two lists under the perfect product,
using its generators on the occupied entries. If exactly one is
invariant reject. If both are invariant compare under $F$ and
restore the perfect product. Otherwise choose just one orbit of
the whole group on which the first list varies under the perfect
product. This suffices for any necessary condition on a solution.
Use a reference object with stabilizer $H$ in the direct product.
Recover each occupied coset $gH$ by the pair entries. A missing
target orbit rejects. For any subproduct indexed by $I$ write
$H_I$ for the projection of $H$ and $K_I$ for its pure intersection
with that subproduct. A projection of the list sums weights on
the fibers of $gH\mapsto g_I H_I$. Its occupied length is at
most $m$, with pair transporters given by the projected cosets.
An internal kernel relation belongs to $H_I$, and for projections
omitting $F$ even the individual $Z_i$ belong to $H_I$.

In any such comparison stop at rejection or a necessary proper
restriction. Otherwise all elements align the two projected lists,
so for the indicated subproduct $G_I$ we have
\begin{equation}\label{gr:marginal}
        \log[G_I:H_I]\le b=\log m .
\end{equation}
Indeed a nonzero invariant weight on a transitive set is positive
everywhere. Write $a_i=\log[W_i:K_i]$ and $b_i=\log[W_i:H_i]$.
For $b_i\le b$, let $R_i\le H_i$ denote the supported perfect
group given by Lemma~\ref{gr:shortsupport}, of log index at most
$K_0 b_i$ in $W_i$. Its simple quotient has log order
$s_i-O(D)\gg D$, with ratio tending to infinity. These groups
are used only for the estimates.

\topic{When every factor is small.}
Fix $0<\epsilon<1/(16K_0)$, with $K_0\ge1$, and set
$\delta=\epsilon/2$. Suppose $\max s_i<\epsilon S$.
By adding directions until reaching $S/3$, partition them into
two parts with parameters between $S/3$ and $2S/3$. Compare both
projections. By~\eqref{gr:marginal} we have $\sum_i b_i\le 2b$,
since each projected subgroup lies in the product of its single
projections. Choose $i$ minimizing $b_i/s_i$. Put $W=W_i$ and
put the other perfect lifts in $E$. Thus
\[
                b_i\le 2b s_i/S,\qquad 4K_0 b_i\le b .
\]
In the direct product write $B=E\times F$. Compare the projections
to $B$, to every pair $W_i\times W_j$ with $j\ne i$, and to
$W_i\times F$. All use proper subproducts of the high directions.

The row count will depend on $a_i$, whereas minimization has
bounded only $b_i$. The difference is the cost of requiring
the other coordinates to stay fixed. To bound it, we use the
pair projections to rule out a surviving image of $R_i$ in
the quotient coupling $W$ to $B$.

We claim $R_i\le K_i$. In the relation $H\le W\times B$ the
common quotient is $H_i/K_i\simeq H_B/K_B$, identifying the
two classes of the coordinates of each element of $H$.
In each pair projection the pure $i$ intersection is normal
in $H_i$ with log index at most $b$ by~\eqref{gr:marginal}.
It contains $R_i$ by the simple order bound. Thus for each
$j\ne i$ the image of $R_i$ in the common quotient centralizes
the image of $N_j=H_B\cap W_j$, since its elements have
representatives with identity $j$ coordinate. The pair with
$F$ likewise puts that image in the image of $H_B\cap E$.
This last subgroup has log index at most $b$ in $E$, so
$\prod_{j\ne i} N_j$ has log index $O(b)$ in it by
Lemma~\ref{gr:shortsupport}. This product is normal in $H_B$.
The image of $R_i$ therefore lies in the image of that product,
again by the simple order bound. It centralizes itself and is
perfect, hence trivial. We have proved
\begin{equation}\label{gr:rowbound}
           a_i\le K_0 b_i\le 2K_0 b s_i/S,\qquad 4a_i\le b .
\end{equation}

\topic{When there is a large factor.}
Otherwise order the $s_i$ decreasingly. Take for $W$ the initial
segment stopping before the first term at most
$(1-\epsilon/10)$ times its predecessor, and put the rest in $E$.
This selects fewer than $\lceil 2/\epsilon\rceil$ directions,
each dominant. Indeed that many consecutive terms satisfying
the ratio test would each exceed $\epsilon S/2$ and sum to more
than $S$. Hence no supported simple quotient of log order
$s_i-O(D)$ in $W$ occurs as a section of $E$, by the ratio
gap and projection to one simple factor at a time. As before
write $B=E\times F$.

Compare each single projection in $W$ by the direct occupied
test on $C_i$. Assuming~\eqref{gr:marginal}, either $R_i\le K_i$
or $R_i\cap K_i$ is central in $R_i$ by normality. In the latter
case the pure matrix loss is still large. To see this, project
$H\cap(W_i\times F)$ onto $W_i$, obtaining $J\trianglelefteq H_i$.
Then $J/K_i$ is a section of $F$, so $J$ cannot contain $R_i$.
Consequently $J\cap R_i$ is central and
$\log[W_i:J]\ge s_i-O(D)$. This is exactly the log index of the
pure $i$ intersection of the image of $H$ in $C$. Indeed $Z_i\le J$
by central pairing, and the other coordinates mapping to matrix
identity can be absorbed into $F$. Thus if $a_i\ge s_i/2$, which
detects precisely the latter case for large $d$, try all occupied
targets for the reference. Each trial imposes its full pair coset
and loses $\Omega(S)$ bits on the matrix product, bounding the
subgroup order by the pure intersection order times the orders
of all the other factors. This is also a loss of $\Omega(S)$ in
projective log order since the combined centers cost only $O(d)$.
Otherwise
$\log[W:K_W]\le\sum_{i\in W}K_0 b_i=O(D)$.

\topic{Rows in either case.}
We have now bounded the number of possible row indices, by
\eqref{gr:rowbound} in the small case and by the index of $K_W$
in the dominant case. There is no comparable bound needed on
the number of possible columns. The point of the following
construction is to fill each row from the occupied entries alone.

The equivariant surjection
\[
 U\times V=(W/K_W)\times(B/K_B)\longrightarrow (W\times B)/H,
 \qquad (wK_W,tK_B)\longmapsto(w,t)H
\]
is injective on each row. Pull back the weights on both sides.

Each row $L_u$ on $V$ has at most $m$ occupied entries. Compute
it without traversing $V$. For $u=wK_W$ and an occupied position
$(w_y,t_y)H$ test $w^{-1}w_y\in H_W$. If so choose
$(w^{-1}w_y,t)\in H$ and put its weight at $t_y t^{-1}K_B$.
This is independent of the lift by the row injection. With $L'_u$
the target rows, a match requires
\[
                            L'_{wu}=tL_u .
\]
If only one side is constant in $u$ reject. If both are constant
compare just one row under $B$. Full success is impossible by
the choice of orbit. Otherwise compare all row pairs under $B$
by smaller occupied comparisons, obtaining all transporters
of the row labels.

In the dominant case apply Lemma~\ref{gr:packet} to these labels.
The hypotheses hold by the two exclusions for $B$. Its $B$-lists
have log length at most $C_0\max_{i\in W}w_i\le D$ by the initial
choice of $C_D$. The action on $U$ is transitive and the labels
vary, so unless rejected the test gives a noninvariant ordinary
comparison in $W$. Its colors descend to the matrix product since
$L_{zu}=z^{-1}L_u$ on both sides for a central kernel element $z$
viewed also in $F$. Apply the ordinary direct test there.

\topic{Quadruples in the small case.}
Here $|U|=2^{a_i}$. Compare the two multisets of row labels
under $B$. Full success makes the common label set $\mathcal L$
an actual $B$-set with action $\psi$, computed on generators using
the pair entries. Compare also the equality relations of the two
labelings on $U^2$ under $W$. Full success makes the relations
identical and $W$-invariant. Thus $L_u\mapsto L_{wu}$ defines
a nontrivial action $\alpha$ of $W$ on $\mathcal L$, and
$L_u\mapsto L'_u$ defines a permutation $\tau$. The required
equation becomes
\begin{equation}\label{gr:top}
                   \psi(t)=\tau\alpha(w).
\end{equation}
The actions on labels have now been computed separately. To
restrict their relative motion we use the orbits of quadruples.
If this comparison gives no restriction, the resulting closure
bound will let us impose the equation in a simple quotient of
the group generated by the two actions.

Color $\mathcal L^4$ by its ordered tuple orbits under $\alpha(W)$,
including repeats. On the target use the color of the inverse
$\tau$ translate. Compare under $B$ as required by~\eqref{gr:top}.
All three calls have length at most $m$ by~\eqref{gr:rowbound},
listing the explicit colored domains as occupied objects with
integer colors. Full success implies that
$G=\langle\alpha(W),\psi(B)\rangle$ lies in the $4$-closure of
$\alpha(W)$, the group preserving each of its quadruple orbits.

Reject if $\tau\notin G$. Otherwise choose a maximal proper
normal subgroup $N$ of $G$ from a chief series and write bars for
images in $Q=G/N$. We claim that $\bar\alpha$ is trivial or onto.
If nontrivial its image has $T_i$ as a quotient and
$|Q|\ge |T_i|$. If the inequality were strict, $\alpha(W)$
would have no $Q$ section, by factoring out the center first.
The class excluding $Q$ as a section is closed under subgroups,
quotients and extensions. It contains all groups excluding
$\operatorname{Alt}(25)$ as a section, since $T_i$ contains this
alternating group on supported axes. By~\cite[Theorem~1.1]{PSV}
the $4$-closure would still exclude $Q$, contradicting the
quotient of $G$. Thus $|Q|=|T_i|$ and the claim follows.

If $\bar\alpha$ is trivial, $\bar\psi$ is onto, even if $Q$ is
cyclic. Impose $\bar\psi(t)=\bar\tau$. Otherwise take $t=1$
and a lift of $\bar\tau^{-1}$ in $W$ for a witness. Pair each
generator of $B$ with a lift of its image in $Q$ to $W$, and
adjoin $\ker\bar\alpha$ to generate the homogeneous group.
Either way this gives a necessary proper coset. For example
when $N\alpha(W)=G$, express elements using the generators of
$N$ and $\alpha(W)$ and discard the $N$ terms in the quotient.
The kernel is obtained by adjoining $(1,N)$ to the paired
generators of $W$ and its action, and taking the kernel on
the second set. Interchange the roles in the other case.

\topic{Descent and costs.}
Every restriction contains the direct product kernel in its
homogeneous group. This holds for projected lists by construction.
In the row tests a paired identity permutes the rows by its first
component and changes their labels by its second. Hence it preserves
the multiset and equality relation. Its label permutation belongs
to $\alpha(W)$, so preserves the quadruple colors and already
satisfies the homogeneous equation~\eqref{gr:top}. Thus proper
restrictions remain proper in the actual group. If the projection
to $C$ is still full, impose the restriction on this comparison,
translate the target by the inverse witness and repeat. By
Proposition~\ref{gr:extract} the perfect lifts remain and only
$F$ shrinks. There are $O(d^2)$ such strict changes by the order
bound in the first input. A strict matrix restriction passes to
the original problem with all witnesses restored.

In the small case only polynomially many calls occur except for
row pairs, which use $2^{O(1+a_i)}$ calls with $S'=S-s_i$.
These fit the stated bound by~\eqref{gr:rowbound} and
$\log(S/S')\ge s_i/S$. In the dominant case there are
$2^{O(D)}$ calls on $B$, losing at least $\delta S$.
The short packet bound is needed only for these calls. All
other traversals and group operations are on the indicated
explicit sets or by the supplied coset operations. The polynomial
multiplicity from repeated restrictions in $F$ adds only $O(L)$
bits. This proves the proposition.
\end{proof}

\subsection{Reading a comparison on a few factors}\label{gr:direct}

We need the vector test in two situations. Suppose that $E$ is a
product of boundedly many retained elementary groups, each accounting
for a fixed positive fraction of the sum of the log orders now in
use. A restriction with pure log index $\Omega(m_iw_i)$ on one of
them decreases that sum by a fixed fraction. Indeed the order of any
subgroup is at most the order of its intersection with that factor
times the product of the other orders. An invariant subspace of
smaller dimension or a quadratic refinement can instead be imposed
without any choice of images. This discussion applies to projected
conditions. All constraints already imposed on the original group
are retained when taking inverse images.

\topic{An orbit given in full.}
We pull the coloring back to a space lying over the frames.
Comparing the colors over each frame in isolation could lose the
relation between neighboring fibers. The short root below lets
us compare a lift and its image under a prescribed motion.

First consider an explicit coloring of a transitive $E$-set of
size at most $2^D$, $D=O(d)$. The log index of a point stabilizer
in each factor is at most $D=o(m_iw_i)$ by the retention threshold.
Use~\cite[Lemma~E.2.6]{GI} to read a noninvariant color on vectors.
In detail, the point stabilizer contains the elementary group off
frames deleting $O(1+D/w_i)$ dimensions per factor, by
Lemma~\ref{gr:shortsupport}. In the coset space of this supported
product the fibers over the frames have a regular abelian action.

For a frame and a short root, record the colors of all lifts and
of their images by the root, up to a common translation on that
fiber. Preservation of the records would make the color shifts
modulo periods constant along the generating roots and hence a
homomorphism into an abelian group. Perfectness makes the shifts
zero. A noninvariant record therefore exists. Use the indicator
of a noninvariant record class on the target and of that same
class on the source. Set invalid frame and root descriptions to
zero. The valid domain is invariant, and the following change
of basis acts on indicators. As in that lemma,
each quadratic refinement variable in characteristic two can be
replaced by one vector using the matrix
$((-1)^{\operatorname{Tr}(Q(v))})_{Q,v}$. Distinct rows are
orthogonal by the trace of a nonzero squared linear form. The
root itself uses at most four additional vectors. Thus the total
argument width is $O(\sum_i(w_i+D))=O(d)$ and work is $2^{O(d)}$
apart from the vector test. Use the same frame and fiber
identifications on both sides. Every solution matches the pulled
back tables, and their noninvariance forces a restriction by the
test above.

\topic{An orbit given only at its occupied points.}
We first ask how much freedom is lost on prescribing the image of
one name. A large loss pays for trying every occupied image. A
small loss gives us the intrinsic subspaces of
Lemma~\ref{gr:sharpen}. Their dimensions decide between a test
using a few vectors and a return to the explicit orbit case.

Now let a list of occupied names of length at most $2^D$ be given
by the self and cross transporters in this product. Multiplicities
are colors. We do not know an upper bound on the sizes of the
unoccupied parts of their orbits. Determine the orbit classes using
the nonempty pair entries. For one occupied name let $H$ be its
stabilizer and $H_i$ the projection to factor $i$. If
$\log[E_i:H\cap E_i]\ge c_1m_iw_i$ for a sufficiently small fixed
$c_1>0$, try all occupied images, using the whole pair coset at each
trial. This costs $O(d)$ bits and gives the required index loss.
Interchange the inputs if the name was on the other side.

Otherwise $H\cap E_i$ is normal in $H_i$ and has support off at
most $m_i/100$ axes by the last assertion of
Lemma~\ref{gr:sharpen}, choosing $c_1$ sufficiently small.
For each natural direction compute the sum
$U_i$ of the cyclic $H_i$-spans of dimension at most $m_i/3$,
including the dual as another direction in linear type. Write
$r_i=\dim U_i$. By Lemma~\ref{gr:sharpen} these dimensions are at
most $m_i/100$. The spaces are intrinsic to each name under the
given action. If $\sum_i r_iw_i>4D$ in some orbit, choose
$0\le b_i\le r_i$ in that orbit with
\[
                4D<B=\sum_i b_iw_i\le4D+\max_i w_i .
\]
Mark a tuple of $b_i$ independent entries in each direction as
positive when these entries belong to the respective spaces of
one and the same occupied name in that orbit. Use the same lengths
on both sides. The list is nonempty, has raw width $O(d)$ and
its log length is at most
\[
                 D+\sum_i b_ir_i\log q_i
                    \le D+B/100<31B/32 .
\]
Thus the positive-list alternative of the vector test forces a
restriction. No choice of a long basis has been made.

In the remaining case the supported groups in the pure
intersections supplied by Lemma~\ref{gr:sharpen} together have
log index $O(\sum_i(1+r_i)w_i)=O(d)$, by the frame count.
Consequently we may traverse each occupied orbit in full, inserting
zero multiplicities and using the supplied arrows for identifications.
In a perfect central cover use the derived lifts of the supported
groups. The scalar kernels are retained in the orbit calculation.
If both colorings are invariant they agree or disagree on whole
orbits. If exactly one is invariant reject. Otherwise use the
preceding vector construction on a noninvariant orbit. For use on
a central extension we require that the coloring passed to that
construction be on the elementary product, as ensured by the
quotient tests in the applications below.

\subsection{The recursion on a product of matrix groups}\label{pu:sec}

In this subsection the group is of the first type of
Section~\ref{gr:inputs}. We call this the pure case. The two
recursive problems will be occupied lists and compatible tables.
Their length counts distinct occupied positions or rows, and
is bounded by $2^D$, where $D=C_Dd$ is fixed once. Other direct
calculations may have larger lists. We keep track of this distinction
because replacing $D$ by $2D$ at each decrease of group order would
invalidate the recursion.

Proposition~\ref{pu:step} below assembles the recursion. The
intervening calculations address three questions. How can a
varying label be detected when a second group can move all the
labels at once? How do we ensure that the shifts on separately
matched rows all come from a single element of the translation
group? And when translations move the rows
themselves, how do we pass to new positions fixed by the
translation kernel?

Use the extraction of Proposition~\ref{gr:extract}. Write $C_i$
for the retained elementary groups, $w_i=m_i\log q_i$,
$s_i=\log|C_i/Z(C_i)|$ and $S=\sum_i s_i$. Thus $\sum w_i=O(d)$,
$s_i\asymp m_iw_i$ and $s_i$ exceeds a sufficiently large multiple
of $M$. Write $P$ for the nilpotent commutator subgroup in that
reduction and $K$ for the kernel over the retained product $C$.
Modulo $P$ we work with the commuting product of the perfect lifts
of the $C_i$ and the medium group $F=K/P$. Take the direct product
preimage when using coordinates. Every relation between the perfect
lifts that maps to the identity of $C$ takes values in $F$.

The same product description holds after a restriction still
projecting onto $C$, with the current intersection with $P$ and
the current medium image. Indeed modulo $P$ the projection to
the perfect product is full since a supplement of its central
kernel contains its derived group. The common quotient with the
medium projection is trivial. Any nontrivial quotient of the
perfect product has one of its simple sections, excluded in $F$.
Whenever an exact comparison used as a necessary condition has
a proper projection to $C$, take the inverse image of that projected
coset and restart the original problem at this node. Always undo
the intervening changes of representatives. Thus a calculation
continuing past a restriction uses its \emph{actual} subgroup.

We specify the operations the reduction uses.
\begin{enumerate}
\item Use internal coset intersection in bounded powers of the
pure source, with the indicated sections and lifts. Use the
medium terminal of Proposition~\ref{me:terminal} on actual
subgroups and sections satisfying
the medium exclusions. This includes named comparisons on domains
of size $2^{O(M)}$, and compatible and occupied comparisons of log
length $O(D)$. On a simple module of the medium action coming
from an elementary conjugation section of this source or its dual,
use the medium calculation giving a nonzero prime-field vector of
orbit length $2^{O(M)}$. We need this only on polynomial-dimensional
sections or constituents isomorphic to them.
\item Use Proposition~\ref{gr:discount} for occupied objects fixed
by $P$ and the direct tests of Section~\ref{gr:direct}.
For a direction with $s_i$ a fixed positive fraction of
$S$ use the direct test on a noninvariant occupied list in that
factor. On a bounded product of such directions use the direct
test on a noninvariant ordinary coloring of a transitive set.
Both direct lengths have logarithm $O(D)$. These tests need only
reject or impose necessary proper high restrictions with the
charges of the vector tests. For an ordinary coloring use one
nonconstant orbit, rejecting incompatible constant colors.
\end{enumerate}
All these operations are at the relative price before charging
sparse requests. We call an independent recursive call
\emph{smaller in order} below only when its retained log order
drops by a fixed fraction. Each such call has length at most
$2^D$. There may be $2^{O(D)}$ of them at a node.
The more nearly equal orders in Proposition~\ref{gr:discount}
will be counted separately.

For intersection, impose equality in the matrix projection on
the product of the two cosets, by~\cite[Corollary~9.13]{Q}
successively in each characteristic. On this equalizer the
difference of homogeneous lifts is a homomorphism to the central
kernel. Solve at the discrepancy of the two representatives and
retain the full kernel. The same argument applies to bounded
powers, and a condition modulo a normal subgroup uses its full
preimage. For medium comparisons the test~\eqref{gr:weights}
at threshold $C'dL$ follows here from polynomial dimension.
Every elementary section of a subgroup of a bounded power has
dimension $O(d^2)$ by the log order bound, and a tensor pair
still has polynomial dimension. A nonzero product of $j$
augmentation ideals of disjoint perfect blocks requires dimension
at least $2^j$. Indeed their product is idempotent, hence nonzero
on some simple constituent over a splitting field. That constituent
is a tensor product with every factor nontrivial and of dimension
at least two. Thus $j=O(L)$ and each width is $O(d)$. For actual
prime-field readings use Corollary~\ref{me:vector}, whose
eigenvalue estimate uses only the permutation source.
On a simple subquotient of
a larger direct sum we transfer the action from the indicated
polynomial-dimensional term by an intertwiner.

When $S\le C_{\rm end}M$ enumerate the retained product and use the medium
operation on each kernel coset. Take $C_{\rm end}$ sufficiently large
after fixing the fractions below. When at most three active
directions have total log order at least $9S/10$, sort them in
decreasing order and put the initial segment up to the first
fixed ratio gap in $W$, the remaining active lifts in $E$. For
example stop when the next order parameter is at most half the
preceding one. Every factor of $W$ then has $s_i\ge cS$ for a
fixed $c>0$. We also allow any fixed smaller ratio gap with a
bounded number of directions. Use only splits where the supported
simple groups of log order $s_i-O(D)$ in $W$ are excluded from
$EF$. This follows from the gap and the medium exclusions as
in Proposition~\ref{gr:discount}. In particular the minimum
degree bound from Lemma~\ref{gr:degree} applies on deleting
$O(1+D/w_i)$ axes, and $w_i\gg A$ with as large a constant as
needed by the choice of $C_{\rm end}$. Here and below $W$ and $E$ denote
products of the perfect lifts. The corresponding matrix actions
are obtained by factoring out their central kernels.

All uses below of a supported group of log index $O(D)$ in a
bounded number of directions can be implemented by testing
frames in increasing order of deleted width. The vectors and
their retractions, and a quadratic refinement when needed, use
$O(D)$ bits by Lemma~\ref{gr:shortsupport}. Test inclusion on
the generators of the perfect preimage. The full product used
in this notation is the group of tuples consisting of an actual
map and product coordinates having its given image modulo $P$.
The notation retains the actual maps even when a coordinate
description alone suffices for one test.

\subsubsection{Short lists on a long orbit}

A comparison of the whole multiset of labels on $X$ could
give the second group a list longer than its recursion allows.
For each generator we find small sets containing both a point
and its image. The test on each set remembers the entire local
multiset, with four places distinguished. This lets us use
the same result on $4$-closure as in the quadruple test of
Proposition~\ref{gr:discount}.

\begin{lemma}\label{gr:packet}
Let $W$ be a bounded product as above acting on $X$, with
$\log |X|=O(D)$. Give each $x$ a label $L_x$ and a target label
$L'_x$ in an action of a second group $B$, with complete pair
transporters on occurring labels. Assume $B$ has no section
isomorphic to the supported simple groups just specified. To test
\begin{equation}\label{pu:word}
                         L'_{wx}=bL_x
\end{equation}
one can either solve the problem by intersections in $B$ with $W$
unrestricted, reject, or give a necessary noninvariant ordinary
color comparison in $W$ on a domain of log size $O(D)$. This uses
$2^{O(D)}$ occupied comparisons in $B$, each on a list of log
length at most $C_0\max_{i\in W}w_i$, with $C_0$ independent
of the constant in $\log |X|=O(D)$.
\end{lemma}
\begin{proof}
Fix $x$ and a direction $i$. By Lemma~\ref{gr:shortsupport}
its stabilizer contains the perfect lift of a supported group
on all but $O(1+D/w_i)$ axes, of log index $O(D)$. Use the same
generators at every $x$, namely all conjugates of a fixed noncentral
element in a special linear group on five axes, with paired partners
in form type. Take the element in the perfect lift of that block.
These conjugates generate the directional perfect group, by
simplicity modulo center and perfection. They are described
by bounded frames with retractions, or partners, of total log
count $O(w_i)$.

For each such generator $g$ there is a supported perfect group
$T$ containing it, of log index $O(D)$ in that direction and with
$\log |Tx|=O(w_i)$. In linear type enlarge the stabilizing space
to include the block and its retractions. In the discarded part
enclose the extra vectors and linear forms in a nonsingular
pairing of bounded dimension by completing bases. In form type
supply partners to the projections in the discarded part.
If the stabilizing group uses a quadratic refinement in an even
symplectic space, first shrink its moving summand to be perpendicular
to the prescribed ten-dimensional block, losing bounded dimension
by removing the projections and partners. Adjoin the block with
its own transported split refinement. Its special linear subgroup
belongs to the elementary orthogonal group by perfection. In each
case $T$ contains a subgroup fixing $x$ obtained by deleting
only boundedly many dimensions from $T$. The classical order
formulas, also on the perfect lifts as in
Lemma~\ref{gr:shortsupport}, give the two bounds. The lift of
the small block belongs to the larger perfect lift since the
kernel over the matrices is central and the small lift is perfect.

Use $\Omega=Tx$ and all its translates. The number of translates
is $2^{O(D)}$ since the set stabilizer contains $T$ and the
point stabilizers in the other directions. On tuples
$(\Omega,x_1,x_2,x_3,x_4)$ with $x_j\in\Omega$, repetitions allowed,
color by the $B$-orbit of the multiset of labels on \emph{all}
of $\Omega$ with the four ordered distinguished labels. Obtain
these colors on both sides by the stated occupied comparisons
and intersections with the distinguished matches. The domain and
all pairs of color tests have size $2^{O(D)}$.

Assume the comparisons of colors are invariant and agree.
On $\Omega$, $T$ preserves equality of labels and acts on their
set. Its induced action preserves every orbit on ordered quadruples
of the actual $B$-stabilizer of the local multiset. This follows
from the single simultaneous transporter in each color. Hence
it is contained in the $4$-closure of this permutation group.
The class excluding the simple quotient of $T$ as a section is
closed under subgroups, quotients and extensions, by the
simple-section argument of Lemma~\ref{lem:lists}. It contains
the groups with no $\operatorname{Alt}(25)$ section, since the
supported simple group contains $\operatorname{Alt}(25)$ on
permuted axes for large $d$. By~\cite[Theorem~1.1]{PSV} its
$4$-closure still belongs to the class. Thus $T$ acts trivially
on the labels. In particular $x$ and $gx$ have the same label.
This holds on both sides for every generating element at every
$x$, proving constancy on each $W$-orbit. Intersect the
corresponding label transporters in $B$.
\end{proof}

When a central element $z$ of $W$ is paired with $z^{-1}$ in $B$
and this pair preserves both assignments, the colors descend to
orbits of the central kernel. Indeed replacing every label in
a tuple by the same $z^{-1}$-translate preserves its color.
A nonconstant comparison then remains nonconstant in the
matrix action. We use Lemma~\ref{gr:packet} with $B=EF$,
taking $C_D$ large enough that its shorter lists fit $D$.

\subsubsection{Comparing many rows with a common shift}

We give two details used several times below. First consider
a rectangular table on three sets moved separately by $W,E,F$.
The first set has log size $O(D)$, the second log size at most
$D$. Suppose every pair of last words, indexed by the first two
coordinates, has a complete transporter in $F$. For a prescribed
match of first coordinates impose the last-word correspondences
by a compatible table on the second coordinates in $EF$. This
costs one smaller call, or just a medium comparison when $E=1$.
The resulting $EF$ pair transporters are precisely those needed
on the first set by Lemma~\ref{gr:packet}.

For precision on the second set, if $Z=E\cap F$ write $L_y$
for a last word and suppose $L_{zy}=z^{-1}L_y$ for $z\in Z$,
including the true corrections in the action on words. Take one
row per $Z$-orbit. For representatives $y,y'$ the entry is the
image in $EF$ of the product of the prescribed $E$ arrow and
the $F$ word transporter. Any motion of the orbits can be
adjusted by a paired central element to take $y$ to $y'$.
The displayed identity makes the entry exactly the condition
on all copies, even when some $z$ fixes $y$. This gives the
rectangle law by composition. Thus the smaller call takes
place in the original group over $EF$, without adjoining
central extensions in the recursion. The same convention works
at the first set. The identity holds whenever the table is made
by inverse transport from the physical action. If paired identities
retag auxiliary positions, keep all such copies. An equivariant
test preserves this symmetry, and a change of coordinates
conjugates the symmetry and its corrections together.

Second, suppose row objects have been aligned modulo the separate
shifts of a normal subgroup $P'$ of the current group. The rows
are now moved through $WEF$ and the chosen origins in their
shift classes give an affine equation in
\begin{equation}\label{pu:common}
          B=\bigoplus_y B_y,\qquad A=\operatorname{image}(P')\le B .
\end{equation}
Here $B_y$ is the elementary space of allowed shifts at row $y$,
over the same prime field throughout. It can exceed the image at
$y$ of $P'$. The shift of $P'$ is a homomorphism and its image
is invariant by conjugation. The equation on $B/A$ is genuinely
affine through $WEF$. Once it is solved, correct a witness and
its products with homogeneous generators by solving the linear
equation for a common shift in $A$. Their relative products and
the kernel on shifts give the full preimage.

\topic{Which shifts can be made together?}
For example, suppose $B$ consists of two field coordinates and
$A$ is the diagonal. If the two rows need corrections $u$ and
$v$, the class in $B/A$ records their difference $u-v$. Its
vanishing is exactly the condition for one shift to correct
both rows.

We detail the calculation on $B/A$ in two cases. There are
$2^{O(D)}$ rows, each $B_y$ of polynomial dimension. A subgroup
$F_0\triangleleft F$ of log index $O(D)$ fixes all rows. The
simple constituents on $F_0$ of the duals of the $B_y$ have
the polynomial-dimensional source of the medium calculation.
Products of differences on three disjoint special linear
five-axis blocks kill $A$, on the genuine lifted actions.
For each row we use either of the following situations.
\begin{enumerate}
\item $E$ and $F$ fix the rows. The action on $B_y$ is a
subquotient of a module killed by the same three-block products
for the supported groups fixing $y$, including $E$.
\item The stabilizer of $y$ in $WE$ fixes $B_y$ pointwise.
The separate $E$ stabilizer contains the complementary perfect
groups off boundedly many axes.
\end{enumerate}

The quotient can have large dimension. We seek a linear
functional on the still unchecked space whose translates can be
organized in the rectangle above. Its orbit in the middle
coordinate must fit the recursive length bound. We can afford
a longer orbit in the last coordinate, where we use the medium
algorithm.

Take a nonzero remaining invariant subspace $N\le B/A$,
recentering after each successful test. If a product $Z$ of three
disjoint block differences is nonzero on $N$, it defines a map
$B/A\to B$ since $ZA=0$. Choose $y$ with
$\operatorname{pr}_y ZN\ne0$. Choose perfect supported groups
fixing $y$ and centralizing the blocks, using
Lemma~\ref{gr:shortsupport} in $W$ and deleting the additional
bounded frames and their retractions. In $E$ only boundedly many
axes are removed. In the second case pull back the dual of the
nonzero projected space. In the first case first take on that
dual a longest nonzero product of disjoint block differences,
allowing the empty product, and pull back its image. The length
is at most two. The image is fixed by the complementary perfect
groups, since every further disjoint difference kills it and
such blocks generate the complementary groups by normal
generation. If no $Z$ is nonzero on $N$, three differences kill
$N^*$ as well, by taking inverses. Use the longest product on
$N^*$ directly. These searches enumerate bounded frames and
block elements, at cost $2^{O(D)}$ times polynomial linear algebra.

In all cases we have a nonzero $F_0$-invariant space of readings
on $N$ fixed by perfect groups $W_2,E_2$ with
\begin{equation}\label{pu:indices}
     \log[W:W_2]=O(D),\qquad
     \log[E:E_2]=O\left(\sum_{i\in E}w_i\right)\le D .
\end{equation}
The last constant is independent of $C_D$. Take a simple
$F_0$-submodule and use the medium calculation to choose a
nonzero linear functional $\lambda$ with $F$-orbit of size
$2^{O(M)}$, including the index of $F_0$. Its source follows
by the coordinate filtration on $F_0$, since the dual of $N$
is a subquotient of the dual of $B$. One can transfer a
constituent by solving linear intertwining equations.

On $W/W_2$, $E/E_2$ and $F/F_\lambda$ use the scalar
$\lambda((w e f)^{-1}\cdot v)$ for coset representatives, with
the actual inverse affine action on a candidate $v$. On $W_2$
and $E_2$ the offset of this reading vanishes, being additive
on a perfect group. The transition on the last word is therefore
the $F$ action with the known additive corrections in the
stabilizer of the linear reading. A medium named comparison on
the graph of that scalar word gives each last-word transporter.
The rectangular calculation now applies. An exact success lowers
the dimension of $N$ by at least one since the readings include
$\lambda$. All tests together use $2^{O(D)}$ smaller calls.
In particular the possibly $2^{O(M)}$ last positions are never
used as separate indices of smaller calls.

\subsubsection{An occupied list with all translations available}

In the first split of an occupied list one can encounter an affine
space $V$ over a prime field. Its linear module is a quotient of
a simple elementary central grade of $P$ and all translations
are present at entry. Give the occupied points distinct positive
integer weights or repeated positive weights as prescribed,
using zero off the list. Several statistics, such as a count
and a total multiplicity, may be used as vector entries. The
list contains at most $2^D$ points. We show how to avoid sending
a list of their pairwise differences to a smaller recursion.

For a displacement $r$ we can correlate the weights at $x$ and
$x+r$. Summing over all $x$ forgets the location of the pair.
We keep part of this information by summing separately at each
value of $\alpha x$. The lemma explains what can still move if
all these more detailed correlations are invariant.

\begin{lemma}\label{pu:correlation}
Let $f:V\to\mathbb R^b$ and let $H$ act affinely on $V$ and
by permutations of the $b$ coordinates. For a nonempty collection
of linear maps $\alpha:V\to U_\alpha$ use the tables
\[
 C_f^\alpha(u)_{r,i,j}=
       \sum_{\alpha x=u} f_i(x+r) f_j(x).
\]
Suppose $C_{hf}^\alpha=C_f^\alpha$ for all $h\in H$ and all
these maps, with $hf$ defined by transporting arguments and
entries. Suppose for every generator $g$ in a generating set
of the linear image some $\ker\alpha$ is contained in
$\ker(g-1)$. Then $H'$ fixes $f$.
\end{lemma}
\begin{proof}
Write $\widehat f(\chi)=\sum_x\overline{\chi(x)} f(x)$, adding
characters by multiplication. Fourier transformation in $u,r$
at $\eta,\chi$ gives
\[
             \widehat f(\chi)\widehat f(\chi-\alpha^*\eta)^* ,
\]
by putting $y=x+r$ in the sum. At $\eta=0$ we get identical
Fourier supports and on the support a unique ratio of modulus one,
$\widehat{hf}(\chi)=r_h(\chi)\widehat f(\chi)$. The other
coefficients show that $r_h$ agrees at any two supported points
whose difference lies in $\operatorname{im}\alpha^*$. The
support is invariant under the linear image, since the affine
action permutes frequencies with phases and permutes coordinates.
For each indicated generator $\chi-g^*\chi$ vanishes on the
given kernel and so belongs to $\operatorname{im}\alpha^*$.
Consequently $r_h$ is invariant under the linear image, and
composition gives $r_{hk}(\chi)=r_h(\chi)r_k(\chi)$. The ratios
are trivial on $H'$. Apply Fourier inversion.
\end{proof}

The lemma will only be used to prove correctness. The algorithm
here forms sparse tables with integer entries. We recall the
module information from Proposition~\ref{gr:extract}. Each chief
grade of the invariant central series of $P$ is isotypic on the
perfect high product. By the separate filtration from the
residual's row flags, each nontrivial type occurs in a Hom
space between natural, dual or trivial grades.
Thus at most two high directions are active,
and three disjoint five-axis block differences annihilate the
module. If two directions act, two disjoint differences in
one direction suffice. Indeed the action on a Hom space uses
one argument on each side and a natural or dual argument
uses at most one disjoint block. The assertions pass to
subquotients and duals. We use the same facts for restrictions
of these modules, without asserting isotypy after arbitrary
restriction.

Discard inactive high directions. Their pure lifts act by
translations and can be corrected to fix $V$ by the translations
available at entry. Equivalently the stable derived subgroup
of the preimage of the omitted perfect product with other
coordinates trivial acts trivially and still covers that product.
Restore it after the restricted comparison. If the active log
order is at most $9S/10$, one smaller occupied comparison suffices.
Otherwise use the split $W,E$ above with at most two active
directions. The current group on the torsor has quotient $WEF$
by a group acting by translations with image $T\le V$.
Initially $T=V$. Use the current $T$ after each restriction.

\topic{Individual row classes.}
We will form objects above positions moved by $W$ alone.
Translations $T$ shift the value coordinate in each object by
a linear image of $T$. After inverse transport to a common
base in a position orbit, suppose the position stabilizer in $W$
fixes the occurring objects modulo $T$ and that their individual
class transporters in $EF$ are known. The transition from lifts
$w_x$ to $w_{wx}$ differs from the $EF$ action on these classes
only by $w_{wx}^{-1}ww_x$, which therefore has no effect.

Use Lemma~\ref{gr:packet} with these class labels. On exact success
retain all translations in $T$ and intersect over the position
orbits. A row class at $x$ is a torsor for $T/B_x^0$, where
$B_x^0$ is its period subgroup in $T$. With the aligned target
as origin, the motion of these torsors gives the first case of
\eqref{pu:common}, with $B_x=T/B_x^0$ and $A$ the simultaneous
image of $T$. Indeed $T$ is invariant for the current linear
action and $B_x^0$ is invariant for the separate stabilizers.
The three-block assertion follows from that on $V$, and the
medium constituents come from that one grade. We thus impose
one common shift. To compute a period or an offset, choose
a nonzero entry, try each listed image with the same unaffected
coordinates, and test the whole object under the proposed
value shift. Take the full linear inverse images in $T$. These
are the fibers of the valid shifts, whose union is a coset
when nonempty. For an empty object all shifts are periods.

\topic{Frames and difference coordinates.}
For each direction in $W$ use a fixed noncentral block element
$g_1$ and all its conjugates as in Lemma~\ref{gr:packet}.
Mark its frame by the coset of the complementary perfect group
$W_0$ including the untouched directions. Put $\alpha=g_1-1$
acting on $V$. These are $2^{O(D)}$ marked maps. Under an
affine motion with linear part $h$ and offset $t$, a value
$u=\alpha x$ goes to $hu+\alpha't$ for
$\alpha'=h\alpha h^{-1}$. We also use compositions of two
such maps at two marked frames.

Here are precise entry computations. To transport a difference
linearly, represent it by a coset $xN$ in the original elementary
layer numerator, $N$ the preimage of the killed subspace.
For a target $yN$ the condition on $a$ is
$a x a^{-1}\in yN$. In the product of two copies intersect
the group of pairs $(a,b)$ with $a$ in the current group and
$b\in aN$ with the coset $(1,y^{-1})\operatorname{Diag}(J)(1,x)$,
where $J$ is the current group. Take this intersection in the
original pure group squared, since $x,y$ and $N$ need not lie
in $J$. The pairs form a subgroup as $N$ is normalized by $J$.

On the second coset $b=y^{-1}a x$, and $b\in aN$ is equivalent
to $y^{-1}a x a^{-1}\in N$. Projection therefore gives exactly
the required condition. Constant tuples use
intersections. For a prescribed value coordinate $v=\theta x$
at fixed frames, the linear motions of the complementary group
commute with $\theta$. Enlarge their preimage by the original
full translation subgroup. Correct each generator to stabilize
$v$ by solving its linear shift equation, adjoining the kernel
on $\theta V$, and do the same for a prescribed image.
Intersect back with the current group. Thus the auxiliary
translations do not reenter the current solution after $T$
has shrunk. Throughout the subsequent tuple and finer-label tests
an enlargement is local to the proposed arrow. Intersect its
answer with the current lifted coset before projecting or merging,
and retain the kernel in each preimage.

For the relevant raw differences or constant tuples of differences
collect the distinct occurring tuples over the indicated frames,
with tags for their roles. This list is transported linearly
and has log length $O(D)$. In each orbit with stabilizer $H$
in $W\times EF$, use the dominant projection argument of
Proposition~\ref{gr:discount}. Namely project the list to the
cosets of the projection of $H$ in each $W$ factor. A
noninvariant projection gives a direct test. Otherwise these
indices have logarithm $O(D)$. If a pure intersection misses
the supplied large supported group, prescribe an occurring tuple
image and use its exact transporter. This gives log index
$\Omega(s_i)$ in a dominant matrix direction, by the normality
argument there with $F$ included. The image costs $O(D)$ bits.
Otherwise $\log[W:H\cap W]=O(D)$.

Use the surjection
\[
        X_0\times Y_0\longrightarrow (W\times EF)/H,\qquad
        X_0=W/(H\cap W),\quad Y_0=EF/(H\cap EF).
\]
It is injective on each row. All rows are explicit, and only
the occurring columns need to be found. At row $w(H\cap W)$,
a tuple represented by $(w',b')$ occurs if $(w^{-1}w',t)\in H$
for some $t$. Its column is $b't^{-1}(H\cap EF)$, independent
of that choice. Use every joint position of a row and the
required frames. Refine each orbit of these positions to cosets
of a supported perfect subgroup of its stabilizer, retaining all
copies. Lemma~\ref{gr:shortsupport} and deleting the bounded frames
give log index $O(D)$. Complementary groups can be taken off the
frames by also removing their projections and partners.

The next two cases differ in how many times we take correlations.
When one direction lies in $E$, a single
difference operator in $W$ already has image fixed by the
complementary support in $W$. With all active directions in
$W$ we may need two operators to reach this point.

\topic{Two unequal orders.}
If $E\ne1$ there are just two active directions and $W$ acts
on only one argument of the Hom space. Use the differences
$r$ of supported points. In one covered difference orbit write
$r(x,y)$ for the difference at row $x$, column $y$. For each
frame and row use the multiset
\begin{equation}\label{pu:contract}
   \left\{\!\left\{\left(\alpha z,\ f(z),\
         (f(z+r(x,y)))_{y\in Y_0}\right):
                         z\in\operatorname{supp} f\right\}\!\right\}.
\end{equation}
For a fixed $z$ the last word has at most $|\operatorname{supp} f|$
nonzero positions, by row injectivity. Compare such words by
smaller occupied calls, and impose also the value and weight
conditions by intersection. With these complete entries the
multiset is another smaller occupied call on the original length,
in the actual preimage of $EF$. Projecting its answer gives the
class transporter modulo $T$. The calls on the words have finished
before the multiset call starts.

The supported stabilizer of this joint position fixes the
difference columns and acts trivially on $\alpha V$, by the
two-block assertion in $W$. Modulo $\alpha T$ its offset is
additive on a perfect group, hence zero. It therefore fixes
each row class on either side. Apply the row calculation with
one common shift. The tests are necessary for a match of $f$.
They imply equality after transport of all the tables
$C_f^\alpha$, by multiplying the two weights and summing at
fixed $\alpha z$ for each column. Differences absent from the
support give zero. We have required no common matching of the
individual occurrences of $z$ across different rows.

\topic{Only dominant directions.}
When $E=1$ write $f_\alpha(u)_r=C_f^\alpha(u)_r$, suppressing
the weight indices. The complementary group $W_0$ need not
act trivially on $\alpha V$. In each of its directions take
second frames of the same kind, for generators $g_2$ of $W_0$
including their conjugates. Use all joint translates. Set
$\beta=g_2-1$ on $\alpha V$ and form
\[
 C_{f_\alpha}^\beta(v)_{r_2,r,r'}=
       \sum_{\beta u=v} f_\alpha(u+r_2)_r f_\alpha(u)_{r'} .
\]
Include zero operators if induced by a generator.

There are at most the fourth power of the original length
many occupied scalar positions per pair of frames for scalar
weights, and only a constant extra factor for a bounded number
of weight coordinates. Cover the raw tuples $(r_2,r,r')$ as
above. At each pair of frames and tuple row take the entire
sparse word on the columns and $v$, whose offset in the
destination frame is $\beta'\alpha't$. The complementary
stabilizer fixes $\beta\alpha V$ by the three-block assertion,
so perfection again fixes the class modulo $T$. Compare each
pair of words in the actual preimage of $F$ by medium occupied
comparison, using the prescribed value and linear difference
tests. Project to $F$ and impose one common shift as above.
These longer lists are used only in medium or direct calculations.

After success translate by the witness, keeping the current
group and its current translation image. For each first frame
the preimage over $W_0$ with medium coordinate trivial preserves
the second tables of both assignments. On $\alpha V$ its linear
image is generated by the indicated $g_2$ actions. Apply
Lemma~\ref{pu:correlation} with the difference $r$ among the
permuted vector coordinates. The derived group fixes each
first table and still covers $W_0$. Thus the frame stabilizer
fixes the class of the first table modulo the current translations.
Use the row calculation again on the first frames, comparing
the sparse words on $(u,r)$ by medium occupied comparisons
and imposing one common shift.

In either case all first tables have now been aligned. For
the preimage over $W$ with $EF$ coordinate trivial,
Lemma~\ref{pu:correlation} shows that its derived group fixes
both original assignments and covers $W$. Thus one comparison
of the \emph{original} lists in the actual preimage of $EF$
suffices. Restore this derived group and the preceding twists.
This proves the affine list reduction. Its smaller calls, including
all pair preparations, number $2^{O(D)}$ and each respects $D$.

\subsubsection{The scalar calculation when the large factors move rows}
\label{pu:phase}

So far translations have moved the values in a row. A translation
may also move the row at which we are to read the value.
We first reduce the values to scalar functions and solve the
case in which the kernel fixes their positions. Then we transform
the functions along a translation orbit. Translations will fix
the resulting frequencies and affect the coefficients by phases,
bringing us back to the case just solved.

Here the current group $J$ still has the full active projection,
and $J/P'=WEF$ with $P'=J\cap P$, in the current product coordinates.
A set of $2^{O(D)}$ rows may have additional marks. On the
original rows $P'$ acts trivially or by a subgroup of a regular
elementary translation group, diagonally on tuples if required.
On the translation space at most one direction of $W$ acts,
through copies of its natural module or dual over the prime field.
The low preimage with all high coordinates trivial has row log
order $O(D)$. Let $F_0$ be the projection to $F$ of its pointwise
row kernel. This is normal in $F$ of log index $O(D)$.
The $E$ directions have lifts fixing the original rows with
other coordinates trivial. Indeed if they are linearly inactive
their pure preimage acts there only by translations and its
stable derived subgroup suffices. This assertion and the bound
on the low movement persist at every full-projection restriction.

\topic{From affine values to scalar entries.}
Suppose that at each row $x$ we have an affine value in a
quotient of a central grade of $P$, with the affine transitions
induced by the actual maps. In the current unchecked subspace
at a row with positive dimension take a nonzero space of linear
functionals as follows. In the $W$ projection of the stabilizer
with other coordinates trivial take a supported perfect subgroup
of log index $O(D)$ by Lemma~\ref{gr:shortsupport}. Include all
$E$. The action is well defined on the dual since $P'$ acts
trivially on the linear part. Take a longest nonzero product of
disjoint block differences there. Its length is at most two by
the Hom assertion. Its image is fixed by complementary perfect
groups $W_1,E_1$ with the bounds of~\eqref{pu:indices}. The
image is $F_0$-invariant. On a simple constituent in the socle
choose a functional with $F_0$-orbit size $2^{O(M)}$ by the
medium calculation on the indicated conjugation section.

Mark $x$ by the identity cosets of $W_1,E_1,F_0$ and put this
orbit of functionals over the marked position as its alphabet.
Use every translate, retaining repeated physical rows. Thus the
bases, meaning the positions including their marks, number
$2^{O(D)}$. The pointwise lifts defining $F_0$ fix every base.
Any lift with $F$ coordinate trivial fixing a base fixes its
letters. Both assertions follow at the starting base by construction
and elsewhere by conjugation. The scalar entries are evaluations
of the functionals, with transported letters and additive
corrections from the actual affine offsets. An exact match of
these scalar entries allows recentering at the matched values
and replacing each fiber by the common kernel of its tested
functionals. This decreases the total unchecked dimension, so
there are at most $2^{O(D)}$ repetitions. For ordinary colors
one may instead start with their bits and zero correction.
Additional tags moved by $W$ alone of log count $O(D)$ can be
included in the bases.

\topic{When the kernel fixes the bases.}
Write $\Lambda_y$ for the letters at base $y$. Scalar entries in
$\F_s$, for $s$ prime, are transported by
\[
      (h f)(h y,h\lambda)=f(y,\lambda)+c_h(y,\lambda).
\]
Only the cocycle law for $c_h$ is needed. Assume $P'$ fixes the
bases and that the separate $E$ stabilizer of each base contains
the complementary groups off bounded frames. For the preimage
$L_y$ of $(WE)_y$ with $F$ coordinate trivial put
\[
                B_y=\{c_h(y,\cdot):h\in L_y\}
                         \le \F_s^{\Lambda_y}.
\]
Indeed $L_y$ fixes all these letters. Its shifts form an elementary
quotient of polynomial dimension since the source has log order
$O(d^2)$. Conjugation transports these spaces and the high
stabilizer fixes $B_y$ pointwise. Compare the entry functions
modulo $B_y$. Their class action is through $WEF$ since
$P'\le L_y$ at every base, and the high stabilizer fixes the
classes at its base.

For each orbit use the surjective parametrization by
\[
                  W/W_y\times E/E_y\times F/F_y
\]
with separate stabilizers at the reference base. Pull each class
back to that base by the inverse affine map of the representatives.
A transition now acts on the class only by the $F_y$ correction
$f_{t'}^{-1} f f_t$ for the last-coordinate move $t\mapsto t'$.
The other corrections belong to the high stabilizer. To obtain
a class transporter in $F_y$, let $B_0$ be its preimage with
high coordinates trivial. Allow independent translations by
$B_y$ together with $B_0$. The resulting semidirect product
is an image of
\[
                 \{(l b,b): l\in L_y,\ b\in B_0\},
\]
since $B_0$ normalizes $L_y$ and transports its shift homomorphism.

This is a medium quotient of a bounded power of the original
cover. Compare the graphs of the entry functions on
$\Lambda_y\times\F_s$ by the medium named comparison and
project to $F_y$. The complete $F$ comparison of a last word
now uses a medium compatible table. The rectangular calculation
after Lemma~\ref{gr:packet} imposes the class conditions, since
the second factor has log length at most $D$ by the bounded
frames in $E$. Intersect over the orbits.

After alignment modulo these classes use \eqref{pu:common}
with the $B_y$ just defined and the common shifts of $P'$.
The latter image is an elementary conjugation quotient of $P'$.
The three-block assertion holds by filtering the subgroup by
the original central series. Indeed for a product of disjoint
perfect blocks the product of their augmentation ideals is
idempotent. Each ideal equals its square by perfection, and
the ideals commute. Hence annihilation of all successive grades
implies annihilation of the whole quotient, on which the block
actions descend. The $F_0$-source of a term $B_y$ is its shift
quotient with the actual pointwise lifts, as in the two-copy
description above. This verifies the second case of the common
shift calculation. In particular the large individual alphabets
give no factor in the number of smaller recursive calls.

\topic{One translation step.}
For the general case form the $P'$-orbits of the marked bases
before further restrictions. On one such orbit let $U$ be the
actual translation group, an elementary abelian $p$-group.
Then $\log |U|=O(D)$. Identify the alphabets along this orbit
by translation lifts. This identification is canonical since
the point kernel in $P'$ fixes the entire orbit and all its
letters. The remaining group maps translation orbits by affine
maps and the identified letters by a common permutation on
each orbit. Take the supported perfect lifts in the stabilizer
of a chosen base, with $F$ coordinate trivial, as before.
They fix all identified letters. Their action on $U$ is by
conjugation, independent of the choice of lifts.

At one letter the scalar shifts of the orbit point kernel in
$P'$ form a space $L_0$ of functions on $U$. It is invariant
under translations and these supports. Conjugation of a shift
just permutes its entries, even with the original affine
corrections. This is an elementary quotient of that point
kernel, so three disjoint block differences kill it by the
same filtration. The assertion is simultaneous for all letters.

Why take differences before transforming? Two lifts of a
translation can give different additive corrections at the same
letter. Their discrepancy comes from the point kernel. In
matching characteristic we first look for operators killing
its space $L_0$ of corrections. We recover what these operators
miss by descending in degree after the first comparison.

Suppose first $s=p$. On the moving supported summand choose
disjoint pairs of axes, in form type on one hyperbolic half
with the paired actions on their partners. Hereafter restrict
the support to the perfect elementary group fixing all discarded
directions pointwise, including unused pairs, spare axes and any
anisotropic part. Only boundedly many further dimensions are
lost, at log index $O(w_i)$ in direction $i$. Use on each pair $e$ the
norm-one torus of order $q+1$ in $\operatorname{SL}_2(q)$,
where $q$ is the matrix field size. The supported group acts
on $U$ through a submodule of copies of the natural, dual and
trivial modules. Indeed $U$ is invariant under the projected
group by normality and the full projection, and this description
follows by deleting the supported complement on the original
translation space. Averaging over the tori gives
\[
                  U=U_0\oplus\bigoplus_e U_e ,
\]
where $U_0$ is fixed by the support and $U_e$ is the difference
space of the torus on $e$. It is fixed off that pair.
On the original natural and dual spaces the torus generator
has no fixed vector on its pair and fixes all others. These
identities restrict to $U$. If there is no moving support
take $U=U_0$.

Write $\partial_v=T_v-1$ for the difference of the translation
operator on functions. Six differences from distinct pairs kill
$L_0$. Indeed for $v=b u-u$ in a pair, with torus generator $b$,
\[
       \partial_v=((b-1)T_u-T_u(b-1))\, b^{-1}T_{-u}.
\]
Every $v\in U_e$ has this form. Across different pairs the
operators commute. In expanding six factors at least three
differences $b-1$ are on the same side of their translations.
Group those differences on that side before the trailing
factors. They kill $L_0$ since the three pairs can be enclosed
in disjoint five-axis blocks with spare axes. All other operators
preserve $L_0$.

Use a prime-field basis adapted to the decomposition. Take as
the first tests every product of six basis differences from
distinct pairs. The lower tests are the basis monomials
\[
                    \prod_v\partial_v^{a_v},\qquad 0\le a_v<p,
\]
using fewer than six pairs besides $U_0$, in decreasing total
degree down to zero. Use all translates of each list, keeping
the operators with their directions, and retain these lists under
subsequent restrictions. There are at most $|U|$ original
monomials. Each indicated operator is fixed by complementary
supports off a bounded number of extra axes, even when the
total degree is large. Thus its orbit has log size $O(D)$.
Indeed the $W$ index has this bound, the separate $E$ index
still uses only the previous bounded frames, and the pointwise
low lifts fix the geometry. Translations do not change a
direction. Adding a frequency costs at most $\log |U|$ more
bits, with no increase in the $E$ index since $E$ acts trivially
on $U$. Hence there are $2^{O(D)}$ decorated bases in all.
These bounds also apply to the case $s\ne p$, in which only
the identity operator is used.

For a first operator apply it to the entry functions and to
their additive corrections. On each letter the correction now
vanishes on the translation point kernel. Thus the correction
$a_t$ of a translation $t$ is well defined on its orbit.
For $s\ne p$ instead use the Sylow $p$-subgroup of $P'$,
which still covers the translations. Its point kernel has
zero shift in characteristic $s$ and this Sylow subgroup is
characteristic by nilpotence. In either case fix an origin $o$
and add the function $B(o+t)=-a_t(o)$ to both tables at that
letter and operator. The cocycle rule gives
$a_t(x)+B(x+t)-B(x)=0$. After this change conjugating translations
shows that all remaining corrections are constant on each
identified letter along the orbit.

At this point a change of origin and a scalar correction
have separate effects on a Fourier coefficient. Both multiply it
by roots of unity. We can therefore compare the coefficient
modulo these roots first, and then account for the actual
multipliers on all nonzero coefficients.

Take the complex exponential of each scalar in $\F_s$ using a
primitive $s$th root of unity and Fourier transform on $U$.
The affine transition permutes frequencies by the dual action
and multiplies each coefficient by a known $s$th root from
the constant correction and a $p$th root from translation of
the origin. First compare the orbit names of coefficients under
these roots, including a separate zero, by ordinary bits with
zero shift. Then on the aligned nonzero set compare the exponents
from fixed representatives of the orbits. These are unique
modulo $p$ for $p=s$ and have unique components modulo $p,s$
otherwise. Their shifts are the actual phase corrections, which
compose by the transformation law. All these comparisons are
of the preceding terminal kind. Their bases record the old
orbit, operator and frequency, and the letters remain above
the base. A lift with medium coordinate trivial fixing such
a base can be adjusted by an old translation to fix a chosen
old point, so fixes the identified letters. Also $P'$ fixes
every new base. The cyclotomic computations are exact with
conductor at most $ps=2^{O(d)}$ since the primes divide
permutation cover orders. Sums have at most $|U|$ terms.
There are $2^{O(M)}$ occurrences altogether, so $O(M)$ bits
suffice for the distinct names. Process each bit on all the
letters together.

Fourier inversion makes these tests exact for the first
operators, completing the calculation when $s\ne p$. Otherwise
translate by the witness and recenter at the matched target.
The remaining discrepancies and homogeneous corrections are
annihilated by the first operators. At degree $j$ in the lower
tests all monomials of degree $j+1$ already vanish on them.
An omitted monomial contains a first operator. The group algebra
of $U$ in characteristic $p$ is the truncated polynomial algebra
on the basis differences, with their $p$th powers zero, by
expanding a basis of translations and comparing dimensions.
Thus the whole $(j+1)$st power of its augmentation ideal vanishes
there. The degree $j$ readings and their corrections are constant
on the orbit. Compare these by the terminal calculation and
recenter. The empty monomial finally gives equality. Each child
of this calculation uses the original translation orbits, fixed
by the old $P'$ and hence by its later subgroups. There is
no second translation step. The total number of smaller calls
is $2^{O(D)}$, since their indices count the decorated bases,
degrees and successive dimensions, and never the individual
letters in a large alphabet.

\subsubsection{The two recursions}

An occupied list tells us which objects are present, and a
compatible table specifies allowed maps at prescribed row pairs.
We pass from the list to a table by grouping the objects into
families and comparing two entire families for each proposed
match. In the reverse direction we shall extract labels from
the table. We must still check the assignment of these labels
to the rows whenever we replace them by coarser ones.

\begin{proposition}\label{pu:step}
On a pure input the named, compatible and occupied comparisons
reduce to the operations specified at the start of
Section~\ref{pu:sec}. Apart from the recursive calls and choices
of images, each visit takes $2^{O(M)}$ work at the relative price.
The continuations are proper projected restarts, the length
splits below, $2^{O(D)}$ calls smaller in order with log length
at most $D$, and the calls of Proposition~\ref{gr:discount}
on the original list length or less when its split has no
dominant factor. The procedure returns the full cosets with
lifts, subject to the accounting of Section~\ref{gr:account}.
\end{proposition}
\begin{proof}
Translate an entering coset by a representative. Throughout, a
comparison made for one possible row arrow must be completed on
that arrow. A necessary restriction local to that call cannot
be imposed on every solution of its parent.

\topic{Implicit labels.}
Intersect each entry of a compatible table with the current
group and its mandatory row arrow. Reject an isolated row on
either side. In the bipartite graph of nonempty entries every
component is complete by the rectangle property. In one component
take a reference entry $tH$ at $(i,j)$. Choose representatives
$t_k$ at $(k,j)$ and $s_l$ at $(i,l)$. Then the entry at
$(k,l)$ is exactly $s_l H t^{-1} t_k$. Inclusion in the entry
is the rectangle law. Conversely for $u$ in it,
$u t_k^{-1}t$ belongs to the entry at $(i,l)$, which equals
$s_l H$ by the same law applied in both directions. Thus the
source labels $t_k^{-1}tH$ and target labels $s_lH$, tagged
by the component, have exactly the given transporters. Same-side
transporters are given by the same coset model. Because of the
mandatory arrows a match of the lists is a match of the rows.
We will use the labels also with coarser equivalences, where
the row arrows must be kept separately.

\topic{Occupied lists.}
Combine repetitions, check lengths and compare the occupied
$P$-orbit names first. At each name include both the count of
distinct original objects above it and their total weight.
One may encode these positive statistics as colors. The pair
arrows are the images of the original pair transporters modulo
$P$, since one correction in $P$ suffices for a single name.
Use Proposition~\ref{gr:discount}. If there is only one occupied
name after alignment, descend the invariant elementary
central series
\[
                   P=P_0\ge P_1\ge\cdots\ge P_h=1
\]
obtained from the chief series of the original extracted group
as in Proposition~\ref{gr:extract}.

While there is one occupied parent modulo $P_i$, the stabilizer
contains $P_i$. The set of all its children modulo $P_{i+1}$
is a torsor for $P_i/P_{i+1}$ divided by the stabilizer of
one child. This stabilizer is a subspace independent of the
choice of origin. Coordinates of occupied children and affine
offsets of generators are found by transporting the origin to
the desired child in $P_i$ and reading the quotient. This uses
the original pair cosets multiplied by $P_{i+1}$ and intersections.
The linear part is conjugation and every element of the current
intersection with $P$ acts by translations by centrality.
A sole child on each side uses just its prescribed transporter.
At the first split use the affine list calculation above on
all occupied children with their two statistics. Here all
translations are available at entry. If there is never a split,
there is just one original occupied position.

After either split the distinct aligned names are permuted by
the actual remaining group. On an orbit of $r$ names with $a$
original children each, compare the lists of children for each
prescribed name match, keeping the name arrow in the answer.
For $a=1$ this is just an entry, and for $r=1$ just one list
call. Otherwise there are $O(r^2)$ calls of length $a$ including
self comparisons. The answers form a compatible table on $r$
names, since two comparisons compose through the \emph{entire}
intermediate list. Solve this table when $r>1$. Intersect the
results over orbits in the same entering group. The sum of $ra$
is the original length, and every list call after the split
is strictly shorter. A compatible call of unchanged length
when $a=1$ uses the row procedure next, without conversion
back to an occupied problem of that length.

\topic{Compatible tables.}
For one row use its entry. On intransitive rows solve on the
individual orbits and intersect. In a transitive imprimitive
action with $b$ blocks of size $a$ compare the rows of each
block with each possible image block in the prescribed coset
of its stabilizer. The complete answers form a compatible table
on $b$ rows by composition through the middle block. Thus this
uses $O(b^2)$ calls on $a$ rows and one on $b$ rows.

Consider a primitive action on $X$, using the actual extraction
for this visit. We use only the elementary structural argument
preceding and in Lemma~\ref{mx:translation}, independent of any
mixed comparison. If $P$ moves the rows, its image is regular
elementary abelian. There is just one high direction $a$ acting
nontrivially on its translation space, by a sum of copies of
the natural module or dual, and the row image of $K$ has log
order $O(D)$. If $P$ fixes $X$, either only $F$ moves rows or
a single high direction moves rows and $F$ fixes them. Indeed
a nontrivial perfect directional image is normal and transitive
and has order larger than $|X|$. Its centralizer is semiregular,
so no commuting normal subgroup can also be transitive.
Keep this model through full-projection restrictions within
this visit, without assuming the subgroup is still primitive.

\topic{Assigning coarse labels to the rows.}
With the implicit labels above compare the multisets of their
$P$-orbit names by Proposition~\ref{gr:discount}. If $P$ fixes
$X$, a match of two names already forces the row arrow, since
a correction in $P$ cannot change it. Thus the assignment at
this level is exact. Otherwise we still have the whole $P$.
After alignment the two assignments are surjections $u,u':X\to Y$
to the same permuted set of coarse names, of size at most $|X|$.

The difficulty now is that a direction may move the names
while leaving the rows fixed. We isolate one such action by
projecting the names. Even a necessary condition suffices if
it forces a proper projected restart.

Suppose some high direction $j\ne a$ moves $Y$. Divide $Y$
by the action of all the other high factors and $F$, obtaining
$Y_j$. The action $\sigma$ of $j$ on $Y_j$ is nontrivial.
Otherwise it centralizes a transitive action within each removed
orbit, giving image order at most $|Y|$ there, impossible for
a nontrivial image of that perfect factor. The action descends
to $C_j$ since its central kernel belongs to $F$. The row
movement and this action of $C_j$ are independent. The pure
preimage of $j$ acts on $X$ by translations, so its stable
derived subgroup fixes $X$ and covers $j$. Likewise every
other direction except $a,j$ can be restored by a subgroup
fixing both $X$ and $Y_j$. Work on $a,j$ and the low kernel.
An exact match of the projected assignments cannot retain the
full high product, since its homogeneous group would contain
such lifts of $j$ and the assignment is onto.

If $s_a+s_j\le9S/10$ use one smaller compatible comparison on
$X$, with both the row and label arrows. If both $s_a,s_j\ge S/10$
use the scalar calculation on the incidence color of
$X\times Y_j$, with both directions in $W$. Its hypotheses hold
with diagonal translations on the first coordinate and a mark
moved by $j$ on the second. In the remaining cases one direction
has log order greater than $4S/5$ and the other less than $S/10$.

If $j$ is larger, label each element of $Y_j$ by its nonempty
inverse image in $X$. The labels are pairwise distinct. Their
pair transporters in the preimage with $j$ trivial use smaller
named comparisons on $X$. Apply Lemma~\ref{gr:packet} on $Y_j$
with that preimage acting on labels. Its sections exclude the
large supports of $j$ by the gap and the medium exclusion.
All its further occupied calls are smaller in order. Since
$\sigma$ moves some label, the constant case is impossible.

If $a$ is larger, write $v,v'$ for the projections of $u,u'$ to
$Y_j$. Test the equality partitions on $X^2$ and the orbit
colors of $(v(x_1),\ldots,v(x_4))$ under $\sigma(C_j)$ on
$X^4$, with the analogous target colors. These are scalar
comparisons on $a$ alone with the low preimage, since $j$
does not affect either test. The row image used here is obtained
with $j$ trivial by taking the derived lifts just described.

After success and translation the partitions coincide and the
two assignments differ by a known permutation $\rho$ of $Y_j$,
say $v'=\rho v$. The homogeneous action $B$ on the rows induces
$\psi(B)$ on the classes via $v$. Surjectivity and the quadruple
colors put $\psi(B)$ in the $4$-closure of $\sigma(C_j)$.
By~\cite[Theorem~1.1]{PSV} as above it has no section isomorphic
to the simple quotient of $C_a$. Thus $\log|\psi(B)|=O(D)$.
Indeed in the preimage recording also the $C_a$ coordinate,
the image of its kernel on these classes has log order $O(D)$
by the row bound on $K$. Modulo that image the remaining group
is a quotient of $C_a$ without its simple section and hence
trivial. Enumerate $\psi(B)$ and impose
\[
                         \sigma(c_j)=\rho\,\psi(b)
\]
by prescribing the two permutations for each choice, with
full preimages. These are pointwise transporter calculations.
Merge the successes. As observed above this gives a proper high
restriction or rejection.

If no such $j$ exists, impose the original assignment with just
$a$ and the low kernel, restoring the omitted directions as above.
Use a smaller compatible call on $X$ if $s_a\le9S/10$.
Otherwise apply the scalar calculation on the incidence color
of $X\times Y$. For each orbit of $Y$ use its product cover by
the separate perfect and medium orbits of a reference label.
Keep all copies. The perfect coordinate is an extra base mark
and the medium coordinate an alphabet letter, with their
separate actions and zero corrections. This is the required
scalar input. Thus the coarse assignment is imposed in all cases.

\topic{Refining the assignment.}
Suppose the $P_i$-orbit labels have been assigned on all rows.
Above the assigned label at $x$ the finer labels form a torsor
for $V/B_x$, where $V=P_i/P_{i+1}$ and $B_x$ is the stabilizer
of any one finer label modulo $P_{i+1}$. The label origins may
be chosen separately at each row. The linear transports are the
conjugation maps on $V$. The offsets come from the original
$P_i$ correcting the image of one origin to the next. This
calculation is on one label only, even if the correcting element
does not preserve the row or the assignment. The current group
need not contain $P_i$.

Retain the directions active on $V$ and any one moving the
rows, meaning the action on the translation space in the affine
case. There are at most three. For the pure preimage of the
omitted directions the row action is trivial or by translations,
and the kernel on rows acts by translations on the fibers.
Thus its image here is soluble. Its stable derived subgroup
fixes everything under comparison and covers the omitted
product. Restore it at the end. When the retained log order
is at most $9S/10$, use one smaller compatible comparison on $X$,
with the entries given by the original finer label arrows and
the prescribed row movement. Otherwise split into $W,E$ as above.

If a row mover belongs to $W$, use the scalar calculation
of Section~\ref{pu:phase}. The row movement bound for the
low preimage follows from Lemma~\ref{mx:translation}, and
the other hypotheses follow from the grade description and
the trivial or translation action of the omitted row directions.
In the remaining case $W$ acts only on the fibers up to
translations of the rows. Pure stable derived lifts of $W$
fix the rows. Thus the $B_x$ are $W$-invariant. We treat
this case by one additional marked comparison.

We want a coarser label that the complement of a small frame
in $W$ can no longer move by its linear action. At the same time,
all translates of this coarsening together must distinguish every
pair of finer labels. The maximality of the product of differences
below gives the first property and isotypy gives the second.

The module $V$ is isotypic on $W$. Indeed start with the
original simple grade, and span it by the translates of a
simple $W$-submodule under the commuting factors. Take a longest
nonzero product $\theta$ of differences on disjoint blocks
in $W$, possibly the identity. Its length is at most two.
The complementary perfect product $W_0$ commutes with $\theta$
and fixes its image. Use all translates of the test
\[
                B_x^\theta=\{v\in V:\theta v\in B_x\}
\]
indexed by $W/W_0$. There are at most $2^D$ such marks,
since the log index is bounded by an absolute constant times
$\sum_{i\in W}w_i$. The enlarged spaces contain $B_x$.
The common kernel on $V/B_x$ of the conjugate operators is
zero, since any nonzero invariant kernel would contain a simple
submodule and $\theta$ acts nontrivially on every copy of that
type. Hence the marked projected equations together are exact.

For a prescribed pair of marks transport both assignments by
inverse lifts to the starting mark. The pure stable derived
preimage of $W_0$ fixes all projected rows and values. It fixes
the rows first, then acts linearly as the identity on the
projected fibers since $W_0$ commutes with $\theta$ and fixes
$\theta V$. Its affine offsets therefore vanish by perfection.
Compute the comparison on $X$ in the preimage of $EF$ and
restore those perfect lifts. This is a smaller compatible
call on the original length. To compute an entry first align
the row arrow to $y$. Enlarge its remaining stabilizer by the
original $P_i$ for the sole purpose of moving the finer label
at $y$. This group preserves the coarse label and acts on the
projected fiber since the stabilizer commutes linearly with
$\theta$ and the added elements act by translations. Correct
generators and a representative using all the translations as
in the value calculation above. Intersect back with the actual
row stabilizer and restore the row arrow.

The complete answers form a compatible table on the marks.
As in the rectangular calculation, divide by the central kernel
over the matrix product on $W$ and use representative arrows.
A paired central identity just changes the marked copy of the
equation, so this prescription imposes every equation in that
orbit. Solve this particular table without a new extraction
or a general block decomposition. Its rows move through $W$
alone. The current intersection with $P$ fixes them. Compare
the coarse names by Proposition~\ref{gr:discount}, which now
uses a dominant factor since at most three active directions
remain. Thus every recursive product call here is smaller in
order. The coarse assignment is automatic. For its finer
assignments intersect the original central series with the
current kernel. Use Section~\ref{pu:phase} directly on every
grade, keeping $W,E$ unchanged. Indeed the low group and $E$
fix the marks, and the elementary sections retain the
three-block bound. Only that bound is needed in the scalar
calculation. There is no further reduction to a marked
compatible table. A departure anywhere in this last calculation
returns to the original comparison with its twists restored.

This finishes the assignment through the identity subgroup and
hence the compatible comparison. The split calculations take
intersections or full preimages at every exact return. For
covering trials use~\eqref{eq:merge} only after solving the
original constraints on each trial. All loops over levels of
a central series, projected dimensions, marks, occurrences and
row matches contribute $2^{O(D)}$ smaller calls in total at a
visit. The only operations indexed by larger alphabets are
completed medium operations or direct arithmetic. The only
uses of Proposition~\ref{gr:discount} possibly lacking a
dominant factor are at the original coarse lists, of length
at most the entering length. This proves the claimed recursion.
\end{proof}

\subsection{Counting the group comparisons}\label{gr:account}

Two kinds of recursive calls need separate counts. A comparison
may break up into many comparisons on shorter lists, even when
the group stays the same. It may also give calls on smaller
groups, sometimes with the list length reset to its maximum.
We count the first kind by a power of the list length. For the
second kind the decisive quantity is the ratio of the retained
log orders.

Put $D=C_Dd$ with $C_D$ large enough to cover the original and
auxiliary log lengths in the recursive comparisons. Write $T$ for
the sum of the retained simple log orders. Initially $T=O(d^2)$.
A proper restriction on the product reduces $T$ by at least one
since the next product is a quotient of a subgroup of the new
projection by Proposition~\ref{gr:extract}. A proper subgroup
supplementing the center of that perfect product would contain
its derived group. Use the largest of the terminal cutoffs,
including $C_*M$ of Proposition~\ref{gr:discount}, and the
smallest of the fixed fractional decreases. A restriction just in the complementary group during
an invisible comparison is processed there. In the pure case
there are at most $O(d^2)$ successive strict changes there by
the order bound.

For lists and tables of length $1\le m\le2^D$ use mass $m^\nu$,
where $\nu$ is a sufficiently large fixed integer. Charge empty
inputs at their parent. A restart keeps the same mass. Intransitive
parts of an indexed table use disjoint rows and their masses sum
to at most the original mass. For $b$ blocks of size $a$, $a,b\ge2$,
at most $c b^2$ comparisons on the blocks including self tables
and a table on the $b$ indices fit since
\[
          cb^2a^\nu+b^\nu\le (ab)^\nu
              \qquad(c2^{2-\nu}+2^{-\nu}\le1).
\]
The same count works for each orbit of $b$ occupied names with
$a$ children each, before summing over the orbits. For $a=1$
the pair arrows are already given, leaving just the table on names.
For $b=1$ there is one comparison on the children. Passing from
a list to an indexed table of unchanged length is followed by the
table procedure, without conversion straight back to the list.

Think of a share as a fraction of the work available at one
depth of the recursion. To bound the number of visits at that
depth it suffices to bound from below the share reaching any one
visit. We can thus follow a single path and add the logarithms
of the factors by which its share decreases.

We allocate shares of a unit at the root. Set aside the following
fractions of the current share and divide the rest among the
direct continuations in proportion to the preceding masses.
\begin{enumerate}
\item For calls losing a fixed fraction of $T$, reserve
$2^{-3D}(d+2)^{-6}$, divided among $2^{O(D)}$ calls.
They may reset the length to $2^D$. Entering one costs
$O(D+\log(d+2))$ bits including any increase in log mass.
This happens only $O(L)$ times along a path.
\item In the split without a dominant factor, calls retaining
more than this fraction of $T$ have no length reset. With new
parameter $T'$ their number for each deleted factor is bounded
by $2^{O(L+D\log(T/T'))}$. Test invariance as below before
allocating the second reserve. Reserve $(d+2)^{-5}$ only at
nodes actually making this noninvariant split. Divide first by
the polynomial number of
categories and then by the number of calls in a category.
Entering such a call removes at least one factor of log order
$\Omega(M)$, so the $O(L)$ charges total $O(Ld^2/M)=O(d)$.
The log ratios telescope to $O(L)$ even with intervening decreases.

Staying on a direct continuation at these nodes forces a proper
restart. Indeed test invariance under the perfect lift first.
If both lists are invariant it suffices to solve the remaining
comparison on the quotient. If just one is invariant reject.
Otherwise a full projection is impossible by the perfect lift and
the exclusion of its simple factors from the other kernel.
Thus no sequence of length decreases at unchanged order has to
pay this second reserve at every length.
\end{enumerate}

The depth is at most $O((2^D+d^2+1)L)$ apart from polynomial
local calculations. Between resets either length or order decreases
or there is the single passage to an indexed table. Bypassing all
the first reserves and at most $O(d^2)$ second reserves costs
bounded log share. The ratios of direct masses telescope between
resets and the root has log mass $O(D)$. Thus every node receives
at least $2^{-O(M)}$ before the image choices. Dividing further
among extraction and vector trials has the same bound by Proposition~\ref{gr:extract}
and the following count. Each fixed fractional loss costs
$O(d)$ bits. In an ordered test costing an additional $O(w_iL)$
the surviving flag pieces lose at least $w_i/2$ in total width.
Hence these extra charges sum to $O(dL)$ along a path. Total share at any depth is at most
one. Summing over depths gives $2^{O(M)}$ visits including failures.
Each visit uses $2^{O(M)}$ work with sparse requests at unit cost.
Only recompressed representatives and generators are used after a
return. The product of the two bounds has the same form.

\subsection{A retained product with a kernel}\label{mx:start}

We now give the reduction for the second input of
Section~\ref{gr:inputs}. In this subsection \emph{medium} refers
to the groups of Proposition~\ref{me:terminal}, including its
conditions on elementary sections. A pure comparison means the
comparison on matrix groups and their central covers of
Proposition~\ref{pu:step}, taken through to a full answer.
We use the following order of operations. First we solve problems
in a direct product and short affine equations in an extension.
Next we treat labels on which a certain nilpotent group acts
trivially. We then solve compatible tables, and finally remove
the condition on the nilpotent group in occupied comparison.

\begin{proposition}\label{gr:mixed}
With the source conditions of Section~\ref{gr:inputs}, the second
input reduces to extraction, pure comparison and the medium
terminal for all four problems. Between extractions the work and
the number of calls to the indicated completed operations are
$2^{O(M)}$. On a path in any one of the recursive reductions,
a restart on the same problem requires a proper restriction of
the current matrix projection. The other recursive calls divide
a row set as specified below. There are no further choices of
images to be carried through these recursions.
\end{proposition}

\topic{Which parts of the group can change?}
We keep the matrix projection in view throughout the reduction.
A proper restriction of that projection lets us start again with
a smaller sum of simple log orders after extraction. If the
projection stays full, we need to know which lifts survive.
Modulo $P$ we will still have the entire perfect factor $W$.
The subgroup acting over the identity of the matrix projection
may have changed.

The following conventions apply throughout the proof.
After the extraction of Proposition~\ref{gr:extract} write
\[
 \Gamma=DK,\qquad K=\ker(\Gamma\longrightarrow C),\qquad
 P=[D,K],\qquad \Gamma/P=WF,\quad W=D/P,\quad F=K/P .
\]
Here $C$ is the independent product of retained elementary groups,
$P$ is nilpotent, $W$ is a perfect central cover of $C$ with kernel
of log order $O(d)$, $F$ is medium, and $[W,F]=1$. If $C=1$ use
Proposition~\ref{me:terminal}. For a nontrivial product the retained
simple groups are excluded as sections of $K$. In particular
every subgroup still mapping onto $C$ has image containing $W$
modulo $P$. In the preimage in $W\times F$ its projection onto
$W$ supplements a central subgroup, so is all of $W$ by perfection.
Its common quotient with the second projection must be trivial
by Goursat's lemma and the exclusion. Write the resulting image
as $WF'$ with $F'\le F$. We use the whole direct-product preimage,
including when the two coordinates intersect in the original
group. In particular it contains every $(z,z^{-1})$ for
$z\in W\cap F$, since each such pair represents the identity.
Taking $F'$ to be the second projection therefore retains
$W\cap F\le F'$ after every such restriction.

With physical coordinates still required the cover consists
of triples $(g,w,f)$ with $gP=wf$. The kernel over the pair of
coordinates $(w,f)$ in a current subgroup $J$ is then $J\cap P$,
identifying $p\in P$ with $(p,1,1)$. The preimages with one
coordinate $w$ or $f$ fixed to the identity project injectively
on the physical group. This observation will apply to the sources
of the scalar shifts below.

A coset is normalized at any stage by its representative, moving
the target back. Every time we find a necessary restriction with
proper $C$-projection we can instead pull back just that projected
coset to the entering group with all the previous twists, and
restart the same problem there. This convention applies also to
a failed test, which rejects if the necessary coset is empty.
A call to a completed operation inside a calculation on one
\emph{possible} row arrow returns its entire answer at that arrow.
A restriction valid only on that arrow is never used for a restart
of the enclosing problem.

We use actual subgroup and quotient operations on the covers as
in \cite[Proposition 4.17]{Y}. A section of a group is handled
by taking preimages and imposing any diagonal condition in the
specified quotient. In particular the central ambiguity of $W$
can be retained in intersections. Use \cite[Corollary 9.13]{Q}
for the matrix cosets. More explicitly take the product of the
two original cosets and impose equality at each matrix coordinate
in turn. At row $i$ project the current pair coset into the
two copies of that matrix group and intersect with the diagonal,
using restriction of scalars to the prime field. Take the full
preimage of this equalizer in the current coset before proceeding.
The degree bound in the matrix calculation is at most $2w_i$ in
prime-field bits. The difference of two homogeneous lifts on the equalizer
is a homomorphism into the central kernel. Solve at the discrepancy
of a representative and project to either copy. This gives
intersection in $W$, including all lifts.

\topic{Source convention.}
The short modules used below are restrictions, quotients or duals
of the supplied modules or elementary conjugation sections. When a
short row set permutes copies, use the permutation cover on the
corresponding disjoint copies with the diagonal action moving the
copies and independent copies of the numerator of the elementary
section. Quotient by the repeated denominator. The degree remains
$2^{O(d)}$. The tests \eqref{gr:weights} apply to the actual
lifts, also in a subgroup acting through a quotient. A short
permutation coordinate does not carry a retained simple section
by Lemma~\ref{gr:degree}. Its kernel therefore still projects onto
the retained product, and on this kernel a repeated module is a
direct sum. If the elementary numerator itself permutes the copies,
first separate its image modulo the index kernel and the
denominator. This term has trivial action under the restricted
actors and can be refined into trivial lines. Filter the part
inside the index kernel by individual coordinates.

A conjugation section of a subgroup of a bounded
product can be filtered by intersections with the successive
coordinate kernels. Its grades are subquotients of the corresponding
sections in the coordinates. For the weight tests one can pass
from the grades to the entire section whenever the indicated
supported actions descend. Indeed the product of the augmentation
ideals of the commuting perfect groups is idempotent, since
$I(G)/I(G)^2$ is generated by the abelianization of $G$. If
this product kills all grades, a power kills the whole module.

For two sources use the argument following Lemma~\ref{me:line}.
Keep the original source groups, all of short log order, in
one preimage of the enclosing support. Fix the joint coprime
lift before projecting to the two coordinates. A character of
the final subquotient occurs on some pair of factors of the
parent filtrations. Apply the two tests on their respective
visible projective images. Only the parents need be invariant
under the enclosing preimage. The last subquotient need only
carry the specified descending action of the blocks.

Thus the number of repeated copies does not enter the weight
constant. For the short permutation coordinates in the relative
table calculation one needs only the alternating degree bound
on the kernel factors and a polynomial in the log row count,
by Lemma~\ref{me:relative}. An alternating section coming from
the extra order cutoff on discarded factors has degree at most
polynomial in $d$ for every fixed choice of this cutoff. Thus
one may choose the retention constant after the exponents in
the short bounds and the weight constants.
These checks explain the use of the hereditary tests in this
reduction. In particular no pair-source estimate for an arbitrary
affine representation follows just from a bound on its dimension.

\subsubsection{Operations in a direct product}

Even in a direct product a coset can couple the two coordinates.
In the intersection problem we record this coupling by a common
quotient. For a short table we first align a multiset
in the matrix coordinate. We can then remove the part of its
stabilizer which fixes all the original labels, leaving a
comparison in a medium group.

\begin{lemma}\label{mx:product}
In $W\times F$ and its sections we can intersect cosets and solve
compatible tables on at most $2^{O(M)}$ rows when the row image
is medium. On a full $W\times F$-set of size $2^{O(d)}$ we can
compare arbitrary strings, also with an initial coset restriction.
\end{lemma}
\begin{proof}
Intersect the two projected cosets in each coordinate. For an
input coset $H_j(a_j,b_j)$ the remaining condition is
\[
                 \phi_j(w a_j^{-1})=\psi_j(f b_j^{-1}),
\]
where the two homomorphisms go from the projections of $H_j$
to the quotient by their respective one-sided kernels. Identify
these quotients by lifting the projection generators in $H_j$.
Their common group is a section of $F$. Intersect the two cosets
of \emph{joint} values for $j=1,2$ in the product of the two medium
quotients. Lift a witness and each homogeneous generator with
the same joint value on both sides, and include the two kernels
independently. This gives precisely the required intersection.

For compatible tables, first consider a short number of rows in
a subgroup $H\le W\times F$. Intersect every entry with the
prescribed row arrow and subgroup restriction. An isolated vertex
rejects, and each remaining bipartite component is complete by
the rectangle rule. Within one component there are $x_i,y_j\in H$
and a subgroup $U\le H$ such that
\[
                         T_{ij}=y_j U x_i^{-1}.
\]
Indeed choose a base edge, one map from the base source to each
target and one from each source to the base target. Take $U$
the right stabilizer of the base entry. Composing across these
edges in both directions proves equality. Thus the rows carry
implicit labels $x_iU,y_jU$ with component tags. Equal labels
within a side would force equal rows, by the mandatory arrows.

Write bars for first projection and put $L=\overline U$.
Compare the multisets of projected labels $\overline{x_i}L$
and $\overline{y_j}L$ with their tags by pure occupied comparison.
Intersect its lift with $H$ by the preceding intersection and
align using a joint witness. Write $W_0$ for the stabilizer in
$W$ of the projected source multiset and $W_f$ for the kernel on
its distinct tagged labels. Put
\[
       U_i=x_iUx_i^{-1},\quad N_i=\{w:(w,1)\in U_i\},\qquad
                         N=W_f\cap\bigcap_i N_i.
\]
The group $N_i$ depends only on the projected label and tag,
since $U\cap W$ is normal in $L$. Thus $N\lhd W_0$.
Furthermore $W_f\le\overline{U_i}$ and $\overline{U_i}/N_i$ is
a section of $F$. Hence $W_f/N$ embeds in a short product of
medium groups, and $W_0/W_f$ acts faithfully on a short set.
This gives the medium factor and order bounds for $W_0/N$.
For the module tests it is a section of the given matrix cover.
The product with $F$ uses the source convention above.

Now $(N,1)$ is contained in $H$, fixes all the rows and stabilizes
each source label. It acts trivially on the remaining conditions
by right multiplication, so the full table descends to the
remaining subgroup in $(W_0/N)\times F$. Use
Proposition~\ref{me:terminal} and restore the kernel. The projected
labels were used only as a necessary test. We imposed the actual
row movement in the descended problem.

The same short-table proof and intersection apply with an extra
short-degree permutation group by including it in $F$, and for
sections by lifting. Lemma~\ref{me:relative} now gives the asserted
table bound for a medium row image. Finally pull an orbit of a
full product action back along
\[
             W/W_x\times F/F_x\longrightarrow (W\times F)x,
                    \qquad (wW_x,fF_x)\longmapsto wfx .
\]
Both degrees are at most the orbit size. For a prescribed pair
of $F$-rows compare the entire $W$-strings by pure named comparison.
Together with the $F$-arrow these are genuine row transporters
and make a compatible table. Solve it as above, intersecting over
orbits and with the initial restriction.
\end{proof}

\topic{Finding a linear functional.}
We record two facts used more than once. A short module in
characteristic $s$ has trivial action of a retained perfect central
factor of different characteristic. In fact on a supported
$\mathrm{SL}_b(q)$ with $b$ a positive fraction of the natural
dimension the nontrivial characters of the last-column group
are transitive under the complementary special linear group.
A nontrivial action would require dimension at least $q^{b-1}-1$,
larger than the short bound. Such a supported group normally
generates the perfect factor. The same argument works after the
supported restrictions of Lemma~\ref{gr:shortsupport}.

We need different bounds for the two coordinates. In $W$ we
seek a subgroup of small index fixing a reading. Its cosets
index the letters of a string for pure comparison. The orbit
of that reading under $F$ indexes the rows of a table, where
we can afford the larger bound of Lemma~\ref{mx:product}.

On a nonzero dual module satisfying the retained bound in
\eqref{gr:weights}, choose a longest nonzero product of disjoint
five-axis differences, including the empty product. The total
weight used is $O(d)$. Further disjoint blocks fix its image
pointwise. In each remaining complement take the perfect elementary
group generated by all such blocks, allowing all compatible
hyperbolic frames in form type. This is the full elementary group
there by normal generation. The loss of a bounded number of spare
axes per factor costs $O(\sum_i w_i)=O(d)$. The retained bound
$m_iw_i>C''M$ leaves a positive fraction of the axes in each
direction. Thus a perfect subgroup $W_1$ of log index $O(d)$
fixes a nonzero functional. The same proof starts within a
supported subgroup of this index. All blocks with their retractions
cost $O(w_i)$ bits each, and all products through the first threshold
crossing can be tried in $2^{O(d)}$ operations up to a polynomial
in the displayed dimensions. The supplied perfect lifts are used
throughout. A support of Lemma~\ref{gr:shortsupport} can likewise
be found by enumerating the removed frames with their retractions
and, where required, a quadratic refinement. These choices take
$O(d)$ bits in total and containment is a generator test. In a
central cover take the last derived group of the full preimage of
the candidate supported group.

For a commuting medium action choose a simple submodule of the
fixed space, using the finite-field module operations of
\cite[Section 7]{Y}. Apply Corollary~\ref{me:vector} to its
dual. This supplies an actual prime-field functional of orbit
size $2^{O(M)}$ in the fixed space.

\topic{An affine comparison in a rectangle.}
Let $\rho$ be an affine action of $W\times F$ on a prime-field
space. Let $\lambda$ be a linear functional fixed linearly by a
perfect $W_1$ of log index $O(d)$ and with $F$-orbit of size
$2^{O(M)}$. Its affine offset on $W_1$ is a homomorphism into an
additive group, hence zero. With $x\in W/W_1$, $y\in F/F_\lambda$
and chosen representatives set
\[
 R_{xy}(v)=\lambda\big(\rho((w_xf_y)^{-1})v\big).
\]
For $x'=wx$, $y'=fy$ we have
\[
 R_{x'y'}(\rho(wf)v)=R_{xy}(v)+c(f_{y'}^{-1}ff_y),
 \qquad \lambda\circ\rho(b)=\lambda+c(b)\quad(b\in F_\lambda).
\]
This follows by commuting the two factors and cancelling the
$W_1$ transition. For a prescribed $y,y'$ try the image of one
occurring scalar in the target row. This specifies the offset for
the entire row and is a coset test in $F$ by the additive
homomorphism $c$. Compare the shifted $W$-strings by pure named
comparison. The union of successes is the full row coset by the
transition identity, so merge by relative representatives.
Lemma~\ref{mx:product} solves the resulting table. This imposes
equality modulo the common kernel of all translated linear
readings. Inverse affine transports in the definition of $R$
ensure that there is just one offset for the whole row.

\subsubsection{Short affine equations and intersections}

\begin{lemma}\label{mx:affine}
The short affine problem, internal intersection and compatible
tables with medium row image reduce to the completed operations of
Lemma~\ref{mx:product}, the medium terminal and extraction.
\end{lemma}
\begin{proof}
We begin with the affine equation because the discrepancy
between two lifts in an elementary layer will itself be an
affine variable. On a simple linear quotient the first task is
to show that $P$ acts at most by translations. Once this is
known, simplicity leaves only two possibilities for their
image, zero or the whole quotient.

For the affine problem in characteristic $s$ take a simple
quotient of the current nonzero linear space under the current
group. Use the decomposition
$\Gamma=DK$ for this group, recomputing the perfect lift on the
same full $C$ if required. On the simple quotient $P$ acts
trivially linearly. Here are details of the other-prime issue in
this assertion. For each retained direction of defining prime
$p$, its perfect lift has normal $p$-kernel over a perfect central
cover and its commutator with $K$ lies in that $p$-kernel, as in
Proposition~\ref{gr:extract}. For $p=s$ the normal $p$-group
fixes a nonzero vector and hence the whole simple module. For
$p\ne s$, let $G$ be the perfect lift, $U$ its $p$-kernel and
$B$ the short module. The action on $\operatorname{End}_U(B)$
is trivial by the last-column bound on the central cover, since
even the fourth power of the dimension is short. Apply the same
bound to the $U$-fixed subspace of
$\operatorname{End}(\operatorname{End}(B))$. It contains the
projection onto each $U$-isotypic summand of $\operatorname{End}(B)$
over a splitting field. In particular all those summands are
$G$-invariant.

By semisimplicity for $U$, decompose $B$ over a splitting
field into $U$-isotypic parts. Each part is $G$-invariant by
the first endomorphism calculation. Write $U_0$ for the image
of $U$ on one part. Its center acts by scalars. If $z\in U_0$
maps into the center of $U_0/Z(U_0)$, view $z$ as an operator
on that part extended by zero elsewhere. Under conjugation this
is a $U$-eigenvector with character given by its scalar
commutators. The second calculation implies that $gzg^{-1}$
has the same character for every $g\in G$. On this part the
ratio with $z$ lies in $U_0$ and centralizes $U_0$, so is scalar.
The operator line is therefore $G$-stable and fixed pointwise
by perfection. In particular $z$ centralizes $U_0$. This forces
$U_0/Z(U_0)=1$ by nilpotence. Thus $U$ acts by scalars on
each such part. On its endomorphism space the action of $G$
factors through the central cover and is trivial by the
last-column bound. Perfection makes the scalar action trivial
as well. This proves the assertion since the directional
commutators generate $P$.

The translations of $P$ on the simple quotient have invariant
image. If this is the full space, correct a representative and
all homogeneous lifts by a basis of translations, including
the kernel. Otherwise the affine action factors through $WF$.
Use the preceding functional construction and rectangle. The
translated linear readings separate the simple quotient by
simplicity. In both cases pass to the residual affine space
using the actual subgroup and the new origin. Dimension strictly
decreases. If the $C$-projection decreases, restart on that
restriction. In particular no affine action on a proper subgroup
is extended arbitrarily to a product.

\topic{Equating two lifts.}
The product calculation settles agreement modulo $P$. Each
further step must preserve the agreements already reached,
so we keep the subgroup of pairs that achieved them.

For intersection of cosets first impose equality modulo $P$
using Lemma~\ref{mx:product}. In the product of the original cosets
take the preimage of this equalizer. Fix a $\Gamma$-normal series
\[
       P=P_0\ge\cdots\ge P_h=1,\qquad [P,P_i]\le P_{i+1},
       \qquad E_i=P_i/P_{i+1}\ \text{elementary abelian},
\]
using characteristic Sylow subgroups and lower exponent-prime
central series. Its length and the dimensions are short.
Suppose the remaining pairs are $(au,bv)$ with $(u,v)$ in the
homogeneous group agreeing modulo $P_i$. The test at the next
step is
\[
            uv^{-1}\bmod P_{i+1}=a^{-1}b\bmod P_{i+1}.
\]
The left side is a cocycle with linear part conjugation by $u$.
Use the completed short affine solver, with the elementary
section in the first copy. The high projection on the pair
group is common to both copies and its kernel lies in $K^2$.
Project the final diagonal coset to either side.

\topic{Lifting an assignment of labels.}
There is a useful distinction between finding coordinates and
solving the comparison. An element of $P_i$ can give coordinates
for a finer label in one row. To solve the comparison we must
satisfy the resulting affine equations in all rows with one
element of the remaining group.

We give a general observation about labels, to be used again.
With the implicit rectangle labels above, coarsen a label by
taking its $P_i$-orbit. Single-label transporters of orbit names
are obtained by multiplying the original transporters by $P_i$.
Having aligned these names row by row, let $J$ act on the
aligned assignment. Over the common name at $x$ all possible
$P_{i+1}$-orbit names form a torsor for $E_i/E_x$, where $E_x$
is the stabilizer of one such name in $E_i$. This uses the
\emph{entire} finer orbit, including unoccupied names. Choose an
origin at each row from its actual data. The transition of $g\in J$
from $x$ to $gx$ is affine with linear part induced by conjugation
on $E_i$. To find the offset transport the origin and correct to
the chosen one by an element of the original $P_i$, using the
supplied label transporter intersected with $P_i$. A transported
label represented by $g$ times a listed label uses its translated
coset for this computation. Stabilizers and vector coordinates
are obtained by the same intersections and projections. None
of these corrections has to preserve the other rows. In particular
this construction does not require $P_i\le J$.

For a short table $D$ fixes the rows since its nontrivial images
have a retained section. Compare the $P$-orbit label assignments
by Lemma~\ref{mx:product}, using the actual row arrows. For each
subsequent refinement impose the one affine equation on
$\bigoplus_x E_i/E_x$ with its row permutation. This is a short
module with the repeated source above. The completed affine solver
suffices. A short auxiliary permutation coordinate may again be
included throughout. Lemma~\ref{me:relative} gives the general
medium row image case using these short tables and internal
intersection.
\end{proof}

\subsubsection{When the kernel acts trivially on occupied objects}

\begin{lemma}\label{mx:invisible}
Suppose $J\le\Gamma$ acts on occupied objects with $J\cap P$
trivial on them. We can compare their multisets, or return a
necessary proper restriction on $C$, independently of general
compatible or occupied comparison in $\Gamma$.
\end{lemma}
\begin{proof}
Inflate the action to $JP$ and induce to $\Gamma$, retaining only
the listed objects in the original copy. Concretely multiply each
nonempty transporter by $P$ and retain disjoint tags for separate
orbits. In each orbit this is the coset action of $\Gamma$ on the
inflated stabilizer with the given bridges. Between original
objects no new arrows outside $JP$ occur. Normality makes $P$
trivial throughout. Intersect a complete answer with $J$ using
Lemma~\ref{mx:affine}. A necessary restriction is pulled back
with the original $J$ condition.

Work in $W\times F$. First compare weighted lists of $W$-orbit
names by medium occupied comparison in $F$, obtaining the tables
by projection. Indeed a projected map suffices precisely when
a correction in the other factor realizes the original arrow.
Align and replace $F$ by the resulting subgroup. Now compare
the current $F$-orbit names in $W$ by pure occupied comparison.
Return a proper projected restriction if necessary. Otherwise
the homogeneous answer contains $W$ by perfection and centrality.

After alignment, in any common occupied orbit choose a reference
with stabilizer $H\le W\times F$. Put
\[
 H_W=\operatorname{pr}_W H,\qquad H_F=\operatorname{pr}_F H,\qquad
                           N=H\cap W .
\]
Both projections have log index $O(d)$ since each corresponding
occupied orbit name can move only in its list. If $N$ always
has log index $O(d)$, traverse the $W$-orbits of the occupied
objects, identifying repetitions by the supplied cosets.
Their union is stable under $F$ by the first alignment. Compare
multiplicity strings including zeros on this explicit domain by
Lemma~\ref{mx:product}.

Here $[W:H_W]$ counts the possibilities in the projection,
whereas $[W:N]$ counts the possibilities with the second
coordinate held fixed. Only the second index bounds the
traversal. If a large supported group is missing from $N$,
we shall instead find an action in which the image of $N$
is small and use it to mark a nonconstant incidence relation.

We justify the size test and give an alternative when needed.
By Lemma~\ref{gr:shortsupport} take supported perfect lifts
$S_i\le H_W$ losing $r_i$ axes with
$\sum_i(r_i+1)w_i=O(d)$ and joint log index $O(d)$ in $W$.
If all are in $N$ the traversal applies. Otherwise fix a missed
$S_i=S$. Since $N\lhd H_W$, $N\cap S$ is central in $S$.
For the natural matrix projection $\pi_i$ we claim
\begin{equation}\label{mx:small}
                          \log|\pi_i(N)|=O(d).
\end{equation}
Indeed for each $g\in N$ the groups $S$ and $g^{-1}Sg$ contain
a common perfect supported lift on dimension $m_i-O(r_i+1)$.
In linear type intersect both moving spaces and both dual
retraction spaces and take a nonsingular pairing minor. In form
type also impose the agreement hyperplane of any two quadratic
refinements in the even symplectic case, since their difference
is a square of a linear form. Remove the radical of the
restriction and take a split summand. In both cases the perfect
lift of the common group lies in both lifts by taking commutators
over the same central kernel. For $s$ in that common group,
$gsg^{-1}s^{-1}$ lies in $N\cap S$. Its dependence on $s$ is a
homomorphism since the values are central there, so it vanishes.

Hence $\pi_i(g)$ centralizes the common elementary group, acting
as a scalar on its absolutely irreducible moving space. It differs
from a scalar by rank at most $r=O(r_i+1)$. There are at most
$q_i^{1+2m_i r}$ such matrices by factoring the difference through
an $r$-space. This proves \eqref{mx:small}.

Let $n$ bound both list lengths. Take a transitive $W$-set $X$
through $\pi_i$ of size
\[
                  n|\pi_i(N)|<|X|\le 2^{O(d)} .
\]
Use the orbit of a list of independent vectors in an elementary
linear block, increasing its length one at a time. For length
$j$ up to a fixed positive fraction of $m_i$ the log size is
between $c j w_i$ and $j w_i$, by the supported special linear
action with a spare axis. Thus \eqref{mx:small} and retention
suffice, and the last step costs at most $w_i$ further bits.

Choose one $H_W$-orbit $\mathcal B$ of $N$-orbits on $X$. It is
an $H_F$-set via simultaneous lifts in $H$. Form the induced set
$Y=F\times_{H_F}\mathcal B$ of size $2^{O(d)}$, writing
$[fh,O]=[f,hO]$. For an occupied label $(w,f)H$ mark
\[
              (x,[f,O]),\qquad O\in\mathcal B,\quad x\in wO .
\]
The marks are independent of the representative since $(u,h)\in H$
gives $hO=uO$. Take their union separately on the two sides.

Each nonempty column has at most $n|\pi_i(N)|$ marks, hence is
nonconstant. Apply Lemma~\ref{mx:product} to this necessary
incidence color on $X\times Y$. Its homogeneous answer cannot
project onto $C$, for then it contains all $W$, which is transitive
on $X$. The necessary restriction thus gives a restart. The marks
are invariant under any paired central kernel acting trivially on
the labels by equivariance of the construction.
\end{proof}

\subsubsection{The primitive row action}

We next prepare the primitive case of Lemma~\ref{mx:table}.
The issue is that the same kernel element used to correct a
label may move the row carrying it. We first determine the
possible motion of the rows. Lemma~\ref{mx:terminal} handles
the scalar comparison when the kernel fixes the bases, and
Lemma~\ref{mx:descent} reduces the moving case to it.

If $D$ fixes the rows, the row image is medium and
Lemma~\ref{mx:affine} applies. Suppose now that $D$ moves a
primitive set $X$ of at most $2^{O(d)}$ rows. It is transitive,
and its image has order larger than $|X|$ since any nontrivial
image of this perfect group with soluble kernel has a retained
simple section. If $P$ fixes $X$, then $K$ centralizes $D$
on $X$. A nontrivial normal image of $K$ would be transitive
and force the centralizing $D$ to have order at most $|X|$.
Thus $K$ fixes $X$. Otherwise the center of the nilpotent image
of $P$ is transitive and hence regular abelian. Its centralizer
is itself, and its subgroup killed by a prime is likewise
transitive. Thus $X$ is a torsor for the elementary abelian
image $V$ of $P$ and $\Gamma$ acts affinely in these coordinates.
In the first case use $V=0$ in assertions about translations.

\begin{lemma}\label{mx:translation}
If $V\ne0$ just one retained direction acts nontrivially on $V$.
Its action is a sum of copies of the natural module or its dual
over the prime field. In either case
$\log|\operatorname{im}_X K|=O(d)$.
\end{lemma}
\begin{proof}
The full linear image is irreducible by primitivity, and factors
through $WF$. Some perfect factor acts nontrivially since an
action by translations alone is abelian. For a moving factor $i$
take one simple submodule. Its translates by the commuting factors
span $V$ and are isomorphic, giving a homogeneous restriction.
The simple module is primitive since a nontrivial permutation
of summands of degree $O(d)$ contradicts Lemma~\ref{gr:degree}.
Its characteristic is the defining prime by the last-column
calculation. Apply \cite[Propositions 9.3--9.4]{Q} to this
primitive irreducible image. Its quasisimple order has logarithm
$\Omega(m_iw_i)\gg d$, whereas the prime-field log space size is
$O(d)$. A deleted representation on $O(d)$ letters is excluded
by the same degree bound. The natural representation comparison,
including the dual possibility, identifies the module under the
given projective identification. A scalar discrepancy on the
common perfect lift is trivial by perfection. For $r$ copies we
have $r w_i\le O(d)$. The commuting group has log order at most
$r^2\log q_i=O(d^2/(m_iw_i))=O(d)$. This excludes a second
moving factor and bounds the linear image of $K$. The translations
add at most $\log|X|$ bits.
\end{proof}

While keeping a primitive model use only subgroups $J$ still
covering $C$. In the product coordinates write $P'=J\cap P$
and let $F_0\le F'$ be the image of lifts with $W$ coordinate
identity fixing $X$ pointwise. It is normal in $F'$ and has
log index $O(d)$ by Lemma~\ref{mx:translation}. Under restriction
we use the new pointwise lifts, which belong to the preceding
ones. The image of $P'$ consists of translations by a subspace
of $V$, possibly zero. It is normalized by the full $W$-action
on $V$ since the linear part factors through $WF$.

We will compare arrays with bases $y$ and label sets $\Lambda_y$
over them, with at most $2^{O(d)}$ bases and at most $2^{O(M)}$
labels altogether. In the next two lemmas the scalar field is
a prime field $\mathbb F_s$ with $s\le 2^{O(d)}$. In the applications
the colors are binary or the prime divides the order of a group
with a permutation cover of degree $2^{O(d)}$. In the latter case
the bound follows from divisibility by the factorial of the degree.
The group permutes the positions with scalar transition
\begin{equation}\label{mx:shift}
              (g f)(g y,g\lambda)=f(y,\lambda)+c_g(y,\lambda).
\end{equation}
The shifts satisfy the cocycle rule. Every lift with $F'$ coordinate
identity fixing a base fixes its labels, and the pointwise lifts
defining $F_0$ fix all bases. We first give the terminal calculation
when $P'$ fixes the bases. The next calculation passes to that
case by one translation step.

\begin{lemma}\label{mx:terminal}
If $P'$ fixes every base, the array comparison \eqref{mx:shift}
reduces to completed product and medium calculations, or a proper
restriction on $C$.
\end{lemma}
\begin{proof}
We allow each base its own shift for the first comparison.
This makes it possible to work with the product coordinates.
In the second comparison we recover the relations among the
shifts by computing the simultaneous image of the kernel
on all bases.

For a base $y$ write $W_y,F'_y$ for its stabilizers in the
separate factors. Write $L_y$ for all lifts of $W_y\times1$,
including $P'$. Their shifts on $\Lambda_y$ form a vector space
$A_y\le\F_s^{\Lambda_y}$, where $s$ is the coefficient prime.
Indeed they fix all these labels, so the shift is an additive
homomorphism. The dimension is short by the group log order.
Conjugation transports $A_y$ linearly by the label permutations,
since the affine terms cancel. The action on functions modulo
$A_y$ is therefore through $W\times F'$ and $W_y$ acts trivially
on the class at $y$.

For one base orbit, pull back along $W/W_y\times F'/F'_y$.
Use the inverse affine transitions of the chosen representatives
to express every function class at $y$. Then the transition
for a move from $(u,v)$ to $(u',v')$ is given solely by
$f_{v'}^{-1}ff_v\in F'_y$. All copies of a repeated base must
be used. We explain how to compute this comparison without
enumerating a space of functions.

First compute class transporters in $F'_y$. Take the preimage
$B$ of $1\times F'_y$ and adjoin independent translations by
$A_y$, a semidirect product with $B$. It has a permutation
cover from the subgroup of pairs
\[
                   (l b,b),\qquad l\in L_y,\quad b\in B ,
\]
by sending the first kernel to its shift image. The quotient is
medium by the elementary translation kernel and the types in $B$.
Compare the graphs of the functions on $\Lambda_y\times\F_s$
by medium named comparison under the label and scalar transitions.
Project to $F'_y$. This is exactly the class transporter, since
the independent translations realize the entire indeterminacy.

For a prescribed move $v\mapsto v'$ first align the weighted lists
of classes along $W/W_y$ ignoring the positions. These lists have
length $2^{O(d)}$ and the preceding operation gives all pair
transporters for medium occupied comparison. After alignment the
remaining medium subgroup has an actual permutation action on
the occurring classes. Compare their incidence with the positions
of $W/W_y$ by the product named calculation. This gives the full
coset at the prescribed pair, including the representatives in
the transition. Solve the resulting compatible table on the
$F'$-rows by Lemma~\ref{mx:product} and intersect over orbits.
All these tests are on the classes of functions.

\topic{One lift for all bases.}
After alignment the residual problem is affine on
$B_0=\bigoplus_y A_y$, with label permutations as linear action.
The kernel $P'$ is still present and acts by translations with
image $A_0\le B_0$. On $B_0/A_0$ we have a genuine affine action
of the product. The dimension of $B_0$ can be larger than short,
but is $2^{O(d)}$. The subspace $A_0$ is a short elementary
conjugation quotient of $P'$ and satisfies \eqref{gr:weights}.
In other characteristics a retained factor acts trivially on
$A_0$ by the last-column bound.

The weight estimate is available on $A_0$, the simultaneous
image. We need a reading on a subspace of the possibly larger
quotient $B_0/A_0$. The connection is that an operator
annihilating $A_0$ can be applied to a coset to give an
unambiguous vector in $B_0$, where we can inspect one
coordinate at a time.

For a nonzero residual linear subspace $B_1\le B_0/A_0$, still
invariant under $W$ and the current medium subgroup, find a
nonzero reading fixed by a perfect subgroup of $W$ of log index
$O(d)$. Consider products $Z$ of disjoint five-axis differences
through the first crossing of the weight bound $C'd$. Include
directions of every characteristic. A crossing product annihilates
$A_0$, so gives a well-defined map $B_0/A_0\to B_0$. If any
$\operatorname{pr}_y Z B_1$ is nonzero, choose a supported perfect
subgroup in $W_y$ centralizing the blocks of $Z$. One can first
stabilize their axes and retractions at log cost $O(d)$ and
apply Lemma~\ref{gr:shortsupport} to the intersection with $W_y$.
The perfect lifts commute as well, since pointwise commutators
over commuting groups are central and hence define homomorphisms
on each perfect factor.
Since $W_y$ acts trivially on $A_y$, the dual of this map supplies
a nonzero fixed reading. Otherwise every crossing product
annihilates $B_1$ even in the quotient. The longest-product
argument on the dual supplies the required subgroup, since the
differences commute across distinct blocks and dualization
reverses and inverts the factors.

The current pointwise low lifts fix all bases. On their image
the simple ingredients of $B_1^*$ come from single $A_y^*$ by
restriction and the coordinate filtration. These have short
dimension and the actual permutation source $L_y$, which is
normalized by the pointwise lifts. A simple submodule of the
fixed space thus supplies an actual reading by
Corollary~\ref{me:vector}. This can also
be implemented by intersecting the fixed space with the induced
filtration and using the first nonzero intersection, which embeds
in a single coordinate subquotient. The index of the pointwise
image in the remaining medium factor is $2^{O(d)}$, so the full
medium orbit still has size $2^{O(M)}$. Apply the affine rectangle
and retain the common kernel of the readings after aligning the
values. A proper projected restriction permits a restart, and
otherwise the product condition persists. Dimension strictly
decreases. Finally correct the lifted representative and every
homogeneous lift using the actual image $A_0$ of $P'$, including
its kernel. This enforces one common lift in the original group.
\end{proof}

\begin{lemma}\label{mx:descent}
Suppose the bases of \eqref{mx:shift} have the form
$(x,\text{marks})$ with $x\in X$ and marks moved through
$W\times F'$. One translation calculation reduces the comparison
to Lemma~\ref{mx:terminal}.
\end{lemma}
\begin{proof}
As in Section~\ref{pu:phase}, we will replace the positions on
a translation orbit by its frequencies. We must first make the
correction of a translation independent of the lift used to
perform it. In matching characteristic the number of differences
we use for this purpose now depends on the width of the moving
direction through \eqref{gr:weights}.

The image $U$ of $P'$ in the translations of $X$ acts regularly
on each of its orbits of bases. Write $p$ for the translation
prime, reserving $s$ for the coefficient prime. If $U=0$ we
already have the terminal case. Identify each orbit with $U$
by an origin. Its label sets are identified by $P'$ because
an element fixing one base fixes its labels. The transition on
each orbit is affine with the linear part on $U$ induced by
conjugation. Its label permutation is constant in these
identifications. Indeed conjugation takes the identifying
translations to the corresponding translations.

Fix an orbit and a label there. The shifts of the kernel
$P'_0$ of $P'\to U$ at this label form a space
$L_0\le\F_s^U$. This is a short elementary quotient of $P'_0$,
which fixes every position. It is stable under translations by
conjugation with $P'$. Choose a perfect supported product $S$ in
the projection to $W$ of the stabilizer of the chosen base with
low coordinate identity. Its log index is $O(d)$ by the size of
the base set and Lemma~\ref{gr:shortsupport}. Those stabilizing
lifts preserve $L_0$ since they fix the label, and act by the
linear permutations on $U$ when the chosen base is the origin.
The action on $L_0$ is therefore through $S$. In particular
\eqref{gr:weights} applies on these actual sections. The same
$S$ works for every label over this base.

\topic{Differences in matching characteristic.}
Suppose $s=p$. By Lemma~\ref{mx:translation} only one direction
$a$ acts on $U$. In its supported moving space take disjoint
pairs of axes, using paired partners in form type. Leave only
boundedly many spare or anisotropic axes. In each pair $e$ use
the cyclic norm-one torus of order $q_a+1$ in
$\mathrm{SL}_2(q_a)$, with generator $b_e$. We obtain
\[
                  U=U_0\oplus\bigoplus_e U_e,\qquad
                       U_e=(b_e-1)U .
\]
Indeed on the ambient natural copies the torus has no fixed vector
on its pair or partners and is trivial on the others. Its averaging
projection in characteristic $p$ restricts to $U$. The simultaneous
fixed part $U_0$ is supported on the omitted axes and fixed by the
remaining perfect group after removing the spare axes. Each $U_e$
is fixed off its indicated pair. A trivial action uses just $U_0$.
These spaces can be computed from differences and fixed spaces of
the supplied matrices.

Let $T_v$ be translation on functions on $U$, and
$\partial_v=T_v-1$. Put $h=\lceil c(1+d/w_a)\rceil$, with $c$
large enough for \eqref{gr:weights}. A product of $2h$ differences
in distinct $U_e$ kills $L_0$. Write $v_e=b_eu_e-u_e$ and use
\[
 \partial_{v_e}=
       \big((b_e-1)T_{u_e}-T_{u_e}(b_e-1)\big)b_e^{-1}T_{-u_e}
\]
in the permutation action on functions, choosing the translation
convention $bT_vb^{-1}=T_{bv}$. Factors from distinct pairs
commute across this expansion. In each term at least $h$ of
the $b_e-1$ occur on the same side of their translations. Move
these together on that side before the trailing factors.
They kill $L_0$ by enclosing their pairs in disjoint five-axis
blocks. There are sufficient axes since $m_aw_a>C''M$ with
the retention constant sufficiently large. All other operators
preserve $L_0$.

Choose a prime-field basis adapted to the decomposition. First
test each product of one basis difference on each of $2h$
distinct pairs. Subsequently use all monomials
\[
             \prod_v\partial_v^{j_v},\qquad 0\le j_v<p ,
\]
supported on fewer than $2h$ pairs besides $U_0$, in decreasing
total degree, finishing with the identity. There are at most
$|U|$ basis monomials in all. Include all translates of the
chosen operators, retaining their directions and exponents,
and keep these lists when the group shrinks. Every listed
operator is fixed by the supported product off an additional
$O(1+d/w_a)$ axes of the active row. Thus it adds $O(d)$ log
index. The pointwise low lifts fix these directions since they
fix $X$ pointwise. Translations do not move direction data.
Together with the bounds on bases, this gives $2^{O(d)}$
resulting bases, before or after adjoining one of $|U|$
frequencies. In particular one never enumerates arbitrary
tuples of directions of the same degree.

\topic{Removing the shifts of translations.}
For the first products apply each transported operator to the
scalar functions and to the corresponding corrections in
\eqref{mx:shift}. The new transitions are again genuine by
equivariance. For $s\ne p$ instead begin with the identity
operator and take translation lifts only in the Sylow
$p$-subgroup of $P'$. This subgroup is characteristic by
nilpotence and maps onto $U$. Its pointwise kernel has zero
shift in characteristic $s$. Thus in either case the correction
$a_t$ of a translation $t$ in the chosen lifts is independent of
the lift. For each labeled operator separately, add to the
function the known array
\[
                          B(o+t)=-a_t(o)
\]
at the chosen origin $o$. The cocycle identity makes translation
corrections zero in these coordinates. Conjugating the translations
by any transition shows its remaining correction is constant on
the fiber, since the two translation subgroups used in the
respective cases are normal.

For each resulting function $b$ use the coefficients
\[
             \widehat b(\chi)=\sum_{u\in U}
                      \zeta_s^{b(u)}\overline{\chi(u)},\qquad
                         \chi\in\widehat U,
\]
where $\zeta_s$ is a primitive $s$th root of unity. Under a
transition the frequency moves by the dual of its linear part,
and each coefficient is multiplied by an $s$th root from the
constant correction and a $p$th root from the change of origin.
This follows by substitution in the sum. First compare the
orbits of the values under these roots, including zero, as
ordinary colors, for instance in binary with zero shifts.

After alignment choose a representative in each occurring
nonzero orbit. Relative exponents then transform by additive
shifts. Use one prime if $p=s$ and the two coprime components
otherwise. The shifts compose since they are the actual
multipliers on the aligned nonzero positions. All calculations
are exact in a cyclotomic field of conductor dividing $ps$,
with both primes at most $2^{O(d)}$. Explicit sums, comparisons
and orbit traversal take $2^{O(M)}$ bit operations. By Fourier
inversion these tests are sufficient.

These are terminal arrays. Indeed each new base records the
old orbit, the operator and the frequency. The old $P'$ fixes
these, and pointwise low lifts also fix them. A lift with
identity low coordinate fixing a new base can be corrected by a
translation in $P'$ to fix the original chosen base. It therefore
fixes the identified labels. All assertions persist on restriction,
using the original identifications. Lemma~\ref{mx:terminal} applies
to every comparison, with any proper restriction on $C$ returned
to the primitive problem.

For $s\ne p$ this finishes the proof. Otherwise align the first
tests by a joint representative and recenter at the target array.
Both differences still to be matched and the new shifts are
killed by the first products, because identical changes of
coordinates were used on the two sides. In characteristic $p$
the translation group algebra is the truncated polynomial algebra
on the basis differences, with their $p$th powers zero. Indeed
these elements generate and the monomial count equals $|U|$.
At total degree $j$ all differences of order $j+1$ already
vanish on the residual arrays and shifts. Each basis monomial
of greater degree has been imposed or contains a first product.
Every degree-$j$ test therefore gives a constant function on
each old fiber. Compare these constants with their induced
additive shifts, again by Lemma~\ref{mx:terminal}, now omitting
the frequency. After alignment repeat at the next lower degree.
The last test is equality itself. Every test is necessary as
the lists include all transforms, and there is no repetition
of the translation calculation on smaller translation subgroups.
\end{proof}

\subsubsection{Compatible tables}

\begin{lemma}\label{mx:table}
The compatible table problem on at most $2^{O(d)}$ rows has the
reduction of Proposition~\ref{gr:mixed}. This includes named
comparison in any supplied action of this degree.
\end{lemma}
\begin{proof}
After extraction and normalization, restrict the entries by
the mandatory arrows using Lemma~\ref{mx:affine}. On an intransitive
row set solve the orbits separately in the full current group and
intersect. With $b$ nontrivial blocks of size $a$, for each proposed
block match use one representative and solve the table on the
first block in its stabilizer. Include both self tables if needed.
These entries on blocks satisfy the rectangle rule by composition
on all their leaves. Solve the table on the $b$ blocks. These are
the only recursions decreasing the number of rows. A single
row uses intersection and a primitive action fixed by $D$ uses
Lemma~\ref{mx:affine}.

Keep the other primitive actions only for the duration of one
attempt. Express the entries in rectangle form as in
Lemma~\ref{mx:product}. For labels $l_x,l'_x$ the exact test is
\begin{equation}\label{mx:assign}
                            g l_x=l'_{gx}\qquad(x\in X).
\end{equation}
First use Lemma~\ref{mx:invisible} on the two multisets of
$P$-orbit names, ignoring the rows. If no restart is needed,
after alignment the distinct occurring names form an explicit
set $\mathcal L$ permuted through $WF'$. The assignment to rows
is still to be imposed. For each orbit of $\mathcal L$ pull its
assignment color on $X\times\mathcal L$ back along
$W/W_l\times F'/F'_l$ at a reference name $l$. Use bases
$(x,wW_l)$ and labels $fF'_l$ with zero shifts and a binary
color. Identity low coordinate fixes every label, and the
pointwise low lifts fix the bases. These tests fit
Lemma~\ref{mx:descent}. Using all repetitions makes the result
independent of any common central ambiguity.

After aligning the $P_i$-orbit assignment of \eqref{mx:assign},
use the torsors of Lemma~\ref{mx:affine}. We must solve an
affine equation on $\bigoplus_x E_i/E_x$, now possibly of
dimension $2^{O(d)}$. We explain the requisite scalar readings.
Keep the still unchecked linear subspaces $B_x\le E_i/E_x$
after translating by the preceding witness and recentering at
the target. Initially these are the full fibers. They are
permuted by the remaining group, and its shifts belong to them.

We can now check the sources together. Consider the
simultaneous shifts of Lemma~\ref{mx:terminal},
the shifts on a translation orbit in Lemma~\ref{mx:descent},
and the unchecked part of a label at the current row. In
each case the larger group used for the weight estimate must
act on the parent section.

We spell out the parent convention of Section~\ref{gr:inputs}
in these applications. For the simple quotient use its full
elementary layer before passing to that quotient. In the shift
calculation the map on $P'$ to $A_0$ has invariant kernel by
conjugation of translations. The crossing products are tested
there, with no source assumption on $B_1$. For $L_0$ first take
the base stabilizer with low coordinate identity. It normalizes
$P'_0$ and the zero-shift kernel at the fixed label. Similarly
here the point stabilizer with low coordinate identity preserves
$E_i$, $E_x$ and $B_x$. In both stabilizers choose the large
support by Lemma~\ref{gr:shortsupport} before choosing blocks.

For the endomorphism tensors of the medium calculation take the
preimage of the independent inner product acting on the original
sources before taking constituents. In short permuted products
first kill the short index action. The degree bound leaves the
large supported product in the projection. Thus no stabilizer
of a few blocks is enlarged on the strength of its action on
a final subquotient.

For $P'=J\cap P$ the fibers in one $P'$-orbit are canonically
identified since $P$ acts trivially on $E_i$. Take $x$ with
$B_x\ne0$. The projection into $W$ of lifts with low coordinate
identity fixing $x$ has log index $O(d)$. Apply
Lemma~\ref{gr:shortsupport} and the longest-product argument
within the resulting support on $B_x^*$. Its action is well
defined since corrections in $P'$ are trivial linearly.
We obtain a perfect $W_1$ of log index $O(d)$ with a nonzero
fixed space. The pointwise group $F_0$ acts there by the
commuting action on $E_i$. Apply Corollary~\ref{me:vector} to
the dual of a simple submodule of this fixed space to choose a nonzero
prime-field reading with orbit $\Lambda$ of size $2^{O(M)}$.

Mark the starting row by the identity cosets in $W/W_1$ and
$F'/F_0$ and take all translates of this triple as bases.
Transport $\Lambda$ with it. This is well defined since a
stabilizer acts on the readings through $W_1 F_0$, the former
fixing each reading and the latter permuting them. A lift
with trivial low coordinate fixing a base fixes every reading
there. The pointwise low lifts fix every mark by normality of
$F_0$. The number of bases is $2^{O(d)}$. Evaluating the affine
equations on the transported readings gives \eqref{mx:shift},
the correction being evaluation of the actual affine offset.

Apply Lemma~\ref{mx:descent} and, on alignment, take the common
kernel in each $B_x$. All translates were tested so the residual
spaces are permuted as asserted. At least one dimension has been
removed. Repeat until the sum of dimensions vanishes, and then
pass to the next central layer. This proves \eqref{mx:assign}
on the original labels. No $P_i$ was assumed to fix the rows.
For named comparison use the full mandatory arrow on an
equal-color match and the empty entry otherwise.
\end{proof}

\subsubsection{Occupied comparison}

\begin{proof}[Completion of Proposition~\ref{gr:mixed}]
Align the occupied $P$-orbit names with counts by
Lemma~\ref{mx:invisible}. Induct along the same elementary
central series. Suppose the occupied $P_i$-orbit names have
been aligned, giving an explicit row set $Y$ with group $J$
and with complete single-child transporters supplied by the
original tables modulo $P_{i+1}$. As in Lemma~\ref{mx:affine}
use coordinates over $y\in Y$ in $E_i/B_y$, where $B_y$ is the
stabilizer of a child in $E_i$. Denote the weighted sets of
children by $S_y,T_y$. We must match them by the actual affine
transitions under one common element. They need not exhaust
the torsors.

We proceed in two stages. Differences within each row remove
the unknown translation. By keeping all differences from the
same occupied point together, with their weights, we recover
the row up to translation. We can then express the remaining
choice of translation modulo the periods of that row.

First compare the sets of distinct symbols
\[
           (B_y,s-t),\qquad s,t\in\operatorname{supp}S_y ,
\]
and the analogous target set, forgetting $y$. A single-symbol
arrow is computed by imposing the match of the subspaces in
the explicit action on the $B_y$, followed by one short vector
test in the subspace stabilizer with its actual twist.
These symbols move only by the linear part on $E_i$, so
$J\cap P$ acts trivially. Apply Lemma~\ref{mx:invisible} and use
the resulting actual action on the symbol set. Next use profiles
$(B_y,S_y-s)$ with counts, one for each occupied $s$. These
are strings on the aligned alphabet, with the subspace recorded.
Find all single-profile transporters by Lemma~\ref{mx:table}.
Their action still factors through the linear part, so align
the distinct occupied profiles by Lemma~\ref{mx:invisible}.
Finally compare the incidence of profiles with rows by named
comparison. All lengths in these steps are $2^{O(d)}$ since
only listed children and pairs have been used.

A common profile identifies two weighted sets up to translation.
Thus after alignment $S_y$ is a translate of $T_y$ in every row
and the remaining linear transitions carry the target shapes to
one another up to translation. Compute the translation period
subgroup of $T_y$ by testing differences from one fixed member.
This gives the whole subgroup since every period takes that
member to another. It is a subspace over the prime field. Write
$L_y$ for its preimage in $E_i$. The translates now form a torsor
for $E_i/L_y$ with origin $T_y$. Transitions are affine, with
linear part still induced by conjugation on $E_i$. To find an
offset match one profile of the transported shape to a target
profile. All choices differ by a period.

For each prescribed row arrow $y\mapsto z$, impose the transport
of the class of $S_y$ to the class of $T_z$ in these torsors by
a short affine point comparison in the row stabilizer after
applying a representative. This yields exact entries in the
original group. They are compatible by composition on the
disjoint union of the torsors. Solve the table by
Lemma~\ref{mx:table}. This enforces the necessary common lift
and is sufficient for the actual child sets including counts.
The aligned children have their explicit permutation action
by the computed transitions. At $P_h=1$ we have the original
occupied comparison.

We summarize the cost and dependencies. Direct-product tables
use only pure and medium comparisons. The sequence of further
completed operations is short affine comparison, intersection,
tables with medium row image, occupied comparison trivial on the
kernel, scalar comparisons, general compatible tables and general
occupied comparison. The case trivial on the kernel uses no
general table in the extension. In particular the proper
restrictions in that case restart the problem calling for the
test. Each level of this fixed list uses $2^{O(M)}$ operations
and completed calls at earlier levels per attempt. The product
of these bounds over the fixed list is still $2^{O(M)}$.
The displayed dimensions, shift alphabets, frequency sets and
orbit lengths give the same bound for every failure. All
comparisons return lifts, using the full homogeneous group and
one representative after each success.

Within one recursive level the only same-length continuations
are restarts on a proper projection. Block comparisons use
$O(b^2)$ calls on $a$ rows and one on $b$ rows, with no other
recursion beyond orbit subdivision. Every pure call from a
completed level can start with a fixed log length $O(d)$,
including calls on the incidence arrays. No list length is
enlarged repeatedly along a path in a single recursion. These
are precisely the costs counted in Section~\ref{gr:account}.
\end{proof}

\topic{Returning to the sparse requests.}
We can now account for all image choices within a group
comparison. To include the cost of the sparse requests as well,
we must trace the large simple factors of a new comparison back
to the column and chart actions in Definition~\ref{gr:law}.

\begin{proposition}\label{gr:marked}
Use Theorem~\ref{hyp:Y}, the group inputs of
Lemmas~\ref{gg:models} and~\ref{ic:external}, and the matrix
intersection algorithm of~\cite[Corollary 9.13]{Q}. On the sources
of Section~\ref{gr:inputs} the four comparisons take deterministic
time $2^{O(dL)}$, using the word construction for the tagged calls.
They return rejection or a full coset, including lifts to the
given action.
\end{proposition}
\begin{proof}
First count each normalized sparse request as one call.
We check Definition~\ref{gr:reduction}. Proposition~\ref{me:terminal}
completes the comparisons at the order cutoff. For matrix inputs
use Proposition~\ref{pu:step}, with the invisible list split of
Proposition~\ref{gr:discount} and Section~\ref{gr:direct} for the
two vector tests. For the second input use
Proposition~\ref{gr:mixed}. For clarity, the pure recursion first
finishes intersection and the named, compatible and occupied
problems. The affine problem even on a pure input may then use
Lemma~\ref{mx:affine}. Indeed the matrix source has log order
$O(d^2)$, the extra kernel is central, and
Lemma~\ref{gr:matrixsource} supplies both weight tests, with
the central filtration of Proposition~\ref{gr:extract}.
Taking copies does not change an annihilating identity, also
on the pair of sources by distributing the tensor over the sums.

The pure calls in the mixed argument use only the problems
already completed. Thus their work multiplies the number of visits
in the second calculation just once. Section~\ref{gr:account}
bounds the visits in each recursion. The factor and width
assertions, including inheritance at proper projected restarts,
are those of Proposition~\ref{gr:extract}. In particular every
sparse request uses a factor extracted in the actual group.

On an unresolved path,
$O(d)$ image bits are charged at each fixed fractional decrease of
a quantity initially $O(d^2)$, stopping above one. There are $O(L)$
such decreases. In the ordered cases the additional charge is
$O(w_iL)$. The sum of these $w_i$ is $O(d)$ by telescoping total
width, since the total width of the live rows drops by at least
$w_i/2$ at such a charge. Indeed the immediate children can use
only the nontrivial flag pieces, and their total width at every other
step is at most that of their parents. Deterministic restarts incur
no additional image choices. Thus the reciprocal of the smallest
share in Definition~\ref{gr:reduction} is $2^{O(dL)}$. This proves
the cost relative to the sparse requests for the four comparisons.

At these relative prices Proposition~\ref{jw:actual} supplies
the joint comparisons for the two graph laws and the tagged law.
We now use the tagged case to price a sparse request.

\topic{Cost of one sparse request before recursion.}
Start afresh on a request of width $w$. The binary law has log row
count $O(w)$ and one may repeat each row equally often to make this
count at least $w$. The tag is an old measurement with trivial action.
For a prescribed pair of slots the unique possible correspondence
is the order-preserving one, tested on the joint marginal with the
tag. By Lemma~\ref{gr:encoding} the mean lies in $[1/3,1/2]$ and
all distinct-column correlations vanish. Hence we can apply the
word argument of Theorem~\ref{mk:comparison}(i) below at parameter
$\lceil w\rceil$. Lemma~\ref{gr:tagsource} checks the entering
actions. Proposition~\ref{jw:actual} supplies the joint operations
in the relative model of Definition~\ref{gr:law} using only the
four comparisons at relative cost. The
individual chart bound follows from Proposition~\ref{mk:search},
since a subset of the original slots has log size at most $u_*$.
That proof uses only completed local operations and the indicated
trial bounds. Counting the former first as calls and then inserting
their relative costs still gives $2^{O(w\log(w+2))}$ for the full
tagged comparison, with sparse requests counted at unit cost.
There is no use of the conclusion of this proposition in that argument.

\topic{Width of the next request.}
A bound on the minimum degree of every nonabelian simple subgroup
section passes through extensions. Intersect a subgroup mapping
onto the simple group with the kernel. Its image is either the
whole simple group or trivial, and in the latter case the map
factors through the quotient. This also handles products. Hence
Lemma~\ref{gr:degree} and the individual chart bound give for every
nested request, of width $w'$,
\[
  (1-7\alpha/20)w'\le
       \max\{O(\sqrt{w\log(w+2)}),(1+\alpha/10)u_*\}
       \le (1-17\alpha/20)w .
\]
Indeed \eqref{gr:sparse} gives $m'\ge20/\alpha$, so the loss of
seven dimensions costs at most $7\alpha w'/20$. Also
$u_*\le(1-19\alpha/20)w$. Thus $w'\le(1-\alpha/2)w$ for large $w$.
The final matrix intersection needs no
sparse calls. For a nondecreasing cost envelope $T$ in the ceiling
of the width we therefore have, allowing rounding,
\[
  1+T(b)\le 2^{C b\log(b+2)}
                  (1+T(\lfloor(1-\alpha/5)b\rfloor)).
\]
Inputs and compressed outputs are normalized independently of their
ancestors. The exponential factor counts both local work and all
requests. Enumerate at bounded width and sum the geometric series in
the logarithm. This gives $\log(1+T(b))=O(b\log(b+2))$. Every
initial request has width $O(d)$, proving the result.
\end{proof}

\subsection{Many independent kernels}

Suppose that for every nonabelian simple section $T$ of every
subgroup of the given permutation group,
\begin{equation}\label{gr:types}
 \mu(T)\le 2^{C_0 A}
 \quad\text{or}\quad
 T\text{ is nonalternating and }\log|T|\le C_1d .
\end{equation}
This condition passes to products and extensions by the argument
in Proposition~\ref{gr:marked}. In particular the second alternative
can be used for each kernel separately. An alternating section of
logarithmic order $O(d)$ has degree $O(d)$ by the factorial formula
and so satisfies the first alternative.

We state explicitly the additional uniformity needed in using the
partition and linear reductions of~\cite{Y}. A wreath product here
acts on disjoint copies of the base domain with the indicated action
on the copies. All the auxiliary groups used below must still satisfy
\eqref{gr:types}, with the same constants.

\begin{lemma}[Partition and linear reductions]\label{gr:frames}
On inputs satisfying \eqref{gr:types} we have the following
reductions, including the reconstruction of the entire
answer and recompression on the original permutation domains.
\begin{enumerate}
\item A compatible table reduces to $2^{O(d)}$ intersection requests
in sections of $(G\times Z)\wr V$, with $Z$ of short degree and
$V$ acting on a short number of copies. Given a $G$-invariant
partition, intersection in $G$ reduces to the same number of requests
in sections of
\[
                       (P\times B\times Z)\wr V .
\]
Here $P$ is the action on parts. For some part with induced
setwise stabilizer $J$, the group $B$ is trivial, $J^2$, or the
actual action on $j\le2\log |J|$ copies of a faithful domain for
a nonabelian simple section $T$ of a subgroup of $J$, each copy stabilizer acting through
$\operatorname{Aut}(T)$. Use domains of size at most $2^{O(d)}$,
with $\log|\operatorname{Aut}(T)|$ short. The local work in each
reduction is $2^{O(M)}$. These bounds must hold also for the covers
used to lift sections. The constants in the short bounds are uniform across all reductions.
\item For groups of short logarithmic order one can reduce
intersection to $2^{O(M)}$ linear comparisons with no further
unrestricted intersection requests. Preparation and reconstruction
together take $2^{O(M)}$ further work. The linear comparisons
have the individually fixed positions and projective action of
\cite[Definition~19.1]{Y}, a solvable permutation part, and listed
natural classical covers with scalar kernels as in
\cite[Proposition~5.7]{Y} in the coefficient characteristic.
Their simple quotients satisfy \eqref{gr:types} hereditarily,
and their total natural width is $O(d)$. The prime dimension
and coefficient characteristic are at most $2^{O(d)}$, with
explicit data of size $2^{O(M)}$.
\end{enumerate}
\end{lemma}
\begin{proof}
\textit{Fixed positions.}
We first prove the required bound on the linear comparisons in
part~2. We use the cyclic comparison of~\cite[Definition~19.1]{Y}.
The joint subgroup of the listed positions and the solvable group
acts projectively on a module over a finite field of characteristic
$p$. If $\mathcal C$ is the given unital commuting algebra, we must
carry $x\mathcal C$ to $y\mathcal C$ and recover a correcting unit
for a successful representative. We use full cosets throughout.
The point of the following calculation is that a single application
of~\cite[Theorem~22.9]{Y} to all positions can be too expensive.

We shall use the two alternatives of \eqref{gr:types} at
different times. Positions of small minimum degree can wait
until the final comparison. For the other positions the
bounds on individual orders allow us to enumerate a single
projection. We must still control the number of joint choices.

Keep the solvable group and positions whose simple quotient has
minimum degree at most $a_1=2^{C_0 A}$ permanently passive. The
other positions are active. For an active group $G_i$ keep two
representations, both with central kernel, the first of prime
dimension $a_i$ and the second of dimension $n_i$ over a field
of size $q_i$ of characteristic $p$. Initially use restriction
of scalars and the given natural representation. Put
\[
 w_i=a_i\log p,\quad U_i=n_i^2\log q_i,\quad U=\sum_i U_i,\quad
 \Phi=\sum_i w_i(1+\log w_i+L).
\]
We maintain
\begin{equation}\label{gr:frameinv}
 \sum_i w_i=O(d),\quad w_i=\Omega(A),\quad
 n_i\lceil\log q_i\rceil=O(w_i),\quad
 \log|G_i|\asymp U_i=O(M).
\end{equation}
Also the first kernel and each element of $G_i$ have log order
$O(w_i)$. These bounds refer to the listed group even if the joint
group projects to a proper subgroup. Initially they follow from
\eqref{gr:types} and~\cite[(5.6)]{Y}. For the element bound use the
algebra generated by one matrix, of dimension at most its size by
Cayley--Hamilton. Passive matrix positions have total natural bit
width $O(d)$ and individual width $O(A)$.

The two sums have different roles. We use $U$ to decide when
the active image can be enumerated. While $U$ is too large,
we pass from one frame tree to the next, aiming to halve $U$.
The decrease of $\Phi$ helps pay for the indices of the
restrictions needed to make this change.

If $U\le C_*M$, enumerate the actual joint active image. Its kernel
acts just on the passive positions, so~\cite[Theorem~22.9]{Y}
costs $2^{O(d+A^2)}$ times a polynomial in the description size.
Lift and merge the answers. Otherwise fix a large absolute integer
$t$ and set $r_0=\lceil tdM/U\rceil$. For one frame tree make
positions with $n_i\lceil\log q_i\rceil>r_0$ temporarily passive.
Their total $U_i$ is $O(Md/r_0)=O(U/t)$ by \eqref{gr:frameinv}.
Use the second actions at the other positions. Since $U=O(Md/A)$,
$r_0$ dominates $t$ and the log number of positions for large $d$.

In the notation of~\cite[(20.16)--(20.17)]{Y} the active mass
$A_{\rm fr}$ is $O(U)$, the largest individual mass $e$ is $O(M)$
and $v=r_0(t+1)=O(d)$, with $A_{\rm fr}v=O(dM)$. Use seed
threshold $M_0=C_2M\ge2e$. This change in~\cite[Proposition~20.12]{Y}
is valid because a first crossing of $M_0/2$ overshoots by at most
$e$, each complementary child removes at least $M_0/2$ mass and
the local work is $2^{O(M_0+te+v)}$ times a polynomial. For a node
of positive prime dimension $m$ give weight $m^2 2^{C\Phi}$, retaining
the temporary positions in $\Phi$. The weight lost on deletions
dominates twice the sum of the log element orders in~\cite[(20.20)]{Y}
for large $C$. Thus the sum of node weights is at most
\[
        2^{O(v+A_{\rm fr}v/M_0)}=2^{O(d)}
\]
times the initial weight. At a terminal with active mass at most
$M_0$ defer enumeration and send just one unchanged comparison to
the next tree, restoring temporary positions. Its new weight parameter
is $U'\le O(M_0)+O(U/t)$. At a nonterminal there is at most one
residual comparison. Its group $J$ satisfies the movement gap
of~\cite[Definition~20.9]{Y} on positions still active in this tree.

\paragraph{Changing the group at a residual comparison.}
The movement gap is a property of the residual action.
To use it to bound the new mass we must first identify the
simple factors of that action, allowing for the same factor
appearing on several blocks. This is where the first
representations and their flags are used.

Include the temporary positions again. On each first representation
take a composition flag of the image of $J$. Split each irreducible
layer into as many permuted direct summands as possible. To find the
flag, take a cyclic span of smallest positive dimension on each
successive quotient. To split a layer enumerate nonzero vectors.
For each orbit take a basis from it and join two basis elements if
some orbit vector has nonzero coefficients on both. The components
give the finest direct decomposition containing every orbit vector
in a summand. Indeed every decomposition with this property respects
all those edges and each component spans a permissible summand.
This decomposition is invariant by uniqueness. Trying a vector
in a summand of an optimal decomposition finds the maximum. A
stabilizer acts primitively and irreducibly on its summand since a
further splitting or a proper invariant subspace would translate
to a refinement or a proper submodule of the layer.

Fix all block permutations. A layer of width $b$ split into $k$
blocks costs at most $\log(k!)\le b\log k$ bits, paid by the drop
of $x\log x$ from this layer to its blocks. The initial splitting
into layers also cannot increase that sum. For a block $B$ of bit
width $b_B$, let $X_B$ be the original stabilizer image there.

Require the identity if $\log|X_B|\le C_5 b_B$. Otherwise
\cite[Proposition~9.3]{Q} gives a normal quasisimple $R_B$ of
log index at most $5 b_B$. Its center has log order at most $b_B$.
Indeed the translates of a simple module for that abelian normal
subgroup span the block, and primitivity forces just one isotypic
part. The action on a simple summand is therefore faithful and by
field multiplications. Write $T_B=R_B/Z(R_B)$. For $C_5$ sufficiently large,
find $R_B$ by minimizing the size of a normal closure of one element
among those of size greater than $2^{6b_B}$. Indeed a normal
subgroup failing to contain $R_B$ centralizes it, since commutators
are then central in $R_B$ and $R_B$ is perfect. Such a subgroup
has order at most $|Z(R_B)|[X_B:R_B]$. A noncentral member of
$R_B$ generates $R_B$ normally. Enumerating each individual
projection is affordable by \eqref{gr:frameinv}.

If $T_B$ is alternating require identity on $B$. Its degree is
$O(b_B)$ by taking disjoint cycles of length three or five prime
to $p$ and bounding the corresponding valuation of the general
linear group order as in Section~\ref{sec:graphs}. Thus the cost
$O(b_BL)$ is paid by dropping the block. Otherwise require membership
in $R_B$. Impose conjugate conditions on conjugate blocks.
The simple quotient has $\log\mu(T_B)\le b_B$ by
Lemma~\ref{gr:degree}. Apply~\cite[Proposition~5.7]{Y}, excluding
the bounded order alternative by $C_5$. Its natural cover
$\widetilde T_B$ is in characteristic $p$. Indeed conjugation on
the matrix span of $R_B$ gives a faithful representation of $T_B$
in dimension at most $(\dim B)^2$. In different characteristic
\cite[Lemma~21.3]{Y} would give natural width $O(\log(b_B+2))$
and log order $O(\log^2(b_B+2))$, impossible by the choice of $C_5$.

The restricted subgroup $J_0$ is normal in $J$. Its image on each
retained block is normal in $X_B$ and contained in $R_B$, hence
central or all of $R_B$. On nontrivial simple images we have a
product of diagonal subgroups by~\cite[Proposition~4.4]{Y}, found by
pair projections. Keep one representative block per diagonal, with
quotient $T_j$. Use the actual image of $J_0$ on these quotients
together with the old permanent passive positions. A quotient with
$\mu(T_j)\le a_1$ receives the passive label $\widetilde T_j$ of
width $O(A)$ and $O(b_{B_j})$. Otherwise use the fiber product
$R_{B_j}\times_{T_j}\widetilde T_j$ with first action on $B_j$ and
second action on the natural space. These give \eqref{gr:frameinv}
by~\cite[(5.6)]{Y} and \eqref{gr:types}, since each new quotient is
a section of an earlier simple quotient. Both kernels are central,
and the element bound follows on the two projections. First widths
are disjoint pieces of previous first widths. A width converted to
a passive position is charged only once. This proves uniformity of
the width bounds.

\paragraph{The kernel and the new mass.}
For each old first action let $E_i$ be the image of $J_0$ on its
flag layers. It is a central extension of a product of simple
groups. Restrict simultaneously to $E_i^\infty$, the last derived
subgroup, on all these images. Each index is at most the product
of the center orders on the corresponding blocks. The total log
index is $O(d)$. This restriction contains the last derived subgroup
of $J_0$, hence still projects onto each $E_i^\infty$ and the full
product of retained simple quotients. Update the passive image too.

For the projection of $J$ on $G_i$, the kernel on the flag layers is
a central extension of a $p$-group by the first kernel, by
triangularity. It is the product of a Sylow $p$-subgroup $D_i$ and
that central kernel, so $D_i$ is unique and normal. Modulo $D_i$
the kernel is central of log order $O(w_i)$. On the restricted group
let $N_1$ be the kernel on permanent passive positions and the
$T_j$. Let $D$ be the kernel on those passive positions and all
the old projections modulo $D_i$. Then $D$ is a normal $p$-subgroup
in $N_1$, and $\log|N_1/D|=O(d)$ by the first kernel and block
center bounds. In each old projection modulo $D_i$ the image of
$N_1$ maps into the center of $E_i^\infty$. Its commutators with
the projected group are central, hence for a fixed such element
give a homomorphism trivial on the last derived subgroup. That
subgroup maps onto $E_i^\infty$, so together with the central
kernel it generates the projection. This proves centrality of
$N_1/D$ in the entire restricted group modulo $D$.

Consequently~\cite[Proposition~19.12]{Y} applies to the actual
image. For one coset of the restrictions, the sum of output prime
dimensions is at most $2^{O(d)}m$. Inflate each comparison to the
full preimage in the new labels. Project the full answer back and
restore the kernel by the same proposition, including the correcting
unit. The total log index for the restrictions was
$O(d)+O(\Phi-\Phi')$. Thus increasing $C$ in the weight if necessary
bounds the sum of outgoing weights by $2^{O(d)}$ times the node
weight.

It remains to show that the next tree starts with smaller
active mass. The temporary positions may have escaped the
movement condition, but their old total mass is small.
We charge the new factors that move them separately.

To bound $U'$ take the kernel on all permanently passive positions,
including the newly passive simple quotients. It still maps onto
the product of the remaining $T_j$. Otherwise a missing simple
coordinate would factor through the passive image, whose nonabelian
simple sections all have minimum degree at most $a_1$. Apply
\cite[Proposition~18.10]{Y} to this surjection. It supplies
simultaneous nontrivial perfect test subgroups $Y_j$ such that on
each old second action the sum of their movements weighted by
$\log|T_j|$ is $O(U_i)$, by~\cite[(18.8)]{Y}. For those moving a
temporary position sum first on these positions to obtain total
log order $O(U/t)$. The other $Y_j$ are trivial on all positions
passive in the frame tree, so their total individual movement on
the remaining positions exceeds $4t$ each. Summation gives a further
$O(U/t)$ in log order. Hence $U'=O(U/t)$ by~\cite[(5.6)]{Y}.

Choose $t$ and then $C_*$ sufficiently large that $U'\le U/2$
at both sorts of change. There are $O(L)$ changes. The initial
$\Phi$ is $O(dL)$, so all node counts and prime dimensions are
$2^{O(dL)}$. Recompress generators on the current joint domains.
Each description uses at most $O(d)$ listed groups of order
$2^{O(M)}$, the original solvable domain, and matrices over fields
represented in prime coordinates. Field degrees are bounded by the
current prime dimension in positive dimension. Previous maps for
lifting need only be retained at the parent. Thus local work on
these data is $2^{O(dL)}$ and the same bound holds for the entire
fixed-position comparison.

\paragraph{Comparisons leading to fixed positions.}
We give the details of the substitutions in~\cite{Y}. In these
reductions there are two different size bounds. A local enumeration
of length $2^{O(M)}$ is affordable. A list of intersection requests
sent down the subdivision in Proposition~\ref{gr:wide} must have
length $2^{O(d)}$. All groups in the substitutions are represented
on the actual permutation covers. We use the quotient operations
of~\cite[Proposition~4.17]{Y}. Nonalternating simple groups here can
be listed in $2^{O(M)}$ time by \eqref{gr:types} and
\cite[(4.16)]{Y}. The compact automorphism domains
of~\cite[Lemma~4.20]{Y} have size $2^{O(d)}$, short in the
first case of~\eqref{gr:types}. Alternating factors use their
natural letters.

We first count the requests arising from tables. We then use
that count in the linear comparisons and combine the two
estimates at an invariant partition. This gives part~1 of
Lemma~\ref{gr:frames}. For part~2 we must also explain how
to complete the intersections arising at short logarithmic
order without sending them back to the partition reduction.

\emph{Tables.}
Follow~\cite[Proposition~6.18]{Y} with degree parameter
$a_1$ for the short groups. The primitive subdivisions and the
normal-layer merges of Lemma~6.9 there use the composition length
and abelian order bounds of Lemma~4.12 there. Neither requires
a bound on the minimum degree. At an alternating merge the auxiliary
group of~\cite[(6.15)]{Y} is an actual section of a product of two
copies of the input group, on $O(a_1\log(a_1)\log(b+2))$ points
for primitive degree $b$, since the multiplicity is at most
$3\log b$. The final letter table uses at most $a_1$ copies.
For nonalternating simple $T$ of minimum degree at most $a_1$
use~\cite[Lemmas~6.16--6.17]{Y}, retaining the actual image on
the children in Theorem~6.15 there. This image has short degree
and inherits the simple section restriction.

For the other $T$, change the single-factor merge of Lemma~6.16.
The image on $l$ rows has a transitive normal $T$ and order at most
$3l\log\mu(T)|T|$ by~\cite[(6.25)]{Y}. Enumerate that image. For
each permutation intersect the coset above it with the entries it
requires, using ordinary intersections in the original section.
Merge successes. Here the second alternative of
\eqref{gr:types} gives $\log|T|=O(d)$ since we are outside
the short degree threshold. Thus the number of permutations
in this enumeration, even multiplied by the number of required
entries, is $2^{O(d)}$ for $l\le2^{O(d)}$. This is the
bound on continuing requests.

In the subset computation of Lemma~6.17 there are at most $\log l$
nontrivial direct factors on the relevant orbit. Each subset and
orbit pair stores one complete comparison. The enumerations are
therefore added over polynomially many merges. This proves the table
bound, including the count of continuing requests. With as many as
$2^{O(M)}$ rows it also gives local cost $2^{O(M)}$ if the resulting
intersections are already solved. In the latter use one may enumerate
the single-factor row image for all nonalternating $T$.

\emph{Linear and affine comparisons with a permutation source.}
We use~\cite[Sections~7 and 23--24]{Y} on a module of prime dimension
$2^{O(d)}$ with source of degree $2^{O(d)}$ in Definition~7.14
there. The source is closed under restriction, passage to images,
scalar extension, and subquotients. In particular at a homogeneous
leaf of dimension $m$ the simple positions satisfy
$\sum_v\log\mu(T_v)=O(d)$, with multiplicity, by Proposition~7.18.
Use the projections of Lemma~23.16 also at the exceptional simple
positions. The construction there enumerates local automorphisms
and uses the cross-characteristic construction on each type. These
lists cost $2^{O(M)}$ here. The number of coordinate labels in
Definition~7.21 is polynomial in $m+2$.

Use the restrictions of Proposition~24.8. The log index and sum
of position widths are $O(d)$ by (24.11) there. For the width of
a remaining classical position use the first bound
$O(\log\mu(T_v))$ in (24.12) there. Enumerate the actual joint
image on position permutations and light positions. There are
$O(d)$ positions. A light position of weight $w$ has log order
at most $w^2$, with $w<\lambda_\star=O(L)$ in the notation of
(24.1) there. Thus the log price is
\[
   O(dL)+O\left(\sum_{\rm light} w^2\right)
      \le O(dL)+O\left(L\sum_{\rm light}w\right)=O(M).
\]
The kernel has individually fixed natural matrix labels of the
coefficient characteristic, each a scalar cover of a simple
section, as required for the preceding calculation. Use it with
the scalar algebra in place of the comparison in Theorem~24.7
there. Return through the actual images, imposing the scalar
conditions of Proposition~24.10 there. Each coordinate comparison
is finished before the compatible table of Proposition~7.30 there.

Thus in Theorem~7.31 there the number of tables and their row
counts remain polynomial in the dimension and $a_1$, since the
decompositions and coordinate counts have not changed. In the
affine version, Lemma~7.39 and Proposition~7.40 there, enumerate
the actual nonalternating conjugation images within individual
entries. The alternating three-cycle domains are short. These
enumerations furnish complete entries, giving the same bounds
on tables. All field characteristics are charged by value. Only
the tables can give continuing requests, by the preceding argument.

\emph{An invariant partition.}
Apply the proof of~\cite[Proposition~11.2]{Y} with the preceding
two substitutions. The block agreement and initial local tables of
Lemmas~8.2 and~8.6 there use $P$ and $J^2$. At a nonabelian step
the action of Lemma~9.3 there uses $j\le2\log|J|$ compact domains,
with the actual factor movement, so the domains in (9.11) there
still have size $2^{O(d)}$. By Lemma~9.2 there, the group
containing the relevant direct power of $T$ is a quotient of
a subgroup of $J^2$. A simple section of that product is a
section of a subgroup of one copy of $J$, by intersecting the
numerator with a projection kernel and using simplicity.
Thus \eqref{gr:types} applies. Keep the actual conjugation image.

The number of rounds and edges in
Lemma~9.11 there is polynomial in the original degree. At an
elementary step the source in Lemma~10.3 there has twice the
original degree times the number of rows. The dimension in
Proposition~10.7 there is at most the number of rows times the
log order of the elementary section. Both bounds are $2^{O(d)}$
since rows are on the original blocks or the current minimal
normal factors. The characteristic divides the order of a
permutation section, hence is at most the cover degree. These
are precisely the source and dimension bounds used above.
The searches of Proposition~8.7 there number at most
$1+2\log|G|$ and use the same partition with compressed subgroup
data. Consequently all continuing requests have the indicated form
and count. Only the short-order case remains to justify.

For this last reduction we impose agreement of the two maps
one chief layer at a time. Nonabelian layers require
agreement of the induced actions on simple factors. Elementary
layers give affine equations. To handle the latter we will also
need intersection in sections built from an irreducible linear
image, where the simple-factor comparison will be used again.

\emph{A short number of simple factors.}
In this paragraph every intersection will be completed locally.
We first need to equate two actions on a short list of simple
factors under a common coset of pairs. Align the permutations of
the factors by testing the diagonal on pairs of names. For simple
factors with short compact domains do the same on their disjoint
union. These are short string comparisons by~\cite[Lemma~A.5]{HJ}.
For each other type $T$ put an ordered cell on $T\times T$ at
each factor and compare the diagonal coloring under the two
automorphism actions. Use one row in~\cite[Proposition~A.7]{HJ}.
The structural image has mixed width $O(A)$ in Definition~A.4
there by \eqref{gr:types}, solvability of outer automorphism groups
and the short number of factors. A single cell costs $2^{O(M)}$
by enumeration of the joint automorphism image. There is no
further action on the colors.

Here is a check of the additional chain parameter in that proposition.
Fix the sufficiently large alternating degree $\kappa\ge12$ used
there. In any descending subgroup chain in a matrix group of
dimension $r$, at most $O(r)$ normal steps have quotient
$\operatorname{Alt}(\kappa)$. Take nested Sylow $l$-groups up the
chain with $l=2$ in odd characteristic and $l=3$ otherwise. The top
one is monomial over an algebraic closure. Indeed in an irreducible
faithful representation of a nonabelian $l$-group a noncentral
abelian normal subgroup exists by taking a central element modulo
the center and adjoining the center. Its weight spaces are permuted
transitively and their stabilizers act irreducibly there. Induction
and complete reducibility give the assertion, factoring out kernels.

Each indicated normal step gives a nonabelian Sylow quotient, by
the parity-corrected copy of $S_4$ or three rotated disjoint triples.
Thus the permutations of the same monomial axes strictly decrease
at that step, since the diagonal kernel is abelian. There are at
most $v_l(r!)=O(r)$ decreases. This count passes to sections and
adds in extensions by intersecting and projecting. The relevant
nonshort simple groups have faithful matrix covers of dimension
$O(A)$ by the classical order formulas and~\cite[(5.6)]{Y}, using
the bounded-dimensional models for bounded rank and exceptional
Lie types. Thus the two automorphism groups have joint chain
parameter $O(A)$. Proposition~A.7 gives $2^{O(M)}$ work including
preimages, even after restricting the pair group.

\emph{Intersection in an irreducible image.}
Let $\Lambda$ act faithfully and irreducibly in short prime
dimension. We need intersection in sections of
$(\Lambda\times Z)\wr V$ with short $Z$-domain and short top
degree. Lift the operands to the cover. It suffices to equate
the paired projections on $\Lambda\wr V$ and on $Z\wr V$ in turn.
The second uses a short diagonal test. For the first, pass to
the endomorphism field and use~\cite[Lemmas~7.6--7.8]{Y}. At each
inhomogeneous split take one summand and its stabilizer, transporting
the next split to the others. The stabilizer of a child preserves
its parent, so all transitions can be recorded with these common
identifications. The number of final summands is short. On each,
the matrix algebras from the active chief layers generate the full
endomorphism algebra. Align the permutations of the copies, summands
and layer labels by short diagonal tests. On a nonabelian layer
the conjugation action on the simple factors with their individual
arrows determines conjugation on the corresponding matrix algebra
by~\cite[Lemma~7.8 and Proposition~7.9]{Y}. Use the simple-factor
test just proved. An elementary layer of tensor dimension $b$
has a basis of $b^2$ matrix lifts indexed by its elements. Their
lines are permuted, and the scalar on each line is obtained by
comparing a nonzero entry in the transported basis. All these line
labels together are short.

At this stage there are two possible scalar discrepancies.
On an elementary layer the same line can be reached with
different multipliers. Even after agreement on all the matrix
algebras, a scalar on a whole summand can remain. We use the
same test at both stages.

For each common permutation of labels the ratio of two transitions
on a line composes as a scalar transition. Require the table of
ones to be preserved. This is again the one-row test of
\cite[Proposition~A.7]{HJ}, with no internal indices and abelian
kernel image. On a prescribed label match solve the scalar equation
over the underlying prime space. In the permutation cover compute
the full kernel of this linear action, take
a supplement meeting that kernel nilpotently by
\cite[Proposition~4.17]{Y} and restore the kernel on return. The
supplement is solvable. Use~\cite[Theorem~1.4]{LM} for vector
stabilization, obtaining transport by stabilizing a pair of vectors
on two copies with independent actions and an allowed interchange.
The cost is polynomial in the degree, dimension and characteristic.

After matching conjugations on the generating algebras, the two
transitions on each summand differ only by a scalar. Apply the
same test there. Faithfulness gives equality of the original
elements. This computation has used no general intersection in
the input group.

\emph{The short-order reduction.}
For an affine comparison in short dimension with the stated source,
process an invariant series with simple factors, retaining the
restricted group at each step and refining again if needed. On a
simple factor the kernel of the linear action acts by translations.
Their span is invariant, so either all translations occur or the
affine action factors through the faithful irreducible image. In the
first case solve by linear algebra on generators of that kernel,
correcting a lift of every image generator. In the second use the
linear and affine calculations above. All table intersections are
in sections of wreath products over this irreducible image, just
solved. Thus no call to unrestricted intersection is needed.

Finally take the product of the two given cosets and impose agreement
down a chief series as in~\cite[Proposition~12.4]{Y}. When the
coordinates agree modulo a nonabelian chief layer, agreement below
it is equivalent to equality of conjugations on that layer, since
the discrepancy is inner and its center is trivial. Apply the simple
factor calculation. On an elementary layer the action of a pair
$(a,b)$ on the discrepancy is $x\mapsto axb^{-1}$, computed in
the current quotient. It is affine with linear part conjugation.
The source consists of two copies of the original domain, and the
dimension is at most $\log|G|$, hence short. Use the affine
calculation with zero on both sides. After the last layer project
the whole pair answer. There are at most $\log|G|$ layers.
This proves the asserted local reduction and its cost.

\end{proof}

\begin{proposition}\label{gr:wide}
On faithful permutation groups
of degree $2^{O(d)}$ satisfying \eqref{gr:types}, internal coset
intersection, compatible tables and named comparison take
$2^{O(dL)}$ time, with full answers. The same holds for a quotient
when its supplied faithful cover meets the hypotheses.
\end{proposition}
\begin{proof}
For short logarithmic order apply the fixed-position calculation
to the reduction of Lemma~\ref{gr:frames}(2). This costs $2^{O(M)}$.

The recursive parameter in the remaining case is the permutation
degree. We shall partition twice. The first partition groups
points into leaves of size at most the square root of the degree.
On the domain of leaves we next group siblings together. The
bounds on the sibling actions will let us do part of the
comparison locally and pass only a smaller domain to the
recursion.

For general intersection begin with $s$ singleton cells. Throughout
write $\sigma=2^A$. Stop when $s\le\sigma^{C'}$ for a sufficiently
large fixed $C'$, since $\log(s!)$ is short there. At a larger $s$
we use the following subdivision, as in~\cite[Lemma~12.5]{Y}.
Start with the orbits. Subdivide each part of size greater than
$\sqrt s$ into a maximal system of proper blocks for its setwise
stabilizer, allowing singletons, so the action on the children is
primitive. Transport each subdivision to all translates. These
systems can be found in polynomial time by closing pairs under the
action and taking equivalence closures, successively passing to the
quotient until primitive. Children have equal sizes. Thus the
parents of nonroot leaves are disjoint and there are at most
$\sqrt s$ such parents. Whole orbits that are leaves are fixed
labels and can be omitted from the action on parts.

Each induced action on siblings of a leaf has short logarithmic
order. Indeed in primitive degree $b$ the composition length is at
most $3\log b$ and the abelian factors have product at most $b^4$
by~\cite[Lemma~4.12]{Y}. Each nonabelian factor has short logarithmic
order by~\eqref{gr:types}, using $\log(\lceil 2^{C_0A}\rceil !)$
in the first alternative. As $\log b=O(d)$, summing proves the
assertion. Apply the first partition reduction to the leaves. Each local $J$ satisfies
$\log|J|\le\sqrt s\log s$. Lift each request to its faithful
wreath product. In each copy partition the domain for $P$ into
these sibling sets, omitting the fixed orbit labels. For $J^2$ take singleton cells and in the simple factor
case take one cell per copy of its faithful domain. Include
singletons for $Z$ and a marker for each wreath copy. Thus the
number of cells is
\[
                        b\le\sqrt s\,\sigma^{O(1)}
\]
and every cell stabilizer has short log order on that cell.

Apply the partition reduction a second time. Writing $Q$ for the
action on the $b$ cells, the new faithful groups are of the form
$(Q\times B'\times Z')\wr V'$. Now $B'$ has short log order,
since the number of simple copies is short, their local actions
have short log order and the logarithm of the factorial of a short
number is short. Hence $(B'\times Z')\wr V'$ has short log order.

To intersect the two given cosets, keep their product as a coset
of pairs. Impose equality on this last short projection by pulling
back its intersection, lifting a common representative and common
generators on both sides and adjoining both kernels. Project the
surviving paired coset to $(Q\wr V')^2$ and intersect with the
diagonal. The two projections jointly determine each element,
including the common top permutation. Thus the diagonal test,
pulled back and projected to either original factor, gives exactly
the requested answer. It is a single new faithful comparison on
two copies of the cell and marker action. Its degree is at most
$\sqrt s\,\sigma^{O(1)}\le s^{3/4}$ for the chosen stopping threshold.
Start again with singleton cells there.

The two local reductions cost $2^{O(M)}$ per visit and produce
$2^{O(d)}$ recursive requests. Only the smaller cell domain passes
to the next level. The depth is $O(L)$, giving the asserted bound.
A single application of the first part for tables gives the other
comparisons, since a named test simply deletes incompatible entries.
\end{proof}

\section{Comparison on a marked set}\label{sec:marks}

A name may stand for a large class.  We compare the members of a class
over the group already obtained, for every proposed pair of classes.
Only after these comparisons do we impose the movement of the names.
Consequently the cost of a trial must be justified twice, once on
entering a class and once on continuing with the enlarged group.

For example, suppose two classes each have several possible matches
over the old data. A match of the first may require an old map that none of
the matches of the second allow. A table entry must therefore keep
the old map together with the match it permits. Even a common old
map leaves us with a further test. In the word problem we must check
the distribution across classes, and in the incidence problem we
must check how the generated systems meet and interact.

\subsection{The three inputs}

All explicit lists at entry have length $2^{O(d)}$, with entries and
exact tests of bit cost $2^{O(d)}$.  Put $A=\sqrt{dL}$.  All choices
of sufficiently small or large constants in thresholds can be made
rational.  For instance, comparisons with a rational power of $m$
can be made by raising both sides to a fixed integer power.

\topic{Words.}
Take a uniform row of a list, counting repetitions. Compare list
lengths first. New maps permute columns, preserving the actual
letters and scores. Equal rows contribute their multiplicities,
without independent permutations of their occurrences. The old
action acts on its occupied words. All self and cross entries
give full cosets for the indicated restrictions.  Write $Y$ for the
word already measured, including any old tags.  There is a prescribed
transporter on the old data preserving its law.  Partition the new
columns into nonempty disjoint sets, called slots.  For a slot $i$ write
$X_i$ for its whole word.  For each possible match $i\mapsto j$ we are
given the allowed maps on the slot \emph{together with the old map}.
They preserve the law of $(Y,X_i)$ and are closed under composition
and inversion, using also the two tables of maps within the inputs.
The projection to the old group may be proper.  Apart from these tables
the slots may move freely.  The desired maps have one common old map
and preserve the joint law of all the letters.  With one column per slot
and empty old data the initial tables require only unary comparisons.

\topic{Generated systems.}
Let $S$ be an attained closed system of positive weight, with its
prescribed maps.  Weight is additive on disjoint sets.  The exterior
is partitioned into orbits over $S$, each of weight at least
$\gamma\operatorname{wt}(S)$ for a fixed $\gamma>0$.  A closed extension
is a union of $S$ and whole orbits.  Enlarging $S$ swallows an orbit or
puts it in a single new orbit.  On the indices, with $0$ denoting $S$,
each pair has a forward completion.  In a closed union any two entries
of a completion triple force inclusion of the third, in every order.
All these relations, the members of the orbits and the closure operation
are available and transported by the maps in question.  A mark consists
of whole exterior orbits.  We seek all legal maps on the system generated
over $S$ by the mark, preserving the mark, the old data, all earlier
prescriptions on actual members and all defining relations.  Legal maps contain the identities and are closed under
composition and inversion with matching middle data. They restrict
legally to generated subsystems with the inherited tags. Require
the above properties on each such restriction and after each
enlargement of the base, with closures and orbits taken in the
current system. The log
ratio of total weight to initial weight is $O(d)$.

\topic{Measuring progress.}
To acquire a set of indices means to include its data in the base
over which we continue the comparison, retaining the action on that
base. There are two ways in which this can make the next comparison
cheaper. The number of indices left to compare may fall considerably.
Even if it hardly falls, the acquired data may account for much of
the information in the instance. We measure these two effects
separately.

For either input let $\mathcal A$ be the current set of marked indices
(slots or orbits), $m=|\mathcal A|$, $u=\log m$ when $m>0$.  The
\emph{gain} of $B\subseteq\mathcal A$ and the remaining gain are
\begin{equation}\label{mk:gain}
 G(B)=
 \begin{cases}
 H(X_B\mid Y)&\text{for words},\\[2pt]
 \log\big(\operatorname{wt}\langle S,B\rangle/
                     \operatorname{wt}(S)\big)&\text{for generated systems},
 \end{cases}
 \qquad v=G(\mathcal A).
\end{equation}
Here $X_B=(X_i)_{i\in B}$ and entropy is in bits.  In both cases
$v=O(d)$.  Once $B$ is acquired, the remaining gain is exactly $v-G(B)$,
by the chain rule or cancellation of the intermediate weight.  In the
second case mark the new exterior orbits meeting the old remainder and
keep the old mark on its actual members.  This generates the same final
system and never increases the number of indices.

The distinction will matter when we acquire a small fraction of the
indices. The recursive call on that fraction benefits from its small
size. To pay for the continuation on almost all the indices we will
need a lower bound on the gain of the fraction acquired.

\begin{hypothesis}[Operations on attained actions]\label{mk:operations}
The following operations are available on the stated inputs, also
after the restrictions in the proof.
\begin{enumerate}
\item[(a)] On attained actions one can compare named data, occupied
collections with multiplicities and compatible tables over a common
base, taking full preimages.  Temporary names may move under this
action and additional linear groups of total natural width
$O(d)$, with preimages in the specified product.  A completed
action can be used again on its actual domain after auxiliary
coordinates have been removed.
\item[(b)] For words one can refresh the singleton tables over an enlarged
measurement, intersecting with the original prescriptions and testing
the new joint marginal.  Given an action on the slot indices over
the old data and the singleton tables, one can impose simultaneously
the tables and the whole law, with full lifts.  Allowed index actions
include those determined by occupied names as in \textup{(a)} and a
symmetric group on at most $2^{KA}$ indices for any fixed $K$.
\item[(c)] For generated systems one can adjoin one prescribed orbit over
the current base and compare its generated closure with all tags.
Also, given the movement of a family of names as in \textup{(a)}
and genuine tables on the systems generated by the individual name
classes, one can impose the joint relations on their generated union.
This includes equality on overlaps, propagation to forced members,
and simultaneous solution of all incidence rows with the same base map.
It must return lifts to all actual members.
\end{enumerate}
Each operation returns the empty set or a witness and generators for
the full homogeneous group.  Its cost is at most $2^{O(dL)}$, or one
may count these operations as oracle calls. Each is a completed
operation with a compressed answer and no unresolved call back
to free marked comparison.
\end{hypothesis}

For the tagged input in Definition~\ref{gr:law}, only the
relative reduction is available. Charge all operations in
\textup{(a),(b)} in that model, counting only the specified sparse
requests at unit cost. Use the induced action on old words. The
fully priced proposition is available only after the induction.

In applying Proposition~\ref{gr:marked} to \textup{(a)} and
\textup{(b)}, its source requirements apply to every actual subgroup,
retained product, section and lifted action used.  In particular the
private actions are on slots preserving their actual laws.  An
unrestricted product of the groups on all unsolved slots is never
offered as an attained group.  Part \textup{(c)} requires additional
incidence algorithms.

\begin{theorem}[Marked comparison]\label{mk:comparison}
Assume Hypothesis~\ref{mk:operations} on the
instances used.  A deterministic algorithm returns the full transporter
in time $2^{O(dL)}$ in each of the following cases.
\begin{enumerate}
\item[(i)] Binary columns of common mean $0<p\le 1/2$ with
$\ell=\log(1/p)\le C_p A$.  For $f_j=(x_j-p)/\sqrt{p(1-p)}$
on individual columns, $|\E f_j f_k|\le 2^{-cd}$ for
$j\ne k$, where $c>0$.
\item[(ii)] Letters carrying transported real scores $f_j$ on individual
columns.  We require exact comparisons of the conditional records
and their squared norms below, as for rational scores times a common
square root of a positive rational.  With $q_j=1$ for $f_j\ge0$ and
$-1$ otherwise, assume
\[
 \E|f_j|\ge\delta,\qquad \E f_j^2\le1,\qquad
 \|\E ff^{\mathsf T}\|_{\rm op}\le C,\qquad
 \Pr(q_j\ne q_k)\ge\delta\quad(j\ne k).
\]
All letter information is retained in the answer.
\item[(iii)] Generated systems as above, with the prescribed attained action.
\end{enumerate}
Constants in these hypotheses are fixed and positive.  With unit cost
for the operations the bound counts calls and all other work.  In this
interpretation the word cases do not use a running time conclusion for
the group algorithm.
\end{theorem}

\topic{Order of the proof.}
The argument through Proposition~\ref{jw:actual} verifies the
group operations for the word laws in our applications, counting
sparse requests at unit cost. In combining slot maps the permitted
movement of the slots is already given. The question is
which maps on their members can be used together. The corresponding
verification for generated systems is in Section~\ref{sec:designs}.

The proof under Hypothesis~\ref{mk:operations} resumes in
Section~\ref{mk:prepare}. There we must discover how to
restrict the movement of the slots. Lemma~\ref{mk:entropy} bounds
the cost of looking for a distinction among them. From
Section~\ref{mk:closure} onwards we use the same search
for slots and for exterior orbits. Proposition~\ref{mk:search}
gives the local form of \emph{Restriction-or-Linear-Structure}.
Section~\ref{mk:return} explains how to use the answers to the recursive calls
and counts the trials on both kinds of descent.

\subsection{Combining the slot maps}\label{jw:sec}

We reduce parts (a) and (b) of Hypothesis~\ref{mk:operations}
for the two word inputs of
Theorem~\ref{mk:comparison} to group computations on smaller
actions and one condition on affine modules. The reduction also
works with unit cost for sparse requests. In particular the group
used in the last comparison of the law will have short logarithmic
order even when the initial product of the private groups does not.
We give the conditions still needed at the end of the reduction.

Consider a proposed movement of the slots, together with a map
on the old data. At slot $i$ we must lift this map through the
singleton table. We call the freedom over the identity
\emph{private}. Two lists containing $i$ may each admit lifts
and yet use different choices at $i$. We must use the
same choice wherever $i$ occurs. We shall do this in stages,
imposing conditions on short lists until the group is small
enough for a direct test on whole words.

Write $n_0$ for the number of rows and $D=\max(1,\lceil\log n_0\rceil)$.
Let $\Delta$ be a lower bound for pairwise disagreement of columns.
We can take $\Delta=p/2$ in the binary case for large $d$, by
the correlation bound, and $\Delta=\delta$ in the other case.
There exist $s=O((d+1)/\Delta)$ rows separating all columns.
Indeed the probability of missing a particular pair in $s$ independent
draws is at most $\exp(-s\Delta)$. We use this list only to bound
orders. A permutation of any subset of the columns preserving its
law is determined by the images of the corresponding $s$ projected
words. Hence its group has log order at most $sD$. This applies also
to a single slot, and to the column projection after a completed
comparison. For such a slot its action on the distinct occurring
words is faithful.

\topic{Tables on at most six positions.}
Let $B_0$ be the entering group, including the given action on slot
indices. We allow restrictions of it as the computation proceeds.
Regard a slot as a position with the whole slot word as its letter.
We will add other positions with finite alphabets, each with its
index moved by $B_0$. Use ordered lists $I$ of at most six distinct
positions, including the empty list. Keep the base map and the
actual maps on the positions of $I$. For each prescribed match of
lists take the singleton conditions over a common base and impose
the law of their letters together with all old measurements.

This uses bounded products. Equality of two projections is an
intersection with a diagonal, and the occupied test on projected
words uses single-word transporters obtained by named comparison
on the letters. Keep both self tables as well as the cross table.

Iterate two tests, intersecting with all earlier requirements.
Require membership on each deletion, and require extension to
each list with one added position up to the size bound. In the
latter test the extra position has its image prescribed by the
same base map. For each possible extra match project the longer
entry onto the original list and the base. Impose these projections
by a compatible table on the extra positions, within the group for
the prescribed shorter match. Distinct extensions may use distinct
extra maps. These are coset tests. Indeed for two successive arrows
the intervening extra position agrees, so their extensions compose.
Inverses work by the inverse index movement. This proves closure
under composition and inversion at each round, hence also the
rectangle condition. Translate by a representative when working
within one prescribed match. Use all orderings with the same
updates.

A strict change at an entry empties it or at least halves its size.
At stability every allowed arrow extends to any one indicated
larger list within the bound, by successive additions. In particular
if $K_I$ denotes the group on $I$ over the base identity, all
projections $K_I\to K_J$ for $J\subseteq I$ are onto. Write $K_i$
for a singleton group. An empty cross entry on the empty list
rejects. No true solution has been lost.

The qualification about a single larger list is important.
For instance, extending a pair separately to two triples gives
agreement on the pair and the base. Testing those two extensions
together on the union would be a further condition. We enlarge the collection
of positions so that these local tests also constrain the
action on products of functions of the letters.

\topic{Functions of the measured words.}
Refine the old measurement by the vector of the $K_i$-orbits of
the observed letters on the original slots. The action on these
orbit names is determined by the base, since any two lifts differ
privately. Compare the attained vectors with their multiplicities
by the occupied test, including the old measurement. One vector
match is a named comparison on the disjoint union of the orbit
names. Call the resulting parts of the row list strata. Include
the stratum in every law test and stabilize again. If an original
table, including the empty one, shrinks at any subsequent time,
retain its restriction, discard the auxiliary positions and restart
from the original tables. This costs only polynomially many
restarts in the explicit sizes. In a stratum $X$ the letters of
any original slot $i$ form one whole $K_i$-orbit, since the
conditional law is preserved. From here through the construction
of the spaces, a change to an original table always means a
change on its actual coordinates after forgetting the auxiliary
ones. Freeze the final tables before solving their equations.

Use the inner product $\E_X fg$ on rational functions on $X$.
Write $U_i$ for the functions of the letter at $i$, and $V_j$
for the span of products of at most $j$ such functions, with
$V_0$ the constants, with the constant position moved by the
stratum action. Construct orthogonal decompositions through
degree $D$. A nonzero summand $F$ is a position, with letter the
evaluation on $F$ on rows of $X$ and a blank elsewhere. Evaluation
vectors span the dual. Use the effective action on this alphabet.
At the end of each stage each current summand will be isotypic
for its private group, meaning a sum of copies of one irreducible
rational representation. Every nonzero invariant subspace of such
a representation has the same kernel as the whole space.

Fix the base map. A map on a slot acts on every function of
its letter. For the isotypic parts used below, a nonzero
equivariant orthogonal projection between two parts lets us
recover the map on the second from the map on the first.
The key is that, by surjectivity of the private projections,
the image of the intertwiner detects the same kernel as the
whole second part.

In degree one start with the $U_i$. At degree $j>1$ start with
each span of products of two current summands in degrees
$\lfloor j/2\rfloor,\lceil j/2\rceil$. These spans generate $V_j$
by splitting products and padding with constants. The group on
the one or two input positions acts on each span, since the
multiplication takes place on the actual joint alphabet. Take
its rational isotypic parts as separate occurrences. Their indices
are transported by the base, since changing a tuple lift by a
private map fixes each part as a space. Join two occurrences if
they are nonorthogonal. A lift on the union of the two input lists
transports this relation.

We can now see the reason for the length six in the tables. An
occurrence at this stage has at most two inputs. To compare two
ways of passing between occurrences we shall use a third
occurrence as an intermediate one.

For a prescribed base map the effective map at either end of an
edge determines the other. Indeed orthogonal projection between
the two spaces is a nonzero intertwiner for the joint private group,
and its image in the second space has the same kernel as that
space, by surjectivity and isotypicity. Apply this to the difference
of two lifts. Determination extends along paths on the \emph{whole}
endpoint table. For two successive determinations extend an
endpoint arrow to the intermediate occurrence using the table
on all three input lists, of total size at most six. Induction
gives the assertion and independence of path. Conversely, from
one representative occurrence, any allowed map extends to every
other occurrence of its component, and those choices are pairwise
compatible by the same three-list test. They preserve all mutual
inner products, hence define an isometry on the span, since every
linear relation has norm zero.

Make this span one position. For its prescribed match lift a base
representative and homogeneous generators through the representative
occurrence, and include its effective private generators. Propagate
each map as above. These generate the full offered action on the
disjoint union of the occurrence alphabets, including movement of
the occurrences. The list of attained simultaneous evaluations
with counts is a list of at most $n_0$ words on this union. Impose
it by occupied comparison and use the induced action on the
attained letters. This implements the test on the span before
assuming that the offered action preserves its alphabet.

Add all these positions, stabilize the tables and split any
summand that ceases to be isotypic into its current isotypic parts.
Keep the parent and add its children with the induced alphabets.
Their movement follows from the parent as before. Stabilize and
repeat. The current leaves still give an orthogonal decomposition.
There are at most $|X|$ strict splits per degree on $X$, and
earlier degree spaces need no replacement. Keep the defining
incidences. In particular a parent's action is determined by
the original input pair and a child's by its ancestor, on their
joint tables. This follows also from the joint law, by restricting
evaluation to a subspace. A genuine map permutes the distinct
whole words with counts and thus transports all the spaces just
constructed. Every new test is necessary.

All these constructions have size $2^{O(d)}$. The private group
of a degree $j$ position is an image of a subgroup of the product
of at most $j$ original private groups, by the representative
construction and induction. Its log order is at most $jsD$.
The counts of tuple entries, of strict decreases and of restarts
are therefore $2^{O(d)}$. For the rational calculations one may
form the algebra spanned by the permutation matrices on the
attained tuple letters, growing a basis of actual matrices by
multiplication by generators. Its center is a product of number
fields by semisimplicity. For a basis $b_1,\ldots,b_r$ of the
center, some $\sum_i t^{i-1}b_i$ among $1+r^3$ consecutive integer
values starting at zero has minimal polynomial of degree $r$.
Each pair of distinct complex embeddings of the factors agrees
on at most $r-1$ values. Rational polynomial factorization and
the Chinese remainder theorem now give the isotypic projectors.

Restrict them to the indicated span by using functions constant
on equal tuple letters. The projectors have polynomial bit length
by rational linear algebra and the polynomial time factorization
algorithm of Lenstra, Lenstra and Lov\'asz~\cite{LLL}. Carry
independent subsets of the generated vectors, using a common
denominator per vector. Each projector application adds only a
polynomial bit bound independent of the entering vectors, by
clearing the matrix denominator first. Products add the two input
bounds. Expanding a balanced product tree of degree at most $D$
and its polynomially many intervening splits thus still gives
polynomial bit lengths in the explicit list sizes.

Two different bounds are needed on these actions. To represent
the large simple factors by matrices we need a bound on their
total width, allowing a factor to occur at several positions.
To call the comparison algorithms we also need an order bound
on the private choices still possible at each stage. The former
will come from growth of spaces of functions when a new factor
appears, the latter from finding a small set of positions
determining the action.

\topic{Counting the large simple factors only once.}
We give a width estimate before solving any simultaneous equations.
Call a nonabelian simple type $T$ selected if
\[
       \mu(T)>2^{C_2 A},\qquad \log |T|>C_3 d .
\]
Here $\mu$ is minimum proper index. Take $C_3d>41D$ and $C_2$
large enough that the first threshold exceeds $10(D+1)^2s$
and $10/p$ in the binary case. Increase the constants for bounded
$d$ as necessary. Use the soluble outer automorphism theorem
and the structural inputs to~\eqref{ds:trans}. We need the following
consequence of that inequality. If a transitive group of degree
$b\le n_0$ has a quotient $\prod T_i$ of selected types, then
$\sum\log\mu(T_i)\le41\log b$. We also use the point stabilizer
argument of Lemma~\ref{lem:lists} for simple sections of permutation
groups.

For a private tuple group $K$ let $R(K)$ be its smallest normal
subgroup with quotient having no selected composition factor.
The exclusion is hereditary, by the point stabilizer argument for
the small-degree types and the order bound for the others, and
is closed under extensions. Thus $R$ exists and commutes with
epimorphisms by taking images and inverse images. On every selected
chief layer $R$ acts by inner automorphisms. Indeed the number of
components is bounded by $\log|K|\le 6sD^2$, and outer automorphisms
are soluble. The inner actions give a joint epimorphism
\[
                     R(K)\longrightarrow\prod_t T_t
\]
with one coordinate for every selected composition factor.
On a selected chief layer $U/V$ the subgroup $R(K)\cap U$ covers
the layer and acts trivially on the layers above it. Prescribe the
actions from top to bottom. The kernel has no selected composition
factor by multiplicity. Hence the coordinates are intrinsic, being
given by the kernels of all selected simple quotients of $R(K)$,
up to isomorphism of the images.

Every coordinate at a singleton pulls back to one on a tuple
containing it. Conversely the kernel on all pulled-back coordinates
embeds in a product of the excluded kernels, so there are no other
tuple coordinates. On pairs identify equal pullback kernels, using
the isomorphism of the two images given by this pullback.
Surjectivity on triples gives transitivity and equality of the
induced isomorphisms along paths. This construction commutes
with all table arrows. No two coordinates of one position are
identified. Write $S_i$ for its set of classes.

For a coordinate $t$ take the least normal subgroup $P_t$ of
$R(K)$ covering $T_t$. It exists since commutators show that the
intersection of two such subgroups still covers $T_t$. It is
trivial on other coordinates by joint surjectivity. Under a tuple
projection it maps onto the corresponding least lift if present,
by taking images and inverse images. Otherwise it maps trivially,
since the kernel of that projection must cover $T_t$. In particular,
if $t\in S_i$ is absent from $S_F\cup S_G$, each element of
$P_t$ at $i$ lifts with identity on $F,G$ in that triple.
Conjugation in $K_i$ permutes the coordinates and preserves the
subset shared with any given other position by pair surjectivity.

We count a class when it first occurs in an ordered list of
slots. First fix a stratum. Only the new classes that move a
letter there contribute to the growth estimate on that stratum.
We shall then average over the original rows to include the
other classes.

At a stable stage through degree $l$, choose any $b\le l$ original
slots in order. In a stratum let $D_j$ be the sum of leaves of
$V_j$ whose classes are contained in the union through the first
$j$ slots, taking $D_0=V_0$. If a product from $U_i F$ projects
nontrivially on a leaf $G$, then
\[
                         S_G\subseteq S_i\cup S_F .
\]
Indeed its projected span is nonzero and invariant for the
effective isotypic group on $G$. The kernel on the two inputs
fixes that span pointwise, so fixes $G$. Apply the least-lift
property. The same proof works for any two input leaves.
Consequently every current leaf in degree $j$ uses classes from
at most $j$ original slots. A retained parent also has this bound
by its determining input list, regardless of later restrictions.

For the next slot $i$ let $N$ be the product of the $P_t$ of
its newly appearing classes. This is normal in $K_i$, so its
orbits on the attained letters of $i$ in $X$ have equal size $m$.
The bilinear forms on $D_j$
\[
             Q_a(f,g)=\E_X \mathbf1_{\{i=a\}}fg
\]
agree for letters $a$ in one such orbit. Expand the arguments
in leaves and use the separate triple lifts above. The sum of
the forms is positive definite. The spaces
$\mathbf1_{\{i=a\}}D_j$ have disjoint supports and dimensions
$\operatorname{rank}Q_a$, and lie in $D_{j+1}$ by the product rule.
Taking one representative per orbit therefore gives
\[
                    \dim D_{j+1}\ge m\dim D_j .
\]

Call a fresh class active at a row if its $P_t$ moves the letter
there. The action of $N$ on the orbit of that letter maps jointly
onto all active fresh simple coordinates. Indeed if the orbit
kernel covered $T_t$, its intersection with $P_t$ would do so
by commutation. This intersection is normal in $P_t$. Intersect
its conjugates by $R(K_i)$, still normal in $P_t$ and still covering
$T_t$ by the same commutator argument. Minimality would put $P_t$
in the orbit kernel. This proves the assertion. By~\eqref{ds:trans}
and the dimension inequality, the sum of $\log\mu(T_t)$ for classes
active on first appearance at any one row is at most $41D$.

Each fresh class before testing activity moves some column orbit
by faithfulness. This orbit has size at least $\mu(T_t)$ by the
same kernel argument applied to $P_t$ alone. In the binary case
the fraction of ones on that orbit has variance at most
$p(\mu(T_t)^{-1}+2^{-cd})$ and mean $p$. Constancy of the letters
on the orbit puts this fraction at distance at least $p$ from its
mean, so has probability at most $1/2$ for large $d$. In the
other case use sign disagreement of two members of the orbit.
Averaging over the original rows, with no independence assumption
between strata, gives
\begin{equation}\label{jw:width}
          \sum_{t\in\bigcup_{a=1}^{b}S_{i_a}}\log\mu(T_t)=O(D).
\end{equation}
At $l=D$ this bounds the union over all positions. Otherwise one
could choose $D$ original slots each contributing a new class,
contradicting the bound since $C_2A$ tends to infinity. At earlier
stages it bounds each individual position. Before any test creating
a new position, its private group is the image of the previous
stable determining tuple, so the sum there is bounded by twice
the individual bound. At degree one use the same orbit and
activity argument directly on a single genuine slot, taking all
its classes at once and using its word orbits of size at most $n_0$.
This last argument applies to every subgroup of a completed
physical column action as well.

\topic{A common series and the order at every step.}
Freeze the final tables on all positions, with their current
base $B_0$. Start with the independent product of the singleton
choices over this base, using arbitrary lifts of its generators
and of a cross representative. This is a permutation cover for
storing maps. No comparison on the full product is needed.

Choose a common sequence of ascending socle steps on the $K_i$
on both sides. Starting with $W_i^0=1$, in $K_i/W_i^a$ take
either the product of all nonabelian minimal normal subgroups or
the sum of all elementary minimal normals of one specified prime.
Take its inverse image as $W_i^{a+1}$. Use one choice throughout
each step, making progress somewhere, and allowing zero layers.
This gives characteristic subgroups, transported by every singleton
arrow. Write $W^a(J)$ for the result of these first $a$ steps on
any group $J$, and $W^a=\prod_i W_i^a$ on the cover.

We will solve the tuple requirements modulo $W^a$ with $a$ decreasing.
At that stage one requires membership of each restriction in
the image of its frozen table. This permits a separate correction
at each tuple by its own denominator. Let $H$ be the kernel over
$B_0$ of any homogeneous group satisfying these tests. Then
\[
 H\le\prod_i K_i/W_i^a,\qquad
 \operatorname{pr}_I H\le \operatorname{image}(K_I)
                      \quad (|I|\le 6).
\]
We claim that, uniformly in $a$,
\begin{equation}\label{jw:order}
                 \log|H|\le sD\cdot sD^2 .
\end{equation}

Here is the elementary fact about the common series that we use.
If $J$ is subdirect in a product $\prod J_i$, then
\[
                       W^a(J)=J\cap\prod W^a(J_i).
\]
For the forward inclusion, an epimorphism takes each prescribed
prefix into the corresponding prefix. Indeed an invariant series
with these layer types is contained step by step in the full
prefix. Modulo the preceding prefix a semisimple elementary layer
maps to a sum of minimal normals, and a product of nonabelian
simple groups maps to such a product, with each surviving conjugacy
orbit of factors giving a minimal normal subgroup. The same
reasoning applies to the image of the series under an epimorphism.

For the reverse inclusion intersect $J$ with successive products
of prefixes. An elementary layer embeds in a sum of semisimple
$J$-modules by surjectivity. At a nonabelian layer each coordinate
projection is normal in the corresponding product of simple groups
by surjectivity. The layer is subdirect on these projections and
hence is a product of diagonal simple groups. For the latter fact
adjoin one simple coordinate at a time. Its kernel over the earlier
coordinates is full or trivial by normality. In the trivial case a
surjection from the earlier product to this simple group comes
from one factor, since the factor images are commuting normal
subgroups. This proves the fact about prefixes.

The point of using a common sequence of steps is that a rule
determining an output map from its input maps must remain valid
when those maps are known only modulo the current prefix. We
first identify the rules, then bound the number of positions
that must be specified before the rules determine all the rest.

Within one stratum say a leaf is determined if triviality on
designated generators implies triviality of its coordinate for
$h\in H$, always modulo the prefix. Start with trivial actions and
the designated leaves. Close under the following implications.
Nonorthogonality of two leaves gives determination in either
direction. A nonzero triple product expectation on three leaves
gives determination from any two to the third. For actual maps
this is the projection argument used in proving~\eqref{jw:width}.
For the quotient statement take the private tuple group and map
it onto its input projection. The output action factors through
that projection. A lift trivial on the inputs modulo their prefixes
thus maps into the output prefix by the subdirect fact and the
epimorphism property. Membership in the image of the tuple table
suffices to apply this to $h$.

Every degree-one leaf contains a function nonvanishing throughout
$X$. Indeed each constituent occurrence is an invariant nonzero
space of functions on one transitive letter set, so evaluation is
nonzero at every letter. One can avoid the finitely many kernels
over $\mathbb Q$. No initial degree-one component loses any of
its private image during stabilization. Its effective action was
determined by one occurrence and the stable pair with that
occurrence's original slot still projects onto the whole slot
group. The actions agree on the occurrence by the pair law.
Initially the component was isotypic, since adjacent occurrences
have an intertwiner and hence the same irreducible type under
their identified effective group, and the component is an image
of their sum. Thus no degree-one split intervenes while the original
tables stay unchanged.

If some degree-one leaf $F$ has not been reached by the implications,
designate it and close again. Let $Z_j,Z'_j$ be the spans of the
reached leaves in degree $j$ before and after the addition. Then
$Z_j\subseteq Z_{j+1}$ by nonorthogonality and the inclusion of
the degree spaces. For $f\in F$ nonvanishing, $fZ_j$ has dimension
$\dim Z_j$ and lies in $Z'_{j+1}$. Every leaf it meets by nonzero
projection is new, since otherwise the triple rule would already
have reached $F$. Hence
\[
                 \dim Z'_{j+1}\ge 2\dim Z_j\qquad (j<D).
\]
Starting with the constants, at most $D$ additions suffice. If
we reach the dimension $2^D$, the reached space is the whole
function space and nonorthogonality gives all degree-one leaves.

So far the dimension argument has worked on just one stratum.
To pass to all the slots it suffices to repeat it on the strata
needed to distinguish the columns. This is where the separating
rows chosen at the beginning enter the order estimate.

Do this on the strata of the $s$ separating rows. Suppose $h$ is
trivial on the designated leaves. For each original slot $i$
project every reached degree-one leaf on these strata onto $U_i$.
Each projected space is invariant under $K_i$, and its action is
determined by the leaf by the pair law. In the image group on
that space, the coordinate of $h$ is therefore in the corresponding
prefix. This holds for \emph{every} representative at $i$, by the
epimorphism property. These projections span the $U_i$ on the
selected strata, so the combined action is faithful by separation.
Apply the subdirect fact to $K_i$ on those images. This proves
triviality modulo $W_i^a$ without a common choice of tuple lifts.

Every leaf on every stratum is now determined from original slots,
by the same product argument with the input groups on actual slots
allowed as well. A retained parent acts on all its final leaves by
the pair tables and embeds subdirectly in their groups. Apply
the prefix fact once more. Thus $h=1$, proving~\eqref{jw:order}
from at most $sD$ determining positions of log order at most $sD^2$.

\topic{The common motion in a quotient.}
One can keep the large simple actions aligned even while the
prefixes differ on different occurrences of a class. At position
$i$ call a coordinate $t$ visible if $P_t\not\le W_i^a$.
Visibility is transported by all singleton arrows. On the visible
coordinates $W_i^a$ acts trivially, including the isomorphisms of
the simple groups. Indeed $W_i^a\cap R(K_i)$ projects trivially
there by minimality. Commuting $W_i^a$ with $R(K_i)$ now gives
the assertion by joint surjectivity. Conversely, the intersection
covers each invisible coordinate. Thus visibility can be tested
on the marked quotients without constructing the least lifts.

Hence the action by conjugation
on those coordinates descends to $K_i/W_i^a$. Its kernel has no
selected factor. To see this, intersect its preimage with $R(K_i)$.
The inner actions on visible coordinates are trivial, and the
product on the invisible coordinates is covered already by
$W_i^a\cap R(K_i)$ using the corresponding $P_t$. What remains
is an image of the kernel on all coordinates. Above $R(K_i)$
there is no selected factor either.

For any arrow satisfying the tuple tests modulo $W^a$, the induced
maps on visible occurrences of a class agree under the pair
identifications. Indeed the arrow has a lift in that pair table,
and changing its representatives by the denominators has no effect.
The inverse arrow gives the inverse common movement. Thus there
is one action on the classes visible somewhere, with all their
simple isomorphisms, even for a group moving the positions.
Its kernel over the original base embeds in a product of the
excluded kernels just described. Its total weight, counting
$\log\mu$ once per class, is $O(d)$ by~\eqref{jw:width}.
This proves alignment for the whole group at each return from
a layer, without independent choices of class images at the slots.
For a bounded tuple before a return one may also retain each of
its positions separately at bounded additional weight.

\topic{Solving a layer.}
At the full denominator every base arrow is allowed by stability.
Suppose the answer modulo $W^{a+1}$ has been obtained and use
it as the new base $B$. Lift to the previous cover, now working
modulo $W^a$. Before tests the kernel over $B$ is exactly the
independent product of the $W_i^{a+1}/W_i^a$. Store this product
by generators. For each list of at most six positions retain
the map in $B$ and its local lifts. Intersect with the image
of the frozen table, allowing the separate corrections specified
above. In particular all coordinates used together on this list
come from \emph{one} frozen arrow. To form such a section one
projects the preimage of $B$ to $B$ and the indicated actual
coordinates and divides by their denominators, retaining lifts.
Its extra log order is at most $6sD^2$. Apply the two stabilization
tests again with $B$ as base. Restrict $B$ by the empty list.
After this, the singleton choices over it again give independent
lifts before the larger rows are imposed.

Write $E_i$ and $L_I$ for the resulting singleton and tuple
kernels over the new base identity. The latter project onto
the former, and onto one another for every inclusion. They are
normal in the corresponding images of the \emph{frozen} $K_i$
and $K_I$. Indeed initially the tuple kernel is the image of
\[
                    K_I\cap\prod_{i\in I}W_i^{a+1}
\]
modulo the denominators. Any such choice extends by the identity
off this tuple in the unrestricted lift of the base identity.

In a deletion test take inverse images and intersect. In an
extension test intersect the projections from all larger lists,
since the base identity prescribes each index itself. These
operations preserve normality by surjectivity of the frozen
projections. This argument only concerns the identity fibers.
It does not require the new base to contain arbitrary frozen
arrows. Thus in a nonabelian step $E_i$ is still a product of
simple factors, and in an elementary step it is a vector space
over the common prime field.

We now have to make the choices at the singletons agree with
all tuple tables at once. The two kinds of layers lead to
different equations. For nonabelian simple factors we can
propagate a value along pairs. For vector spaces, an equation
on three entries can leave each pair unrestricted.

In a nonabelian step $L_I$ is a product of diagonal groups on
the simple factors of the $E_i$, by the subdirect argument above.
Its equations are all pair equations, since each diagonal is
defined by its projections on pairs. This holds also for a coset
over a specified base map, by translating by one tuple lift.
These projections are exactly the current pair tables by
stability. More explicitly, choose any singleton lifts of that
base map and write a choice at each position by its simple
coordinates relative to these lifts. A linked pair of coordinates
then has a bijection between their allowed values. A pair at the
same position is unrestricted. Links at distinct positions
compose by the table on the three positions, since any allowed
endpoint pair extends to the middle position. In particular a
path cannot link distinct coordinates at one position, and any
two paths give the same bijection. For a return to the starting
position one uses that every singleton choice extends to the
intermediate positions. Choose one value per connected component
and propagate. This satisfies all pairs, hence all tuples.

For implementation one projects the simple diagonal with its
translating element and lifts a given value through the projection.
No enumeration of a simple group is required. Do this for a
representative and homogeneous base generators. Adjoin the
homogeneous choices propagated from generators at each component
root separately. This gives the full answer at the step.

\topic{The obstruction to simultaneous correction.}
Here a row of equations corresponds to a tuple of positions.
Changing a singleton lift changes every row containing that
position by the same correction in that coordinate. A row sees
the correction only modulo its homogeneous solutions. We quotient
out the effect of all such simultaneous changes.

In an elementary step put
\begin{equation}\label{jw:aff}
 E=\bigoplus_i E_i,\qquad
 U=\bigoplus_I E|_I/L_I,\qquad
 \partial x=(x|_I+L_I)_I,\qquad V=U/\partial E .
\end{equation}
For a base arrow choose independent singleton lifts and compare
their restrictions with one lift in each tuple table. Take the
differences in the target coordinates modulo $L_I$. This gives
an element of $U$ independent of the tuple lifts. Changing the
singleton choices adds $\partial x$. Conjugation gives well-defined
linear transports on the $E_i$, since they are abelian. These
transports carry $L_I$ to its target by using a tuple lift.
Composition of the chosen lifts therefore adds the discrepancies
with the earlier one transported by the later map. Their classes
in $V$ give an affine action, with the offset of a cross
representative included. No group splitting is needed. Precisely
the arrows carrying zero to zero admit simultaneous lifts.

Once this comparison has been made, solve the linear equation
for the correction $x$ on one representative and its products
with the homogeneous generators. Use relative products and a
basis of $\ker\partial$ for the full lift.

For a fixed base arrow this is a linear system. The group
problem is to find \emph{all} base arrows for which it is
consistent. We shall read the class of the discrepancy by
evaluating linear functionals on it. A family spanning the dual
detects the zero class, provided its tests are imposed on the
same base arrow.

We use Proposition~\ref{rd:word} to perform this comparison
on the quotient $V$ itself. Testing coordinates of $U$ separately
would ignore the requirement that one choice of $x$ correct
all the rows.

At each return the tuple tests modulo the current denominator
hold, so~\eqref{jw:order} and the common motion apply before using
the answer at the next layer. At most $\sum_i\log|K_i|$ layers
are needed, summing over both inputs. At the last return impose
the actual joint law of all original slots with the old data by
occupied comparison, and project to the original maps. The
auxiliary conditions were necessary, and the joint law with the
original singleton conditions is sufficient. Hence this gives
the exact answer, including its homogeneous group.

\topic{The remaining group inputs.}
In the following statement a comparison of the four kinds refers
only to the numbered problems at the start of Section~\ref{sec:groups}.
In particular it does not include a simultaneous word comparison.

\begin{hypothesis}[Group and module inputs for words]\label{jw:source}
Use the structural inputs to~\eqref{ds:trans} and the soluble outer
automorphism theorem. Assume the following on the indicated
actions, uniformly under restriction and with full preimages.
\begin{enumerate}
\item The entering action has the second input of
Section~\ref{gr:inputs}. The actual selected simple sections admit
effective compatible models for their isomorphisms, using linear
actions of width $O(\log\mu(T))$ per class, allowing lifts with
soluble kernels of short log order. Assume effective computations
of the socle steps, the marked simple quotients and their induced
maps, and the projections and lifts on the given permutation
covers and their sections. Require the elementary source tests
of Section~\ref{gr:inputs}, including~\eqref{gr:weights} and the
specified lifts, on the actual groups used above. These are
the attained actions with temporary linear groups as in
Hypothesis~\ref{mk:operations}(a), the individual position groups
over their index stabilizers, the bases returned from layers,
and bounded products and sections of these groups. Include the
short symmetric action in part (b) and the restrictions and
actions before the occupied comparisons. All the resulting
problems of the four kinds must have the representations of
Section~\ref{gr:inputs}.
\item For the elementary steps require the source conditions
of Proposition~\ref{rd:word}, including part~1 on the temporary
common action and its restrictions. Use the full correction space
in~\eqref{jw:aff}.
\end{enumerate}
The cost of preparing these inputs, including failures, is
$2^{O(dL)}$ work and calls per use. No call back to marked or
joint comparison is allowed. In the relative model require these
bounds with only the normalized sparse requests at unit cost,
including in the computations of the four kinds. For the tagged
input use the individual chart bound and fixed tag of
Definition~\ref{gr:law}. The constructions of the inputs must
use only the actual actions and sections, with solvable extensions
and short permutation actions allowed.
\end{hypothesis}

The order and width bounds alone do not give the elementary
source tests. We verify the required actions for the two graph
laws and the fixed tag in the proof of Proposition~\ref{jw:actual}.

\begin{proposition}\label{jw:word}
For the two graph laws and the fixed tagged law, assume
Hypothesis~\ref{jw:source} and the four comparison algorithms
at the indicated prices. Then the construction above supplies
Hypothesis~\ref{mk:operations}(a),(b), with the relative prices
of Definition~\ref{gr:law} for the tagged law.
\end{proposition}
\begin{proof}
The order estimates above show that the ordinary calls use groups
of short log order. Indeed the entering action has this bound,
the logarithm of the order of the extra linear groups is $O(d^2)$
in total, and a symmetric group of short degree has short log
order. Within a joint comparison the kernel bound~\eqref{jw:order}
is relative to the original $B_0$ at every return. A bounded
number of additional positions costs $O(sD^2)$ in log order.
The same estimates hold in forming the initial tables. The
permutation cover with all independent choices is used only for
lifts, projections and storing generators.

For the projection in the second input keep the entering projection
and the induced common action on the visible simple classes.
The sum of the extra widths is $O(d)$ by~\eqref{jw:width} and
the model assumption. For a single additional position over its
index stabilizer use the same construction on its individual
private group. This is legitimate even if its input occurrences
move, since the private group is normal in the stabilizer action.
Before a restriction use the supplied representation and retain
it under restriction. After stabilization one may construct the
projection anew from the current groups. The kernels over the
old action have only the excluded types, by the proof for visible
coordinates, which applies also with zero prefix. These types
remain excluded under subgroups and sections. For a completed
action on actual columns one uses the single physical action on
their union with its inherited projection to the original data,
discarding the temporary choices. The single-group estimate
following~\eqref{jw:width} applies anew. The model and elementary
conditions on these actions are exactly the remaining requirements
in part~1.

For a refresh take the product of the enlarged action and the
old singleton entry, imposing equality on the common old map.
For a prescribed match this is a diagonal intersection. Test the
law of the enlarged old measurement together with the slot by
occupied comparison. Retain the slot and the full enlarged map.
These tests are necessary and sufficient for the refreshed
entry. All other named, occupied and compatible comparisons in
part (a) are among the four kinds. The preceding construction
now gives part (b). The number of ordinary tuple operations,
layers, strict changes and flag steps is $2^{O(d)}$ up to fixed
polynomial powers. In each elementary step Proposition~\ref{rd:word}
includes all preliminary trials in its $2^{O(dL)}$ bound.
Each layer returns its full answer before the next. The costs
of successive layers therefore add, giving $2^{O(dL)}$ in all.

Finally, on the tagged input every completed column action is a
subgroup of the permutation group on the actual columns, together
with the retained old action. The private group of any new
function position is an image of a subgroup of a product of
earlier private groups. Above that kernel its group acts through
the original base. The same extension statement holds for the
layer groups by their coordinate projections. The inner groups
in the common motion are actual simple sections. Permutations
of the classes have short degree and the outer and scalar
extensions add only soluble factors apart from these permutations.

One retains the induced matrix actions, without replacing their
images by free general linear groups. Thus, besides the individual
charts, every new source is obtained by the operations allowed
in Definition~\ref{gr:law}. The use of evaluations on the rows
introduces no free permutation of those rows. The proof in this
model used only the relative calculations of the four kinds,
so it can precede the induction pricing the sparse requests.
\end{proof}

\subsection{Elementary sections of an action preserving words}
\label{jw:physical}

Here we verify the module test on actual column groups. We use
the elementary group calculations of Section~\ref{ic:cycles}
below. They do not use any comparison algorithm. A separate
argument is needed for actions on a family of positions before
imposing its entire law.

The link with \eqref{gr:weights} is easiest to see on a product
of commuting cycles of order prime to the characteristic. Over
a splitting field a character is \emph{active} at a cycle if
it is nontrivial there. The product of the differences from
the identity vanishes on its space as soon as one of the
cycles is inactive. Thus we shall bound the total weight of the
cycles that can be active on one character. Here $p$ denotes
the prime in the group calculation.

\begin{lemma}\label{jw:physicalbound}
Let a permutation group $G$ on $2^{O(d)}$ columns preserve a law on
$2^{O(d)}$ words, with pairwise disagreement at least
$\Delta\ge2^{-O(A)}$. Let $P\le G$ be a $p$-subgroup, acting
faithfully on the columns. Let $J$ map to $N_G(P)$ and onto
$\prod_i S_i$, $S_i=\operatorname{SL}_{b_i}(q_i)$, with $p$-group
kernel for the latter map. All $q_i$ have characteristic $p$.
The action of $J$ on the columns may have a kernel.
Use $w_i=b_i\log q_i$,
$\sum w_i=O(d)$, $b_i\ge C L$ and $w_i\ge C A$ with sufficiently
large $C$. On every $J$-invariant elementary section of $P$, for
simultaneous coprime lifts of disjoint five-cycles
(three-cycles for $p=5$), one per five-axis block, a character active at $j_i$ cycles in direction $i$ satisfies
$\sum_i j_iw_i=O(d)$.
\end{lemma}
\begin{proof}
Use cycles of order five for $p\ne5$ and three for $p=5$, with
fixed unused axes. In applying this test we always take these
generators. As in Lemma~\ref{ic:physicalbound}, let $C_0$ be a
maximal characteristic abelian subgroup of $P$ and let $D$ be
the inverse image of the elements of order dividing $p$ in the
center of $C_P(C_0)/C_0$. Put $V=D/C_0$. We have
$Z(D)=C_P(D)=C_0$. For a word $y$ put
\[
 U_y=\operatorname{Ann}_{\widehat C_0}((C_0)_y),\qquad
 T_y=D_y C_0/C_0 .
\]
Here $D_y$ denotes the word stabilizer in $D$. Let $B_y\subseteq V^*$
be the span of the rows of the commutator forms indexed by $U_y$
as in the same lemma. On restricting to $T_y$ the kernel lies in
$(V/T_y)^*$ and the image is a quotient of
$(U_y/pU_y)\otimes(V/T_y)$. Both $\log|U_y|$ and
$\log|V/T_y|$ are $O(d)$ by the word orbit bound.

Group three cycles of one direction into a set $T$. Define
$F_T$ to comprise the words fixed by its simultaneous lift for
which $Z_T$ of Section~\ref{ic:cycles} annihilates both $U_y$ and
$B_y$. The definition uses only the lifted group and the word.
We will prove that for any disjoint collection of such triples
using at most half the axes in any direction, of total weight at
least $C_1d$ counting one $w_i$ per triple, some common conjugate
has a union of $F_T$ separating all columns.

Why is separation enough? A separating family of words has
trivial pointwise stabilizer in $P$. At the end of the
proof this will let us recover the two dual spaces from the
$U_y$ and $B_y$ of those words. For each word in the union one
factor $Z_T$ already vanishes on its two contributions. Taking
the product over the triples permits different words to use
different triples.

\emph{A dimension bound.}
Consider a product of special linear groups on between $b_i/4$
and $b_i$ axes and a $p$-extension thereof acting on prime modules
of total bit dimension $O(d)$. In each direction take
$k_i=\lfloor(b_i'-1)/5\rfloor$ five-axis groups where $b_i'$ is
the present dimension. Restrict to their simultaneous preimage and
take simple factors. The normal $p$-kernel acts trivially. If
a factor is nontrivial on $j_i$ of these groups it has dimension
at least $2^{\sum j_i}$ by the tensor decomposition over a splitting
field. Frobenius conjugation preserves the active groups. Its bit
dimension is at least $\tfrac12\log q_i$ for each active $i$,
since a diagonal with entries $c,c^{-1},1,1,1$ for $c$ primitive
retains order $q_i-1$ modulo the center. An element of order
prime to $p$ in prime dimension $l$ has order at most $p^l$ by
the eigenvalue fields. The binary case is immediate.

The active subsets occur with their full orbits under independent
permutations of the $k_i$ blocks, by lifting the normalizers.
One pattern thus costs at least
\[
      \tfrac12\max_{j_i>0}\log q_i\prod_i\binom{k_i}{j_i}
\]
bits. No $j_i\ge k_i-1$ is possible for large $C$ by the exponential
dimension bound. Discard direction $i$ if some pattern uses it
twice or more, or uses it once together with a direction having
at least as many blocks. The total discarded $\sum b_iw_i$ is
$O(d)$. Indeed $b_i^2=O(\binom{k_i}{j_i})$ in the first case
and $b_i^2=O(k_i k_l)$ in the second, with $l$ the other direction.
Every further active binomial is at least two, absorbing the
number of charges for one pattern orbit. On the remaining directions
each constituent uses at most one block in total. Let $e_i$ count
the bits of constituents active in direction $i$. Then
$\sum e_i=O(d)$. Discard also $e_i>\eta b_iw_i$ for a fixed small
$\eta>0$. On the remaining directions the common fixed space of
three cycles has bit codimension at most $3e_i/k_i=O(\eta w_i)$
by symmetry and coprime semisimplicity.

The exceptional directions in the dimension bound can depend
on the word. We therefore estimate the chance of reaching one
word first. When we pass to a pair of columns, we can average
over all words distinguishing that pair.

\emph{One conditional conjugation.}
During exposure of a uniform conjugator keep the axes of the
previously exposed triples and their duals fixed and centralize
their lifted cycles. The remaining group $J'$ still maps onto
the supported product on the unused axes, by conjugacy of
complements in the preimage of the exposed cyclic product.
Correcting a lift to normalize that product centralizes it
since the projection is fixed pointwise. The new kernel $N$
is a $p$-group. Every residual dimension is at least $b_i/2$.

Fix a word $y$. In the projected stabilizer of $y$ take successive
projection kernels in forward and reverse order as in the proof
of Lemma~\ref{ic:placement}. In either order the log indices sum
to $O(d)$. Excluding directions of total $b_iw_i$ at most
$O_\eta(d)$, that proof gives a supported product in the projected
stabilizer omitting at most an $\eta$ fraction of each remaining
dimension. Apply the dimension bound just proved over this product
in $J'_y$ to the $p$-power grades of $U_y$, to $V/T_y$, and to
\[
          N_j/((N_j\cap J'_y)N_{j+1})
\]
for a characteristic elementary central series $(N_j)$ of $N$.
The last list costs $\log|Ny|=O(d)$. With the additional exclusions
of that bound the total bad weight $\sum b_iw_i$ for this word
is still at most $C_0d$. On any remaining triple supported there
and lifted into $J'_y$, $Z_T$ kills $U_y$ by idempotence on its
grades and kills $B_y$ since the tensor uses at most two active
cycles.

Let $Q_i$ be the last derived group of the preimage of the single
remaining direction in $J'$. For a uniform element of $Q_i$,
the probability that a specified triple has its frame and duals
in the support is at least $q_i^{-O(1+\eta b_i)}$ by counting
independent 15-tuples and dual retractions. Conditional on that
frame there is a lift in the stabilizer by Schur--Zassenhaus.
All lifts belong to $Q_i$ since the quotient of the preimage by
$Q_i$ is a $p$-group. They are conjugate by $N\cap Q_i$, so the
actual lift is uniform on the whole $N$-orbit of the specified
lift. The chance of fixing $y$ is the fraction fixed on $Ny$.
It is the product of the fixed fractions on the displayed grades,
by the successive affine fibers and coprime averaging in
Lemma~\ref{ic:placement}. This costs $O(\eta w_i)$ bits. Thus,
in a direction good for $y$, the conjugate of $F_T$ contains
$y$ with probability at least $2^{-O(\eta w_i)}$.

\emph{Separating all columns.}
For a fixed disagreement set $E$ of law mass $\nu(E)\ge\Delta$,
expose triples in an order allowed to depend on $E$ and the
exposed data. As long as triples of weight at least $4C_0d$
remain, averaging the bad weights over $E$ gives one remaining
triple whose direction is good on at least half the mass of $E$.
Conditionally the conjugator is uniform on a coset of $J'$.
After translating the problem to this group, condition further
on a coset of $Q_i$, taking its uniform element on the left.
The preceding estimate holds for every starting frame in the
unused space. Thus the expected mass of $E$ in the conjugated
set is at least $\nu(E)2^{-O(\eta w_i)}/2$.

Its variance is at most $2^{-c w_i}\nu(E)$ for an absolute $c>0$.
Indeed for the matrix coefficient of the two indicator functions
in $L^2(\nu)$ remove the invariant projection, then average the
rank-one operator of the second function under $Q_i$. The result
has trace at most one and each positive eigenspace has dimension
$2^{\Omega(w_i)}$ by Lemma~\ref{ic:degree}. Chebyshev now bounds
the conditional failure probability by $2^{-c w_i/2}$, first
choosing $\eta$ small and then $C$ large. This bound holds also
before the last conditioning.

The indicator of no success times $2^{c/2}$ raised to the exposed
weight has nonincreasing conditional expectation. Stop when the
remaining weight is below $4C_0d$. Failure has probability at most
$2^{-c(C_1-4C_0)d/2}$. Take $C_1$ large enough for a union bound
over all pairs. Each event concerns the same original random
conjugator, irrespective of the order used to bound its probability.

The separating words have trivial common stabilizer in $P$, since
a column permutation fixing all of them fixes every column. Their
$U_y$ thus generate $\widehat C_0$ and the corresponding $B_y$
span $V^*$ by the commutator radical calculation. The product
of the commuting $Z_T$ annihilates both spaces, hence also their
duals, and conjugation back preserves that assertion. An active
character of sufficiently large total weight would contradict it.
Indeed keep half the active cycles in each direction rounded down
and form disjoint triples, losing at most $3\sum_i w_i$ more
weight. Finally the filtration by the conjugation on $C_0,V$
and the Hom spaces in the proof of Lemma~\ref{ic:physicalbound}
gives the asserted $O(d)$ bound on all elementary sections of $P$.
\end{proof}

\newpage
The next step concerns the group on which we make this test.
We may have already chosen lifts of the cycles in a quotient,
for instance when two actions use the same old map. We need
to keep the chosen elements together as we pass to actual
permutations. This is where we use the bound on the logarithm
of the order of the covering group.

\begin{lemma}\label{jw:cover}
For every fixed $B>0$ choose the constant $C=C(B)$ in the rank
and width hypotheses of Lemma~\ref{jw:physicalbound} sufficiently
large, allowing for the fixed support fractions in use.
Let $S=\prod_i S_i$ be as there. If $J$ maps onto $S$ with
kernel $N$ and $\log |J|\le 2^{BA}$, there is a normal perfect
subgroup $D$ mapping onto $S$ with $p$-kernel.
Thus $[D,N]$ is a normal $p$-group. In a quotient tower
$J\xrightarrow{\pi}E\to S$ of surjections with $\ker(E\to S)$
a $p$-group, $\pi(D)=E^{(\infty)}$, the stable derived subgroup.
For any $p'$-subgroup $T\le S$, every splitting $T\to E$ over
$T$ lifts exactly to $D$.
\end{lemma}
\begin{proof}
Intersect the centralizers of all nonabelian chief factors of
$J$ inside $N$. Each centralizer maps onto $S$. Indeed $N$
induces all inner automorphisms and the remaining action is
soluble by a permutation group of short degree, by solubility
of the outer groups and the bound on component count. No simple
central quotient of any $S_i$ occurs there by minimum degree
and the point stabilizer argument. Every nontrivial quotient
of $S$ has such a factor. Intersections of normal surjections
still surject by taking commutators.

Take the last derived subgroup $D$ of this intersection. Its
kernel is soluble since its projection from the numerator of
each such nonabelian chief factor is central there, hence trivial.
Induct on the kernel order for a perfect group with soluble
kernel. Modulo a minimal normal subgroup $U$ therein the kernel
is a $p$-group. If $U$ has another prime the action on it of
$D/U$ is trivial by Lemma~\ref{ic:degree} on the last derived
preimages of individual $S_i$. These generate $D/U$ since
together they leave a soluble perfect quotient. The dimension of
$U$ is short, with width cutoffs chosen after that bound. Now
$U$ is central. A Sylow $p$-subgroup of the kernel has index
$|U|$ in it, so its product with $U$ is the entire kernel.
As $U$ is central this is a direct product. The Sylow subgroup
is unique and hence normal in $D$. Modulo it we have a perfect
central extension of $S$ with kernel isomorphic to $U$. It
splits by central closedness of the
large special linear groups, since lifts of distinct perfect
factors commute. This contradicts $U\ne1$.

In the quotient tower $\pi(D)$ is perfect and normal in $E$.
It covers $S$, so $E/\pi(D)$ is an image of $\ker(E\to S)$,
hence a $p$-group. Perfection gives $\pi(D)\le E^{(\infty)}$
and solubility of the quotient gives the reverse inclusion.
Every $p'$-subgroup of $E$ therefore lies in $\pi(D)$.
Since $D\cap\ker\pi\le D\cap N$ is a $p$-group,
Schur--Zassenhaus lifts the prescribed cyclic product as a whole.
\end{proof}

\topic{Comparison of lifts.}
More generally let $E\to S$ and $\widetilde E\to S$ be
surjections with $p$-group kernels and $\pi:\widetilde E\to E$
a homomorphism over $S$, possibly not onto. For the product
$T\le S$ of the named coprime cycles fix splittings $j$ and
$\widetilde j$ in the two groups. Then
\[
      \pi\widetilde j(t)=n j(t)n^{-1}\qquad(t\in T)
      \quad\text{for some } n\in\ker(E\to S).
\]
Indeed $\pi\widetilde j$ still projects to the inclusion of $T$.
The two complements in the preimage of $T$ in $E$ are conjugate
by Schur--Zassenhaus, and each has a unique element over each
$t$. On an $E$-invariant parent with action $\rho$ pulled back
along $\pi$, $\rho(n)$ intertwines the two restrictions with
every generator identified. This compares characters without
requiring the exact lift of Lemma~\ref{jw:cover}.

\begin{lemma}\label{jw:stationary}
Use $S$, the widths and the cutoffs of Lemmas~\ref{jw:physicalbound}
and~\ref{jw:cover}. Retain a cover $E\to S$ with $p$-group kernel
and fix one splitting $j:T\to E$ of the product of disjoint
cycles of Lemma~\ref{jw:physicalbound}. Take one or two parent
sections $U/V$, elementary abelian of characteristic $p$.
For each require a group of pairs $(e,g)$ projecting onto $E$,
with $g$ normalizing both $U$ and $V$ and its conjugation action
on $U/V$ determined by $e$. On genuine columns $g$ must preserve
the law. At a constructed position use the actual allowed arrows
with their old maps and index actions, including the determining
diagrams of Section~\ref{jw:sec} or Lemma~\ref{jw:bundle}.
Assume short log order for the retained groups and
local diagrams, with the exponent fixed before the cutoffs.
On restriction retain the parent, and in a quotient presentation
take full inverse images of both ends.

For characters of $j(T)$ on a parent in a genuine column group
as in Lemma~\ref{jw:physicalbound}, $\sum_i j_iw_i=O(d)$.
For a private parent at a bounded number of stationary positions
constructed by balanced products, including those grouped in
Lemma~\ref{jw:bundle}, the bound is $O(dL)$, and $O(d)$ on the
retained directions $b_iw_i>C''dL$ for sufficiently large $C''$.
Here $j_i$ counts the active cycles in direction $i$. On the
tensor of two parents the bounds add.
\end{lemma}
\begin{proof}
For a section $U/V$ on actual columns adjoin $1\times U$ to
the given pairs. This leaves the action on $U/V$ unchanged
since $U$ acts trivially there, even if the restricted actors
did not contain $U$. The column group has short log order by
separation. Apply Lemma~\ref{jw:cover} to the resulting group
$J\to E\to S$, retaining $j(T)$ exactly. Now $1\times U$ is
normal in $J$ and contained in $N=\ker(J\to S)$. Hence
$P=[D,1\times U]\le (1\times U)\cap D$ is a $p$-group normalized
by $D$ and faithful on the actual columns. Its image in $U/V$
accounts for every nontrivial cyclic character by coprimality,
since the remaining quotient is centralized by $D$.
Apply Lemma~\ref{jw:physicalbound} to this image as a section of $P$.

At stationary positions first use Lemma~\ref{jw:cover} on the
pairs over $E$ to keep a $p$-cover with actual arrows and the
prescribed cycles. For several fixed positions filter the private
numerator by successive coordinate kernels, taking images modulo
the denominator. A character occurs on one term by coprimality.

The index of the position being tested is now fixed. Its
inputs may still move. We follow one character back to the
original columns, restricting the acting group to fix the
necessary input indices at each step. Two costs have to be
controlled along this path. We bound its length and the weight
of active cycles lost when we fix indices.

At a constructed position use a determining pair from preceding
degrees, or one input at degree one. Over a fixed old arrow
stabilizing these positions the diagram projects onto the allowed
output arrows. Its private group embeds into the product on
the inputs and maps onto the output kernel. For an isotypic
leaf use the nonzero product projection and stable tuple
projections. During construction use the representative occurrence
with which its map was defined, fixing its index first. A split
descendant at a fixed degree is obtained directly from its
initial ancestor, since the joint law identifies the descendant
evaluations as restrictions of the ancestor evaluations. Use
pair extension for surjectivity. This permits at most two descents
per degree on a path through the balanced products, hence $O(L)$
in all. Use the last stable determining diagram from which the
output arrows were obtained. For a provisional position before
tuple stabilization, use the represented input diagram that
offered its arrows. Retain that diagram when restricting the
output. Intersecting separately updated input and output tables
in the middle of a round would give no projection guarantee.

Follow one simultaneous character down such a path. Fix the one
or two predecessor indices at log index $O(d)$. The projected
stabilizer contains a product on smaller supports with
\[
                    \sum_i (b'_i-b''_i)w_i=O(d),
\]
for current ranks $b'_i$ still at least half the starting ones.
Here $b''_i$ is the next rank, possibly zero, before the additional
discard at the halfway point. Indeed the successive
projection log indices in forward and reverse orders total $O(d)$.
For cost $c_i$ in the two orders combined, omit a direction if
$c_i\ge c b'_iw_i$ for a small constant $c$. Otherwise use the
fixed-ratio linear estimate proved at the beginning of the proof
of Lemma~\ref{ic:placement}, adapting \cite[Theorem E.2.5]{GI}.
In the two projections followed by paired intersection this
loses $O(1+c_i/w_i)$ axes.
Commutators isolate the common supported groups since the
unwanted coordinates are disjoint. The additive ones cost
$O(\sum_i w_i)$. When a rank first falls below half its initial
value, discard the rest. In that direction the discarded rank
is at most the total rank already deleted, including this step.
Each direction is discarded at most once. Thus over the $O(L)$
steps the weighted loss including discards is $O(dL)$.

This estimates the loss in the projected linear group. To
continue the argument we also need the action of the surviving
cycles on the input maps. We obtain it by lifting through the
diagram that gave the output map, keeping its old component
throughout.

Conjugate as many active frames as fit into the new supports
before passing to the stabilizer. Frames include duals, so use
basis completion with a spare axis for the determinant. Loss
from rounding is $O(\sum w_i)$ per step. Align surviving lifts
with ones fixing the indices by complement conjugacy in the
preimage of the cyclic product. Let $E'$ be the preimage of
the smaller support in this index stabilizer. It still has
$p$-kernel over that support. Write $f:\mathcal D\to\mathcal O$
for the projection of the retained diagram to the group of old
and output arrows with these indices fixed. The current arrows
give a homomorphism $\theta:E'\to\mathcal O$. Use
\[
       \{(e,z)\in E'\times\mathcal D:f(z)=\theta(e)\}.
\]
It maps onto $E'$ since $f$ is onto. Lemma~\ref{jw:cover} thus
gives a new perfect $p$-cover lifting those cycles exactly.

Since $f$ keeps the old map, its restriction over the old
identity maps onto the private output group. Pull back both
ends of the private section along this restriction of $f$.
The paired lifts normalize these preimages and induce the
given action on their quotient. For the next input keep its
corresponding determining diagram from the same construction.
Filter its numerator by the kernel of the first input projection,
taking images modulo the denominator. The two terms are sections
of subgroups on the inputs. By coprime semisimplicity one still
has the given character on the surviving cycles. Continue with
that input and the restricted supported action. The single
terminal physical bound and the losses give $O(dL)$.

For retained directions the entire deletion budget $O(dL)$ is
smaller than a tenth of each initial $b_iw_i$ by choice of the
retention constant. At the outset keep a quarter of the active
frames per direction, rounded down. All fit at every step. The
physical bound on this fixed fraction gives $O(d)$ on the
original list since initial rounding costs $O(\sum w_i)$.
For a short permuted family the perfect $p$-cover fixes every
index by minimum degree. If $K$ is the index kernel, first
separate $U/((U\cap K)V)$, which it centralizes since its
commutators with $U$ lie in $U\cap K$. Then use the coordinate
filtration on $U\cap K$.

For two parents compare all corrected actions to the same $j(T)$
as above. The two intertwiners may differ. A tensor character
is a product of parent characters, so its support lies in their
union. A dual inverts the character. By coprime semisimplicity
the estimates pass to a final subquotient invariant just under
the preimage of the indicated blocks. Neither intertwiner need
preserve it.
These comparisons of characters supply no joint solution arrows.
\end{proof}

To deduce \eqref{gr:weights} when the block action descends,
conjugate the zero product of cycle differences independently
in the blocks. Each cycle normally generates its special linear
group. Differences of products telescope and the remaining
blocks commute with every term. On simple grades through a
$p$-cover the normal $p$-kernel acts trivially.

\subsection{Keeping the action on the original indices}

There is a further issue with the construction in
Section~\ref{jw:sec}. A map fixing the original slot indices may
move a stratum and with it all the new indices in that stratum.
The following modification removes that movement from the index
action used for the private layers.

\begin{lemma}\label{jw:bundle}
Use the current image of the empty table after stabilizing the
individual tables. Let $N$ be its kernel on the original slot
indices. One can group the final leaves into $N$-orbits,
called bundles, and perform the layer calculation on the bundles
and the original slots alone. Each new index then moves through
the original index action. The order bound \eqref{jw:order}
and the implications among individual positions used in the
elementary equations continue to hold. Preparation uses
$2^{O(d)}$ calls on the entering group with boundedly many
stationary positions and on corresponding sections.
\end{lemma}
\begin{proof}
At a bundle $\Omega$ use as letter the simultaneous list of
letters of its members, including blanks. Keep both the
constituent maps and their induced action on the at most $n_0$
attained letters. With a given base map the latter determines
the former by projection. Normality of $N$ gives the index
assertion, also under later restrictions if we retain these
orbits. During construction a change of this image is a decrease
of the original empty table. Keep that restriction, rebuild the
fine tables and take the new kernel orbits. After freezing we
need only preservation of the orbit partition. For a lift through
a determining pair first stabilize the chosen pair and use the
preimage in its frozen diagram. We do not assume transitivity
survives a restriction.

There are two tasks in passing from a member to its bundle.
First we need a small representation of the allowed maps of the
entire bundle. Then we have to recover, from these maps, the
implications between individual members used in
Section~\ref{jw:sec}. For the first task we exploit that
moving one witness by $N$ gives witnesses for all the members.

At degree one choose an original slot with nonzero projection
to one member of $\Omega$. At degree $j>1$ use only pairs of leaves of degrees
$\lfloor j/2\rfloor,\lceil j/2\rceil$. Choose such leaves with a product projecting nontrivially to that member.
Let $A,C$ be their bundles, using one input in degree one.
By transitivity of $N$ on $\Omega$ and stability of the tables,
every member has a witnessing tuple from the same $A,C$. Call
this a determining pair. Given the two maps and the old arrow
there is at most one output on any member from that tuple, by
isotypicity in the stable table. This applies also when two
inputs coincide. The set of all determining pairs is transported
by the old action.

Fix the image of $\Omega$ and try the image of one determining
pair. Take the two input correspondences over a common old map.
Require on every witnessing tuple from this pair of bundles that
the induced input arrows
belong to the projection of its individual table. For any two
witnesses to the same output require that they give the same
arrow there, by intersecting with a common output before projection.
These are compatible tables indexed by witnesses and pairs of
witnesses. At each specified match identity, composition and
inverse follow by retaining the common output during composition.
Only one extra individual output is needed at a time. Compute
the induced maps on all output members on the representative
and generators. Compare the list of attained simultaneous letters
with counts and old measurements by occupied comparison in this
represented input action.

So far we have used one pair of input bundles to represent the
output action. Later a proof tracing a character to the inputs
may use a different pair. We need a lift of the same output
on whichever pair is used.

Now impose the existence of lifts for \emph{every} determining pair
with the same output and base. At a specified pair match use
the preceding calculation with this pair and its image fixed,
projecting to the output and base. Impose the compatible table
on those two coordinates, using the first construction as their
representation. Equality of two such images can be imposed on
the two input diagrams by the diagonal on their induced maps.

Separate pairs can use different input lifts here. Membership
for all pairs is closed under composition and inverse because
the complete list of pairs is transported. Consequently we can
unite the first pair trials by \eqref{eq:merge}. The new private
group has log order at most the sum for the inputs, thus at most
$jsD$ at degree $j$. Every output map lifts on each determining
diagram. This gives exactly the predecessor property used in
Lemma~\ref{jw:stationary}, including in preparation when a trial
is still represented on its inputs.

Stabilize tables of at most six bundles, including original slots
as singleton bundles. Require the actual joint measurements.
Within each tuple impose by compatible comparison all individual
table requirements on lists of at most six contained members.
Project back to each individual table, including tuples with
several members of a single bundle. An individual match fixes
the match of containing bundles, so this projection is a coset
calculation. Retain strict decreases of individual tables and repeat
the individual construction and splitting, rebuilding bundles on
each change. At a fixed stratum partition the number of individual
splits and the total lengths of descending chains of retained
entries are polynomial in the explicit sizes as before. Between
such changes the bundle tables have the same chain bound. At
a stratum refinement keep the refined measurement and the old
restrictions. There are fewer than $n_0$ such refinements.
Transitivity within strata is needed on individual alphabets.

We can now pass from bundle maps back to their individual
coordinates. There is a potential loss here since the layer
calculation knows a map only up to its current denominator.
The common series used in Section~\ref{jw:sec} is what lets us
make this passage at every layer.

At stability $K_\Omega$ is subdirect on the individual private
groups. Hence by Section~\ref{jw:sec}
\[
 W^a(K_\Omega)=K_\Omega\cap\prod_{i\in\Omega}W^a(K_i).
\]
Individual projections of a bundle map modulo the prefix are
well defined and jointly faithful, also on a single layer.
Every tuple of at most six individuals is covered by at most six
bundles. Projecting representatives gives all implications for
the order calculation, proving \eqref{jw:order} on the grouped kernel.

For the affine calculation use equations and correction spaces
on bundles. For a cyclic product $T$ let $O$ be the orbit of
a fine member and $\bar O$ the orbit of its bundle. The map
$O\to\bar O$ may have several members above one bundle. An
assignment on $\bar O$ induces one on $O$ by reading each
member's coordinate from the value at its bundle. This map of
assignments commutes with $T$ and its averaging operators and
carries homogeneous solutions to homogeneous solutions on the
contained rows. To test an implication
on up to three members extend to the union of the at most three
containing orbits. The same applies to a row on up to six
positions. Repeated bundles use the very same map. This proves
the individual implications and returns vanishing on all members
to vanishing on a bundle. The orbit size cutoff is unchanged
since it bounds $|T|$. Split parents may now be dropped. The leaf
spaces span all required spaces and every genuine map induces
their maps. Sufficiency uses the last test of the original law.
\end{proof}

\subsection{Affine comparisons on the word equations}\label{rd:start}

Recall the question left by \eqref{jw:aff}. Which base arrows
admit one correction satisfying all the rows? On a grade of the
discrepancy module a \emph{reading} on $F$ is the restriction
of evaluation to a subspace $F$ of the dual. If the translates
of $F$ span the dual, agreement on the corresponding readings
determines equality on this grade. The cost lies in finding the
arrows giving agreement.

The linear image on one reading may be too large to enumerate.
We compare the readings by intersection using
Proposition~\ref{gr:wide}, whose proof has no call to the marked
comparison. In particular it applies with the relative prices of
Definition~\ref{gr:law}.

\begin{lemma}\label{rd:graph}
Let $K$ be a section of a permutation group on $2^{O(d)}$ letters
satisfying \eqref{gr:types} on the section. Let $V$ be a subquotient
of the sum of elementary coordinates repeated over the tuple
incidences of \eqref{jw:aff}, with the actual $K$-lifts. Under the
section operations of Lemma~\ref{ic:external}, affine point
transport on $V$ under $K$, or a subgroup of $K$, costs
$2^{O(dL)}$ with full lifts. The dimension of $V$ can be $2^{O(d)}$.
\end{lemma}
\begin{proof}
As in Section~\ref{ic:reading}, keep the original cover of $K$
and use independent copies of the private numerators at every
incidence. This gives a permutation cover of the semidirect product
of the sum with $K$. For a subquotient take the preimage of the
subspace with $K$ and divide by the denominator of the subquotient.
Thus we have a cover of $V\rtimes K$ of degree $2^{O(d)}$. Apply
the Sylow supplement procedure of Section~\ref{ic:reading} to the
kernel. Its output still covers $V\rtimes K$, and satisfies
\eqref{gr:types} on the faithful domain since the new kernel is
nilpotent.

For a subgroup $K_1$ and an affine offset $c$ on it, the set
$\{(c(k),k): k\in K_1\}$ is a subgroup. To carry $v$ to $v'$
intersect this subgroup with
\[
                  (v',1)(0\rtimes K_1)(-v,1).
\]
Both preimages are given by lifting the displayed generators and
adjoining the kernel. Apply Proposition~\ref{gr:wide}, then project
and take the original preimages. This needs the offset only on
$K_1$. In particular a cocycle on a subgroup is never extended to
the whole group.
\end{proof}

Here is the form needed with a moving matrix action. Take a grade
$V$ of an invariant flag, with normal kernel $K$ satisfying the
preceding lemma. Suppose a subgroup $T$ normalized by $K$ has
$[B:KT]\le2^{O(d)}$ and fixes pointwise a nonzero $K$-space
$F\le V^*$ whose $B$-translates span the dual. Use the cosets
of $KT$ as indices. At a prescribed match the current stabilizer
is a subgroup $J$ of $KT$ after transport. On $F^*$ the normal
subgroup $J\cap T$ acts by translations. The offsets of its
generators span the translation space $U$ over the prime field.
Use elimination to select a basis of $U$ from the generator
offsets, keeping the corresponding generators as lifts.
Compute the kernel one coordinate at a time, taking the kernel
of each additive offset on the preceding subgroup. The prime is
at most $2^{O(d)}$ since it divides a permutation group order on
a position alphabet. Thus each coordinate takes at most $2^{O(d)}$
cosets. Use the original covers and recompress the Schreier
generators after each step. The induced affine action on $F^*/U$
factors through
\[
                J/(J\cap T)\le KT/T\simeq K/(K\cap T).
\]
Pull it back to the corresponding subgroup of $K$. Strictly,
$U$ need be invariant only for that subgroup. Use its preimage
in the semidirect product for $F^*$ in Lemma~\ref{rd:graph}
before dividing by $U$. Return the answer to $J$ and correct
each lift by a translation from $J\cap T$, retaining the kernel.
This gives the exact coset on a reading. Merge successful
pieces by~\eqref{eq:merge}. Equality of evaluations composes
under affine transport, so the entries are compatible. Impose
them simultaneously over the actual base. Spanning gives equality
on this grade. Restrict to the resulting group and translate by a
successful arrow to continue in the next submodule. The original
readings and transports on subsequent grades remain available
under restriction. A strict flag has length at most $2^{O(d)}$.
Any covering trials are made before processing the flag, with
all solutions retained across the trials. No new trials are
multiplied in at individual grades.

\begin{proposition}\label{rd:word}
For the two graph laws and the tagged law, the affine comparison
in~\eqref{jw:aff} returns the full coset with lifts in time
$2^{O(dL)}$ at the indicated prices, under the following conditions
on the sources of Hypothesis~\ref{jw:source}(1).
Use the section and classical group inputs of
Lemma~\ref{ic:external}, and use the independently proved
intersections of Proposition~\ref{gr:wide} also in the relative
model. Allow the common simple coordinates
of \eqref{jw:width} to be prescribed together with the entering
base before constructing the final function positions. Include
this temporary product and its restrictions among the inputs of
part~1. Assume the entering action is built from genuine column
actions preserving their laws in cases \textup{(i)} and \textup{(ii)}
of Theorem~\ref{mk:comparison}, linear
coordinates of total width $O(d)$, and actions of short permutation
degree. Use boundedly many genuine laws, allowing all columns of
a completed law together. One may take subgroups and quotients
of these products retaining the indicated preimages. The common
class action is required in the same form, as a section of
the matrix and short permutation actions. The conclusion holds
also when the equations use the bundles of Lemma~\ref{jw:bundle}.
\end{proposition}

The conclusion is about solving the comparison. It does not assert
the stronger order bound on the stabilizer of a reading. We give
details of the reduction, including why a bounded number of cycles
suffices even when the disagreement is exponentially small in $A$.

The long part of the argument is to find a useful $F$. We will
bound the number of translates by finding a subgroup fixing
$F$ pointwise that, together with $K$, gives a group of small
index. For this we need to control how many
disjoint sets of axes can act simultaneously on a discrepancy.
There are two sources of movement. A matrix group can move the
positions themselves, and an element fixing a position can act
on its coefficient space. We first study the second action on
actual columns, then on products of functions. We bring the two
actions together on the functions of highest degree.

\topic{Preparation.}
First make the common simple coordinates visible. Compute the
classes by the first construction of Section~\ref{jw:sec}. Give
each class an abstract copy of its simple group and keep one
isomorphism per class, with movement among isomorphic classes.
Use the actual class identifications at each slot to impose
agreement with these isomorphisms on its singleton table.
For each prescribed slot match require that the set of its
classes go to the corresponding set and that the two actions
induce identical maps there. Use the diagonal in the supplied
faithful isomorphism models of part~1, restoring any invisible
denominators. This is an intersection on the joint old and
prescribed actions. It suffices to prescribe
the classes of original slots, since every other class comes from
them. Any global solution induces one choice simultaneously by
the pair identifications. Over the new base identity no original
private group has a selected section, by the kernel calculation
for visible classes at zero prefix. The class actions use total
width $O(d)$ and $O(d)$ classes by \eqref{jw:width}. They use
only the selected simple groups, soluble outer actions, and a
short permutation group. This also respects the relative model.

Construct the function positions afresh over this base. Refine
the strata by the private orbit names of \emph{all} positions
whenever a position in a stratum has more than one orbit on
its attained letters there. The old map determines the name
transport as for the original slots. Impose the vectors of these
names with their multiplicities, remember the refined measurement
and restart the function construction. There are at most $n_0-1$
strict stratum refinements. At a fixed partition the original
restarts are still charged to strict table decreases. Thus the
cost bound persists. At termination each leaf on its stratum
has transitive alphabet, and all private groups on positions
have no selected section by their construction from the original
kernels.

We recall the role of the preliminary projections. For a given
discrepancy, retain on each small set of positions those
assignments that extend over the prescribed unions of small
sets, iterating to stability. The surviving choices on a set
may still depend on the extension. The homogeneous assignments
measure the ambiguity between two such choices.

At each elementary layer make the preliminary projections of
Section~\ref{ic:start}, on subsets of size at most $107^{48}$,
using up to six disjoint subsets together in place of three.
The same extension test, intersection in the union section,
and linear dimension bound apply. In particular all of $\partial E$
is retained. Write $M_0$ for the resulting passing space modulo
$\partial E$ and $Y_O$ for the final homogeneous assignments on $O$.

\topic{The high factors.}
Use selection thresholds $2^{C_4 A},C_5d$ in the current base $B$
much larger than the thresholds used in the private preparation.
All selected factors occur in the entering base with its added
class actions, by the private exclusions. Their total $\log\mu$
is $O(d)$ with multiplicities. For genuine actions use the
single-group bound of Section~\ref{jw:sec}, or its sign version.
Indeed for signs the motion of two columns makes a word nonfixed
with probability at least the fixed disagreement. For matrices
use the vector calculation of Section~\ref{ds:joint} with the
higher degree threshold. The short permutation actions contribute
none. Projection to the successive coordinates gives the estimate
on subgroups and then on their quotients by taking preimages.

The threshold exceeds the short log order here. The choices of
constants can be made in this order since the extra class matrices
cost polynomial log order and the new positions have their original
bound $sD^2$ on private log order.

Pass to inner actions on the selected layers as in
Section~\ref{ic:reading}. The index has logarithm $O(dL)$.
Alternating factors have short degree by the order bound.
Classical factors of rank at most a fixed multiple of $L$ and
bounded rank exceptions among the selected groups together cost
$O(dL)$ in log order by the classical order and degree formulas.
Fix identity there, using all cosets. This leaves a projective
product with kernel $K$ satisfying \eqref{gr:types}, and supported
special linear groups $S=\operatorname{SL}_b(q)$ in its factors
with matrix prime $p$, satisfying
\begin{equation}\label{rd:large}
       w=b\log q\gg A,\qquad bw\gg d,\qquad b\gg L .
\end{equation}
Here each lower bound allows an arbitrarily large fixed constant.
Also $w=O(d)$ by Lemma~\ref{gr:degree} and the preceding
bound on the sum of the $\log\mu$ of the selected factors.

The same estimates hold on any fixed positive fraction of the
support. The normal perfect lift construction of
Section~\ref{ic:reading} still applies. Indeed the component
counts and elementary dimensions there are now at most $2^{O(A)}$,
below the degree lower bounds by \eqref{rd:large}. In particular
we have a group $J$ covering each $S$ with $p$-kernel, acting on
the actual equations. We prove that on $M_0$ the product of the
averaging complements for $48$ disjoint lifted cycles in this
direction is zero.

For a lifted cycle $u$ we use the operator that subtracts the
average over $\langle u\rangle$ from the identity. The product
$Z_T$ of these operators for a family generating $T$ retains
just the simultaneous character spaces active on every cycle. Our
first bound on the number of active cycles will depend on
$d/w$. We use it to control the cost of restricting the
conjugators. This in turn will give a bound independent of
$d/w$.

\topic{Two size bounds.}
Use blocks of $107$ axes and a prime cycle of length
$\ell\in\{101,103,107\}$ prime to $p$ and the current coefficient
prime. The block size in Lemmas~\ref{ic:degree}
and~\ref{ic:placement} can be changed to this fixed constant
throughout their proofs. We need $\ell>95$ below.
All frames are paired with their duals. In bit dimension $O(d)$
over $\F_p$, no character can be active twice on disjoint cycles
of a supported group of rank at least $b/8$. Indeed the Frobenius
orbit proof of Lemma~\ref{ic:degree} with pairs in place of
triples gives a lower bound $\Omega(bw)$, larger than this
dimension. The same conclusion holds for other fixed block sizes
and arbitrary coprime elements supported there, by the identical
count. A single such element moves rank at most $O(1/b)$ times
the dimension by conjugation and disjointness. As before these
estimates hold through $p$-kernels.

For a bounded family $P$ of disjoint lifted cycles in a $p$-cover
$J_1$ of $S$, acting on at most $2^{O(d)}$ objects, call an object
good if it is fixed and its projected stabilizer contains a
supported group of dimension at least $7b/8$ admitting the frame
of $P$. In every orbit the good fraction is at least
\[
                         \lambda=2^{-O(d/b+\log q)} .
\]
Use the first placement proof of Lemma~\ref{ic:placement}, now
deleting $O(1+d/w)$ axes by the index bound and counting all
$O(d)$ bits of the kernel orbit. There are no exceptional objects.

For any invariant probability law and any subset of mass at least
$\Delta$, a uniform conjugate of $P$ misses that subset with
probability at most
\begin{equation}\label{rd:miss}
             2^{-\Omega(w)}/(\lambda^2\Delta)
                         \le 2^{-c w}
\end{equation}
for a fixed $c>0$, by the same variance proof. The constants in
\eqref{rd:large} give the last inequality, since
$\log(1/\Delta)=O(A)$. This argument applies inside a supported
subgroup of dimension at least $b/8$, with proportional thresholds.

We need a second size bound on the grades of the $p$-kernel of
$J_1$. For the moment take $J_1$ acting on a genuine word law,
and a $p$-group $P_0$ normalized by it and acting faithfully by
law automorphisms. On every invariant elementary section of $P_0$
a simultaneous disjoint character is active on at most
\begin{equation}\label{rd:weak}
                              C(1+d/w)
\end{equation}
cycles. To prove this, use the characteristic $C,D,V'$ and spaces
$U_y,Z_y,B_y$ of Lemma~\ref{ic:physicalbound}, this time taking
$y$ to be an entire occurring word and using its stabilizer.
Their two small spaces $U_y,Z_y$ together have $O(d)$ bits.
On a good word for three cycles the product of their averaging
complements kills $U_y,B_y$ by the preceding pair bound and
the tensor description there.

Take $k=\lceil C'(1+d/w)\rceil$ disjoint families of three cycles
and one uniform conjugate of their simultaneous lift. They fit
in less than half the axes by \eqref{rd:large}. Expose the frames
and lifts successively. The remaining conjugating group fixes
the exposed frames and centralizes the exposed cycles, and still
covers the full special linear group on the unused axes by
complement conjugacy. Thus for a fixed column pair the conditional
probability that the next family misses all its distinguishing
words is at most $2^{-c' w}$, using goodness inside the remaining
support. For this application one may use as the final good sets
all fixed words on which the three factors kill the two indicated
spaces. This intrinsic property transports under $J_1$ and includes
the words good inside a remaining support. The probability of
failure for this pair is at most $2^{-c'kw}$. For large $C'$ a
union bound gives a placement separating every pair of columns.
An element fixing those words fixes every column. Hence the
corresponding $U_y$ generate $\widehat C$, and their $B_y$ span
$(V')^*$ as before. The Hom filtration and conjugacy of the lifts
give \eqref{rd:weak}.

We use \eqref{rd:weak} on the kernel in two settings. On a single
genuine slot, use the image on its actual columns together with
the supported projection. The kernel then acts faithfully there.
For the action on positions and strata take $J_0$, the image
on the entering base together with the projection to $S$.
Take the actual preimage $R\to J_0$ in the entering actions,
retaining the projection to $S$. Put $U=\ker(R\to S)$ and
$V=\ker(R\to J_0)$. The $p$-group $U/V=\ker(J_0\to S)$ need
not be abelian. For $P\in\operatorname{Syl}_p(U)$ we have
$PV=U$. Given $g\in R$, choose $u\in U$ with $ug\in N_R(P)$
by Sylow conjugacy, then $a\in P$ with $aV=u^{-1}V$.
Now $aug\in N_R(P)$ has the same image as $g$ in $J_0$.
Thus $N_R(P)\to J_0$ is onto and the correction preserves
the action on the entire quotient $P/(P\cap V)\simeq U/V$.

In $N_R(P)\to J_0\to S$ take the normal perfect primary
supplement of Lemma~\ref{jw:cover}, lifting the prescribed
cyclic product exactly. All log orders are short and $w$
satisfies \eqref{rd:large}. Pull back the elementary central
grades of $U/V$ to $P$ and filter by successive coordinate
kernels, taking images modulo each denominator. The terms are
invariant elementary sections of the corresponding images of $P$.
On each genuine or matrix coordinate \eqref{rd:weak} applies.
On a matrix coordinate use as columns the linear
functionals on a uniform vector, with disagreement at least $1/2$.
A short permutation coordinate has trivial action by this perfect
supplement, by minimum degree. This proves \eqref{rd:weak} on
the elementary central grades of the kernel in $J_0$ by coprime
semisimplicity. In particular
no bound on the accumulated kernel of the intermediate equations
has been used for this test.

\topic{Transverse frames.}
Here $J_1$ denotes either of the preceding $p$-covers with kernel
$N$. Suppose $H\le J_1$ has log index $O(d)$ and its projection
contains a supported group on $W$ deleting $t=O(1+d/w)$ axes.
Call a fixed bounded family $P$ transverse if its frame projects
to independent vectors in $W$ and, separately, to independent
covectors in the paired dual. We claim
\begin{equation}\label{rd:trans}
                   \log [N:N\cap H]-
           \log[C_N(P):C_N(P)\cap H]=O(d/b).
\end{equation}

The two indices here compare how many cosets of $N\cap H$
in $N$ we can reach with and without centralizing $P$.
We can afford to lose $O(d/b)$ bits. A direct use of the index
of $H$ would allow a loss of $O(d)$ bits, too much for the
estimate in \eqref{rd:miss}.

Let $N_j$ be an elementary central series as in
Lemma~\ref{ic:placement} and put
\[
 V_j=N_j/N_{j+1},\qquad
 E_j=N_j/((N_j\cap H)N_{j+1}).
\]
Their quotient spaces $E_j$ together have $O(d)$ bits. We show
the image of $V_j^P$ in $E_j$ has codimension
$O(\dim E_j/b)$. On the dual we need to bound
$Z=E_j^*\cap\ker(\operatorname{avg}_P)$ inside $V_j^*$.
Here $N$ acts trivially on $V_j$, so the projected stabilizer
preserves $E_j^*$. We only need its subgroup centralizing the
projected cycles to preserve $Z$. The average acts on $V_j^*$,
without any requirement that $P$ preserve $E_j^*$.

Choose bounded paired spaces $W_0,W_0^*$ in $W$ containing
both projected lists, enlarging to a perfect pairing, and a spare
paired space $W_1$ of dimension $300$ in the complement.
The fixed space of $\operatorname{SL}(W_0\oplus W_1)$ in $E_j^*$
has codimension $O(\dim E_j/b)$ by the small rank estimate and
the bounded coprime generators used in Lemma~\ref{ic:placement}.

Suppose a nonzero $\chi\in Z$ lies in this fixed space.
The supported group on the complement of $W_0$ in $W$ preserves
$Z$ since it commutes with the projected cycles. If it moves
$\chi$, choose one cycle $g$ there with
$\chi'=(g-1)\chi\ne0$ by normal generation. All cycles outside
its frame in this complement fix $\chi'$ by the pair bound.
A nonzero paired part of $W_1$ remains disjoint from the frame of
$g$, by deleting at most $107$ dimensions on each side. The group
on its sum with $W_0$ also fixes $\chi'$ since it commutes with
$g$ and fixed $\chi$. By elementary commutators through the shared
axes these groups generate the supported group on all of $W$
outside the frame of $g$. If the original complement fixed $\chi$,
use $\chi'=\chi$ and omit that frame. Thus $\chi'\in Z$ is fixed
on a support deleting only $O(t+1)$ axes to which $P$ remains
transverse.

We can now vary the frame while keeping $\chi'$ fixed.
Transversality is useful precisely because it permits this
variation even when the frame has components outside the
support. The copies must be disjoint in the full space, so
their projections have to compensate for the pairings of the
deleted components.

Conjugate the paired frame by this last group to make more than
$C(1+d/w)$ disjoint copies. Indeed keep all deleted components
unchanged, choose the projected vectors of all copies independently,
and prescribe projected covectors on their span by
\[
 \phi'_{a,k}(v'_{c,l})={\bf1}_{a=c}{\bf1}_{k=l}
                       -\phi^{\rm del}_k(v^{\rm del}_l).
\]
Primes denote projected components and the superscript denotes
the common deleted components. The full copies thus pair as the
identity. Extend the covectors independently on spare axes even
if the projected pairing is singular. Each projected
pair of lists has its former pairing, so is obtainable by a change
of basis, extending first on the common covector kernels and then
on the quotient. Adjust determinant on an unused axis. There is
room by \eqref{rd:large}. The averages of all these copies kill
$\chi'$ since the conjugators fix it. In a simultaneous character
space this requires activity on at least one cycle per copy,
contradicting \eqref{rd:weak}. This proves the codimension bound.

By coprime lifting $C_{N_j}(P)$ maps onto $V_j^P$. Its image in
$E_j$ is a quotient of the corresponding centralizer orbit factor
at $H$. Multiplying the order bounds over $j$ proves
\eqref{rd:trans}.

Two consequences will be used. First the $H$-orbit of the framed
lift has fraction at least $2^{-O(d/b+\log q)}$ in its
$J_1$-orbit. Downstairs count independent lists inside $W$ with
fixed mutual pairing and prescribed deleted components. For
length $r$ bounded there are $\prod_{j<r}(q^{b-t}-q^j)$ choices
of vectors and at least a constant times $q^{r(b-t-r)}$ choices
of independent covectors, compared with at most $q^{2rb}$ before
restriction. At a fixed projected frame all lifts are conjugate
by $N$ and the fraction realized by $N\cap H$ is precisely the
ratio in \eqref{rd:trans} before taking the log difference, in
the smaller-over-larger order. Second, any supported subgroup
inside $\operatorname{SL}(W)$ of rank at least $b/2$ fixing
both lists lifts inside $H$ centralizing the \emph{given} family.
Indeed there are at most $2^{O(d/b)}$ orbits of $N\cap H$ on
the lifts by the same bound for every lift. The supported group
acts trivially on these orbits by the minimum degree bound.
Correct a lift by $N\cap H$ to centralize the family.

\topic{Separating the physical columns.}
We give the common argument for two applications. In the first,
$J_1$ acts on one slot law with a normalized faithful $p$-group
$P_0$ as in the proof of \eqref{rd:weak}. We want two families
$P_1,P_2$ of three cycles each to detect $C\le P_0$ on their
good words. Here take the image of $J_1$ on the columns with
the supported projection retained, so the action on $P_0$ is
still defined. In the second, $J_1=J_0$ acts on strata, the
families have $24$ cycles each and we want their good strata
to detect the original private group $K_i$ at a slot $i$.
In both cases take disjoint frames and one simultaneous lift.

In the second application require that $i$ is transverse, meaning
the projected slot stabilizer contains a support $S_i$ deleting
$O(1+d/w)$ axes to which the two lists are jointly transverse.
A uniform conjugate fails this condition at any given slot with
probability $2^{-\Omega(w)}$. Indeed such a support exists by
the small-index estimate and the probability of meeting a fixed
deleted space nontrivially is at most
$(q^r-1)(q^t-1)/(q^b-1)$ for list length $r$ and deletion $t$,
and likewise for the dual. Use all actual singleton lifts over
the preimage of $S_i$ in the stabilizer in $J_0$, retaining the
element of $J_0$. Denote this group by $A_i$. It has kernel $K_i$
over this preimage. In the first application take $S_i=S$ and
$A_i=J_1$.

Call a column $x$ regular if the projection of $(A_i)_x$ admits
a support $S_{i,x}$ deleting $O(1+d/w)$ axes and still jointly
transverse. In each $A_i$-orbit all but a $2^{-\Omega(w)}$
fraction are regular by the same estimate applied to the projected
lists in $S_i$. At a pair $x,x'$ of distinct columns the set of
words distinguishing them, or of strata containing a distinguishing
word, has mass at least $\Delta$. It is invariant under the image
of the pair stabilizer in $J_1$. This subgroup has log index $O(d)$,
by the slot and ordered pair counts and the index cost of $S_i$.
If its projection contains a support with the same deletion bound
transverse to $P_j$, then the pair is distinguished on a good
word or stratum of $P_j$. Otherwise every conjugate by this
subgroup misses the set, contradicting \eqref{rd:miss} by the
first consequence of \eqref{rd:trans}.

In the second application take the kernel in $K_i$ on all words
on good strata of either family. It is normal in $K_i$, since
the singleton group fixes the strata. If nontrivial it contains a
minimal normal subgroup. Take the full characteristic socle part
$C$ of its type, either the nonabelian part or the elementary
part of its prime. If this is nonabelian or of characteristic
different from $p$, a perfect $p$-cover over $S_{i,x}$ in
$(A_i)_x$ centralizes it. Indeed such a cover exists by the
primary supplement argument since the additional log order is
short. In the elementary case use Lemma~\ref{ic:degree}. In the
nonabelian case there are too few components for a nontrivial
permutation action, outer groups are soluble, and an inner action
would give a prohibited section of $K_i$. Here a nontrivial image
of the perfect cover must still have the projective simple
section, since otherwise it is soluble. Thus if an element $z$
of the minimal normal subgroup moves a regular $x$, the projected
pair stabilizer at $x,zx$ contains $S_{i,x}$. This is impossible
by the distinguishing assertion.

Here is the reason for using two families in the abelian case.
Starting from a displacement invisible to both, we take a
difference with a lift whose image in $J_1$ centralizes the
second family. The first family will force some such difference
to be nonzero.
The new displacement has a large stabilizer and is still
invisible to the second family, giving the contradiction.

For the remaining case, including the first application, $C$ is
an abelian $p$-group. At a regular $x$ let $A_x=C/C_x$ act
regularly on $Cx$. For each family the displacements in $A_x$
preserving the restrictions to $Cx$ of all its good words, or all
words on its good strata, form a subgroup. A map fixing $x$
and centralizing the framed family in $J_1$ preserves this
subgroup. Suppose a nonzero $a$ belongs to both. In $S_{i,x}$
take a support $S'$ deleting only boundedly many further axes
which fixes the two lists of $P_2$ and to which $P_1$ is still
transverse. To obtain it take vectors annihilated by the second
covectors, dual to the first covectors and independent modulo
both vector lists, using spare axes. Prescribe their paired
covectors to vanish on the second vectors and separate the first
vectors. Enlarge in the two annihilators by a nonsingular paired
minor.

By the second consequence of \eqref{rd:trans} at the image of
$(A_i)_x$, every block cycle in $S'$ has a lift of order $\ell$
there centralizing $P_2$. Lift it further in $(A_i)_x$ inside
a perfect $p$-cover of $S_{i,x}$. Indeed restrict $(A_i)_x$
over this support. Its image in $J_1$ is a $p$-cover of
$S_{i,x}$ containing the given lift, so Lemma~\ref{jw:cover}
retains that lift exactly. If all such lifts fix $a$, the pair
$x,ax$ has projected stabilizer containing $S'$ by generation,
contradicting the distinguishing assertion for $P_1$. Thus some
lift $g$ gives $a'=(g-1)a\ne0$, still preserving the restrictions
for $P_2$.

In the same perfect cover every cycle on the paired complement
of the frame of $g$ in $S_{i,x}$ has a lift of order $\ell$
centralizing $g$, by complement conjugacy. By the two-cycle
bound on $A_x$, of log size $O(d)$, this lift fixes $a'$.
For a nonelementary $A_x$ pass through the $p$-power grades
using idempotence of the two averaging complements. The complement
is still transverse to $P_2$, since the frame of $g$ annihilates
the opposite lists of $P_2$. The pair $x,a'x$ contradicts the
distinguishing assertion for $P_2$.

So far the argument has ruled out movement of a regular column.
A small exceptional set could still support nonidentity
permutations. We exclude these by counting the distinct words
that independent choices of conjugates would produce.

An undetected element $z$ of $C$ in the first application, or
of the minimal normal subgroup in the second, therefore moves
at most a $2^{-\Omega(w)}$ fraction of each $A_i$-orbit of
columns. If it moves $x$ to $x'$, choose
$k=\lceil2(D+1)/\Delta\rceil$ independent uniform conjugators
in $A_i$. With positive probability each conjugate of $z$ fixes
the two translated endpoints of every other pair, by the union
bound $2k^2 2^{-\Omega(w)}<1$. Some occurring word distinguishes
more than $D$ of the translated pairs by averaging. Subproducts
of the corresponding conjugates give more than $2^D$ different
words by evaluation at the first endpoints, using the inverse
subproducts on words. All preserve the law, a contradiction.

This proves both detection statements. In particular the first
gives, by the characteristic group proof of \eqref{rd:weak} using
these six cycles, activity at most five on $C,V'$ and at most
ten on every invariant elementary section of $P_0$.

\topic{Passing the coefficient bound through the degrees.}
For any position $F$ take a supported group $S_F$ of rank at
least $b/2$ in the projected stabilizer in $J_0$, and all frozen
singleton arrows over its preimage with the old element retained.
Write $A_F$ for this group and $I_F$ for its kernel over $S_F$.
Then $I_F/K_F$ is a $p$-group. The log order of $A_F$ is at
most $\log|J_0|+\log|K_F|$, which is short. By \eqref{rd:large}
and Lemma~\ref{jw:cover} there is a normal perfect subgroup
$L_F$ of $A_F$ covering $S_F$ with $p$-kernel.

Every perfect $p$-cover in $A_F$ over a supported subgroup of
$S_F$ of rank at least $b/8$ lies in $L_F$, since $A_F/L_F$
is an image of $I_F$ with no corresponding simple section.
Moreover $[L_F,K_F]$ is a normal $p$-group and the quotient of
$K_F$ by it is centralized by $L_F$. Thus any nontrivial cyclic
character on an elementary section of $K_F$ invariant under such
a smaller cover occurs on an $L_F$-invariant elementary grade
of $[L_F,K_F]$, by intersection and projection along a characteristic
elementary series. This permits a fresh choice of a large support
at the preceding degree. For an original position apply the first
detection result on its genuine singleton law to $[L_F,K_F]$,
which acts faithfully there. This gives the ten-cycle activity
bound on the indicated sections.

Induct on the product degree for the leaves. Suppose a character
on such a section at $G$ is active on twelve disjoint cycles of
a perfect $p$-cover over a support of rank at least $b/2$ in its
stabilizer. Choose two preceding leaves whose product has a
nonzero projection onto $G$, using one original input at degree
one. Intersect the cover with their index stabilizers, at log
index $O(d)$. Its projection contains a support losing
$O(1+d/w)$ axes. Independently at each input choose a support
of dimension $b-O(1+d/w)$ in its own projected stabilizer in
$J_0$. Intersect all these supports as in
Lemma~\ref{ic:placement}. The common support has rank at least
$b/4$. Conjugate the cycles there and choose simultaneous lifts
fixing the input indices by complement conjugacy. Over the
common support in this stabilizer retain the resulting $p$-cover
and pair each element with all frozen tuples lifting its output
and old map together. Stability gives surjectivity onto this
cover. Lemma~\ref{jw:cover} gives a perfect primary supplement
lifting the prescribed cycles exactly.

The private tuple group is a subdirect group on the inputs with
a quotient onto $K_G$, by the nonzero product implication on
actual tables. Pull back the tested elementary section and filter
by the kernel on the first input and its image. The character
occurs on an invariant section of one input, by semisimplicity
on the cyclic product. The perfect cover projects at that input
inside its $L_F$ for the freshly chosen support. Indeed its
image in $A_F/L_F$ is trivial by the exclusion above, since
the common support still has rank at least $b/4$. Put
$R=[L_F,K_F]$. The action on $K_F/R$ is trivial, so a nontrivial
character survives in the image of the intersection of the
numerator with $R$. Filter this intersection by a characteristic
elementary series of $R$ and pass to the given denominator.
By coprimality the character occurs on one full $L_F$-invariant
grade of $R$. Induction applies to that grade on the freshly
chosen support of rank at least $b/2$, with the same cycles.

This is a contradiction. Thus twelve simultaneous active cycles
are impossible. At a slot fixed in the current equations with
such a support in its projected stabilizer, pair the preimage
of the support in the stabilizer in $J$ with all genuine
singleton representatives of its arrows. This again projects
onto that preimage, so the same argument retains the given
cycles in a perfect $p$-cover. The coefficient $E_i$ is an
elementary section of $K_i$ with this
actual action, since the ambiguity in the active elementary
layer acts trivially there. In the other characteristic even a
single cycle acts trivially on $E_i$ by Lemma~\ref{ic:degree}.

\topic{The top degree.}
The bound at a fixed position is now available. We must still
control the movement of the positions. We shall use the $48$
cycles in two families of $24$, as in the second detection
argument. Inside a good stratum, the two groups of $12$ cycles
in one family will let us propagate vanishing from individual
leaves to the whole stratum. For this propagation we need a
measure on triples of leaves whose pair marginals are products.

On each stratum $X$ the leaves in degree $D$ span all functions
on the $n_X$ distinct whole words. Indeed indicators of individual
column letters are available among the single-slot functions.
In any product with more than $D$ specified letters the binary
list of their indicator values misses a pattern, since there are
at most $2^D$ words. Expanding the indicator of that absent pattern
expresses the product by lower degrees. All word indicators thus
belong to this degree.

For the orthogonal top leaves take real orthonormal bases $e_{ir}$
in the conditional measure. The sum $\sum_r e_{ir}(z)^2$ is
constant at all words $z$ by transitivity on the attained alphabet
and invariance of its law, so equals the dimension of leaf $i$.
Summing over $i$ gives the reciprocal conditional mass of $z$,
so the distinct words are uniform. With $\mu_i=\dim(F_i)/n_X$
for the leaf space $F_i$, define
\[
       W(i,j,k)=n_X^{-2}\sum_{r,s,t}
             |\langle e_{ir} e_{js},e_{kt}\rangle_X|^2 .
\]
Parseval gives $\sum_k W(i,j,k)=\mu_i\mu_j$, with the same
identity in all three roles. Positive entries give precisely
the product implications, which persist modulo the common prefixes
by Section~\ref{jw:sec}.

For any simultaneous lifted configuration of $48$ cycles write
$T=P_1P_2$ for its two families. Say a position $i$ is zero if
$(Z_Ty)_i=0$ for every $y\in Y_O$ on its $T$-orbit $O$. Every
implication preserves this property by the extension to the union
of the relevant orbits, as in Section~\ref{ic:reading}. Take a
good stratum for $P_j$ in $J_0$. In its stabilizer in $J$ there
is a cover of a supported group on at least $7b/8$ axes containing
$P_j$, since the strata move through $J_0$. Apply the proof of
Lemma~\ref{ic:placement} inside this group to the top leaves,
using two families of twelve cycles. There are no exceptions,
since the orbit bit cost is $O(d)$ and $bw$ exceeds a sufficiently
large multiple of $d$. The supports inside the stabilizers can
all be taken of rank at least $b/2$. The proof gives the two
rounds of forcing for the prescribed $P_j$, by conjugating the
two families back within the stratum stabilizer, including the
lifts. At every good leaf for either smaller family apply those
averaging complements last. They kill its coefficient by the
preceding bound. Consequently all top leaves of the stratum are
zero.

In particular every original slot transverse to $T$ is zero.
Indeed project the top spaces to functions of that slot word
on all these good strata. The projections span the whole of
those functions, and the joint action on them is faithful on
$K_i$ by the second detection result. The pair tests give
triviality modulo the corresponding prefix on each image, by
extending the given orbit assignment to the pair of orbits and
applying $Z_T$. The value on the given slot is unchanged across
these separate tests. Use the subdirect prefix calculation of
Section~\ref{jw:sec} to obtain triviality there.

For each slot most placements are transverse. This does not yet
provide one placement transverse to every slot. Instead we
estimate the information still missing from the transverse
slots. The useful threshold here is the disagreement $\Delta$.
If strata of total mass less than $\Delta$ are lost, every pair
of columns can still be distinguished.

To cover all other slots let $I(T)$ denote the transverse ones.
Write $B_i$ for the slot words and $X$ for the stratum. In a
fixed order, for each $T$, the entropy chain rule gives
\[
 H\big((B_i)_i\mid X,(B_i)_{i\in I(T)}\big)
 \le\sum_{i\notin I(T)} H(B_i\mid X,(B_j)_{j<i}).
\]
The total on the right before omissions is at most $D$. Averaging
over a uniform conjugate of $T$ gives a placement with left side
at most $D2^{-\Omega(w)}<\Delta$. In each stratum start with
the top leaves meeting the constants or a transverse slot function
nonorthogonally and close under positive triples. These leaves
are zero. For constants this uses that an isotypic leaf with
an invariant vector has trivial action. Their span is a unital
algebra containing the functions of the transverse slots. It is
the algebra of all functions constant on the parts of its induced
partition, by interpolation on a function separating the parts.

The diagonal of its orthogonal projector is constant since it
is a sum of the indicated leaf projectors. The parts therefore
have equal size. If this algebra is proper, conditioning on the
transverse tuple leaves at least one bit on that stratum.
Consequently all leaves are zero on strata of total mass greater
than $1-\Delta$. Together these strata distinguish every pair
of columns. Apply the same subdirect return to all original
slots, then ascend the products from the original slots to all
leaves and return to their parents by the subdirect calculation.
All positions are zero.

For clarity, in the bundled calculation take the preliminary
projections on sets of bundles, keeping their full simultaneous
coordinates. Use the fine leaves throughout the product and entropy
arguments. At a fine leaf, zero now means zero in its projection
from $Z_TY_O$, where $O$ is the orbit of the containing bundle.
This is well defined by the prefix projections of
Lemma~\ref{jw:bundle}. A family fixing a leaf fixes its bundle,
and its operators can be applied last on the projected coordinate.

For each implication extend to the union of the orbits of the
containing bundles. There are at most three such orbits. All
translated bundle rows are solved there, so their projections
satisfy the fine tuple conditions, including when two leaves
belong to one bundle. The pair tests on the return to a physical
slot use the same physical coordinate throughout. The preceding
proof therefore gives zero at every fine leaf and every physical
slot, hence on the entire bundle layer by joint faithfulness in
Lemma~\ref{jw:bundle}. In this case use bundle incidences in
Lemma~\ref{rd:graph}.

We return to the ambiguity in the preliminary projections.
Vanishing on the homogeneous assignments means that applying
$Z_T$ removes the dependence on which extension was used. Thus
we may check the equations one row at a time and obtain one
simultaneous correction for the transformed discrepancy.

For any passing discrepancy, choose final representatives on each
$T$-orbit. Extend the first orbit at a row over the at most six
orbits meeting it. The changes lie in the spaces $Y_O$, so after
applying $Z_T$ those representatives solve the projected row.
This holds simultaneously on every row, proving $Z_TM_0=0$.
It passes to all placements by conjugacy.

\topic{Finishing the comparison.}
For a direction of other characteristic the argument in
Section~\ref{ic:reading} applies with $95$ in place of three
cycles. Indeed on a simple constituent every simultaneous
character is active at most $47$ times, hence at most $94$
times on its endomorphisms. In the nonscalar case the same
cross transvection argument in the complement of a maximal
family of fewer than $95$ moving blocks uses $95$ independent
functionals and $95$ independent vectors in their common kernel.
There is room by the rank threshold. The affine space of character
extensions cannot be covered by $95$ proper hyperplanes since
$\ell>95$. In the scalar case the last column character with
one nonzero coordinate per cycle again gives a regular orbit.

This proves triviality of the perfect lift. In the matching
characteristic the normal primary kernel acts trivially on simple
grades and normal generation gives vanishing for $48$ disjoint
block differences. Thus exactly the fixed space construction of
Section~\ref{ic:reading} gives on each dual grade a nonzero space
$F$ fixed by $T$ with $K$ normalizing $T$ and
$[B:KT]\le2^{O(d)}$. Here $T$ denotes the lifted complementary
groups, no longer the cyclic product. Use the whole fixed space,
which is $K$-invariant. Its translates span by simplicity and
$F^*$ is a subquotient of the repeated incidence sum on $K$.

Apply Lemma~\ref{rd:graph} and the compatible comparison following
it, then lift through \eqref{jw:aff}. The only covering trials
were made on the extracted base before the flag. There are
$2^{O(d)}$ preliminary comparisons, subsets, positions and grades
up to absolute polynomial powers, apart from the stated
$2^{O(dL)}$ coset enumerations. No inference here uses a comparison
on a larger word system. In the relative model the additional
intersections on the faithful low cover use Proposition~\ref{gr:wide}
directly and generate no sparse requests. This proves
Proposition~\ref{rd:word}.

\topic{The kernel after a completed prefix.}
Here $B_0$ is the entering base of the frozen tables, including the
common class action prescribed once in the preparation. It stays
fixed throughout the successive quotient calculations.

We have just bounded the action on the obstruction to lifting a
base arrow. Once a layer has been solved, the base for the next
one includes the maps obtained at this layer. We need a bound
on the action on the kernel accumulated so far. Its elements
already satisfy the frozen tuple tests in the relevant quotient.
This will let us use the same propagation argument on actual
elements, even when some of the layers are nonabelian.

\begin{lemma}\label{rd:hom}
Let $B$ be a homogeneous group of the actual maps modulo $W^a$
satisfying all the frozen tuple conditions for any prefix $a$, with
$H=\ker(B\to B_0)$. Use the prepared positions and entering
actions of Proposition~\ref{rd:word}, allowing also the bundles
of Lemma~\ref{jw:bundle}. Suppose $J$ acts through $B$ and
covers $S=\operatorname{SL}_b(q)$ with $p$-group kernel, where
$p$ is the matrix prime and \eqref{rd:large} holds with the
indicated private exclusions. On any elementary abelian $B$-chief
factor inside $H$, the product of $48$ differences on disjoint
supported five-axis blocks is zero whenever the action descends
to $S$. In characteristic $p$ the bound of $47$ active cycles
holds on simultaneous coprime cyclic lifts through $J$, even
without descent. In other characteristics the stable derived
subgroup of $J$ acts trivially.

The same assertions hold for the chief factors of the restricted
bases used below, retaining the actual old action and the tuple
projections.
\end{lemma}
\begin{proof}
First the stable derived subgroup $J^{(\infty)}$ maps onto $S$
by perfection of $S$, so $J/J^{(\infty)}$ is a $p$-group.
If $J^{(\infty)}$ has trivial image in $B$, every coprime
cycle lift acts trivially. The conclusions follow at once,
since every descending action of $S$ is then trivial as well.
Otherwise the image of $J^{(\infty)}$ in $B$ is nontrivial and
perfect. Factoring out the image of its $p$-kernel still leaves
a nontrivial quotient of $S$. Thus $\operatorname{PSL}_b(q)$
is a section of $B$. By Lemma~\ref{gr:degree} on the given
permutation cover of degree $2^{O(d)}$ and the last-column
bound, $w=b\log q=O(d)$. Consequently $\log|S|\le bw=O(d^2)$.
Replace $J$ by its simultaneous image on $B$ and $S$, now of
short log order by \eqref{jw:order} and the entering order bound.
This preserves both the section action and the projected frames.

Use the image $J_0$ of $J$ on $B_0$ together with its projection
to $S$. Its kernel over $S$ embeds in $B_0$. Thus
\eqref{rd:weak} holds on its elementary central grades by the
calculation above on the entering genuine laws, matrix coordinates
and short permutation actions. The index and stratum actions factor
through this same $J_0$. No source estimate for the kernel of
$J\to J_0$ enters this argument.

For $c\ge a$ put $H_c=H\cap\prod_i (W_i^c/W_i^a)$.
Then $H_a=1$ and the $H_c$ form a $B$-invariant filtration up
to $H$. For $c>a$ we have
\[
               Q_c=H_c/H_{c-1}
               \ \le\ \prod_i (W_i^c/W_i^{c-1}).
\]
Use fine coordinates in this display. With bundles, the same
filtration and faithful fine projections follow from
Lemma~\ref{jw:bundle}. Every singleton representative acts on
these layers by conjugation with transport of the positions.
Changing the representative by $W_i^a$ has no effect since
$W_i^a\le W_i^{c-1}$. Every element of $Q_c$ satisfies all the
frozen fine tuple conditions over the identity modulo $W^{c-1}$,
by projecting a representative in $H_c$. In particular the
implications and subdirect prefix argument of Section~\ref{jw:sec}
apply to that element. No surjectivity of $H_c$ onto its
coordinate layers is needed.

Fix an elementary section of characteristic $r$ as in the statement.
Take the $48$ cycles of common prime order $\ell$ as above avoiding
$p,r$, and denote their simultaneous lift by $T$. For an
automorphism $u$ put $\delta_u(x)=u(x)x^{-1}$. We prove on
every $Q_c$, for each ordering of these cycles,
\begin{equation}\label{rd:comm}
            \delta_{u_{48}}\cdots\delta_{u_1}(x)=1
                         \qquad (x\in Q_c).
\end{equation}
This is an iterated operation on group elements, also on nonabelian
layers.

Use a placement as in the top degree and entropy arguments above.
At a good leaf for one of the twelve-cycle families the whole
family fixes that fine position. In an elementary layer of prime
$p$ the product of its twelve differences kills the coordinate
by the coefficient argument through the degrees. That argument
applies to the full layer $W_i^c/W_i^{c-1}$, an invariant
elementary section of the frozen private group. Indeed the
position stabilizer maps have genuine fine singleton lifts and
the ambiguity in $W_i^a$ is invisible there. Lift the family
in that stabilizer over the available supported group as in
the coefficient argument. On an elementary layer of another
prime, even if that prime is $\ell$, the lifted generators are
trivial by Lemma~\ref{ic:degree} on the perfect primary supplement.
In the elementary case we can therefore apply the twelve
operators last since all differences commute on this additive
layer.

On a nonabelian layer the perfect primary supplement acts trivially
at this position. The number of components is at most the short
log order of $K_i$, the outer groups are soluble, and a nontrivial
inner image would give an excluded projective simple section of
$K_i$. Each of the twelve generators consequently fixes the
entire $T$-orbit of the fine position and acts identically on
all its coordinate groups, by commutation with $T$ and transport
of those groups. When one such generator occurs in
\eqref{rd:comm}, the value on that orbit becomes trivial. All
subsequent operations preserve triviality on the orbit. This
argument does not interchange two nonabelian differences.

For a fixed $x$ the left side of \eqref{rd:comm} is itself an
element of $Q_c$. Its zero coordinates thus propagate directly
along the two rounds of top degree implications on every good
stratum. The return by projections to functions of each transverse
slot uses its actual pair witnesses modulo $W^{c-1}$. The entropy
bound for the chosen placement then gives zero on all top leaves
on strata of mass greater than $1-\Delta$, and hence on every
original slot by separation. The product implications and the
subdirect return from children to parents give zero throughout.
Thus \eqref{rd:comm} holds, and conjugacy of the frames and of
the simultaneous lifts gives it for every placement. This uses
only the frozen witnesses of the one element being tested.
No affine preliminary projection on a later layer is required.

Write the elementary $B$-chief factor under consideration as
$M/N$ inside $H$. Intersect the filtration with $M$ and take
images modulo $N$. Each induced term
is a $J$-invariant section of $Q_c$, so \eqref{rd:comm} gives
vanishing of the product of the $48$ linear differences on that
term. Restriction to $T$ is semisimple since $\ell\ne r$, giving
the same vanishing on the whole section. For $r\ne p$ the
assertion about the stable derived group follows already from
Lemma~\ref{ic:degree} and the short dimension bound
\eqref{jw:order}. For $r=p$ the normal $p$-kernel acts trivially
on each simple $J$-constituent. On these constituents and on the
chief factor itself when its action descends, pad the five-axis blocks to $107$ axes,
conjugate the cycles independently and use normal generation as
in Section~\ref{ic:physical}. The rank cutoff leaves room for
the padding and a spare axis. For simultaneous coprime lifts
on smaller disjoint blocks pass back from the simple constituents
by semisimplicity on the lifted cyclic product. Indeed any
character active on $48$ generators would contradict vanishing
on that sublist.

For the normal perfect lifts used above let $B$ denote the
restricted base on which the normal subgroups are constructed,
and take a $B$-chief factor in characteristic $p$. The kernel of the
supported lift in the product of the $U_i$ of
Section~\ref{ic:reading} is contained in their normal $p$-part.
This part acts trivially on the chief factor by simplicity and
normality, so the required descent holds there. For a simultaneous
character the bound of $47$ active blocks applies on each
chosen support. In Proposition~\ref{jw:promotion} we retain a
fixed positive fraction of an arbitrary list in each direction
on such a support. Thus the original list has $O(1)$ active
blocks per direction and total active weight $O(\sum_i w_i)=O(d)$.
\end{proof}

\subsection{Recursion on the physical slots}\label{pr:start}

We give the recursion used when the source calculation on a new
private kernel requires control of the motion of the positions.
We distinguish the original slots of the word problem from the
positions in one application of the private calculation. The latter
are disjoint blocks of original slots whose internal comparisons
have already been completed.

After comparing a proposed pair of blocks, we
know the possible maps inside those blocks together with their
old maps. We can treat a whole block word as one letter in the
next comparison. The law on the blocks must still be imposed,
and a permutation of the blocks may act on many such letters at
once. The recursion below asks how much freedom remains on
these blocks once the retained matrix coordinates are fixed.

Make the prescription in the preparation of
Proposition~\ref{rd:word} once, on the original slots. Denote by
$B_*$ the entering base including these common class actions and
their specified lifts. Keep the original projection on this base
throughout. In particular it determines the movement of every
original slot. We use the second input of Section~\ref{gr:inputs}
on $B_*$, with total matrix width $O(d)$ including the common
classes. We require the private groups on the original slots,
over the identity of $B_*$, to satisfy~\eqref{gr:types}. The
thresholds there are fixed before the retention threshold in
Proposition~\ref{gr:extract}. A restriction may destroy a simple
quotient. We neither choose new classes nor add fresh matrix
coordinates on account of such a restriction.

\topic{Actions retained during the recursion.}
Enlarge the current base by the actual maps on previously completed
slots, with the old measurement and their simultaneous word as
one measurement. Call the resulting base $B_0$. Its image in
$B_*$ is always a subgroup, up to a change of representatives.
Over the identity there, every original slot is stationary and
the kernel embeds in the product of the corresponding original
private groups. In particular it still satisfies~\eqref{gr:types}.
Its log order is at most
\[
                           O(d^2/\Delta).
\]
In fact a list of $O(d/\Delta)$ rows distinguishes the columns
as in Section~\ref{jw:sec}, and each of their images on the whole
completed set is one of $2^{O(d)}$ words by the joint law. A map
is determined on all these columns by the images. This is one
bound on their union, independent of the number of completions.
Thus $\log |B_0|$ is short. On entering a subproblem preserve the
current matrix rows with their flags and lifts, using only the
projection to the original coordinates for the matrix action.

If the current image on the retained product becomes proper, use
Proposition~\ref{gr:extract} within the inherited rows, retaining
the old maps in the preimage. The additional kernels over the
old projection have only omitted factors, so the lift calculation
in that proposition continues to apply. Keep both projections.
The kernel on the original matrix action has the entering types
even though the kernel on the retained product alone can contain
larger omitted factors. Ordinary comparisons can thus use the
original representation with its inherited restrictions.

There are thus two projections to follow at a transitive node.
The projection to the original matrix coordinates is used for
ordinary comparisons. The projection to the retained product
will control what its kernel can do to the blocks. For the
latter purpose we can exploit primitivity by making the
following choice of blocks.

Consider a transitive set of more than one remaining slot. Use
a maximal proper invariant partition, allowing singletons.
The action $Q$ on its $b\ge2$ blocks is primitive. Transport the
partition by the entering representative. At this node write
$C=\prod C_i$ for the retained matrix product, and put
\[
 K_* =\ker(B_0\to C),\qquad B_0=D_*K_*,\qquad P_*=[D_*,K_*]
\]
as in Proposition~\ref{gr:extract}. Here $D_*$ is the perfect
residual constructed there. All these data are taken on the
homogeneous side of the comparison.

\begin{lemma}\label{pr:motion}
Before comparing single blocks, one can either prescribe one among
$k$ matches, $2\le k=O(d)$, obtaining an invariant coarsening of
degree $b^{1/k}$ in each trial, or obtain one of the following
alternatives.
\begin{enumerate}
\item $\log |Q|=O(M)$.
\item $Q$ is isomorphic to a group between $\operatorname{Alt}(v)$
and $\Sym(v)$, with $v$ short.
\item $\log |K_*^{\rm blocks}|=O(d)$.
\end{enumerate}
In the first alternative one may test against $c_Q M$ for
a fixed sufficiently large $c_Q$, chosen after the constants
in~\eqref{me:types}. All computations take $2^{O(M)}$ time.

In the last two alternatives consider any promoted base $B$ of
short log order mapping to $B_0$, with kernel $H$ satisfying
\eqref{gr:types}, still projecting onto both $C$ and $Q$.
Write $K=\ker(B\to C)$ and $K_0$ for its kernel on the $b$ blocks.
Then $H\le K_0$ and
\begin{equation}\label{pr:bound}
       \log [K:K_0]=O(d)\qquad\text{or}\qquad
       K/K_0\text{ embeds in a symmetric group of short degree}.
\end{equation}
Here the retention cutoff is taken after the uniform constant in
the short log order of the promoted bases. In the decomposition
$B=DK$, $P=[D,K]$, $B/P=WF$ with
$W=D/P$ and $F=K/P$, the quotient $F/(K_0P/P)$ is a section
of $K/K_0$. The map to the entering base induces a surjection
$W\to D_*/P_*$ over $C$.
\end{lemma}
\begin{proof}

The proof turns on which part of the group supplies
transitivity. A normal subgroup of a primitive group is either
trivial or transitive on the points in question. When $D_*$
fixes the blocks we analyze a minimal normal subgroup of the
image of $K_*$. When $D_*$ moves the blocks, its commutator
with $K_*$ will limit the possible action of $K_*$ itself.

First suppose $D_*$ fixes the blocks. Then $Q$ is an image of
$K_*$ with the bounds~\eqref{me:types}. Take a minimal nontrivial
normal subgroup $N$ of $Q$, transitive by primitivity. We use
the normal series and simple factor operations
of~\cite[Proposition~4.17]{Y}. For a nonabelian $N$ one can
also find a simple direct factor by taking a minimal normal
subgroup of $N$ and obtain the rest by conjugation in $Q$.

If $N$ is abelian it is elementary regular. Identify the blocks
with this vector space by choosing an origin. Its point stabilizer
acts faithfully and irreducibly, since any invariant proper
nonzero subspace gives a block system by cosets. If the linear
action is primitive, apply~\cite[Proposition~9.3]{Q}. Its small
case and the index over the quasisimple group cost $O(\log b)$
bits. A deleted permutation action has degree $O(1+\log b)$
and costs $O(M)$ bits, and a large classical simple factor has
log order $O(M)$ by~\eqref{me:types}. The center costs at most
$O(\log b)$ bits. This gives the first alternative. Otherwise
find a transitive decomposition into $k\ge2$ direct summands
as in Proposition~\ref{gr:extract}. Prescribe the image of one
summand under the linear part, at index $k$. The affine cosets
of the sum of the other summands now form the required partition
of the blocks, of degree $b^{1/k}$. Use its inverse image on
the original slots.

Otherwise $N=T^k$ for a nonabelian simple group $T$. Write $Q_x$
for a point stabilizer and $U=N\cap Q_x$. Since $Q=NQ_x$,
the group $Q_x$ acts transitively by conjugation on the $k$
factors by minimality. Thus either every coordinate projection
of $U$ is full, or all are proper of the same index. In the
first case $U$ is a product of diagonal subgroups on disjoint
sets of factors, as in Proposition~\ref{gr:extract}. None can
be supported on a single factor. Such a factor would fix every
point by normality in the transitive group $N$. Consequently
$|N|\le b^2$. The centralizer of $N$ acts freely, since fixing one
point forces it to fix the whole orbit. Modulo this centralizer
$Q$ embeds in $\operatorname{Aut}(T)\wr\Sym(k)$. By the outer
automorphism bound of~\cite[Lemma~4.20]{Y},
$\log |\operatorname{Aut}(T)|=O(\log |T|)$. Thus $k=O(d)$ and
the total log order is $O(M)$.

In the second case let $U^+$ be the product of the projections
of $U$. It is normalized by $Q_x$, and $U^+Q_x$ meets $N$ in
$U^+<N$. Maximality of $Q_x$ gives $U=U^+$. Thus the point set
$N/U$ is the product of $k$ sets each of size $b^{1/k}\ge2$.
For $k\ge2$ prescribe the image of one factor under conjugation
in $Q$. The orbits of the complementary factors give the stated
partition. For $k=1$ the centralizer and automorphism bounds
give the first alternative if $\log |T|=O(M)$. Otherwise $T$
is alternating of short degree by~\eqref{me:types}. A nontrivial
centralizer would be transitive by primitivity, forcing
$|T|\le b$. Thus $Q$ is between the alternating and symmetric
groups on the natural letters, using the usual automorphism
description in degree greater than six. No permutation of these
letters has to be guessed.

Now suppose $D_*$ moves the blocks. Its image is transitive and
has order larger than $b$, since every nontrivial image contains
a retained simple section and $\log b=O(d)$. If $P_*$ fixes the
blocks, the $K_*$-image commutes with the $D_*$-image. A nontrivial
$K_*$-image would also be transitive, forcing the $D_*$-image
to have order at most $b$. So $K_*$ fixes the blocks in this case.

If $P_*$ moves the blocks, the center of its nilpotent image
is nontrivial and normal in $Q$, hence transitive. A transitive
abelian group is regular and its own centralizer here. Thus it
is the entire image of $P_*$. For a prime dividing its order
the subgroup killed by that prime is again transitive, so this
image is an elementary regular group $V$ in some characteristic
$p_0$. The linear action $Q/V$ on $V$ is faithful irreducible.
Let $D_1,K_1$ be the respective images of $D_*,K_*$ in this
linear action. They commute and generate it. The perfect $D_1$
is nontrivial, since the translations are abelian.

A simple $D_1$-submodule $X$ of $V$ and its $K_1$-translates
span $V$. These are isomorphic simple submodules by commutation.
Thus $V\simeq X^s$ as a $D_1$-module and $X$ is faithful. Put
$r=\dim_{\F_{p_0}}X$ and
$|\operatorname{End}_{D_1}X|=p_0^e$. Choose a retained simple
section $T_i$ of $D_1$ and put $a=m_i$, $w=w_i$.
Lemma~\ref{gr:degree} on the vector set of $X$ gives
$r\log p_0=\Omega(w)$. Moreover $D_1$ embeds in dimension $r/e$
over the commuting field. The alternating group on $\Omega(a)$
supported axes of $T_i$ and the linear section bound in
Section~\ref{sec:medium} give $r/e=\Omega(a)$. Therefore
\[
 \log|K_1|\le \log|\operatorname{GL}_s(p_0^e)|
 \le e s^2\log p_0
 =O\left(\frac{ds}{a}\right)
 =O\left(\frac{d^2}{aw}\right)=O(d),
\]
since $rs\log p_0=\log b=O(d)$ and $aw>s_0$.
The translations add $O(d)$ bits. This proves the third
alternative using only one moving direction.

Finally, for the promoted base, $K$ maps into $K_*$ and its
block movement factors through this map, proving~\eqref{pr:bound}
and the assertion on $F$. All nonabelian factors of $K$ are
omitted, by the assumption on $H$ and restriction in $K_*$.
The lift part of Proposition~\ref{gr:extract} applies without
another extraction. The image of $D$ lies in $D_*$ since the
quotient by $D_*$ has only omitted factors. Thus $P$ maps
into $P_*$. The induced image in $D_*/P_*$ supplements the
central kernel over $C$, so is full by perfection.
\end{proof}

At a private step the $b$ physical blocks are the original
positions of its tables. For the other positions use the bundles
of Lemma~\ref{jw:bundle}. Indeed the orbits on individual
positions of the kernel of the block action are permuted through
$Q$ by normality. Consequently $K_0$ fixes every bundle index
and every ordered tuple of these indices, including on restriction
to a subgroup. This argument does not assert trivial movement
inside a bundle or inside a physical block. Their actual internal
actions are retained in the coefficients.

\begin{proposition}\label{pr:recursion}
With the prescribed singleton tables over $B_*$ as above, the
joint comparison reduces in time $2^{O(M)}$ to the following
operations at the same price, with full coset answers.
\begin{enumerate}
\item Use the ordinary comparisons on attained actions, including
the old base with one further completed block or a short family
of independently mapped completed blocks over one base map.
\item In the last two alternatives of Lemma~\ref{pr:motion},
given all preliminary block tables, perform the private calculation
of Sections~\ref{jw:sec} and~\ref{rd:start} on those positions
with the bundles just described. At each promotion used for
a new comparison one may require that the base still maps onto
both $C$ and $Q$. A necessary proper restriction on either
projection suffices in place of the final answer.
\end{enumerate}
Both operations here use only completed lower comparisons, with
no calls to the recursion of this proposition. The reduction
holds also at relative cost as in Definition~\ref{gr:law}.
\end{proposition}
\begin{proof}
\topic{Terminal and orbit comparisons.}
An empty set of slots leaves the old conditions. For one slot
intersect its prescribed entry with the current base condition
on the common coordinates. Lift through both projections, taking
one lift of each generator and the two kernels. Then test the
law of the new word with the old measurement by occupied
comparison. This is the required full answer, including when the
base carries earlier completions. In an intransitive problem
take a current orbit and compare it with its image under the
representative. Include the full answer and the joint word
measurement in the base, and take a current orbit on the remaining
slots. Continue until exhausted or rejected. There is no restart
of the intransitive parent when such an answer has restricted a
projection. The next orbit uses precisely the new subgroup.
Every solution on the union restricts to a solution at each
earlier comparison by taking marginals, and the last measurement
is the whole required joint word.

\topic{Preliminary comparisons.}
At a transitive problem with at least two slots, use the primitive
partition above. If a coarsening prescription is made, do so
before any preliminary comparison, taking all image choices by
the corresponding stabilizer cosets. The homogeneous group
preserves the new partition and the representative gives the
target partition. Retain this partition on continuation, including
under further restrictions, taking a maximal proper coarsening
on each current transitive orbit meeting at least two parts.
A maximal coarsening can be found by repeatedly closing a pair
of parts to the smallest invariant equivalence identifying them
whenever that equivalence is proper.

Otherwise compare each pair of single blocks in a recursive call,
including self tables on both sides. Restrict the base coset to
the prescribed block movement and use the entire old measurement.
For a target self comparison use the conjugate entering action.
These $O(b^2)$ calls are made once at this node. They return
complete entries on actual block maps over the same base with
all the original singleton requirements. Such an entry carries
the joint marginal word on its block. Its kernel over the base
is in the product of the original private groups there, with
the same order bound by separation. A simultaneous match of these
entries preserving the entire law is equivalent to a solution
of the original problem on these slots.

\topic{Using the preliminary answers.}
If $b\le 2^{\lceil A\rceil}$, impose the projected entries on the common base
by a compatible table. Indeed the intermediate block of a
composition is determined by the intermediate base map, and
the complete block maps compose and invert. For the representative
and every homogeneous generator choose one lift at each block.
Adjoin the private generators independently. This gives all
choices over the common map, since the blocks are disjoint.
Their group has short log order by the individual order bound.
Impose the actual joint law by occupied comparison. This is the
short family in the first operation. As in Lemma~\ref{en:entry},
the supported perfect lifts in a source test fix its short
index set by Lemma~\ref{gr:degree}. The private terms in the
coordinate filtration thus use individual genuine block laws.

If $\log|Q|\le c_QM$ enumerate its elements in the prescribed coset,
after obtaining the preliminary comparisons. For a fixed movement
attach the blocks successively. Each attachment uses the already
returned entry intersected on the common base and the new joint
measurement as in the one-slot calculation. No preliminary call
is made inside this enumeration. The earlier blocks count as
one genuine completed law, so the order bound stays uniform.
The successful full cosets are combined by~\eqref{eq:merge}.

There remain the second and third alternatives of
Lemma~\ref{pr:motion} with $\log b>A$. Use the private calculation.
At a global restriction, undo all changes of representatives
and check the images in $C$ and $Q$. If either has become proper,
take the projected coset back on the entering $B_0$. Restart
the problem on these same physical slots in this subgroup coset,
forgetting the tentative private choices but keeping the old
measurement and prescriptions. The inverse image contains every
solution. When both images stay full keep the actual group,
including all preceding restrictions. Surjectivity is required
separately, with no independence of the projections. This rule
applies to a necessary condition on the whole solution set.
In particular one first merges the results of any internal
enumeration in a completed operation. A restriction found in
one trial alone would not justify such a restart.

In making the private calculation use the fixed prescription
over $B_*$ throughout. In particular, the class step of
Proposition~\ref{rd:word} is already satisfied, since a block
kernel is contained in the product of the constituent private
kernels. Redo the function construction on the new positions
without repeating that prescription. At a completed denominator
the new private kernel has the same exclusions by containment
in the product of the private position quotients. This is the
$H$ in Lemma~\ref{pr:motion}.

After the last private layer impose the actual whole word law
with the entering measurement, and the original block conditions,
on the attained group. Its order bound is relative to the
entering base by~\eqref{jw:order} and Lemma~\ref{jw:bundle}.
Project onto the actual columns and entering map with their
lifts. Every solution induces the auxiliary functions, so survives
these comparisons. The final conditions on actual columns give
sufficiency. All mergers of trials use~\eqref{eq:merge} on this
same problem. The class coordinates remain present until return
to the comparison which prescribed them.

The placement of the recursive calls is important for the
count. We obtain a table for a single pair of blocks once at
the node, before using it for any joint trial. A restart can
require these tables to be computed anew. We shall bound the
number of restarts along a path and account separately for the
preliminary calls made at nodes that restart.

\topic{The cost on a path.}
The entering image in $B_*$ can only shrink on a path, allowing
transport by the twists, even after a completed orbit has added
new columns to the base. The matrix actions used in an extraction
are exactly inherited restrictions, including on entering the
stabilizer of a preliminary block. At a full retained projection
keep the product unchanged. By Proposition~\ref{gr:extract} all
extraction trials together cost $O(dL)$ bits on a path. A proper
retained projection restart decreases the order of the original
carried matrix image, so there are $O(d^2)$ such restarts. A
restart with full $C$ but smaller $Q$ strictly decreases the order
of the image in $B_*$, since the action on these particular
sets of original slots factors through that image. There are
at most $\log|B_*|=2^{O(A)}$ of these.

Within a run of coarsening prescriptions, if at least two parts
of the last prescribed system survive on the current orbit,
the next maximal coarsening has degree at most $b^{1/k}$.
Thus in a run starting at degree $b_1$ the product of the
successive $k$ is at most $\log b_1$, by telescoping the
logarithms of the degrees. Count also a final prescription for
which only one part survives, using the proposed degree, still
at least two. End the run when only one part survives or when
entering a preliminary block. In the former case the slot count
has at least halved since that system was prescribed, and in the
latter it drops by a factor $b\ge2$. Thus there are $O(d)$ runs.
The total log cost of all prescriptions is $O(dL)$.

Flatten the intransitive comparisons to the successive calls on
disjoint current orbits. On any path only one such child is taken.
A transitive orbit can split again after an extraction, restriction
or prescription. An extraction with no proper inherited image is
unnecessary after the initial one. Thus apart from the preliminary
descents and the counted changes there is at most one intervening
orbit choice. A uniform path length bound is $B_{\max}=2^{O(A)}$.

\topic{Counting calls.}
At a node that restarts after the preliminary calls there
are two kinds of children. A preliminary
call goes to a smaller block. The call continuing the restricted
problem may have just as many slots as its parent. A constant
loss of mass at each such continuation would be too expensive,
so we reserve only a small fraction for the preliminary calls.

Start with unit mass. Divide it equally among the actual trials
of an extraction or a prescription. For successive orbits use
their sizes divided by the entering slot count. At a primitive
node with preliminary comparisons but no restart divide the mass
among those comparisons. With a restart reserve $1/(2B_{\max})$
for all preliminary calls and use the remainder for the restart.
Such a restart is needed only in the private case, where
$\log b>A$. On a preliminary descent the equal division among
$O(b^2)$ calls costs $O(\log b)$ bits and the additional reserve
costs $O(A)$ only where this is $O(\log b)$. Together with the
orbit fractions these charges sum to $O(d)$, by telescoping
the slot sizes. Following all the larger restart shares costs
$O(1)$ bits in total. Thus each node has mass at least
$2^{-O(M)}$. The masses at each depth sum to at most one, and
the depth bound has logarithm $O(A)$. This proves the claimed
cost including all failed comparisons. The relative calculation
uses only restrictions, products and extensions of the indicated
actions with their genuine lifts. A choice of a block or of a
coarser partition introduces no free permutation of the words.
\end{proof}

\subsection{Elementary sections after enlarging the base}
\label{jw:promotionsec}

Suppose we have solved the tuple conditions modulo a prefix and
now keep the resulting group as the base for the next layer.
We call this a \emph{promoted base}. Over the entering action it
has a new kernel. The bound \eqref{jw:order} controls the order
of this kernel. To apply Section~\ref{gr:inputs} again, we must
also test the actions on its elementary sections.

The classical factors used to test a section of a subgroup need
not be the original matrix factors. We first treat this change of
groups.

Use a test as in \eqref{gr:weights} in characteristic $p$, with
dimensions $a_i$, widths $v_i$ and $j_i$ disjoint five-axis
blocks. Write $S_i=\operatorname{SL}_{b_i}(q_i)$ for a supported
group containing the blocks under consideration, and $S=\prod_i S_i$.
We can use $b_i\asymp a_i$ with spare axes and
$b_i\log q_i\asymp v_i$. For form groups act on a totally singular
space with the inverse adjoint on a partner. These groups embed
modulo scalars. In making such choices we can keep a fixed
fraction of the active blocks in each direction, losing at most
a constant further number per direction by rounding. The latter
loss costs $O(\sum_i v_i)=O(d)$. Indeed one may first choose a
character with the required support and then complete the retained
coordinate frames. Lifts of its coprime subgroup through a
$p$-kernel agree up to conjugacy. Thus one may always leave a
fixed proportion of unused axes.

We use the following form of the test on an actual source. In
the preimage of $S$ retain the projection onto $S$ alongside
the actual actions on both ends of each parent. Take a perfect
$p$-cover $E\to S$ of short log order in this group by
Lemma~\ref{jw:cover}. Fix one simultaneous splitting in $E$ of
the coprime cycle product of Lemma~\ref{jw:physicalbound} for
all parents. On this splitting require every character to have
\[
        \sum_i j_i v_i=O(dL),\qquad
        \sum_{i:\,a_i v_i>C''M} j_i v_i=O(d),
\]
where now $j_i$ counts its active blocks. The second assertion can
be tested on the indicated subproduct alone. Here and below a
character means a character occurring over a splitting field.

These estimates imply \eqref{gr:weights} also on a final
subquotient invariant only under the block preimage, provided
its action descends to the specified block product. Indeed its
cyclic characters occur on the ambient module by semisimplicity
and the block preimage in $E$ still maps onto all the blocks.
A product of differences of
the cyclic generators vanishes if no character is active on all
of them. The same holds on replacing a generator by any member
of its block. The image of the product of the other differences
is invariant under that block, and the kernel of the block action
there contains a noncentral element, hence the entire block.
Repeat for each generator. Conversely, on simple $E$-constituents
the normal $p$-kernel acts trivially. Thus a cyclic test with
\emph{any} noncentral coprime element per block implies the test
with the prescribed cycles, by this same argument on the simple
constituents followed by semisimplicity on the cyclic product.
This also explains why a filtration of arbitrary length costs
no factor in a character bound.

There are two systems of coordinates in the next lemma.
The widths $w_\nu$ belong to the original rows on which we
already have an estimate. The widths $v_i$ belong to the test
we want to make now. A block in one system need not be a
block in the other. We will choose the cyclic elements of the
test so that their moving spaces on the original rows split
into pieces of the required size.

\begin{lemma}\label{jw:matrixweight}
Let $W$ be the perfect central cover of the original retained
natural rows in Proposition~\ref{gr:extract}, of widths $w_\nu$,
$\sum_\nu w_\nu=O(d)$. Let a $W$-module in characteristic $p$ be
trivial on the factors of other defining characteristics and satisfy
\eqref{gr:weights} with bound $O(d)$ on the original supported
blocks. For any homomorphism $E\to W$ the cyclic test above has
bound $O(d)$, even for the first estimate.

The same bound holds on elementary abelian $p$-sections of
subgroups of an input of the first kind in Section~\ref{gr:inputs}.
Require the pairs of Lemma~\ref{jw:stationary} with actual
lifts in this input, projecting onto $E$ and inducing the
given $E$-action on the section.
\end{lemma}
\begin{proof}
Write $E_i$ for the last derived subgroup of the preimage of
$S_i$ in $E$. It maps onto $S_i$, with $p$-kernel. Together the
$E_i$ generate $E$, since they are normal and the remaining
quotient is perfect and a $p$-group. Any coprime lift in the
preimage of $S_i$ belongs to $E_i$ for the same quotient reason.
The action of $E$ on natural rows in other characteristics is
trivial by Lemma~\ref{ic:degree}(1), as $v_i$ exceeds a large
multiple of $A$ and the dimensions are $O(d)$.

Take all characteristic-$p$ natural rows together over $\F_p$,
of total bit dimension $O(d)$. Apply the dimension count in the
proof of Lemma~\ref{jw:physicalbound} to this family, completing
the lists to $\lfloor(b_i-1)/5\rfloor$ blocks. It discards
directions of total $\sum a_i v_i=O(d)$ so that on each prime
simple constituent for the preimage of the block product at most
one remaining block acts nontrivially, across all directions.
Consequently for any simultaneous coprime cyclic lifts the moving
spaces on each natural row are in direct sum and each generator
fixes the moving spaces of all the others pointwise. Indeed the
cyclic restriction is semisimple, and this assertion on the
prime restriction holds over the actual matrix field as well.
The discarded directions always cost $O(d)$ since $j_i\le a_i$.

\topic{Transfer to the original blocks.}
For the first assertion choose a prime $r$ with
$\operatorname{ord}_r(p)=5$. One can take a prime divisor other
than five of $1+p+\cdots+p^4$, since five divides this number
at most once, and every other prime divisor has the stated
property. On each block take multiplication by an element of
order $r$ of $\F_{p^5}^{\,*}$ in its five-dimensional model over
$\F_p$, then extend scalars. Its determinant is one. Lift the
whole elementary abelian $r$-group simultaneously into $E$.
Each lifted generator is conjugate to its $p$-th power. In
the block use Frobenius, correcting the determinant by a
multiplication of prescribed norm, and then use conjugacy of
complements over the cyclic group to correct the lift.

It follows that the nontrivial eigenvalues on an original moving
space occur in full $p$-power orbits of length five with equal
multiplicities along each orbit. Each orbit has product one.
Over the actual matrix field these eigenvalues either comprise
a single orbit of length five or all split. Thus we obtain
invariant pieces of dimension five and determinant one, in the
split case by taking one eigenline at a time from each of the
five eigenspaces. In a form space each orbit is disjoint from
its inverse and inverse adjoint, since $-1\notin\langle p\rangle$
modulo $r$ and field conjugation is a power of Frobenius.
The corresponding spaces are totally isotropic and are perfectly
paired with their partners. Choose the dual decomposition on
each partner. In quadratic type in characteristic two the square
root of the restricted quadratic form on a totally polar-isotropic
space would give an invariant linear functional, necessarily zero
on a moving space. Hence the pieces are totally singular there
as well. Moving spaces for distinct generators are orthogonal
since each is fixed by the other generator.

We have expressed every generator on the original rows as a
product of elements of disjoint supported five-axis groups.
The expression holds in $W$ with the order-$r$ lifts. Indeed
the kernel over the \emph{natural} elementary groups is a
central $2$-group by the large-rank universal covers of
\cite[Lemma~6.3]{GKKL}. In orthogonal type the spin map has
kernel of order at most two. The supported special linear
groups lift by central closedness, commuting lifts of perfect
groups being automatic over a central kernel. The resulting
product has the correct image and is the unique lift of order
dividing $r$.

If a generator in direction $i$ moves a row $\nu$, then
$w_\nu=\Omega(v_i)$. In fact $E_i$ has nontrivial perfect image
on that row. Modulo the image of its $p$-kernel this is still
nontrivial, so the permutation action on the $2^{w_\nu}$ vectors
has $\operatorname{PSL}_{b_i}(q_i)$ as a section. Apply
Lemma~\ref{gr:degree}.

Now expand the difference of each product by telescoping.
Every resulting summand uses one original block difference for
each generator, multiplied by commuting operators from the other
pieces. If a generator has trivial image the product already
vanishes. Otherwise the sum of original widths charged in each
summand is at least a fixed fraction of the tested total weight.
Keeping spare axes if necessary costs only a constant factor
and $O(\sum_\nu w_\nu)$ by retaining a sublist on each row.
Thus all summands vanish above a bound $O(d)$ by the assumed
original test. The observation about simple $E$-constituents
now returns us to the usual cyclic generators.

\topic{Sections of matrix groups.}
For the second assertion let $U/V$ be the elementary section.
Pair the acting elements with their actual lifts, adjoining
$1\times U$ as in Lemma~\ref{jw:stationary}. Apply
Lemma~\ref{jw:cover} retaining the prescribed intermediate cover.
Call the new perfect cover $E$ again. Then $R=[E,1\times U]$
is a normal $p$-group in the paired group. Modulo the image
of $R$ in $U/V$ the action of $E$ is trivial.

The opposite characteristic rows see no
part of $R$, and the central kernel contributes only trivial
actions. On the prime restrictions in characteristic $p$ filter
by taking $R$-fixed spaces in successive quotients. The resulting
flag is $E$-invariant and exhausts the space since $R$ is a
$p$-group. Filter the matrix image of $R$ by the number of
steps lowered on this flag. Successive terms embed additively
and equivariantly in sums of Hom spaces between flag grades,
by taking the leading off-diagonal blocks. Apply the dimension
count above to the natural spaces for this $E$. Each character
of a Hom space involves at most two remaining blocks, of weight
$O(d)$ together. Including the discarded cost proves the assertion.
\end{proof}

\begin{proposition}\label{jw:promotion}
Use the entering actions of Proposition~\ref{rd:word} and
Section~\ref{pr:start}. Let $B$ be a promoted base of
Lemma~\ref{rd:hom}, with the private exclusions there, retaining
both projections of Lemma~\ref{pr:motion} in its last two
alternatives. Then the elementary source tests of
Section~\ref{gr:inputs} hold for $B$, including both strengths
of \eqref{gr:weights}. This applies at any prefix and includes
products with the entering sources, extensions at boundedly many
stationary positions, and the indicated restrictions, quotients
and tests on pairs of sources.
\end{proposition}
\begin{proof}
\topic{Entering actions.}
The cyclic bounds hold for $B_*$ by Lemmas~\ref{jw:stationary}
and~\ref{jw:matrixweight}. A short permutation action is trivial
on $E$, since every nontrivial perfect image of some $E_i$ has
$\operatorname{PSL}_{b_i}(q_i)$ as a section, impossible by
Lemma~\ref{gr:degree}. Here the cutoffs are taken after the
short degree bounds. To justify the assertion for products,
take a section $U/V$ normalized by the given lifts. Intersect
$U$ with the successive coordinate kernels, taking images in
$U/V$. Each grade is a conjugation section on a single projected
subgroup by the isomorphism theorems. At a quotient pull back
numerator, denominator and acting elements together. At a
restriction keep the original parent with the restricted action
and its map to $S$. Pair each $e\in E$ with the corresponding
coordinate arrows. These pairs project onto $E$ and induce its
action on the grade, since the coordinate kernels are invariant
and the quotient ambiguity is in the denominator. When taking
their full preimage over $E$, Lemma~\ref{jw:cover} keeps the
cyclic lifts exactly. The projection on a single coordinate
need not itself have quotient $S$.

The same proof gives the bounds for $B_0$. Filter first by
the kernel over $B_*$, using the completed set as one genuine
column action with its original law. The acting elements preserve
that law, and the kernel acts faithfully there. Thus
Lemma~\ref{jw:stationary} applies, with constants independent of
the number of completions. These arguments give $O(d)$ even
for the first test on these entering actions.

It remains to deal with the part of a section coming from the
new kernel. On its elementary chief layers we will separate the
action coming from the original retained product from the action
coming from the kernel of that projection. For the first we
use the word equations and transfer the estimate by
Lemma~\ref{jw:matrixweight}. For the second we will arrange
that the surviving cycles fix the position indices and then
use Lemma~\ref{jw:stationary}.

\topic{The original high action.}
Set $H=\ker(B\to B_0)$ and take the lifts
\[
      B=DK,\qquad P=[D,K],\qquad B/P=WF,\qquad
      W=D/P,\quad F=K/P
\]
as in Lemma~\ref{pr:motion}. Only the order and type bounds
are needed here. Indeed $H$ has short log order
by \eqref{jw:order} and embeds in the product of the private
groups modulo their prefixes. Use the lift construction in
Proposition~\ref{gr:extract} with a chief series through
$H\le K$. On every nonabelian chief layer inside $H$, $D$ acts
trivially. On an elementary $B$-chief layer $V$ there, $P$ acts
trivially as well. To see this let $p$ be the prime of $V$.
The normal Sylow $p$-subgroup of $P$ fixes a nonzero vector
and thus fixes $V$ pointwise. For a retained direction $\nu$
in another characteristic, the perfect directional lift
$D_\nu$ of Proposition~\ref{gr:extract} acts trivially on $V$.
Indeed take a supported special linear group on a fixed
fraction of its axes and apply Lemma~\ref{jw:cover} in its
preimage in $D_\nu$, using the matrix prime. The resulting
perfect group acts trivially by Lemma~\ref{ic:degree}(1)
since $\dim V$ is short. Its normal closure maps onto the
whole elementary row by simplicity modulo the center and
perfection, leaving a soluble perfect quotient, hence generates
$D_\nu$ normally. The groups $[D_\nu,K]$ in matrix prime $p$
are normal $p$-subgroups by Proposition~\ref{gr:extract}.
This proves the assertion about $P$ and also excludes the
opposite characteristics for $W$.

In matrix prime $p$ take the same supported groups and perfect
$p$-covers $J$ in $D_\nu$. Their ranks $b$ and widths $w$ are
comparable with the original ones, so \eqref{rd:large} holds
by retention, with room for the fixed fractions used there.
Indeed $w_\nu\ge m_\nu$, $w_\nu=O(d)$ and
$m_\nu w_\nu$ exceeds a sufficiently large multiple of $dL$.
The supported simple quotients exceed the short permutation,
small linear and $O(d)$ log order exclusions for the original
private groups, by Lemma~\ref{gr:degree}, the alternating
sections on the axes and the classical order formula.

For the image of $J$ on $B_0$ together with its supported
projection, the kernel over that projection embeds in $B_0$.
Thus the entering bound just proved implies \eqref{rd:weak}
on its central grades. For cycles on larger constant size
blocks use normal generation inside a block on simple
constituents, starting with a five-axis group inside each.
There is no use here of a source assertion on $H$.

Apply Lemma~\ref{rd:hom} to $V$. The action on $V$ of $J$
descends to its supported group, since in $W$ this is a
perfect lift of a centrally closed group. Thus in each original
direction $48$ disjoint block differences annihilate $V$.
For an arbitrary list we can keep a fixed positive fraction
on a support as above. Hence if the full product of differences
is nonzero there are only $O(1)$ blocks per direction, and
the original weighted bound is $O(\sum_\nu w_\nu)=O(d)$.
This is exactly the input to Lemma~\ref{jw:matrixweight}.

The preceding calculation concerns the original retained
directions. The test on a subgroup may mix these directions.
We now keep the two components of the action of each test
element together, so that at the end we can multiply their
characters on that same element.

\topic{Stationary lifts for the other action.}
Return to an arbitrary test with perfect $p$-cover $E\to S$
and actual maps into $B$. Pull the map into $B/P$ back along
$W\times F\to WF$, keeping the projection to $E$. This pullback
surjects onto $E$ and has short log order since the extra kernel
embeds in $Z(W)$.
Apply Lemma~\ref{jw:cover} again with the prescribed cyclic
lifts, writing $E$ for the resulting cover. We now have
homomorphisms to both $W$ and $F$. Let $K_0$ be as in
Lemma~\ref{pr:motion} and put $F_0=K_0P/P$.

If $K/K_0$ has a short permutation action as in
\eqref{pr:bound}, every $E_i$ maps trivially to $F/F_0$ by
minimum degree. In the other case discard every direction for
which $E_i$ has nontrivial image in $F/F_0$. Their total
$\sum a_i v_i$ is $O(d)$. Indeed divide the image of $E$
there by the image of its $p$-kernel. Each discarded direction
is still nontrivial by perfection, and these commuting perfect
images of the $S_i$ intersect the products of the others
centrally. Their projective simple orders therefore multiply
as a lower bound, and $\log|\operatorname{PSL}_{b_i}(q_i)|
=\Omega(a_i v_i)$. Apply \eqref{pr:bound}. This accounts for
all possible weight from those directions.

Use the preimage of the remaining product with identity in
the discarded directions, and take its last derived subgroup.
It still contains the remaining coprime lifts because the
quotient in the preimage is a $p$-group. Its image lies in
$F_0$ since the retained $E_i$ already map there and leave
a $p$-group quotient in that preimage. Pull this map back
along $K_0\to F_0$, retaining the previous cover. Again the
pullback surjects onto that cover, so Lemma~\ref{jw:cover}
retains the surviving cyclic lifts exactly. In addition to
the original map into $B$ we now have a map into $K_0$ giving
the prescribed $F$ action on all surviving generators. This
latter map fixes every position index by Lemma~\ref{jw:bundle},
including on the bundled positions. The full preimage of $F_0$ in $K$ need
not have this last property.

\topic{Filtering through the private kernel.}
Let $U/V'$ be any elementary conjugation section of a subgroup
of $B$ normalized by the given action. Filter $U$ by $H$ and
then by the chosen chief series inside $H$, taking images
modulo $V'$. The top grade is covered by the entering test.
For the others we use the following observation. An elementary
section inside $H$ preserved by the stationary lifts admits a
filtration by the successive kernels of the projections to the
individual private coordinates modulo their prefixes. These
are invariant since all indices are fixed. Each grade is a
section of a subgroup in a single such coordinate. Take inverse
images of both ends there through the prefix. Pair each element
of the retained cover with all actual singleton arrows representing
its stationary coordinate. There is at least one such arrow by
the frozen table conditions. Each normalizes both preimages and
induces the prescribed action on the section, since changing
representatives by a prefix is invisible on the coordinate
quotient. The character estimates of
Lemma~\ref{jw:stationary} now apply to each grade. This uses
only the individual arrows and tuple implications at the given
prefix.

One subtlety is that the two components of an acting element
may separately move the section we wish to test. We therefore
compute characters on a space where both actions are defined
and pass to the section only after restricting to the given
simultaneous lifts.

On an elementary chief layer of the same prime, apply the
observation to its \emph{whole} space with the $F$ action just
lifted. Apply Lemma~\ref{jw:matrixweight} to the $W$ action
on that same space. These actions commute. Pull their representations
back to the simultaneous coprime cyclic group through the two
projections of the retained cover. The whole space splits over a
splitting field into common character spaces for the two commuting
images. On restriction to the diagonal the two eigencharacters
multiply, so the active support is contained in the
union of theirs. The estimates add and pass to the required
elementary subquotient by semisimplicity, even if the separate
actions do not preserve it. Chief layers in other elementary
characteristics give zero grades.

On a nonabelian chief layer $D$ acts trivially. Hence the
stationary lifts have precisely the action of the given family
on that layer. The numerator and denominator of the elementary
section in this layer are therefore preserved. Pull them back
into $H$ and apply the observation directly. This completes
the test for $B$ without assuming any linear structure on a
nonabelian chief layer.

\topic{Additional sources.}
At boundedly many new stationary positions filter first by
their private kernel, applying Lemma~\ref{jw:stationary} there
and the result for $B$ on the projection. Products, subgroups
and quotients are handled as for the entering actions. In a
sum permuted through a short set the test cover fixes all
indices by minimum degree. Copies, duals and changes of scalars
preserve the character bounds. For a tensor of two sources use
one simultaneous cover on the actual lifts on both, with the
given projection to $S$. In a quotient tower use exact retention
by Lemma~\ref{jw:cover}. For a corrected $p$-cover mapping over
$S$ to $E$ use the comparison following that lemma on the
invariant parent with its pulled-back action. Thus the
characters on both sides refer to the same
cyclic product, and the support bound on their tensor is at most the
sum of the two bounds. Semisimplicity gives it on every
subquotient invariant under the block preimage, including when
the prescribed block action descends only there. In the latter
case the initial block argument gives
\eqref{gr:weights}. All bounds are uniform in the prefix and
in the number of private coordinates.
\end{proof}

\subsection{The effective action on the simple coordinates}
\label{mo:start}

Suppose the same simple coordinate occurs at two slots. The
pair table has already identified the two abstract quotients.
A matrix representing the action at one occurrence must be
usable at the other as well. We explain how to pass from the
given identifications to compatible matrix actions, allowing
the ambiguity in a matrix lift at every occurrence.

\begin{lemma}\label{mo:models}
Use the permutation section and module inputs of
Lemma~\ref{ic:external}, the first model input of
Lemma~\ref{gg:models} and the projective law of
\cite[Proposition~9.4]{Q}. The socle steps, marked simple
quotients, maps and compatible linear models in
Hypothesis~\ref{jw:source}(1) are effective in time $2^{O(dL)}$
per use. This includes the action of the supplied arrows between
the two sides. With the named and compatible comparisons on the
resulting actions one can make the preliminary prescription
in Proposition~\ref{rd:word}, with the same cost and with full
preimages. The auxiliary class group is a matrix group of total
natural width $O(d)$. It satisfies the source restriction of
Definition~\ref{gr:law} in the relative model.
\end{lemma}

This lemma supplies the representations. Its use of comparison
still requires the elementary tests on the acting groups. We
give details to distinguish the choice of a model from a search
for an isomorphism of the two input objects.

\begin{proof}
\topic{Sections and cutoffs.}
Keep the numerator and denominator of each section of the
permutation cover. The operations of \cite[Section~A.4]{HJ}
and \cite[Proposition~4.17]{Y} apply with these denominators.
In particular they give chief series, the simple factors of
nonabelian layers, their conjugation actions, and centralizers
of normalized sections. To record a map on a section it suffices
to record the images of lifts of generators and use constructive
membership modulo the denominator. In composing maps, evaluate
and store the new generator images after each composition.
This also applies to paths of identifications between sections.

For clarity, the two kinds of socle steps can be obtained as
follows. In the quotient by the soluble radical list the minimal
normal subgroups and their factors. For each take the last
derived group of its preimage. Keep it if it intersects the
radical trivially. Indeed a nonabelian minimal normal subgroup
meets the radical trivially and centralizes it, and its image
is minimal normal in the quotient. The preimage in this case
is a direct product. Conversely each retained group maps
isomorphically to its image and so is minimal normal. For the
elementary step take the intersection $F$ of the centralizers
of the chief factors. This is nilpotent by the induced central
series, and contains every abelian minimal normal subgroup $U$.
In fact at each chief factor the image of $U$ either meets the
factor trivially or contains it, in either case centralizing it.
Also $U$ meets $Z(F)$ nontrivially by nilpotence, hence lies
there. Use the subgroup killed by the chosen prime in $Z(F)$.
Its module socle is the desired sum. Compute it by adding the
images of bases of the intertwining spaces from the simple
composition factors to the module. All intersections here are
with normal subgroups.

For a simple section the faithful permutation degree obtained by
the section algorithm is at most the cover degree, say $2^{ad}$
as an upper bound, as in the first step of
\cite[Proposition~4.18]{Y}. Choose $C_3$ large compared with
$a$ and the absolute enumeration exponent of
\cite[Lemma~B.1]{HJ}. Thus above the order cutoff there is an
alternating or a classical model, with the lifted generator maps
in both directions. An alternating group here has degree bounded
by a constant times the short log order of its group, below the
degree cutoff by choice of $C_2$. For a classical group $T$ with
matrix field of size $q$ and natural dimension $m$ we have
\[
      m\log q\le 2ad,\qquad C_3d<\log|T|\le m^2\log q .
\]
Consequently $m$ can be required above any fixed constant, and
for the perfect natural cover $E$ on $X$ we have
$|E|>|X|^{35}$. Use the symplectic model for odd orthogonal
dimension in even characteristic. By Lemma~\ref{gr:degree},
$\log|X|\le 2\log\mu(T)$.

Use integral constants and round $A$ up in the degree cutoffs
throughout. For the remaining classical candidates we just
proved $\log|T|\le(\log|X|)^2\le4\log^2\mu(T)$. Thus uncertainty
about the test $\mu(T)>2^{C_2\lceil A\rceil}$ can be confined to
$\log|T|\le C_6dL$ for fixed $C_6$. In this range list the group
and use the four-generator search in the proof of~\cite[Lemma~4.20]{Y}.
A subgroup of largest proper order is maximal and occurs in
that search. This is polynomial in the table size. In particular
the test is exact, so the hereditary exclusions of
Section~\ref{jw:sec} use unchanged constants.
The same argument works for the higher cutoffs in
Proposition~\ref{rd:word}. The constants for the first choice
are taken on the original covers before adjoining new matrices.
The additional width below is bounded independently of the
cutoffs once their lower bounds hold. Thus the higher constants
can be chosen afterwards.

\topic{The intrinsic quotients.}
Here is a direct residual algorithm. Starting at $J=K$, replace
$J$ by $J'$ if that is proper. At a perfect $J$, find all
kernels of simple quotients of unselected types as follows.
In a chief series take each simple nonabelian layer $U/V$ of
such a type for which
\[
                        [J:C_J(U/V)]=|U/V|.
\]
The action then consists of the inner automorphisms, and gives
one of the quotients. Conversely for any epimorphism onto a
nonabelian simple group take the first ascending step with
nontrivial image. The layer maps isomorphically onto the
simple group by chief minimality, and the action is exactly
the indicated one. Replace $J$ by the intersection of all
the kernels found, stopping if there are none. Each replacement
is characteristic. It adds only unselected factors to $K/J$.
The last $J$ has no nontrivial quotient with only unselected
factors, since such a quotient would have a simple quotient.
It follows that $J=R(K)$. Each strict change halves the order
at least.

Read the selected simple maps on $R(K)$ by the same chief
calculation, now taking the selected types. Equivalently take
its inner actions on the selected layers of $K$. The actual
inner conjugators are computed as in \cite[Section~A.4]{HJ}.
On a pair pull the singleton maps back to $R(K_I)$ and compare
their kernels by membership on generators. When they agree,
lift generators through the first epimorphism and evaluate
the second to obtain the identification. This also gives
the inverse. Transport kernels under each supplied arrow
and compare on its target in the same fashion. For a prefix
$W_i^a$, evaluate the maps on $R(K_i)\cap W_i^a$ to decide
visibility as in Section~\ref{jw:sec}. Thus no computation of
the least lifts $P_t$ is needed.

\topic{Realizing supplied isomorphisms.}
For an action on classes, give each class one abstract copy,
using the pair identifications. Draw edges between copies for
the maps produced by homogeneous generators and representatives
of the prescribed arrows on both sides. Include the inverse
edges. For the preliminary prescription use the singleton
arrows, with one edge at each class of the source slot.
A single such arrow may give maps on only part of the classes.
All possible maps under consideration follow paths in this
graph, by expressing the relevant arrow in the generators.

Choose one classical model at a root of each connected
component and transport it along a spanning tree. Every edge
is now an automorphism of the one simple group at the root.
This fixes in particular a common prime field. We need no
test of isomorphism between unrelated models. When a bijection
of the full sets of classes is necessary, unequal counts on
the two sides within any component reject.

Write $k$ for the prime field, $K$ for the matrix field and
$X$ for the natural module of the perfect cover $E$ at such a
root. The restriction of scalars of $X$ to $k$ is simple with
commuting field $K$. We recall a verification, using the matrix
units of \cite[Section~9.1.4]{Q}. In linear type subtract the
identity from shears to get every off-diagonal $K$-matrix unit
with arbitrary coefficient in the $k$-algebra of $E$. In form
type use the sum $H$ of a maximal set of hyperbolic pairs.
On one half take shears $1+cE_{ij},1+E_{jl}$, for distinct
indices, with their paired inverse adjoints. They belong to
$E$ by the special linear subgroup on the half. Multiplying
their differences from the identity leaves $cE_{il}$ on the
first half and zero elsewhere. Allow either member of each
pair on the first half, with the dual basis adjusted accordingly.
Composition through a third pair gives all matrix units on $H$
extended by zero on $H^\perp$. In particular we have the
projection to $H$. For each $z\in H^\perp$ replace a partner
$f$ in the first pair $e,f$ by $f+z+ce$, choosing $c$ to
keep it isotropic and, in quadratic type, singular. This uses
the field trace or the quadratic value as in
Lemma~\ref{gr:degree}. The resulting hyperbolic spaces together
with $H$ span $X$ and have a common hyperbolic pair. A nonzero
submodule projects nontrivially onto one of them by
nondegeneracy. It contains that whole space, hence each space.
A commuting additive map restricts on each to a field scalar,
the same on their intersection. This proves both claims.

There are two lifting questions. We first lift the projective
automorphism to an automorphism of the perfect cover. We then
realize the latter by a matrix on the natural module together
with its dual. Uniqueness in the first step is compatible with
several matrices giving the same automorphism in the second.

For an edge automorphism $\gamma$ of $E/Z(E)$ form
\[
             P_\gamma=\{(r,s)\in E^2:
                            \bar s=\gamma(\bar r)\}.
\]
Lift the images of generators of the first $E$ and include
$1\times Z(E)$. These pairs generate $P_\gamma$. On its
derived group both projections are onto by perfection. Apply
\cite[Proposition~9.4, equation (9.3)]{Q}. The common prime,
simplicity, form or linear type and order hypotheses were
checked above. Up to an additive intertwiner and possible
prime-field duality on the first module, the discrepancy on
$P_\gamma$ commutes with the full second action. Hence it is
a homomorphism into $K^\times$, trivial on $P_\gamma'$.
The two projections of $P_\gamma'$ are then injective too by
faithfulness. Thus every edge lifts to a genuine isomorphism
of the perfect covers. The lift is unique since two lifts
would differ by a homomorphism of $E$ into its center.

Solve the intertwining equations on generators of $P_\gamma'$
from $X$ and from $X^*$ to $X$ over $k$. One system has a
nonzero solution, necessarily invertible. On $X\oplus X^*$
use this map and its inverse dual, interchanging the summands
in the dual case. With $E$ acting by $r\oplus r^{-t}$, the
resulting matrix induces $\gamma$ by conjugation.
Use these matrices, closed under products and inverses, and
allow the entire kernel $N$ of this form over the identity
automorphism. Indeed a lift of the identity centralizes $E$
by uniqueness. Those fixing the two summands have the form
$c\oplus c^{-t}$ for multiplication by $c\in K^\times$.
Any interchange gives just one further coset, found by solving
the intertwining equations for $X^*$ and $X$. Conversely these
maps centralize $E$. Thus $N$ is soluble,
$\log|N|\le 1+\log|K|$, and the lifts of any one prescribed
automorphism constitute one full coset of $N$.

For a given action, including a section $U/V$, pair the
generators of $U$ with matrices for their maps on all the
coordinates, permuting blocks in the direct sums. Adjoin the
independent kernels $N$ there. Use the denominator consisting
of the pairs with first entry in $V$ and second entry identity.
It is obtained by the indicated normal kernel operations.
The resulting group is the full group of pairs in the section
and the matrix action with the prescribed agreement. It maps
onto the given action with soluble kernel of log order
$O(\sum\log|X|)$. To lift a coset take any one paired lift of
its representative. Projection back keeps the full answer.

If this construction is applied only to a private action normal
over an old one, also retain the old projection. At the old
identity, the kernel on the matrices has only excluded types
by the visible-coordinate calculation of Section~\ref{jw:sec}.
For a single genuine action take the old action trivial.
There is no requirement that any of these lifts split.

\topic{The prescription before rebuilding the positions.}
At this point use the classes obtained at the end of the
first construction through degree $D$ in
Section~\ref{jw:sec}. It uses only the bounded comparisons
before the simultaneous solution of the equations. Keep the
restrictions on the original slots. For the common group
allow independently at each class the lifted group generated
by the edge automorphisms in its connected component and
$N$. Allow all permutations of the classes in that component
on each side and any matching of the two sides within it.
This gives a group $\widehat C$ and a coset between the sides.
The matching need not have arisen from a global solution.
The underlying automorphism group in each copy is an extension
of a subgroup of the actual simple group by a soluble group,
by the soluble outer automorphism theorem. The permutation
degree on classes is $O(d)$ by \eqref{jw:width}. In particular
only the allowed sources of Definition~\ref{gr:law} are used,
also when the chart on a class is wider than an individual
naming chart. One never adjoins the free general linear group
on the sum of the modules.

The distinction between the common and local copies is now
essential. A slot sees only its own set of classes. To compare
its proposed action with the common one we mark the graph of
the identification on just those classes. Requiring the image
of this graph to be the corresponding graph at the target
enforces agreement wherever the slot has a coordinate.

Take the product with the old action $B_0$. At an allowed
singleton match $i\mapsto j$, the given singleton coset
already carries its old map. Pair it with the lifted action
on the class sets $S_i\to S_j$ as above, and take the product
of this paired coset with the independent common coset.
Require the common matrix map on $S_i$ to have image $S_j$
and to agree there with the local matrix map. This can be
done by a single named comparison. On the disjoint copies
of the vector sets of all class blocks and the analogous
local copies, color the ordered pairs identifying each local
vector with its common copy, including the class label in
the name of each point. Use on the target the corresponding
pairs at $j$. Equality of these relations under the map is
exactly the imposed condition. Since the local lifts include
the whole independent kernel, agreement of the underlying
simple isomorphisms suffices for this test, for \emph{any}
choice of their common lifts. This last property prevents
inconsistent scalar choices at different slots.

Project to $B_0$ and $\widehat C$, retaining the restrictions
on the actual singleton maps as well. The projected entries
give a compatible table on slots. Indeed witnesses for two
composable entries compose, including the restricted common
action on the intermediate set of classes. Inverses satisfy
the reverse conditions. Solve the table and restrict the
singletons to the resulting base. These comparisons do not
use an action containing all independent private choices.

Every genuine solution induces an isomorphism on each class
by the stable pair tables. Its isomorphisms follow the edges
above and so have simultaneous lifts in the common coset.
Consequently the prescription loses no solution. Over the new
base identity each private group acts trivially on all its
original simple coordinates, so has only excluded factors.
This persists in all restrictions and new function positions,
by the product construction in Section~\ref{jw:sec}. The
original conditions and the law are still imposed when
rebuilding. The auxiliary positions from the first construction
can be dropped, since each of their tests was necessary for
a genuine solution.

The total natural width of the matrices in each of these
operations is $O(d)$ by \eqref{jw:width}, with the corresponding
individual estimate for a bounded list before a return.
The log order added by an independent common action is at
most $O(d^2)$ by the matrix order bound. The matrix actions
are explicit on disjoint vector sets of total size $2^{O(d)}$.
The sections, maps, generators and named pair lists have the
same size up to polynomial powers, compressing generators
on the cover after each operation. The individual simple
tables used to test the cutoff may take $2^{O(dL)}$ work
and space and are discarded after that test. Counting all
operations and the indicated comparisons at their stated
costs proves the bound.
\end{proof}

\subsection{The entering actions in the word applications}
\label{en:start}

We verify which groups can enter the construction, including
the first prescription of the common simple actions. This step
precedes the recursion on primitive images. The actions obtained
during a simultaneous solution of the equations require the
separate estimates on those equations.

\begin{lemma}\label{en:entry}
Use the group inputs of Lemma~\ref{mo:models} and the four
comparisons on the inputs of Section~\ref{gr:inputs}, at their
relative prices in Definition~\ref{gr:law} when appropriate.
For the graph and tagged word applications, the following
assertions hold.
\begin{enumerate}
\item Before each joint comparison the old action, the prescribed
singleton actions and the actions on bounded lists in the
preparation have the representations and elementary tests in
Hypothesis~\ref{jw:source}(1).
\item One can prescribe the common simple actions as in
Proposition~\ref{rd:word} once at the start of this comparison.
The resulting base has the second input of Section~\ref{gr:inputs}.
The original private groups now satisfy \eqref{gr:types} on
all subgroup sections. These assertions on the entering data
persist on descent in Proposition~\ref{pr:recursion}, including
actions with a short number of independent completed blocks.
\end{enumerate}
All these calculations cost $2^{O(dL)}$ per use. In the tagged
case they satisfy the source restriction of
Definition~\ref{gr:law}.
\end{lemma}
\begin{proof}
\topic{Which data are measured.}
We distinguish two uses of a row. For finding a set of
columns we may ask for a statistic conditional on a particular
observed word. For comparing the set once found we need the
joint distribution with the old measurement, so we keep the
rows for \emph{every} value of that measurement.

Start the graph comparison in the first range of
Section~\ref{sec:graphs} with the empirical law on the original
columns, the empty measurement and the trivial group. Use
Lemma~\ref{gg:coherence}. In the second range start the word
comparison only on the set $T$ constructed after regularization.
The letter is the pair consisting of the retained score and the
bit at an independent original row. The separation in this
comparison is the constant sign disagreement, even if disagreement
of the bits alone is much smaller. The score and bit coordinates
use one list with its product multiplicities. The choices
leading to $T$ are prescriptions of a trial. No group comparing
those choices acts independently on the outcomes of this law.
The initial singleton entries use the actual letter marginals.

In the tagged case the sole initial measurement is the tag with
trivial action, and a singleton is a whole ordered slot of
Lemma~\ref{gr:encoding}. The prescribed match fixes its internal
order. Retain whole original slots and their order throughout.
Lemma~\ref{gr:tagsource} also represents a completed action on
any collection of these slots, including any measured slots,
on their common span. In particular the action used on that
span is induced by the actual column maps.

In all three cases a subset of columns is measured on the
original row list with its original probabilities, with the
other column coordinates forgotten. Conditional records used to
choose subsets do not condition the input list to a subsequent
comparison. The pair bounds of Theorem~\ref{mk:comparison}
therefore persist, as do the moment and norm bounds by restriction
to a principal submatrix. A prescribed singleton entry has
an old map and a column map preserving their joint marginal.
Its projection on the new columns alone preserves their law.
When the old set is enlarged use the diagonal on the old
restriction and impose the enlarged marginal as in the refresh
in Proposition~\ref{jw:word}. For prescribed class and component
matches keep their constituent conditions. These statements hold
also on a further part obtained by restriction after prescribing
its image, by projecting the whole marginal to the indicated
coordinates.

Once a comparison returns, the actual action on the union of
the measured columns preserves its whole law. Its action on
the occupied words is induced, including the multiplicities.
Temporary choices are projected away after the tests using
them, with all lifts kept while still required. Thus successive
completed comparisons require only one genuine column action
on the union. On passing to a subgroup, kernel or quotient,
use its preimage in this same action. In the intermediate graph
range, comparisons of the arithmetic names before regularization
use just the indicated linear groups. For recovery after
regularization use the returned action on $T$. Word classes,
counts under masks and surviving occurrences are determined by
the occupied bit words and the mask numbers. The action on the
final distinct column words is again induced. All further named
tests can therefore be pulled back to the same group on $T$.
There is no call on an arbitrary group of permutations within
an equal-word class.

\topic{Extra coordinates.}
Names made of conditional records move through the old action
with the indicated owners once acquired. For the vector names
in Proposition~\ref{mk:search} the extra space has log size
at most $(1+\alpha/10)u$. Compare an individual set by its
membership string and the occupied collection with counts.
The comparisons of individual classes are over the measured
action before adding this new movement. The joint call uses
the preimage in the old and naming actions. Thus at this
point the new chart is present only once, even when the number
of classes is large. The total natural width of retained charts
is $O(d)$ by the decrease of $u+v$ in the trial count of
Theorem~\ref{mk:comparison}. Equivalently, on entry to a class
its width drops to at most $u/2$, and on continuing after
acquiring the named family its gain is $\Omega(u)$. The short
symmetric group at the stopping threshold is used only for that
joint comparison. Afterwards the slot image is determined by
the actual column map.

Consequently the entering group is a subgroup or section of
a product of a bounded number of genuine column actions, the
linear groups just described, and a short permutation action.
The same is true for the product with boundedly many real
singleton entries used for a refresh or a tuple test. Log
orders are short by separation, the elementary linear order
bound and the factorial bound. We next check the matrix
projection and the elementary sections separately.

\topic{Using the projective coordinates.}
Use the construction of Lemma~\ref{mo:models} on the actual
marked simple sections. For a genuine action use conjugation on
its selected coordinates. For a private group at a constructed
position use its normality over the index stabilizer. The total
extra width is $O(d)$ in the first case by the single-group
bound following~\eqref{jw:width}, and in the second by the
individual bound at the current degree. Choose all short degree
cutoffs after the stopping constant of the marked comparison
and the original separation bound. The new widths add only
polynomial log order.

For an actual group use the simultaneous preimage of its
action and these lifts, generated by a lift of each generator
and the matrix kernel. Its projection to the matrix coordinates
has, in the private group, only unselected factors in its kernel
by the zero-prefix calculation in Section~\ref{jw:sec}. The
same calculation applies to an individual constructed position
over its old stabilizer, by normality of its private group and
the individual width estimate there. This gives the second
input of Section~\ref{gr:inputs}, subject to the elementary
tests verified next. During the preparation of a position the
offered private image comes from its stable determining tuple.
Keep that representation under restriction and use the new
individual bound only after stabilization. For a quotient
one may keep the indicated preimage throughout, returning the
projected answer.

\topic{The elementary tests.}
Filter the preimage of an elementary numerator by the successive
coordinate kernels, taking images modulo its denominator. With
a prescribed position over a moving old action, first take the
kernel over the old action. This gives an elementary section of
the old image above and a private section below. The actions on
these terms use the actual lifts, including at the point where
a position is represented only on the separate occurrence
alphabets. The old image is handled on the genuine, matrix and
short permutation coordinates. In particular any added scalar
kernel is tested in its actual matrix coordinate.

In this filtration we must keep track of which cycles act on
each term. For example, in a tensor product the two factors
may both see a given cycle. We want to count its contribution
on the two factors using the projections of the very same
lift. We choose this lift before projecting to any term.

Take the preimage of the enclosing supported product $S$ in
the restricted acting group, retaining these projections and
the given intermediate action. Keep both parents in the same
diagram before taking terms. This preimage normalizes both
ends of each parent by Section~\ref{gr:inputs}. All groups in
the diagram have short log order. Use Lemma~\ref{jw:cover}
to take a perfect $p$-cover $E\to S$ and fix one simultaneous
lift of the coprime cycles. At each coordinate the pairs of
elements of $E$ with their actual maps project onto $E$, and
their conjugations on the corresponding grade are determined
by the element of $E$. Indeed we kept the actual projections,
taking full inverse images of both ends through any denominator.
Thus on genuine coordinates we can use Lemma~\ref{jw:stationary}.
On the matrix and short permutation coordinates use
Lemma~\ref{gr:matrixsource}, keeping the specified cover.
More explicitly, the short permutation image of the perfect
cover is trivial by minimum degree, and the second assertion
of Lemma~\ref{jw:matrixweight} gives the cyclic estimate on
the actual matrix projection. This applies even if that
projection alone no longer covers the supported product.

The private terms for a bounded list of fixed positions use
Lemma~\ref{jw:stationary} with their determining diagrams.
Here fixing a position means fixing its index. Its input
indices may still move. In particular that lemma applies to the
provisional action on a component before its occupied test,
using the representative occurrence, as well as after restriction.

A short family permuted by the old action can be handled in
the same way. The perfect cover has trivial image on its index
permutation, since any nontrivial image has a projective simple
section of larger minimum degree. For the index kernel $K$
the first term $U/((U\cap K)V)$ of a parent $U/V$ is therefore
fixed, since commutators with $U$ lie in $U\cap K$. Filter
$U\cap K$ by the coordinate kernels.

By coprime semisimplicity a simultaneous character on the
original section occurs on one of the filtration terms.
Compare the two parent estimates on the fixed lift in $E$
before taking a final subquotient invariant only under the
block preimage. On duals invert the characters, and for a tensor
add the two bounds on the active weights. Thus the number of coordinates
in a short family does not multiply the estimate. The normal
generation argument following Lemma~\ref{jw:stationary} gives
\eqref{gr:weights} on every indicated block action, including
the stronger retained bound. All these arguments start with
the actual restricted group, and use the preimage of the actual
numerator and denominator in the specified coordinates.
They require no inference about private sections from the
action on the old group alone.

This verifies the operations needed to discover the common
classes. Their discovery and their use take place in different
groups. We first use the private actions of the original slots
to find the identifications. We then include their common motion
in the base and work over its identity when forming new private
groups.

\topic{When to prescribe the common classes.}
Use these bounded comparisons to run the construction through
\eqref{jw:width} on the original slots of the joint call. This
has not yet used a simultaneous solution of the equations.
Now use the common prescription of Lemma~\ref{mo:models} and
Proposition~\ref{rd:word} over the entering action, including
the prescribed slot movement. Project the entries with the
common coordinates to this enlarged base and impose the
compatible table on the slots, retaining the actual singleton
preimages. Every genuine solution gives its one common class
motion by the stable pair identifications, so survives this
calculation.

Write $B_*$ for this restricted product on the old data and
common coordinates, and keep all resulting singleton entries
over it. Over its identity, a private element acts trivially
on all its selected components, by agreement with the prescribed
isomorphisms. Thus the private group has no selected composition
factor by the zero-prefix argument. This is hereditary and is
exactly the required bound~\eqref{gr:types}, enlarging the
short degree constant for alternating groups of log order
$O(d)$. The model of $B_*$ is of the required form in
Proposition~\ref{rd:word}. Its extra simple groups come from
the actual slots, and its additional linear width is $O(d)$.
Take a new preparation over $B_*$ when required. In particular
the preliminary positions used to determine the classes are
not independent coordinates in the new comparison.

Enter Proposition~\ref{pr:recursion} on these original slots.
Keep $B_*$ as the original projection throughout the descent.
Every action on unsolved slot indices factors through it.
A completed block has an action on its actual union of columns
preserving their law. Over the identity of $B_*$ its private
group embeds in the product of the original private groups
because every original slot index is then fixed. No additional
common-class prescription is needed in a child. When comparing
another orbit over earlier completed orbits, the action on
all previously completed physical columns together still
preserves the law of their union. This uses the joint test
at each return, before extending the measurement. It costs
one genuine action beside the original entering data, even if
the orbit count is large. In a short independent product of
block choices the log order is short by the individual
separation bound times the number of blocks, and the kernel
over the entering projection still has only the excluded types.
Its moving indices have short degree, so the preceding
stationary calculation applies. A completion used later is
again taken only on the actual measured data with the original
projection. This proves the assertion on descent. It does
not presume that a partially solved quotient of the tuple
equations preserves the joint law.

\topic{Relative cost.}
In the tagged application there are at most $q|S|$ original
columns. Each chart of Proposition~\ref{mk:search} acts on at
most $2^{(1+\alpha/10)u_*}$ points. The common matrix lifts add
no other simple sources. Indeed the kernel of the action of
the lifted isomorphisms on the simple groups is soluble apart
from the short permutations of copies, and the outer groups
are soluble. The inner groups are sections of actual private
column groups. Even for a chart on a larger vector space
obtained by doubling a natural action we keep just the
induced subgroup and its lifts. Thus no unrestricted linear
group on that larger space is used as a source. The action
on a new function position above its old stabilizer comes
from its determining input positions, by kernels, sections and
extensions. These operations preserve the stated source
restriction. The matrix intersection on linear spans in
Lemma~\ref{gr:tagsource} uses no sparse requests. The tag is
fixed throughout.

All new matrix domains have size $2^{O(d)}$ and the numbers
of positions, table entries and marking edges are $2^{O(d)}$.
The group computations and their full lifts have the stated
cost by the indicated section algorithms and comparisons.
The argument uses only the relative algorithms for the four
comparisons when checking the tagged inputs, independently
of the induction pricing the sparse requests.
\end{proof}

\subsection{Return to the marked comparison}

Three actions play distinct roles in the verification of
Hypothesis~\ref{mk:operations}. At entry we prescribe the common simple actions. During
the solution of the tuple equations each completed layer gives
a new base. Only after imposing the whole law do we have the
action on the measured columns that we can use in the next
marked comparison.

\begin{proposition}\label{jw:actual}
Use the four comparisons on the groups of Section~\ref{gr:inputs}, with
sparse requests at unit cost. For the two graph laws and the
tagged law, parts \textup{(a)} and \textup{(b)} of
Hypothesis~\ref{mk:operations} hold at that relative cost. The
tagged calculation uses only the sources of
Definition~\ref{gr:law}.
\end{proposition}
\begin{proof}
We specify the order of the reductions since both the elementary
conditions and the order bound refer to the current group.

First use Lemma~\ref{en:entry} for the operations over a measured
set, including the stable tables used to prescribe the common
classes. Retain this prescription and apply
Proposition~\ref{pr:recursion}. Its first operation is covered by
the same lemma. In its second operation the physical slots are
now completed blocks. Use their actual marginals and the same
disagreement bound. Form the strata, function positions and
bundles of Lemma~\ref{jw:bundle}. During preparation a bounded
number of positions is handled over their index stabilizer,
using Lemma~\ref{jw:stationary}. Their private groups have the
exclusions of \eqref{gr:types}, since each is a section of a
product of the original private groups. There is no new
prescription of simple classes.

At the start of a private layer the homogeneous answer modulo
the preceding denominator satisfies the frozen tuple conditions.
Its kernel over the entering base has short log order by
\eqref{jw:order} and is a subgroup of the product of the private
quotients. Thus the original matrix projection still suffices.
If a necessary restriction has already reduced one of the two
projections, apply the restart of Proposition~\ref{pr:recursion}
on that restriction. Otherwise Lemma~\ref{pr:motion} and
Proposition~\ref{jw:promotion} give the elementary tests on this
base, including the bounded additional positions. Consequently
the four comparisons are available on the sections used to impose
the next tuple conditions, including their actual restrictions
during that calculation.

Here it matters which preimage is used for a source test.
For a prescribed match retain the promoted base and just
the actual maps on its indicated positions. For an ordered
match the homogeneous calculation fixes the position indices.
For a match of sets the supported perfect cover fixes them
by the degree bound, since the sets have bounded size.

Above the promoted
identity the extra group embeds in the product of the frozen
private groups at those positions, of log order at most
$r sD^2$ for $r$ positions. This applies also to a union of
subsets in the preliminary projections, where $r\le6\cdot107^{48}$,
and to a bundle by Lemma~\ref{jw:bundle}. Thus one can keep
all these local lifts together when taking the perfect cover
of Lemma~\ref{jw:cover}. The full product of the discarded
prefixes on the other positions occurs only in the denominator
on the permutation cover. No short order estimate for that
product is used. For a later restriction the same local
representation can be retained by taking the preimage there.

Along the sequence of layers we bound the entire kernel over the entering group
at each return by \eqref{jw:order}. Within a layer we pay for
the additional representatives only at the positions used in
the test. This is why the estimate below contains neither a
sum over all layers nor a sum over all positions.

For clarity fix the absolute exponent in the short log order
bound before applying Lemma~\ref{jw:cover}. With $D=O(d)$,
$s=O((d+1)/\Delta)$, the log orders to retain are bounded by
$sD$ for the column union, $jsD$ at degree $j\le D$,
$s^2D^3$ over the promoted base and $rsD^2$ for the additional
positions. Include the entering actions of Lemma~\ref{en:entry}:
a bounded number of genuine column groups, matrix actions of
total width $O(d)$ contributing $O(d^2)$, and a permutation
action of degree $h=2^{O(A)}$ contributing $O(h\log(h+1))$.

The bound $s^2D^3$ charges the promoted kernel over its base.
In an intermediate fiber product charge the old map once and
add only the log orders of the new kernels. A short list of at most $2^{\lceil A\rceil}$ block
laws adds at most $2^{\lceil A\rceil}sD$. Since
$\Delta\ge 2^{-O(A)}$, adding these bounds for two sources and
$O(L)$ local ancestor diagrams still costs at most $2^{BA}$
for a fixed $B$. Here the stopping constant and the short list
bounds are fixed first. Choose the rank and width cutoffs for
this $B$, and the retention constant last. This accounting never
includes the discarded prefixes as additional source groups.

In the elementary case use
Proposition~\ref{rd:word} on the grouped positions. Its auxiliary
intersections use Proposition~\ref{gr:wide} independently. The
nonabelian case uses the pair projections of
Section~\ref{jw:sec}. This supplies the second operation over
one common base. An answer used for a single prescribed pair is
completed on that pair before it is used in a table.

The last occupied test uses the same source argument with trivial
denominator. After projection the completed group is again an
action on the genuine law. The count in
Proposition~\ref{pr:recursion} includes all preliminary comparisons
and restarts. Its product with the relative cost per operation
is $2^{O(dL)}$. As in Lemma~\ref{en:entry}, the simple groups in
the tagged calculation come from the original column permutations,
the individual charts or the allowed small actions. Neither
bundling nor taking sections introduces an independent row group.
No estimate of the cost of a recursive sparse request has been
used.
\end{proof}

\subsection{Preparing the word comparison}
\label{mk:prepare}

Stop at $u\le KA$ by adjoining the symmetric action of
Hypothesis~\ref{mk:operations}\textup{(b)}.  Its index map is determined
by the column map.  Otherwise put $\tau=2^{-\beta u}$ for a small
fixed $\beta>0$.  Choose $K$ sufficiently large throughout.
We use $j,k$ for individual columns and $i,i'$ for slots.

The first records are chosen to do two jobs. A large conditional
mean or correlation will identify a small collection of possible
recipients once we know how its record moves. If no such records
remain, the resulting upper bounds on correlations will give
\eqref{mk:cross}, the estimate needed for the entropy argument.

In case \textup{(i)} acquire the slots having a column with
$\|\E(f_j\mid Y)\|_2^2>p\tau$, using the conditional mean
as its record.  Join two distinct remaining slots if some pair of their
columns has a record $\E(f_j f_k\mid Y)$ of squared norm
greater than $\tau$.  Label this record also by its owner $j$ when
looking for $k$.  In case \textup{(ii)} draw a directed edge $i\to i'$
for $i\ne i'$ if some $k\in i'$ has record
$\E(f_k\mid Y,X_i)$ of squared norm exceeding $\tau$, with
owner $i$.  Use every qualifying record.

For a fixed record let $F$ be the sum of the $s$ distinct recipient
scores.  In the binary case $\E F^2\le s+2^{-cd}s^2$.
Conditional contraction in $L^2$, using $f_j^2\le1/p$ for an edge,
gives $p\tau s^2\le s+2^{-cd}s^2$.  We take $\beta<1/32$ small enough
that $2^{-cd}\le p\tau/2$ for large $d$ (recall $u=O(d)$).
In the real case $\tau s^2\le Cs$.  Thus a nonempty record occurs
in at most $2^{u/8}$ recipient slots in either case.

Once the owners have been acquired, group recipients by their nonempty
collections of incoming records.  Compare the occupied collections
under the attained action.  For each possible class match compare
the free slots of that class recursively, then use their answers as
singleton tables with the determined class motion.  This also applies
to the ownerless mean records.  Keep the measurement used to define
the records frozen while acquiring the classes.  The new joint law
is always imposed over the enlarged base.

An edge tells us how to proceed once its tail has been acquired.
On a directed cycle we still need a starting point. We
break this dependence by a root trial, whose result is used only
in preparing a table for the component.

Replace each nontrivial strongly connected component by one slot,
using both directions of an undirected edge.  To prepare its tables
try the image of one root slot, then work by directed distance inside
the component.  Every next layer has incoming records from the
preceding layer, so only the small classes just described require
recursive calls.  Preserve the constituent slots and their maps.
Before merging root trials impose the whole component law, including
the last layer, all constituent matches and the directed records
with their original measurement. Refresh the singleton tables on
their common preimage whenever the base grows.  If the graph is
acyclic with an edge, compare the set of sources by one free call on
a proper subset.  All later layers have incoming records and are
treated as before.  These operations preserve every true map, since
the records are transported with the original measurement.  Recompute
after each change.  There is at most one continuation of nearly the
old width and it has strictly fewer slots.

We are left with no qualifying records.  Choose a small fixed
$\kappa>0$, put $a=\kappa u$ and $\eta=c_1a$ with $c_1>0$ sufficiently
small.  A slot of conditional entropy above $\eta$ is acquired by
trying its image and using its singleton table, then restarting.
One may round the threshold to a rational in $[\eta,2\eta]$.
Entropy comparisons on a uniform finite list are exact by clearing
denominators and comparing products of integer powers of cell sizes.
In what follows put
\[
 b=\lceil 2\eta+\log(d+2)+\ell\rceil,
\]
taking $\ell=0$ in case \textup{(ii)}.  We can make $a/b$ as large
as any required constant by first decreasing $c_1$ and then increasing
$K$.  In particular every slot has conditional entropy at most $b$.

\subsection{How many arguments can a first distinction require?}

The two kinds of columns call for slightly different measurements.
For the overlap test we want vectors with bounded length. For the
estimates between slots we want the original scores, for which we
have just tested conditional expectations. In the real case we
therefore keep a sign vector and a score vector for each slot.

For the remaining slots set
\[
 V_i=|i|^{-1/2}(f_j)_{j\in i},\qquad
 U_i=\begin{cases}V_i&\text{in case \textup{(i)}},\\
 |i|^{-1/2}(q_j)_{j\in i}&\text{in case \textup{(ii)}}.
 \end{cases}
\]
The absence of edges implies
\begin{equation}\label{mk:cross}
 \E_Y\|\E(U_i V_{i'}^{\mathsf T}\mid Y)\|_F^2\le\tau
 \quad(i\ne i').
\end{equation}
For real scores condition first on $(Y,X_i)$ and use
$\|U_i\|=1$.  In either case $\E\|V_i\|^2\le1$.

In an old cell $Y=y$ take independent rows $x,x'$ and one common
uniform grid point $\lambda$ of mesh $2^{-C_1 b}$ covering
$[-2^b,2^b]$.  Let
\[
 Z_i=\mathbf1_{\{\langle U_i(x),U_i(x')\rangle\ge\lambda\}},
 \qquad
 F(I)(y)=\Pr(Z_i=1\ \text{for all }i\in I\mid Y=y).
\]
The colors $F(I)$ are vectors indexed by the occupied old words.
Permuting the old words permutes their entries.  Summing over actual
row pairs and counting grid points gives these colors exactly.

\begin{lemma}\label{mk:entropy}
For $B$ of width $w=\log|B|\ge a/32$ one has $G(B)=\Omega(w)$.
If, for each size through $2s$, the colors of all subsets of $B$ of
that size agree, then $G(B)=\Omega(sw)$ for $1\le s=O(d)$.
\end{lemma}

\begin{proof}
Suppose the entropy is small. We can then choose a short list of
$B$-words in each old cell so that the lists together carry most
of the mass. First we show that the lists must already be long
to account for the diagonal blocks of a matrix with small cross
blocks. For the stronger assertion we count the bit patterns that
two words from a list can produce as the common threshold varies.

\topic{The rank bound.}
Write $h=G(B)$, $N=|B|$.  In each cell retain the rows whose conditional
$B$-word probability is at least $2^{-\lceil\Delta h\rceil}$.
The omitted probability averaged over cells is at most $1/\Delta$
by Markov's inequality applied to information.  All retained masses
are left unchanged.  Here $\Delta$ is a sufficiently large constant.

Stack the vectors over $B$ and put $M_y=\E(UV^{\mathsf T}\mid y)$.
Its restriction to retained rows has rank at most $2^{\lceil\Delta h\rceil}$.
For real scores the omitted matrix has expected nuclear norm at most
$N/\sqrt\Delta$ by Cauchy--Schwarz.  For binary scores put
$e_i=\|V_i\|^2$.  The identity
$f_j^2=1+(1-2p)f_j/\sqrt{p(1-p)}$ gives
\begin{equation}\label{mk:energy}
 \E|\E(e_i\mid Y)-1|\le 2\sqrt\tau,\qquad
 \operatorname{Var}\left(N^{-1}\sum_{i\in B}e_i\right)
 \le 2p^{-1}(N^{-1}+2^{-cd}).
\end{equation}
Indeed the weights on individual columns sum to one and none exceeds
$1/N$.  Thus the omitted nuclear norm averages at most
$N(1/\Delta+o(1))$.  The full trace averages at least
$\min(1,\delta)N$, using $\delta=1$ in case \textup{(i)}.
Projecting onto the image of the retained matrix and using
\eqref{mk:cross}, we obtain
\[
 \tfrac12\min(1,\delta)N
 \le 2^{\lceil\Delta h\rceil/2}
       (N2^{2b}+N^2\tau)^{1/2}.
\]
For the diagonal blocks use $\|U_i\|\le2^b$ and conditional Cauchy--Schwarz.
This proves the first assertion since $b$ is a sufficiently small
fraction of $a$ and $w\le u$.

\topic{Producing both bit values.}
A short list could still suffice if almost every pattern were
constant. We compare the overlap kernels of two slots on the
\emph{same} retained pairs. If these kernels differ appreciably,
one common threshold can give opposite bits. To detect this
difference we test both slots against the scores of the first,
using a projection of small rank to control the loss in passing
from Frobenius to nuclear norm.

We next show that the two retained rows can give many bits of each
kind.  Let $A_i,B_i$ have rows $U_i(x)^{\mathsf T},V_i(x)^{\mathsf T}$
weighted by square roots of the original conditional masses of
retained rows.  Tildes include all rows.  For a positive proportion
of choices of $y$ by mass and ordered distinct $i,j$ uniformly in $B$,
there is an orthogonal projection $P$ of rank at most $r=2^{C_2 b}$
such that, for fixed $t>0$ and $C_3$,
\begin{equation}\label{mk:nuclear}
 \|B_i\|_F\le C_3,\qquad
 \|A_i^{\mathsf T} B_i P\|_*\ge t,\qquad
 \|A_j^{\mathsf T} B_i P\|_*\le t/2.
\end{equation}
Here $\|\cdot\|_*$ denotes the sum of singular values.
We give the details because individual scores need not be bounded.

For real scores the nonnegative trace of
$\widetilde A_i^{\mathsf T}\widetilde B_i$ has mean at least
$\delta$ and second moment at most one.  Hence with probability at
least $\delta^2/4$ it is at least $\delta/2$.
On a fixed positive fraction we may additionally require
$\|\widetilde B_i\|_F\le C_3$, $H(X_i\mid Y=y)\le C_3 b$,
omitted conditional mass at most $\epsilon$, and
$\|\widetilde A_j^{\mathsf T}\widetilde B_i\|_F\le\tau^{1/4}$.
Use Markov's inequality and \eqref{mk:cross}, taking $C_3$ large,
$\epsilon$ small and then $\Delta$ large.  Project onto the span
of $U_i$ on individual slot words of conditional mass at least
$2^{-C_2 b}$.  The loss in trace from omission and projection is at most
$C_3(\sqrt\epsilon+\sqrt{C_3/C_2})$.  The other nuclear norm is at
most $\sqrt r\,\tau^{1/4}+C_3\sqrt\epsilon$, by projecting the
full cross matrix first and subtracting the omitted rows.
This proves \eqref{mk:nuclear} with $t=\delta/4$.

For binary scores the conditional energies of both slots are within
$.01$ of one and their omitted energies at most $.01$ on all but a
small fixed fraction, by \eqref{mk:energy} and its omitted-energy
bound.  Impose the same entropy and cross tests as above.  If
$|i|\le p^{-2}d^2$ use $P=I$.  Otherwise
$\E|e_i-1|=o(1)$ by the variance estimate with $|i|$ uniform
columns.  Require its conditional mean absolute deviation at most
$.01$ as well.  The preceding projection then loses at most
$C_3/C_2+.01$ in energy.  Since $A_i=B_i$, the trace after projection
is at least $.9$ and the other nuclear norm at most
$\sqrt r\,\tau^{1/4}+.01$.  This gives \eqref{mk:nuclear}.
In both arguments choose the constants so $\beta u$ is sufficiently
large compared with $C_2 b$.

Put $D=A_iA_i^{\mathsf T}-A_jA_j^{\mathsf T}$.
The squared singular values in \eqref{mk:nuclear} are eigenvalues on
the range of $P$ of matrices whose difference is
$PB_i^{\mathsf T}DB_iP$.  By the variational principle the nuclear
norms differ by at most $rC_3\sqrt{\|D\|_F}$.  Therefore
$\|D\|_F\ge2^{-C_4 b}$ for some fixed $C_4$.  Its square is the
integral of the squared difference of the two kernels on retained
pairs.  Both kernels lie in $[-2^b,2^b]$.  Thus on mass $2^{-O(b)}$
their difference in absolute value is at least $2^{-C_4 b-1}$,
and the common grid separates them with probability $2^{-O(b)}$
if $C_1>C_4+3$.  Averaging over $i,j,y$, we obtain, for
$\rho=2^{-C_5 b}$ with $C_5$ sufficiently large,
\begin{equation}\label{mk:both}
 \Pr(x,x'\text{ retained and }Z|_B
             \text{ has at least }\rho N\text{ bits of each kind})\ge\rho .
\end{equation}
Indeed a word with fewer minority bits has disagreement at most
$4\rho$ on a random distinct pair.

\topic{Bounding the probability of a pattern.}
The truncation was needed to count the possible patterns. The
symmetry assumption concerns the original colors, so we now estimate
the probability of each such pattern before truncation. It suffices
that moments through order $2s$ agree under permutations, even if
the distribution of the entire bit vector changes.

Fix $y$.  If the colors are constant as asserted, a prescribed word
with $k>0$ minority bits has probability at most $(C_6s/k)^s$.
To see this, take the difference of the two sample averages of the
bits on its one and zero sets.  Its $2s$-th moment is unchanged by a
uniform permutation, by expanding and using $Z_i^j=Z_i$ for $j>0$.
After permutation the deviation of the smaller sample from the full
average has tail at most $2\exp(-2kx^2)$ at $x$.  Indeed its exponential
moment before centering is the elementary symmetric mean of order $k$
of the exponentiated population, bounded by the $k$-th power of the
arithmetic mean.  For one centered bit the natural log moment generating
function has second derivative at most $1/4$ and vanishing value and
derivative at zero.  Exponential Markov now gives the stated tail.
The absolute difference of the averages is at most twice that deviation.
Integrating the tail proves the moment bound, and the difference
equals one on the prescribed word.

There are at most $2^{2\lceil\Delta h\rceil+O(b)}$ possible words
from retained pairs and the grid in each cell.  Apply the preceding
bound on the \emph{unrestricted} law in the cell and use
\eqref{mk:both} to get
\[
 \rho\le 2^{2\lceil\Delta h\rceil+O(b)}
                 \left(\frac{C_6s}{\rho\,2^w}\right)^s .
\]
Since $\log s\le b+O(1)$ and $w/b$ is sufficiently large, this gives
$h=\Omega(sw)$ as required.
\end{proof}

\subsection{The closure on marked indices}
\label{mk:closure}

Our aim is to confine the possible images of a set of indices
to a small set once the images of $P$ are prescribed. We collect
these indices in a row $D(P)$. In the generated case the
initial row comes from actual generation. Subsequent additions to
the table record restrictions on possible images. They do not by
themselves acquire any of the new entries.

For generated systems use the short comparison below at $u\le KL$,
and otherwise again set $a=\kappa u$.  At larger widths in all three
cases use successive scales $g=2,4,8,\ldots$.  The work at a scale is
on the same set $\mathcal A$.  Let $s_0=\lceil C_0(g+1)\rceil$ with a
sufficiently large fixed $C_0$.  For $P\subseteq\mathcal A$ of size
at most $s_0$ form a row $D(P)$, initially $P$ in the word cases and
$\mathcal A\cap\langle S,P\rangle$ in the generated case.  The two
thresholds at $t=|P|$ are
\[
        2^{w_t},\quad m2^{-w_t},\qquad
        w_0=w_1=a/32,\quad w_t=a\quad(t\ge2).
\]
A set at or below the first threshold is small, one at or above the
second large.  An intermediate set gives a submark after trying
images of the $t$ arguments.  An initially large row in the generated
case allows us to acquire its arguments directly.  We specify how
to do this below.

The second rule below is the source of exchange. If $y$ occurs in
the row of $Px$ for very few choices of $x$, fixing $y$ confines
$x$ to a small set. If it occurs for many choices, we put $y$ in
the row of $P$ itself. The count after the rules explains why this
second operation can add only a limited number of indices.

While all rows are small, make simultaneous additions, always reading
the preceding table.  Write $Px=P\cup\{x\}$.
\begin{enumerate}
\item Add $D(P\setminus\{x\})$ to $D(P)$ for $x\in P$.
Add $D(Px)$ to $D(P)$ for $x\in D(P)$ when the row exists.
\item For $|P|<s_0$ test $T(P,y)=\{x:y\in D(Px)\}$ at the
arguments $Py$.  If large, add $y$ to $D(P)$.  If small, add
$T(P,y)$ to $D(Py)$.  Take the intermediate exit otherwise.
\item For a transported predicate on a further index with parameters
$P$, test its set of solutions at $P$.  Add a small set to $D(P)$,
take the intermediate exit when applicable, and leave a large set
alone.  We use this rule also with a representative of a part as one
additional argument.  Thus at stability a solution outside the
corresponding row implies at least $m2^{-a}$ solutions.
\end{enumerate}

At any one destination the first rule adds at most
$(s_0+2^a)2^a$ entries.  The second adds at most $2^{2a}$ by large
tests, since $\sum_y|T(P,y)|\le m2^a$, and at most $2s_0 2^a$ by
small ones.  For the predicates below there is one unordered set of
arguments and a bounded number of further distinguished positions.
Thus there are at most $(s_0+2)^{O(1)}$ ways to place them at a
given destination, including the choice of arity.  Repeated positions
are charged only once.  We shall allow further transported additions
of aggregate size at most $m^{1/2}$ per destination in one pass.
Since $\log(s_0+2)=O(L)$ in the range proved below and $K$ can be
increased, no small row can become large in a single pass.  Hence
we either get an intermediate set or reach stability after at most
$m^{s_0+O(1)}$ strict additions.  At a nonstationary table any test
whose defining conditions fail may be omitted, with the same rule on
both inputs.

At stability the rows are monotone, adjoining an element of $D(P)$
does not change $D(P)$, and
\[
             y\in D(Px)\setminus D(P)\ \Longrightarrow\ x\in D(Py).
\]
Indeed a large reverse set would have put $y$ in $D(P)$.
These are the closure and exchange properties of a matroid within
the ranks in use.  For clarity, a list is independent if each new
entry lies outside the row of its predecessors.  An adjacent interchange
preserves this property by exchange.  Redundant entries may be
deleted without changing the row, by monotonicity and the second
addition of rule 1.  These arguments only use rows within the arity
bound.  The elements of $D(\varnothing)$ are loops.  The other
elements fall into parallel classes by equality of singleton rows,
each of size at most $2^{a/32}$.

Look for a minimal dependent set of at most $2g$ representatives
of distinct nonloop classes.  If present, put all but three of its
members in a prefix $P$.  The three remaining members are pairwise
independent over $P$ and each belongs to the row of the other two
over $P$.  We call this a triangle over $P$.  In the word cases also
look for differing colors on independent sets of the same size
through $2g$.  When neither test succeeds, double $g$ and start the
rows afresh.

Passing to the next scale increases the exponent in the cost of
enumerating the rows. We justify this expense using only the tests
that failed at the previous scale. The new rows need not agree
with the old ones.

\begin{lemma}\label{mk:doubling}
At every scale reached by this rule,
\[
            G(B)=\Omega(g\log |B|)\qquad
               \text{whenever }\log|B|\ge a .
\]
In particular $gu=O(v)$ and the doubling must stop.
At $\log|B|\ge a/32$ one always has $G(B)=\Omega(a)$.
\end{lemma}

\begin{proof}
The initial and weaker assertions follow from Lemma~\ref{mk:entropy}
or from $G(B)\ge\log(1+\gamma|B|)$.  On doubling, use the
\emph{preceding} table.  For $w=\log|B|\ge a$ take one element of
each nonloop class meeting $B$, obtaining at least $2^{w-a/32-1}$
representatives.  Every subset of them of size at most $g$ was
independent.  In the word cases apply Lemma~\ref{mk:entropy} with
$s=g/2$ on these representatives.  Its range is valid by induction
since the preceding bound on $gu$ gives $g=O(d)$ after one doubling.

In the generated case, for each $g/2$-subset take a product in any
order, completing two indices at a time from left to right.  Two
different subsets cannot yield the same output.  Otherwise choose
an index in the first and absent from the second.  The closed union
generated by the other indices contains the output by the second
product.  Traverse the first product backwards to see that it contains
the missing index too.  This uses closure in all three positions,
even when a completion is not unique.  The initial row, and hence
the stationary row, of the other indices would contain that index,
contradicting independence of their union with it.  The number of
outputs, including possibly zero, is at least
\[
 \binom{\lfloor 2^{w-a/32-1}\rfloor}{g/2}
       \ge 2^{(g/2)(w-a/32-\log(g+2)-2)} .
\]
Each nonzero output weighs at least $\gamma\operatorname{wt}(S)$,
and $a$ exceeds a sufficiently large multiple of $L$.  This proves
the bound.  All choices of representatives and products here are
only for counting.

The constants on doubling are independent of the preceding lower
bound.  More explicitly one can fix a common small gain constant
first, and use the induction up to the first scale exceeding the
resulting constant multiple of $d/u$.  The argument at that scale
would contradict $v=O(d)$.  This also justifies the arities used in
the one-pass estimate.
\end{proof}

\subsection{Reducing the varying color to a short row description}

A varying color may use $2g$ arguments.  Paying for $2g$ more
arguments on \emph{each} subsequent row would be too expensive.
We give the reduction to two arguments after one fixed prefix.
The following predicates use rule 3 above.  Compute the levels from
longest to shortest on the same table before making any additions.

Suppose that the color varies on independent $r$-sets.  At each
independent $(r-1)$-set $P$, partition $\mathcal A\setminus D(P)$ by
equality of $F(Px)$.  Some partition is nonconstant.  Indeed the graph
of independent $r$-sets under single exchanges is connected.  To check
this here, adjoin $r$ fresh independent elements over the union of any
two such sets, possible by the small row bounds.  Each set exchanges
one element at a time into the fresh set.  Consecutive sets of different
colors give the assertion.

Call a part tiny if its size is at most $2^a$.  Test membership in the
union of tiny parts at $P$.  At stability, if this union is nonempty,
it has at least $m2^{-a}$ elements.  Trying images of $P$ then gives
names for this union, namely the literal colors, with movement under
the old action and fibers of size at most $2^a$.  For a nontiny part
prescribe any member $x$ and test membership in its part at $Px$.
Some member is outside $D(Px)$, so every such part has size at least
$m2^{-a}$.  With no tiny parts, call the nonconstant partitions active.

At a shorter independent prefix $P$, test for $y\notin D(P)$ with
an active partition at $Py$.  If any occur there are at least
$m2^{-a}$.  Otherwise leave $P$ inactive.  In the former case, on
$\mathcal A\setminus D(P)$ make a zero-one matrix $K_P$ having as
rows the indicators of all parts of all those partitions, extended by
zero outside their respective domains.  A row can be specified by
$y$ and one member of its part.  There are at most $m2^a$ rows.
If $Q$ averages on the whole domain, then
\[
            \|K_P(I-Q)\|_F^2\ge m^2 2^{-2a-1},
\]
since each active $y$ contributes a part with both size and complement
at least $m2^{-a}$.

Think of the parts below $P$ as a family of subsets of one common
domain. We want either a partition at $P$ itself, to continue the
descent, or a matrix to which we can apply Lemma~\ref{mk:separate}.
In the following test $T$ measures the variation left within the
current parts. When much of it is concentrated in a small top
eigenspace, we try to turn that space into a refinement.

Here is a deterministic refinement on this fixed matrix.  Put
$J=\lceil m^{.02}\rceil$ and start with the constant partition.
Let $Q$ now average on its current parts, $H=K_P(I-Q)$ and
$T=\|H\|_F^2$.
\begin{enumerate}
\item If $T<m^{1.99}$, return the partition.  By the last inequality
it is nonconstant for sufficiently small $\kappa$.
\item If $\|H\|_{\rm op}^2\le T/J$, return $H$.
\item Otherwise take the entire top eigenspace $W$ of $H^{\mathsf T}H$.
It is perpendicular to the range of $Q$ and has dimension less than
$J$ by the trace bound.  Starting with the sum of these two spaces,
adjoin entrywise products of the current space with $W$ until the
dimension is at least $J$ or the space stops growing.  In the former
case return the orthogonal projector onto this space, of rank between
$J$ and $2J^2$.  In the latter case refine by the values of $W$ within
each old part and repeat.
\end{enumerate}
In the last case the space contains each old indicator times every
polynomial in a basis of $W$.  Interpolation on the finitely many
distinct value lists gives every refined indicator, and the reverse
inclusion follows from the construction.  Thus the refinement is strict
and has fewer than $J$ parts.  All choices are invariant under
permutations of rows and columns.  A returned partition has no tiny
parts, by the same union test since $J2^a<m2^{-a}$.  The remaining
parts are again large by the representative test.  Use this active
partition at $P$ in the preceding level.

For exact implementation each refinement starts with rational
matrices.  One needs only the field of one largest eigenvalue of a
rational matrix of order at most $m$.  A basis for $W$ is given by
minors.  Keep monomials of degree at most $m+1$ in this basis times
part indicators for independent columns during the growth test.
Clearing denominators, reducing powers modulo the defining polynomial
and taking determinants gives polynomial bit lengths in $m$ and the
input bit size.  The exact arithmetic for these tests is discussed in Proposition~\ref{mk:search}.

If no matrix is returned and no names were obtained, the descent
reaches a nonconstant partition at the empty prefix.  With $b_0\ge2$
parts, a smallest part has width between $u-a$ and $u-\log b_0$.
There are at most $b_0$ possible images, even with ties.  Thus this
step needs no images of members of any earlier prefix.

\subsection{Finding a subset by prescribed rows}

There are two uses of the refinement just given. It applies to
varying colors and, with a change of matrix, to triangles. In
either application a residual matrix or a projector leads to the
same question. Can a few row images specify a set of columns of
intermediate size? We first give a sufficient condition. Later,
in the fourth product test, a large product mean on a set of rank
three will instead supply the relations used to recover arithmetic.

We give a version of the argument of Lemma~\ref{gr:order} in which
the matrix is constructed from the rows themselves. We need only a
subset of controlled size. This permits us to stop at the rank test.

\begin{lemma}\label{mk:probe}
Let $M=2^w$ be sufficiently large. On $M$ labels let $P$ be a
real random vector with at most $2^{Cw}$ outcomes. Put
$Z=(P_iP_j)_{i\ne j}$, with ordered pairs. Suppose
\[
 \E P_i^2=1,\qquad
 P_i^2,\quad \|\E PP^{\mathsf T}\|_{\rm op},\quad
 \|\E ZZ^{\mathsf T}\|_{\rm op}\ \le 2^E ,
\]
where $1\le E\le c w$ and $c>0$ is sufficiently small depending on
$C$. Put $b=\lfloor w/10000\rfloor$ and $Q=\lfloor10^{-8}b\rfloor$.
Prescribing $O(\log(w+2))$ outcome images suffices to transport a
subset of size in $[M2^{-400Q},M2^{-Q}]$ under the maps preserving
these data. The scan takes $2^{O(w\log(w+2))}$ operations, with
polynomial bit overhead for rational arrays.
\end{lemma}

\begin{proof}
The objective is to assign to each label a list of function values.
If the functions are linearly independent, the number of distinct
lists is at least the number of functions, by row rank. We will
square the number of functions at each step using just two further
draws. The main work is to construct a matrix for which this
squaring preserves approximate orthogonality.

Put $\xi=10^{-6}$ and fix $t$ so large that
$(1+\xi t)b>(C+1)w$. Take $c$ small enough that
$t(E+1)<10^{-4}Q$.

\topic{A tensor with small contractions.}
Work on a current label set $I$ of size at least $M/2$. Write
$v(z)=P(z)|_I/\sqrt{|I|}$ and $K(z,z')=\langle v(z),v(z')\rangle$.
Integrate with the original probabilities, even on restrictions.
Starting with all outcomes, for $s=1,\ldots,t$ flag those remaining
$z$ for which, on the remaining set $Y$,
\[
                  \int_Y K(z,z')^{2s}\,dz'>2^{-(1+\xi s)b}.
\]
If their mass exceeds $2^{-\xi b}$ stop with this $s,Y$ before
deletion. Otherwise delete them and continue. At $s=1$ the integral
is at most $2^{2E}/|I|$. We must stop by $t$. Indeed
$\int\|v\|^2=1$ gives mass at least $2^{-E-1}$ with
$\|v\|^2\ge1/2$. Only $t2^{-\xi b}$ mass can be deleted, and the
atoms of mass at most $2^{2t-(1+\xi t)b}$ together have mass at most
$2^{2t-w}$. Every larger atom with that norm passes the final test
by its diagonal term.

The stopping rule gives a lower bound for the squared tensor norm
at order $2s$. The tests already passed give upper bounds at
smaller even orders. We need both estimates because the next step
will contract some of the indices while leaving others free.

Normalize $\int_Y v(z)^{\otimes 2s}\,dz$ to a unit Frobenius
tensor $T$. The square $\mu$ of the original norm is at least
$2^{-(1+\xi(s+1))b}$. For every flattening $F$ separating a
nonempty proper set of legs we have
\begin{equation}\label{mk:flat}
               \|FF^{\mathsf T}\|_F^2\le 2^{-.99b}.
\end{equation}
In fact $\|F\|_{\rm op}^2$ is at most the product of the operator
norms of the two kernels $K^r,K^{2s-r}$ on $Y$, divided by $\mu$.
Here powers are pointwise. Factor the integral through functions on
$Y$ using $v^{\otimes r}$ and $v^{\otimes(2s-r)}$ to see this.
For an even exponent $2h$ the absolute row sums are bounded by
$2^{-(1+\xi h)b}$ by the completed tests. For odd exponents between
$3$ and $2s-3$ interpolate by Cauchy--Schwarz. For exponent one use
$2^E/|I|$ by the first Gram bound, paired with the row sum bound at
$2s-2$ times $2^E$. These estimates give \eqref{mk:flat} since
$\|F\|_F=1$. Moreover fixing two indices of $T$ leaves a slice of
squared norm at most
\[
       \frac{2^{2E}}{|I|^2}\,\frac{2^{-(1+\xi(s-1))b}}{\mu}
                          \le M^{-2}2^{3\xi b}.
\]
This follows by bounding the four specified factors in the double
integral and integrating the remaining kernel power.

Delete all labels whose one-index slices have squared norm above
$2^{20Q}/M$ and restart if there were deletions. Each deleted set
has size at most $M2^{-20Q}$. If the deletions together reach
$M2^{-10Q}$, their union up to the first such stage works. This
leaves the asserted lower bound on $|I|$ throughout.

\topic{A reversible matrix.}
Here the two Gram bounds in the hypothesis play different roles.
The first controlled the kernel at exponent one. The bound on
products of distinct coordinates controls terms coming from
two different choices of contracted indices. In the squared
Frobenius norm of the contraction, $W$ will denote the sum of
terms with identical choices.

Contract $q=2s-2$ legs of $T$ against independent copies
$P^{(1)},\ldots,P^{(q)}$ to obtain a symmetric matrix $A^0$. Write
\[
      W=\sum_{ij,\alpha} T_{ij\alpha}^2
                              \prod_{\ell=1}^q(P_{\alpha_\ell}^{(\ell)})^2 .
\]
This has mean one and is at most $2^{qE}$. We claim that
\[
 \E(\|A^0\|_F^2-W)^2,\qquad
 \E\|A^0(A^0)^{\mathsf T}\|_F^2
              \ \le\ 2^{2q+3qE}2^{-.99b}.
\]
For the first estimate group the two copies of the contraction by
the set of unequal positions. The empty set cancels. Condition on
the draws at the equal positions. Before restriction to unequal
pairs the coefficient matrix on the remaining positions is
$F\Delta F^{\mathsf T}$, with those positions on the row side,
and diagonal $\Delta$ of norm at most $2^{qE}$ from the squared
draws. Its squared Frobenius norm is at most
$2^{2qE}\|FF^{\mathsf T}\|_F^2$, by expanding in pairs of columns.
Restriction only decreases the norm. Independence and the Gram
bound on $Z$ cost at most $2^{qE}$ in second moment. Sum in
$L^2$ over at most $2^q$ sets. For the second estimate put the
free matrix index on the row side as well. This time even the
empty set gives a proper nontrivial flattening. For a fixed
one- or two-index slice the same second moment argument for its
contracted squared norm, including the empty set, gives at most
$2^{2q+3qE}$ times the fourth power of the original slice norm,
using the trivial flattening bound.

Summing the slice bounds uses at most the largest squared slice
norm since the squared norms sum to one. The event $W\ge1/2$
has probability at least $2^{-qE-1}$. Thus by Markov's inequality
one can prescribe draws with $\|A^0\|_F^2\ge1/4$ such that for
$A=A^0/\|A^0\|_F$,
\[
 \|AA^{\mathsf T}\|_F^2\le2^{-.8b},\quad
 \sum_i\Big(\sum_j A_{ij}^2\Big)^2\le M^{-1}2^{25Q},\quad
 \sum_{ij}A_{ij}^4\le M^{-2}2^{4\xi b}.
\]
Delete rows of squared norm above $2^{30Q}/M$ and the corresponding
columns, losing at most $2^{1-5Q}$ squared mass. Repeatedly delete
all rows now below $1/(16M)$ and their columns, losing at most
$1/8$ more. For the remaining principal submatrix write
\[
 s_i=\sum_j A_{ij}^2,\quad C_{ij}=A_{ij}/\sqrt{s_i},\quad
 B_{ij}=C_{ij}^2,\quad \pi_i=s_i/\sum_j s_j.
\]
Then $B$ is stochastic, $\pi B=\pi$ and
\begin{equation}\label{mk:weight}
 \frac1{16M}\le\pi_i\le\frac{2^{31Q}}M,\quad
 \|C\|_{\rm op}^2\le M2^{-.39b},\quad
 \sum_h\pi_h\sum_i B_{hi}^2\le M^{-1}2^{5\xi b}.
\end{equation}
Indeed the left scaling costs at most $16M$ in squared operator norm,
and the last sum is bounded by $32M\sum A_{ij}^4$.

\topic{Growth with unequal stationary probabilities.}
In this part $n$ counts functions. Their values on a given label
form its list. We test their Gram matrix under each row of $B$,
averaging the errors with weights $\pi_i$. The identity $\pi B=\pi$
will then give control of the Gram matrix under $\pi$ itself. The
tests involving a further draw are needed to repeat the squaring.

Use the tests and list squaring of the proof of Lemma~\ref{gr:order},
with $C$ as its matrix $C_0$, $K_0=2^{100Q}$ as its function cap,
and $\pi$ as above. We specify all changes. Keep $n$ functions
$x_j$ and weights $\lambda_i\in[0,2^{2Q}]$ with $1\le\pi\lambda<4$.
For the test $R=\mathbf1$ or an independent draw put
\[
 \begin{split}
 G_i(R)_{jk}&=\sum_h B_{ih}R_h^2x_j(h)x_k(h),&
 \Lambda_i(R)&=\sum_h B_{ih}R_h^2\lambda_h,\\
 r_i(R)&=\max_{j,k}|G_i(R)_{jk}-\Lambda_i(R)\mathbf1_{j=k}|,&
 \nu_i&=\Lambda_i(\mathbf1).
 \end{split}
\]
Control $\omega=\sum_i\pi_i(r_i(\mathbf1)+\E r_i(P))$.
Start with the square root and signed square root of the absolute
values of one draw, and their squares as weights. The off-diagonal
second moment at row $i$ is now at most $2^{3E}\sum_h B_{ih}^2$.
By \eqref{mk:weight} the average is at most $M^{-1}2^{3E+5\xi b}$.
The mass reaches $2^{-E/2-1}$ with probability at least $2^{-E-1}$
as before. Rounding both moduli down to mesh $2^{-\lceil 3w\rceil}$
before taking weights, and scaling the functions by a common power
of two and weights by its square, we can thus start with $\omega\le
2^{-90Q}$ and both caps satisfied.

While $n<2^{Q+1}$ keep the same good rows, namely
$\nu_i\ge2^{-100Q}$, $r_i(\mathbf1)\le\nu_i/2$ and
$\E r_i(P)\le\nu_i$. For independent draws $D,D'$ multiply the two
sums $\sum_h C_{ih}D_h x_j(h)$ and $\sum_h C_{ih}D'_h x_k(h)$
and then multiply by the least power of two $a_i\ge1/\sqrt{\nu_i}$.
Clip at $K_0/4$ by setting larger moduli to zero and use weights
$\lambda'_i=a_i^2\Lambda_i(D)\Lambda_i(D')$. Use zeros on discarded
rows. As in that proof, with $m'=\pi\lambda'$,
\[
 \E m'\ge1-2^{-100Q}-3\omega,\qquad
 \lambda'_i\le 2^{2E+2}\nu_i,\qquad
 \E\omega'\le C_1\omega+2^{-85Q}
\]
for an absolute $C_1$. Indeed the simultaneous diagonal substitution
costs $24\omega$ by stationarity, independence and $\E P_i^2=1$.
The fourth moment bound for each raw function is now at most
$2^{4E+14+4Q}$ since $\nu_i\le2^{2Q}$, still giving expected
clipping error at most $2^{-190Q}$ per entry including its test
weight. For each of the two unequal-index errors the second
moment averaged over the test row is at most
\[
  2^{5E+10}K_0^4\|C\|_{\rm op}^2
                 \sum_h\pi_h\sum_i B_{hi}^2 \le 2^{-.35b}.
\]
This uses the conditional coefficient estimate of
Lemma~\ref{gr:order} before bounding the individual row sums.
Cauchy--Schwarz followed by summation over the two tests and at
most $2^{4Q+4}$ entries proves the claim.

While $\omega\le2^{-60Q}$ take draws with $m'\ge1/2$ and
$\omega'\le4m'(C_1\omega+2^{-85Q})$, possible because the mean
mass on that event, counted as zero outside, exceeds $.49$. Scale
by a power of two as at initialization. Its square is at most
$4/m'$ and the multiplier at most two. Now the largest weight is
at most $2^{2Q+2E+4}$. The set with weight above $2^{2Q}/4$
has size at most $256M2^{-2Q}$ by \eqref{mk:weight}. Return it
if its size is at least $M2^{-400Q}$. Otherwise erase the weights
and functions there. By stationarity the change in mass and in
each of the two $\pi$-averaged discrepancies defining $\omega$
is bounded by
\[
 M2^{-400Q}\max_i\pi_i(1+2^E)(K_0^2+2^{2Q+2E+4})\le 2^{-150Q}.
\]
If mass has fallen below one double the functions and quadruple
the weights. Both caps hold and the new discrepancy is at most
$64C_1\omega+2^{-80Q}$. The induction bound persists through
$O(\log(w+2))$ squarings.

At termination $2^{Q+1}\le n\le2^{2Q+2}$ and the Gram matrix
under $\pi$ has least eigenvalue at least $1/2$ since its entries
differ from $(\pi\lambda)I$ by at most $\omega$. Order the cells
of equal function lists lexicographically. Among cells smaller than
$M2^{-400Q}$ take the shortest initial union reaching that bound.
If impossible, deleting all these cells costs less than $1/4$ in
Gram trace by \eqref{mk:weight} and the function cap. Thus there
are at least $n$ remaining cells. Take a smallest, breaking ties by
the list order.

All searches can try every realizing outcome sequence and retain
those passing the size test. On an unsuccessful sequence one can
abort as soon as a normalization is undefined or the caps fail.
For rational data the tensor before normalization is rational.
The matrix $B$ and products of two
entries of $C$ within a row are rational, which suffices for the
update. Tests of the norm bounds can use squared quantities.
A common denominator for the fixed arrays has polynomial bit
length in their total encoding. Each squaring multiplies the bit
length of a common denominator for the current functions and
weights by a bounded factor and adds a polynomial amount, since
all rescalings are dyadic. The caps then bound the numerators.
All constructions at one stage have polynomial size in the input
and $M$, and only $O(\log(w+2))$ outcome images are needed.
\end{proof}

\subsection{Triangles and separated columns}

With an unordered prefix $P$ fixed, write $D_P(X)=D(P\cup X)$
and take ranks after contracting $P$. We use the following consequence
of rule 3. A predicate on a bounded ordered list of independent
variables with a witness has at least $m^j2^{-ja}$ witnesses if
there are $j$ variables. Include, at every earlier prefix, the
test for a next independent entry admitting a completion. Every
such set with a witness is large, proving the assertion by successive
extension. The same argument works with further fixed parameters
when independence is over all the parameters. The tests are
evaluated on a fixed snapshot. One can enumerate all completions,
testing only predicates with their specified data defined. No
ordered presentation of $P$ enters these tests.

\topic{From a triangle to a supply of third points.}
For a pair we record which parts can supply the third member of a
triangle. A matrix output takes us to Lemma~\ref{mk:separate}. In
the partition case the approximation by part averages will give
an exact assertion on independent pairs. One exception would
force many by the preceding extension test.

For a triangle over $P$ run the refinement above on
$\mathcal A\setminus D(P)$, changing the matrix at each step.
For each current part $Z$ stack the symmetric matrix
\[
  K_Z(x,y)=\mathbf1_{\{\text{some }z\in Z
                     \text{ forms a triangle with }x,y\}}.
\]
The same stopping and dimension rules work since the partition
strictly refines whenever the algorithm continues. A row is
specified by $y$ and a member of $Z$. A partition returned at
small residual, now possibly constant, has only large parts by
the tiny-union and representative tests. Moreover
\[
      \sum_Z\|K_Z-QK_ZQ\|_F^2\le
                 2\sum_Z\|K_Z(I-Q)\|_F^2<2m^{1.99}
\]
by orthogonality and symmetry. On independent pairs in any part
rectangle $X\times Y$ each $K_Z$ is constant. Otherwise choose
a pair with discrepancy at least $1/2$ from the rectangle mean
and prescribe representatives of $X,Y,Z$ independently over
that pair, even for repeated parts. The pair stays independent.
Use the two-variable test with the indicated bit and memberships.
It gives at least $m^2 2^{-2a}$ such pairs, contradicting the
error bound.

Take the three parts $X,Y,Z$ of a witness triangle. Each independent
pair in two of the roles has a third in the remaining role.
Choose $x_0,y_0,z_0$ in the roles independently and contract them
in addition to $P$, writing $P_1$ for the resulting prefix.
On $U=X\cup Y\cup Z$ every surviving direction has representatives
in all three roles. Indeed for surviving $x\in X$, a third on
$x,z_0$ in $Y$ becomes parallel to $x$. This works both ways and
cyclically. Thus every independent pair on $U$ has a third on $U$
by choosing representatives in $X,Y$ and taking the third in $Z$.
The three two-to-one dependences show it stays an interior point
as long as the pair stays independent.

\subsection{The restriction with a third point on each line}

We derive a short arithmetic table from this restriction. Such a
table of radius $s$ records equality of sums of up to $s$ letters
of a scalar closed alphabet containing zero over a prime field.
The letters are distinct values. We require the vector identities,
substitution and cancellation whenever the expressions fit the
radius. The radius here is an arbitrarily large \emph{constant}.
It suffices to coordinatize bounded flats, which avoids a separate
test for long words.

\begin{lemma}\label{mk:grid}
Fix $s$ and $\epsilon>0$. For sufficiently small $\kappa$,
after fixing $P_1$, $O(u\log(u+2))$ further image bits suffice
to obtain either a submark of width in $[a,u-a]$, or a table as
above with alphabet $A$ and occurrences $(i,z)\in U\times A$
satisfying
\begin{equation}\label{mk:letters}
 |A|\le m^{1+\epsilon},\qquad
 \log(|A-A|/|A|)\le\epsilon u,\qquad
 \#\mathrm{occurrences}\ge m^{1-\epsilon},
\end{equation}
with at most $m^\epsilon$ occurrences at any index or any letter.
Transport of the prescribed images induces transport of the table
and occurrences. The work is $2^{O(u\log(u+2))}$.
\end{lemma}

\begin{proof}
There are three issues in passing from lines to letters. We have
to complete enough of the incidence geometry to use projective
coordinates. Coordinates read in different small flats must agree
on equalities of short sums. Finally, a difference of two letters
may point in a direction with no literal representative. To bound
$|A-A|$ we must count these extra directions as well.

We adapt the local projective construction of
\cite[Sections 5.3--5.6]{Q}. Write $a'=\kappa' u$ with $\kappa'$
sufficiently small in terms of $s,\epsilon$, and $\kappa$ sufficiently
small in terms of $\kappa'$. On $U$ use a new table of arity
$\lceil C\log(u+2)\rceil$ and thresholds $2^{a'},|U|2^{-a'}$
at all rows. Initialize the row at $R$ by
\[
 R\ \cup\!\!\bigcup_{\substack{T\subseteq R\\|T|\le2}}
                   \big(U\cap D_{P_1}(T)\big).
\]
This is small since $|U|\ge m2^{-a}$. Close by the three rules
above, including the independent extension tests on pairs specified
below. The number of formats per destination is bounded by
$2^{O(\log^2(u+2)+a')}$, allowing every threshold up to $2^{a'}$
in the line tests. The previous one-pass bounds therefore apply.
An intermediate exit gives the desired submark and costs within
the stated allowance. At stability every independent pair was
independent in the original restriction, and its third remains
an interior since all three dependences persist. This applies also
after any further contraction keeping the pair independent.

We next arrange that further contractions of bounded size cannot
increase the longest line too much. This upper bound will force
coincidences when we project a sufficiently large configuration
onto a line.

Use a fixed temporary rank allowance $H$, depending only on $s$,
chosen as detailed below. In the current contraction let $l+2$
be the greatest number of directions on a line. Extend by at most
$H$ points if in the resulting contraction some line is longer than
\[
 L^+=
 \begin{cases}2+3l/2&l<100,\\2+l^{3/2}&l\ge100.\end{cases}
\]
There are boundedly many extensions below $100$ and thereafter
$\log l$ increases by a factor greater than $3/2$ each time.
Since $1\le l\le m$, $C$ can be chosen to accommodate these
$O(\log(u+2))$ extensions and the final temporary allowance.
Independent pairs exist throughout by the row bounds. Prescribe
this final contraction. In the rest of the proof all ranks include
it as ground contraction and an additional contraction, if any,
is indicated separately.

\topic{Moving a long line.}
Call a list fresh over given data if it is independent over them.
We can put a line of size at least $l+2$ on any independent
endpoints $p,q$ modulo a temporary contraction $I$ by contracting
two more points fresh over all the data, including $I,p,q$.
Indeed take a fresh maximizing pair $p',q'$ in the ground minor
and contract interiors on $pp'$ and $qq'$. The two interiors
recover $p',q'$ using $p,q$, so are fresh. Modulo $I$ they are
also independent over $p',q'$ by reverse recovery. Thus the long
line survives and the corresponding endpoints become parallel.

Here and below one has at least $m^2 2^{-O(a')}$ choices of
the fresh pair and also of the two-point contraction at prescribed
endpoints. Use the independent pair tests for a maximizing pair,
and, with endpoints and $I$ prescribed, for a pair independent
over them giving at least the specified length after contraction.
The preceding argument supplies existence before requiring avoidance
of additional data. Avoiding any bounded list costs only
$O(m2^{a'})$ pairs by counting a first dependent entry, and the
threshold is a permitted integer. Single fresh points likewise
have $m2^{-O(a')}$ choices.

\topic{Changing a representative.}
A point used in one contraction may depend on auxiliary choices
that we need to avoid in another. We will give it a second
description using fresh points. To test agreement, first make the
two auxiliary lists jointly independent over the union of the
supports by the replacements below. Then test parallelism after
contracting both lists.

Modulo $I$, let $P_0$ be a support of bounded size, $V$ independent
over $P_0$ and $z$ a point spanned by $P_0,V$, nonloop modulo $V$.
We can replace $(V,z)$ by $(V',z')$, where $V'$ is fresh over
all data including $V,z$, $z'$ is spanned by $P_0,V'$ and nonloop
modulo $V'$, and $z,z'$ are parallel modulo $V,V'$. Take a basis
of $P_0$. In any rank, if $z$ is parallel to a basis point
modulo $V$, take that point and the empty fresh list. This
settles rank one. In rank two write the basis as $x,y$. We may
now suppose $z$ interior modulo $V$.

If $l<100$, take a fresh $t$ and move long lines onto $xt,yt$
in turn, with four fresh contractions $W$ in all. These lines
retain their lengths on contracting $V$ by independence over
$x,y,t,W$. Contracting $z$ identifies the two pencils. Each
retains $l$ distinct interiors and the common line has at most
$3l/2$ interiors. A coincident pair $w,w'$ therefore exists.
Before the last contraction it forms a circuit with $z$ since
the two lines meet only at $t$. Take $V'=(W,w)$, $z'=w'$.
Indeed $w$ recovers $t$ using $x$ modulo $W$, proving freshness,
and $w'$ lies in the span of $y,t$ there.

For $l\ge100$ take fresh $e,t$ and similarly obtain long lines
$xe,yt$ modulo $W$, spanning rank four. Select $l$ interiors
$e_i$ on the first and $l$ interiors $b_j$ on the second.
For each $i,j$ take an interior on $e_i b_j$. They are distinct
since joining lines with disjoint endpoint pairs span rank four,
and those with a common endpoint meet only there. Contract $e_h$
and discard row $h$. In column $j$ the remaining points are
interior on $xb_j$ by intersection of lines before contraction.
Different columns give different directions. Two entries in the
same column can coalesce for at most one $h$, since their line
meets $xe$ in at most one point. Averaging over $h$, the number
of coalescing pairs is at most $\binom l2$ for some choice.
Thus with $e'=e_h$ at least $l(l-1)/2$ directions in the plane
$xyt$ remain, all outside $xy$. These ranks persist on contracting
$V$ by freshness. Contracting $z$ projects the directions onto a
line with at most $L^+$ points. Since $l(l-1)/2> L^+$ two,
say $w,w'$, coalesce. As above they form a circuit with $z$.
Now take $V'=(W,e',w)$ and $z'=w'$. The first extra point
recovers $e$ using $x$ and the second recovers $t$ using $x,y$
modulo the preceding contractions. This proves freshness, and
$w'$ belongs to the required span.

For rank $r>2$ temporarily contract a basis point $y$. The
preceding parallel case ensures that $z$ is still a nonloop
modulo $V$ in this contraction, and $V$ remains independent over
the other basis points. Use induction on those points.
With its fresh list $V_1$ and point
$z_1$, undo the contraction of $y$. Modulo $I,V_1$ the point
$z_1$ is spanned by the basis, independent of $y$, and $V$ is
independent over $z_1,y$. Modulo $V$ the point $z$ lies in the
span of $z_1,y$. Apply rank two to this pair and concatenate the
fresh lists. Thus a replacement on rank $r$ uses at most $6r$
fresh points, irrespective of the lengths of earlier lists.

\topic{Joint ranks.}
Fix a large constant $h$, for example $100(s+1)$.
Take as points all codes $(P_0,V,z)$ as above with $I$ empty,
$|P_0|\le h$ and $|V|\le6h$, identifying parallel codes. Literal
nonloops are included. For a bounded list of codes replace them
in sequence, avoiding all original data and previous choices.
Read ranks of the new representatives after contracting all their
fresh lists. To check independence of choices compare two families
with a third chosen fresh over both. For each code, in the joint
contraction of one family and the third, the two replacements
are parallel. Indeed they are parallel after additionally
contracting the original $V$ by the replacement rule. That list
can be dropped since it is independent over its own support and
the two fresh lists, which together span both representatives.
All other fresh lists preserve the parallelism. The additional
family preserves the ranks in the first family by independence
over the supports and lists, and conversely. This proves agreement,
also on sublists. In particular parallelism is transitive, and the
joint ranks satisfy the matroid axioms on the bounded lists used.
The same argument allows existing representatives when their lists
are already jointly fresh over the relevant supports. A longer
temporary list fresh over a support can be shortened by replacement
before forming a code, with the same agreement test.

On a literal support $D_0$ of size at most $h$, use codes supported
there. Any point in its span in joint ranks can be represented
there by first realizing it fresh over both supports and then
replacing on $D_0$. To see agreement, the two realizations have
jointly fresh lists over both supports and are parallel after
their contraction. Similarly, after realizing a bounded collection
on $D_0$, any point spanned there after further fresh contractions
can be added by replacing on $D_0$ with the entire temporary list.
Every line therefore has a third point. Two distinct coplanar
lines $pq,tz$ meet as well. Take $t$ outside $pq$ and realize
the four points. If $z$ is already on $pq$ we are done. Otherwise
use replacement on $p,q$ with temporary list $(t)$ in this
realization. The resulting point on $pq$ becomes parallel to $z$
modulo $t$, so is on $tz$, and can be represented on $D_0$.
Uniqueness follows from the ranks.

For rank at least four the Veblen--Young theorem
\cite[Theorem~3.4]{CameronPPS} gives coordinates over a division
ring. The space is finite, so the division ring is finite and
therefore a field by Wedderburn's theorem~\cite{Wedderburn},
as in~\cite[Section~5.4]{Q}. Its projective ranks
agree with the joint ranks. Indeed a basis of $D_0$ generates by
lines, by projecting any further point from the last basis point
onto the others using the same replacement, then inducting. Line
generation always implies matroid span. Hence projective rank
minus matroid rank is nondecreasing on adjoining points and zero
on the whole space. Smaller supports can be extended to rank four
when needed. In comparing charts use the chart on the union of
the supports, keeping that union of size at most $h$. The preceding
recoding shows that each smaller flat occurs there in full.

All these comparisons use only bounded ranks. More explicitly
one may realize up to $10h$ codes at once, including their original
data and three families of replacements. For incidence and projection
one further replacement may start after these realizations and
recurse to depth $h$, with at most $6h$ new points and a bounded
number of extra endpoints at each rank-two step. The entire grid
uses only its two generating lines, the auxiliary choices and a
bounded number of its entries in any single rank test. Thus, for
example, $H=10^6(h+1)^3$ suffices including the temporary lists
and the counts below. No contraction takes all the entries of the
grid as arguments.

\topic{The number of directions.}
The field order $q_0$ is common to all bounded charts used,
by taking unions with a fixed independent four-point frame.
On a literal line $xy$, the construction for rank two applies
to every coded interior, taking a representative fresh over
the generating points and contractions of one fixed pair of
pencils or grid. These bounded lists span all the entries, so
freshness preserves their ranks in each individual test.
In the pencil case each interior
accounts for at least $l/2$ coincident pairs among the $l^2$
possibilities. In the grid case the $N\ge l(l-1)/2\ge 2L^+$
directions give at least $(N^2/L^+-N)/2\ge N^2/(4L^+)$
coincident pairs. A pair can account for only one interior.
Indeed in joint ranks after the common auxiliary contraction
its span meets $xy$ in at most one direction since it contains
a point off $xy$. Distinct coded interiors remain distinct under
that contraction, fresh over $x,y$. Thus $q_0\le 2+2L^+=2^{O(a')}$,
using the bounded row length of the original maximizing line.

Bounding the size of one line does not yet control the union of
the lines. Counting one line for each pair of literal points would
give a quadratic factor in $m$. We instead count the many ways
to describe a fixed interior by a bounded list of literal points
without having to specify its supporting line.

We count all directions on lines spanned by two literal points.
Fix one such interior and one support $x,y$. In the grid case
take $e,t$ and the two successive transfer lists in at least
$m^6 2^{-O(a')}$ ways. For each use the record $(W,e',w,w')$
of seven literal points above, choosing a coincidence for the
fixed interior. The interior belongs to the span of the record in
joint rank. Indeed its representative was chosen fresh over the
record and becomes spanned by $w,w'$ modulo $W,e'$.
With support fixed, the record recovers $e$ up to the row on
$W,x,e'$ and $t$ up to the row on $W,x,y,e',w$. Hence the
multiplicity per record is at most $2^{2a'}$. Each record spans
at most $2^{O(a')}$ directions by the projective rank bound,
so the $m^7$ possible records cover at most $m2^{O(a')}$
different interiors. For the pencil case use the six-point record
$(W,w,w')$ and $m^5 2^{-O(a')}$ choices of $t,W$, recovering
$t$ up to the row on $W,x,w$. The same bound follows.

\topic{Letters.}
Prescribe four independent literal directions, an interior on
the line of the first two, and an identification of their
projective three-space with the standard one over $\F_{q_0}$.
There are $q_0^{O(1)}$ identifications by the fundamental theorem
of projective geometry. They and the coordinates on bounded
extensions can be found in polynomial time in $m$ by the incidence
construction of \cite[Section 5.4]{Q}. Explicitly one may try images
of a vector basis of directions, the directions of the sums of
the first basis vector with each of the others, and the point
$[e_1+\lambda e_2]$ for a field generator $\lambda$. These generate
the coordinates by joins and intersections. In the affine plane
with origin $[e_1]$ and unit axes in directions $e_2,e_3$,
parallel projection along the line of slope $-1$ copies a scalar
between axes. Parallels to the axes form ordered pairs. Projection
along slope $-1$ adds their coordinates, and the line from the
origin through $(1,y)$ gives $(x,xy)$ on the vertical through
$x$. The same constructions with other axes give all affine
points by successive parallelograms and hence all points at
infinity. Check every incidence. The fields can be constructed
by enumerating monic polynomials and testing divisors.

The alphabet consists of zero and all nonzero vectors on every
occupied literal direction. Give each literal nonloop just the
nonzero vectors on its direction as occurrences. Thus zero is
available for the arithmetic without being repeated at every
index. Following~\cite[Section 5.6]{Q}, keep the pair
$([v],[e_i+v])$ for nonzero $v$, with the first of $e_1,e_2$
off the direction of $v$. In the direct sum of that direction and
the line of $e_i$, scale the second point so that its $e_i$-coefficient
is one. The remaining component is uniquely $v$.
On a bounded union of supports take
any coordinates extending the prescribed frame identification.
On overlaps the change is linear after a common scalar normalization,
fixing the frame vectors, since it fixes the entire frame space
projectively. Thus the letters and equality of sums are well
defined. Restrict scalars to the prime subfield. All required
identities are read in a common chart on the participating letters
and frame. Every two-letter difference has direction among those
just counted, unless zero. Each direction contains at most $2^{a'}$
literal points and at least $|U|-2^{a'}$ literal points survive.
Consequently $m2^{-O(a')}\le|A|\le |A-A|\le m2^{O(a')}$,
and the occurrence bounds follow. Choose $\kappa'$ sufficiently
small for \eqref{mk:letters}. All codes and charts have bounded
descriptions after the contraction. Enumerating them and their
incidences has polynomial cost in $m$ for fixed $s$, within the
cost of the local closure and the prescribed images.
\end{proof}

\subsection{The two spectral outputs}

We now work with a residual or a projector from either refinement.
In both cases a row has a description by at most two further
arguments over the one prescribed prefix $P$. No basis of a large
eigenspace has to be prescribed.

After contracting $P$, several columns outside $D(P)$ may
represent the same direction. We will show that two retained
columns with appreciable correlation must lie in one direction.
The task is then to form a single function for each surviving
direction without choosing a preferred column in it.

\begin{lemma}\label{mk:separate}
After additional tests of rule 3 we obtain either a submark of
width in $[a,u-a]$ at a cost of $O(u)$ further image bits, or
at least $m2^{-3a}$ distinct nonloop directions over $P$ carrying
rational functions $g_i$ on a common rational law of support at
most $m^6$. Each direction retains between one and $2^a$ literal
indices. The functions satisfy
\[
 \E g_i^2=1,\qquad |g_i|\le 2^{4a},\qquad
 0\le \E g_i g_j\le m^{-.01}\quad(i\ne j),\qquad
 \E g_i g_j g_k g_l\ge0 .
\]
Each outcome is specified by boundedly many row descriptions.
All the data in the second alternative are intrinsic over $P$.
\end{lemma}
\begin{proof}
For a residual with $N\le mJ$ rows retain columns of squared
Euclidean norm at least $T/(2m)$. For a projector of rank $R$
retain columns of squared norm at least $R/(2m)$. Either set is
nonempty, hence has size at least $m2^{-a}$ by rule 3 since the
domain excludes $D(P)$. In the projector case, the diagonal
entries are at most $Rm^{-.999}$. Indeed at most $m^{.999}$
violate this, so a unary test excludes every violation. Normalize
retained columns to norm one in uniform probability on the rows.
For the residual the squared amplitudes are at most $2mN/T$
since entries have modulus at most one. For the projector they
are at most $Rm^{.001}$ by Cauchy--Schwarz on its entries.
Both are at most $m^{.05}$ for large $m$.

For each fixed normalized column the squared correlations with
all retained columns sum to at most $2m/J$, using the operator
norm bound and the lower norm cutoff. For the projector use
$R\ge J$. Thus fewer than $m2^{-a}$ columns have absolute
correlation above $m^{-.005}$. A test with the fixed column
prescribed places all of them in its row over $P$. Consequently
distinct directions have absolute correlation at most $m^{-.005}$.
For exact rational processing round the \emph{unnormalized}
projector entries down to mesh $2^{-\lceil20u\rceil}$ before
normalizing. The Euclidean perturbation of each column is at most
$m^{-19}$ against norm at least $(2m)^{-1/2}$. Thus we can use
$m^{-.004}$ and $m^{.051}$ for the two bounds after rounding.

In each direction average $f\otimes f$ over the retained normalized
columns $f$ in it. The squared norm of the average is at least
$2^{-a}$ by nonnegative pair products and the class bound.
Normalize the averages, writing $h_i$ for the resulting columns.
There are $M\ge m2^{-2a}$ columns, each with squared amplitude
at most $m^{.162}$, and their distinct absolute correlations
are at most $2^a m^{-.008}\le m^{-.007}$. The row set has size
at most $m^3$. The squared entries are rational since the first
tensor squares removed the normalization radicals.

The amplitude bound so far is a fixed power of $m$. For the
tensor powers used below we need an exponent that can be made
small with $\kappa$. We change the row probabilities to give
greater weight to rows of large mean square and compensate by
rescaling the entries. First we handle entries large even relative
to their own row.

For each row $z$ put $A(z)=M^{-1}\sum_i h_i(z)^2$. The set
where $h_i(z)^2>2^{3a} A(z)$ has size at most $M2^{-3a}$.
If some such set has size at least $m^{.01}$, prescribe the row
and return the union of its retained classes. Otherwise set
these entries to zero in every row. The mean lost squared norm
is at most $m^{.01+.162}/M\le m^{-.8}$. Keep columns losing
at most $m^{-.3}$. At least $m2^{-3a}$ remain. Omitting zero
rows of $A$, let $r(z)$ be the least integral power of four at
least $A(z)$. Tilt the law by $r/\E r$, where $1\le\E r<4$,
and divide each column by $\sqrt r$ before normalizing. The
resulting functions have amplitude at most $2^{2a}$ by the
deletion threshold, and absolute correlations at most $m^{-.006}$
by Cauchy--Schwarz on the deleted entries. Their tensor squares
on two independent draws are rational, with all the stated
bounds. This construction used no selected row in the surviving
table of columns.
\end{proof}

\topic{The fourth product test.}
Pair correlations now control how many fourth positions can
complete a triple with large product mean. When fourth product
means are small on sets of rank at least three we can control the Gram
matrix of pairs in Lemma~\ref{mk:probe}, treating each two-point
flat separately.

Attach $g_i$ to each retained literal index of its direction,
using zero on other indices. Write
$M_{ij,kl}=\E g_i g_j g_k g_l$ on these literal indices.
Choose a fixed $0<\rho<.001$. At each ordered triple adjoin to
its row over $P$ every fourth entry with $M_{ij,kl}>m^{-\rho}$,
in all orders, allowing repetitions. Indeed, for $r$ distinct
directions so obtained, Cauchy--Schwarz against the fixed product
gives
\[
      r^2 m^{-2\rho}\le 2^{24a}(r+r^2m^{-.01}).
\]
There are at most $2^{25a}m^{2\rho}$ such directions for large
$m$, each with at most $2^a$ literal entries. At stability a
qualifying quadruple has rank at most three, and at rank three
is a circuit since no position can be a coloop.

Choose a fixed $\beta>0$ sufficiently small with
$3\cdot1000^2\beta<\rho$. In the absence of a rank-three product
above $m^{-\beta}$ take the functions $g_i^{\otimes r}$, once per
direction, for a fixed even $r$ with $r\beta>20$. Their Gram
norm is at most two by the row sum bound. In the Gram of unequal
products, at each pair all but at most $2^{2a}$ pairs have union
rank at least three. Indeed the others lie on its two-point flat.
The entries on the former are at most $m^{-20}$, and the latter
cost at most $2^{16ra}$ each. Thus Lemma~\ref{mk:probe} applies
with $w\ge u-3a$, $E=(16r+4)a$ and $C=12r$ on taking $\kappa$
small enough. Its subset gives a submark by taking the retained
literal members of each direction. Its width is in $[a,u-a]$
since $Q>3a$ and the class sizes are at most $2^a$. The row
images cost $O(u\log(u+2))$ bits in total after fixing $P$.

\topic{The high product case.}
For the other case we use the construction of
Proposition~\ref{gg:arithmetic} below. We detail why its
inputs hold on the present labels, where the rows need not be
graph rows. Use the contracted matroid on all $m$ literal indices
with rows $D_P$, retaining loops and parallel indices in counts.
An attained rank-three product above $m^{-\beta}$ gives at least
$m^{3-3\kappa}$ ordered circuits, by the three-variable test for
an independent triple admitting a fourth. Use all the additional
bounded extension predicates of Lemma~\ref{ar:extension} and the
construction following it, with $P$ held fixed. Their independent
witness lower bounds are $m^{1-\kappa}$ even when a shorter row
has a stricter threshold. All these tests allow the original
$P$ as one unordered argument set.

In the column argument use $g_i$ here as its product function
$a_i$ and the matrix $M$ just defined. It is positive semidefinite
on ordered pairs, nonnegative entrywise and symmetric in the four
indices. Every entry is at most $2^{16a}$ and its trace at most
$m^2 2^{16a}$. The latter suffices in place of the sharper binary
trace estimate. Explicitly, at a threshold $m^{-b_1}$, with
$B=1000$ and $Bb_1<\rho$, the degree bound is $m2^a$ by closure.
For the $h$ failing edges of any fixed pairing let $D$ agree with
$M$ there and vanish elsewhere. Then
\[
 h^2m^{-4b_1}\le\big(\operatorname{tr}(MD)\big)^2
           \le\operatorname{tr}(M)\operatorname{tr}(MD^2),
 \qquad
 \operatorname{tr}(MD^2)
        \le O(h m^{1-Bb_1}2^{O(a)}).
\]
Indeed at each failing edge one sums over at most $m2^a$ neighbors
at one end. At the other end either the entry costs at most
$m^{-Bb_1}$, the pair lies in the edge flat with at most $2^{2a}$
choices, or it is one of fewer than $m^{1-Bb_1}$ fresh common
pairs, by the same submodularity argument as in
Lemma~\ref{gg:pairing}. This gives $h\le m^{3-(B-4)b_1+O(\kappa)}$.
For $b_1=3\beta$ and $3B\beta$ the two estimates give the same
strengthened common pairs and exceptional count used in
\eqref{ar:star}--\eqref{ar:star2}. All fixed products of $a_i$
in those counts have amplitudes $m^{O(\kappa)}$. The ranks and
incidences leading to \eqref{ar:match} use just these counts,
bounded rows and the extension tests. In particular the
matching predicate of Lemma~\ref{ar:word} can be applied with
the entire history and two vertices fixed. Extra coordinates of
a vertex lie in the span of that history and its first entry.
Hence freshness of a varying first entry over these parameters
is precisely the independence used by rule 3 over the original
prefix with those arguments appended. The letters and addresses
of Proposition~\ref{gg:arithmetic} are consequently occurrences on
the original indices. This construction, followed by
Lemma~\ref{ar:prime}, gives either a submark of width in $[a,u-a]$
or the data of \eqref{mk:letters} for any required fixed radius
and accuracy. Choose $\beta$ sufficiently small for that accuracy
and then $\kappa$ sufficiently small for all preceding estimates.
Every choice here uses only boundedly many actual indices or a
position in a polynomial list over the fixed prefix.

\subsection{Returning from the arithmetic table}

Both routes to arithmetic have now led to \eqref{mk:letters}
unless a submark was found earlier. The relation between indices
and letters can be many-to-many. As the alphabet changes we keep
the occurrences, so that a concentration at one address can itself
give a submark. If the construction reaches a vector space, the
name of an index will use all its surviving addresses.

\begin{proposition}[Local search]\label{mk:search}
For sufficiently small fixed $\kappa$ the auxiliary tests just
specified have the insertion and intermediate exit bounds of the
main closure. At a stable small table a triangle or either spectral
matrix yields one of the following.
\begin{enumerate}
\item A submark of width in $[a,u-a]$.
\item A family of names on a subset of width at least $a$, with
classes of width at most $u/2$. Movement of the classes is given by
one linear action of natural width at most $(1+\alpha/10)u$ for
any fixed $\alpha>0$ specified in advance.
\end{enumerate}
Here a family of names is a partition into classes with distinct
names. The movement prescribed by a name concerns the whole class,
whose members still have to be compared.
The logarithm of the number of trials including prefix images is
$O((g+L)u)$. For every true map some trial transports the selected
subset, classes and names by that map and an allowed lift.
The trial supplies the full comparison on the occupied names with
both self tables subject to Hypothesis~\ref{mk:operations}\textup{(a)}.
The work is $2^{O(dL)}$ in the same cost model, without a recursive
call to marked comparison.
\end{proposition}
\begin{proof}
Only the return from \eqref{mk:letters} and the bookkeeping
remain. Use Proposition~\ref{ar:step} below, with its fixed radius
and constants. In the terminating case we need the more precise
bound
\begin{equation}\label{mk:sharp}
                 \log|V|\le \log|A|+C_3 K,\qquad
              K=\log(|A-A|/|A|),
\end{equation}
for the space $V$ giving the names. Indeed if $\log q>4K$ use
$2A$, of size at most $2^{2K}|A|$. Otherwise in the bounded $K$
case the covering proof there gives a space of size at most
$q^R|2A|$ with $R$ absolute, so $C_3=4R+2$ suffices.

The trial budget allows one translation at each change. For $B,C,Y$ in
Proposition~\ref{ar:step} take a shift $z\in A-B$ retaining the
occurrences $(i,x)$ for which $x-z\in B$. Some shift retains at
least the fraction $|B|/|A-B|\ge2^{-C_2K}$ by averaging. Keep
such a shift and put $b=x-z$. In the renewal case use $\phi(b)$
as the next address, retaining multiplicities. At the first
address carrying more than $m^\theta$ distinct indices,
$\theta=10^{-5}$, return those indices. There are at most
$m^{.01+\theta}$ by the preceding cap and the fiber bound.

To check the size hypotheses throughout, the sum of the successive
$K$'s is at most $2\epsilon u$ by geometric decay. Choose $\epsilon$
small enough that at least $m^{1-\theta/4}$ occurrences survive,
including a shift at a pending exit. There are at most $m^\epsilon$
occurrences per original index, so before any heavy address the
alphabet has at least $m^{1-\theta/4-\epsilon-\theta}\ge m^{1-2\theta}$
members. Its size is at most $m^{1+(1+2C_2)\epsilon}$ by
$|A'|\le|Y|$, and $|Y-C|\le m^{1+\theta}$, decreasing $\epsilon$
if necessary. These estimates justify each application inductively.

At an exit $E\subseteq Y$ try $w\in Y-C$ and take the indices
with $b+w\in E$. Some shift retains at least
$m^{1-\theta/4}|E|/|Y-C|$ occurrences, hence at least $m^{.009}$
distinct indices. At most $m^\theta|E|\le m^{.991}$ indices
occur by cancellation. In the terminal case prescribe an occupied
origin. Give each surviving index the \emph{set} of the resulting
vector names at its occurrences. There are at least $m^{.999}$
such indices, and each equal-name class has size at most $m^\theta$
since it shares a nonempty address. By \eqref{mk:sharp} the log
space size is at most
\[
                \big(1+(1+2C_2+C_3)\epsilon\big)u
                     \le (1+\alpha/10)u .
\]
With arbitrary bases on both sides use the full general linear
group over the prime field. Transport of the origin gives a linear
lift. Use Hypothesis~\ref{mk:operations}\textup{(a)} on the occupied
sets of vectors and their multiplicities, including both self
comparisons. For a prescribed pair of names impose the additional
match in this comparison, giving the entire corresponding coset.
No separation of members inside a class has been assumed. In the
relative tagged calculation $u\le u_*$ since there are at most as
many slots as original columns. This proves the individual degree
bound there. The tag stays fixed, the known old action suffices,
and the arithmetic and row prescriptions introduce no extra
permutation group acting on outcomes.

There are $O(\log(u+2))$ changes since renewal stops at bounded
$K$. Each shift, origin and exit has polynomially many choices in
$m$. Together with the row choices and the contractions these cost
$O((g+L)u)$ bits. All choices may be made on one side, trying
every corresponding image on the other and testing the stated
conditions. The proofs by averaging need only existence on the
source. Every construction from prescribed data commutes with
transport, so each true map occurs on some trial.

Finally the main table uses only the one unordered prefix with
boundedly many further distinguished positions per predicate.
At any destination there are $(s_0+2)^{O(1)}$ placements. The
additional fourth-product insertions per placement are bounded
by $2^{26a}m^{2\rho}$, and independent extension tests are
instances of rule 3. Their total fits the allowed $m^{1/2}$
by taking the terminal constant large. At earlier passes omit
a test with undefined data or a failed size bound, using the
same criterion on both sides. An intermediate exit here is given
by its test and positions on the actual $t$ arguments, including
their images, in $O((t+1)u)$ bits. The separate closure on $U$
takes place only after the main table stabilizes. Its exits are
submarks with the full trial allowance.

All main passes and fixed arity calculations cost
$m^{O(g+1)}2^{O(d)}$ apart from the operations on attained actions.
For the real algebraic tests above one can use ordinary polynomial
time univariate real root isolation and sign determination. In
particular the comparisons of field expressions can use signs of
polynomials at the isolated root after clearing denominators.
No composite field from successive refinements is needed. For
example, use column minors for the basis and a ratio of determinants
for each projector entry. After clearing a common denominator
these are polynomial expressions of polynomial degree and coefficient
bit length, evaluable also by interpolation at integers. Test
against dyadic grid points by sign determination.
Only the rounded projector is used in the tensor calculations.
The subsequent scans and trials take $2^{O(d+(g+L)u)}$ work
besides the completed comparisons. This is $2^{O(dL)}$ since
$gu=O(v)$ and $u,v=O(d)$. In the tagged case the same argument
uses the relative prices of the operations on attained actions.
\end{proof}

\subsection{Returning the transporter}
\label{mk:return}

\begin{proof}[Proof of Theorem~\ref{mk:comparison}]
An empty mark needs only the old comparison.  For words we have
given the short comparison and the preliminary changes.  For
generated systems with $u\le KL$, choose original marked orbits
greedily until they generate the required closure.  Each choice
increases log weight by at least $\log(1+\gamma)$, so the list has
length $O(v+1)$.  Try the images of these \emph{original orbits}, at
cost $O((v+1)L)$ bits.  When a listed orbit is reached it is
contained in one current orbit or already acquired.  Its prescribed
image determines which on the other side.  In the former case use
Hypothesis~\ref{mk:operations}\textup{(c)}, imposing the match of
the original subset within it.  In the latter impose that match
directly.  Any trials for roots of a single orbit are merged locally
before processing another.  The same procedure works on any prescribed
list, so an initially large row of the generated case needs only
the images of its arguments.  Its gain is at least the gain of the
row itself.

At larger widths use the tables above.  By Lemma~\ref{mk:doubling}
we either encounter an earlier exit or reach a triangle or a varying
color.  The latter gives names, an empty-prefix partition, or a
matrix.  For the triangle and matrix use Proposition~\ref{mk:search}.
Each exit is treated as follows.

\topic{A submark.}
After the trial determines its image, compare the entire submark
recursively over the old data.  In the generated case this includes
its closure.  Merge all internal trials, and use the resulting
transporter as the old action for the remainder.  For words refresh
the slot tables by retaining the common old restrictions and imposing
the new marginals.  For generated systems use the new orbits
described after \eqref{mk:gain}.  A prescription on an argument
outside the attained subset can be kept as a tag for later testing.
No partial solution is presumed to extend.

\topic{A family of names.}
Compute the complete comparisons at prescribed pairs of original
classes, including both self tables.  For words these are free calls
on the constituent slots over the actual measured data, before adding movement of the new names.  For
generated systems these are calls on the systems generated by the
orbits of the given name.  Take preimages in the permitted movement
of the names and use Hypothesis~\ref{mk:operations} to impose the
joint comparison over a single base.  If a further refinement of a
class is used, impose the match of a refined part in the original
answer \emph{before} restricting to the part.  Every map so obtained
extends on that part's own generated system by restriction.  It need
not include all isolated maps of the part.  Every true global map
survives.  The joint operation tests all equalities on common
members and all remaining relations.  Continue with the whole
acquired subset, just as for a submark.

For completeness, all recursive size estimates can be made on the
source even if the target is malformed.  Check target cardinalities
and trial bounds before use, and perform recursive comparisons on
source pairs and from source to target.  If a required target class
has no source mate, reject that trial.  Otherwise choose an arrow
from a source mate to each target class.  Composing the inverse of
one such arrow, the appropriate source table and the other arrow
gives the entire target table, by closure under composition and
inverse.  The same argument gives the needed homogeneous answers,
always keeping the old coordinates.  Thus no independent recursion
on an unverified target gain is required.

At the end of a trial test every outstanding prescription and the
original relations on actual members, using the attained action.
The trial conditions are necessary along the trial of any true map.
Forgetting the temporary data gives only legal maps.  Conversely
each legal map has survived on some trial.  To merge, choose one
successful representative $f$, include the homogeneous generators
of every success on the source, and for each successful representative
$h$ include $f^{-1}h$.  All these are automorphisms of the problem
at entry and together with $f$ they contain every answer, as in
\eqref{eq:merge}.  Reconstruct
the action on these data after each full return.  In particular the
internal choices that produced a table are absent when it is used
later.

It remains to account for the work done before each merge. The
potential below has two distinct uses. The terms involving $v$
account for choices when information is acquired, and the terms
depending on $u$ alone also allow many small preparations even when
the remaining gain hardly changes.

\topic{Counting trials.}
We bound the logarithm of the number of locations in the recursive
calculation.  The work of a completed preparation and that of its
continuation are added.  Thus a path goes into one preparation or
into the continuation.  Its potential, up to a sufficiently large
constant factor, is
\begin{equation}\label{mk:potential}
     L(v+1)+v\log(u+2)+uL+d\log(u+2).
\end{equation}
Use $u=0$ for an empty mark.  Both $u$ and $v$ are nonincreasing
on every path, by \eqref{mk:gain}, restriction and conditioning.
In particular replacing components by slots leaves the joint word
unchanged.  The initial potential is $O(dL)$.

An intermediate exit at $t$ arguments has width and loss of width
both at least $w_t$.  Its trial needs $O((t+1)u)$ bits.  A descent
from $u$ to at most $(1-c')u$, for fixed $c'>0$, decreases the two
middle terms by $\Omega(v+uL)$, enough for $O((g+L)u)$ bits since
$gu=O(v)$.  This pays for entering the child.  On continuing after
the completed comparison, $L$ times the acquired gain pays the same
charge for $t\ge2$ by Lemma~\ref{mk:doubling}.  For $t=0,1$ the
charge is only $O(u)$ and the weaker gain suffices.  Direct absorption
of a large initial row uses just the continuation estimate.  A
single high entropy slot costs $O(u)$ against gain at least $\eta$.

The two outputs in Proposition~\ref{mk:search} and the tiny parts at
a prefix satisfy the same estimates with charge $O((g+L)u)$,
since each recursive class has width at most $u/2$ and the whole
selected subset has gain $\Omega(gu)$.  For a smallest part of the
empty-prefix partition the charge is $\lceil\log b_0\rceil$.  On
entering the part it is paid by the loss of at least $\log b_0$ in
width.  On continuing, the part has width at least $u-a$, so the
gain suffices.  At every naming step any retained extra linear
weight $O(u)$ is bounded by a constant times the decrease in $u+v$
on either path.  Thus the total such weight is $O(d)$, as required
in Hypothesis~\ref{mk:operations}.

It remains to count preparations and paths with no image choices.
For a single trial there are at most $2^{O(d)}$ recursive preparations
of width at most $u/2$.  They comprise the two self tables and cross
table on original names, the component and root choices and the
successive layers of small classes.  All further operations on their
answers are local.  The last term in \eqref{mk:potential} pays this
multiplicity on a descent into any one of them.  A deterministic
change with one large continuation cannot multiply the cost by this
factor on that continuation.  More explicitly the slot or orbit count
strictly decreases along every recursive edge, so a path has length
at most $2^{O(d)}$.  Record the depths and local indices of descents
to preparations of at most half the width.  There are $O(\log(d+2))$
such descents before termination, costing $O(dL)$ bits in all.
At a paid choice an extra bit for child or continuation is absorbed
by its charge.  A final failed trial costs at most $O(dL)$ further
bits by the same source bounds, and a final depth costs $O(d)$.
This encodes all locations within $O(dL)$ bits, including those
reached by unsuccessful trials.

Finally the rows at a scale and their updates use $2^{O(gu+d)}$
elementary work apart from the specified local searches and group
operations.  Indeed all long lists use only the $m$ marked indices,
and the explicit word list or generated system is scanned at polynomial
cost per test.  Each location, including completed local operations,
therefore costs at most $2^{O(dL)}$.  Multiplication by the location
count proves the assertion.
\end{proof}

\addtocontents{toc}{\protect\newpage}
\section{The two denser ranges}\label{sec:graphs}

Our goal is to use the word comparison of
Theorem~\ref{mk:comparison} on a graph. In the first range the
adjacency bits themselves serve as letters. In the second range
we have to construct scores for the columns. We will compare
only some of the columns by their scores, keeping enough of the
original adjacency data to recover the action on all vertices.

Write $X$ for the adjacency matrix, $p=k/n\le1/2$ for the density and
$\ell=\log(1/p)$.  Here $\ell\le d/L$.  Put
\[
       G_{vi}=g_i(v)=(X_{vi}-p)/\sqrt{p(1-p)}.
\]
We normalize inner products by uniform probability.  A calculation
on a subset of the columns still uses \emph{all} the rows.

\begin{lemma}\label{gg:coherence}
In a primitive strongly regular graph in this range the absolute
inner products of distinct standardized columns, and likewise of rows,
are at most $\nu=2^{-\gamma d}$ for an absolute $\gamma>0$.
\end{lemma}
\begin{proof}
By~\eqref{eq:norm} the two restricted eigenvalues are $O(n^{3/4})$.
Their sum is $\lambda-\mu$, so the two off-diagonal
entries of $X^2$ differ by $O(n^{3/4})$. Their weighted mean is
$k(k-1)/(n-1)$. Subtracting $k^2/n$ and dividing by $k(1-p)$ proves
the assertion since $k=n^{1-o(1)}$. Symmetry gives the row assertion.
\end{proof}

For $\ell\le\lceil\sqrt{dL}\rceil$ apply Theorem~\ref{mk:comparison}(i) to single
columns with empty prior data and the empirical law of the rows.
The singleton tests match binary letters of the same frequency.
On the returned column action impose $X$ on ordered pairs by
Hypothesis~\ref{mk:operations}(a). This enforces the same map on rows and
columns. Every graph map transported the empirical law to begin with.

The estimate on inner products holds throughout both ranges.
The bound on $\ell$ in Theorem~\ref{mk:comparison}(i) need
no longer hold in the second range. Why not use the standardized
columns as scores in part~(ii)? Each has variance one but its
mean absolute value is only $2\sqrt{p(1-p)}$. We need scores
whose mean absolute values stay bounded away from zero.

Assume henceforth that $\lceil\sqrt{dL}\rceil<\ell\le d/L$. We construct a list
of subsets which every isomorphism carries to the corresponding list
with multiplicities. One subset will be part of the name of a row
in a new empirical law. Consequently the logarithm of the
\emph{number} of subsets must be $O(d)$ even though we can afford
$O(dL)$ bits of search.

There are two ways a set of columns can serve our purpose.
If its log size is comparable to $\ell$ in the range specified
below, we will thin it until we expect to see a constant number
of neighbors in it (Lemma~\ref{gg:tune}). A much larger set will
also do if we can control the contribution of four distinct
columns to a fourth moment (Lemma~\ref{gg:cross}).
At a stable node, a large fourth product of rank three leads
us to arithmetic. In its absence we first descend if there is
a flat on two independent positions containing at least $p^{-200}$
members. Only after excluding that possibility do we use the
moment estimate.

\subsection{A search on actual columns}
Let $W$ be a current set of $m=2^u$ columns, initially any prescribed
set of size at least $n/2$. Stop with $W$ if
$200\ell\le u\le C_1\ell$, for a sufficiently large absolute constant
$C_1$. Otherwise we either descend to a subset of width between
$200\ell$ and $(1-c)u$ for some fixed $c>0$, or finish at this node.
A descent uses $O(u)$ bits. Choices of actual vertices outside $W$
are made only at the end of a path.

Fix a large constant arity $s$ and a small constant $\kappa>0$.
Call a set small if it has at most $m^\kappa$ members and large if
it has at least $m^{1-\kappa}$. An intermediate set gives a descent.
Start with $F(P)=P$ for all $P\subseteq W$ of size at most $s$.

The row $F(P)$ confines the images of its columns to the
corresponding small set once the image of $P$ is known. To see the
purpose of the first rule, read the dependency in reverse. If many
choices of $x$ force $y$ over $P$, put $y$ in the row of $P$
itself. If few do, record those choices over $P$ and $y$.
The intermediate case already gives the desired descent.

Use the preceding table for every insertion in a pass.
\begin{enumerate}
\item Adjoin to $F(P)$ each immediate subrow and each $F(P\cup\{x\})$
for $x\in F(P)$ when the arity permits. Test
$\{x:y\in F(P\cup\{x\})\}$ whenever $|P|<s$. If large, insert $y$
in $F(P)$. If small, insert the test set in $F(P\cup\{y\})$.
\item For ordered tuples of length three and four insert the last
position in the row of its predecessors whenever
$|\mathbb E\prod_j g_{i_j}|>m^{-\tau}$, in all orders.
\item For a fixed predicate on a bounded tuple use the tree of its
satisfying tuples. At each prefix test the set of possible next
positions. Insert a small set in the row of the prefix. In particular
use the predicate on independent triples that a fourth position exists
with $|\Gamma(i,j,k,l)|^2>m^{-\beta}$, where
$\Gamma(i,j,k,l)=\mathbb E g_i g_j g_k g_l$ and $0<\beta<\tau$.
Independence means that each successive entry lies outside the row
of its predecessors.
\end{enumerate}
Test updated rows as well. At the first pass giving a descent take
all its intermediate outputs. Take $2\tau<\gamma/2$ with $\tau$ small,
$\beta$ sufficiently small after $\tau$, $\kappa$ sufficiently small
after $\beta$ and the fixed arities, and $C_1$ large last.

No small row jumps to large. The first rule contributes
$O_s(m^{2\kappa})$, counting large traces by summing the sizes of
$F(P\cup\{x\})$ over $x$. For the second rule sign the $N$ eligible
last columns to make their correlations with the fixed product positive.
Cauchy--Schwarz gives
\[
 N^2 m^{-2\tau}\le p^{-3}(N+N^2\nu),\qquad N\le 2p^{-3}m^{2\tau}.
\]
There are boundedly many orderings per destination, and the third rule
adds $O_s(m^\kappa)$ entries for a fixed list of predicates. Rescanning
to stability takes polynomial time in $m,n$ for polynomial time
predicates since there are $m^{O(1)}$ possible insertions. At stability
monotonicity, redundancy and exchange hold within the tested arities.

For exchange, if $y\in F(P\cup\{x\})\setminus F(P)$ the trace must
be small. Thus $x\in F(P\cup\{y\})$. On any restriction to at most
$s$ elements these rules give a matroid closure by intersecting rows
with the restriction.

If the high fourth product of the third rule occurs on a tuple of
rank at least three, the second rule places every entry in the
closure of the others. Hence the tuple is a four-element circuit of
rank three. There are then at least $m^{3-3\kappa}$ ordered independent
triples admitting such a completion. Indeed each nonempty next-position
set in the predicate tree is large, since a small one would contradict
independence. On all ordered pairs the matrix
$M_{ij,kl}=\Gamma(i,j,k,l)^2$ is nonnegative and positive semidefinite,
being the Gram matrix of $(g_i g_j)^{\otimes2}$.

Why pass from columns to pairs? Regard a large entry of $M$
as an edge between two pairs. For the geometric construction we
need a third pair joined to both, raising the rank from three
to four. The trace argument counts edges for which we cannot
do this often enough.

\begin{lemma}\label{gg:pairing}
Put $B=1000$ and take $a\ge\beta$ with $Ba<2\tau$. Among rank-three
tuples with $M_{I,K}>m^{-a}$, all but
$O(m^{3-(B-4)a+O(\kappa)}p^{-6})$ have, in every pairing into $I,K$,
at least $m^{1-Ba}$ pairs $J$ such that
\[
 M_{I,J},M_{K,J}>m^{-Ba},\quad
 r(I,J)=r(K,J)=3,\quad r(I,J,K)=4 ,
\]
where $r$ denotes rank.
\end{lemma}
\begin{proof}
A failing edge can still have a large weight. We keep this
weight when counting triangles with two failing edges. The
third edge carries its weight in $M$ regardless of whether it
fails. This lets us use the positive semidefiniteness of $M$.

Fix a pairing and let $D$ be $M$ restricted to the symmetric set of
$h$ failing ordered edges and zero elsewhere. Trace Cauchy--Schwarz gives
\[
 h^2m^{-4a}\le(\operatorname{tr}MD)^2
          \le\operatorname{tr}(M)\operatorname{tr}(MD^2).
\]
For a fixed edge $I,K$ in $D$ there are at most $m^{1+\kappa}$ possible
$J$ with $D_{J,K}\ne0$ by the second rule. Those with $M_{I,J}\le m^{-Ba}$
contribute at most $m^{1+\kappa-Ba}p^{-2}$ to the sum of
$M_{I,J}D_{J,K}$. Otherwise $r(I,J)\le3$. If this rank is two, or
the total rank is at most three, $J$ lies in the flat of $I,K$ and
there are at most $m^{2\kappa}$ choices. Otherwise submodularity at
$J$ bounds total rank by four, so fewer than $m^{1-Ba}$ choices remain.
Each entry of $M$ is at most $p^{-2}$ by Cauchy--Schwarz and
$|g_i|\le p^{-1/2}$. For the trace one has the sharper bound $\operatorname{tr} M=O(m^2)$.
Indeed for $i\ne j$, the binary identity
$g_i^2=1+(1-2p)g_i/\sqrt{p(1-p)}$ gives
$\E g_i^2g_j^2=1+O(\nu/p)$. The other $m$ terms in the trace
contribute at most $mp^{-2}=o(m^2)$. Thus
$\operatorname{tr}(MD^2)=O(h m^{1+\kappa-Ba}p^{-6})$.
Divide by $h$ when positive and sum over the three pairings.
\end{proof}

We keep the original supply of at least $m^{3-3\kappa}$ ordered
circuits at threshold $\beta$. To orient a segment we will also
need common pairs whose two adjacent edges admit common pairs in
turn. We apply Lemma~\ref{gg:pairing} twice for this purpose in
the construction leading to Proposition~\ref{gg:arithmetic}.

\subsection{The rank-three input and the cost of changing alphabets}

An arithmetic table of radius $s_0$ gives equality of sums of at most
$s_0$ letters over a prime field, with scalar multiplication, zero and
cancellation. The usual vector identities are required whenever all
expressions used fit the radius. Letters are distinct values and
closed under scalars. In particular a difference set counts distinct
values. No embedding of the whole table in a vector space is presumed.

In this construction an exit on the arithmetic side can be
a set of \emph{values}. To resume the search we need a set of
\emph{columns}. After Proposition~\ref{gg:arithmetic} we show
how to make this passage while keeping the addresses of our
choices short.

\subsection{Reducing doubling in a bounded table}

We first show how to use a prime field table with many addresses
and small doubling. We then construct such a table, working back
through signed sums to the original column matroid. The radius
required below is an absolute constant. It can be very large.

Here is the order in which the algorithm uses these results.
Unless we obtain a restriction along the way, we assign addresses
to columns using segments between triples of witnesses.
Lemma~\ref{ar:word} provides the test for equality of signed
sums of segments. Lemma~\ref{ar:prime} supplies the prime field.
The resulting table, obtained in Proposition~\ref{gg:arithmetic},
is the input of Proposition~\ref{ar:step} below. We apply this last
proposition repeatedly until we obtain linear names or a restriction.

\begin{proposition}\label{ar:step}
Put $\theta=10^{-5}$. There are absolute constants $K_*,C_2$ and
a fixed radius $s_0$ with the following property. Suppose that the
current arithmetic table has this radius, $m^{1-2\theta}\le|A|\le
m^{1+\theta/2}$, and $K=\log(|A-A|/|A|)\le\epsilon u$, for sufficiently
small absolute $\epsilon>0$. The new objects are intrinsic up to
choice of basis, and the operations take polynomial time in $m$.
\begin{enumerate}
\item If $K\le K_*$ or $\log q>4K$, use just one part comprising all
letters. For each specified origin in this part we obtain distinct
names in a vector space over $\F_q$ of log size at most
$\log |A|+C_3 K$ for an absolute $C_3$. Transport respecting
the origin acts linearly.
\item Otherwise we construct a scalar closed set $B$ of bounded words
containing zero. For $C=B-B$ and $Y=10C$ we have
\[
 |B|/|A-B|\ge2^{-C_2K},\qquad |Y|,\ |Y-C|\le|A|2^{C_2K}.
\]
We obtain either a nonempty list of $E\subseteq Y$ of sizes between
$m^{.01}$ and $m^{.99}$ or a surjection $\phi:C\to A'$ onto the
alphabet of another table of the \emph{same} radius and field, with
\[
 \max_a|\phi^{-1}(a)|\le m^{.01},\qquad
 \phi(b-b')=\phi(b)-\phi(b')\quad(b,b'\in B),\qquad K'\le .03K.
\]
There are no parameters to be matched in passing to the new table.
\end{enumerate}
\end{proposition}

The quantity that decreases is $K$, the logarithm of the
doubling ratio. The alphabet itself can grow. The estimates
in part~2 will let us bound both the cumulative growth and the
loss of occurrences on the lists by summing the successive values of
$K$. It is equally important that the radius stay fixed.
If we lost part of it at each step, the initial radius might
have to depend on $m$.

\topic{Short sumsets.}
Write $iU$ for all sums of $i$ elements, with $0U=\{0\}$.
For finite nonempty sets within the radius we use
\[
 |U-W||V|\le |U-V||V-W|,\qquad
 |iU-jU|\le |U|(|U-U|/|U|)^{i+j}.
\]
Choose one representation of each difference in $U-W$ and split
at every $v\in V$ to get the first inequality by injection. For
the second, in Petridis's argument take $\varnothing\ne D\subseteq U$
minimizing $c=|D-U|/|D|$. Then $|D-U+T|\le c|D+T|$. Indeed add
the translates indexed by $T$ in any order. If $D_0\subseteq D$
consists of points whose translates have already occurred, the new
contributions are at most $|D-U|-|D_0-U|$ on the left and exactly
$|D|-|D_0|$ inside the cardinality on the right. The defining
minimum thus bounds the former increment by $c$ times the latter.
Hence $|D-iU|\le c^i|D|$. Apply the first inequality through $D$.
These proofs use cancellation and substitution on bounded words only.

\topic{Two terminal cases.}
If $\log q>4K$ and $x\in3A\setminus2A$, the $q$ translates
$A+\lambda x$ are disjoint, since a collision with distinct
coefficients puts a nonzero multiple of $x$ in $A-A=2A$. This
contradicts $|4A|\le2^{4K}|A|$. So $2A=3A=4A$ is a space.
For $K\le K_*$ let $R=\lceil2^{4K_*}\rceil$. Choose a maximal
$D\subseteq3A$ with $d+A$, $d\in D$, disjoint. Then
$|D|\le R$, $3A\subseteq D+2A$, and $4A\subseteq2D+2A$.
The sums of one scalar multiple per member of $D$ form a space
$V\subseteq3RA$, and $V+2A$ is closed under addition and scalars.
All verifications fit radius $20(R+1)$. Thus this last space equals
$(3R+2)A$, intrinsically, since it contains $A$ and all its sums
through this length. Its size is at most $q^R|2A|$. We have
$q\le|A|$ from the multiples of a nonzero letter. Use the first
construction whenever $\log q>4K$. In the other case $q^R\le
2^{4RK}$, so $C_3=4R+2$ works in both cases by the bound on $2A$.
The maximal family is used only in the proof of closure. In either case
subtract the specified origin and present the space in any basis,
found by enumerating spans. The actions preserve the full space
tables and hence are linear. The prime field identification is unique.

\topic{An entropy search.}
We next prove the estimate which will give $B$. For laws on short
words use independent copies in
\[
 d(X,Y)=H(X-Y)-\tfrac12(H(X)+H(Y)),\qquad
 D(X,Y)=\E_{\gamma\in\F_q^\times}d(X,\gamma Y),\qquad
 k(X)=d(X,X).
\]
These are nonnegative by conditioning. Both distances satisfy the
triangle inequality. Indeed for independent $U,V,W$, the pair
$(U-V,V-W)$ determines $U-W$ and retains entropy $H(V)$ even
given $U,W$. Average the resulting inequality over independent
scalings to obtain the second triangle. The angular average $D$ is
invariant under translation or nonzero scaling of either argument,
by cancellation and reindexing the multiplier. In particular
$k(X)\le2D(X,X)$ by taking a scaled intermediate copy in the
triangle for $d$ and averaging.

We use entropy here to find an alphabet with smaller doubling.
For a uniform letter $X$ of $A$, the support bound on the
difference of two independent copies gives $k(X)\le K$.
Going back to sets takes work, since a distribution of small
entropy can have many rare values. We first improve the
entropy estimate for a law that need no longer be uniform.
Lemma~\ref{ar:set} will then turn the estimate back into one on
cardinalities.

\begin{lemma}\label{ar:entropy}
For the uniform law $\mu$ on $A$ and any fixed $\eta>0$, one can
intrinsically list laws on words of bounded length, one of which
satisfies
\[
 k(X)\le\eta K,\qquad d(X,\mu)\le2^{63}K.
\]
The length, radius and polynomial time exponent here can depend
on $\eta$.
\end{lemma}
\begin{proof}
For a reference law $\rho$ put $\tau(X)=D(X,\rho)$ and use
$b=2^{60}$, $\omega=2^{-1024}$. We show how to list successors of
a pair $X,Y$ with $D(X,Y)>0$, one decreasing
$\tau(X)+\tau(Y)+bD(X,Y)$ by more than $b\omega D(X,Y)$.
We adapt the shear and projection argument of Correia~\cite{Correia}
using a finite grid and random coefficients. All entropies, mutual
informations and distances in the successor argument are divided by
the original $D(X,Y)$. Write
$h=(H(X)+H(Y))/2$, $T=(\tau(X)+\tau(Y))/2$ in these units.

All pairs compared below are included in the list, for every
public coefficient choice and every conditioning value of positive
probability. Suppose none gives the decrease. For each such pair of
conditional laws $U,V$ with $\E(\tau(U)+\tau(V))/2\le T+e$ we have
\begin{equation}\label{ar:trial}
 \E D(U,V)\ge 1-2e/b-\omega .
\end{equation}

Revealing data changes the expected penalty $\tau$ by at most half
the information revealed, in either direction. Indeed the change
is half that information minus the information carried by the
independently noised difference, which lies between zero and the
original information. Adding independent noise changes the penalty
by at most half the entropy increase, by revealing the noise and
using translation invariance. These rules hold conditionally as well.

The contradiction will compare two ways of estimating the
entropy of a sum. Inequality~\eqref{ar:trial} forces a gain
close to one in the chosen units whenever we combine two
suitable independent laws with a random relative coefficient.
To get this gain repeatedly we will construct pairs that are
independent after conditioning and keep track of the cost of
the conditioning.

Use $n_0\le2^{402}$ independent columns of two independent samples
$X_i,Y_i$ of the given laws, with predetermined interchanges allowed.
For nonzero coefficients form
\[
 U=\sum a_i X_i,\quad V=\sum b_iY_i,\quad
 Q_i=a_iX_i+\gamma b_iY_i,\quad W=U+\gamma V ,
\]
where $\gamma$ is fresh uniform nonzero. Public coefficients are
always conditioned upon in entropies, with the resulting quantities
averaged. Put $t=(H(U)+H(V))/2-h$ and $\delta=H(W)-h-t$.
Then
\begin{equation}\label{ar:columns}
 1-t/b-\omega\le\delta,\qquad
 \delta+I(U,V;(Q_i)_i\mid W)\le1+t/b+n_0\omega .
\end{equation}
Indeed compare $U,V$ by~\eqref{ar:trial} before introducing
$\gamma$. Starting from any column, the mean penalty increases by
at most $t/2$. For the other bound reveal $U,V$ and the columns
successively. Let $C_i$ denote the totals and columns before $i$.
The two entries of column $i$ are conditionally independent since
the two histories are separate. For $i<n_0$ the sum of the losses
$h-(H(X_i\mid C_i)+H(Y_i\mid C_i))/2$ is $t$ by recovery of
the last column. Comparing these conditional pairs with the fresh
multiplier gives
\begin{align*}
 (n_0-1)(h+1-\omega)-t-t/b
 &\le\sum_{i<n_0} H(Q_i\mid C_i)
 \le H((Q_i)_i\mid U,V)\\
 &=n_0(h+1)-H(W)-I(U,V;(Q_i)_i\mid W).
\end{align*}
The middle inequality uses the chain rule since $C_i$ determines
the earlier $Q_j$ at public coefficients. The equality uses
independence of columns for fixed coefficients and recovery of
$W$ from either the totals or the $Q_i$. This proves~\eqref{ar:columns}.

Now take all $a_i,b_i$ independently uniform nonzero. For dyadic
$l\ge2$ let $e_l$ be the excess over $h$ of the entropy of a sum
with $l/2$ samples of each type and independent public weights.
Set $e_1=0$. Alternating the interchanges gives
$e_{2l}\le1+2^{402}\omega+(1+1/b)e_l$, since multiplying the
second row weights by $\gamma$ preserves their joint law. Thus
$e_{2^j}\le2j$ through $j=401$. By adding independent terms any
sum of at most $2^{400}$ such samples, of arbitrary types, has
entropy at most $h+1000$.

\topic{A shift of the grid.}
By~\eqref{ar:columns}, given the combined total $W$, the list
of combined columns reveals little about the separate totals
when $t$ is small compared with $b$. We want this to remain true when
we add $U$ to some coordinates of a weighted sum of the columns.
The grid allows us to make these additions by shifting slopes.
We choose its size where the entropy cost of extending the grid
by one is small.

Use only unprimed samples of law $X$ on $G_N=\{1,\ldots,N\}^8$,
reducing the slopes $i\in G_N$ in the field, with repetitions.
For $M=2^{40}$ and $M\le N\le2M+2$ put
\[
 f(N)=H\left(\sum_{i\in G_N}a_iX_i,\ \sum_{i\in G_N} i a_iX_i\right).
\]
The upper bound is $9(h+1000)$ by the sum estimate, omitting zero
coefficients. The lower bound is $9H(X)\ge9(h-1)$, by conditioning
off the all-ones slope and its eight unit increments, whose augmented
vectors form a basis. The function is nondecreasing, so for some
$M<N\le2M$ one has $f(N+1)-f(N)\le10^{-6}$.

Use this grid for both rows without interchanges. For $0\le j\le8$
let $v_j$ have ones in the first $j$ coordinates and zeros elsewhere.
Write $Z_j=\sum iQ_i+v_jU$. Then
\[
 |H(Z_j\mid W)-H(Z_0\mid W)|\le10^{-6},\qquad
 I(U;Z_j\mid W)\le\zeta=10^{-5}.
\]
Indeed in $(W,Z_j)$ the unprimed grid is shifted to $G_N+v_j$.
Its entropy alone stays $f(N)$ by an invertible shear. Extend it
to $G_{N+1}$, at cost at most $10^{-6}$ even after adding the
unchanged independent second row, by data processing for the added
terms. The extended joint entropy is the same for all $j$ by
reindexing public weights. This proves the first bound. By
\eqref{ar:columns}, $0\le t\le1000$, $|\delta-1|\le1001/b$ and
$I(U;Z_0\mid W)\le2001/b$. Now $H(Z_j\mid W,U)$ is independent
of $j$, giving the second bound.

\topic{Resampling the increments.}
In the original sequence $Z_0,\ldots,Z_8$ every step adds the
\emph{same} $U$ in a new coordinate. We need the law of each
step with its endpoints, but can change the joint law of
nonconsecutive steps. Resampling will let us split a path in
two and use independence of its halves given the middle state.

Keep $W$ and public coefficients as external data and suppress
them in conditionings. Resample a Markov chain $P_0,\ldots,P_8$
using the initial law of $Z_0$ and the transition laws of $Z_j$
given $Z_{j-1}$. The consecutive pairs have exactly the original
marginals, so $P_j-P_{j-1}$ has just coordinate $j$ possibly
nonzero, with increment $D_j$ satisfying
\[
 H(D_j)=h+t-\delta,\qquad
 I(D_j;P_{j-1}),\ I(D_j;P_j)\le\zeta .
\]
Indeed the conditional law of the increment is that of $U$ given
$W$, and $H(U\mid W)=H(U)+H(V)-H(W)$ in the original notation.

Take fresh independent uniform nonzero public $r_j$ and for a
consecutive interval $I=(a,c]$ put $S_I=\sum_{j\in I}r_jD_j$.
Then
\[
 I(S_I;P_a),\ I(S_I;P_c)\le |I|\zeta,\qquad
 H(S_I)\le h+1000+8\zeta.
\]
For the first endpoint the entropy of the list of increments given
$P_a$ is $\sum_{j\in I}H(D_j\mid P_{j-1})$ by the Markov property
and recovery of the successive states. Use subadditivity and reverse
the chain for the other endpoint. Also $S_I=r\cdot(P_c-P_a)$, so
$H(S_I\mid P_a)\le H(r\cdot P_c)\le h+1000$. For the latter bound
remove the conditioning on $W$ from $r\cdot Z_c$. For fixed $r$
and $\gamma$ the surviving coefficients are still independently
uniform nonzero by the original weights.

For the halves of a dyadic interval the sums are independent given
the middle state. Thus the entropy of their sum is at least that of
the first half minus $8\zeta$, and every dyadic sum has entropy
at least $h-3$. Its expected penalty given either endpoint is at
most $T+10^4$. To check this, an increment costs at most
$T+(t+\delta)/2$ before giving the endpoint. Build $U,V$ from one
column and reveal $W$, averaging the two costs since $U=W-\gamma V$
conditionally. At each merge condition on the middle state, add
the independent second half and remove the conditioning. The first
change costs at most $4\zeta$. Each of the other two costs at most
$(1003+16\zeta)/2$ since both the first half and the sum have
conditional entropy at least $h-3-8\zeta$. There are three levels
and giving the final endpoint costs at most $4\zeta$.

We can now use the lower bound at each of the three levels
of the binary tree. For the upper bound on the final sum we
will project a single endpoint, paying for the small amount
of information the other endpoint gives about the sum.

Apply~\eqref{ar:trial} to the half sums at their middle state,
factoring out the first coefficient in each half. Given the internal
ratios these two factors are independently uniform nonzero, independent
of the chain. Their ratio supplies precisely the angular average,
and factoring preserves both entropy and penalty. We get
\[
 H(S_I)\ge\tfrac12\big(H(S_{I_1})+H(S_{I_2})\big)
       +1-2\cdot10^4/b-\omega-8\zeta
\]
for halves $I_1,I_2$. The full sum has entropy at least
$h+t-\delta+2.99$. Yet $H(S_{(0,8]}\mid P_0)\le h+t+\delta$,
since after removing $W$ the projected terminal state uses the two
lists of types of $W$ with independent public coefficients, possibly
omitting terms which can be added back independently. This would
give $2.99\le2\delta+8\zeta$, a contradiction.

This finishes the successor argument. Enumerate the totals, the
conditional column pairs, and the conditional half sums just used,
for all grids and data, with no entropy test. Each experiment has
boundedly many samples and coefficients. A transition in the
resampled chain uses the exact conditional probabilities of a
two-state marginal. Thus all laws can be computed by finite
enumeration in polynomial time, with at most a constant factor
increase in word length at each step. All identities concern bounded
sums, including the pivot recoveries and the endpoint differences.

Starting with $(\rho,\rho)$ enumerate the tree through $2^{1030}$
steps, keeping either member at any depth. Some pair reaches
$D(X,Y)\le D(\rho,\rho)/4$ with objective at most
$(2+b)D(\rho,\rho)$, since otherwise the guaranteed decreases on
one path exceed the initial objective. Either member $Z$ then has
$D(Z,Z)\le D(\rho,\rho)/2$ by the triangle and
$D(Z,\rho)\le(2+b)D(\rho,\rho)$. This includes the case of zero
initial distance. Start with $\rho=\mu$ and repeat with each
output as reference for a fixed number of rounds depending on
$\eta$. Since $D(\mu,\mu)\le K$ and $D(X,\mu)=d(X,\mu)$, the
geometric sum and $k(X)\le2D(X,X)$ give the claim.
\end{proof}

\begin{lemma}\label{ar:set}
For $K>K_*$ there is an intrinsic scalar closed $B$ containing zero,
consisting of words of bounded length, with
\[
 \log|B|\ge\log|A|-O(K),\qquad k_B=\log(|B-B|/|B|)\le K/10^4.
\]
\end{lemma}
\begin{proof}
It is necessary to select a set without prescribing any conditioning
values from Lemma~\ref{ar:entropy}. We arrange that a whole family
of laws has small mutual distances. For $1/3\le\alpha\le2/3$ put
\[
 F_\alpha(X)=H(X+\mu)-\alpha H(X)-(1-\alpha)H(\mu).
\]
By conditioning and symmetry of $\mu$ we have
$|H(X)-H(\mu)|/3\le F_\alpha(X)\le2d(X,\mu)$.
For independent $X,Y$ put $T=X+Y$ and let $X_t$ be the law of
$X$ given $T=t$. We use
\begin{align}
 F_\alpha(T)+\E_t F_\alpha(X_t)&\le F_\alpha(X)+F_\alpha(Y)+k(Y),
 \label{ar:F}\\
 k(T)+\tfrac12\E_t k(X_t)&\le k(X)+k(Y).\label{ar:k}
\end{align}
In fact, with independent copies denoted by primes,
\[
 I(T;X+\mu)\ge I(T;X+\mu+Y')
 \ge H(T+\mu)-H(\mu+Y'-Y)
 \ge H(T+\mu)-H(\mu+Y)-k(Y).
\]
Subtract $T$ in the conditional entropy for the middle bound.
For the last one apply data processing to the information on $-Y$
in $Y'-Y$ after adding $\mu$. This proves~\eqref{ar:F} using
$H(T)+H(X\mid T)=H(X)+H(Y)$. Also
\[
 \E_{t,t'}d(X_t,X_{t'})\le H(X-X'\mid T-T')-H(X\mid T)
 =k(X)+k(Y)-k(T),
\]
since $X-X',Y-Y'$ are independent. The triangle gives~\eqref{ar:k}.

There are two choices to make in applying these inequalities.
We seek a stage where admitting sums and conditional laws
produces little improvement in the minimum of $F_\alpha$.
We also choose $\alpha$ where this minimum has nearly the same
slope on either side. The point of the second choice is that
the slope for a fixed law $X$ is $H(\mu)-H(X)$. It will put
the entropies of near minimizers and of their sums in a common
short interval.

Take $C_0=2^{64}$, $\xi=10^{-20}$, $N>10^4C_0/\xi$ integral,
$\Delta=1/(6N)$, and $\alpha_s=1/3+s\Delta$ for $0\le s\le2N$.
Fix integers
\[
 J>10(2N+1)C_0/(\xi\Delta),\quad R_0>10^4 C_0/(\xi\Delta),\qquad
 \delta_j=(\xi\Delta/100)R_0^{j-J}\quad(0\le j\le J).
\]
Choose $K_*$ so large that $\delta_0K_*>10^5$. Put $e=\xi\Delta K$.
Compute $\widehat H$ by flooring each point information
$-\log\Pr(X=x)$ before averaging. Write hats also for the resulting
$k,F$, with errors at most two, and use $\widehat K=\lfloor K\rfloor$,
$\widehat e=\xi\Delta\widehat K$. At stage $j$ accept a law when
$\widehat k\le\delta_j\widehat K$. Every accepted law has
$k\le2\delta_j K$, and $k\le\delta_j K/2$ suffices for acceptance.

Use the accepted laws of Lemma~\ref{ar:entropy} with
$\eta=\delta_0/4$ for $\mathcal L_0$. To $\mathcal L_j$ adjoin
the accepted $T,X_t$ at stage $j+1$ from all pairs in the list,
forming $\mathcal L_{j+1}$. At each level including zero take all
nonzero scalar multiples and remove duplicate laws. All $T$ pass
and at most $16/R_0$ of the conditional mass fails, by~\eqref{ar:k}.
Let
\[
 f_j(s)=\min_{X\in\mathcal L_j}F_{\alpha_s}(X).
\]
These numbers lie in $[0,C_0K]$, decrease weakly with $j$, and
are concave in the slope variable as minima of affine functions.
The consecutive slopes have magnitude at most $3C_0K$, using the
bound on $|H(X)-H(\mu)|$ for minimizers at the two endpoints.
There is $j<J$ with $f_j(s)-f_{j+1}(s)\le e$ on the entire grid
by summing the decreases. At this $j$ there is an interior $s$
with $2f_j(s)-f_j(s-1)-f_j(s+1)\le e$, since these nonnegative
differences sum to at most $6C_0K\Delta$.

Use the first pair $j,s$ in numerical order satisfying both tests
on rounded minima with tolerance $2\widehat e$. Such a pair exists
by the preceding estimates and passes both exact tests with tolerance
$3e$. Take all $X$ within $\widehat e$ of the rounded minimum
in $\mathcal L_j$ at $s$, giving a scalar invariant family
$\mathcal U$. Each has $F_{\alpha_s}(X)\le f_j(s)+2e$. For two
such laws
\[
 \E_t F_{\alpha_s}(X_t)\ge(1-16/R_0)f_{j+1}(s)\ge f_j(s)-4e.
\]
Thus~\eqref{ar:F} gives $F_{\alpha_s}(T)\le f_j(s)+9e$.
For $Z$ any such sum or member of $\mathcal U$, use its membership
in $\mathcal L_{j+1}$ at both adjacent slopes to get
\[
 \frac{f_j(s-1)-f_j(s)-12e}{\Delta}
 \le H(Z)-H(\mu)\le
 \frac{f_j(s)-f_j(s+1)+12e}{\Delta}.
\]
The interval has length at most $27\xi K$. This covers $X-Y$
as well, by scalar invariance.

\topic{Frequent differences.}
Put $h=\lfloor\min_{X\in\mathcal U}\widehat H(X)\rfloor$ and
$t=\lceil10^{-9}\widehat K\rceil$. Thus $|h-H(\mu)|=O(K)$ and
$|H(X)-h|\le30\xi K$. For independent samples $x,y$ put
$D_0=I_{X-Y}(x-y)-I_X(x)$ where $I_X(x)=-\log\Pr(X=x)$.
By cancellation $\E(2^{-D_0}\mid y)\le1$. Integration of the
negative tail gives
$\E|D_0|\le H(X-Y)-H(X)+3\le50\xi K$.
Apply this to two independent copies of $X$, comparing both
values of the point information through their difference, whose
law is symmetric.
Jensen gives $\E|I_X(x)-H(X)|\le100\xi K$. Hence the mean absolute
deviations from $h$ for $I_X$ and $I_{X-Y}$ are at most $200\xi K$.

We now have estimates in probability and need estimates for
\emph{every} difference between two retained points. We connect
the points through two random intermediate points. Each edge of
this path can be required to have a frequent difference, even
when the difference of the original endpoints is rare.

Take differences of probability at least $2^{-h-t}$ for $X-Y$
as $G_{XY}$. Take as $U_X$ the occupied points of probability
at most $2^{-h+t}$ for which $\Pr(x-X'\in G_{XX})\ge .9$.
By Markov's inequality these sets have mass above $.999$ and
$.99$, respectively, so $|G_{XY}|\le2^{h+t}$ and
$|U_X|\ge2^{h-t-1}$. For $a\in U_X,b\in U_Y$, more than half
the pair mass has $x\in U_X,y\in U_Y$ and
\[
 (a-x,x-y,y-b)\in G_{XX}\times G_{XY}\times G_{YY}.
\]
There are at least $2^{2h-2t-1}$ different triples for this $a,b$,
and disjoint triples for different $a-b$. Consequently
\[
 |U_X-U_Y|\le2^{h+5t+1},\qquad
 |D_X\cap D_Y|\ge |U_X||U_Y|/|U_X-U_Y|\ge2^{h-7t-3},
 \qquad D_X=U_X-U_X .
\]
The second bound counts equal differences by Cauchy--Schwarz,
with at most $|U_X||U_Y|$ quadruples per value of $x-x'=y-y'$.

Selecting any one $D_X$ would still require choosing a law.
Instead we count how often each value occurs among the $D_X$.
The intersection bound gives enough values of high frequency,
and high frequency in turn lets us bound the number of
differences between these values and a fixed $U_Z$.

Let $B$ consist of all values in $D_X$ for at least fraction
$2^{-20t}$ of the distinct laws in $\mathcal U$. This includes
zero and is scalar closed. For any fixed $Z\in\mathcal U$, averaging
$|D_X\cap D_Z|$ and discarding at most $2^{-20t}|D_Z|$ gives
$|B|\ge2^{h-7t-4}$. The short sum bounds give
\[
 |U_Z-D_X|\le |U_Z-U_X|\,|U_X-D_X|/|U_X|
 \le |U_Z-U_X|(|D_X|/|U_X|)^3\le2^{h+23t+7}.
\]
Thus $|U_Z-B|\le2^{h+43t+7}$ by frequency, and
$|B-B|\le |U_Z-B|^2/|U_Z|\le2^{h+87t+15}$.
This yields $k_B\le94t+19\le K/10^4$.

The depth and arities of the computations are fixed. Rational
probabilities including the conditional ones have polynomial bit
length by using common denominators at each of boundedly many
levels of sums and products. The floors use integer comparisons.
In particular all tests, including duplicate removal, are intrinsic.
Normalized distances are used only in the estimates. Enumerate
the grid, public choices and positive-probability conditioning
values. At each renewal restart from the uniform law on a finite
alphabet, retaining the equality tables, surviving address maps
and occurrence lists. The preceding bit bound is therefore used
afresh, without iterating the conditional rational computation
through the renewals. Exit choices do not start new renewals.
\end{proof}

\topic{Restoring the radius.}
We give a version also for arithmetic with signs alone. Let $C$
be symmetric with zero and $Y=10C$, given with literal short
equalities, signs and optionally all scalars preserving $C$. We
need only a bounded number of sums in $C$ here, even when the
desired output radius $S$ is much larger. Take a rank cap
$10^6(S+1)$ and thresholds $m^\sigma,m^{1-\sigma}$, where
$0<\sigma\le .01$. Suppose $|Y|\le m^{1+\sigma}$, $|C|>m^\sigma$,
and there are at most $m^\sigma$ scalars (count both signs
in the signed case).

Start $F(P)=P\cup\{0\}$ on $Y$ and use subrows, redundant argument
deletion and the trace rule of the column closure. At each pass
add all literal sums and differences of two old row members that
belong to $Y$ and all allowed multiples of old members. Report as
exits all intermediate traces or updated rows at the first such
pass. Direct operations and subrows with redundant arguments
contribute $O_S(m^{2\sigma})$ per small row. The large traces
contribute at most $|Y|m^\sigma/m^{1-\sigma}\le m^{3\sigma}$
and small traces at most $O_S(m^{2\sigma})$. Hence no row jumps
to large. Stabilization takes polynomial time by the number of
possible entries. In the absence of exits we have the bounded
matroid as before, with all short closures small. In particular
a fresh element of $C$ exists outside the closure of any required
short list.

A long word in the new alphabet could be too long to evaluate
in the old one. The cycle test replaces such an evaluation by
a rank computation on many \emph{short} expressions. Think of
the $t_i$ below as auxiliary vertices around a cycle. Their
contributions telescope formally. The test itself only asks for
the rank of the edge list.

\begin{lemma}\label{ar:cycle}
Without an exit the above procedure gives arithmetic of radius $S$
on the image of $C$, with fibers of size at most $m^\sigma$.
All literal zero sums of at most six letters persist.
\end{lemma}
\begin{proof}
We use the cycle test of~\cite[Proposition 5.5]{Q}. Work temporarily
through $100S$ letters. An empty word passes and a singleton passes
for a loop. For a list $b_1,\ldots,b_l$ of length $l\ge2$ test
whether $r(e_1,\ldots,e_l)<l$, where
\[
 e_i=t_{i+1}-t_i+b_i,\quad t_{l+1}=t_1 ,
\]
and the $t_i\in C$ are jointly independent over $b_1,\ldots,b_l$.
Every proper sublist is independent by peeling a leaf of a path,
since its auxiliary is recovered from the edge, the next auxiliary
and the corresponding letter. Replace the second of two consecutive
edges by their sum. The span is unchanged by literal recovery and
the retained first edge adds exactly one to the rank of the others,
since the common auxiliary has disappeared from their supports.
Here the edge sum is read as
$t_{i+2}-t_i+b_i+b_{i+1}$, which lies in the closure of these
four terms by taking literal partial sums in $Y$.
This proves invariance under changing the common auxiliary and
interchanging the two letters. Two choices can be compared via a
third jointly fresh list. It also permits merging consecutive letters
whose sum is a letter. For two edges the rank is one plus the rank
of their literal sum. Thus zeroes delete and opposite letters
cancel. Multiplying all letters by a nonzero allowed scalar preserves
the test by scaling the auxiliaries, since each point and its
nonzero multiple span one another.

We now know that passage depends only on the word.
To use this as a zero test in arithmetic we must also be able
to remove a passing word from a longer one. The chord below
replaces the path belonging to that word.

Suppose a nonempty word $V$ passes, and concatenate a nonempty $W$.
The path for $V$ closed by the reverse chord between its endpoint
auxiliaries is a circuit by the test with a zero appended and the
proper sublist property. Exchange its first edge for that chord.
Peel the remaining $|V|-1$ path edges from the break. Each adds one
to rank with the chord and second path held fixed, by recovery of
the internal auxiliary. The chord with sign reversed and the second
path test $W$ with zero appended. Hence $VW$ passes exactly when
$W$ does. Defining equality by passage of the difference now gives
equivalence and cancellation. For transitivity concatenate two
passing differences and cancel the middle pair. The same argument
allows substitution in a sum. Scalar composition holds on letters
and distributivity follows by merging the two multiples of each
letter. These verifications use only the temporary slack for
comparisons of words through $S$.

For at most six letters of literal sum zero, the sum of the edges
is zero. Successive partial sums are in $8C$, by cancellation of
the internal auxiliaries. Thus the last edge lies in the closure
of the others. The singleton case uses $0\in F(\varnothing)$.
By the two-letter test a fiber subtracts injectively into this
zero row. This also shows that the zero criterion on a singleton
agrees with equality to the zero letter. No auxiliary is retained.
\end{proof}

\begin{proof}[Completion of Proposition~\ref{ar:step}]
Use Lemma~\ref{ar:set} and form $C=B-B$. Let $l$ bound the length
of the words giving $B$ in that lemma. This is fixed before choosing
$s_0$. Since $A=-A$ and $0\in A$ we have
\[
       A-B\subseteq (l+1)A,\qquad Y\subseteq Y-C\subseteq 22lA .
\]
Take $s_0$ large enough for these short sum bounds, the entropy
proof, the terminal cases and the literal operations on $10C$.
In Lemma~\ref{ar:cycle} the long lists use matroid ranks on $10C$.
No literal sum of the entire list is requested in the input table.
The short sum bounds and the lower bound on $|B|$ now give the
stated estimates on $A-B,Y,Y-C$ with an absolute $C_2$, and
$k_C=\log(|C-C|/|C|)\le4k_B$. In particular for small enough
$\epsilon$ the rank procedure applies with $S=s_0$,
$\sigma=.01$, since $\log q\le4K$, $|Y|\le m^{1+\theta}$
and $|C|\ge|A|2^{-C_2K}$. Lemma~\ref{ar:cycle} gives the
subtraction identity. For each distinct new difference choose a
literal representative $c_i-d_i$. The translates $c_i-d_i-F$
of a largest fiber $F$ are disjoint, since a collision gives a
literal zero sum of six letters, hence equal new differences.
They lie in $3C$. Therefore
\[
 |A'-A'|/|A'|\le |3C|/|C|\le2^{3k_C}\le2^{.03K}.
\]
This proves all the assertions, including the uniform radius.
\end{proof}

\subsection{Obtaining the first field}

We first reduce the required initial table to one with signs alone.
In signed arithmetic we require the same local sum identities with
just $0,1,-1$ acting. The following argument allows the characteristic
to grow with $m$.

The issue is already visible in the expression $ka$. We can
form one more multiple by adding $a$, but writing every multiple
as a string of copies of $a$ would require a growing radius.
We keep earlier multiples as letters. The first multiple that
is constant on a large set will give a relation on differences
within that set, from which we obtain the scalar action.

\begin{lemma}\label{ar:prime}
For each fixed output radius $s_0$ and sufficiently small fixed
$\epsilon>0$ choose rationals $0<\eta<\epsilon/10$ and
$0<\delta<10^{-6}\eta$. Suppose a signed table of sufficiently
large fixed radius $S$ contains a set $A$ of occupied addresses
with $|A|,|A-A|\le m^{1+\delta}$. At least $m^{1-\delta}$
indices of $W$ have addresses, with at most $m^\delta$ incidences
per index and per address. In polynomial time we obtain an intrinsic
nonempty list of one of the following kinds.
\begin{enumerate}
\item Subsets of $W$ of sizes between $m^\delta$ and $m^{1-\delta}$.
\item Prime field tables of radius $s_0$ with alphabets $X$,
$|X|\le m^{1+\epsilon}$, $\log(|X-X|/|X|)\le\epsilon u$,
and at least $m^{1-\epsilon}$ incidences, at most $m^\epsilon$
per index and per address.
\end{enumerate}
\end{lemma}
\begin{proof}
Keep current images of the original incidences, removing duplicates.
Form sets $D_i=f_i(A)$ of compressed multiples, with $f_0=0$,
$f_1(a)=a$ and
\begin{equation}\label{ar:multiple}
 f_{i+1}(a)=f_i(a)+a .
\end{equation}
Use $C=\{0\}\cup\bigcup_{i=1}^k(D_i\cup(-D_i))$ starting at $k=1$.
Increase $k$ one at a time up to $N=\lfloor m^\eta\rfloor$,
adjoining the new letters as two-term sums. We will renew the
radius $S$ by Lemma~\ref{ar:cycle} between increases.
All identities~\eqref{ar:multiple} and old equalities of differences
persist, even when letters coalesce. Induction on $j$ proves
$f_{i+j}(a)=f_i(a)+f_j(a)$ for $i+j\le k$, using only three terms
at once. Induction on $i$ also proves that $f_i(a)-f_i(b)$ depends
only on $a-b$. In particular all $f_i$ remain functions after
identifications. The notation $A$ continues to mean the current
occupied letters. Before an exit on multiplicity, each index and
each address has at most $m^\delta$ incidences, and
\[
 m^{1-2\delta}\le |A|\le m^{1+\delta},\qquad |A-A|\le m^{1+\delta}.
\]

In the absence of an exit two estimates will force a large fiber.
For each $i$ separately, few possible sums $x+f_i(a)$ mean many pairs
$a,b$ with $f_i(a)-f_i(b)\in A-A$. For fixed $a,b$, a rank
bound will severely limit how many different values can occur
among these hits as $i$ varies. Repeated hits at the same value
give a collision for an earlier multiple.

\topic{A uniform bound for each multiple.}
Any tested subset of $A$ strictly between $m^{2\delta}$ and
$m^{1-4\delta}$ gives the first conclusion by taking all incident
indices. Test all fibers of $f_i$. If any is at least $m^{1-4\delta}$,
stop with the least such $i$. For every earlier $i$, or all $i$
when there is no stop, test also
\[
 \{b\in A:w-f_i(b)\in A\}\qquad (w\in A+D_i).
\]
These tests are repeated after each identification and each
adjoining of letters. Unless we obtain the first conclusion,
the fibers of the preceding $f_i$ have size at most $m^{2\delta}$.
We claim for these $i$ that
\begin{equation}\label{ar:dilate}
 |A+D_i|\le m^{1+20\delta}.
\end{equation}

To see the role of the second test, consider a step of the
induction. A covering argument first gives a weaker exponent.
This already shows that sums of small multiplicity account for
few pairs. All remaining sums have large multiplicity, since
an intermediate multiplicity would have given a restriction.
We use the remaining sums to recover the original exponent.

Indeed $|jA-lA|\le m^{1+(1+3(j+l))\delta}$ for bounded $j,l$
by the short sum estimate, giving the base case. Using
\eqref{ar:dilate} at $i-1$, a maximal disjoint collection of
$x+A$ for $x\in D_{i-1}$ covers $D_{i-1}$ by at most $m^{22\delta}$
translates of $A-A$. Thus
$|A+D_i|\le |2A+D_{i-1}|\le m^{1+35\delta}$.

The sums $w$ of multiplicity at most $m^{2\delta}$ now account for
at most $m^{1+37\delta}<|A|^2/2$ pairs. The rest form a set $G$
of size at most $m^{1+6\delta}$ by the second test. For each
$a+f_i(b)$, take every good pair $a',b'$ and write
\[
 a+f_i(b)=(a-a')+(a'+f_i(b'))+(f_i(b)-f_i(b')) .
\]
There are at least $|A|^2/(2m^{2\delta})$ distinct triples for
this sum. The last coordinate has at most $|A-A|$ possibilities
by the difference identity. Disjointness for different sums gives
$|A+D_i|\le2m^{2\delta}|A-A|^2|G|/|A|^2\le m^{1+20\delta}$,
as claimed.

\topic{Avoiding long expressions.}
Before renewal at any nonstopping $k$, use $Y=10C$ and split it
into possibly overlapping sets $Y_J$ according to the ten signed
indices of the multiples, padded by zeros. There are at most
$m^{11\eta}$ patterns. By~\eqref{ar:dilate} each signed dilate
is covered by at most $m^{22\delta}$ translates of $A-A$. Hence
\[
 |Y_J-A|\le m^{220\delta}|10(A-A)-A|\le m^{1+300\delta},
 \qquad |Y|\le m^{1+12\eta}.
\]
Run the rank procedure with $\sigma=30\eta$, signs alone, and
output radius $S$. A reported intermediate $E$ has
$|E\cap Y_J|\ge m^{19\eta}$ for some $J$. Try all shifts
$z\in Y_J-A$. The test $a+z\in E\cap Y_J$ keeps at most
$m^{1-30\eta}$ letters and on average at least
$m^{19\eta-302\delta}$, giving an exit. In the absence of this
exit require in addition
\begin{equation}\label{ar:hit}
 |F(a,b)\cap(A-A)|\le m^{\eta/10}\quad(a,b\in A).
\end{equation}
Indeed a violating set has size at most $m^{30\eta}$ and can
likewise be shifted using $|(A-A)-A|\le m^{1+10\delta}$.

Unless $k=N$, apply Lemma~\ref{ar:cycle}. If an address first carries
more than $m^\delta$ indices, it carries at most $m^{30\eta+\delta}$
by the fiber bound, giving an exit. Otherwise continue with the
new table. For example $S\ge10^5(1+s_0)$ suffices, since even
before renewal a letter costs at most two old letters and all
literal pattern comparisons use bounded sums. There is no choice
of a representative or a shift to retain at a renewal.

We cannot reach $N$ without a stop or exit. At $k=N$ all
$f_i(a)\in F(a)$ by~\eqref{ar:multiple}. Thus for each $a,b$
the hits $f_i(a)-f_i(b)\in A-A$ take at most $m^{\eta/10}$
different values. For each $i$, Cauchy--Schwarz gives at least
$|A|^4/m^{1+20\delta}$ collisions $x+f_i(a)=y+f_i(b)$ on $A^4$.
Hence at least $m^{2-26\delta}$ ordered pairs $a,b$ give hits.
If $n(a,b,w)$ counts indices giving a hit of value $w$, then
\[
 \sum n(a,b,w)^2\ge N^2 m^{2-54\delta-\eta/10}.
\]
The diagonal accounts for at most $Nm^{2+2\delta}$. Some $i>j$
therefore give $f_{i-j}(a)=f_{i-j}(b)$ on at least
$m^{2-54\delta-\eta/10}/2$ pairs, contradicting the bound
$|A|m^{2\delta}$ from the fiber test.

\topic{Extracting the characteristic.}
At a stop let $k_0>1$ be the least stopping index. Use each large
fiber $U$ there and each $b\in U$. For the least prime $q\mid k_0$
write $t=k_0/q$ and take as $X$ the distinct letters
\[
 x_c(a)=f_{ct}(a)-f_{ct}(b)\qquad(a\in U,\ 0\le c<q).
\]
They satisfy $x_c(a)+x_{c'}(a)=x_{c+c'\bmod q}(a)$. In case of
overflow split $c'$ at $q-c$ and use $f_{k_0}(a)=f_{k_0}(b)$.
Multiply letters by $r\in\F_q$ by multiplying the subscripts.
For a signed word $V$, let $V_j$ apply this rule with multiplier
$j$. Then $V_{j+1}=V_j+V$ as short words. If $V=0$, induction
from $V_0=0$ shows $V_j=0$. Applied to differences, this gives
well-defined multiplication on values, independently of the
spelling. Distributivity and scalar composition follow on each
letter. All comparisons use a constant multiple of the output
length, independent of $q$.

Use $x_1(a)$ for incidences over $a\in U$. At least
$m^{1-5\delta}$ indices occur and each address carries at most
$m^{3\delta}$ by the bound for $f_t$. Thus
$m^{1-6\delta}\le |X|\le q|A|\le m^{1+2\eta}$, using also
$|U|/m^{2\delta}$ for the lower bound. Each nonzero subscript uses
a translate of a subset of $D_{ct}$. The covering argument gives
$|X-X|\le q^2m^{44\delta}|2A-2A|\le m^{1+3\eta}$. This proves
the second conclusion. All stages are additive polynomial time
calculations. Only at the first decisive stage do we retain
parameters, enumerating all successful outputs there.
\end{proof}

\subsection{Supplying directions on the columns}

We now construct the signed input of Lemma~\ref{ar:prime}. We use
only bounded lists in the stabilized column matroid. All extra
tests below are instances of the third rule of the column closure.
In particular if there is one witness for a predicate, independent
over its given parameters, with independence required in the
predicate, then there are at least $m^{1-\kappa}$ witnesses for
that position. Otherwise the small set of possible witnesses was
inserted at its prefix. In this argument we use the rule for the
individual indicated prefix, making no independence demand on the
parameters themselves. We shall also use it for predicates with
further existential quantifiers.

Simplify the matroid, retaining the original labels at each point.
Write $r$ for rank, and use a line for a rank-two flat, specified
in rank computations by any two of its points. A fresh point means
one independent over all the data then specified. All assertions
about flats and intersections below concern bounded generating lists.
In particular an upper bound on the rank of a common intersection
follows by adjoining any list of common points and using submodularity.

Consider a circuit of rank three passing the common pair test
of Lemma~\ref{gg:pairing}. We would like to intersect the line
through one pair with the line through the other pair. Even
though their union has rank three, the point of intersection
need not be among our columns. The common pair supplies a third
line. The next lemma explains how to use triples of lines to
supply missing points and how to compute ranks of lists
containing several of them.

\begin{lemma}\label{ar:extension}
Call a triple of lines qualifying if each two span rank three and
all three span rank four. With extra prefix tests one can extend
the simplified matroid twice, so that at each extension every
qualifying triple of lines of the preceding matroid has a common
point. All preceding ranks persist. Each level has at most
$m^{1+O(\kappa)}$ points and each boundedly generated flat has
at most $m^{O(\kappa)}$ points. The ranks are available through
any required fixed length if the initial cap is sufficiently large.
\end{lemma}
\begin{proof}
For one extension suppose that whenever $A,B,C$ qualify there
are $m^{1-O(\kappa)}$ possibilities for a point $x$ independent
over $A,B$ on some line qualifying with them. At the first level
this follows by the prefix test with parameters the two bases
and variable an original label of $x$, the second endpoint being
existential. One endpoint of the given $C$ is independent over
$A,B$. The loss from simplifying is at most $m^\kappa$. By the
flat bound we can avoid any required bounded extra data.

\topic{Consistency of the intersections.}
If $A,B,C$ and $A,B,D$ qualify then $r(C,D)\le3$. When the total
rank is five this follows from
$r(A,C,D),r(B,C,D)\le4$ and submodularity. In general choose $E$
qualifying with $A,B$ with one fresh endpoint. The rank-five case
gives $r(C,E),r(D,E)\le3$, so $r(C,D,E)\le4$ and freshness proves
the claim.

Form the graph on unordered line pairs occurring in qualifying
triples, joining the three pairs of each such triple. Call a component
a bundle. For a pair $A,B$ let $\mathcal S(A,B)$ consist of the
lines $L$ with $r(L,F)\le3$ for some $F$ qualifying with $A,B$
having an endpoint fresh over $A,B,L$. This then holds for every
such $F$. Indeed $r(A,L,F)\le4$ gives $r(A,L)\le3$ by freshness.
If $L\ne A$ then $A,L,F$ qualify. For $F'$ qualifying with
$A,B$ with endpoint fresh even over $L,F$, the preceding claim
gives $r(F,F')\le3$, so $A,F,F'$ qualify. Apply the claim at
$A,F$ to get $r(L,F')\le3$. For an arbitrary admissible $F'$
use a further $F''$ fresh over both choices. Then $L,F',F''$
have rank at most four by the two bounds through $F''$, and
freshness gives the assertion. The case $L=A$ is immediate.

If $A,B,C$ qualify, a line $F$ qualifying with $A,B$ and fresh
over $A,B,C,L$ also qualifies with $A,C$ by the claim. Hence
$\mathcal S(A,B)=\mathcal S(A,C)$ by the preceding universality
and reversal. These equalities propagate along paths. The set is
exactly the lines occurring in the bundle, since it contains both
endpoint lines and $A,L,F$ qualify for $L\ne A$ as above.
For any two distinct members $L,M$ choose one such $F$ fresh over
both. We get $r(L,M,F)\le4$, hence $r(L,M)=3$ and $L,M,F$
qualify. Their pair belongs to the bundle, by the triples with
$A,F$. Thus different bundles cannot share two lines. For each
member $L$ there are $m^{1-O(\kappa)}$ choices of fresh $x$ on
a member $xz$, with $z$ spanned by $L,x$.

All lines through an old point form one bundle. Two such lines
admit a third through the point outside their plane. Two pairs
sharing a line are connected either directly or by a further
line through the point outside their joint flat. If $A,B$ share
the point and $A,B,F$ qualify, the intersection of the spans of
$A,F$ and $B,F$ has rank at most two and contains both $F$ and
the point. This proves that no other line enters that bundle.

We have identified which lines should pass through each
missing point. We still need a way to compute with several
such points at once. Take a line $xz$ through the proposed
point and contract a fresh endpoint $x$. The other endpoint
$z$ can then stand for the point in a rank calculation.

\topic{Joint ranks.}
Adjoin one point for every remaining bundle, called new. To compute
a rank choose for each new point a support line $A$ of its bundle.
Keep all support bases and requested old points fixed. Choose member
lines $x_i z_i$ for the new points with first endpoints jointly
fresh over the fixed data. Contract the $x_i$ and use the $z_i$
as representatives. Each is a nonloop since $z_i$ is independent
of $x_i$ and spanned by $A_i,x_i$, with the other contractions
independent over these data.

Two jointly fresh families over the same data give parallel
representatives for each point after both sets of contractions,
by coplanarity of their two member lines. The additional contractions
preserve the ranks of the first representatives, by their support
spans, and conversely. Two unrelated choices with the same supports
are compared via a third jointly fresh choice. For different
supports use two intermediate families, one for each support list,
jointly fresh over the union of both realizations and data. Compare
the intermediate families over the union of the supports by the
same coplanarity calculation. This avoids assuming freshness of an
initial realization over later supports. Restriction to a sublist
preserves ranks by dropping the unused independent contractions.
Thus every bounded list inherits the matroid inequalities from a
common old realization.

Two new points cannot be parallel. Use two jointly fresh member
lines for each. If the representatives were all parallel after
contraction, each pair of these four lines would have rank three
and each triple rank four, by dropping unused contractions. The
bundles would coincide. Parallelism with an old point would likewise
put it on two member lines, making the bundle old. A new point
lies on each of its member lines by taking that line as support.
Conversely if it lies on an old line $L$, represent it by $F$
qualifying with a pair $A,B$ of its bundle, fresh over $A,B,L$.
The rank on $L$ after contracting the fresh endpoint gives
$r(L,F)=3$, whence $L\in\mathcal S(A,B)$.

\topic{Sizes.}
A fixed old line has at most $m^{1+O(\kappa)}$ coplanar neighbors,
by specifying a first point off the line and a second in the joint
flat. Each bundle through the line uses $m^{1-O(\kappa)}$ different
neighbors by the endpoint supply and the old flat bound. Thus a
line supports at most $m^{O(\kappa)}$ bundles. Counting incidences
over at most $m^{2+O(\kappa)}$ old lines gives at most
$m^{1+O(\kappa)}$ bundles. For a bounded span, replace new points
in its generating list by their support bases. Old points in the
span satisfy the old flat bound. For a new point in the span use
its $m^{1-O(\kappa)}$ choices of fresh $x$ on member lines $xz$.
Since $z$ is spanned by $x$ and the new point, each fixed $x$
allows only $m^{O(\kappa)}$ choices of $z$ by the old flat bound
on $x$ and the support bases. Each $xz$ supports $m^{O(\kappa)}$
points. Dividing by the supply proves the required new flat bound.

\topic{The second application.}
It remains to justify the endpoint supply at the next level by
tests on original labels alone. Suppose $A,B,C$ qualify there and
$x\in C$ is independent over the endpoints $P$ of $A,B$. Specify
each new point of $P$ by two member lines, using first endpoints
fresh over $P,x$ and preceding choices. This is possible by avoiding
old supports for all fixed data. Each second endpoint is spanned by
the point and the first endpoint. Thus $x$ remains independent over
the resulting old specification $Q$ of $P$. Old points can be
specified directly. For old $x$ use the original test with parameters
$Q$. For new $x$ choose a member line $fg$ with $f$ fresh over
$Q,x$. Then $g$ is independent over $Q,f$, since $x,f,g$ form
a triangle. Test a varying old $g$ with these parameters for
independence and existence of a \emph{new} $x$ forming a triangle
with $f,g$, independent over $P$ and on a line qualifying with
$A,B$. There are at least $m^{1-\kappa}$ original labels for $g$.
For fixed $x$ the line
through $x,f$ permits at most $m^{O(\kappa)}$ of them by the first
extension's flat bound. This gives the required supply.

The tests just described use bounded specifications and polynomial
time component and rank calculations. At each pass evaluate them
on the preceding table, using an empty predicate for undefined
formats. Use actual classes of equivalent labels and actual connected
components as points. For example, ranks can be computed by
enumerating all support bases and allowed realizations, using a
value only when the list is nonempty and agrees. When a predicate
refers to two lines specifying a new point, require their pair to
be a vertex of the component graph and use its component.
Thus there is no choice of representatives affecting the provisional
tests, even before the matroid properties have been obtained.
The proof at stability first establishes the initial
supply and extension, then the second supply and extension. No
condition on the provisional geometries is needed. All rank
calculations for a list use only a constant multiple of its length
plus a constant at the preceding level. The path argument in the
graph uses individual triples only. Hence two applications need
only a fixed increase of the original cap.
\end{proof}

\topic{Three simultaneous correlations.}
In the high product case put $a_i=g_i\otimes g_i$ on two independent
uniform rows. Now $\E a_i a_j a_k a_l=M_{ij,kl}$, and each $a_i$
is bounded by $p^{-1}$. For a pair $C=(i,j)$ put $c_C=a_i a_j$.
Choose $3B^2\beta<2\tau$, then take $\kappa$ and $1/C_1$
sufficiently small compared to $\beta$. Call a rank-three
quadruple above threshold $m^{-a}$ good at $a$ if it has the
common pairs of Lemma~\ref{gg:pairing} in every pairing. Its
three diagonal intersections exist by Lemma~\ref{ar:extension},
since the third line from each common pair qualifies.

Put $a=3\beta$. Call a good quadruple at $a$ \emph{saturated}
if in each pairing there is a common pair $J$ for which both
adjacent edges are good at $Ba$. At most $m^{3-2900\beta}$
ordered rank-three quadruples with $M>m^{-3\beta}$ fail this
test. Indeed the lemma at $a$ bounds the first failures by
$O(m^{3-(B-4)a+O(\kappa)}p^{-6})$. Apply it again at $Ba$.
Each failing adjacent edge spoils at most $O(m^{1+\kappa})$
configurations by the one-edge degree bound. At an initially
good edge with no qualifying witness in one pairing at least
$m^{1-Ba}$ configurations are spoiled. Thus the additional loss
is $O(m^{3-(B-5)Ba+O(\kappa)}p^{-6})$. Both bounds fit the
claimed count since $B=1000$ and $p^{-6}\le m^{6/C_1}$.

Our next objective is to attach two witnesses $w,w'$ to a
first entry $x$, using the same parameters for many $x$. We
want the lines $xw$ to go through one center and the lines
$xw'$ through a second. For two triples $(x,w,w')$ and
$(y,z,z')$ independent in their first entries over the parameters,
we will then intersect $xy,wz,w'z'$ to obtain a
direction. The third correlation, between pairs of witnesses,
is used to bound the rank of $w,z,w',z'$.

For a list of products $f_i$ of boundedly many $a$'s and another
such product $g$, if $\langle f_i,g\rangle>m^{-b}$ throughout,
more than a fraction $m^{-3\beta}$ of ordered pairs satisfy
$\langle f_i,f_j\rangle>m^{-3\beta}$ for $b=\beta$. For
$b=3\beta$ use $m^{-7\beta}$ for both bounds instead. Indeed
the squared norm of the average exceeds $m^{-2b}/\|g\|^2$.
Every entry and squared norm used here is at most $m^{O(1/C_1)}$.

Start with the at least $m^{3-3\kappa}$ ordered circuits $C,x,w$
at threshold $\beta$. Discard any $C$ with more than $m^{2-200\beta}$
exceptional quadruples $(x,w,y,z)$ at threshold $3\beta$ for which
$C,x,w$ and $C,y,z$ are on this list and $x,y$ are independent
over $C$. At a fixed exceptional quadruple at most $m^{1+O(\kappa)}$
choices of $C$ occur, since the quadruple has rank three and adjoining
$C$ gives rank four. Thus fewer than $m^{2-2600\beta}$ pairs $C$
are discarded. Each list at $C$ has size at most $m^{1+\kappa}$
by the row bound, so at least $m^{2-\beta}$ remaining $C$ have
list size at least $m^{1-\beta}$.

For each such $C$, use the count with $f_{x,w}=a_x a_w$ and
$g=c_C$ to choose for counting an anchor $(x_0,w_0)$ on that list
with at least $m^{1-4\beta}$ pairs satisfying
\begin{equation}\label{ar:star}
 M_{xw,x_0w_0}>m^{-3\beta}.
\end{equation}
The retained occurrences total at least $m^{3-5\beta}$. Each $x$
has at most $m^{2+\kappa}$ occurrences, so at least $m^{1-7\beta}$
values of $x$ have at least $m^{2-7\beta}$ occurrences. For each
of these apply the count to $f_{C,w}=a_w c_C$ and $g=a_x$.
At least $m^{4-17\beta}$ ordered pairs of occurrences satisfy
\[
 \langle a_w a_{w'},c_C c_{C'}\rangle>m^{-3\beta}.
\]
Those where the four entries of $C,C'$ are dependent over $x$
account for at most $m^{3+O(\kappa)}$, counting the first dependent
entry and the two short lists for $w,w'$. Summing over $x$ yields
fixed $C,C'$ and their two anchors with at least $m^{1-25\beta}$
triples $(x,w,w')$ satisfying all these tests and the independence.
Apply the count to $f=a_w a_{w'}$ and $g=c_C c_{C'}$. Some anchor
triple $(x_*,w_*,w_*')$ gives at least $m^{1-32\beta}$ triples with
\begin{equation}\label{ar:star2}
 M_{ww',w_* w_*'}>m^{-7\beta}.
\end{equation}

Take the eleven original entries of the two pairs, their two
anchors and this last triple as $T$. Keep as vertices $\mathcal D$
all triples satisfying the indicated tests with $x$ outside the
closure of $T$. There are at least $m^{1-34\beta}$ vertices,
since a given $x$ accounts for at most $m^{2\kappa}$ by the original
circuit closures. One more count with $a_x a_w$ against $c_C$
gives at least $m^{2-71\beta}$ ordered pairs of vertices with
$M_{xw,yz}>m^{-3\beta}$, denoting the other vertex by $(y,z,z')$.
Pairs with $x,y$ dependent over $T$ number at most $m^{1+O(\kappa)}$.
For the others $(x,w,y,z)$ has rank at least three by independence
of $y$ over $C,x$ and at most three by the moment test. At most
$m^{2-200\beta+O(\kappa)}$ pairs are exceptional by the filter
on $C$. Hence at least $m^{2-72\beta}$ ordered pairs have $x,y$
independent over $T$ and a saturated quadruple. The entire argument
requires only enumerating the possible $T$ and keeping those
attaining the stated bounds. It does not select anchors
simultaneously in the algorithm.

\topic{Common directions.}
Until specified otherwise compute ranks before contracting $T$.
Use $x$ also to denote the vertex $(x,w,w')$, retaining the
witnesses whenever directions are taken. There is a common point
$S$ of the lines $xw$ in the span of $C$. Indeed the line of $C$,
the anchor line $x_0w_0$ and $xw$ qualify. Pair ranks follow from
the original circuits and~\eqref{ar:star}, using freshness of $x$
over $T$ for the lower bounds, and total rank is four. Thus the
intersection on the two fixed lines works for every $x$. Both
$x,w$ are outside the span of $C$ by mutual recovery over $C$,
so $S$ is interior to $xw$. Likewise there is $S_1$ for $xw'$
in the span of $C'$. Both centers are independent together over
any list of original first entries independent over $T$, since
$C,C'$ are jointly independent.

For any two vertices independent over $T$, the lines $xy,wz,w'z'$
qualify. Indeed $x,y,w,z$ span the rank-three flat generated by
$x,y,S$, and likewise with primes. The total rank is four.
The points $w,z,w'$ are independent by recovery of $S_1$ from
$x,w'$ and independence of $S_1$ over $x,y,S$. For the upper
bound on the rank of $w,z,w',z'$, adjoining $w_*,w_*'$ gives
rank at most four by~\eqref{ar:star2} and submodularity, since
the anchor pair is independent. To see this independence, $C,C'$
are jointly independent over $x_*$ and $w_*,w_*'$ lie in the
respective spans with $x_*$ and outside the flat of $x_*$ alone.
Moreover $w_*$ recovers $x_*$ over $C$, hence is independent over
$C,C'$ and over $C,C',x,y$ by freshness of $x,y$. It adds one
to the rank of the four witnesses, proving the upper bound three.

Write $P_{xy}$ for the common point in the first extension. It is
interior to $xy$ and $wz$. Indeed $S$ is independent over $x,y$,
and $x,y$ are independent over $S$, so each of $x,y$ is outside
the span of $w,z$ by recovery and each of $w,z$ outside the span
of $x,y$. For three vertices independent over $T$ the three
directions $P_{xy}$ lie in both the plane of the first entries
and that of the first witnesses. These planes have joint rank four
by recovery using $S$. Hence the three directions are collinear.

The direction $P_{xy}$ is unchanged when we reverse the order
of $x,y$. To recognize two occurrences of a directed segment we
also want their corresponding endpoints to be joined in a common
direction, as in~\eqref{ar:match} below. This is where we use the
second extension. The resulting point will lie on a line involving the
first witness of $x$ and the first entry of $y$.

\topic{An oriented label.}
For a saturated pair temporarily write $A,B_1,C_1',D$ for $w,y,x,z$,
respectively. Then
\[
 S=AC_1'\cap B_1D,\qquad P=P_{xy}=AD\cap B_1C_1'.
\]
Use the strengthened test on $AB_1,C_1'D$ to obtain a common pair
$EF$ such that $AB_1EF,C_1'DEF$ are good circuits of joint rank
four. In the first extension take
\[
 S'=AE\cap B_1F,\qquad P'=AF\cap B_1E,\qquad U=C_1'E\cap DF.
\]
All are interior by the circuits. The triples $S,S',U$ and
$P,P',U$ are collinear, by intersecting the planes on $A,C_1',E$
and $B_1,D,F$, then those on $A,D,F$ and $B_1,C_1',E$.
Each union has rank four. Here $E,F$ are outside the plane of
$A,B_1,C_1',D$, since either one in that plane would put the
other there by the circuit on $A,B_1,E,F$. Likewise $C_1',D$
are outside the plane of $A,B_1,E,F$. In particular $U$ is
outside both planes by recovery on $C_1'E$. The two lines $SP$
and $S'P'$ are defined by the circuit incidences and are in
the respective planes. They therefore have joint rank at most
three by submodularity through $U$.

Each with $AB_1$ has rank three and the three lines together have
rank four, since $AB_1,S$ recovers $C_1'$ and $AB_1,S'$ recovers
$E$. Thus they qualify, yielding the unique point
\[
 \Theta_{xy}=SP\cap wy
\]
in the second extension. Both $S,P$ are outside $wy$ by the
circuit. Label the ordered pair by $(P_{xy},\Theta_{xy})$.

There are at most $m^{1+O(\kappa)}$ labels by the point and line
bounds, and at most $m^{O(\kappa)}$ occurrences per label with
one vertex fixed, since the other first entry lies on a prescribed
line. After discarding labels with fewer than $m^{1-74\beta}$
occurrences, at least $m^{2-73\beta}$ pairs remain. Each has another
occurrence $(u,v)$ of its label with $u$ fresh over $T,x,y$.
Denote the first witnesses of $u,v$ by $r_0,s_0'$.

The rank of $x,y,u,v$ is three even over $T$, with any three
independent there, by the common interior point $P$ and freshness
of $u$. In the uncontracted matroid the planes on $x,y,u,v$ and
$w,y,r_0,v$ have joint rank four by recovery of $S$. The second
has rank three since $wy,r_0v$ share $\Theta_{xy}$ and $w$ is
independent over $y,v$. Thus their common points are spanned
by $y,v$. In particular $P_{xu}$, lying on $xu$ and $wr_0$,
belongs to $yv$. The witnesses $w,z,r_0,s_0'$ span rank three
by the common $P$ on $wz,r_0s_0'$ and independence of three
witnesses over $S$. The point $y$ is outside this span since
$y,z$ recover $S$. Hence its intersection with $yv$ has rank
at most one. It contains $P_{xu}$ and $P_{yv}$, giving
\begin{equation}\label{ar:match}
 P_{xy}=P_{uv},\qquad P_{xu}=P_{yv}.
\end{equation}

\subsection{Signed arithmetic from matched segments}

Contract $T$ once in the extended matroid and simplify directions,
retaining vertex labels, including parallel copies for vertices.
All subsequent ranks in this construction use this same contraction.
For independent vertices $a,b$ write $d_{ab}=d_{ba}$ for the
point given by $P_{ab}$. It is interior to $ab$, since contraction
preserves ranks on a flat whose basis is independent over $T$.
The directions on each independent triple are collinear. In
particular on any independent vertex list the directions of the
edges of a forest are independent by recovery of leaf vertices,
and the remaining edges in each component are spanned by triangle
relations. The forest directions remain independent with one root
vertex per component adjoined, by recovery of all vertices.

An ordered segment $(a,b)$ is matched to $(t,z)$ if these four
vertices have rank three, all triples independent, and
\[
 d_{ab}=d_{tz},\qquad d_{at}=d_{bz}.
\]
Admit a segment as a letter if it has a match. Equations
\eqref{ar:match} give at least $m^{2-73\beta}$ admitted segments.
Include the prefix test with parameters $T$ and the two given
vertex labels, varying the original first entry of $t$ with other
witnesses existential. Require the displayed matching and ranks.
The initial matching witnesses independence of that entry over
all parameters, since all coordinates of the given vertices lie
in the span of $T$ and their first entries. Thus each letter admits
matches with $m^{1-\kappa}$ or more possible first entries. They
can be chosen fresh over any required bounded data. The second
endpoint is recovered from the first and the common direction,
and conversely. Reversing both segments, interchanging the two,
or using the transverse pair $(a,t),(b,z)$ preserves the matching
conditions, so the test applies to all these pairs as well. The
predicate uses only the preceding extension constructions and ranks,
with the same convention for provisional tables. There is no
dependence on the arithmetic about to be defined.

In a parallelogram each pair of opposite sides has a common
direction. Our definition of a match records just such a pair
of equalities. Can we deduce that the two directed segments
have the same value? We must first define values without
coordinates, starting with words in which the order matters.

\begin{lemma}\label{ar:word}
The admitted letters have intrinsic commutative signed arithmetic
through any required fixed radius, given sufficient initial rank
allowance. Matched letters have equal values. Equal nonzero letters
have the same direction.
\end{lemma}
\begin{proof}
We give the details since commutativity is not part of the
incidence data. First use ordered words, with inverse obtained
by reversing order and reversing every segment. Add a zero symbol
with empty direction. For a word $V$ of length $l$ choose matched
copies $(t_i,z_i)$, with first endpoints jointly fresh over the
defining vertices. For zero use a fresh $t_i=z_i$. Each nonzero
letter has support direction $P_i=d_{t_i z_i}$. Put
\[
 Z(V)\quad\Longleftrightarrow\quad
 r(d_{z_1 t_2},\ldots,d_{z_l t_1})<l\qquad(l\ge2).
\]
The empty word passes and a singleton passes just for zero.
This is a path test as in~\cite[Proposition 5.5]{Q}, here applied
before introducing any field. Each proper sublist of edges is
independent even over the support directions. Peel a leaf of a
path and recover the corresponding first endpoint from its
incident edge, the neighboring first endpoint and the supports.

\topic{Independence of the test.}
Two copies $(t,z),(t',z')$ of $(a,b)$, with their first endpoints
jointly fresh over $a,b$, are matched to one another. In fact
$A=d_{at}=d_{bz}$, $B=d_{at'}=d_{bz'}$ and $P=d_{ab}$ are
independent by recovery from $a$. The directions $d_{tt'},d_{zz'}$
lie on $AB$ by triangles. The latter is also spanned by the former
and $P$, by the triangles through $t,z,t',z'$. Thus they coincide.
The triples just used are independent by freshness and recovery of
either endpoint of a copy from the other and $P$.

Change a copy to a jointly fresh one and adjoin the common shift
$d_{tt'}=d_{zz'}$ to both edge lists. They now span one another
by triangles on the two incident edges. The shift adds one to
each rank by freshness, since the absent endpoint can be recovered
using the shift and the one present. For a zero use the shift of
its one vertex. This works also for two edges. Comparing via a
third fresh list proves choice independence. It permits using the
defining occurrence itself for one letter if its first endpoint
is independent over the supports and other first endpoints and
all other copies are fresh over the defining data. Indeed replace
that occurrence by a fresh matched copy, using the same shift
argument.

Rotation and inversion preserve the test. A zero deletes, since
the two incident edges span the shortcut by a triangle and one
of them raises rank by one by the fresh zero vertex. For length
two with a zero, the two directions coincide precisely when the
other letter is also zero by independence of the auxiliary over
the other segment. For any $g$, $Z(gg^{-1})$ holds by the
two-copy matching identity. Also matched defining segments
$(a,b),(t,z)$ are equal in the sense that $Z((a,b)(z,t))$ holds.
Use the defining first occurrence and a fresh copy of the other,
reversed. The two-copy calculation about $(t,z)$ applies to
$(a,b)$ and the fresh copy, since $a$ is independent over $t,z$.
It identifies the two connecting directions.

For $Z(V)$ we have
\begin{equation}\label{ar:subst}
 Z(VW)\quad\Longleftrightarrow\quad Z(W)
\end{equation}
within the working lengths. For nonempty $V,W$ insert zeros at
the two breaks, with vertices $a,b$. The connecting edges on
the first path together with $d_{ab}$ form a circuit by $Z(V)$
with zeros and independence of proper sublists. Replace the
initial edge of this path by the chord without changing span.
Peeling the remaining path from the break contributes exactly
$|V|$ to rank, by recovery of each internal first endpoint with
the chord and second path held fixed. What remains tests $W$
with the two zeros. Empty words are immediate. Define $V=W$
by $Z(VW^{-1})$. Equation~\eqref{ar:subst} and rotation allow
insertion and deletion of adjacent inverse pairs. This gives
reflexivity, and inversion gives symmetry. Concatenating passing
differences and cancelling the middle word proves transitivity.
For substitution of equal words in a context cancel the matching
suffixes in the difference, rotate and cancel the prefixes.
These arguments use only bounded extra lengths.

\topic{Rank on word values.}
To prove commutation of independent letters we will locate
the direction of a commutator in two different flats. We thus
need a direction for a whole word, together with a criterion
for when it vanishes.
Insert a zero at the start, then contract the edges of the
cycle in order, leaving just the closing edge. Its rank in the
resulting minor will distinguish zero from nonzero words.

For each nonempty word $V$ on a joint list choose its own fresh
starting vertex $T_0$ and copies, jointly fresh across the list
over all fixed data. Contract the directions of the $l$ connecting
edges of the open path
\[
 T_0,\ (t_1,z_1),\ldots,(t_l,z_l),
 \qquad d_{T_0t_1},\ d_{z_i t_{i+1}}\quad(i<l).
\]
Use the closing direction $E_V=d_{z_l T_0}$ in this minor. For
the empty word use a loop. The contractions are independent even
over the fixed data and starting vertices, by recovering the
successive first endpoints. In the minor $E_V$ lies in the span
of the letter directions. Indeed successively apply triangles
through $T_0$ along the path, including the supports, skipping
zero steps. The triples with $T_0$ used here are independent by
freshness. Moreover $E_V$ is a loop exactly for $Z(V)$ by the
cycle with a zero appended, since contractions of the other paths
preserve the ranks on this path. Thus for a single nonzero letter
the closing direction is parallel to its original direction.

Equal words have parallel closing directions or both are loops.
For two nonempty words use starts $T_0,T_1$ and ends $z,z'$.
With a zero at each start, the cycle of their difference uses all
the contracted edges of these paths and $d_{zz'},d_{T_0T_1}$.
After contraction $d_{T_0T_1}$ is independent over the letter
data, so passage of this cycle puts $d_{zz'}$ in its span.
Before contraction $T_0,z,z',T_1$ are independent. Thus by
the forest property $d_{T_1z'}$ is spanned by $d_{T_0z}$,
$d_{zz'}$ and $d_{T_0T_1}$. In the minor both closing directions
are spanned by letter data, so $d_{T_0T_1}$ can be dropped from
this spanning relation after replacing $d_{zz'}$ by it. Reverse
the roles for the converse.

The joint ranks with fixed data are therefore intrinsic. Adjoin
a second path family jointly fresh over the first. Its contractions
preserve all ranks of the first and conversely by joint independence
of all free vertices over the fixed data and recovery along the
paths. Compare corresponding directions in the common minor.
For two unrelated choices use a third jointly fresh family. The
same independence permits deleting paths when taking sublists.
Thus rank inequalities apply jointly on all needed bounded lists.
In particular equal letters have the same point in the simplified
matroid. Reversing a path gives $E_{V^{-1}}$ with the same direction
as $E_V$ in joint ranks. Indeed reverse the given copies from
the same starting vertex, which is valid by recovery using the
supports. The old closing edge becomes contracted and the first
edge becomes the closing edge. For a rank calculation including
this word the underlying full edge list is unchanged and the same
number of independent contractions is subtracted. Apply this with
a separately realized copy of $V$, parallel to the first when
nonzero, to get the assertion.

We also have
\begin{equation}\label{ar:span}
 E_{VW}\in\operatorname{cl}(E_V,E_W).
\end{equation}
For nonempty factors take the path for $VW$ and let $z,y$ be
the last vertices of the prefix and full path. The prefix closing
edge $d_{T_0z}$ is in the span of a separately realized $E_V$
after contracting the prefix and the separate paths, by equality
of the words. This inclusion persists after contracting the suffix.
For the suffix start at $z$ and apply the same argument \emph{before}
contracting the prefix. Indeed $z$ is fresh over the fixed data,
the separate paths and the suffix choices. This puts $d_{zy}$ in
the span of $E_W$ also after contracting the prefix. The triangle
on $T_0,z,y$ before contractions gives~\eqref{ar:span}.
Together with inversion and substitution this proves that $g,h$
and $g,gh$ span the same flat, abbreviating directions by words
in rank calculations.

\topic{Commutation.}
A polygon of admitted segments $(a_i,a_{i+1})$ in cyclic order
has zero word whenever $a_1$ is independent over its edge directions.
Use the first defining occurrence and fresh copies of the remaining
letters. Their shifts $B_i=d_{a_i t_i}=d_{a_{i+1}z_i}$ for $i>1$
span the connecting edges. Indeed the first and last are $B_2,B_l$
and the intermediate ones are spanned by adjacent shifts by triangles
through $a_{i+1}$. The fresh choices ensure the required independence.
This applies to a matched rectangle $a,b,z,t$ since $a$ is independent
over $d_{ab},d_{at}$ by recovery. The opposite traversals are
inverse letters by matching, including the transverse matching.
Thus every letter $g=(a,b)$ has a commuting letter $k=(a,t)$
independent over $g$ and any other specified bounded list of
directions, by choosing $t$ fresh over all of them and $a,b$.

A rectangle only gives commutation with particular letters.
Its usefulness is that we can choose such a letter in a fresh
direction. We can then change the flat containing a commutator
without changing the commutator itself.

For independent letters $g,h$ take such a $k$ for $g$ independent
over $g,h$. The word $c=g^{-1}h^{-1}gh$ is unchanged on replacing
$h$ by $kh$, since $k$ commutes with $g$. By~\eqref{ar:span} its
direction lies in both spans of $g,h$ and $g,kh$. Their joint
rank is three by recovery of $k$ from $kh,h$. Thus $c$ lies in
the span of $g$. Apply the argument to $c^{-1}$ with a commuting
witness for $h$ to put $c$ in the span of $h$. This forces a loop,
so the test proves commutation.

For dependent nonzero $g,h$ choose letters $u,v$ with $g,u,v$
independent by successive fresh transverse choices. Then $u,v$
commute with $g,h$ and each other by the independent case.
Now $g,hu$ are independent by recovery of $u$ from $h,hu$,
and $v$ is independent over them. The preceding commutator
argument works for $g,hu$, since $v$ is a commuting witness
for each. Cancelling $u$ yields commutation of $g,h$.

Zero is immediate. Hence adjacent interchanges give commutative
signed arithmetic. One can allow, for instance, temporary tests
through $1000(S+1)$ for output length $S$, as each interchange
uses substitution in a single context and the commutator argument
uses only constant lengths. The rank constructions involve a
bounded number of such paths. All choices can be enumerated for
each test and none is retained.
\end{proof}

\begin{proposition}\label{gg:arithmetic}
In the high product case the extra prefix tests and polynomial
time calculations give either a nonempty list of subsets of $W$
of sizes between $m^c$ and $m^{1-c}$ for some absolute $c>0$,
or a nonempty list of prime field tables of the second kind in
Lemma~\ref{ar:prime}. The lists are transported by graph
isomorphisms taking $W$ to its counterpart and have size $m^{O(1)}$.
The output radius may be prescribed in advance and $\epsilon$
taken sufficiently small after Proposition~\ref{ar:step}.
\end{proposition}
\begin{proof}
It remains to locate a set of addresses with few differences.
Write $N=|\mathcal D|\le m^{1+2\kappa}$, $\rho=m^{-100\beta}$.
The undirected graph of admitted segments has at least $\rho N^2$
ordered edges. Each directed letter value occurs at least
$m^{1-\kappa}$ times by the independent witness test and matching
equality. Thus there are at most $N/\rho$ letter values. In the
contraction a bounded vertex flat has at most $F=m^{O(\kappa)}$
vertices including multiplicities, by taking the span together
with $T$ and counting witnesses per original entry.

We shall use segments from one common vertex $a$ as addresses.
Two of their other endpoints need not themselves be joined by
an admitted edge. Instead, many short paths between those
endpoints will give many representations of the same address
difference. The first step is to find a neighborhood with
enough such paths.

Call an ordered pair bad when it has fewer than $\rho^2N/128$
common neighbors. There is a vertex $a$ whose neighborhood $U$
satisfies
\[
 |U|^2-32\#\{\text{ordered bad pairs in }U\}\ge3\rho^2N^2/4 .
\]
Indeed average over $a$, using the mean degree and the common
neighbor bound. Keep as $D'$ the vertices of $U$ with at most
$|U|/8$ bad partners in $U$. Then $|D'|\ge3|U|/4$. Enumerate all
eligible $a$. Each $x\in D'$ receives the value $g_x=(a,x)$ as
an address on its original first entry. A fiber has at most $F$
vertices since equality fixes the direction, hence the line
through $a$.

For $x,y\in D'$ independent with $a$ there are
$\gg\rho^5N^3$ paths $x,b,t,c,y$ of admitted edges for which
$a,x,y,b,t,c$ are independent. First choose $t\in U$ nonbad
against both, then $b,c$ as respective common neighbors, avoiding
previous spans each time. The forbidden flats have size at most
$F\ll\rho^2N$. The polygon through $a$ and this path has zero word
by the forest property and the polygon argument. Thus $g_y-g_x$
is a sum of the four directed letters on the path. For fixed
$x,y$ a given tuple of four values allows at most $F^3$ choices
of internal vertices by recovery of each successive direction.
Tuples giving different differences are disjoint. The number of
distinct differences from these pairs is therefore at most
\[
 O\left((N/\rho)^4 F^3/(\rho^5 N^3)\right)
       =O(\rho^{-9}F^3 N).
\]
Pairs dependent with $a$ contribute at most $NF$ further values.

At least $|D'|/m^{2\kappa}$ original indices have addresses,
and the incidence bounds per index and address are $m^{2\kappa}$
and $F$, respectively. With $\beta$ small compared to $\delta$
of Lemma~\ref{ar:prime}, then $\kappa,1/C_1$ small compared to
$\beta$, all its input bounds hold.

All choices are made in a consistent order. Fix the absolute
radius and constants of Proposition~\ref{ar:step}, then $\epsilon$,
the signed parameters and radius of Lemma~\ref{ar:prime}, and
the rank allowance and predicate formats for the preceding
proofs. The moment and size constants can now satisfy the stated
strict inequalities. The additional predicates have fixed arity,
with all parameters in the original column set. They insert only
small fibers by the third rule at a pass. The arithmetic tables
and ranks have polynomial size in $m$, with constants depending
on the fixed allowances. For the original products one may sum
over all rows, or over row pairs, in polynomial time in $n,m$.
Extra choices before the scalar construction are just $T$ and
one vertex $a$. Taking all eligible choices and the outputs of
Lemma~\ref{ar:prime} proves the assertions.
\end{proof}

\subsection{Carrying the indices through the changes}
Use Proposition~\ref{gg:arithmetic} with the radius of
Proposition~\ref{ar:step}. Put $\theta=10^{-5}$. In the
nonterminal case apply part 2 of Proposition~\ref{ar:step}.

The change of alphabet takes only the current arithmetic table as
input. It is performed once per table, independently of the occupied
lists. At a common stage use all exits if there are any, and
otherwise use the new alphabet. In particular no list gets a
separate choice at each renewal. For each initial occupied
address $a_*$ keep one list. At the
first step use the values $a-a_*\in C$ and at every later step use the
current values in $C$. This restriction precedes either outcome,
including an exit at the very first step. If there is a new table
apply $\phi$ to those values. Count occurrences with multiplicity.
At the first change where an address carries more than $m^\theta$
distinct indices, descend to all such fibers in all lists. There
are at most $m^{.01+\theta}$ indices in it by the previous bound and
the one-step fiber estimate.

There is a distinction between the shifts used to count
survivors and the choices the algorithm records. One favorable
shift at each step is easy to find by averaging. Recording all
these shifts could cost too much. Instead we show that a single
initial address accounts for the survivors of the whole sequence.

To verify survival, only for counting choose at each step a shift
$z\in A-B$ retaining all occurrences for which $a-z\in B$. At least
the fraction $|B|/|A-B|$ can be retained by averaging. In this
auxiliary calculation apply $\phi$ to $a-z$. Include the retaining shift at a pending exit, without applying a map there. At any depth, choose a
surviving occurrence and use its \emph{initial} address as $a_*$. All
auxiliary survivors occur in that actual list. Indeed for current
auxiliary values $x,x_*$ of a survivor and of the chosen occurrence,
the recorded value is $x-x_*$. This is true at the first restriction.
If both survive the next shift, it lies in $C$ and
\[
       \phi(x-x_*)=\phi(x-z)-\phi(x_*-z),
\]
so the assertion persists even if the translated values coalesce.
This also works just before a possible exit $E$. Since
$\sum K_j\le2K_0$, some list retains at least
$m^{1-\epsilon}2^{-2C_2K_0}\ge m^{1-\theta/4}$ occurrences. The cap
$m^{\theta+\epsilon}$ on occurrences per address gives the required
lower bound on $|A|$ inductively. The upper bound follows from
$|A'|\le |Y|$ and the same geometric sum, taking $\epsilon$ small.
In particular $|Y-C|\le m^{1+\theta}$.

At an exit $E$ take all shifts $w\in Y-C$ and the indices having some
current value $b\in C$ with $b+w\in E$. Averaging gives at least
$m^{1-\theta/4}|E|/|Y-C|$ occurrences for one shift, hence at least
$m^{.009}$ indices. There are at most $m^\theta|E|\le m^{.991}$
indices by cancellation. Keep all choices passing these bounds.
At termination use a largest list by occurrence count, with all
ties and all occupied origins. With no changes use
the initial list. At least $m^{.999}$ indices survive by part~1 of Proposition~\ref{ar:step} and the occurrence cap per index. Give each index
the \emph{set} of all its remaining linear names. Equal nonempty sets
define classes of size at most $m^\theta$, since a single common name
occurs on all of them. The changes take $O(1+\log(u+2))$ additive steps.
Only the initial choice, one anchor and the final exit or part and
origin require addresses. Their total length is $O(u)$.

\subsection{Two crossing lines}

We return to the search on $W$. If arithmetic gave a descent we
continue the search there. Otherwise it gave classes of equal
names. We now describe the classes to use when the high product
was absent. In both cases we want to retain many columns, with
at most one from each remaining class.

In the absence of the high rank-three product, put $\delta=\beta/2$.
On independent triples $|\E g_i g_j g_k|\le m^{-\delta}$, and on
quadruples of rank at least three $|\Gamma|\le m^{-\delta}$. Descend
to any flat on two independent positions containing at least
$p^{-200}$ members, keeping all choices. Such a flat is small and
uses a two-position address. Otherwise discard loops and use the
nonloop parallel classes. Each has size below $p^{-200}$, since
any nonloop extends to an independent pair. In the arithmetic case
use the classes of equal names instead, descending to any class of
size at least $p^{-200}$ if available.

In either case of small classes take $210$ uniform rows independently
and keep the positions hit on every row and uniquely so in their
class. For $h$ positions before this selection, the expected number
lost to coincidences is at most
\[
          hp^{-200}(p^2+p\nu)^{210}=o(hp^{210}).
\]
Keep all lists giving at least $hp^{210}/2$ survivors. This costs
$O(d)$ bits at a leaf. In the arithmetic case we have at least
$2^{10^7\ell}$ selected positions by increasing $C_1$. In the other
case we have a set $S$ of size $M\ge mp^{210}/4$ with at most one
nonloop per parallel class. We now finish the search on this path.

The difficulty in estimating the fourth moment on $S$ comes
from quadruples on a single line. Our test only controlled
quadruples of rank at least three. We bound the number of large
products on lines through a fixed point by comparing pairs from
\emph{different} lines through that point.

\begin{lemma}\label{gg:cross}
In the latter case, for fixed even
$J\ge\max(4000,8/\delta,40/\gamma+4)$ and $C_1\ge10^5(J+1)$,
\[
          M^{-2}\sum_{i,j,k,l\in S\ \mathrm{distinct}}
                        |\Gamma(i,j,k,l)|^J=o(1).
\]
\end{lemma}
\begin{proof}
Write $c_{ij\cdots}$ for the probability of simultaneous ones.
We have $c_{ij}=p^2+O(p\nu)$ for distinct labels. Expansion on an
independent triple gives $c_{ijk}=p^3+O(p^2\nu+p^{3/2}m^{-\delta})$.
Thus $c_{ijkl}\le10p^4$ on a rank-three quadruple with every triple
independent, by a further expansion. On arbitrary distinct positions
$c_{ijk}\le2p^2$ gives
\[
       |p^2(1-p)^2\Gamma(i,j,k,l)-c_{ijkl}|\le24p^3.
\]
Hence $|\Gamma|=O(1)$ and any quadruple with $|\Gamma|\ge p^{1/4}$
lies on one line and has $c_{ijkl}\ge p^{9/4}/4$.

Fix $v\in S$. Let $r$ count ordered pairs $(w,k)$ extending with $v$
to such a quadruple and let $Z=\sum X_wX_k$ over these pairs.
Two pairs on different lines through $v$ have four distinct entries,
every triple independent and total rank three. Indeed each pair spans
$v$, while the other line meets its flat in $S$ only at $v$.
For each pair at most $p^{-400}$ partners lie on its own line. Thus
\[
 r^2p^{7/2}/16\le(\E X_vZ)^2/p\le \E X_v Z^2
                  \le10r^2p^4+2rp^{-400}p^2.
\]
Since $p\to0$, this gives $r=O(p^{-402})$. Including the choice
of the last point leaves $O(Mp^{-602})$ such quadruples. Their
normalized contribution is $o(1)$. The remaining collinear tuples
contribute at most $p^{-400}p^{J/4}$, by choosing the first two
points first, and those of higher rank at most $M^2m^{-J\delta}$.
Both tend to zero.
\end{proof}

\subsection{A small orbit under the action preserving the row law}

The selected positions in the arithmetic case carry distinct sets of
linear names. We first give the group calculation used on those positions.
A group on physical columns is called genuine here if it preserves
the multiset of restricted rows. On a system of disjoint classes we
require that the given action be induced by a genuine group permuting
these classes. This permits arbitrary kernels.

We seek a set of a size suitable for tuning, with few enough
translates to include all of them in the row list. This is
where preservation of the restricted rows helps. A bounded
number of sampled rows has only $2^{O(d)}$ possible images
even if the group is very large.

\begin{lemma}[Group inputs for the orbit calculation]\label{gg:models}
We use the following forms of the simple group and supported subgroup
results of~\cite[Lemmas B.1 and B.2]{HJ} and the primitive linear
result of~\cite[Proposition 9.3]{Q}. In the algorithmic assertions
the permutation domains and explicit input sizes are $2^{O(d)}$.
\begin{enumerate}
\item A faithful nonabelian simple permutation group of degree at most $2^d$
can be enumerated in $2^{O(d)}$ time or given an effective alternating
or classical presentation. In classical type the natural dimension
$r$ and field size $q$ satisfy $r\log q\le2d$. We can use the image
of $\mathrm{SL}_a(q)$ on the full space in linear type or on a
hyperbolic half with its paired action in form type, $r=O(a)$.
Outer automorphisms cost at most $O(d)$ bits in all cases, including the enumerated case.
\item In $\mathrm{SL}_a(q)$ above absolute rank a subgroup of index
$2^{O(d)}$ contains $\mathrm{SL}(U)$ fixing a complement pointwise,
of complementary dimension $O(1+d/(a\log q))$.
\item A primitive irreducible linear group $P$ on a prime field space $V$
with $|P|>|V|^{100}$ has a normal quasisimple subgroup
of index at most $|V|^5$.
\end{enumerate}
In a nontrivial group one can compute a minimal normal subgroup, its simple factors,
and the least normal subgroup leaving only composition factors
below a given order cutoff, in time $2^{O(d)}$. Subgroups of
a specified section are returned with full preimages.
\end{lemma}
\begin{proof}
Part 1 follows from~\cite[Lemma B.1]{HJ}, including the maps to
and from the given action. The bound there is $q^r<(2^d)^2$
for the matrix field in the classical case. In the form cases
use $g$ on the first half of the hyperbolic pairs and its inverse
adjoint on the second, fixing the remaining space. These maps
belong to the elementary group by perfection. The outer group
has order at most $3\log\mu(T)$ by~\cite[Lemma 4.20]{Y}, with
$\mu(T)\le2^d$. In part 2 use~\cite[Lemma B.2]{HJ} with index
$B$, giving complementary dimension $O(\log_q B/a)$.
This is an existence assertion. Below we search standard supports
of successive dimensions without finding this particular
decomposition. Part 3 follows from~\cite[Proposition 9.3]{Q},
already with exponent $40$.

For the algorithms use~\cite[Proposition 4.17]{Y}. A nonabelian
minimal normal group is a direct product of simple groups. One
minimal normal subgroup of that product and its conjugates give
the factors. For the order cutoff use the permitted-factor
residual of~\cite[Section A.4]{HJ} or~\cite[Section 9.1.1]{Q}.
The test on a composition factor uses the ratio of the orders
of its numerator and denominator. These procedures are polynomial
in the cover degree and the explicit length. For a simple quotient
of a subgroup of the cover, a faithful presentation of degree no
greater than the cover degree is obtained at the first strict drop
in the stabilizer chain as in Lemma~\ref{gr:degree}. Indeed multiply
that stabilizer by the denominator and traverse its cosets in the
numerator, retaining the original lifts. Use the log of the cover
degree for the parameter in part 1 if necessary.
\end{proof}

\begin{lemma}\label{gg:orbit}
Suppose a genuine group $P$ on at
least $2^{10^7\ell}$ selected columns is an image of a subgroup of
a product of linear groups of total natural bit dimension $O(d)$.
One can find a set $F$ and enumerate its orbit in $2^{O(d)}$ time with
\[
       200\ell\le\log|F|\le O(\ell),\qquad \log |F^P|=O(d).
\]
\end{lemma}
\begin{proof}
\topic{A transitive simple group.}
First suppose a nonabelian simple section $T$ of the given linear product acts transitively on at
least $2^{310\ell}$ disjoint classes of at most $2^{920\ell}$
physical columns each, with genuine lifts. We seek at least
$2^{310\ell}$ and at most $2^{O(\ell)}$ classes with $2^{O(d)}$
images. The quotient of the normalizer by $T$ times its centralizer embeds in the outer automorphism group. The bound thus extends to the normalizer, since the
centralizer has order at most the degree by transitivity and we have
the outer bound. If $\log|T|=O(d)$ take any subset of the required
size.

An alternating section has degree $O(d)$. Indeed the section occurs
in a subgroup of one linear factor by projection and kernel. Use
disjoint $l$-cycles, with $l=3$ or $5$ different from the field
characteristic. The $l$-part of $|\mathrm{GL}_r(q)|$ has log size
$O(r\log q)$, since only $q^{ej}-1$ contribute, where $e$ is the
order of $q$ modulo $l$, and their valuations are
$v_l(q^e-1)+v_l(j)$ by binomial expansion. This bounds the rank of
the elementary abelian section generated by these cycles. Grow a ball
from any class under all three-cycles. The first ball reaching the
required size overshoots by a factor $d^{O(1)}$ and moves only with
its center since the generating set is invariant under conjugation.

In classical type put $w=a\log q$. If $w<10^5\ell$ use the same
ball construction with the conjugacy class of an elementary shear
and its inverses. By conjugating an elementary lift, each element admits a lift differing from the identity by rank at most two. Hence there are $2^{O(w)}$ possibilities by the description with
two vectors and two covectors. The class can be generated by traversal
and generates $T$ by simplicity. If $aw<Cd$ for a fixed large $C$,
the order bound $\log|T|=O(aw)$ suffices.

Suppose then $w\ge10^5\ell$ and $aw\ge Cd$. Take any nontrivial
orbit $\Omega$ of the indicated $\mathrm{SL}_a(q)$. Its size is at
least $q^{a-1}-1$. Indeed the complex permutation module is nontrivial
on the last-column additive group since its conjugates generate.
All nontrivial characters occur once one does, by conjugation by
$\mathrm{SL}_{a-1}(q)$. In particular $\log|\Omega|\ge10^4\ell$,
taking $C$ large as $w\le2d$.

\topic{How the graph restricts a classical action.}
A sample of rows will mark a small fraction of $\Omega$.
We seek a subgroup $H$ on a small support whose translates of
these marks cover at least half of $\Omega$. The ratio of these
two sizes will force a large orbit of $H$. The small support
will let us describe images of a traversal inside that orbit.

Take $1600$ independent physical rows. Mark the classes in $\Omega$
having a member hit on every row. The hit count on the individual
columns has relative variance $o(1)$ by the pair probability bound
$(p^2+p\nu)^{1600}$ and the size of $\Omega$. Since the classes have
common size by transitivity, there exists a set $A$ of marked classes
with
\[
          p^{1600}/2\le |A|/|\Omega|\le2p^{680}.
\]
The stabilizer of the sampled words in the lifting group has index
at most $n^{1600}$. Its image preserves $A$, and the index bound
holds on pulling back to $\mathrm{SL}_a(q)$. Thus some decomposition
$V=B\oplus U$ has $\mathrm{SL}(U)$ fixing $B$ in the stabilizer of
$A$, with $b=\dim B=O(1+d/w)$. The point stabilizer similarly contains
a supported special linear group with complementary dimension
$c=O(1+d/w)$. Increase $c$ to at least one. Take $C$ so large that
$b+c+10<a/100$.

We have two different stabilizers to use. The first gives
freedom to move inside $U$ without changing membership in $A$.
The second lets us describe a point of $\Omega$ by a short frame.
The frame description can have repetitions, with equal
numbers of frames over all points by transitivity.

A uniform frame $(v_1,\ldots,v_c;\psi_1,\ldots,\psi_c)$ with
$\psi_i(v_j)=\delta_{ij}$ gives a uniform point of $\Omega$, since the
frame stabilizer is the supported group and the frames form one orbit.
On a summand of dimension $t$ call a frame good if both the projected
vectors and restricted covectors are independent. Failure probability
is at most $4q^{c-t}$ by testing nonzero linear combinations, each
uniform among nonzero vectors or covectors. Thus there is a frame
over $A$ good on $U$, as the failure probability is $o(p^{1600})$.

Write $U=C'\oplus D$, $\dim C'=4c+4$, and put $H=\mathrm{SL}(B\oplus C')$
fixing $D$. At least half the frames are good on $B\oplus C'$. Each
can be moved by $H$ to agree on $B$ with the chosen frame and be good
on $C'$. Indeed prescribe on $C'$ the difference between the original
matrix of evaluations on $B\oplus C'$ and the required one on $B$.
Realize any such matrix by the first $c$ coordinate vectors, appending
an identity in the next $c$ coordinates of the covectors. Two independent
lists of each kind with equal evaluation matrices are related by a
linear transformation. Map the vector spans in order, extend on the
kernels of the covector maps and then on lifts of a basis supplementing
their common image on the spans. A spare kernel direction permits
determinant adjustment. The same argument on $U$ moves the adjusted
frame to the chosen one while fixing $B$. Thus its point before this
last move already belongs to $A$. We have $|HA|\ge|\Omega|/2$.

Consequently some $H$-orbit has at least $2^{310\ell}$ points.
The support dimension $j=b+4c+4$ satisfies $jw=O(d)$, and a change of
basis conjugates $H$ to a standard supported subgroup. Scan these
subgroups in increasing dimension and all starting points. In the first
qualifying orbit take the first $\lceil2^{310\ell}\rceil$ distinct
points in a traversal ordered by the elementary generators. An image
is determined by the starting point image and the conjugated ordered
generators. The latter are specified by $O(j)$ transported basis
vectors and coordinate forms including their mates, of $O(w)$ bits
each. Thus there are $2^{O(d)}$ images even if an arbitrary subset of
that orbit would be too expensive.

\topic{Reduction to simple actions.}
If every $P$-orbit has size below $2^{200\ell}$, unite whole orbits
until this threshold is reached. Otherwise take a qualifying orbit
and a chain of invariant block systems from singletons to the whole
orbit, each step primitive on the preceding blocks inside a new
block under its stabilizer. For example take a smallest nonsingleton
block through a point in each quotient, by closing each possible
pair under the generators and equivalence. A finer block for its
stabilizer would give one for the whole action by translation.
Stop at the first block of size at least $2^{200\ell}$. Its
stabilizer has index at most $2^d$. Use the whole block if its size
is at most $2^{10^7\ell}$. Otherwise consider a minimal normal
subgroup of the induced primitive group, necessarily transitive.

In the nonabelian case it is a product of simple factors. On $s$
points there are at most $2\log s$ factors. Indeed successively adjoin
a factor increasing the orbit of a point. Each increase at least
doubles its size by commutation. After transitivity the remaining
factors centralize a transitive group, and their product has order
at most $s$. Thus specifying any subset of factors and a distinguished
last factor costs $O(d)$ bits. Stop the orbit growth when its union
of old blocks first has physical size at least $2^{200\ell}$. If
its size is at most $2^{10^7\ell}$ take this union. Otherwise stabilize
the preceding factor subset, last factor and enlarged orbit, at
index $2^{O(d)}$ by the count just given and one point. The preceding
product orbits are classes of physical size below $2^{200\ell}$.
The last factor acts transitively and faithfully on the classes and
the remaining action normalizes it. Apply the simple case.

An abelian minimal normal subgroup acts regularly and is elementary
abelian. Choose an origin at cost at most $d$ bits and use the resulting
prime field vector space $V$ with linear point stabilizer. In an
invariant series with irreducible factors take the first space $V_1$
of log size at least $310\ell$ and its predecessor $V_0$. Find the
series by minimizing nonzero cyclic spans in each quotient. In
$E=V_1/V_0$ a point now represents fewer than $2^{510\ell}$ physical
columns. Decompose $E$ into as many permuted direct summands as
possible. To find them, for each nonzero vector take a basis from its
orbit and join basis vectors occurring together in an orbit vector.
The component spans give the finest decomposition containing every
orbit vector in a summand, since any such decomposition must respect
these edges. Hence it is permuted. Trying a vector of an optimal
summand attains the optimum. If the summands have log size at most
$10^6\ell$, take enough to reach the target after lifting. There
are at most $2^{\dim E}$ possible sums. Otherwise stabilize one
summand $V'$ at index at most $\dim E$. Its induced group $P'$ is
irreducible and primitive linear, since any invariant subspace or
permuted decomposition would translate to a proper submodule or a
refinement on $E$.

If $|P'|\le |V'|^{100}$ take any $\lceil2^{310\ell}\rceil$ points.
Otherwise take the quasisimple normal subgroup $N$ from Lemma~\ref{gg:models}(3).
Its center has order at most $|V'|$. Indeed restriction to this abelian
normal subgroup is spanned by translates of a simple constituent, and
there is just one isotypic part by primitivity. Thus one constituent
is faithful, with image in the multiplicative group of its field
algebra. Hence $|N/Z(N)|>|V'|^{94}$, so $N$ is the smallest normal
subgroup leaving a quotient with all simple factors of order at most
$|V'|^6$. This identifies the residual to compute.
If all $N$-orbits are small, unite them to reach $2^{310\ell}$.
Otherwise partition a qualifying orbit into central orbits. If one
central orbit reaches that threshold, take any subset of the required
size in it. Its translates under $N$ are determined by the image of
one point. If there are fewer than $2^{310\ell}$ central orbits and
each is smaller than this, take the whole qualifying orbit. Otherwise
apply the simple case on the central orbits, now of physical size at
most $2^{820\ell}$. The index $[P':N]$ costs $O(d)$ bits.

In all cases lift by taking whole classes, using full preimages to
justify genuine movement on each preserved subsystem. The claimed
orbit is enumerated by traversal under the original generators.
\end{proof}

\subsection{Matching the leaves and balancing incidences}

A small orbit on one leaf does not by itself give a family
transported by graph isomorphisms. Different choices on two
equivalent leaves could produce different orbits. We therefore
compare the leaves first and make the choice just once in each
equivalence class.

Take the arithmetic leaves on both inputs together. For two leaves
with compatible field and dimension use all linear correspondences
between their spaces. For the distinct sets of names compute the
transporters of each pair by unary membership tests, including both
self tables. Impose the occupied collection of sets with multiplicities
and selection tags by Hypothesis~\ref{mk:operations}(a). The sets may
overlap. Each selected position is now specified by its set since
there was just one survivor in its class. On these positions compare
the multiset of binary words of \emph{all} original rows. Each
single-word test is a named comparison. Take the full preimage of
the answer in the linear action. All these operations concern a
linear space of log size $O(d)$ and explicit data of size $2^{O(d)}$.
Only after the word test is its image on positions genuine.

The resulting full transporters compose and are closed under inversion,
so nonempty transporters define equivalence classes of leaves. In
each class take one reference leaf, apply Lemma~\ref{gg:orbit} to its
self group and transport the entire orbit to every leaf by one
witness. The result is independent of that witness since the ratio of
two witnesses preserves the orbit. A graph isomorphism transports
leaf occurrences by carrying their actual parameters to their images.
Thus the resulting families with multiplicities are transported even
though the reference choice and the starting point of an orbit
traversal need not be preserved. In this calculation a basis of a
terminal space is used only to express the linear action. Changing
it conjugates the action and gives the same correspondences on the
physical positions.

At each descent the local choices have $O(u)$ bits and the new width
is at most $(1-c)u$. Choose $C_1$ so all the fixed power lower bounds
used for descents exceed $p^{-200}$ at $u>C_1\ell$. The explicitly
tested flat and class descents already satisfy this lower bound.
Summing the geometric series and adding $O(d)$ bits once for terminal
row choices and once for the orbit gives at most $2^{O(d)}$ indices,
also when paths have different depths. The pair tables concern only
this many leaves. Internal trials of a completed comparison are
absent from these indices. We have obtained a nonempty family of
subsets. Each subset has one of the following two kinds.
\begin{enumerate}
\item The log size is between $200\ell$ and $O(\ell)$.
\item The log size is at least $10^4J\ell$ and the estimate in
Lemma~\ref{gg:cross} holds.
\end{enumerate}

\topic{Spreading the incidences.}
The score estimates require control of how often a given
vertex occurs. Choose a list index uniformly and then a vertex
uniformly from its set. We want the probability of any one
vertex to be at most a polynomial in $d$ times $1/n$. We first
enforce a bound using weights and then return to uniform choices
within one bin.

Give each vertex capacity one. While total use is below $n/4$, run
the search afresh on the positive-capacity vertices, of which there
are more than $3n/4$. If $m_v$ is the number of incidences at $v$ in
the current list, assign every index of the list weight
$\alpha=\min_{v:m_v>0} c_v/m_v$, where $c_v$ is remaining capacity,
and subtract $\alpha m_v$ at $v$. Each round exhausts another vertex.
Compare the two sides' numerical totals, rejecting on disagreement.
By induction every isomorphism preserves the capacities and the
families constructed in every round. The number $N$ of indices,
including round tags, still has $\log N=O(d)$, and a common
denominator grows by a factor at most $N$ per round.

Discard weights below $1/(100N)$ at total incidence loss at most
$n/100$. Bin by kind, dyadic size and dyadic weight. Choose a bin
of greatest weighted incidence, breaking ties by a fixed numerical
order. There are $d^{O(1)}$ bins. If $a$ is uniform in the chosen
bin, then
\begin{equation}\label{gg:marginal}
             \E_a \frac{\mathbf1_{\{v\in S_a\}}}{|S_a|}
                         \le d^{O(1)}/n\qquad(v\in V).
\end{equation}
Indeed the probability of each incidence is at most four times its
old weight divided by the bin's weighted incidence, and the old
weights at each vertex sum to at most one.

\subsection{Tuning the smaller sets}

Intersect a set of size $s$ with the neighborhoods of $j$ independent
uniform vertices. The expected size of the intersection is $sp^j$.
Its logarithm is $\log s-j\ell$, so the remainder modulo $\ell$
is independent of $j$. We need a way to change this remainder
in order to keep the final expected neighbor count away from both
zero and one.

\begin{lemma}\label{gg:tune}
For a bin of the first kind with $m$ indices, after prescribing
$O(L)$ vertices and indices one can keep at least $m/2$ indices
and sublists $B_a\subseteq S_a$ with
\[
                    c_0\le p|B_a|\le 1/2
\]
for a fixed $c_0>0$. The sublists are transported by every map
carrying the family and the prescriptions to their counterparts.
\end{lemma}
\begin{proof}
Write $s=2^T\le |S_a|<2s$. Here $200\ell-1\le T=O(\ell)$.
Use the measure
$\mu(v)=\sum_a\mathbf1_{\{v\in S_a\}}/(ms)$ of mass at most two.
By~\eqref{gg:marginal}, $\mu(v)\le D/n$ with $D=d^{O(1)}$.
For any nonempty set $F$, write $d_F(z)=|F\cap N(z)|$. Coherence
and the pointwise cap give
\begin{equation}\label{gg:weighted}
   \int\left(\frac{d_F(z)}{p|F|}-1\right)^2d\mu(z)
         \le \frac Dp(1/|F|+\nu).
\end{equation}
In particular, for $s p^2/2\le |F|$ the right side is at most
$p^{190}$, since $\ell\gg\log d$ and $\ell=o(d)$. For every $a$,
\begin{equation}\label{gg:two}
 \iint\left|\frac{|S_a\cap N(v)\cap N(w)|}{sp^2}
                 -\frac{|S_a|}{s}\right|d\mu(v)d\mu(w)\le p^{90}.
\end{equation}
Indeed apply~\eqref{gg:weighted} first to $S_a$, then to
$S_a\cap N(v)$ when its size lies between $p|S_a|/2$ and
$2p|S_a|$. Cauchy--Schwarz bounds both mean errors, and the exceptional
first mass $O(p^{190})$ costs at most $O(p^{-2})$ per unit mass.

\topic{Changing the remainder.}
We will use two samples of centers. A target vertex survives
if it sees a center in each sample. In the count with multiplicity
the two sample sizes enter as a product, so their logarithms add.
By forming both samples from the current lists we can make the
current log size enter twice.

A state of nominal log size $t\in[T-2\ell,T]$ consists of at least
$.8m$ indices with $F_a\subseteq S_a$ and
$2^{t-1}\le |F_a|\le3\cdot2^t$. Start with all the sets at $t=T$.
We show how to pass to
\[
       t'=T+a_1+a_2-2\ell,\qquad
       a_i=t-q_i\ell+\log h_i,\qquad 100\le a_i\le\ell-L_0,
\]
where $q_i$ are bounded nonnegative integers, $h_i$ sufficiently
large fixed powers of two, and $L_0$ a sufficiently large absolute
constant independent of those powers.

For each of two independent samples draw $2h_i$ independent uniform
eligible indices. Activate each independently given its index with
probability $2^{t-1}/|F_a|$. From each active list take its intersection
with the common neighborhood of $q_i$ fresh independent vertices.
Keep multiplicities, even on repeated draws of an index. For the
resulting multiset of centers the mean size is $2^{a_i}$. Its relative
variance is at most $2^{-a_i}+O(1/h_i)+o(1)$ by the bound
$(p^2+p\nu)^{q_i}$ for distinct hits within a draw, independence
across draws and the cap $3\cdot2^t$ before masking. Thus both sizes
are within one percent of their means with probability above $.99$.
The expected counting measure divided by $2^{a_i}$ is at most
$p^{-3}\mu$ pointwise, by containment in the original sets and
$s/2^t\le p^{-2}$.

Let $Z_i(z)$ count centers adjacent to $z$ in sample $i$. For each
original $S_a$ take the new subset where both counts are positive.
First count with multiplicity $\sum_{z\in S_a}Z_1(z)Z_2(z)$.
By~\eqref{gg:two} and independence of the samples, the expected
absolute difference from $|S_a|p^2$ times the product of the two
\emph{actual} sample sizes is at most $p^{84}2^{t'}$.

To remove the multiplicities, condition on the indices and activations
before their fresh masks. Outside $\mu$-mass $O_{h_1,h_2}(p^{190})$
every drawn list satisfies $d_F(z)\le 2p|F|$ by~\eqref{gg:weighted}.
On this good set, writing $(z)_2=z(z-1)$, we have
\[
       \E Z_i(z)\le12p2^{a_i},\qquad
       \E (Z_i(z))_2\le 2(12p2^{a_i})^2.
\]
For distinct centers from one draw use the pair bound, and for
different draws use independent masks even at coincident centers.
The same bounds hold with $p$ replaced by one on the exceptional
set. The loss is at most $(Z_1)_2 Z_2+Z_1(Z_2)_2$. Averaging its
sum over the target sets amounts to integrating against $s\mu$.
After division by $2^{t'}$ the expected loss is therefore
\[
                O(p2^{\max a_i})+O_{h_1,h_2}(p^{187}).
\]
The first constant is absolute. Take $L_0$ large enough so that by
Markov's inequality the mean loss over targets is at most
$.01\cdot2^{t'}$ with probability above $.98$. The multiplicity
error obeys the same bound. With the sample size tests this gives
some choice with sizes between $2^{t'-1}$ and $3\cdot2^{t'}$ on
at least $.8m$ targets. Each transition uses the original target
sets afresh. Thus exceptions from previous states do not accumulate.

\topic{Choosing the successive sizes.}
We now use just two choices for the mean size of the second
sample. They differ by a factor of two, allowing one new binary
digit at each doubling of the remainder.

Fix integers $\omega>20$, $K>\omega+200$ and $L_1>L_0+K+10$.
Represent $x=t\bmod\ell$ in $[-\omega,\ell-\omega)$. Stop if
$x\ge\ell-L_1$. Otherwise use $q_i=(t-x)/\ell$ and
$\log h_1=K$, $\log h_2=K+e$ for $e\in\{0,1\}$. These choices are
admissible and
\[
               x'\equiv T+2x+2K+e\pmod\ell.
\]
After $\lceil\log(2\ell+2)\rceil$ formal steps the possible residues
contain a translate of consecutive integers covering more than a
period, by binary expansion of the bits $e$. Since the stopping
interval has length greater than one a formal path reaches it.
Follow this path up to its first hit. The recurrence uses nominal
sizes, independent of the deviations of actual list sizes.

Finally intersect all eligible lists with one common mask of
$(t-x)/\ell$ independent vertex neighborhoods. Their means lie
in $[2^{x-1},3\cdot2^x]$ and their relative variances tend uniformly
to zero by pair coherence. Some choice retains at least $m/2$ lists
in $[2^{x-2},4\cdot2^x]$, as required with $c_0=2^{-L_1-2}$.
All samples, activation bits and masks may be enumerated. Keep
every target index passing the prescribed size test at each step,
so no subset of the eligible indices has to be specified. For a
prescribed source history try the images of its sampled indices
and vertices, using the same activation bits. Even repeated indices
can be recorded by their occurrences in the family. Each step
uses boundedly many prescriptions since $T=O(\ell)$. Nominal tests
can be made by rational powers of $2$ and $p$ with integer exponents
of polynomial size, since only $O(\log d)$ doublings occur.
\end{proof}

\subsection{Scores on the original vertices}

For each of the two kinds of bin we now construct scores $z_i$ on a
uniform row list, with $i$ running over the original vertices. Write
$K=\E zz^t$ and $D=G^t G/n$. We want
\begin{equation}\label{gg:scores}
       K\preceq 2^{O(\ell)}D,\qquad
       \E |z_i|\ge c,\quad \E z_i^2\le C
       \quad\text{on at least }cn\text{ columns},
\end{equation}
where $\preceq$ denotes the positive semidefinite order.

The two moment bounds will keep many scores appreciable after
regularization. The matrix inequality serves a different purpose.
It lets us control the effect of taking products of independent
scores by using the coherence of the original columns.

For the first kind take the retained indices as rows and use
\[
                 z_i(a)=\sum_{v\in B_a}(X_{vi}-p).
\]
Integrality and Lemma~\ref{gg:tune} give $|z_i(a)|\ge c_0$. Row
coherence gives
$\E_i z_i(a)^2\le p(1-p)(|B_a|+\nu |B_a|^2)\le1$,
so at least half the columns have second moment at most two.
For a coefficient vector $b$, Cauchy--Schwarz gives
\[
      (b^tz(a))^2\le p(1-p)|B_a|\sum_{v\in B_a}(Gb)_v^2.
\]
Averaging and using $\Pr_a(v\in B_a)\le 4s d^{O(1)}/n$
by containment, the retained proportion and~\eqref{gg:marginal},
proves~\eqref{gg:scores}.

\topic{Using the fourth moment.}
On the larger sets we have no such bound on the expected
neighbor count. We multiply the entries at independent
vertices. After expanding the fourth power and averaging
also over $i$, we obtain each correlation on four distinct
indices to the power $J$, exactly as in Lemma~\ref{gg:cross}.

For the second kind take a uniform index $a$ in the bin and independent
uniform vertices $x_2,\ldots,x_J$. Conditional on $a$, set $S=S_a$,
$M=|S|$ and
\[
          z_i=\frac1{\sqrt M}\sum_{v\in S}G_{vi}\prod_{j=2}^J G_{vx_j}.
\]
To compute its moments take also $x_1=i$ uniform. Write $b_v$ for the
summands including the normalization, $Z=\sum_v b_v$ and
$U=\sum_v b_v^2$. Pair coherence and the identity
$G_{vi}^2=1+(1-2p)G_{vi}/\sqrt{p(1-p)}$ give
\[
 \E Z^2=1+O(M\nu^J),\quad \E U=1,\quad
 \operatorname{Var} U\le p^{-J}/M+O_J(\nu/p)=o(1).
\]
Also $\max_v |b_v|\le(p^{-J}/M)^{1/2}=o(1)$. The exact expansion is
\[
 Z^4=\sum_{v,w,k,l\ {\rm distinct}} b_vb_wb_kb_l
              +6UZ^2-3U^2-8Z\sum_v b_v^3+6\sum_v b_v^4 .
\]
The first sum has expectation $o(1)$ by Lemma~\ref{gg:cross} and
symmetry of $G$. The last two terms are $o(1)$ in mean absolute
value by the maximum bound and Cauchy--Schwarz. Replacing $U$ by one
in $UZ^2$ costs at most $o(1)\sqrt{\E Z^4}$ in expectation. Consequently
$\E Z^4=3+o(1)$, uniformly in the index. Interpolation bounds $\E|Z|$
below by a positive constant. Columns of second moment above $C$ have
total contribution $O(C^{-1/2})$ to this average, and on the rest
$\E|z_i|\le\sqrt C$. This proves the required fraction assertion.

Conditional on $a$, the Gram of the scores is
\[
 M^{-1}G_S^t (G_S G_S^t/n)^{\circ(J-1)}G_S
                       \preceq 2G_S^tG_S/M
\]
by absolute row sums, where $G_S$ denotes restriction to the rows in
$S$ and $\circ$ denotes entrywise powers. Averaging gives
$K\preceq 2d^{O(1)}D$ by~\eqref{gg:marginal}. For computation replace
$\sqrt M$ by $2^{\lceil(\log M)/2\rceil}$, costing a factor at most
two in absolute first moments and only decreasing the Gram.
All scores are then rational since $J$ is even.

\topic{A common norm bound.}
The two constructions have now given the same comparison with
$D$. The individual off-diagonal entries of $D$ are small, but
there can be $n-1$ of them in a row. A fixed entrywise power
makes the sum of their absolute values small in every row.

In both cases multiply scores on $r=\lceil3/\gamma\rceil$ independent
row positions. The moment bounds persist with changed constants on
the same columns. Schur positivity, replacing one factor at a time,
gives
\[
 K^{\circ r}\preceq 2^{O(\ell)}D^{\circ r},\qquad
        \|D^{\circ r}\|_{\rm op}\le1+n\nu^r.
\]
The resulting score list still has log size $O(d)$. Keep columns
passing the two moment tests and rescale by a fixed rational factor.
Calling the new scores $z$ again, we have $\E |z_i|\ge c$,
$\E z_i^2\le1$ and $\|\E zz^t\|_{\rm op}\le 2^{O(\ell)}$.

\subsection{Regularization and recovery of all vertices}

Two conditions of Theorem~\ref{mk:comparison}(ii) remain.
We need a constant bound on the Gram norm and separation of the
signs. The inverse below gives the norm bound for any restriction.
We first thin the columns so that the inverse acts almost like a
diagonal rescaling in mean square. This is what protects the
lower bound on the absolute first moments.

Put $K_0=\E zz^t$. Keep columns in the common neighborhood of
$q=O(1)$ independent vertices, where $\rho=p^q$ satisfies
$\rho\|K_0\|_{\rm op}=o(1)$ by choice of $q$. Each column survives
with probability $\rho$, and a distinct pair with probability at most
$(1+o(1))\rho^2$. A row of $K_0$ has sum of squares at most
$\|K_0\|_{\rm op}$ since $K_0^2\preceq\|K_0\|_{\rm op}K_0$.
Thus by variance for size and Markov for the off-diagonal sum some
trial retains $m=\Omega(n\rho)$ columns with restricted Gram $K_1$
satisfying $\|K_1-D_1\|_F^2=o(m)$, where $D_1$ is its diagonal part.
For the restricted vector $z'$ put
\[
       f=(I+K_1)^{-1}z',\qquad
       f-(I+D_1)^{-1}z'=(I+D_1)^{-1}(D_1-K_1)f .
\]
The Gram of $f$ has norm at most $1/4$ by $x/(1+x)^2\le1/4$.
Hence the expected squared norm of the right side is $o(m)$.
All but $o(m)$ columns pass $\E|f_i|\ge c/4$. Keep these columns.

Let $q_i$ be the sign of $f_i$, taking sign $+1$ at zero. If
$\Pr(q_i\ne q_j)<(c/16)^2$, then $\E q_i f_j\ge c/8$ by
Cauchy--Schwarz. But $\sum_j(\E q_i f_j)^2\le1/4$ by the Gram bound.
Thus the graph of conflicting pairs has bounded degree. One more
common neighborhood pin followed by deletion of both ends of every
surviving conflict keeps at least $pm/4$ columns on some trial.
Indeed the expected number of lost endpoints is $O(mp^2)$.
Do not recompute the inverse. The final set $T$ of size
$n2^{-O(\ell)}$ satisfies the assumptions on the scores in
Theorem~\ref{mk:comparison}(ii). Fix the above $q$ once.
Before the marked comparison require
\[
                         |T|\ge n p^{q+2}.
\]
Indeed the successful trial gives $|T|\ge pm/4$ with
$m=\Omega(np^q)$, which suffices since $p\to0$ in this range.
Discard any trial failing this check and require the same size
on the two sides. One can enumerate the pins and test the final
size and moment and
separation conditions directly. Rational inversion has polynomial
bit complexity by the determinant bound. Indeed the common
denominator in the capacity procedure can be multiplied by the
tight multiplicity in each round, giving at most
$1+n\lceil\log(N+1)\rceil$ bits. The chosen bin then gives a
uniform list. The even powers and dyadic scales give rational
scores of polynomial bit length. Clearing all their denominators
by a product still costs polynomially many bits. For integer
entries of at most $b$ bits the minors of order at most $m$ have
$O(m(b+\log(m+1)))$ bits by Hadamard's inequality. Use exact
elimination. No approximate norm decision is needed even on an
unsuccessful trial, since $K_1(I+K_1)^{-2}\preceq I/4$ always
and deletion takes a principal submatrix of this Gram.

Include an independent
uniform original vertex coordinate $v$ in the row list and the bit
$X_{vi}$ in each letter alongside the score. Check row counts, sizes and the displayed moment and separation tests on both inputs, rejecting mismatches of transported data. Use the actual one-column
marginals for the singleton comparisons. We obtain the movement of $T$
with its complete empirical law. The number of rows including
multiplicities is $2^{O(d)}$.

\topic{Recovering the other columns.}
We change the roles of rows and columns twice. First the
columns in $T$ give names to rows, possibly with repetitions.
A mask lets us refer to a surviving row by its name and the mask number.
We then use these named rows to distinguish all columns. Since
the same vertex can occur in both roles, we finish by identifying
the resulting actions on their common vertices.

Compare the occupied bit words of the original rows on $T$ with their
multiplicities. Each equal-word class has size at most
$2(n/(p|T|))^r=2^{O(\ell)}$. Indeed if $G_x$ is a representative
row, let $h=\mathbf1_TG_x/\|\mathbf1_TG_x\|_2$. Each row $G_y$ of
the class satisfies
$\langle h,G_y\rangle=\|\mathbf1_TG_x\|_2\ge\sqrt{p|T|/n}$.
Apply the Gram bound $1+n\nu^r\le2$ for the row tensors
$G_y^{\otimes r}$ to $h^{\otimes r}$.

Take a mask of rows hit by $q'$ independent uniform columns.
Use $q'=r(q+3)+4$ on every trial. By the size test the class
bound is at most $2p^{-r(q+3)}$, so its product with $p^{q'}$
is at most $2p^4\le p^3$. Delete every hit whose class has another hit.

For any two columns at least $np/2$ rows distinguish them by
coherence. The number of distinguishing hits before deletion has
relative variance at most
\[
           2/(np^{q'+1})+(1+\nu/p)^{q'}-1\le 2^{-\gamma' d}
\]
for some $\gamma'>0$. A fixed number of independent masks therefore
ensures, with probability $1-o(1)$, that every pair has at least
$np^{q'+1}/4$ distinguishing hits in some mask, by Chebyshev and a
union bound over pairs. In each mask the expected \emph{total}
deletion count is at most $2np^{q'+3}$ by the pair bound. By Markov,
with probability $1-o(1)$ no mask loses as many as $np^{q'+1}/8$
rows. The surviving union therefore separates all columns.

Enumerate the masks and test separation. In the action on occupied
row words impose the hit counts of each mask. A surviving occurrence
is determined by a word and a mask number. Require agreement of
repeated occurrences. Compare the occupied column words on these
occurrences. They are distinct, hence give an action on all vertices.

Throughout use Hypothesis~\ref{mk:operations}(a) with the full pair
tables of named word tests and keep the inverse images in the
attained action. Impose agreement with $T$ and with the surviving
row occurrences by testing the two incidence relations identifying
each of these positions with its actual vertex. Both actions on
each relation are now given over the same group. Impose the
prescribed vertex images and adjacency on ordered vertex pairs.

The pins on auxiliary family indices were used only to construct
the scores. We need no action of the returned group on those
indices and impose no further conditions on them. The extra
row permutations of a synthetic empirical law cannot create a false
answer. When only the graph transporter is required we may forget
auxiliary index choices after these tests. Every graph map carries
the source prescriptions to one of the target trials, and every
surviving motion on vertices is a graph map.

\begin{proposition}\label{gg:graph}
Using Propositions~\ref{gr:marked} and~\ref{jw:actual}, the graph
transporter for $\ell\le d/L$ can be computed in time $2^{O(dL)}$.
\end{proposition}
\begin{proof}
Proposition~\ref{jw:actual} supplies the word operations in both
ranges. The first range was proved directly after Lemma~\ref{gg:coherence}.
In the second range the search and saturation use $2^{O(d)}$ explicit
indices and at most
that many completed comparisons. Tuning uses $O(L)$ choices of $O(d)$
bits each. The subsequent masks cost $O(d)$ further bits. All new laws
have log size $O(d)$, so each completed operation costs $2^{O(dL)}$.
This also bounds the product of the trial count and that cost.
Merge the successful graph cosets by~\eqref{eq:merge}.
\end{proof}

\section{Obtaining vertices from short lists}\label{sec:sparse}

Throughout this section $\ell>d/L$ and the recognition test of Lemma~\ref{lem:recognize} has failed. Put
\[
 K=\log k,\quad H=\lceil\sqrt{dL}\rceil,\quad M=\max(\lambda,\mu).
\]
Then $H=o(\ell)$, $M/k=O(h^{-1/2})$ and $\mu\sim k/h$. We will prescribe $O(L)$ vertices. Each list used in Lemma~\ref{lem:lists} will have size $2^{O(H)}$. We say we have \emph{obtained} a set if we have computed the possible maps on it under the tests to date, with the required preimages. Finding a subset for which we know no such maps is insufficient.

Our first objective is a component that we can obtain from one
pin after prescribing the samples that define it. The component
must meet enough neighborhoods for tuples of its vertices, and
vertices of other such components, to identify further vertices as
unique common neighbors. The important size here is $h=n/k$.
A uniform vertex of the graph has on average $t$ neighbors in a
set of $ht$ vertices. This lets us arrange many connections while
keeping each list short.

We first prove the joining lemma common to both ranges of $K/\ell$.
The two constructions that follow supply the samples and finish
the comparison in their respective ranges. In both, probability
is used to prove existence of a short sequence of instructions.
Proposition~\ref{sp:comparison} explains how to find and transport
such a sequence.

\subsection{Joining components}

Suppose we have a set $X$ of order $ht$, where $\log t=\Theta(H)$, and can draw fresh sets $Y$. Use one copy of $X$ and a separate copy of $Y$ for each draw. Keep the edges between $X$ and each $Y$ only at vertices having degree at most $Ct$ on the $Y$ side and $t^3$ on the $X$ side in that draw.

If we prescribe the image of one vertex, we can obtain its entire component by breadth-first search, comparing lists at each level by Lemma~\ref{lem:lists}. Take the lists separately at each owner and draw number. Process each reached vertex of this bipartite graph once, using all owners at a given distance together. Compare the side and draw colors and impose equality of the underlying vertices across copies. A match of two occurrences must then agree on the underlying vertex, even when the two occurrences are processed at different stages. We show how few draws can suffice.

For the analysis, divide the vertices already connected into parts
of size $s$, allowing several parts in one component. A single
vertex of $Y$ adjacent to many parts joins every pair among them.
The first hypothesis supplies many such witnesses. The second
controls how often two witnesses give us the same pair of parts.

\begin{lemma}\label{sp:join}
Let $X_0\subseteq X$, $|X_0|\asymp ht$, and $1\le B=h^{o(1)}$. Suppose $\E|N(a)\cap Y|^2=O(t^2)$ for $a\in X_0$. For every $X'\subseteq X_0$ of size $hW$, $W\ge\sqrt t$, partitioned arbitrarily into parts of size $s\le\sqrt{h/t}$, suppose the following holds before the degree tests.
\begin{enumerate}
\item There are in expectation $\Omega(ht)$ witnesses $y\in Y$ meeting at least $cW$ parts by adjacency, with $|N(y)\cap X'|\le C W$ and $|N(y)\cap X|\le Ct$.
\item For any two pairs of distinct endpoints in $X'$ the expected number of ordered distinct witnesses meeting the first and second pair respectively is $O(B(t/h)^2)$. Here the two pairs may coincide.
\end{enumerate}
We may restrict the witnesses in both conditions to the same chosen subset. With $O(L)$ draws some component contains $\Omega(h\sqrt t/B)$ members of $X_0$.
\end{lemma}
\begin{proof}
Assume each part lies in a component already formed. Let $Z_{UV}$ count only the chosen witnesses satisfying all the bounds of item 1 that are common neighbors of different parts $U,V$ after the degree tests. Before the tests their total expected count over ordered pairs is $\Omega(htW^2)$. The expected number of edges lost at $X'$ is $O(hW/t)$ by the second moment. Each loses at most $2CW$ contributions. The other degree test loses none of these witnesses. Also
\[
 \sum_{U\ne V}\E[Z_{UV}(Z_{UV}-1)]
 \le (hW/s)^2s^4 O(B(t/h)^2)=O(Bs^2t^2W^2).
\]
Take $s\le s_*=\lfloor c_0\sqrt{h/(Bt)}\rfloor$ for small fixed $c_0$. Subtracting half this bound leaves $\Omega(htW^2)$ distinct ordered pairs in expectation.

This is the reason for the cap $s_*$. Below it, counting witnesses
with multiplicity still gives the right order of magnitude for the
expected number of pairs reached. To see the quadratic growth, we now count
the parts reached from one part, then count $s$ vertices in each.

For a uniformly chosen part $U$ the number $D_U$ of other parts reached has mean $\Omega(Wst)$ and second moment $O((Wst)^2)$, since
$D_U\le CW\sum_{a\in U}|N(a)\cap Y|$. Cauchy--Schwarz gives a draw in which a fixed fraction of the parts reach $\Omega(Wst)$ others. Their components have at least $c_1Wts^2$ members of $X'$ each, even if some of the parts were previously connected.

At $s_*$ this proves the claim. Otherwise repartition these components into parts of size $\min(s_*,\lfloor c_1Wts^2/2\rfloor)$, discarding remainders. At least a fixed fraction of $X'$ survives. Starting with singletons, the sizes reach two and then at least square until capped. In $O(L)$ rounds we lose at most a polynomial factor in $d$, leaving $W\ge\sqrt t$. The parts, discards and witness restrictions occur only in the proof.
\end{proof}

\subsection{When the ratio of the logarithms stays bounded}\label{sp:bounded}

Pass to a subsequence with $K/\ell\to x<\infty$ and $M/k=h^{-y+o(1)}$. Then $x\ge1$, $1/2\le y\le1$, and $x\le5$ if $y<1$, by~\eqref{eq:norm} applied to $\lambda-\mu$. In estimates on this subsequence $F$ denotes a factor $h^{o(1)}$ which may increase.

We first specify the sampling property needed. The parameters of an instruction include its pins. Every instruction commutes with relabeling when its parameters are transported.

\begin{lemma}\label{sp:law}
After passage to a further subsequence if necessary, with $O(L)$ instructions with a bounded number of pins each, one can draw sets $Y$ with a bounded number of further pins per draw, so that for some $t$ with $\log t=\Theta(H)$ and analytical subsets $\widehat Y\subseteq Y$,
\begin{align*}
 \E |Y|^2&=O((ht)^2), &\E|\widehat Y|&=\Omega(ht),\\
 \Pr(a\in\widehat Y)&=O(t/k),&
 \Pr(a,b\in Y)&\le F(t/k)^2\qquad(a\ne b).
\end{align*}
Only the support of the distribution on $Y$ needs to be enumerated.
\end{lemma}

The hats separate the analysis from the comparison. We can use
$\widehat Y$ to certify the presence of many witnesses. We must
use $Y$ itself for upper bounds on losses at the degree tests,
because the comparison sees every edge of the sample.

We first deduce the comparison. Write $e(S)$ for the number of ordered edges inside $S$. Then $\E e(Y)\le hFt^2$ and by~\eqref{eq:square}
\[
 \E\|A1_Y\|_2^2\le k\E|Y|+\mu\E |Y|^2+M\E e(Y)=O(nt^2)
\]
in the Euclidean norm. Delete from $\widehat Y$ vertices with second moment against a fresh draw greater than $C_0t^2$. For large $C_0$ the marginal bound shows that we retain $\Omega(ht)$ in expectation. Draw $X$ from this same law, with $X_0$ its retained subset. With probability bounded below, $|X_0|\asymp |X|\asymp ht$ and $e(X)\le C_1hFt^2$, by the second moment and Markov's inequality. Condition on this event.

For $X'$ as in Lemma~\ref{sp:join}, a uniform vertex has mean $W$ neighbors in $X'$ and variance at most $W+o(W^2)+Me(X)/n=o(W^2)$. Indeed $Me(X)/n\le C_1(M/k)Ft^2\le h^{-y+o(1)}$. The same calculation applies to $X$. The expected number of pairs of neighbors in a common part is $O(Ws/h)+Me(X)/n=o(W)$. The probability of even one adjacent pair among the neighbors in $X$ is $o(1)$. Thus all but $o(n)$ vertices meet the first witness requirement and have only nonadjacent endpoints.

Restrict to these vertices in $\widehat Y$. We lose $o(ht)$ in expectation. Each relevant pair has only $\mu$ possible witnesses, giving condition 2 with bound $\mu^2F(t/k)^2$.

The lemma supplies a set $T\subseteq X_0$ in one component with $|T|\ge h^{1-o(1)}$. Its members have marginals $O(t/k)$ even after choosing the joins, since they lie in the conditioned $X_0$.

\topic{From a component to unique neighbors.}
A vertex in $N(T)$ has at least one possible witness in the
component, namely a neighbor in $T$. A second vertex can share
such a witness only if $T$ meets their common neighborhood.
We exploit the
difference between these two events by independent repetitions.

Now $\|A1_T\|_2^2\le k|T|+\mu |T|^2+Me(X)\le kh^{1+o(1)}$, whence $|N(T)|\ge nh^{-o(1)}$. Repeat independently $b=\lceil20d/\ell\rceil$ times. Writing $p_v=\Pr(v\in N(T))$, the expected size of the intersection of these neighborhoods is
$\sum_v p_v^b\ge n(\sum_v p_v/n)^b\ge nh^{-o(1)}$.
Here $b$ stays bounded on this subsequence. The expected number of ordered distinct pairs sharing a neighbor in the respective $T$ in every repetition is at most $n^2(O(tM/k))^b=o(1)$. Subtract the rival count from the intersection size before taking expectations. Thus for some choices, tuples taking one vertex from each obtained component identify at least $nh^{-o(1)}$ vertices as their unique common neighbors. We use every such tuple, without identifying $T$.

If the obtained set has density $g\ge h^{-o(1)}$, all but $o(n)$ vertices have at least $kg/2$ neighbors in it by~\eqref{eq:norm}. For each such vertex, $b$ independent choices among these neighbors exclude every rival with positive probability since $n(2M/(kg))^b=o(1)$. Adjoin all unique outputs and iterate.

At stability any remaining vertices have fewer than $k/2$ obtained neighbors by the same argument. A set of size $o(n)$ cannot have minimum internal degree $k/2$ since its average degree is at most $o(k)+\rho$. This finishes the comparison given Lemma~\ref{sp:law}.

\subsection{Constructing the distribution in Lemma~\ref{sp:law}}

Our target density for $Y$ is of order $t/k$. Intersecting with
one more pin neighborhood would multiply a marginal probability
by $1/h$. Since $H=o(\ell)$ and $\ell=\log h$, this step is too
coarse to tune $\log t$ to order $H$. We will combine intersections
with neighborhood unions. The following estimates control the
accuracy of one such operation and its effect on pair probabilities.

For $y=1$ a basic random set is the neighborhood of a uniform pin, of rate $q=1/h$. For $y<1$ take the neighborhood union of the set supplied by Lemma~\ref{sp:smooth} in the appendix, and put $q=\E|T|/h=h^{-\alpha+o(1)}$ there. In both cases put $Q=-\log q$.

For a bounded nonnegative integer $a$, a mask of order $a$ is the intersection of $a$ independent basic sets, with order zero giving the whole domain. We allow the union of $2^s$ independent copies for bounded nonnegative $s$ when $a>0$. Its nominal rate is $\gamma=2^s q^a$, with $s=0$ when $a=0$.

Here are the estimates used below. A mask has single and distinct pair probabilities at most $F\gamma,F\gamma^2$. On any fixed set $S$ of density $u\ge 2^{1000}q$ the average absolute error of the single probabilities divided by $\gamma$ from one is $o(1)$. The average positive excess of the normalized distinct pair probabilities over $1+O(d^{-40})$ is $h^{-\Omega(1)}$.

For ordinary masks this follows from $\mu/(k/h)\le1+O(1/h)$ and the edge fraction at most $1/h+\rho/(nu)$ by mixing. For the other masks write $P=A/k$, $m=\E|T|$,
\[
 a_i=(n/m)\Pr(i\in T),\qquad B_{ij}=(n/m)^2\Pr(i,j\in T)\quad (i\ne j),\quad B_{ii}=0 .
\]
Normalized hit counts have means $Pa$, with distinct-witness products $PBP$. The means of $a,B$ are $1,\le1+d^{-40}$ respectively. Writing $P=J/n+E$ with $\|E\|\le Fh^{-1/2}$, the terms with one $E$ have average absolute value $O(F/\sqrt{hu})$ on $S$ or $S^2$ by Cauchy--Schwarz. The term with two has average at most $\|E\|^2\|B\|_F/(nu)=O(F/(hu))$.

Equal witnesses at distinct targets contribute at most $F(1+h^{1-y}1_{\rm edge})/m$, bounded by $F$ since $\alpha\le y$, with polynomially small average by mixing. Replacing a single count by a hit costs $O(Fq^2)$ before normalization by counting distinct pairs. In the smooth case $u\ge h^{-1+\eta}$ for fixed $\eta>0$, all errors except the $d^{-40}$ term are polynomially small.

Fixed powers preserve the assertions by factoring differences of powers, keeping the constant $1+O(d^{-40})$ separate. Fixed unions follow by summation and subtraction of double hits. In particular on the whole domain the single error is polynomially small.

\topic{One expansion.}
A vertex of the new set must have a witness in the masked set
$Z$. The mean of the witness count should be close to $v$. The
loss when replacing the count by the indicator of a hit is
controlled by the number of ordered pairs of distinct witnesses.

Intersect $S$ with a fresh mask to obtain $Z$, put $D=A1_Z$, $v=ku\gamma$, and retain
\[
             S'=\{w:D_w>0,\ |N(w)\cap S|\le2ku\}.
\]
For a positive mask order, $u\ge2^{1000}q$ and $2^{1000}q\le v\le2^{-1000}$, using normalized averages and norms here,
\begin{equation}\label{eq:expand}
 \E(|Z|/(hv)-1)^2<2^{-100},\quad
 \|\E D/v-1\|_2<2^{-100},\quad
 \E\overline{D(D-1)}\le 2v^2 .
\end{equation}
Indeed the diagonal in the first estimate costs $(1+o(1))/(hv)$. For the second apply the restricted norm to the masked mean vector, giving error $o(1)+F\rho/(k\sqrt u)$, with $F=1+o(1)$ for the single probabilities of ordinary masks where $\rho/k\le k^{-1/2}+h^{-1+o(1)}$. In the last estimate the nonedge term is at most $\mu\E |Z|^2/n$ and the edge term in units of $v^2$ is at most $F(M/k)(1+\rho/(ku))=o(1)$.

The cutoff deletes a fraction at most $(\rho/k)^2/u$ of potential positions. By the second estimate its expected cost is less than $2^{-80}nv$. Hence $|S'|$ lies between $nv/2$ and $2nv$ with probability above $.99$, by the size estimate and the factorial loss.

Two independent such outputs on fixed inputs have intersection size within a factor two of $nv_1v_2$ with probability above $.99$. Indeed $\overline{\min(1,\Pr(w\in S_i')/v_i)}>1-2^{-70}$ by~\eqref{eq:expand}, giving the lower expectation bound. The upper bound $\overline{D_1D_2}/(v_1v_2)$ has expectation within $2^{-90}$ of one.

In its expansion by~\eqref{eq:square} the term $\mu |Z_1||Z_2|/(nv_1v_2)$ is within $2^{-45}$ of one in mean absolute error. The only negative contribution possible comes from $\lambda<\mu$ in the ordinary case. Its mean magnitude is $O(1/h+\rho/(n\sqrt{u_1u_2}))=o(1)$ by mixing. In detail, write $R$ for the upper bound, $U$ for the displayed $\mu$ term, and $J_-$ for the magnitude of the negative term if present, zero otherwise. Then
\[
 \E|R-1|\le |\E R-1|+2\E(1-R)_+
       \le |\E R-1|+2\E|U-1|+2\E J_- .
\]
The normalized intersection is bounded by $R$ and has mean at least $1-2^{-69}$ by independence. Thus both the mean absolute deviation of $R$ and its mean excess over the intersection are less than $2^{-40}$. Markov's inequality gives the claim.

\topic{Two expansions.}
Choose successive nominal densities $v_1,v_2$ with at least twice the preceding logarithmic margins. Empty the second output on failure of the first size test. Write $\gamma_i$ for the two mask rates, so $v_2=kv_1\gamma_2$.

Every vertex has probability at most $2Fv_1$ of entering the first output, by its degree cutoff. Conditional on the accepted first output, each vertex that passes the second cutoff has at most $4kv_1$ possible witnesses. This gives a single bound $4Fv_2$ and a bound $(4kv_1)^2 F\gamma_2^2$ for a pair with distinct witnesses.

For one common witness average over the first output. Its probability of occurrence and survival of the second mask is at most $2F^2v_1\gamma_2$, even with the first size test imposed as an indicator. There are at most $M$ choices. Since $M/k\le Fq\le Fv_2$, the total distinct pair bound is $Fv_2^2$ after increasing $F$.

\topic{Adding two deficits.}
Measure a deficit by the negative logarithm of the density.
At the level of nominal densities a mask adds $aQ-s$ to the
deficit, and a neighborhood union subtracts $K$. On the event
that the intersection has the size estimated above, its deficit
is the sum of the two nominal deficits up to bounded error.
We combine five expansions so that the resulting operation can
be iterated as addition modulo $Q$ with bounded error.

Represent a stored set of density $u$ by $c=-\log u$. Start at zero. On each of two stored sets independently perform two expansions, with nominal updates $c\mapsto c-K+aQ-s$. Let $D_*$ be the sum of the final two nominal deficits. Intersect these outputs to give $U$, and expand once more with an unshifted mask of order $a_5\ge0$ to obtain deficit $c'$ close to $D_*-K+a_5Q$.

Choose every nominal representative in $[3000,Q-3000]$. Shifts from $\{20000,40000,\ldots,160000\}$ suffice since at most one is excluded per circular interval, with two exclusions at the fourth shift to allow the fifth step. The first four orders are positive and the fifth, used without clipping, is nonnegative since $K\ge Q-o(1)$ and $D_*\le2Q-6000$. All orders are bounded here.

For clarity, $U$ may be too thin to apply~\eqref{eq:expand}. Its density is within a factor eight of $u_*=2^{-D_*}$ with probability above $.95$ by conditioning on the first sizes and using the intersection estimate. Its single and pair probabilities are at most $Fu_*,Fu_*^2$ by independence.

Thus we may choose such a $U$ with the global fifth-mask single error and pair excess still polynomially small on $U,U^2$, by averaging absolute errors and Markov's inequality. Likewise $e(U)\le n^2u_*^2h^{-1+y/3}$. Here $nu_*=h(k u_*q^{a_5})/q^{a_5}\ge2^{3000}$, so
the pair normalization is valid even at the smallest allowed size.
Write $u=|U|/n$, $v=ku q^{a_5}$. The same size variance estimate applies, and the edge term of the factorial estimate relative to $v^2$ is now $O(Fh^{-2y/3+o(1)})$. We may thus take the full neighborhood union after the mask to get $|c'-(D_*-K+a_5Q)|\le4$.

Consequently $\phi(c)=5K-c\bmod Q$ admits addition with positive error between $1$ and $E_0=10^6$, the sum of the shifts up to four bits. Translating all shift choices by $20E_0$ allows a single addition with error between $40E_0$ and $1000E_0$.

\topic{Choosing the scale.}
The addition has a bounded error each time it is used. The first
task is to get a small step whose length still exceeds that error.
We can then store successive doublings and approach the target
using the stored steps in decreasing order.

For later use we spell out the arithmetic. Given addition as above on a circle of circumference $Q$, $H=o(Q)$, $Q=o(H^2)$, we can approach any target in $[3H,Q-3H]$ within $H/10$ using $O(L)$ additions.

By pigeonholing, a positive multiple at most $\lceil100Q/H\rceil$ of the initial value has signed residue of magnitude at most $H/100$. Compute it by binary addition. The error even in the unfolded expression is $O(E_0Q/H)=o(H)$. If its magnitude is at most $10E_0$, double once with the larger shifts. We now have magnitude $b_0$ between $10E_0$ and $H/50$.

Work toward the target in this orientation, using its distance from zero in that direction. Double while the predicted sum fits, storing the lengths. They grow at least $1.9$-fold. Descend through the smaller lengths adding each when its predicted sum fits. Overshooting terminates with error at most $E_0$. Otherwise the final residual is at most $b_0+O(E_0\log d)$, since consecutive lengths satisfy $b_{i+1}\le2b_i+E_0$ and each addition loses at most $E_0$. No wrap occurs.

Choose the target among $3H,8H,\ldots,28H$ at circular distance at least $2H$ from each $iK$, $1\le i\le5$. Each excludes at most one target. Take two further successful unshifted expansions on the resulting entry. Its new deficit $c$ satisfies
\[
 \theta=3K-c-jQ\in[H,30H],\qquad
 (iK-\theta)\bmod Q\in[H,Q-H]\quad(1\le i\le3)
\]
for some integer $j$. From this fixed entry perform two fresh unshifted expansions and finally intersect with a fresh mask of order $a_3$. Indeed the two successive deficits can be chosen as the residues of $2K-\theta,K-\theta$ respectively, leaving $a_3\ge0$ with $kv_2 q^{a_3}=2^\theta=t$.

\begin{proof}[Completion of the proof of Lemma~\ref{sp:law}]
The twice expanded set has expected size $\Omega(nv_2)$, second moment $O((nv_2)^2)$ by~\eqref{eq:expand} and $|N(Z)|\le k|Z|$. Its marginals $p_z$ satisfy $\overline{(p_z-2v_2)_+}=o(v_2)$ since the second normalized mean error tends to zero with the $H$ margins, conditional on any accepted first set. Multiplication by the final mask of rate $\gamma=q^{a_3}$ changes this estimate to $o(v_2\gamma)$ at threshold $2v_2\gamma$, by the polynomially small global single error and $p_z\le Fv_2$. Remove analytically those positions with marginal above $4v_2\gamma$, losing $o(ht)$ in expectation.

For the second moment retain the baseline $(1+O(d^{-40}))\gamma^2$ against the actual sum of the distinct pair probabilities before masking, which is $O((nv_2)^2)$. Only the positive excess over this baseline needs the pointwise bound $Fv_2^2$. Its contribution is $O(Fh^{-\Omega(1)}(nv_2\gamma)^2)=o((ht)^2)$, and the diagonal costs $O(ht)$. The distinct pair bound follows by independence. Size tests use integer cutoffs, which may be enumerated with the pins. This proves the lemma.
\end{proof}

\subsection{When the logarithm of the degree is large}
Assume $K\ge10^5\ell$. We must avoid paying for $\Theta(d/\ell)$ fresh pins at each of $\Theta(L)$ steps. We first prepare three sets, called pools, which will be reused.

There are two distinct uses of pools. The first three serve in
choosing the scale $t$. After fixing a set $X$ of the required
size, we choose two new pools for joining its components. In each
use, many of the pin neighborhoods that would enter a fresh
intersection are incorporated once and for all into a pool.

All neighborhoods are open. For every two distinct vertices the codegree is $(1+O(2^{-d/8}))k/h$ in this range. Indeed \eqref{eq:norm} gives $|\lambda-\mu|\le2\rho=O(n^{1/4}\sqrt k)$ and then the average over second vertices is $k(k-1)/(n-1)$. This gives the assertion with ample slack.

Thus intersection of $j=O(d)$ independent uniform pin neighborhoods, denoted $R_j$, has marginal $h^{-j}$ and distinct pair probabilities $(1+O(2^{-d/9}))h^{-2j}$. For any fixed set $F$ of size $f$ the count on such a mask has variance at most its mean plus $O(2^{-d/9})$ times its squared mean. Every use of independence refers to actual uniform vertex choices. All resulting instructions are tried on explicit graph data.

\subsubsection{Modular arithmetic with two fresh steps}

Every operand $S$ is a subset of one of three fixed pools $P_i$,
with deficit $c=-\log(|S|/|P_i|)\in[0,2\ell]$. Start with an entire
pool at deficit zero. Store each result in a pool different from both
input pools, preserving all earlier subsets. Only the last operation
may be repeated with global output. This output is never an operand. The following operation, using two earlier inputs possibly equal, suffices. For $i=1,2$ choose shifts $s_i$ from three sufficiently separated fixed positive integers, and $j_i$ so that
\[
              c_i'=c_i-K+j_i \ell-s_i\in[2000,\ell-2000].
\]
For example use $5000,10000,15000$. At least one shift works for large orders by circular spacing. The operation stores a new set of deficit within eight bits of $c_1'+c_2'$. A final version can be output on the full vertex set at that step. Only boundedly many new pins per operation are needed beyond $O(d/\ell)$ initial pins.

The output pool is kept separate so that we can first test counts
into it from the other pools. These tests must remain useful even
when we later select the input subsets using information from
earlier operations. The bound on the deficit limits the increase
in average error under any such restriction.

We verify the operation. Write $(x)_2=x(x-1)$ and let integrals denote uniform averages on the output. Take three pools of nominal size $N_0=n h^{-b_0}$ with $b_0=\lfloor K/\ell\rfloor-100$. Thus $h^{101}\le N_0<h^{102}$. Use independent $R_{b_0}$, and test degrees and distinct codegrees from the inputs into the output against $N_0/h,N_0/h^2$ respectively, for distinct input and output pool indices. For global output use
$n/h,n/h^2$ in place of the pool means, by regularity and the
codegree estimates.

The pool sizes have relative error $\le h^{-25}$ and the normalized average absolute errors in those tests are at most $h^{-20}$. Indeed, conditional on the other pools, each relative error has expectation $O(h^{-49})$ by the mask variance. Average and use Markov for the bounded number of tests, including pairs from the same input pool.

Restricting the input pools to the stored sets now multiplies the errors by at most $h^2$ for singles and $h^4$ for pairs, including equal input pools. The omitted equal vertices contribute at most $h^2/\max_i|S_i|\ll h^{-90}$ in the normalized pair average for stored sets $S_1,S_2$.

From $S_i$ take $Z_i$ by intersecting with a union of $2^{s_i}$ independent fresh $R_{j_i-b_0}$. Indeed $j_i-b_0=100+\{K/\ell\}+(c_i'-c_i+s_i)/\ell$ is positive and bounded once $\ell$ exceeds all the fixed shifts. Put $v_i=2^{-c_i'}$. We have $\mathbb E |Z_i|=(1+o(1))hv_i$, $\operatorname{Var} |Z_i|\le (1+o(1))hv_i+o(h^2v_i^2)$ by the union and pair estimates and $hv_i\ge2^{2000}$.

Use $N(Z_1)\cap N(Z_2)$ restricted to the output domain. To spell out the accuracy, let $D_i(x)$ count its neighbors in $Z_i$ before requiring hits, with $x$ uniform on the output. Write $p_i$ for the constant inclusion probability on $S_i$. Since the union has fixed size in copies and $h^{b_0-j_i}=o(1)$, distinct pair probabilities are at most $(1+o(1))p_i^2$. For vertices $a,b$ let $c(a,b)$ be the fraction of the output adjacent to both, including $c(a,a)$ for a single vertex. The restricted pool estimates give
\[
 \int \mathbb E D_i=(1+o(1))v_i,\qquad
 \int (\mathbb E D_i)^2=p_i^2\sum_{a,b\in S_i}c(a,b)=(1+o(1))v_i^2 .
\]
Hence $\|\mathbb E D_i/v_i-1\|_2=o(1)$. Using the pair bound in the last sum without the diagonal gives $\mathbb E\int (D_i)_2\le(1+o(1))v_i^2$. Independence of the two fresh steps and the same averages give
\[
 \mathbb E\left|\int D_1 D_2/(v_1v_2)-|Z_1||Z_2|/(h^2v_1v_2)\right|=o(1).
\]
The second term is within $.001$ of one in mean absolute error. With $f_i(x)=\Pr(D_i(x)>0)$ the means of $\min(1,f_i/v_i)$ exceed $.999$ by the factorial estimate. Thus $\int f_1 f_2\ge .998 v_1v_2$. The nonnegative loss between the count product and the two hits has mean below $.01v_1v_2$. There is a realization with size within a factor two of nominal. The specified eight bits are more than enough. No assumption that the stored inputs are random remains.

Set $\theta(c)=2K-c\bmod \ell$. A binary operation yields
\[
          \theta_{\rm out}=\theta_1+\theta_2+e\bmod \ell,\qquad
                              1\le e\le E                              \tag{S3}
\]
with $E$ an absolute constant. A second, larger fixed triple of shifts is also available by the same calculation. We need a global $P$ with
\[
                  t=2^\theta,\qquad
       \theta=2K-c-j_{\rm tot}\ell\in[H,30H],\qquad c=-\log(|P|/n).      \tag{S4}
\]

Find $l\le\lceil \ell/H\rceil$ with $2lK$ within $H$ of a multiple of $\ell$, by pigeonhole. From $c=0$ use binary doubling and addition for that multiple of the initial state, using $O(\log(d+2))$ operations. Even in the unfolded addition tree the error is at most $(l-1)E=o(H)$. Thus its signed representative is in $[-2H,2H]$.

If between $-10E$ and zero inclusive, double once with the second triple chosen to add more than $30E$ and at most a fixed constant. A positive representative can now be doubled by (S3) until at least $3H$, giving at most $7H$. Even an arbitrarily small positive representative reaches at least one on the first doubling.

For a negative representative $-\Delta$ with $\Delta>10E$, use the positive length $\Delta$ in the negative orientation. Addition costs a loss between 1 and $E$ from the predicted sum of the lengths. Double while the predicted sum is at most $\ell-8H$, storing the successive lengths. They grow by a factor at least $1.9$.

Starting with the largest, descend over the stored values and add a value when the predicted sum fits the same target. The initial residual to the target is less than the largest value. After testing a value the residual is at most that value plus $E$ per test so far, since the previous value was at most twice this value. Thus the final residual is at most $2H+O(E\log d)\le3H$. The final representative in the positive orientation is between $8H$ and $11H$. The number of operations was $O(\log(d+2))$.

In both cases repeat the last operation on the global output if necessary, changing the deficit by at most 16. If no operation were needed the full domain realizes the initial value. This proves (S4).

Rational comparisons suffice for the residues and shifts by taking integer powers. The arithmetic establishes a successful short program. The search can also try all such programs with integers, references and pin indices, without testing any exact real logarithms.

\subsubsection{The set whose components we join}

The purpose of (S4) is to split the mask order $j_{\rm tot}$
between two stages. The first should leave enough points in $P$
to have a nonempty neighborhood union with appreciable probability.
The second should bring that union down to size of order $ht$.

Fix $P$ satisfying (S4), write $u=|P|/n\ge h^{-2}$, and choose
\[
                j=\lceil (K-c)/\ell\rceil,\qquad
                v=kuh^{-j}\in[1/h,1],\qquad
                i=j_{\rm tot}-j,\qquad kvh^{-i}=t .
\]
Both $i,j=K/\ell+O(1)$. Choose independent ordinary masks to form
\[
                        Z=P\cap R_j,\qquad X=N(Z)\cap R_i .
\]
With probability bounded below by a constant,
\[
                        c_4 ht\le |X|\le C_4 ht                       \tag{S5}
\]
for absolute positive constants. Indeed $\mathbb E|Z|=hv\ge1$ and the second moment gives probability bounded below for $\frac12 hv\le |Z|\le 32 hv$. The neighborhood union then has size between constant multiples of $nv$, by Cauchy--Schwarz using the codegrees, and the last mask count concentrates.

On a set of vertices of fraction $1-O(2^{-d/10})$, we have $|N(x)\cap P|\le2ku$ by the count variance for one pin. Thus
\[
                   \Pr(x\in X)\le 2t/k                                \tag{S6}
\]
there. Here the total expected size of the exceptional intersection is also $o(ht)$, because the last mask is independent and $h^{-i}=t/(kv)\le ht/k$. We can choose $X$ satisfying (S5) and with $o(ht)$ exceptional members, even with an $O(h^{-3}ht)$ bound. In fact the exceptions need not be acquired separately. The estimates are used only to guarantee a good choice in the last step.

\subsubsection{Two fixed pools for the joining steps}

Choose $X$ first. Then fix independent new pools $J=R_{b_J}$, $I=R_{b_I}$ with $b_J=\lfloor K/\ell\rfloor-60$, $b_I=\lfloor K/\ell\rfloor-400$. Write $N_J=n h^{-b_J}$ and $N_I=n h^{-b_I}$. Thus $h^{61}\le N_J<h^{62}$ and $h^{401}\le N_I<h^{402}$. We can satisfy both of the following conditions.
\begin{enumerate}
\item $||J|/N_J-1|\le h^{-8}$ and every single and distinct-pair neighborhood count from $X$ into $J$ has relative error at most $h^{-8}$ from $N_J/h$ and $N_J/h^2$, respectively.
\item Every single and distinct-pair neighborhood count from $J$ into $I\cap P$ has relative error at most $h^{-8}$ from $u N_I/h$ and $u N_I/h^2$, respectively.
\end{enumerate}
For the first use the mask variance and union over $O(h^{2+o(1)})$ tests. For the second, first consider $P$ alone. The fraction of vertices giving relative error $>h^{-10}$ on $P$ is $O(2^{-d/12})$, by the same variance with $u\ge h^{-2}$. For an independent ordered pair of vertices intersect two uniform neighborhoods with $P$ and apply the pair version of the variance bound, again getting $O(2^{-d/12})$. Multiplying the single and distinct-pair exceptional probabilities by $O(N_J)$ and $O(N_J^2)$ still gives $o(1)$ by the bound on $K$, using the marginals for $J$.

Condition on this good $J$, and apply the mask variance to $I$ on each of the indicated sets in $P$ of size $\gtrsim n h^{-4}$. The union over $O(h^{124})$ tests is harmless. The two conditions are now uniform over all future choices of subsets of $X$. We may keep separate copies of the pools, as the two displays already force suitable incidences.

The two pools play different roles in a draw. Members of $J$
may join parts of $X$. Neighbors in $I\cap P$ decide which
members of $J$ survive the neighborhood test. We need the two
levels of count estimates in order to control the probabilities
of two distinct vertices surviving together.

For each draw take the set
\[
                 Y= J\cap R_{i-b_J}\cap N(I\cap P\cap R_{j-b_I})
\]
with the two new masks independent. These orders are positive bounded integers. For $y\in J$ the number $D_y$ of neighbors in $I\cap P\cap R_{j-b_I}$ has mean $(1+o(1))v$ and second moment $O(v+v^2)$. Hence its probability of a hit is between positive constant multiples of $v$. For $y\ne y'$ in $J$ the expected product is $O(v^2+v/h)=O(v^2)$ by separating distinct and equal witnesses, using property 2 and $v\ge1/h$. After the other mask we obtain uniformly on $J$
\[
        \Pr(y\in Y)\asymp ht/|J|,\qquad
        \Pr(y,y'\in Y)\le C (ht/|J|)^2\quad (y\ne y').                \tag{S7}
\]

Write $|X|=hW$. By property 1, the two upper bounds of Lemma~\ref{sp:join} follow by direct summation of (S7).

For the witness lower bound take any $X'$ as there, of size $hW'$ and partitioned into parts of size $s$. On uniform $J$ the neighbor count into $X'$ has mean $(1+O(h^{-8}))W'$ and variance $O(W'+h^{-8}(W')^2)$ by expanding with property 1. The same holds on $X$. The expected number of pairs of neighbors belonging to the same part is $O(W's/h)=o(W')$. Thus all but $o(1)$ of $J$ have at least $W'/3$ distinct neighboring parts and degrees bounded by $2W'$ on $X'$ and $2W$ on $X$. Apply the lower marginal in (S7).

This verifies Lemma~\ref{sp:join} with $B=1$. The growing components use $O(\log(d+2))$ more pins in total. At all times use caps at least $2W$ on the $J$ side and $t^3$ on the other, rounded upwards, with log size $O(H)$.

Consequently a connected component provides an acquired set $X^*\subseteq X$ of size $\Omega(h\sqrt t)$. Its existence was proved after fixing $X$, with no hypothesis that the algorithm knows the parts.

Prescribe the image of one root of the component and the chosen pins. Obtain the actual action on the acquired vertices by Lemma~\ref{lem:lists}. Multiple occurrences of a vertex on either side or in different draws are identified by imposing equality on occurrences before projection. Only the sizes of the individual traversed lists are capped, not the size of the union. The comparison cost of the complete growth phase is accounted for below.

\subsubsection{Finishing by simultaneous lists}

The set $N(X^*)$ has fraction $1-o(1)$ on the full graph by the same codegree second moment, since $|X^*|/h\to\infty$. This is true after removal of the $O(h^{-3}ht)$ exceptional positions of $X$ from the analysis. The remaining positions satisfy (S6). Actual comparisons use the whole $X^*$.

Repeat this construction independently $b=100$ times, keeping the same $P$. In the existence argument use independent $X$ draws conditioned on (S5) and the small exceptional count, an event of probability bounded below. Then choose the pools and successful joins separately for each by existence. On nonexceptional positions (S6) is weakened by only a constant factor.

Let $H_*$ be the set of vertices having a neighbor in the nonexceptional part of every acquired $X^*$. Its size is $(1-o(1))n$. The expected number of ordered distinct pairs sharing such a neighbor in each of the $b$ sets is at most
\[
                    n^2 (C t/h)^b\le n^2 h^{-90}.
\]
This uses a union bound over each common neighborhood of size at most $2k/h$ before the independent repetitions. Hence we can arrange $|E_*|\le n^2 h^{-60}$ for the set of those pairs. The arbitrary successful selections within each draw cannot increase the estimate calculated using the whole $X$ there.

The bound on $|E_*|$ can still be large. We will first require
uniqueness only within a window small enough to miss all these
pairs. To recover global uniqueness we need many windows in which
a vertex has many more named neighbors than it shares with any
given rival. Overlap keeps the number of pins small but makes
the window estimates dependent.

Use overlapping windows with $H_*,E_*$. Put $r=\lfloor(\log n)/\ell\rfloor-8$ and $m=\lceil 400d/\ell\rceil$. Take $m+r-1$ fresh pins and all $m$ consecutive length-$r$ windows. A window denotes the intersection of the open neighborhoods of its pins.

Call a vertex $a$ eligible if $|N(a)\cap H_*|\ge k/2$. All but $o(n)$ are eligible by regularity. The required fixed sets are each eligible $N(a)\cap H_*$ and all distinct-pair common neighborhoods. Their sizes are at least $n/(2h^2)$.

For clarity, here is the sharing argument for the windows on our range. In one window test at local step $j$ for a multiplier $h^{-1}(1\pm1/(8d))$ in its surviving count on one required set. Given past pins and earlier success in the window, the next conditional mean is at least $h^{r-j+6}/4$. Chebyshev's inequality bounds the conditional failure probability by
\[
 64d^2\big(4h^{-(r-j+6)}+O(2^{-d/9})\big)
 \le 2^{-(r-j+1)\ell/10}
\]
since $(r-j+1)\ell\le d$ and $\ell/\log d\to\infty$.

For each required set separately, at a global time record the smallest local $j$ among windows failing there for the first time, or zero if none. Then at most $r-j+1$ windows first fail there. For any prescribed nonzero record there is just one prescribed window at that time with that local step. The event of that record requires this particular first failure. Its probability given the past is zero if the window has already failed, and is bounded as above otherwise. Iterating conditional expectations gives a product bound with one factor for each nonzero record.

For a record sequence spoiling at least $m/8$ windows the sum of the corresponding $r-j+1$ is at least $m/8$, so the product is at most $2^{-m\ell/80}$. The number of sequences is $2^{O((m+r)\log(2r))}=2^{o(d)}$ here. A union bound over all required sets shows that with probability $1-o(1)$ for each required set more than $7m/8$ windows have count between half and twice the nominal one. The good windows can differ between sets.

Also the expected number of occurrences of $E_*$ in common windows is at most $2m n^2 h^{-60-2r}\le 2m h^{-42}=o(1)$. Both conditions hold together.

There are now two uses of tuples. A tuple from the acquired sets
names a vertex within a window. A tuple of vertices named in
different windows can in turn identify a vertex of the whole graph.

Within each window name the unique common neighbors there of all tuples with one position from each of the $b$ acquired sets. Any member of $H_*$ in the window is named, since a rival for its particular tuple would be a pair in $E_*$.

Now for an eligible $a$ use all windows in which $a$ has at least one named neighbor. For every rival $z$ at least $3m/4$ windows have both good estimates for $N(a)\cap H_*$ and $N(a)\cap N(z)$. In these windows at most a fraction $O(1/h)\le h^{-1/2}$ of the named neighbors of $a$ are also adjacent to $z$. Independent choices of one such neighbor per nonempty window avoid all rivals with positive probability by union bound.

The algorithm tests all tuples of length at most $m$ for unique global output. It obtains all eligible vertices. Repeat to stability. If any vertices remained, every such vertex would have fewer than $k/2$ attained neighbors, by the same union bound using the global codegree and $m$ choices. This would give an induced set of $o(n)$ vertices with minimum degree above $k/2$, impossible by the restricted norm.

\subsection{The cost of acquiring the vertices}
\begin{proposition}\label{sp:comparison}
The sparse case outside the recognized designs admits full comparison in time $2^{O(dL)}$.
\end{proposition}
\begin{proof}
The total number of pins, component roots and bounded instructions is $O(L+d/\ell)=O(L)$. In particular the large-degree construction pays $O(d/\ell)$ once per pool, with a bounded number of pools per repetition.

Each integer parameter has $O(d)$ bits. Tuple domains have size at most $n^{O(1+d/\ell)}$. Lemma~\ref{lem:lists} applies with $\log t_{\rm list}=O(H)$ since only traversed neighbor lists require arbitrary permutations. Windows and unique outputs require none. All extensions and final adjacency tests take polynomially many operations in these explicit sizes, apart from the factor $2^{O(H^2)}$.

Use the entire ordered product of the acquired sets in each
window and keep unique outputs with their equality relation.
At each subsequent enlargement use tuples of attained vertices
with repetition, of lengths from one to $b=\lceil20d/\ell\rceil$
in the bounded range and from one to $m=\lceil400d/\ell\rceil$
in the large-degree construction. Identify equal outputs before
the next enlargement. Thus even over $n$ enlargements the claimed
explicit size bound holds. We never
iterate on lists of unreduced occurrences.

\topic{Finding a successful prescription.}
The proof has used limiting exponents to choose a construction
and auxiliary subsets to estimate its success. The observable
criterion on the source is simpler. We can check directly whether
the lists and unique outputs reach every vertex. For the search
we need a bound both on the description of the instructions and
on the size of the domains they generate.

Use a list of instructions referring to earlier results by index. The allowed operations on sets and vectors are Boolean operations, summation over vertices or neighbors, pointwise arithmetic and comparisons with recorded integer parameters. Include the line test of the appendix and the component, tuple and closure procedures just described. Require fresh vertex parameters to be specified as pins. Loops over tuples use whole indicated domains. In particular there is no instruction choosing the first vertex in the input order. The sampled masks need only their actual pins and integer cuts.

At budget $B$ allow $B$ bits for the program including the source pins and at most $\lfloor B/d\rfloor$ pins. Bound the total explicit size including intermediate bit lengths and loop domains by $2^B$, and require $\lceil\log(t_{\rm list}+2)\rceil^2\le B$. Charge sums by the maximum operand bit length plus the bit length of the number of summands, using integer entries with common scales. Count domains and data before any group algorithm chooses generators.

These structural checks are invariant and are repeated on the target. They can be made while constructing the domains, aborting an oversized construction. A closure gaining vertices uses at most $n$ strict enlargements. Thus evaluation and comparison for a prescription cost $2^{O(B)}$ by Lemma~\ref{lem:lists}. There are at most $2^{O(B)}$ programs with target prescriptions. A cutoff based on the running time of a group routine, if used, must restart the whole budget on exhaustion, since that time need not be invariant.

Enumerate source instructions until their actual obtained sets cover the graph. For the first such choice compare with all corresponding target prescriptions. The existence proofs never require checking an analytical deletion or knowing a limiting exponent.

Increase $B$ in successive multiples of $dL$, with an exhaustive permutation search in parallel for bounded exceptions. If the first sufficient multiple were unbounded along a sequence, restrict to $K\ge10^5\ell$ or extract limits $x,y$ on the other subsequence. The respective constructions give a bounded multiple after further extraction, a contradiction. Impose all adjacency entries and use~\eqref{eq:merge}.

Explicitly the number of program and target choices is at most
$2^{B+1}n^{\lfloor B/d\rfloor}\le 2^{2B+1}$. In the exhaustive
fallback retain one valid map and generators from the differences
with all valid maps, returning the empty answer if none exists.
\end{proof}

\section{Comparison of the incidence structures}\label{sec:designs}

The images of two distinct points of a Steiner design determine
the image of their line. There may still be many ways to map the
other points of that line. Our first problem is to use the line
before we know which of these maps will extend to the design.

In this section $N$ denotes the point order, $d=\lceil\log N\rceil$,
$L=\lceil\log(d+2)\rceil$, $A=\sqrt{dL}$ and $z=d/L$. We use the same
$d$ on subdesigns. Handle bounded orders by enumeration, so $z>C_0A$ in the range where we use this inequality.
All point choices below are made on the source.
On the target we try their images, carrying out the same instructions,
including the numerical parameters chosen on the source. A set so
specified is called \emph{transported}. Its members need not yet be
available for use as indices of a permutation representation. We call
points \emph{attained} when we have a comparison on them, with all
restrictions so far imposed and with lifts to the old data. In particular
we can use tuples of attained points as moving indices.

Use the source schedule also on unsuccessful target trials. Reject a
trial before an expensive call if any prescribed size, eligibility test
or bound on alternatives that is transported on a true trial fails.

\begin{theorem}\label{ds:comparison}
Using Proposition~\ref{gr:marked} and Lemma~\ref{ic:external},
one can compute the isomorphism coset in deterministic time
$2^{O(dL)}$ for each of the following pairs of inputs of order $N$.
\begin{enumerate}
\item Steiner $2$-$(N,r,1)$ designs with $r\ge4$ and $N\ge r^4$.
\item The operations of Section~\ref{sec:end} on Steiner triple
systems, with the image of one point prescribed.
\item The loop tables of Section~\ref{sec:end} obtained from three
ordered groups and a block of a transversal design, with the identity
mapped to the identity.
\end{enumerate}
\end{theorem}

\topic{Two stages of the comparison.}
For a Steiner design we first compare a subdesign generated by
adjoining whole lines. This may already give the answer. If the
subdesign is proper, we retain its group and look for sets of
exterior points whose maps we can determine from a few images.
These sets, the atoms of Section~\ref{ds:atoms}, play the part of
letters in the two tables of Theorem~\ref{ds:comparison}.
We refer to these tables as the quasigroup cases. For them
the argument starts at this second stage. In both settings we apply
Theorem~\ref{mk:comparison}(iii). Its main requirement here is
to find all the maps on the old system that admit compatible
extensions to the new sets, together with all such extensions.

We first prove the part concerning the comparison of an ordinarily
generated subdesign. Here only Proposition~\ref{gr:wide} is used.
Write $Q=\log r$. Ordinary closure adjoins the whole line on any pair
of distinct points. A \emph{secant} to a set is a line containing two
of its points. Intersections of distinct secants have at most one point.

In particular any set of size greater than
\begin{equation}\label{ds:secant}
             r-2+(v-1)/(r-1)
\end{equation}
in a design of order $v$ determines all missing points by intersections.
Indeed through a missing point there are $(v-1)/(r-1)$ lines, at most
one of which can contain more than one known point if the intersection
rule fails there.

\subsection{Preparing the ordinary closure}

We choose how far to carry ordinary closure by looking at what
will be left outside it. If two exterior components generate a
large extension, we can afford to enlarge the closure. When we
stop with a proper subdesign, the bound on every such extension
will control the number of atoms that can complete a given pair.

For $Q\ge z$ we work on the entire design. Otherwise select points
until their ordinary closure has size $v\ge(rd)^{200}$ or is the entire
design. Each new point outside a nonempty closed set of size $v$ gives
at least $1+(r-1)v$ points, by considering the lines through it. For a
proper closure $P$, join two exterior points if their line meets $P$.
Put
\[
 c=\min\{\lceil\log(rd)\rceil+\lceil z\rceil,\lfloor(\log v)/100\rfloor\},
 \qquad C=2^c .
\]
If two components, possibly equal, together with $P$ generate more than
$Cv$ points, prescribe one member of each and start again with the new
ordinary closure. Each component is then included in full. Before the
cap on $c$ applies, $\log v$ increases by a fixed factor at every such
step, and thereafter by at least $z$. Including the first phase we
have prescribed $O(L)$ generators $K$. Only the last closure requires a
comparison. Its order satisfies $v\ge r^{100}$ for large $d$, also
when it is the entire design since $Q<d/L$. In the proper case we have
$C\ge r$, $C\to\infty$, $v\ge C^{100}$ and the bound $Cv$ for every
pair of exterior components.

For $Q\le C_0 A$, with $C_0$ a sufficiently large absolute constant,
simply adjoin the lines in rounds. Give each supported line an
occurrence list of its points, with all permutations initially allowed
inside the list. Impose equality of occurrences, including the old
points, and descend to actual points after each round. Impose
collinearity on all triples at the end. These are string comparisons
on domains of size $2^{O(d)}$. The kernel in each enlargement is a
subgroup of a product of symmetric groups of degree at most $r$. A
simple section of a subgroup of $\operatorname{Sym}(r)$ has minimum
proper index at most $r$, by taking the first drop of the quotient image
in a pointwise stabilizer chain in its numerator. Filtering by coordinate
kernels gives the same assertion for the product and inductively for
the extensions. Thus Proposition~\ref{gr:wide} applies.

We shall prove the following statement for the remaining cases. All
bounded orders may of course be handled by enumeration.
\begin{proposition}\label{ds:ordinary}
Suppose $Q>C_0 A$. On a Steiner design of order $v\le 2^d$ one can
compute the comparison in time $2^{O(dL)}$ under either of the following
conditions.
\begin{enumerate}\renewcommand{\labelenumi}{(\roman{enumi})}
\item $v\ge r^4$ and $Q\ge z$.
\item $v\ge r^{100}$, $Q<z$, and the images of an ordinary generating
list of length $O(L)$ are prescribed.
\end{enumerate}
Only Proposition~\ref{gr:wide} and ordinary permutation group operations
are needed.
\end{proposition}

For long lines the preceding argument no longer bounds the
permutations allowed within a single occurrence list as required
by Proposition~\ref{gr:wide}. We begin with short lists
\emph{within} the lines. We then use the attained points to
identify the members of successively longer lists by intersections.
The next two subsections construct the sets from which we take
these lists. Section~\ref{ds:doubling} explains how to pass from
one length to the next.

\subsection{Interpolation in a generated design}\label{ds:interpolation}

We need a small transported set in case (ii). Growing it from a single
point could take $\Theta(d/Q)$ arbitrary point images. We give the
argument which saves these choices. Write $P$ for the $v$ points,
$xy$ for their line and $I_x(y)=xy\setminus\{x,y\}$, with
$I_x(x)=\varnothing$.

\begin{lemma}\label{ds:inter}
In case (ii) a set of size in $[2^{-w}T,T]$, where $T=v/r^{20}$ and
$w=4\lceil Q\rceil$, can be specified by transported instructions with
$O(dL)$ bits of image choices.
\end{lemma}
\begin{proof}
Call smaller sets small and larger sets large. Test every intermediate
set for membership in the desired interval, terminating on success.
A union of at most $r$ small sets is therefore small unless we finish.

The difficulty is that a single step of ordinary closure might
pass from small to large. We interpolate by taking unions over
neighbourhoods, keeping track of the cost of specifying where to
take each union.

Let $\Gamma(D)$ have closed neighbourhoods
$\{x\}\cup\bigcup_{a\in D} I_x(a)$. These have size at least $|D|/3$
by counting on the lines through $x$. Starting with $C_0'=K$, take
$C_{i+1}'$ to be the component of $\Gamma(C_i')$ containing $C_i'$.
Two members connect through a third point of their line, and the new
set contains all their lines. Consequently the chain strictly increases
to $C_m'=P$, and $C_i'$ is a union of components of $\Gamma(C_l')$
for every $l<i$. Put $h_i=\lceil\log|C_i'|\rceil$.

On an interval $[l,i]$ start with small sets $F(x)$ on $C_i'$ with
large union. Allow two returns besides success. The first gives such a
family on $C_l'$. The second gives a table of small sets $G(x,a)$ on
$(C_i')^2$ and a specified component $X$ of $\Gamma(C_l')$ in $C_i'$
such that
\begin{equation}\label{ds:tab}
            \bigcup_{x\in X}G(x,a)\ \text{is large for some } a .
\end{equation}
Unused entries may be empty. The witness $a$ need not be prescribed.

In the first return the large union is now indexed at the
lower level. The second lets us defer the choice of an
individual column. We pay for the component $X$ and keep all
the columns, knowing that one of them has large union over $X$.

Here is one descent to level $j\ge l$. Suppose the family is on a
component $H$ of $\Gamma(C_j')$ in $C_i'$. Take the least radius $b$
such that some ball in $H$ has large union of its $F$-sets. By
connectivity $b$ exists and is positive. Write $\widetilde F(y)$ for
the union on the ball of radius $b-1$ about $y$. Form
\[
 G(x,a)=\widetilde F(x)\cup\bigcup_{y\in I_x(a)}\widetilde F(y),
 \qquad x\in H,\quad a\in C_j'.
\]
The entries are small, and a row has large union. When instead
$H=C_i'$, $j<i$ and $h_i-h_j\le w/2$, the same conclusion holds with
$\widetilde F=F$. Indeed each point of the total union has a witness
$y$, hence occurs in all rows of its closed neighbourhood. The mean
row union size is at least $|C_j'|T/(3|C_i'|)>2^{-w}T$.

Specify the entire $\Gamma(C_l')$-component $X$ of a successful row
index. It lies in $H$ and costs at most $h_i-h_l+O(1)$ bits by the
neighbourhood bound. The column unions over $X$ have large total union.
If they are small individually we have descended to $C_j'$. Otherwise
we have \eqref{ds:tab} for the current interval.

\topic{Dividing the interval.}
This handles a leaf $i=l+1$ or $h_i-h_l\le w/2$ by taking $j=l$.
Otherwise take the last $k$ with $h_k\le(h_l+h_i)/2$. Process
$[k+1,i]$, $[k,k+1]$, $[l,k]$ in order, skipping empty steps. A
first return feeds the next child. A second return from the last child
already works at the parent. For an earlier second return at bottom
$j>l$, choose on the source a witness $a$ of \eqref{ds:tab} and
specify only its $\Gamma(C_l')$-component $Y$. The sets
$\bigcup_{a'\in Y}G(x,a')$, $x\in X$, have large total union. If one
is large, transpose the table and return $Y$ at the parent. Otherwise
apply the component descent just proved on $H=X$ over level $j$,
using the parent's bottom $l$. This returns at the parent or supplies
the next child. No child has to be repeated.

At the root we can finally afford to name a column. If no test
has succeeded, its large union will force a large union of small
sets indexed by the short generating list.

At the root start with $F(x)=\{x\}$. A first return is impossible as
$|K|<2^w$. In a second return prescribe one witness $a$ and apply the
ball construction to $G(x,a)$ on $X$ over $K$. A large row union of
$|K|$ small sets is impossible. Thus a test must succeed. A terminating
test uses only constantly many point indices beyond the specified
components. The widths $h_i-h_l$ sum to at most $d$ per depth, with
$O(L)$ depths since nonadjacent children have at most half width.
Internal nodes have positive width and at least two children, so the
additive costs at leaves fit the same bound. All tables and ball
computations take polynomial work. The radii and the transpositions
are instructions on the source. Only component images and the final
point images have to be tried.
\end{proof}

\subsection{Line averages and the required set sizes}

A line meeting a transported set in $h$ points gives a list of
length $h$. We therefore measure the size of the set by the
\emph{mean} length of these lists. We need two estimates for
expanding a set along lines through a pivot. One bounds the loss
from repeated points. The other controls how much of the expanded
set falls in a given part of the design.

Equip $P$ with uniform measure. Write $J$ for averaging, $f_B$ for the
indicator of a nonempty set divided by its density and
\[
 D_y f(x)=r^{-1}\sum_{u\in I_x(y)}f(u),\qquad
 N_B=\mathbb E_{y\in B}D_y,\qquad M_B=\mathbb E_{y\in B}D_y^2 .
\]
These are self-adjoint contractions. The occupancy $h_B=r|B|/v$ is
the mean of $|B\cap b|$ on a uniform line $b$. Its variance is at most
$h_B$ by the pair inclusion probability $r(r-1)/(v(v-1))$.
Consequently
\begin{equation}\label{ds:mom}
 \|N_B\|_{\rm HS}^2\le 1+1/h_B,\quad
 M_B=D_B^0+(1-3/r)N_B,\quad 0\preceq D_B^0\preceq r^{-1}I,\quad
 M_P\preceq J+(4/r)I .
\end{equation}
Indeed the off-diagonal kernel of $N_B$ relative to uniform measure is
$|B\cap I_x(y)|/h_B$, and $D_y$ is the union of the matrices
$(\mathbf1\mathbf1^{\mathsf T}-I)/r$ on lines through $y$ with $y$
removed, with zero row and column at $y$. Squaring gives the middle
identity with a diagonal remainder. $N_P$ has constant off-diagonal
entries and zero diagonal.

An expansion of $B$ at $y$ takes $\bigcup_{u\in B}I_y(u)$.
After $j$ fresh uniform expansions the nominal density is
$\rho=r^j|B|/v$. The normalized multiplicity function
$f=D_{y_j}\cdots D_{y_1}f_B$ satisfies
$\mathbf1_{\rm output}\le\rho f$, $\mathbb E_y f(x)\le1$ (averaging
all pivots, for $j\ge1$), and the expected size is at least
\begin{equation}\label{ds:expansion}
                   v\rho(1-O(j/r+\rho)).
\end{equation}
In fact two distinct owners overlap only for a pivot on their line,
with expected loss at most $r^2/v$. Divide the loss by the nominal
size at each step and sum the geometric series, adding the endpoint
loss $2/r+1/v$ per step. Restricting a pivot to a set of occupancy
$h$ increases the pair loss bound by at most $r/h$, with endpoint
loss at most $2/r+r/(hv)$.

For $g\ge0$ of mean at most one and arbitrary $u$, symmetry of line
interiors gives
\[
 \mathbb E_y\langle u,D_y g\rangle^2
 =\|\mathbb E_x g(x)D_x u\|^2
 \le\mathbb E_x g(x)\|D_xu\|^2\le\|u\|^2 .
\]
The mean after a step at $y$ is $(1-2/r)(\mathbb E g-g(y)/v)$.

It follows that $\mathbb E(f\otimes f)\preceq I$ after even one
fresh step, and $\mathbb E(f\otimes f)\preceq M_P$ after two.
For a uniform starting singleton the first bound holds already at
step zero. Thus a bounded length expansion of nominal density
$\rho\le1/r$ meets a fixed set $W$ of sufficiently large occupancy $h$
in between $\rho|W|/2$ and $2\rho|W|$ points for some choice, provided
the second bound applies. Indeed the second moment against
$\mathbf1_W-h/r$ is at most $4h/r^2$, the mean of $f$ is at least
$.9$ with probability $1-O(1/r)$ by \eqref{ds:expansion}, and the
expected global excess of $\rho f$ over the support indicator has
integral $O(\rho/r)$.

We shall use the sets $W_i$ below for their increasing list
lengths. The much smaller $U_i$ have a different purpose. After
three expansions they are to give sets sparse enough to pick out
individual members of those lists.

\begin{lemma}\label{ds:sizes}
In Proposition~\ref{ds:ordinary}, put $B_i=2^iA$ and stop at
$B_I\in[Q/1000,Q/500)$. With $O(L)$ further prescribed points after
Lemma~\ref{ds:inter} in case (ii), or directly in case (i), we can
specify sets $W_i$ and, for $i\ge1$, $U_i$ with
\[
 H_i=\log h_{W_i}=(1\pm .01)B_i,\qquad
 |U_i|/v=2^{-T_i}/r^3,\qquad 12H_i\le T_i\le 100H_i .
\]
In case (ii) we can also specify a set of density $2^{-T}/r^3$
with $14Q<T\le15Q$.
\end{lemma}
\begin{proof}
In case (ii) expand the interpolated set until the density first reaches
$r^{-18}$, saving this set for the last assertion, then continue to
$r^{-9}$. Each expansion can increase size by at least $r/2$ before
crossing and at most $r$, by \eqref{ds:expansion}. This takes boundedly
many points. In case (i) start at a singleton and, if below $r^{-9}$,
expand to the same crossing at cost $O(1+d/Q)$. In either case denote
the resulting density by $\tau/r^j$, with $j=9$ and $1\le\tau<r$.

If in case (i) the singleton already has density at least $r^{-9}$,
use fresh uniform singletons throughout with $j=\lceil\log_r v\rceil$
and $\tau=r^j/v$. Then $4\le j\le9$, and $j=4$ implies $\tau=1$.
Put $t_0=\log\tau$.

\topic{Adjusting a size between successive powers of $r$.}
Expansion by a factor close to $r$ leaves little control over
the position of the logarithm modulo $Q$. To adjust this residue
we combine two sets. When we sample lines and form pairs
from the two resulting lists, the expected number of pairs
involves the \emph{product} of the occupancies.
Each pair will contribute a set of the same nominal size. We need
to check that overlaps leave the union within a constant factor
of the resulting prediction.

A state is a set with $x=\log h$ in $[\omega,Q-\omega]$, for a large
absolute integer $\omega$. We claim that from two states, possibly
equal, one can obtain a state with
\begin{equation}\label{ds:add}
         x'=x_1+x_2+t_0+s-mQ\ \pm3
\end{equation}
for any bounded positive integer $s$ for which the central value is in
$[2\omega,Q-2\omega]$. Here $0\le m\le3$, and $m\le2$ if $j=4$.

Intersect the first state with the union of $k=2^s$ independent uniform
lines and the second with another independent line. Call the results
$S_1,S_2$, with nominal sizes $n_1=kh_1,n_2=h_2$. A point in the
corresponding state $W_l$ has inclusion probability
$(1-o(1))n_l/|W_l|$ bounded above by $n_l/|W_l|$. The two-point
probability is at most its upper bound squared, by the line pair
count and independence. Hence $\mathbb E|S_l|^2\le n_l+n_l^2$.

For each $(u,w)\in S_1\times S_2$ produce a response of nominal
density $\rho=\tau/r^{m+1}$. Our output is the union. Notice that
$n_1n_2\rho\le2^{-2\omega}$. If $j-m\ge4$, expand the starting set
$j-m-4$ times, then expand at $u,w$ and at one further uniform point,
using the same random choices for all pairs. The first path has
normalized multiplicity $f$ with $\mathbb E(f\otimes f)\preceq I$,
since for the fixed starting set it has at least two steps.
Averaging independently over $u\in W_1,w\in W_2$, the expected response
size is at least $.97\rho v$. Indeed the two restricted steps end
at densities at most $1/r$, so their relative collision losses are
$O(1/h_l)$ by \eqref{ds:expansion} and its restricted version. The
last step loses $O(1/r+\rho)$.

For overlaps use the nonnegative majorant $\rho D_bD_wD_u f$ with
$b$ the last pivot. For pairs differing in both entries extend each
sum to unrestricted entries after using the two-point bounds. The
normalized inner product contribution is bounded by
$\mathbb E\|D_b N_{W_2}N_{W_1} f\|^2\le 2$ by \eqref{ds:mom}.
With a shared first or second entry replace the corresponding $N$
by a fixed $D$, using the other Hilbert--Schmidt bound. Thus the
expected total overlap is at most
\[
       2v\rho^2(n_1^2n_2^2+n_1n_2^2+n_1^2n_2)
                      \le 6\cdot 2^{-2\omega} n_1 n_2\rho v .
\]
If $j-m=3$ use just the expansions at $u,w$ from one common uniform
singleton. The same overlap bound holds. The size is $(r-2)^2$ if
$u\ne w$ and the singleton is off their line, since the first outputs
then give distinct lines through $w$. The exceptional probability is
at most $1/\max_l|W_l|+r/v$.

For $j-m=2$ use $I_u(w)$ directly. At a shared endpoint overlap
requires equal lines, giving relative losses at most
$n_l r/|W_l|$ from the other entry. For two different coordinates
fix the first line. If the next first point is on it, a nonempty
overlap requires coincidence, giving expected overlap at most
$r^3/(|W_1||W_2|)$. Otherwise the next second point lies on one of
at most $r$ lines and the overlap is at most one. Thus the additional
relative loss is bounded by
\[
 n_1n_2\left(\frac{r^2}{|W_1||W_2|}+\frac r{|W_2|}\right)
                   \le k(r^4/v^2+r^3/v)=o(1).
\]
These cases exhaust the possibilities. The union size is at most
$|S_1||S_2|\rho v$. Use the second moment estimate
$\mathbb E(|S_l|-n_l)^2\le n_l+o(n_l^2)$ and
\[
 |S_l|\mathbf1_{|S_l|>2n_l}\le 2(|S_l|-n_l)^2/n_l .
\]
Since
$\mathbb E(|S_l|\mathbf1_{|S_l|>2n_l})\le2+o(n_l)$ by the second
moment about $n_l$, independence lets us discard both excessive-size
events at relative loss below $.01$. Some union therefore has size
between $n_1n_2\rho v/2$ and $4n_1n_2\rho v$. This proves
\eqref{ds:add}. Every sampled line costs just two point prescriptions.

\topic{Reaching all the required scales.}
The shift by $t_0$ below absorbs the extra $t_0$ in
\eqref{ds:add}. We first find a small step modulo $Q$ and use it
to approximate three starting residues. Repeated doubling can
then produce all the scales together.

To start, take a union of $2^s$ independent paths to density
$\tau/r^{1+m}$, choosing $s$ from two fixed positive shifts spaced
$5\omega$ apart and $m=0$ or $1$ so that
$t_0+s-mQ\in[2\omega,Q-2\omega]$. The pointwise marginal and
\eqref{ds:expansion} give a union within a factor two of nominal.

Write $y=x+t_0\bmod Q$. By choosing shifts $10\omega+1,15\omega+1$
in \eqref{ds:add} we have addition of residues with an error in
$[1,E]$, $E=16\omega$. At least one shift avoids the forbidden arc.
Shifts $100E,100E+5\omega$ give error in $[99E,102E]$.

Put $H=10^{-6}A$. A positive multiple of the initial residue with
multiplier at most $\lceil Q/H\rceil$ is within $H$ of zero by
pigeonholing. Compute it by binary addition. The accumulated error
is at most $E\lceil Q/H\rceil=o(H)$ since $Q=o(H^2)$.
If its signed representative lies in $[-10E,0]$, double with the
larger shifts. Otherwise retain it. Ordinary doubling now reaches a
representative of absolute value in $[H,3H]$, as on the negative side
the magnitude grows by at least a factor $1.9$. Walking once round
the circle with this step and computing the desired multiple by
binary addition approximates any target residue within $4H$, at a
cost of $O(L)$ operations.

Obtain three states with residues approximating $t_0+20H,A,-20A$.
Keep the first and double the other two successively. The errors at
level $i$ are at most $2^i(4H+E)$. Adding the first state to the
positive one yields $W_i$. For the negative one the actual log
occupancy is $(m-2)Q-t_0-T_i'$ with $m=3$ or $4$ and
$|T_i'-20B_i|\le .01B_i$. When $j=4$ we have $m=3$. Intersect with
a fresh path of nominal density $\tau/r^m$. From a fixed start this
uses at least five steps, and from a uniform singleton at least one.
The intersection estimate gives log density $-3Q-T_i'\pm1$, as
required. Only constantly many operations per level follow the three
initial approximations. The choices can be found by enumerating short
programs and testing actual sizes, using inner tolerances to avoid
rounding issues. References to earlier sets are shared.
\end{proof}

\subsection{Increasing the occupancy}\label{ds:doubling}

There are two requirements on the lists at the current scale.
They must be short enough to compare, and they must allow us to
reach many different points from a few prescribed starts. The
second requirement is expressed by the contraction in
\eqref{ds:project}. Averaging within a cell models the use of all
its members once we have attained one of them.

On a transported set $G$ of size at least $v/r$ suppose that each
pivot $x\in P$ defines a partition, with averaging projection $P_x$
on $\ell^2(G)$. We require, for absolute constants $c_1,c_2>0$,
\begin{equation}\label{ds:project}
 \|(\mathbb E_x P_x)|_{\mathbf1^\perp}\|\le2^{-c_1a},
       \qquad \max_{\text{cells }D}|D|\le2^{c_2a}.
\end{equation}
We also require the following access to the cells. Once the pivot is
prescribed and a member attained, the entire cell can be attained,
simultaneously for all such requests, retaining the induced action
and every permissible lift.

Here is a useful construction of the partitions. Suppose $U$ has
occupancy $h'\in[.9h,h]$ with $h\to\infty$ and at most $O(h^{-1})$
of all lines fail a specified test. Call a line regular when it
passes and its occupancy in $U$ is within relative error
$\delta=h^{-1/8}$ of $h'$. The irregular fraction is $O(h^{-3/4})$.
Writing $H_b=|U\cap b|$, we have
\[
 \mathbb E_b H_b^2\mathbf1_{\rm irregular}
 \le 2h'+2(h')^2 O(h^{-3/4})=O(h^{5/4}).
\]
Since there are $v(v-1)/(r(r-1))$ lines, only an $O(h^{-3/4})$
fraction of pairs in $U^2$ coincide or have an irregular line.

Delete points with more than $\delta|U|$ such partners to get
$G$ of size $(1-O(h^{-5/8}))|U|$. At $x$ take the regular incident
lines with $x$ removed, restricted to $G$, and singleton cells on
the rest. A good ordered pair contributes an entry at least
\[
             \frac{r-2}{v(1+\delta)h'}
                        \ge\frac{1-O(\delta)}{|G|}
\]
to the averaged projection. Every row has negative deviation from the
uniform row of total magnitude $O(\delta)$ and hence the same bound
on positive deviation. Symmetry proves \eqref{ds:project} at
$a=\log h$ with fixed constants. Initially use $U=W_0$ with the
test vacuous. The cells have size at most $2h=2^{O(A)}$. The same
occurrence comparison as for short lines supplies the required
access, including pivot coincidences and singleton cells.

How can the cells at one scale give access to longer lists at
the next? We will construct many sparse subsets of $W$, each
indexed by a point reached using the old cells. A point of the
new list is identified as soon as one of these subsets meets the
list in that point alone. The indices may still move under the
old action.

\begin{lemma}\label{ds:increase}
Assume \eqref{ds:project} with cell access. Suppose $W,C_*$ are
transported, $h=h_W=2^H$, $|C_*|/v=p/r^3$, $p=2^{-T}$, where
$H\to\infty$, $12H\le T=O(a)$. With $O(1)$ more prescribed points
we obtain a set $U\subseteq W$, $|U|\ge .9|W|$, such that except on
an $O(h^{-4})$ fraction of all lines, every member of $U$ on a line
has a singleton intersection there with a set indexed by an attained
point. Thus the preceding construction supplies \eqref{ds:project}
at $H$, this time with forced access over the old action.
\end{lemma}
\begin{proof}
Use independent uniform $y,z'\in P$ and for $\alpha\in G$ put
$f_\alpha=D_{z'}D_\alpha D_y f_{C_*}$. Every positive value is an
integer multiple of $1/p$. We prove
\begin{align}
 \mathbb E_{\alpha,y,z'}\mathbb E_W f_\alpha^2&=O(1/p),
       \label{ds:first}\\
 \mathbb E_{y,z'}\mathbb E_W(\mathbb E_\alpha f_\alpha-1)^2&=O(1/h),
       \label{ds:second}\\
 \mathbb E_{y,z'}(\mathbb E_W f_\alpha)^2&\le1+4/h
                           \qquad(\alpha\text{ fixed}).\label{ds:third}
\end{align}
The order of averaging matters. We want coverage of $W$ by
varying $\alpha$, as measured by \eqref{ds:second}. We will
use \eqref{ds:first} to replace the uniform average by one over
attained indices and \eqref{ds:third} to discard individual
indices whose sets are too large.

Here the averages in $\alpha$ are uniform on $G$. Put
$K_1=\mathbb E_y(D_y f_{C_*})\otimes(D_y f_{C_*})$ and
$K_2=\mathbb E_\alpha D_\alpha K_1D_\alpha$. By the preceding bounds,
$0\preceq K_1\preceq I$, $\operatorname{tr}K_1\le1+4r^2/p$ and
$\|K_1\|_{\rm HS}=O(r/\sqrt p)$. By \eqref{ds:mom},
\[
 \operatorname{tr}K_2=\operatorname{tr}(M_GK_1)
 \le r^{-1}\operatorname{tr}K_1+\sqrt2\|K_1\|_{\rm HS}=O(r/p).
\]
Since $K_2\preceq M_G$, we also have
$\|K_2\|_{\rm HS}^2\le r^{-1}\operatorname{tr}K_2+
\sqrt2\|K_2\|_{\rm HS}$, whence $\|K_2\|_{\rm HS}=O(1/\sqrt p)$.
The symmetry $D_{z'}g(x)=D_xg(z')$ identifies the left hand side of
\eqref{ds:first} with $\operatorname{tr}(M_WK_2)=O(1/p)$.

For $g=N_GD_y f_{C_*}$ we have $\mathbb E_y\|g\|^2\le
\|N_G\|_{\rm HS}^2\le2$. The mean never exceeds one and its expectation
is at least $1-O(1/r)$, by the formula for the mean after a step
and the pointwise bound $\mathbb E_yD_y f_{C_*}\le1$. This lower
bound persists through the last step. By \eqref{ds:mom} the expected
squared norm after that step is at most $1+8/r$. Subtracting the
constant function gives squared error $O(1/r)$ in expectation, hence
$O(1/h)$ on $W$. For fixed $\alpha$ the second moment operator before
the last step is $D_\alpha K_1D_\alpha\preceq I$. After it the bound
is $M_P$. Testing on $f_W$ gives \eqref{ds:third}.

Independently choose a uniform start on $G$ and
$b=\lceil C_1(1+T/a)\rceil$ uniform pivots, for a large fixed $C_1$.
Given these choices let $\lambda$ be the distribution obtained by
averaging successively on the corresponding cells from that start.
Its support $\mathcal B$ consists of attained points, and its
expectation is uniform. For fixed $u$ on $G$,
\[
 \mathbb E_\lambda|\lambda(u)-\mathbb E_Gu|^2
      \le 2^{-c_1ab}\|u-\mathbb E_Gu\|^2 .
\]
Indeed average over the start to obtain the squared norm of the
product of the projections on the centred function. Apply
$P_x^2=P_x$ and \eqref{ds:project} one pivot at a time. Thus
\eqref{ds:first} and \eqref{ds:second} give
\[
 \mathbb E_{\lambda,y,z'}\mathbb E_W
   \left(\sum_\alpha\lambda(\alpha)f_\alpha-1\right)^2
       =O(1/h+2^{-c_1ab}/p)=o(1).
\]
Keep only the sets $S_\alpha=W\cap\{f_\alpha>0\}$ for
$\alpha\in\mathcal B$ with $|S_\alpha|\le |W|h^{-6}=v/(rh^5)$.
If $m_\alpha=\mathbb E_W f_\alpha$, their original relative support
was at most $pm_\alpha$. By \eqref{ds:third} the expected mean lost
on discarding is at most $ph^6(1+4/h)=o(1)$. Outside the union $U$
of the kept sets either the original sum is below $1/2$ or the loss
is at least $1/2$. Some choices therefore give $|U|\ge .9|W|$.

For counting only assign to each member of $U$ one kept set containing
it. The probability that a uniform incident line contains another
member of that set is at most $2h^{-5}$. Multiplication by the mean
occupancy gives the claimed exceptional fraction. Test all kept sets
in the algorithm. A supported line is indexed by its attained pairs
modulo equality of lines. On this index and $\alpha$ mark the kept
predicate, the existence of a singleton and all identifications of
the designated points with one another and with earlier points.
Impose the regularity and $G$ predicates as well. This attains the
requisite intersections under the old action, with trivial kernel
over that action.
\end{proof}

Apply Lemma~\ref{ds:increase} with $W_i,U_i$ in succession as $W,C_*$.
The ratios $T_i/H_{i-1}$ are bounded. Thus there are $O(L)$ point
choices altogether. At each step the moving indices are actual points,
and all tables have size $2^{O(d)}$. The sets given by the construction
remain transported on the true choices even when their entire
membership has yet to be checked. All final maps are tested on the
original incidence relation and the prescribed data.

We now separate the two cases of Proposition~\ref{ds:ordinary}.
Connecting the cells at the final rate costs $O(1+d/Q)$ pivot
choices. This fits the bound on prescribed images in case (i).
In case (ii) we use the generating list instead.

In case (i) we now have rate $a=\Theta(Q)$. Select pivots until their
cells connect $G$. For the space $V$ of mean-zero functions constant
on the current components let $\Pi_V$ be orthogonal projection. The
expected dimension after adding one pivot is at most
$\operatorname{tr}(\Pi_V\mathbb E P_x)\le2^{-c_1a}\dim V$, since the
dimension of an intersection of two subspaces is at most the trace of
the product of their projections. Minimizing the actual component count
each time takes $O(1+d/Q)=O(L)$ pivots. Prescribe one point in $G$ and
follow these connections. Since $|G|\ge .8v2^{H_I}/r$, \eqref{ds:secant}
finishes case (i).

In case (ii) apply Lemma~\ref{ds:increase} once more with $W=P$
and the saved set of density $2^{-T}/r^3$ from Lemma~\ref{ds:sizes}.
Indeed $H=Q$, $14Q<T\le15Q$ and $a=\Theta(Q)$. This last use is
possible because the proof requires no upper bound $T\le Q$.
Write $W_*$ for the resulting $U$. Call a line usable if it has at
least $r/2$ members of $W_*$ and every such member has a singleton
witness. Its failure probability is $O(1/r)$ by the variance bound.
A supported usable line now gives all its members in $W_*$ by forced
evaluations.

\subsection{The common schedule in the generated case}\label{ds:replay}

The generating list would suffice if every supported line
could be adjoined in full. We have only a rule for usable lines,
and even on these it gives only the members in $W_*$. We shall
plan the extra insertions on the source. Some of these insertions
will be made by local comparisons, keeping all their permissible
maps. Only the remaining choices of images need to be counted
across successive operations.

We complete Proposition~\ref{ds:ordinary}. Let $F$ be closure under
intersections of distinct secants and under the usable-line rule,
starting with all previous data including the attained indices.
Over a fixed old map the extension through $F$ is unique if it exists.
Implement each round by comparing definedness, equality of supported
lines, the singleton tests and equality of point occurrences. Repeat
through a stationary round. A point outside an $F$-closed set lies
on at most one of its secants.

The auxiliary lists below serve two purposes. Given $y$ and
the external points, we can locate the list for $y$ on the lines
joining them. Conversely, if two distinct lines each supply a
witness, we can recover $y$ from the list and the external points.

For $y\in P$ let $e_y$ be the fraction of $x\in W_*$ equal to $y$
or with $xy$ unusable. By the uniform pair count $\mathbb E_y e_y=
O(1/r)$, so $W=\{y:e_y\le r^{-1/3}\}$ misses only $O(r^{-2/3})$
of $P$. Take a trial consisting of a list $E$ of $k$ independent
uniform points and $k$ independent starts in $W_*$, with $k$ a large
absolute constant. For every $y$ put
\[
             B_E(y)=W\cap\bigcup_{a\in E} I_a(y).
\]
For fixed $y$, except with probability $r^{-12}$ this list together
with $E$ forces $y$ by two different secants. Indeed one choice
fails to give a witness with probability at most
$1/v+|P\setminus W|/(v-1)$ by counting the lines through $y$, and
two choices coincide in line with probability at most $r/v$ apart
from individual failures. Use disjoint pairs of choices.

\topic{Local extensions.}
For an attained point $y$ consider $\{y\}\cup B_E(y)$, and for a
supported line $b$ consider $b\cup\bigcup_{y\in b}B_E(y)$. Call each
such set a fan. Given several trials we allow their separate fans and
also the joint point fan using all their external lists. Put
$t=\lceil d/(QL)\rceil$. A fan is eligible if fewer than $t$ of its
members together with the old points generate it by $F$. Adjoin all
eligible fans simultaneously, alternating with $F$ to stationarity.
This closure is monotone since eligibility persists under enlargement.

We detail the comparison for such a round. Test eligibility by
enumeration in each fan, of size at most $r+O(kLr^2)=2^{O(Q)}$.
For a prescribed fan match use the object consisting of the $F$-closure
of the old points and the whole fan, with the fan marked, its point or
line, the incidences defining it and the earlier marks. Include the
actual singleton evaluations and incidence on attained points.
Prescribe a generating list in the source fan and try all images
inside the other fan, testing generation there. Compare by $F$ over
the supplied old action. Drop these temporary prescriptions by merging
the successful comparisons. This gives all maps of the local object
over the old maps. Its kernel over the old identity has log order
$O(tQ)=O(d/L)$, since images of the roots determine everything.

A point may occur in several fans. We first require agreement
on the old map, leaving the new occurrences separate. This lets
us retain every lift needed when we next identify equal points.

Use both self tables and the cross table. Project to the old maps and
impose the local requirements simultaneously by compatible comparison,
including all eligibility flags. Lift one permissible old map and
each surviving homogeneous generator on each separate occurrence,
and adjoin the independent local kernels. This generates all the
maps before equality of repeated points is imposed, since two lifts
of the same old map differ by local kernels. Impose those equalities
also with earlier points, descend to actual points and keep preimages.

The new groups are sections of extensions by subgroups of products
of the local kernels. Each nonabelian simple subgroup section introduced
by one kernel has log order $O(d/L)$, and an alternating one consequently
has degree $O(d)$. Projection to the successive factors proves the
hypothesis of Proposition~\ref{gr:wide} throughout. The total order
of the product plays no role. All tables have size $2^{O(d)}$ after
identifying repeated points each round. Root trials have log count
$O(tQ)$ inside a completed comparison.

\topic{Planning.}
Use all provisional trials with equal weights. Initially close the
previous data, $K$, the external points and starts by the enlarged
closure. Let $p_y$ be the current fraction of trials containing $y$.
Choose a point with $1/2\le p_y<.99$ and promote it. If none exists,
choose a line through two points of fraction at least $.99$ containing
a point of fraction below $1/2$. Stop if neither choice exists.

In a promotion insert $B_E(y)$ before $y$, and in a line operation
insert all the corresponding lists before the points of the line.
Perform all insertions in a fixed source order, applying $F$ after
each and the enlarged closure after the operation. Do not skip entries
already present. Each operation makes at least one new point universal.
On stopping every fraction is at least $.99$, since the points of
such fraction contain $K$ and are ordinarily closed. Most importantly,
conditional on $E$ the sequence of insertions is common to all starts.
The schedule was chosen using the whole population of trials.

\topic{Counting insertions.}
We count an insertion only when it supplies a new auxiliary
point. The averaging operation, however, is performed even at
old points. This is why we planned the schedule in advance.
Given the external list, the walk at one start need not consult
the other starts to find its next averaging operator.

Run $k$ walks on $W_*$ starting at the respective starts. At an
auxiliary insertion $y'\in W$ average each distribution on the disjoint
sets $(W_*\cap b)\setminus\{y'\}$ for usable lines through $y'$,
fixing other positions. The support stays attained by the usable-line
rule. Conditional on $E$ the distributions at any step are independent
functions of their own starts, each with uniform expectation by double
stochasticity.

At this step the expected inactive mass is at most $r^{-1/3}$ per
walk, and the expected mass on a fixed line is at most $r/|W_*|$.
If their average for a given test is at least $1/8$, at least $k/16$
walks have mass above $1/16$. With expectation bound $\delta$ the
probability is at most $2^k(16\delta)^{k/16}$. For sufficiently large
fixed $k$, even summing the second test over $v^2$ lines the total
failure probability is at most $r^{-10}$, using $v\ge r^{100}$.

When $y'$ is new, at most one incident line contained two attained
points. Off that line every active cell of positive mass previously
carried its mass on just one point. Averaging distributes it over
at least $r/2-1$ points. Thus, off the failure event, the mean Shannon
entropy increases by at least $(3/4)\log(r/2-1)$ on a new insertion.
It never decreases. No independence of newness is used.

A promotion requires some new auxiliary insertion with probability
at least $.01-r^{-12}$ by the two secants. At a line operation both
supporting points are present and a specified low-fraction point is
absent with probability at least $.48$. The corresponding line fan
must then be ineligible. Except with probability at most $r^{-11}$,
the auxiliary lists force every point of the line. In this event at
least $t$ new auxiliary insertions are necessary, since fewer would
generate the whole fan. There are at most $kr^2$ auxiliary steps per
operation. Hence if $m_1,m_2$ count promotions and line operations
and $X$ counts new auxiliary insertions, the entropy bound gives
\[
       .4t m_2+.009m_1\le\mathbb E X
       \le O(d/Q)+O(kr^{-8})(m_1+m_2).
\]
In particular $m_1=O(d/Q)$, $m_2=O(d/(Qt))$ and $\mathbb E X=O(d/Q)$.

\topic{Selection and execution.}
Take $j=\lceil C_2 L\rceil$ independent trials. Run also their merged
version with all their points and rules, including the joint point
rule, on the same schedule. Insert all $j$ lists before the prescribed
point or line. The merged set contains each separate set after every
operation by monotonicity. The same entropy proof with $jk$ walks
conditional on the external lists shows that the expected number of
new auxiliary insertions in the merged version is still $O(d/Q)$.
Indeed the number of operations is now bounded and the added error
per operation is $O(jkr^{-8})$.

There is a choice with the following properties. Every promoted and
supporting point is present in some individual trial before its
operation. All external lists witness the two secants on every
scheduled point and line member. The merged count is $O(d/Q)$ and the
final union has size at least $.9v$. For the first two assertions the
failure probabilities are $O((m_1+m_2)2^{-j})$ and
$O(j(m_1+m_2)r^{-11})$. For the other two apply Markov's inequality
with a sufficiently large constant to the count and use expected
missing fraction at most $.01^j$. The trials can be found by exhaustive
search costing $2^{O(dL)}$, including the provisional population and
eligibility tests.

The planning argument counts new points, whereas execution
pays for images. The link is the threshold $t$. A line operation
has two supporting images to prescribe. For a promotion we need
to prescribe the center only when the local comparison does not
already supply the fan.

In execution prescribe the images of the external points and starts.
At each scheduled line prescribe the two supporting images, at cost
at most $2d$ bits, so each new auxiliary point has at most $2^{O(Q)}$
possible images in the corresponding fan. The line members themselves
are forced by intersections. A promoted point is already attained.
If its joint point fan is eligible it too is attained. Otherwise the
operation has at least $t$ new auxiliary insertions, since the
center has already been attained and the rest of this fan consists
of auxiliary lists. We may spend
$d$ bits to prescribe that point image followed by $O(Q)$ per new
insertion. These prescriptions can use the full corresponding union
of lines, regardless of the insertion order on the target. Thus all
retained choices after preparation cost
\[
             O\left(dL+\frac{d^2}{Qt}+Q\frac dQ\right)=O(dL).
\]
Use the closures with their full returns after each operation. On the
true choices the transported sets and all forced identifications
agree. At the end \eqref{ds:secant} attains every point. Test every
collinearity and every prescribed relation. Each trial has only
polynomially many rounds and completed local comparisons in addition
to the stated enumerations. In both cases merge the successful
comparisons by \eqref{eq:merge}, or retain them separately if later
tests refer to the prescriptions. Before using the ordinary action
in the exterior, release temporary prescriptions by merging after
their tests, retaining the prescribed images of $K$. This proves Proposition~\ref{ds:ordinary}.

\subsection{Exterior points and the ternary relation}\label{ds:atoms}

We return to the full design on $N$ points. From now on $P$
denotes the subdesign already compared, of order $v$. The
exterior components were defined using whole lines. To determine
individual point images outside $P$ we need a more restrictive
operation.

Assume that $P$ is a proper ordinary closure as prepared above. We
keep its point action, including the prescribed images of $K$. Write
$G$ for the graph on exterior points defined there, of degree
$D=(r-2)v$. Each of its components has size $m\le Cv$.
Here \emph{intersection closure} means adjoining only the intersections
of distinct secants, computed in the full design. If $F$ is
intersection closed and contains $P$, a point outside $F$ has at most
$r$ neighbors in $F$ in $G$. Indeed all such neighbors lie on the
one possible secant through the point.

\begin{lemma}\label{ds:atomslemma}
There is an intrinsic polynomial-time partition of all but $o(N)$
exterior points into sets $B$, called atoms, of sizes in $[D/3,Cv]$.
Each atom lies in the intersection closure of $P$ and two of its
members. There is a symmetric relation on ordered triples of atoms
such that
\begin{enumerate}
\item on any related triple the intersection closure of $P$ and any
two atoms contains the third,
\item one can give the related triples nonnegative weights whose
sum over any third coordinate lies between $|B||B'|/3$ and $|B||B'|$
at a prescribed pair $B,B'$, including $B=B'$.
\end{enumerate}
\end{lemma}
\begin{proof}
Our first aim is to turn a statement about many points of an
atom into a statement about the whole atom, as in \eqref{ds:many}.
We then find two points whose closure contains enough members to
use this implication. The same implication will turn a count of
collinear triples into the required forcing rule.

Inside each component join two distinct points in $H$ if they have at
least $D/(10C)$ common neighbors in $G$. The overlap counts at each
point sum to $D^2$, and counts below threshold contribute at most
$CvD/(10C)$. Thus $H$ has minimum degree at least $D/2$. Every point
of $F$ incident with an edge of $H$ leaving $F$ has at least
$D/(10C)-r\ge D/(20C)$ neighbors outside $F$ in $G$. There are
at most $rm$ crossing edges of $G$, so all these edges of $H$ meet a
set of at most $20Crm/D\le40C^2$ points on the $F$ side.

Put $k_0=\lceil100 C^3\rceil$. Let $R(x)$ consist of $x$ and all
points inseparable from it in $H$ by deleting at most $k_0$ other
points. Vertex cuts compute this relation. The separator just found
shows that
\begin{equation}\label{ds:sep}
           x\notin F\quad\Longrightarrow\quad |R(x)\cap F|\le k_0 .
\end{equation}
For analysis split any current cell containing a separable pair by
a cut in the original graph $H$, deleting the cut globally and using
the remaining components to split that cell. Initially there is one
cell. Different cells have no surviving edges between them. While at
most $D/10$ points have been deleted each nonempty cell has size at
least $.4D$ by minimum degree. Thus a single cut cannot erase a cell,
and there can be at most $3C$ cuts, deleting a set $E$ of size at
most $3Ck_0=o(D)$. This also verifies the deletion bound inductively.
On the remaining vertices the relation is exactly the union of the
cell cliques.

The cuts serve only to prove separation. To obtain a partition
preserved by every isomorphism respecting $P$, we use the rows
of the original relation $R$. No cut enters the definition.

Keep $x$ if at least $D/4$ points $y$ have
$|R(x)\triangle R(y)|\le D/20$, and group the kept points by row
distance at most $D/4$. Every undeleted vertex is kept. Each kept
vertex is within $D/20$ of an undeleted row, and different cell rows
differ in at least $.8D$ positions. As rows of one cell differ in at
most $|E|$ positions, the rule gives precisely one atom per cell,
independently of all cuts. If more than $k_0+3Ck_0$ points of an atom
are in $F$, more than $k_0$ undeleted members are in $F$. By
\eqref{ds:sep} every undeleted member is then in $F$, hence every
kept member of the atom is in $F$ by its row distance. We have proved
\begin{equation}\label{ds:many}
              |B\cap F|>(1+3C)k_0\quad\Longrightarrow\quad B\subseteq F .
\end{equation}

For $x,y$ independent uniform in $B$ let $d_B(u)=|N_G(u)\cap B|$.
Then
\[
 \mathbb E\sum_{u\in N_G(x)\cap N_G(y)}d_B(u)
         =\frac{\sum_u d_B(u)^3}{|B|^2}\ge \frac{D^3 |B|}{m^2}.
\]
Delete coincidences $x=y$, of contribution at most $D^2/|B|$, and
common neighbors on $xy$, of contribution at most $rD$. Some pair
still gives at least $D^3|B|/(2m^2)$. Every remaining common neighbor
lies in the intersection closure $F$ of $P,x,y$, by using the two
different lines meeting $P$. Incidences to $B\setminus F$ contribute
at most $r|B|$. It follows that
$|B\cap F|\ge(D^3|B|/(2m^2)-r|B|)/D>(1+3C)k_0$, using $v\ge C^{100}$.
This proves the assertion about two members. They can be found by a scan.

Relate three atoms when they contain at least $v^{3/2}$ ordered
collinear triples of distinct points in the prescribed roles. Use
their count divided by $r-2$ as weight. For the intersection closure
of $P,B,B'$ a point outside it can contribute at most $r^2$ triples
in the last role, and any point at most $r|B|$. Thus
$r^2 Cv+(1+3C)k_0 rCv=o(v^{3/2})$ and \eqref{ds:many} force the
third atom. For given $B,B'$ the unrestricted count is
$|B|(|B'|-\mathbf1_{B=B'})(r-2)$. At most one completion per pair
belongs to $P$. All completions lie in the ordinary closure of the
two components together with $P$. This contains at most $C$ exterior
components and hence at most $3C^2 k_0$ omitted points and $3C$ atoms.
Omitted points and discarded triples cost at most
$3C^2 k_0 r|B|+3Cv^{3/2}=o(|B||B'|)$. As $r\ge4$ the stated lower
bound follows. The upper bound is immediate. Each component misses
at most $3Ck_0=o(D)$ points, proving the assertion about the union.
\end{proof}

\topic{From points to weighted indices.}
In a quasigroup two letters in specified roles determine the
third. A pair of atoms can have several completions. Two facts
let us use the same comparison in both cases. The weights of the completions give growth of
closed systems, and the actual member maps force the maps on
the completions. We verify these in turn.

Adjoin an index $e$ of weight one for $P$, with the additional triples
$(e,B,B)$ in every order of weight $|B|$, and $(e,e,e)$ of weight one.
The point action on $P$ is still present. In a quasigroup use the
letters themselves with weight one and give each multiplication
triple weight one. Use all three orientations of the completion
rule, retaining the roles in the multiplication table. Start with
the prescribed point in the triple system or the identity in the
loop. Close under multiplication and both divisions. The image
of every resulting letter is forced by evaluation.

Write $w$ for the sum of index weights. In either system a closed
set contains its initial system and all completions on any two
members. In a closed set, or after grouping its members into parts,
the occurrence weights $M$ satisfy in all three roles
\begin{equation}\label{ds:marg}
     \tfrac13 w(B)w(B')\le \sum_{B''} M(B,B',B'')
                               \le 2w(B)w(B').
\end{equation}
This follows by addition from Lemma~\ref{ds:atomslemma} and the marker
weights, or by the quasigroup identities. Given a closed $S$, take
components outside it by joining two indices occurring in a triple
with one index in $S$, in any roles. These are the orbits required in
Theorem~\ref{mk:comparison}(iii). For any exterior index $x$ its
completions against $S$ are exterior by closure. They have total
index weight at least $w(S)/6$, by summing \eqref{ds:marg} at $x$
and then applying the upper bound with the completion in the second
specified role. They belong to its component. Enlargement swallows
whole components or joins them. Each pair has a forward completion,
and total weight is at most $N$. This checks the growth assumptions,
including after contracting $S$ to one index.

\topic{Legal maps.}
For atoms require the given map on $P$ to be allowed, require the
actual members and all marks and relations to correspond, and for
each list of at most three atoms require the map there together with
$P$ to extend to an isomorphism of the two intersection closures.
This includes the empty list. The operation has four arguments and
is undefined for a repeated endpoint, equal lines, or disjoint lines.

On a given action, compare all four-tuples with the undefined flags
and equality of the defined outputs, including old points. Iterate
on actual points through a stationary round. In different lists use
different copies of auxiliary evaluations. Only designated actual
members have to agree across lists. These tests are preserved by
composition and inverse and pass for every genuine map.

Over the map on $P$, the images of one atom and its two roots
determine its member map by the unary test. On a triggering pair the
intersection evaluations from its members and $P$ contain all real
members of each output by Lemma~\ref{ds:atomslemma}. Mark these
outputs and compare equality of points and of atom membership across
pairs. Thus the two input maps force the third, even when the pair
has many completions at the index level. On a supplied action this
propagates by simultaneous evaluations until closure. Check all
legality tests there. A prescribed exterior orbit match can therefore
be solved by trying one atom image and two root images, or one letter
image for a quasigroup, and propagating with the moving old system.
One such choice reaches the orbit by the component definition.
Indeed a component edge given by a member and a base point cannot
leave any closed system containing both, by closure in every role.
Thus the induced orbits in a closed subsystem agree with the ambient
ones meeting it. All legality tests restrict to this subsystem, with
its inherited member tags. For a quasigroup this follows also for
both divisions from closure and finiteness.

Merge before going on to another orbit. This costs $2^{O(d)}$ trials
inside a completed comparison and requires the named operations on
the old action.

\subsection{The order of an attained action}\label{ds:order}

The large product of independent permutations used in a round of
Proposition~\ref{ds:ordinary} is absent after comparison of $P$.
We record a bound on the group that remains.

\begin{lemma}\label{ds:base}
The automorphism group of a Steiner design on $v\ge r^{100}$ points,
$r\ge4$, has logarithmic order polynomial in $D'=\lceil\log v\rceil$.
\end{lemma}
\begin{proof}
The proof has two stages. First we make each orbit small
enough that most lines meet each orbit at most once. Then on
such a line, fixing two points fixes the whole line pointwise.
Here we only bound the order of a group, so we can use more pins
than we could afford to match by enumeration.

We first fix polynomially many points so that all orbits have size
at most $v^{1/5}$. If $r\le (D'+2)^{1000}$ take $b=r^{16}$
independent uniform pins at each round. From a set of $m$ already
reached points adjoin all interiors of their lines to pins. For a
fixed outside target at least $m$ choices of a pin reach it, by
counting the $r-2$ choices for each owner and dividing by the maximum
multiplicity $r-2$. Thus the expected size including old points is
at least $m+(v-m)(1-(1-m/v)^b)$. Start at a pinned point and choose
lists attaining this bound. For $m\le v/b$ the gain factor is at
least $b/4$. One more round reaches half the points, and $O(D')$
pins in one final round reach all by the union bound. Each point has
a description from a preceding point and a fixed pin with at most
$r-2$ choices. Hence its orbit has size at most
$(r-2)^{\lceil\log_{b/4}v\rceil+2}\le v^{1/5}$.

For larger $r$ we give a slower version of the size construction,
used only to bound order. Take the singleton path to density
$\tau/r^9$ as in Lemma~\ref{ds:sizes}, allowing $O(D')$ steps. We
need log occupancy $x$ within a constant of $10\log(D'+2)$. The
initial state and \eqref{ds:add} apply unchanged since all paths
after the crossing are of bounded length. Let $y_0$ be the initial
residue and form successive sums with $y_0$. The desired residue
in this coordinate is $y\equiv t_0+10\log(D'+2)\pmod Q$.
At each step we can
choose an error in $[1,E]$ or one in $[99E,102E]$. After
$m=\lceil Q\rceil$ additions the residue is
$(m+1)y_0$ plus the sum of errors, modulo $Q$. Choose a desired sum
in $[20Em,80Em]$ giving the target residue. Track its linear
interpolation, taking the smaller error when at or above the
interpolation and the larger otherwise. The discrepancy stays at
most $102E$ by induction. Thus $h=2^x=\Theta((D'+2)^{10})$, with
polynomially many pins. For sufficiently large $D'$ the target is
farther than $102E$ from either endpoint.

Use the regular lines and the set $G$ constructed before
Lemma~\ref{ds:increase} with $h'=h=r|U|/v$ the actual occupancy
of the constructed set $U$, without the extra line test. For $S\subset G$ of size $m\le v/r$ expose other members of
$G$ on regular lines from $S$ to one uniform pin, excluding the pin.
The expected output size is at least $mh/5$. To see this write
$n_x(t)$ for the number of owners in $S$ producing $t$ at pin $x$.
Each owner has $(1-o(1))|G|$ good partners and each pair has $r-2$
possible pins. Hence $\mathbb E_x\sum_t n_x(t)=(1+o(1))mh$.
Two different owners producing the same output require the pin
and the output to lie on the line joining the owners. This line
must be regular, so there are at most $r$ pin choices and $2h$
outputs. Consequently
\[
 \mathbb E_x\sum_t n_x(t)(n_x(t)-1)
              \le 2m(m-1)rh/v\le 2mh .
\]
Cauchy--Schwarz on the pin and output gives
$\mathbb E_x|\{t:n_x(t)>0\}|\ge (1-o(1))mh/3$.

The probability of reaching any fixed point is at most
$\delta=rm/v$ by counting pins separately for each owner. Take
$b=\lceil(3h)^{200}\rceil$ independent pins. Concavity of
$1-(1-u)^b$ on $[0,\delta]$ bounds the expected union from below by
\[
           (mh/10)\min\{b,1/\delta\}.
\]
Starting with one pinned member, as long as $\delta<1/b$ choose a
list giving at least a factor $b$. Once $\delta\ge1/b$ a further
round reaches at least $hv/(10r)$ points. If the size has already
exceeded $v/r$, we may apply this last argument to a subset of
$\lfloor v/r\rfloor$ owners. Each new point has at most $2h$ images
per preceding owner image. Its orbit has size at most
$(2h)^{\lceil\log_b v\rceil+2}\le v^{1/100}$. By \eqref{ds:secant}
the remaining points use at most four such points each, so the
desired orbit bound follows.

Color by these orbits. At most $v^{6/5}/2$ lines contain a repeated
color. At most $50r^2 v^{1/5}$ points lie on more than $v/(100r)$
such lines. Call them exceptional. For every nonexceptional $y$ at
least $.9v$ choices of $x$ give a line $xy$ with distinct colors and
no exceptional point, by removing also the lines from $y$ to exceptional
points. Begin with a single fixed nonexceptional point. From a set $S$
of such fixed points of size at most $.55v$, there are at least
$(r-2)|S|(.9v-|S|)$ triples $(x,y,t)$ on the indicated lines with
$y\in S$, $t\in I_x(y)\setminus S$. For each $x,t$ at most $r-2$
values of $y$ occur. Some further pin $x$ therefore fixes at least
$.35|S|$ additional nonexceptional points, since the lines are fixed
setwise and colors distinguish their members. After $O(D')$ steps
\eqref{ds:secant} fixes all points. Multiplying the number of pins by
$D'$ bounds the log order.
\end{proof}

Every completed legal action has polynomial log order. Project first
to $P$ in the Steiner case. Over its identity a greedy list of $O(d)$
atoms or letters generates the closed system by the weight gain.
Each generator requires at most three images. This gives log order
$O(d^2)$ for the kernel and for each individual private group on a
generated subsystem over the old identity. Matrix actions of total
natural bit width $O(d)$ preserve the polynomial bound.

\subsection{Simultaneous comparison over an attained system}\label{ds:joint}

We specify the additional group hypotheses. In this subsection a
\emph{slot} is a part of a partition of the letters or atoms, with
the attained closed system as one permanent part. The base determines
the permutation of slots. An individual slot comparison retains the
actual member map, extending legally to the closure it generates
over the permanent part. The kernel $G_i$ at slot $i$ fixes the base.

Rows involve at most three slots. A triggering row has the property
that the maps at two of its places and the base map determine the
third map. A repeated slot is used only once.

\topic{Obtaining the slots and rows.}
Start with the name classes of Hypothesis~\ref{mk:operations}(c)
and one extra label for unselected indices. Retain all original labels
and refine the exterior indices by their sets of ordered pairs of
witness labels for triples, in all roles, until stable. The old part
is left intact. Keep weights, counts and marks. Each refinement uses
occupied comparison of the distinct records with the given movement
of the previous labels. The new label movement is determined by
this movement. At stability, if two parts witness an exterior third
part, every index of the third has a witness in those parts. The
permanent part is already present with its base map. Thus closure
of a union of slots with the old part is a union of slots. On a
selected slot prescribe its match, impose the actual subset test on
the given name comparison and project. These entries contain all
restrictions of genuine full answers and are legal on their own
generated systems.

A slot obtained by closure can have several witnesses. At
first we compute the possible maps of that slot, testing one
witness at a time. Requiring a common map of the slot in these
tests still leaves open the consistency of the maps on the
witnesses themselves.

Starting with the selected slots and the permanent part, add in waves
all slots witnessed by two earlier ones. This reaches everything by
closure. For a new slot $k$ and one earlier witness $e$ use the two
earlier entries over the same base map, with the prescribed image
witness $e'$. Check by forced evaluation all tests on their generated
closure. It contains $k$. Project to the base and the map on $k$,
obtaining an entry $T(e,e')$. This map is legal on the system generated
by $k$. Composition and inverse hold through matching middle witnesses
since the earlier maps and their forced evaluations compose. For
a prescribed $k\mapsto k'$ require the \emph{same} pair $(b,h)$ of
base map and member map on $k$ to satisfy
\[
            (b,h)\in T(e,be)\quad\text{for every earlier witness }e .
\]
Try the images of one witness first and within its entry impose the
remaining compatible table, retaining both coordinates. Here is how
to form a table entry inside the first witness coset. A competing
entry may have a different homogeneous group. On two disjoint
copies take the product of the two cosets and compare the diagonal
relation on cross pairs, both on the slot and on the common base.
A pair preserves this relation precisely when its maps agree on
both coordinates. Project to the first copy with full preimages,
using the faithful base action or first restoring its denominator.
This is a named test on two supplied groups. The rectangle condition
persists by composition through the common middle witness, using
the self entries of the first witness as well. The same test enforces
base agreement in any one row, which has bounded length. Merge the
trials immediately. This proves the induction on waves, with no demand
that the earlier maps chosen for distinct witnesses already agree.
Their agreement will be required now.

For each row prescribe its slot match, combine the corresponding
entries over one base and check legal extension to the closure of
the row. All triggering rows have the required determination property
by uniform witnesses. Indeed if a pair forces a third atom, adding
that atom to the pair does not change the generated closure. Its
designated member map must therefore be the one forced by the pair.

Test also triples that force nothing. A simultaneous solution of all rows gives a
legal map, since every defining test uses at most three indices over
the permanent part. Each original name comparison was the full
comparison on its generated subsystem with the inherited legality
tests, old action and tags. A solution preserving the original class
preserves its generated subsystem and passes all these tests there.
This argument uses the defining relations of the original problem.
Separate projections alone would not recover an arbitrary additional
permission on the class. In particular forced values
on intersecting closures agree with the single map on actual members.
The remaining problem is to solve the rows simultaneously.

\topic{A bound with multiplicities.}
An estimate for one slot gives little control over a sum taken
over all slots. Instead we first bound the cost of the simple
quotients visible together in a transitive action. We then use
the mass moved by each nonidentity element to pass from a bound
on one orbit of tests to a bound for the whole group.

For a group $B$ let $\eta(B)$ be the sum of $\log\mu(T)$ over its
nonabelian composition factors with $\mu(T)>d^{C_3}$, counted with
multiplicity. Here $\mu$ denotes minimum proper index and $C_3$ is
a sufficiently large absolute constant. We give the calculation
assuming the usual soluble outer automorphism theorem and the following
two structural inputs used for primitive groups. A nonabelian minimal
normal subgroup in primitive degree $b$ has at most $\log b$ simple
components, and a primitive irreducible linear group on a space of
size $b$ has order at most $b^{40}$ or a normal quasisimple subgroup
of index at most $b^5$. We use these statements in the forms of
\cite[Lemma~B.1.3]{GI} and \cite[Proposition~9.3]{Q}, respectively.

Let a transitive group of degree $b$ admit an epimorphism onto
the full product $\prod_i T_i$, where the $T_i$ are nonabelian
simple groups with $\mu(T_i)>\log b$ for every $i$. Then
\begin{equation}\label{ds:trans}
                   \sum_i\log\mu(T_i)\le 41\log b .
\end{equation}
Indeed if two normal subgroups both project onto $T_i$, their
commutator lies in their intersection and projects onto
$[T_i,T_i]=T_i$. Thus for the kernel on any block
system its action on one block carries all the factors it covers,
since the coordinate kernels are conjugate and intersect trivially.

For a minimal nontrivial proper block system that action is trivial
or transitive by primitivity of the block stabilizer. Induct on the
block size and number of blocks, using the latter for the remaining
factors. In the primitive nonabelian case a minimal normal subgroup
can supply at most one simple quotient coordinate by minimality,
of index parameter at most $b$ by the point stabilizer argument.
Its centralizer is semiregular. Modulo both groups no selected factor
survives by the component bound and soluble outer action. In the
affine primitive case pass to the irreducible point stabilizer and
choose a transitive permuted direct decomposition into the maximum
number of summands. There are at most $\log b$ of them. The kernel on
summands still covers the product and its image on one summand does
also, by the conjugate-kernel argument. This image is normal in the
primitive irreducible linear action of the summand stabilizer. The
linear group input bounds the cost by $40\log b$ or by $5\log b$
and one more simple coordinate. This proves \eqref{ds:trans}.

Suppose now $\log|B|$ is polynomial in $d$, below $d^{C_3}$, and
every nonidentity element moves a fixed positive mass of tests with
orbit lengths $2^{O(d)}$. Then $\eta(B)=O(d)$ also for each subgroup.
Indeed restrict to the subgroup $H$ acting by inner automorphisms
on all counted chief layers. The quotient $B/H$ has no counted factor,
by the bound on the number of components and soluble outer groups.
Thus $H$ maps jointly onto the product of the counted factors by
conjugation. Indeed for each counted layer $M/N$ the image of
$H\cap M$ in $M/N$ is all of it, since $M/(N(H\cap M))$ is
a section of $B/H$ and $M/N$ is a product of counted factors.
Elements of $H\cap M$ realize every inner action on this layer
without changing any higher layer. Prescribe the actions from
top to bottom. For each coordinate $i$ take a minimal normal
subgroup of $H$ among those mapping onto exactly that coordinate,
denoted $D_i$. If $D_i$ moves a test, the kernel on its $H$-orbit
has trivial projection to $T_i$. Otherwise its commutator with $D_i$
would still cover $T_i$, contradicting minimality. Hence the transitive
image covers all active factors jointly. Take expectations in
\eqref{ds:trans}, using one nonidentity element of each $D_i$.

Use uniform points on $P$ by \eqref{ds:secant}. For the kernel over
$P$ or on quasigroups take the weighted index and, for atoms, one
determining root pair. Its orbit has size at most $2^{3d}$. Pointwise
fixed indices are closed by forcing, so by \eqref{ds:marg} a
nonidentity map moves at least $1/7$ of the mass. On matrix actions
use uniform vectors one coordinate at a time, with at least half moved
and the sum of log orbit bounds $O(d)$. Filtering by these projections
gives $\eta=O(d)$ throughout, including every section of an individual
$G_i$ by taking preimages.

We will allow a previously solved quotient of the slot equations
to be retained as part of the base. Suppose these promotions keep
actual coordinate preimages and the forcing implications on every
solved layer. In the kernel $J$ over the original base the coordinate
images are sections of the $G_i$, jointly faithful. Indeed the
denominator is the product of the current private groups and a
representative over the original identity fixes all slot indices.
Follow this representative through the earlier projections. At a
restriction retaining independent choices the new denominator is
the intersection of the old one with the restricted numerator,
so a trivial value stays trivial there. At the first promotion
giving a nonidentity value it is a homogeneous solution over the
preceding identity. The slots of zero value are closed under
triggering triples and include the permanent slot. Every currently
trivial coordinate was trivial at that promotion, since the private
groups only shrink.

Consequently a nonidentity element has nontrivial projections at
weight at least $1/7$ of the total, and $O(d)$ greedy generating
slots determine the kernel. Thus $\log|J|=d^{O(1)}$. Apply the same
$H,D_i$ argument to this kernel, now testing projection at a slot.
All factors with nontrivial $D_i$ projection there are covered jointly
by the slot image, whose $\eta$ is $O(d)$ by the individual bound.
Taking expectations gives $\eta(J)=O(d)$ also after restriction. This
proves the estimate on the promoted base and on products with
boundedly many additional retained coordinates.

\topic{Requirements for the incidence comparison.}
Consider two rows through the same slot $i$. A correction of
the map at $i$ enters \emph{both} equations. In an elementary
layer we have one variable for each slot and a discrepancy for
each row. We can therefore express the obstruction to correcting
all the rows together as a single coset of a linear subspace.

For clarity, in an elementary layer with active spaces $E_i$ at the
slots, write $L_I$ for the homogeneous row kernel over the base
identity and put
\begin{equation}\label{ds:boundary}
 E=\bigoplus_i E_i,\qquad D_0=\bigoplus_I E|_I/L_I,\qquad
              \partial x=(x|_I+L_I)_I .
\end{equation}
A choice of lifts of a base map gives a vector of row discrepancies
in $D_0$, using the target coordinates. Changing those lifts by a
translation $x$ changes the vector by $\partial x$, up to sign.
Thus its class in $D_0/\partial E$ is well defined. Composition adds
discrepancies with transport of the second by the first. This gives
an affine comparison on the quotient with the discrepancy of a
cross representative included in the target. A \emph{reading} of a
vector is its restriction as a functional to a specified subspace of
the dual.

We separate the requirements on the group algorithms from
their verification. Proposition~\ref{ic:result} below establishes
all three parts of the following hypothesis. The use of the
readings to finish the simultaneous comparison is in
Lemma~\ref{ds:jointlemma}.

\begin{hypothesis}[Actions on incidence data]\label{ds:source}
Assume the two structural inputs preceding \eqref{ds:trans} and the
soluble outer automorphism theorem. On the generated systems above
assume the following, uniformly with all earlier prescriptions.
\begin{enumerate}
\item The attained actions, the promoted bases just described, their
products with boundedly many retained coordinates and the chart
actions of total natural bit width $O(d)$ admit the inputs of
Proposition~\ref{gr:marked} for named, occupied and compatible
comparisons and intersections, with effective preimages. This includes
the tests \eqref{gr:weights} on the actual elementary sections,
paired sources and lifts after restriction. It applies also on a
completed loop and its induced actions on tuples of letters.
\item For the above systems of rows over one base, assume a reduction
by sections to elementary and nonabelian simple direct product
layers, retaining preimages, row projections and all forcing
implications. At a split solve the quotient first and promote only
its solved coordinates. Before using surjectivity impose common
base projections and the simultaneous projection at each individual
coordinate for all its incident rows, repeating after restrictions.
Assume that the nonabelian layers can be solved with full lifts and
that this reduction costs $2^{O(dL)}$ work and calls to the first
part and to elementary layers, including all restrictions and failed
trials. A promoted kernel must have the faithful coordinate
projections used above.
\item In an elementary layer assume one can, in $2^{O(dL)}$ work and
calls to the first part, reduce the affine comparison of
\eqref{ds:boundary} to a flag of residual modules with the following
property. Use at most $2^{O(dL)}$ preliminary coset trials in total per
layer, including failures, each followed by a full flag calculation
without further unresolved branching at individual grades. The flag has length $2^{O(d)}$. On each grade one has a
transported list of at most $2^{O(d)}$ dual subspaces spanning its
dual, with an effective action on the list, the induced
linear transports between the dual subspaces, the affine offsets
and lifts to the retained base. The stabilizer of each
listed subspace has linear image on it of order $2^{O(dL)}$.
The list and image generators are computable within the same bound.
Any preliminary constraints must preserve every solution and retain
the full correction space $\partial E$ before taking the quotient.
\end{enumerate}
\end{hypothesis}

The multiplicity bound explains the restriction on high matrix factors.
For example a simple classical quotient containing a supported
$\operatorname{SL}_b(q)$ off the center has
$\log\mu=\Omega(b\log q)$ for large $b$. To see this, restrict a
faithful permutation representation to the last-column additive subgroup. A
nontrivial character occurs over $\mathbb C$, hence its entire orbit
of $q^{b-1}-1$ nontrivial characters under
$\operatorname{SL}_{b-1}(q)$ occurs. Thus all such factors with
$b$ above a large multiple of $L$ have total width $O(d)$, counted
with multiplicity. In the action on $P$ fixing $K$ pointwise, even
for long lines the ordinary filtration gives $\mu\le r$. Here a
subgroup fixing a set of $v r^{-1/4}$ points pointwise is trivial
for large $r$ by \eqref{ds:secant}. These facts do not establish the
module identities \eqref{gr:weights} or the existence of the dual
subspaces of the third part. In particular the latter requirement
concerns a quotient of a sum of possibly exponentially many spaces.

\subsection{Reduction of the incidence hypotheses}\label{ic:start}

We give a sufficient set of group theoretic inputs for
Hypothesis~\ref{ds:source}. In particular, an elementary obstruction
in \eqref{ds:boundary} may have exponentially large dimension. The
small order of the group at a single slot does not give the required
readings by a dimension estimate.

The group calculations will repeatedly pass from a section to
the group representing it. For example, a condition on the
conjugation of one simple component restricts all later choices
of lifts. We record the operations that allow us to carry the
resulting subgroup forward on the original permutation domain.

\begin{lemma}[Group algorithms on sections]\label{ic:external}
On permutation covers of degree $2^{O(d)}$ the following operations
with specified denominators take deterministic time $2^{O(dL)}$,
allowing a polynomial in the length of the explicit data. Retain
generators of full preimages.
\begin{enumerate}
\item Compute chief series, socles, the simple components of
nonabelian chief layers, their induced actions, kernels of
actions on sections and of linear actions, and the subgroup
inducing inner automorphisms on each component. Compute a
supplement with nilpotent intersection with a specified normal
subgroup.
\item Compute module composition series and spaces of intertwiners
in dimension $2^{O(d)}$ over prime fields of size $2^{O(d)}$.
\item For each supplied simple section, identify whether it is classical of natural
dimension greater than $C_0L$. In that case construct its natural
perfect cover and projective maps in both directions. Here $C_0$ is sufficiently
large and we use the symplectic model in odd orthogonal dimension
in even characteristic. Each remaining nonabelian simple section
under consideration is alternating, of bounded order, or a
section of a linear group of dimension $O(L)$.
\end{enumerate}
\end{lemma}
\begin{proof}
For part 1 use~\cite[Proposition 4.17]{Y} on the presentation
with its given denominator. This includes the supplement. The
normalizer used there is that of a Sylow subgroup of a normal
subgroup. For socles, kernels on sections and testing and
lifting inner automorphisms use~\cite[Section A.4]{HJ}. First
fix the components individually. On a simple component $T$
use the faithful automorphism action constructed there on
subgroups of $T$. With $\pi$ the induced map of the component
stabilizer into that permutation action, the preimage of
$\operatorname{Inn}(T)$ is a kernel modulo the normal inner
group. A conjugating element is recovered by constructive
membership in the inner group, which is isomorphic to $T$.

Impose these tests successively, always with the current
preimage. The number of components across all layers is at
most the log order of the cover, a polynomial in its degree.

For part 2 use~\cite[Corollary 5.14 and Proposition 5.16]{Y}
repeatedly on the current quotient to find a minimal nonzero
submodule. The number of iterations is at most the original
dimension. Compute intertwiners by the linear equations on
generators. The algorithms are polynomial with the prime
charged by value, as permitted here.

For the large classical factors we need more than a bound on
the order. We shall have to specify subgroups supported on
particular axes, so we need the maps to and from a matrix model.

For part 3 apply Lemma~\ref{gg:models} to the faithful action
constructed there for each supplied simple section. In the
enumeration case put $t=|T|=2^{O(d)}$. Recognize alternating
groups on at least seven letters by order and a search on
generating pairs. Test all images of a generating pair in the
candidate table, checking the induced map on the entire table.
By~\cite[Lemma 4.7]{Y} such a pair exists. Otherwise use the
\emph{search in the proof} of~\cite[Proposition 5.7]{Y} on the
remaining tables. It enumerates the natural groups of
dimension $m\ge16$ over matrix fields of order $Q$ satisfying
$Q^{m^2}\le t^{64}$ and tests their projective quotients by
generating pairs. The bound (5.6) there ensures that a large
classical group is found. The running time is polynomial in
$t$ and all representatives modulo the scalar kernel are
available. As usual we use the natural dimension of the
recovered model. This step would not follow just from the
order estimate in the alternative of that proposition.

Failure leaves bounded classical ranks, exceptional types and
bounded exceptions by the same classification argument. The
exceptional families have bounded projective representation
degree over finite fields, as recorded in
\cite[Table~1 and Lemma~2.2]{BRM}. A subgroup of a projective linear group
is a section of the inverse image in the general linear group.
Here we need this last assertion only as a bound on the types in
the kernel. The small natural models found in the search also
satisfy the asserted dimension bound. This proves part 3.
\end{proof}

The two primitive group estimates used before \eqref{ds:trans}
follow from the two stabilizer cases of~\cite[Lemma B.1.3]{GI}
and from~\cite[Proposition 9.3]{Q}. In the former, with $a$
components, the degree is at least $2^a$ in the product case
and at least $|T|^{\lceil a/2\rceil}$ in the diagonal case.
For solubility of outer groups use~\cite[Lemma 4.7]{Y}. For
central closedness of $\operatorname{SL}_a(q)$ in rank used
below we use~\cite[Lemma 10.2]{Q}, which applies for $a\ge5$.
These facts and Lemma~\ref{ic:external} use no comparison on
an incidence structure.

For a simple module the translates of a single nonzero subspace
span the module. There are two costs to control. The index of a
subgroup preserving the subspace bounds the number of translates,
and its image on the subspace governs the cost of comparing one
reading. The next lemma will give us both bounds when we treat
the kernel left after separating the large classical factors in
Section~\ref{ic:reading}.

\begin{lemma}\label{ic:hj}
Suppose the nonabelian factors of a permutation group $X$ have
faithful permutation degree $d^{O(1)}$, are sections of linear
groups of dimension $O(L)$, or have log order $O(L^2)$. Suppose
the degree $t$ of $X$ is at most $2^{O(d)}$.
On a given elementary chief factor, or its dual, one can find a nonzero
subspace and a subgroup preserving it of index $2^{O(d)}$ in $X$,
with linear image on the subspace of log order $O(dL)$, in time
$2^{O(dL)}$.
\end{lemma}
\begin{proof}
The mixed width in \cite[Definition~A.4]{HJ} is $O(L)$.
By \cite[Lemma~B.5]{HJ} there is a subgroup $X_0$ with the
full linear image of $X$ on the chief factor, on which both
orientations occur as subquotients of the permutation module.
The chosen orientation remains simple over the prime field since
the linear image is unchanged. Its endomorphism ring is a finite
field. After scalar extension to that field take one absolutely
simple summand, which occurs in the extended permutation module.
Indeed the image algebra on the prime-field simple module is a
full matrix algebra over the endomorphism field, and extending
scalars splits its center into copies of that field.

Apply \cite[Lemma~B.7]{HJ} with both groups equal to $X_0$ and
the true representation, so the conjugation identity there is exact.
This gives an index $t^{O(1)}$ subgroup of $X_0$ and a nonzero
invariant span with \emph{ordinary} linear image of log order
$O(L\log(t+2))$. Use the prime-field span of the coordinates
of its vectors in a field basis. The same group preserves it,
and every prime-field matrix fixing the vectors fixes these
coordinates. Adjoin the kernel in $X$ of its action on the whole
chief factor. The index in $X$ is then at most the former index
in $X_0$. These are the constructive calculations of the cited
lemmas, with the prime field of size at most $t$. To see the
field cost explicitly write $m$ for the dimension over $\F_p$.
Then $m\le t$ by the permutation subquotient above, and the
endomorphism field has degree at most $m$ since the simple
module is a nonzero space over it. Compute a basis of this
field by the intertwining equations of Lemma~\ref{ic:external}.

For an explicit absolute constituent use the original module $V$
viewed over its endomorphism field $K$. The map
$K\otimes_{\F_p} V\to V$, $a\otimes v\mapsto a(v)$,
is an equivariant $K$-linear surjection, and the image algebra
just described proves absolute simplicity. Compute a $K$-basis
greedily, testing spans over $\F_p$ with the field basis.
The splitting of the extended image algebra above guarantees an
equivariant $K$-linear right inverse to the surjection. Find it
by linear equations on the generators and use it to realize the
summand inside $K\otimes_{\F_p} V$. No enumeration of $K$ is needed.

If $g$ fixes $\sum_j e_j\otimes v_j$ for
basis elements $e_j$ and prime-field vectors $v_j$, comparing
coefficients gives $gv_j=v_j$ for every $j$. Hence the kernel
on the computed span lies in the kernel on the coordinate span,
which gives the stated ordinary image bound.
\end{proof}

\begin{proposition}\label{ic:result}
Using Lemma~\ref{ic:external} and the comparison bound of
Proposition~\ref{gr:marked} on its specified inputs,
the three conclusions in Hypothesis~\ref{ds:source} hold.
\end{proposition}

We prove this in several steps. A group used for a comparison below
is always represented on its original permutation cover, including
the kernel of a quotient in the inverse image of every answer. We
first identify the groups needed in the reduction, then verify their
source conditions. This order of proof involves no invocation of the
incidence comparison on a smaller system.

\topic{Sections and subdirect rows.}
It is useful to distinguish three kinds of choices in a row.
The base map must be common to all rows. A choice still to be
made at a slot must be common to the rows meeting it. Finally,
while solving a quotient, we may leave open the corrections in
the denominator, allowing each row its own witness there.

Keep a group $U$ in the original product of choices over one old
map, with transported target, and normalized products
\[
 W=\prod_i W_i\ \le\ V=\prod_i V_i\ \le\ U,\qquad
 B=U/V,\qquad K_i=V_i/W_i .
\]
Initially $W=1$ and $V$ is the full private product. Obtain $U$
by compatible comparison on the projected singleton tables, lifting
a representative and generators independently and adjoining the
private kernels. In $U/W$ a row admits an independent discarded
correction from $W$ on that row. For a prescribed row match retain
the base and the actual coordinates on the row, dropping just
$\prod_{i\notin I}V_i$. Intersect with the original row comparison
there and take its image modulo $\prod_{i\in I} W_i$.

The original comparison uses only the original base and row maps,
so pull it back along that projection before intersecting. Equivalently
take the product with a separate copy of the original row entry
and compare the diagonal on the two copies of the original base
and row domains, just as in Section~\ref{ds:joint}. This needs no
intersection operation on the full product of unsolved slots. All
restrictions on the active coordinates are imposed with their full
preimages. This realizes precisely the stated existential criterion.

An additional bounded set of prescribed coordinates can be kept in
the same calculation. Write $I$ for the full bounded set of
retained slots. After stabilizing $I$, use $U,B$ locally for
the restricted groups. The retained group is
\[
 H_I=U\big/\prod_{y\notin I}V_y,\qquad
 \log|H_I|=\log|B|+\sum_{y\in I}\log|V_y|.
\]
Indeed the kernel over $B$ is the product on $I$. Thus $H_I$
has polynomial log order by the individual and promoted base
bounds of Section~\ref{ds:joint}.

Project to $B$ and impose all these conditions by compatible
comparison. Next prescribe one position match and retain that
position $i$ modulo $W_i$ throughout the same row comparison. Project
the answer to $B$ and impose it simultaneously for all positions.
The entries compose and invert by using the matching middle row and
position. Over an allowed base map the choices at $i$ form a coset of
$\bigcap_{I\ni i}\operatorname{pr}_i L_I$, where $L_I$ is the current
homogeneous row over the identity of $B$. They can now be assembled
independently, since the other coordinates of each row were
existentially quantified in that test. This yields a new $U$, with
$V$ the product of these new kernels lifted above $W$. Repeat the
projections if a kernel shrinks. If none shrinks, every row is
subdirect and every remaining base map has a lift separately on each
row.

We can now divide the problem into layers. The point to check
is that two inputs of a triggering row still force the output
when we know the inputs only modulo the groups being divided
out. For a homogeneous row this amounts to the inclusion below.

Following \cite[Section~7.4]{Q}, take simultaneously in every $K_i$
the sum $N_i$ of its elementary abelian minimal normal subgroups
of a single prime, choosing a prime giving some nonzero sum. If
none exists take the nonabelian socles. Unless at a terminal layer
the product is proper and nontrivial. A triggering row with output
$v$ distinct from its inputs is the graph of a surjective
homomorphism $\phi$ on a subdirect input group $H$. Then
\[
               \phi(H\cap\prod_{\rm inputs}N_i)\le N_v .
\]
In the elementary case the product on the left before intersection
is semisimple as an $H$-module by the full projections. Its indicated
submodule and image are semisimple, with the image action through
$K_v$. In the other case the intersection is normal in $H$ and
projects to normal subgroups in the respective socles, each a
product of simple components. A subdirect product of nonabelian
simple groups consists of independent diagonal copies. Indeed, on
adding one factor the kernel in the new factor is either full or
trivial. In the latter case the new projection is a surjection from
the preceding product, and just one component can map onto the
nonabelian simple image since different components commute. Thus
the image under $\phi$ is itself a product of nonabelian simples,
normal in $K_v$. Its component orbits give minimal normal subgroups
there. This proves the inclusion in both cases.

Solve first modulo the $N_i$, enlarging $W$ by their preimages.
The inclusion proves forcing on this quotient by taking ratios.
Promote the solved coordinates only, taking the full preimage of
the coarse answer with the entire product of the $N_i$ available
for the finer problem. Fine homogeneous rows are subgroups of
the original ones, so still have the implications. Projection
and splitting thus have exactly the product and promotion properties
used in the multiplicity calculation above. At a strict private
reduction $\sum_i\log|K_i|$ decreases by at least one. A split
distributes its volume between two children of volume at least one.

The initial sum $V$ is $2^{O(d)}$. Charge one unit for each
strict decrease and one to each terminal with positive volume.
Together they cost at most $V$ by additivity at a split. Empty
private actions are finished on the base and a decrease to zero
pays for that terminal. There are fewer binary splits than
terminals, so there are $O(1+V)$ visits. In particular, one
may sum the costs of completed layer comparisons over these visits.

\topic{The nonabelian terminal.}
Use the simple components as positions, with the movement given
by $B$. Over one base map the choices are independent at these
positions and may be represented by their conjugation maps since
the factors are centerless. Each row over that map involves just
bijections between choices in a diagonal copy, by the subdirect
argument applied to its homogeneous fiber. Detect these links by
the orders of pair projections. No pair from a single coordinate
is linked since the row projects fully on it.

For a fixed base map the links transport choices along paths.
Two paths between the same positions could prescribe different
values. We test this while the base map is still allowed to move,
by retaining pairs of positions and using a third as an
intermediate position.

For each ordered pair of positions and prescribed images retain
the coset of maps on the base and these positions satisfying each
row separately, computed by the same row procedure. Repetitions
are allowed. For each middle position and prescribed image, lift
the entries for the two shorter pairs and the original pair into
the section retaining all three positions, intersect there and
drop the middle choice. Impose all these conditions by compatible
comparison on middle positions in the original two-position section.
This uses one common middle value in the two requirements. The
existence tests compose by composing the middle values. Repeat on
the cross and both self tables until stable. Every strict change
at fixed indices at least halves a nonempty coset or empties it.
There are $2^{O(d)}$ entries of log size at most $2^{O(d)}$.

Finally impose on the base existence of every diagonal entry.
At a fixed accepted map choose a surviving diagonal value at one
root of each connected component of the links. Stability gives a
compatible value at every other position by using that position
as middle. In the component it is unique, by induction on distance
from the root using the predecessor as middle and the edge bijection.
Using either end of any edge as middle now verifies that edge.
The row description shows that these choices solve every row.
All choices can be computed by preimages in the retained sections.

Over the identity take generators of the allowed root subgroup in
each component, extend them there and put identity elsewhere. They
generate the kernel by uniqueness. Together with lifts above the
representative and its products with the base generators this gives
the full answer.

\topic{Preliminary projections in an elementary layer.}
The local tests below are necessary conditions for a common
correction. Their purpose is to let us extend a surviving choice
on one small set over a row meeting it, together with certain
translates of that row. We shall use this property in
Section~\ref{ic:reading} to construct a common correction for
a projection of the discrepancy.

Let $p_*$ be the prime of the layer and fix $h=11^{48}$.
For each nonempty subset $O$ of at most $h$ slots, start with all
assignments on $O$. In a simultaneous round retain those extending,
for every family of at most three disjoint such subsets containing
$O$ as one of its members, to an assignment on their union satisfying
every row in the union and belonging to the previous sets on all
members. For a discrepancy $v\in D_0$ write the equations as
$\partial x=v$. The surviving pairs $(v,x_O)$ are linear spaces
by intersection and projection. Iterate to stability. Let $V_0$
be the intersection of their projections to $D_0$. It is invariant,
contains $\partial E$, and each fiber at $v\in V_0$ is a translate
of the fiber $Y_O$ at zero. There are $2^{O(d)}$ rounds by summing
the dimensions. The construction commutes with changing lifts by
a translation and adding its boundary to $v$.

To impose membership in $V_0$ on the actual maps, perform the
same rounds on the cosets retaining a base and the indicated
coordinates, for all prescribed subset matches. As in the joint
tables, refine an unordered match into explicit bijections of
the entire union, at most $(3h)!$ possibilities. Each bijection
determines every row image. Keep one common base coordinate
in the pullbacks, projecting only after intersection. Merge
the refinements for the same unprescribed relation using both
self tables. In detail, for a fixed family
match pull the preceding cosets and all row conditions to the union
section, intersect and project to the first member. Impose all
families by compatible comparison there, since the witnesses on a
union compose and invert. Finally impose nonempty projections at
every subset on the base. At a fixed base map and chosen lift these
are precisely the preceding linear tests, with the corrections
measured from that lift. Thus the cross and self computations use
only boundedly many extra coordinates per comparison. No global
correction has been lost. On the surviving group we have to compare
an affine vector on
\[
                       M_0=V_0/\partial E .
\]
We next prove the estimates used to find its readings.

\subsection{Two families of cycles}\label{ic:cycles}

Why use two families? We can bound the linear action at
suitable positions fixed by the cycles of one family, but our
lower bound on their total mass will be small.
Lemma~\ref{ic:placement} places a second family so that the two
sets of fixed positions together generate all positions in two
rounds of the ternary relation. We choose the cycles to commute
so that we can apply the two families of projections in either
order.

In this subsection consider independent groups
$S_i=\operatorname{SL}_{b_i}(q_i)$ with $q_i$ a power of $p_i$,
$b_i\ge cL$ and
\[
            w_i=b_i\log q_i,\qquad t_i=b_iw_i,\qquad
                         \sum_i w_i=O(d).
\]
Take $c$ sufficiently large for all fixed polynomial bounds below.
A supported subgroup acts on a subspace in a decomposition and
fixes the complement pointwise. We record its support by paired
vectors and covectors. A block is a supported group on eleven axes.
In disjoint blocks take conjugates of an $\ell$-cycle where
$\ell\in\{5,7,11\}$ is prime to $p_i$ and $p_*$. When
$p_i=p_*$ we also allow $\ell=3$ if it is prime to $p_i$.
Only the argument in different characteristics below needs
$\ell>3$. We use products
of boundedly many cyclic groups at a time. For a simultaneous lift
with generators $u_j$ of order $\ell$ put
\[
          Z_T=\prod_j\left(1-\ell^{-1}\sum_{a=0}^{\ell-1}u_j^a\right).
\]
This projects onto characters nontrivial at every generator, over
a splitting field of characteristic different from $\ell$. We call
a generator active on a character if its value is nontrivial.

\begin{lemma}\label{ic:degree}
Let $S=\operatorname{SL}_b(q)$ in characteristic $p$, $b\ge3$,
$w=b\log q$.
\begin{enumerate}
\item A perfect group covering $S$ with $p$-group kernel has no
nontrivial linear representation in another characteristic, including
zero, of dimension less than $(q^{b-1}-1)^{1/2}$.
\item On a list of $\F_p S$-modules for which the nontrivial
composition factors have total bit dimension $O(bw)$, a simultaneous
character of disjoint cycles as above is active at most twice, for
large $b$. The sum of the ranks of $u-1$ on the list, for one such
cycle $u$, is $O(1/b)$ times the total dimension of the nontrivial
factors.
\end{enumerate}
\end{lemma}
\begin{proof}
We shall use the two parts in different characteristics.
Outside the defining characteristic a nontrivial action already
requires many dimensions. In the defining characteristic we
count how many disjoint cycles a single character can detect.

For the first assertion pass to a nontrivial irreducible constituent
over an algebraic closure, which exists by perfection. Write $R$ for
this representation. If the kernel acts by scalars then
$\operatorname{End}(R)$ is a nontrivial $S$-module. Restriction
to the additive last column gives all $q^{b-1}-1$ nonzero characters,
since it normally generates and the remaining special linear group
is transitive on them. Otherwise in the projective image of the
kernel choose a minimal nontrivial subgroup $D$ normal in the whole
projective image. It is elementary abelian, centralized by the image
of the kernel by taking fixed points of this normal $p$-group.

The action of $S$ on $D$ is nontrivial. Otherwise a representative
of each element of $D$ would commute up to scalars with the whole
group, and those scalars give a homomorphism trivial by perfection,
contrary to Schur's lemma. The characters of $D$ occurring on
$\operatorname{End}(R)$ span its dual by faithfulness. They therefore
give a nontrivial permutation action of $S$, of degree at least
$q^{b-1}-1$ by the same last column argument over $\mathbb C$.

For the second assertion put $m=\lfloor(b-1)/11\rfloor$, and extend
a configuration of three cycles to $m$ blocks. If a character is active
on the three, some simple constituent for the product of the blocks
over an algebraic closure is nontrivial on all three. Indeed restriction
to the cyclic product is semisimple. Simple modules of the product
are tensor products, by the matrix algebra description modulo the
radicals of the group algebras over a splitting field. By block
permutations every triple must occur, correcting the determinant on
a spare axis.

Put $q=p^f$. Group these terms with multiplicity in Frobenius orbits.
In an orbit of length $r$ each tensor factor is defined over
$\F_{p^r}$ by uniqueness of the tensor decomposition up to isomorphism.
For detail, take a finite extension $E$ of $\F_{p^r}$ containing
the matrices and an intertwiner with the $p^r$-twist. The resulting
commuting semilinear map raised to $[E:\F_{p^r}]$ is linear,
hence scalar by absolute irreducibility. That
scalar is in the fixed field. Normalize to one by surjectivity of
the norm and apply Galois descent. Thus for an active factor of
dimension $a$ we have $ra^2\gg f$ by comparing
$|\operatorname{GL}_a(p^r)|$ with $|\operatorname{PSL}_{11}(q)|$.
Using two active factors and dimension at least two for each of
the others, an orbit active on $j\ge3$ blocks costs dimension
$\gg f2^{j-2}$ and covers at most $\binom j3$ triples.
The total bit cost is therefore $\gg(\log q)\binom m3$, a
contradiction for large $b$. Summing ranks over the $m$ conjugate
cycles proves the rank bound. Both assertions about cycles pass
to a simultaneous lift through a normal $p$-group in characteristic
$p$, by taking composition factors and using semisimplicity on
the cyclic product.
\end{proof}

\topic{Lifting through a small kernel.}
Suppose a group of polynomial log order maps onto $\prod_i S_i$.
There exists a subgroup covering this product which is a direct
product over primes of extensions of $\prod_{p_i=p} S_i$ by
$p$-groups. Indeed take a subgroup minimal surjecting. It is
perfect and its kernel lies in its Frattini subgroup, so is
nilpotent by the Frattini argument on Sylow normalizers. Take
the stable derived group above the factors of prime $p$. It
centralizes each other Sylow kernel, of prime $r$, since on its
Frattini quotient the action factors through the special linear
product and is trivial by Lemma~\ref{ic:degree}. The remaining
automorphisms inducing identity there form an $r$-group by the
Burnside basis theorem. Modulo its intersection with the $p$-kernel
this perfect group now gives a central extension of the product.
The special linear groups in these ranks are centrally closed.
In a perfect central extension of their product the perfect lifts
of the factors commute, since their cross commutators are central,
and generate since they cover with central kernel. Thus no extra
kernel remains. The groups for distinct primes are normal with
trivial intersection, proving the assertion. We use this argument
only for existence.

The quantities $w_i$ and $t_i$ measure different costs.
Prescribing a bounded number of axes and their duals costs
$O(w_i)$ bits. Writing out a whole matrix takes $\Theta(t_i)$
bits. The next lemma sets aside only directions for which we
can afford the latter cost in total.

\begin{lemma}\label{ic:placement}
Let $J=\prod_p J_p$ act on a set of $2^{O(d)}$ positions preserving
positive masses $\mu_x$ of sum one, where $J_p$ covers
$\prod_{p_i=p} S_i$ with $p$-group kernel $N_p$. Suppose the
positions carry the pair marginal bounds of \eqref{ds:marg},
with constants $\alpha,\beta$ after dividing the triple counts by
the square of the total weight. Apart from indices of total
$\sum t_i=O(dL)$ the following holds.

In direction $i$ one can place two disjoint families of $s$ cycles
each, $1\le s\le48$, lifted together through $N_{p_i}$. There
are sets $F_1,F_2$ fixed pointwise by the corresponding families
such that all positions are obtained from $F_1\cup F_2$ by two
rounds of triggering triples. At a fixed position used in either
set, the projected blocks of that family lie in a large supported
subgroup at this position, of dimension $b_i-O(1+\rho b_i)$,
liftable in its stabilizer. Here $\rho>0$ is any sufficiently
small fixed constant.

More precisely one first obtains independent such supported groups
simultaneously in the projected stabilizer at $x$, with exceptional
cost $O(dL)$ there. In any one characteristic $p$ one may count
also a list of stabilizer modules in that characteristic of total
bit dimension $O(d)$ at $x$, using their composition factors for
the supported groups through the $p$-extension. For the remaining
directions of that prime every character on the list is active at
most twice on the cycles of its family. Further exclusions of cost
$O(dL)$ at each position are permitted before choosing the families.
The eligibility conditions used at a position are transported by
the acting group.
\end{lemma}
\begin{proof}
We first work at one position. A small index lets us find a
large supported group in its stabilizer. We then fix a direction
for which the eligible positions have nearly full mass and
estimate how often a prescribed family fixes a position. The last
step moves the second family while keeping the first in place.

We give the details because the order of an individual $S_i$ can be
much smaller than the number of positions. First, a subgroup of
$\operatorname{SL}_b(q)$ of log index $e\le \delta b^2\log q$
contains a supported group of codimension $O(1+e/(b\log q))$,
for small fixed $\delta$. The statement of
\cite[Theorem~E.2.5]{GI} uses a little-$o$ hypothesis. To
obtain the fixed-ratio version here, adapt its linear argument
as follows. Divide the axes into three nearly equal
parts. In every directed off-diagonal rectangle the allowed shears
have additive codimension at most $e/\log p$. Commutators give
the products of allowed shears in two successive rectangles in
the third. For a matrix $Z$ trace-orthogonal to these products
over $\F_p$, multiplication by $Z$ sends the first allowed space
into the annihilator of the second. On the whole first rectangle
its rank over $\F_p$ is $f$ times the middle dimension times
$\operatorname{rank}_q Z$, with $q=p^f$. Thus
$\operatorname{rank}_q Z=O(e/(b\log q))$.

Here is the rectangle argument for an additive space of matrices
of maximum rank $a$. Put one member of rank $a$ in the form
$\operatorname{diag}(I_a,0)$. In the bottom right rectangle of
any other member suppose an $s$ by $s$ minor is invertible.
Restrict to the first $a$ rows and columns and this minor, and
also do so after adding the first member. Taking Schur complements
in the minor gives matrices $R,R+I_a$. Thus the two ranks sum
to at least $2s+a$, giving $s\le a/2$. Recurse on the bottom
right rectangle. The total number of rows and columns deleted in
the resulting bases is at most $2a$ each. This proves a common
zero rectangle. Applied in the trace orthogonal it gives a full
allowed shear rectangle after losses of this order in both spaces.
Intersect the vector spaces in each part, and separately
the covector spaces, then take a nonsingular paired minor. The
loss in dimension is at most the sum of the codimensions. The
six remaining rectangles generate the asserted subgroup.

\topic{Independent supports at one position.}
A large projection at $i$ alone would let the other coordinates
move. Using opposite orders of the factors gives two lifts whose
commutator is trivial everywhere except possibly at $i$.

Let $H$ be the projected stabilizer in $\prod_i S_i$ at $x$.
Its log index is $O(d)$. For an ordering of the factors let $A_i$
be the projection at $i$ of the elements in $H$ trivial before
$i$, and $B_i$ the corresponding projection with later coordinates
trivial. Each of $\sum_i\log[S_i:A_i]$ and
$\sum_i\log[S_i:B_i]$ is the log index of $H$. Exclude the indices
where either summand exceeds $\delta t_i$. Else intersect the two
supports as above. By perfection the remaining supported group
lies in $[A_i,B_i]\le H\cap S_i$, using commutators of the actual
lifts. Here and below constants in $\delta$ can be decreased for
the prescribed $\rho$. The supported product for one prime lifts
in $(J_p)_x$ by taking the stable derived group of its preimage in
$J_x$, thereby killing all projections into the other prime kernels.

For each $p$ take a characteristic elementary central series
$N_p=N_0\ge N_1\ge\cdots\ge1$ with $[N_p,N_j]\le N_{j+1}$. Set
\[
         U_j=N_j/\big((N_j\cap J_x)N_{j+1}\big).
\]
These are modules for the projected stabilizer in this prime.
Their total bit dimension summed over the primes is
$\sum_p\log|N_p x|=\log|(\prod_p N_p)x|=O(d)$ by coprimality.
Include also the optional modules. Count for each $i$ the bit
dimension $e_i$ of the composition terms of its prime on which its
supported subgroup acts nontrivially. Over a splitting field each
tensor term has at most $O(L)$ nontrivial factors since its dimension
is $O(d)$ and each nontrivial factor costs dimension at least two.
Thus $\sum_i e_i=O(dL)$. Exclude $e_i>\delta t_i$. This proves
the local budget and the character assertion by Lemma~\ref{ic:degree}.

Use existence of the stated supports with all the required bounds,
so arbitrary choices of frames need not be invariant. After the
allowed further exclusions average the costs with $\mu$. Discard
directions bad on mass more than $\epsilon$, for a small fixed
$\epsilon>0$. The cost is still $O(dL)$.

\topic{What remains after placing the first family.}
For the second placement we must work in the centralizer of
the lifted first family. A complementary support in the quotient
tells us which frames we can use there. We must also estimate the
loss in fixing an actual position above the quotient.

Fix a remaining direction, omit its index and write $J'$ for the
preimage of $S$ in $J_p$ with kernel $N=N_p$. We need two position
estimates, first for $Q=J'$ and then for the subgroup $Q$ of the
centralizer of the first lifted family above the complementary
supported special linear group. The latter still maps onto this
group since conjugate complements of the first projected cyclic
product can be aligned by $N$ by Schur--Zassenhaus. Write $\pi$
for projection. We show that at each eligible $x$, in either
case, $\pi Q_x$ contains a supported subgroup inside the one
already chosen at $x$, losing $O(1+\delta b)$ axes in total.
Moreover the kernel orbit of $Q$ has a filtration with total
nontrivial bit dimension at most $e_i$ under this subgroup.

For the second case start with the intersection of the two supports
and maintain nested supported groups
$D_j\le\pi(Q\cap N_j J'_x)$. The initial containment follows from
$N_0=N$. The preimage of $D_j$ in this intersection acts on the
$N_{j+1}$-orbits in $N_j x$ as an affine space $U_j$ with origin
$N_{j+1}x$. Indeed $n g_x$ with $n\in N_j$ acts by its translation
and the linear part of $g_x$, which depends only on the projection.
Take the stable derived subgroup. It acts trivially modulo
$[D_j,U_j]$, since the action there is by translations. The bit
dimension of this commutator space is $O(a_j)$, where $a_j$ counts
the nontrivial bits of this $U_j$ under the original support at $x$.

To see this, the special linear group has boundedly many generators
of order prime to $p$. Use signed determinant-one lifts of a full
cycle, or the two cycles omitting the first and last axes respectively
when $p$ divides the dimension. Add transvections of coefficient one
on an edge of each cycle and a transvection on one edge with a field
generator as coefficient. The directed cycle edges give all elementary
matrices by commutators along paths, signed relabeling and addition
and multiplication of coefficients. Each transvection is a product
of two elements of order prime to $p$ by commutation with a diagonal
matrix having distinct entries at the pair, or a bounded product
in $\operatorname{SL}_3(2)$ by simplicity when $q=2$. The difference
images of these generators span $[D_j,U_j]$, and their ranks cost
at most $a_j$ bits each by coprime restriction.

The orbit of the origin now costs $O(a_j)$ bits. Its stabilizer
lies in $Q\cap N_{j+1}J'_x$. Apply the small-index estimate there
to lose $O(a_j/w)$ axes. A proper projection costs $\Omega(w)$
by the last column bound, absorbing the additive constant. The
total loss is $O(e_i/w)$, so all dimensions remain above $b/2$
by induction. At the end the required group lies in $\pi Q_x$.

Put $N_Q=Q\cap N$. The chain
$N_Q\cap N_j J'_x$ starts at $N_Q$ and ends at $N_Q\cap J'_x$.
At each step its translation image embeds the quotient by the next
term into $U_j$, equivariantly for $Q_x$. Thus the nontrivial
bit bound persists. In the first case the original series already
gives these assertions.

\topic{The fraction of good positions.}
There are two probabilities to estimate. The projected frame
must fit inside a permitted support at the position, and the
lift of the cycles must fix the position itself.

For a family of $s$ lifted cycles in $Q$ call a position good if it
is eligible, fixed by the family and admits the indicated support
containing its paired frame. In every eligible $Q$-orbit its good
fraction is at least
\[
                         \lambda=2^{-O(\log q+\delta w)} .
\]
Indeed under conjugation the probability of the projected frame
lying in the support is at least $q^{-O(1+\delta b)}$. The number
of paired frames of length $k$ in dimension $a$ is
$q^{k(a-k)}\prod_{j<k}(q^a-q^j)$, with $k$ fixed. Given the
projected conjugator the lift is uniform among kernel conjugates
of a lift in $Q_x$ by complement conjugacy. Its probability of
fixing $x$ equals the fixed fraction on $N_Q x$. For the lift
in $Q_x$, its centralizer in $N_Q$ is transitive on the fixed
points, again by complement conjugacy inside the point stabilizer.
The fixed fraction is therefore the product of the fixed fractions
on the orbit filtration. Taking coprime fixed points commutes with
each quotient by complement conjugacy. Lemma~\ref{ic:degree}
bounds the moving bit dimension by $O(e_i/b)$, proving the claim.
All supports for the second family lie within permitted original
ones, so previously obtained local character bounds apply.

\topic{Using the pair marginals.}
To force $x$ in the first round we seek a triple through $x$
whose other two positions are good for the first and second
families respectively. With the first family fixed, this is an
intersection problem for a translate of the second good set.

Write $F_1$ for the first good set, of mass at least
$(1-\epsilon)\lambda$, and $G$ for the eligible positions for the
second calculation. Let $R(x,U)$ be the third positions occurring
with $x$ and a member of $U$ in the first two roles. Except at
mass $2\beta\epsilon/\alpha$ we have
\[
          \mu(R(x,F_1)\cap G)\ \ge\ \alpha\mu(F_1)/(2\beta).
\]
Indeed the total triple mass with last two roles in $F_1,G^c$
is at most $\beta\mu(F_1)\epsilon$. Otherwise use the lower
marginal on the first two roles and the upper one on the first and
last. For such an $x$ put $D=R(x,F_1)\cap G$. Translate the second
good set $F_2$ by a uniform $g\in Q$. The mean of
$\mu(D\cap gF_2)$ is at least $\lambda\mu(D)$.

Its variance is at most $2^{-\Omega(w)}\mu(D)$. In fact the same
law is obtained on the stable derived subgroup of $Q$. It covers
the projection, contains the lifted cycles since the quotient is a
$p$-group, and aligns any two lifts over the same frame by its own
kernel. In the unitary action on weighted functions remove the
invariant projection of $1_{F_2}$. The group average of the rank
one operator on the resulting vector has trace at most one. Every
positive eigenspace has dimension $2^{\Omega(w)}$ by
Lemma~\ref{ic:degree}. Testing on $1_D$ proves the variance bound.

Thus the probability of a miss is at most
$O(2^{-\Omega(w)}\lambda^{-3})=o(1)$ for sufficiently small
$\delta$. Averaging over $x$ gives a placement forcing a set $U$
of mass at least $1-2\beta\epsilon/\alpha-o(1)$ in the first round.
Choose $\epsilon$ so this exceeds $\beta/(\alpha+\beta)$. Now
$\mu R(x,U)\ge\alpha\mu(U)/\beta>1-\mu(U)$ for every $x$,
proving the second round.
\end{proof}

\subsection{Conjugation on the genuine systems}\label{ic:physical}

We establish two uses of Lemma~\ref{ic:placement}. The first concerns
a $p$-group $P_0$ of polynomial log order acting faithfully on a
generated system over the anchor identity. For a letter or whole
atom $y$ write $(P_0)_y$ for its \emph{pointwise} stabilizer.
Then
\[
 \log[P_0:(P_0)_y]\le3d,\qquad
 (P_0)_y\cap(P_0)_z\le(P_0)_t
               \quad\text{on each triggering triple }(y,z,t).
\]
The first bound uses the image atom and two roots. Use the normalized
weights and all occurrences of the generated system, including its
permanent marker. The same setting applies to a matrix coordinate
using addition of vectors as the quasigroup. Let a group covering
a product of the $S_i$ in characteristic $p$ with $p$-group kernel
act by automorphisms of $P_0$, each induced by a genuine system map.
These maps can move the anchor.

\begin{lemma}\label{ic:physicalbound}
Apart from directions of total $\sum t_i=O(dL)$, on every invariant
elementary section of $P_0$ a simultaneous character of disjoint
lifted cycles in one direction is active at most $22$ times.
The exceptional set can be taken the same for all sections.
\end{lemma}
\begin{proof}
The index bound above gives us a local estimate of $O(d)$ bits
at a position. The elementary section under study need not
itself satisfy this bound. We first use the local data to control
two abelian groups. We then study the remaining actions by
considering maps between their elementary grades.

Take a maximal characteristic abelian subgroup $C$ of $P_0$ under
inclusion. In $C_{P_0}(C)$ take the inverse image $D$ of the
subgroup of elements of order dividing $p$ in the center of
$C_{P_0}(C)/C$. Then
\[
                 Z(D)=C_{P_0}(D)=C,\qquad V'=D/C
                    \text{ is elementary abelian}.
\]
Indeed $Z(D)$ is characteristic abelian containing $C$. If
$C_{P_0}(D)/C$ were nontrivial, by normality it would meet the
central subgroup defining $D$ nontrivially, contradicting $Z(D)=C$.
Thus commutators in $D$ are central of order dividing $p$.

Label $y$ by $(C_y,D_y)$, the intersections with $(P_0)_y$. Combine
equal labels by adding their masses and aggregating the triple
counts. The acting group acts unambiguously on these labels, even
when different genuine maps realize the same automorphism. They
have the pair marginals by summation, and $C_y\cap C_z\le C_t$
on an occurrence. Use the character group $\widehat C$ and put
\[
 U_y=\operatorname{Ann}_{\widehat C}(C_y),\qquad
 W_y=D_yC/C,\qquad Z_y=V'/W_y .
\]
The elementary $p$-power grades of $U_y$ together with $Z_y$ have
at most $6d$ bits. For $\chi\in U_y$ let
$F_\chi(u,v)=\chi([\hat u,\hat v])$ on $V'$ using lifts to $D$
and identifying the $p$th roots with $\F_p$ additively. This is an
alternating form vanishing on $W_y\times W_y$. Let $B_y$ be the
span of all its rows as $\chi$ varies. On restricting to $W_y$
the kernel in $B_y$ lies in $Z_y^*$, and the image is an equivariant
quotient of
\[
                        (U_y/pU_y)\otimes Z_y ,
\]
by contraction against a representative of a vector in $Z_y$.

On a good label we can now apply the cycle bound to the
elementary grades of $U_y$ and to $Z_y$, using the tensor
description for the rows of the forms. To pass from these
labels to the whole group we use forcing on the annihilators.

Use Lemma~\ref{ic:placement} on these labels with $s=6$ and include
the indicated grades of $U_y$ and $Z_y$. On a good label each
character on them is active at most twice, hence on $B_y$ at most
four times. The corresponding $Z_T$ for that family annihilates
$B_y$ and $U_y$. On $U_y$ use $\ell^{-1}$ modulo its exponent.
The idempotent kills each grade, hence kills the whole group by
iteration. The product for both families kills these spaces for
every good label since the operators commute. Now $U_t\le U_y+U_z$
on a triggering triple, so the good $U_y$ generate all of
$\widehat C$ by the two rounds and faithfulness. Their $B_y$ span
$(V')^*$ as well, since the forms are additive in $\chi$ and their
joint radical lifts to $Z(D)=C$. This proves annihilation on
$C,V'$ by duality. All such frames of twelve cycles are conjugate,
with determinant adjustment on an unused axis, and all lifts over
a fixed frame are conjugate through the $p$-kernel. Thus at most
eleven cycles can be active in any configuration on these groups
or their elementary grades.

For completeness filter the rest of $P_0$ equivariantly. The kernel
of its conjugation action on $C,V'$, modulo $C$, embeds in
$\operatorname{Hom}(V',C[p])$ by its changes on lifts to $D$, since
$C_{P_0}(D)=C$. On $C,V'$ take the filtrations
$M_{j+1}=pM_j+[P_0,M_j]$ starting with the whole abelian group.
They terminate since a nonzero module in characteristic $p$ for
a $p$-group has nonzero coinvariants. The image raising both
filtrations by at least $a\ge1$ maps by differences into the
sum of
$\operatorname{Hom}(M_j/M_{j+1},M_{j+a}/M_{j+a+1})$,
with kernel raising by at least $a+1$. These maps are additive
since a product of two differences raises by $2a$. Intersect and
project the resulting series onto the required section. The
characters of a Hom space are ratios, so at most $22$ cycles are
active. Coprime restriction is semisimple throughout.
\end{proof}

\topic{Passing to a quotient at a slot.}
Write $E\to S$ for a test group over the supported product
in characteristic $p$, with $p$-group kernel. Retain $E$
as a coordinate even if its action on a grade has a kernel.
Here we use the polynomial log order image on the supported
group and the one or two relevant coordinate actions. We take
the prescribed action on the section to factor through $E$,
so lifts over the same $e$ act alike there. When forming this
image retain the actual action as a coordinate before taking
a primary supplement if it is not already determined. Mere
normalization is insufficient for descent.
For a product $C$ of the indicated coprime cycles in $S$ fix
one complement over $C$ in $E$. We will estimate the action of
this same complement on every source.

There are two versions of the correction into a Sylow
normalizer. For an elementary section, an inner automorphism
of its numerator acts trivially on the section. For a whole
$p$-group quotient we will arrange that the correction belongs
to the denominator itself.

Let $\mathcal R$ be the group of pairs $(e,g)$ recording $e\in E$
and its genuine lifts at a slot, projecting onto $E$. Let $U/V$
be an elementary section of the private group normalized by these
lifts, taking full preimages if necessary. For $P\in{\rm Syl}_p(U)$
we have $PV=U$. For each $(e,g)$ some $ug$, $u\in U$, normalizes
$P$ by Sylow conjugacy. This correction acts trivially on $U/V$.
Use the entire group
\[
  ((1\times U)\mathcal R)\cap(E\times N(P)),
\]
where the normalizer is taken in the group of genuine slot maps.
It is a group by normalization of $U$, and projects onto $E$.
On $P/(P\cap V)$ the action remains the prescribed one.

We also need to act on a whole $p$-subgroup of a slot quotient
at once. Now let $U$ be its full preimage and $V$ the kernel
there. Again $PV=U$. Take $a\in P$ with $aV=u^{-1}V$.
Then $aug$ normalizes $P$ and $au\in V$. Thus we may replace
$1\times U$ by $1\times V$ in the display. The action on the
whole quotient $U/V$ is preserved, including all of its
invariant elementary grades.

The corrections give us genuine maps to which we can apply
Lemma~\ref{ic:physicalbound}. We must now compare their action
with that of the complement already fixed in $E$. This matters
when two sections are to be tensored together.

Use the image on $E$ and $\Aut(P)$. Its log order is polynomial
in the present parameters since $\log|\Aut(P)|\le(\log|P|)^2$.
Take the primary supplement over $S$ constructed after
Lemma~\ref{ic:degree} in this image. A complement over $C$
in the supplement projects to a complement over $C$ in $E$.
By Schur--Zassenhaus it is conjugate to the fixed one by the
kernel of $E\to S$, matching generators over the same elements
of $C$. Explicitly let $j:C\to E$ denote the fixed lift,
let $\widetilde j$ be the lift in the new supplement, and let
$\pi$ be its projection to $E$. There is a \emph{single}
$n\in\ker(E\to S)$ such that
\[
  \pi\widetilde j(c)=n j(c)n^{-1}\qquad(c\in C).
\]
Indeed $\pi\widetilde j$ is injective since its composite with
$E\to S$ is the original inclusion of $C$. Conjugacy of the
complements therefore identifies the elements above each $c$.

On a prescribed $E$-invariant elementary grade with action $\rho$, the operator
$\rho(n)$ intertwines the two restrictions to $C$. Thus a
character is carried to the same character of the same group,
with its active coordinates unchanged. For two parents make this
comparison to the fixed lift on each parent before taking the
tensor product. The two intertwiners may differ. They need not
preserve a final block subquotient, since the estimate is now
on the parents for the fixed lift. Surjectivity of the new
supplement onto $E$ is unnecessary.

Outside directions of total $\sum t_i=O(dL)$ for this application,
Lemma~\ref{ic:physicalbound} on $P$ therefore gives the bound
$22$ for the fixed complement. In the whole-quotient case one
exceptional set suffices for all the indicated grades. The corrections
are used only to estimate characters. They need not extend to simultaneous
solution maps at other slots.

\topic{Previously promoted coordinates.}
For each solved layer let $Q_0$ be its kernel over its entering
base, with jointly faithful coordinate maps $\rho_y$ modulo the
discarded groups at that layer. At promotion we take the full
preimage of the solved answer. The new private product lies in
the denominator discarded at that promotion, and subsequent
restrictions and splits only shrink the private groups. Thus
the map to each earlier solved answer factors through the current
base $B=U/\prod_y V_y$, hence through $H_I$. For a subgroup restrict this map, and
for an image work on its full preimage. In particular an actor
$h$ determines the earlier conjugation action and its permutation
$\sigma$ of the slots. For any genuine slot representative $g_y$
above it, coordinatewise composition gives
\[
 \rho_{\sigma y}(hqh^{-1})=g_y\rho_y(q)g_y^{-1}
 \qquad(q\in Q_0),
\]
where the right side is taken in the target slot quotient.
Changing representatives by the discarded groups leaves this
identity unchanged.

For a triggering triple, triviality in two coordinates implies
triviality in the third. We claim that the analogue of
Lemma~\ref{ic:physicalbound}
holds for normalized elementary sections of subgroups of $Q_0$,
with $190$ in place of $22$. Take $P_0$ a Sylow subgroup of the
actual elementary numerator, using the elementary version of the
correction inside $Q_0$. Retain the action on the slot indices
as well. It comes from the test action, since the correcting
elements of $Q_0$ fix all indices. They act by genuine slot lifts
and preserve the triggering implication. After correction take
the simultaneous image on $E$, $\Aut(P_0)$ and the slot
permutation, and take the primary supplement there as above.
Its log order is polynomial since the first two images have that
bound and the slot permutation is determined by $E$. Every
induced map is realized by genuine slot arrows, and the complement
argument preserves the tested character. Use literal slots $y$
as positions and let $(P_0)_y=\ker(\rho_y|_{P_0})$. Faithfulness
and the implication survive restriction to $P_0$. The index
of this kernel need no longer have logarithm $O(d)$.

This is where the argument for a single slot enters a
second time. Although the size estimate for the two local
spaces is no longer available, they come from the same slot
quotient. We can bound the activity on both by treating that
quotient first.

Form $C,D,V',U_y,Z_y,B_y$ as in the proof of
Lemma~\ref{ic:physicalbound}. At each position take the jointly
supported groups in the projected stabilizer given by
Lemma~\ref{ic:placement}. In their preimage the modules
\[
          U_y\simeq\widehat{\rho_y(C)},\qquad
          Z_y\simeq\rho_y(D)/\rho_y(C)
\]
come from the one quotient $p$-group $\rho_y(P_0)$. At fixed $y$
the transport identity determines the action on this whole image
from the recorded automorphism of $P_0$. Take the full genuine
slot preimage of $\rho_y(P_0)$ and correct the lifts into the
Sylow normalizer by elements of the denominator as above, before
taking either of the two terms.

This costs $O(dL)$ in excluded directions at $y$, since the
supported dimensions are comparable to the original ones.
The supports left by the second placement are inside the former
ones. On the remaining directions the character bound is $22$
on the indicated grades and $44$ on $B_y$. Apply
Lemma~\ref{ic:placement} with $s=48$ for this
estimate only. The $96$-cycle operator
kills $C,V'$ by the same spanning argument, and the Hom filtration
gives $2\cdot95=190$. No preliminary comparison on sets of
$11^{96}$ positions is used.

\topic{The tests on elementary sources.}
There are two thresholds in \eqref{gr:weights}. For the first,
we use the dimension of each term of a filtration and the
perfection of the blocks. For the sharper threshold on the
retained factors we need the bound on active cycles just proved.
In both arguments we must first locate the actions of the
blocks on the terms of the filtration.

We verify \eqref{gr:weights} for the groups used here. These are
the actual sections passed to the comparisons. A discarded product
in the permutation cover is used for preimages only. Filter by
projection to the original actions and then by the successive
promotion kernels. More explicitly a solved fine answer maps to
a subgroup of the solved coarse answer, with kernel contained in
the fine solution over its entering identity. Restrict this series
to a subgroup, or first take preimages for a quotient. Intersect
each numerator with the series and project modulo its denominator.
In detail, if $A_1/A_2$ is the tested section and $R\ge R'$
are successive normal kernels, the term is the image of
$A_1\cap R$ with kernel
$(A_2\cap R)(A_1\cap R')$, by the modular law. It is thus a
section in $R/R'$ with the actual conjugation action. This
calculation commutes with taking inverse images of all groups
modulo the same denominator.

Each induced term is then on one solved layer, one genuine old
system, a matrix coordinate or one additional retained slot.
Prescribed extra slots can be fixed individually before the
calculation since a bounded permutation image contains no selected
simple section. Apply the same filtration to the genuine old
system by projection to its anchor. The kernel is covered by
Lemma~\ref{ic:physicalbound}. For the action on the proper pinned
anchor, a direction acting nontrivially through its perfect
primary lift must have $w_i=O(\log r)=O(d/L)$, by the minimum
degree argument following Hypothesis~\ref{ds:source}. Indeed a
nontrivial image of such a perfect lift has the corresponding
projective simple section, since otherwise the image is soluble.
For a quotient use the simultaneous image of the lifts with
the actual anchor maps and take a primary supplement there.

For a short permuted family take the common lifted group over
the enclosing supported product $S$ of Section~\ref{gr:inputs}.
Keep $S$, the original coordinates giving both parent actions,
the copy permutations and any specified intermediate primary
cover in one image. Here the intermediate cover is a quotient
of the common lifted group over $S$, of short log order.
The simultaneous image has short log order by summing the bounds
for the short list of original groups and the short permutation
actions. In particular each retained incidence coordinate uses
only $H_I$ with bounded $I$, including the earlier slot movement.

Take the joint kernel of the copy permutations in this image.
It still maps onto $S$ since any nontrivial quotient of $S$
has a projective simple section excluded from the short
permutation action by the degree bound.

For the strong test choose in this kernel a common primary
supplement over $S$ by Lemma~\ref{jw:cover}, choosing its width
cutoff after the uniform short bound and allowing for the fixed
support fraction. Fix one complement over the cyclic product
before passing to any term. A prescribed complement in an
intermediate primary cover can still be retained. Indeed by
surjectivity the image of the joint kernel is normal there.
It covers $S$, so the quotient by this image is a $p$-group.
Thus the image contains that complement. Apply the lemma
with this image as intermediate cover.

Filter both parents under the joint kernel. For a parent
$A_1/A_2$ let $R_0$ be the kernel of the copy permutation in
its original group, taking full preimages through quotients.
The part from $A_1\cap R_0$ has denominator $A_2\cap R_0$.
The remaining term
\[
                  A_1\big/\big((A_1\cap R_0)A_2\big)
\]
must also be kept if the numerator moves copies. The acting
kernel fixes this term pointwise since
$[R_0,A_1]\le R_0\cap A_1$ by normality. Split it into trivial
lines, regardless of its dimension. Filter the part inside
$R_0$ by individual coordinate kernels and the preceding series.
For repeated direct sums the numerator already fixes the copies.
Thus each remaining grade is an elementary section of a group of
polynomial log order and has polynomial dimension in $d$.

Work over a common splitting field, enlarging it as necessary.
Scalar extension preserves dimension, and restriction of scalars
between finite fields followed by splitting gives a direct sum
over field embeddings. Filter these copies separately. Frobenius
twists preserve the active indices of characters. Dualize by
reversing the filtration. Form the tensor filtration only after
these refinements on both parents, so each grade involves at most
two coordinates and still has polynomial dimension. For a final
subquotient intersect the filtration with its numerator and take
images modulo its denominator under the preimage of the indicated
blocks. The specified block action descends on each resulting
term since it descends on the tested subquotient and the joint
kernel still covers the blocks.

On any polynomial-dimensional module for a product of commuting
perfect blocks,
a nonzero product of $j$ block differences implies $2^j$ is at
most the dimension. In the group algebra of the product the
product of the extended augmentation ideals of these blocks is
idempotent. Each ideal is idempotent since the map $g\mapsto g-1$
modulo its square is additive and the block is perfect. If the
product killed each composition factor it would be nilpotent on
the module, hence zero. Some absolutely simple tensor constituent
therefore sees all $j$ blocks and has dimension at least $2^j$.
Consequently $j=O(L)$ on each of the resulting terms. By the
same idempotence, if the product of ideals kills every term it
kills the tested module, independently of the length of the
filtration. This proves
the $O(dL)$ threshold and gives $O(d)$ for all blocks of widths
$O(d/L)$ together.

For the sharper estimate take \emph{one} retained direction of
width above the anchor cutoff and suppose we have $381$ blocks
there. Place them in a supported special linear group of rank
$b$ comparable to the natural dimension $m_i$, padding each to
eleven axes and leaving a spare axis. Use a hyperbolic half and
the paired action in form type. The rank cutoff allows these
fixed losses. Take a five-cycle inside each original five-axis
block, or a three-cycle in characteristic five. Take the preimage
of the enclosing support on the parent sources as specified in
Section~\ref{gr:inputs}, retaining the maps to the tested action
on restriction to the blocks. Use a common primary supplement
and the same complement over the cycles on both parents as above.

For each pair of parent grades use as $E$ the simultaneous image
of this supplement on $S$ and the at most two relevant original
coordinates, including the required slot actions. Its kernel
over $S$ is still a $p$-group and the fixed complement projects
isomorphically to one there. The log order of $E$ is polynomial by
the bounds on $S$ and on the individual and promoted groups.
Thus the supplement argument after Lemma~\ref{ic:degree} applies
to the corrected pairs for each parent with this same $E$.

The quantity $b^2\log q_i=\Omega(m_iw_i)$ exceeds the entire
$O(dL)$ exceptional budget, also after the indicated fixed
fraction losses, by choice of the retention constant. Thus on
every term the one direction survives. No union of exceptional
sets over the terms is needed.

Restriction to this cyclic product is semisimple. A character
of one filtered parent occurs on one term, where it is active
at most $190$ times. Dualization inverts it. On a tensor of two
such sources a character is a product of two characters, active
at most $380$ times. This bound passes to invariant subquotients
for the indicated blocks. It does not require that the enclosing
group act on the final subquotient. If the actions descend, they
agree with the specified block actions. For perfect block lifts
use their retained preimage and the same complement conjugacy
through the primary kernel.

The product of differences of the $381$ cycles in one direction
therefore vanishes, including for independent
conjugations inside the five-axis groups. It then vanishes for
arbitrary elements of these groups. To replace one
cycle, the image of the other differences is invariant for its
block and fixed by the conjugacy class of that cycle. This class
generates the block by simplicity modulo center and perfection.
Repeat one block at a time. Thus only boundedly many blocks per
remaining direction can occur in a nonzero product, contributing
$O(\sum_i w_i)=O(d)$. This argument concerns the specified
descending actions of Section~\ref{gr:inputs}. Handling sections
where no such action descends remains part of the reduction there.

\subsection{Extracting the action and finding readings}\label{ic:reading}

We have two tasks left. For the comparisons on the base we
must exhibit the projection required in Section~\ref{gr:inputs}.
For the affine comparison on $M_0$ we must construct readings
on every grade. The first task uses the linear covers of the large
classical factors. For the second we return to the actual action
on the equations.

\topic{Action on chief layers.}
In any of the bases or bounded extensions above take all classical
components of chief layers of natural dimension $m_i>C_0L$.
The multiplicity bound and the last column estimate give
$\sum m_i\log q_i=O(d)$. In form types take supported special
linear groups on a fixed fraction of a hyperbolic half, using the
contragredient action on its partners. Restrict to the subgroup
acting by inner automorphisms on all selected layers. The permutation
cost on the components has logarithm $O(dL)$, and the outer action
cost is $O(d)$ in logarithm by the ordinary classical automorphism
formulas. Use every coset with its actual twist. As in the
multiplicity calculation this subgroup maps onto the product
$\mathcal C=\prod_i T_i$ of the selected projective simple groups,
with multiplicities. The quotient removed in restricting to inner
actions has no selected component, by soluble outer groups and
the lower degree bound. Hence the kernel $K$ of this map has no
selected component either. Alternating groups have polynomial
degree since the original log order is polynomial. Thus $K$ meets
the factor conditions of Lemma~\ref{ic:hj}.

For the second input in Section~\ref{gr:inputs}, take the fiber
product with the ordinary linear covers over $\mathcal C$. It
projects onto their product of total natural width $O(d)$ with
kernel $K$. It acts through the original action on all original
positions. Adjoin the vector actions of the linear coordinates to
the permutation cover, and take full inverse images for cosets and
subgroups. This construction adds just a central kernel of log
order $O(d)$ over the old group. The additional coordinate groups
can themselves be treated by the vector addition case in the
preceding source proof. The same estimates apply after restriction,
including to bounded products, by filtering through the original
projections. Thus all the named, occupied and compatible comparisons
and intersections used above are available from
Proposition~\ref{gr:marked}. Project away the extra central kernel
and merge. In particular this applies to a completed loop and the
action it induces on bounded tuples, since the latter adds no
kernel. There is no call on the unbounded independent product.

\topic{A normal perfect group above the selected factors.}
For the elementary calculation use the actual restricted $B$
above $\mathcal C$ without the extra central kernel. There is
a normal perfect $D\le B$ covering $\mathcal C$ with soluble
kernel. Indeed in a chief series through $K$, centralize the
nonabelian layers below $K$. On each of these the image of $K$
contains all inners. The quotient action modulo the image of $K$
is a quotient of $\mathcal C$ but can have only soluble and
polynomial-degree permutation factors, so is trivial. Each
centralizer therefore covers $\mathcal C$. Their intersection
still covers by commutators. Its kernel is soluble by intersecting
with the chief series and using centerlessness on the nonabelian
layers. Take the stable derived subgroup.

Let $P_i$ be the stable derived subgroup of the preimage of $T_i$
in $D$, and put $U_i=[P_i,K]$. The $P_i$ are normal in $B$ and
generate $D$ since they cover it modulo a soluble kernel. Further,
\[
       U_i=[P_i,U_i]=[P_i,P_i\cap K],
       \qquad U_i\text{ is a }p_i\text{-group}.
\]
For the equalities use perfection and the three subgroups lemma,
noting $U_i\le P_i\cap K$. To prove the last assertion, induct on
$|U_i|$. A minimal nontrivial $P_i$-normal subgroup $A_0$ in $U_i$
is elementary abelian by solubility. The induction gives $U_i/A_0$
a $p_i$-group, using the second commutator expression in the
quotient. Suppose $A_0$ has another prime. The group $P_i/U_i$
is a perfect central extension of $T_i$. A large supported special
linear subgroup has a unique perfect lift there by central closure.

In $P_i/A_0$ take the stable derived subgroup over this lift.
Its action on $A_0$ is trivial by Lemma~\ref{ic:degree} since
$\log|B|$ is polynomial in $d$. This subgroup normally generates
$P_i/A_0$, as the remaining quotient is soluble and perfect.
Thus $A_0$ is central. The central Hall subgroup $A_0$ of $U_i$
now has a unique complementary Sylow subgroup by
Schur--Zassenhaus. This contradicts $[P_i,U_i]=U_i$.
The induction proves the assertion.

Write $N'=\prod_i U_i$. Then $D/N'$ is a perfect central cover
of $\mathcal C$, centralizing $K/N'$. Distinct-prime $P_i$ commute
since $[P_i,P_j]$ lies in both $U_i$ and $U_j$. To see the latter
inclusion, $[P_i,P_j]\le P_i\cap P_j\le K$ and perfection gives
$[P_i,P_j]=[P_i,[P_i,P_j]]$ by the three subgroups lemma.

Take one supported $S_i$ of dimension $b_i$ a fixed fraction of
$m_i$ in each $T_i$. For each prime take in the product of its
$P_i$ the stable derived preimage over the corresponding perfect
lifts of the $S_i$ in $D/N'$. The kernel is a $p$-group. Indeed
any other prime part in its intersection with $N'$ is central by
the commutation just proved. Modulo the $p$-part this would give
a perfect central extension of a product of centrally closed groups.
We have obtained commuting groups $J_p$ as in
Lemma~\ref{ic:placement}, now acting on the actual elementary
equation.

\topic{The common projection.}
We return to the local projections defining $V_0$. Once a
base map has passed these tests, the local witnesses for two
rows can still disagree on a common slot. We will apply the
same operator $Z_T$ to all their equations. The key is to make
it annihilate the freedom in choosing the assignment on each
orbit of slots.

For each direction choose once an allowed cycle length, common
to both families in that direction. In the matching characteristic
choose five, or three in characteristic five, to act on five axes. The linear actions used here
are the transports on the homogeneous rows. Over every remaining
base map each row has a local lift, so transport takes its
homogeneous kernel onto the corresponding kernel. Changing a
slot lift conjugates by a translation and does not change the
linear action. Thus $\partial$ is equivariant, as are the
simultaneous projection rounds on $(v,x_O)$ with $O$ transported
along with the coordinates.

Apply Lemma~\ref{ic:placement} at the slots. Their occurrence
weights are obtained by summing those in \eqref{ds:marg}. Every
triggering row has the implication by the uniform witnesses and
the subdirect reductions. At a slot $x$ the preimage in
$(J_{p_*})_x$ of the jointly supported groups of prime $p_*$
acts on $E_x$ by genuine
singleton lifts normalizing $V_x,W_x$. Indeed $V_x$ is available
independently in the full preimage, and conjugation on $V_x/W_x$
is unchanged by a $V_x$ adjustment. Apply the quotient argument
following Lemma~\ref{ic:physicalbound} to these groups at $x$.
It excludes total $O(dL)$ locally. In a remaining direction of
prime $p_*$ every character on $E_x$ is active at most $22$ times.

For $p_i\ne p_*$ let $H$ be the preimage in $(J_{p_i})_x$ of
the available support in direction $i$. Its stable derived group
$H^{(\infty)}$ still covers that perfect support with $p_i$-group
kernel, so acts trivially on $E_x$ by Lemma~\ref{ic:degree}
and polynomial dimension. Since $H/H^{(\infty)}$ is an image
of the $p_i$-kernel of $H$, the lifted cycles of order prime
to $p_i$ in $H$ lie in $H^{(\infty)}$.

Use $s=24$ in the matching characteristic and $s=1$ otherwise.
Thus for each surviving direction, on a good slot the product
of averaging complements of its family kills its coefficient.

Fix one surviving direction. Let $T$ be the simultaneous lift
of the product of its two cyclic families. It has order
$\ell^{2s}\le 11^{48}=h$, prime to $p_*$. Different directions
need not share a placement. Every $T$-orbit $O$ of slots is
therefore among the tested subsets, and $Y_O$ is $T$-invariant.
The product $Z_T$ acts along each such orbit and commutes with
restriction to any union of them. We have
\[
                      Z_T Y_O=0\qquad\text{for every }O .
\]
At a good slot apply the fixing family's factors last. Next take
a slot in the first round of forcing and any assignment in the
space of its orbit. Extend it over the at most three orbits
meeting a forcing row, inside their respective homogeneous spaces
and satisfying all rows there. The union contains each translate
of the chosen row, so the projected assignments under $Z_T$ still
satisfy it. Both inputs vanish at the good slots. The output
therefore vanishes. Repeat for the second round using the
homogeneous orbit spaces of the first round. This proves the
display, including repeated orbits.

Thus the projection of an assignment on an orbit depends only
on the right hand side. We can now choose one assignment per
orbit even though the original choices on different orbits
may fail to satisfy a row together.

For $v\in V_0$ choose any final assignment on each orbit. For each
row separately extend the choice on its first orbit to the orbits
it meets, obeying all rows in that union. The changes on every
other orbit belong to $Y_O$. After applying $Z_T$ all choices
therefore agree with the original projected assignments.
Indeed the union of orbits meeting the row contains its entire
$T$-orbit of rows. The extension satisfies the equations for
all these translates with their respective components of $v$.
Applying the same group algebra element to the variables and
right hand sides gives the chosen row with right hand side
$(Z_Tv)_I$. The projected assignments are independent of the
extension since $Z_T Y_O=0$ on every orbit involved. Their
union therefore solves $\partial x=Z_Tv$.
Consequently
\[
                             Z_T M_0=0 .
\]
Conjugate frames in $S_i$, lifting the conjugator in the preimage
of $S_i$ in $J_{p_i}$. Over a fixed frame the complements are
conjugate by the $p_i$-kernel there. Thus the vanishing holds for
all simultaneous lifts of these configurations in this primary
preimage.
No such lift or placement need be found by the algorithm.

\topic{The other characteristic.}
We have no dimension bound small enough to deduce triviality
on $M_0$ directly from Lemma~\ref{ic:degree}. Here the preceding
projection used only one cycle per family. Thus two disjoint
cycles already impose a restriction that we can test on each
constituent, whatever its dimension.

We check that the stable derived preimage $J^\circ$ of a single
surviving supported group with $p=p_i\ne p_*$ acts trivially on
$M_0$. Write $N^\circ$ for its $p$-kernel. On any absolutely
irreducible constituent $R$ over the coefficient field extended
to its algebraic closure, every character of three disjoint lifted
cycles is active at most once by the two-cycle result. Thus on
$\operatorname{End}(R)$ it is active at most twice.

If $N^\circ$ acts by scalars and $R$ is nontrivial, the last column
argument gives every nonzero character of the additive column on
$\operatorname{End}(R)$. Choose a character with just one nonzero
entry in each of the three cycle supports among the first $b_i-1$
axes. Its stabilizer in the cyclic product is trivial. The translates
of a nonzero vector of that character space span a regular
representation of the cyclic product, a contradiction.

Otherwise use the elementary abelian $D$ in the projective image
of $N^\circ$ as in Lemma~\ref{ic:degree}. The action of $S_i$
on it is irreducible and nontrivial. Take a nonzero character
$\chi$ of $D$ on $\operatorname{End}(R)$. Three disjoint blocks
can be chosen each moving $\chi$. Indeed if a maximal such family
has size at most two, write the natural space as $X\oplus W$
for its supporting space and complement. All blocks in $W$ fix
$\chi$, hence $\operatorname{SL}(W)$ fixes it. The cross
transvections generate the whole group by commutators. Some
$1+x\phi$ with $x\in X,\ \phi\in W^*$ therefore moves $\chi$,
or the dual case holds. By conjugating in $\operatorname{SL}(W)$
every $1+x\phi_j$ with $0\ne\phi_j\in W^*$ moves it. Choose three
independent $\phi_j$ and three independent $z_j\in W$ in their
common kernel. Then $1+(x+z_j)\phi_j$ still moves $\chi$ by
factoring off $1+z_j\phi_j$. The vectors $x+z_j$ extend to a
basis in the common kernel and can be paired with three vectors
dual to the $\phi_j$. This puts the transvections on disjoint
axis pairs, extendible to disjoint blocks. The other case follows
on the dual space.

Choose a conjugate cycle moving $\chi$ in each block by normal
generation, and lift all three together. No generator belongs to
the stabilizer of $\chi$ in their product. Take an eigenvector
for that stabilizer on the $\chi$-space. Its translates span
the induced character module since distinct $D$-character spaces
are independent. All extensions of the stabilizer character
occur. In the affine space of extensions triviality at each
generator defines a proper hyperplane, and $\ell>3$, so some
extension is active three times. This contradiction proves that
all constituents are trivial, and perfection proves the assertion
on $M_0$ itself. The lift $J^\circ$ lies in $P_i$ by stable
derivation over the selected factor and normally generates it,
since the remaining quotient is soluble. Thus $P_i$ also acts
trivially.

\topic{A fixed space on each grade.}
Fix identity on the excluded factors of $\mathcal C$ at total
log index $O(dL)$ by the classical order formulas. These exclusions
were existential. One can try every subset within this budget and
all its cosets, using the following checks on every grade. There
are at most $2^{O(d)}$ subsets. An unsuccessful choice of subset
cannot exclude any answer from a successful calculation for another
subset. For each subset the same homogeneous group is used for
all its cosets, translating the affine target.

Rename the restricted group $B$, with the same kernel $K$, and
take a composition flag of $M_0$ once for this group. On each
simple grade the product of the remaining $U_i$ acts trivially.
Its $p_*$-part is a normal $p_*$-group, and the other parts act
trivially by the preceding argument. In the product of the remaining
$P_i$ modulo these $U_i$ we still have a perfect central cover
of the remaining projective product, centralizing the image of
$K$. On the dual grade any product of $48$ differences on disjoint
five-axis blocks in a single factor vanishes. Indeed pad them to
eleven axes in a supported group as above. The result for the
cycles passes to this grade and its dual by inverses and commuting
the factors, then to arbitrary block elements by normal generation.

Conjugate in the full classical group to use all compatible
placements. In a form space the disjoint blocks here occupy
mutually orthogonal hyperbolic summands with paired actions.
They fit into a common hyperbolic half by extension of a hyperbolic
basis, with spare axes for the determinant or elementary subgroup
condition.

We next convert vanishing of long products into a subspace
on which large subgroups act trivially. The useful subspace is
the image of a longest nonzero product on the dual grade,
where we seek the readings.

Take a longest nonzero product of differences in mutually disjoint
blocks across the directions, allowing the empty product. Its
nonzero image is fixed by every further block in the complements.
Those blocks generate the perfect lifts of the elementary groups
on the complements, by normal generation in each residual classical
group. In detail the generated subgroup projects onto the residual
simple group and is perfect, and hence equals the stable derived
preimage in the central cover. Use the preimage $T$ of their
product in the product of the remaining $P_i$. It fixes the image
pointwise and $K$ normalizes it since their commutators lie in
the removed $U_i$ product. Each direction lost only boundedly
many axes. Fixing their paired frames costs $O(m_i\log q_i)$ in
log index by counting the vectors and covectors, including the
index of the elementary subgroup in the isometry group. Hence
\[
                           [B:KT]\le2^{O(d)} .
\]
Enumerate frame choices for a nonzero common fixed space on
each grade. Their log count is $O(\sum_i m_i\log q_i)=O(d)$.
Compute the stable derived preimage on each complementary group
and restore the indicated $U_i$. Test the index bound, normalization
by $K$, and the fixed space by generators, including the hypotheses
on the quotients used in this construction. Reject a frame if a
test fails. Keep one successful frame per grade, without branching
over their combinations. If a grade has none, abandon this subset
trial. The argument above gives one choice of excluded factors
working throughout the flag.

The tests above precede expansion of any coset list depending
on the frame. In particular check $T\le B$, $T^K=T$,
$[B:KT]\le 2^{C d}$ and a nonzero common fixed space on the
dual grade by generators, with the fixed uniform constant $C$
in the index bound. These certificates suffice for the next
step even if the proposed exclusions differ from the existential
ones. A failed frame or a subset lacking a certificate on some
grade only discards that construction. For each fixed inner
action trial one may stop the subset search at the first
certified flag. Process \emph{all} cosets of its restricted
group within that trial, with their transported targets, and
merge the nonempty answers. These cosets partition the trial
regardless of which certified subset was used. An empty affine
answer rules out the corresponding coset.

\topic{One low order image.}
The fixed space is invariant under $K$, which normalizes $T$.
To control the action of $K$ there we want to apply
Lemma~\ref{ic:hj}. This requires realizing the relevant module
on a permutation group with the factor bounds of that lemma.

In that fixed space take a simple $K$-submodule $Y$. The module
$Y^*$ occurs as a composition factor in
$\bigoplus_{(I,i): i\in I} E_i$, by \eqref{ds:boundary}. To
realize it on a permutation source, keep the original preimage
of $K$ in $U$ and adjoin one disjoint copy of $V_i$ for each
incidence $(I,i)$, independently. Act also on the copies by the
original maps, permuting the incidences and using the actual
coordinate bijections. The resulting permutation group maps onto
\[
                  \left(\bigoplus_{(I,i):i\in I}E_i\right)\rtimes K .
\]
The kernel consists of the copied denominators $W_i$ and the
original $V$, since $V$ fixes the incidences and its conjugation
is trivial on each elementary quotient. The degree is $2^{O(d)}$.

Reduce this kernel to a nilpotent one by the supplement operation.
If a Sylow subgroup of the kernel is not normal there, replace the
whole group by its normalizer, still covering the quotient by
Sylow conjugacy in the kernel. Correct generator lifts by this
conjugacy and compute the Sylow normalizer only inside the kernel.
Each strict step halves the kernel order at least. At termination
the supplement has the factor bounds of
Lemma~\ref{ic:hj}, since its kernel and the added
elementary sum are soluble. Pull back a composition series of the
sum to realize the desired chief factor, identifying it with $Y^*$
by intertwiners. Apply that lemma in the dual orientation,
and project to $K$, through which the action on $Y$ factors.
We obtain $0\ne F\le Y$ and $K'\le K$ with
\[
       [K:K']\le2^{O(d)},\qquad K'F=F,\qquad
       \log|\operatorname{im}(K'\to\operatorname{GL}(F))|=O(dL).
\]
The translates of $F$ indexed by $B/(TK')$ span the dual grade
by simplicity. The stabilizer of such an index acts through a
conjugate of the stated linear image since $T$ fixes $F$ pointwise.
Even the full stabilizer of $F$ has linear image of log order
$O(dL)$, since its index over $TK'$ is at most $[B:TK']$.
Thus one may remove coincident subspaces and take stabilizer
generators on the resulting orbit. These lists and their
transports use $2^{O(d)}$ positions, with lifts computed on the
original cover. Affine offsets come from the
actual row discrepancies and are carried along on the base.

During construction enforce the stated index, list size and
image bounds before expanding any list. Check the span and the
stabilizer actions by generators. A failed certificate discards
the proposed reading construction before the affine comparison.
For a certified frame $K$ normalizes $T$ and $T$ fixes $F$
pointwise, so $[B:TK']\le [B:KT][K:K']$, as required.

\topic{Cost across the flag.}
This proves the reading assertion. All
preliminary projections preserved $\partial E$, and the two
coset restrictions were made once per trial before the flag.
More explicitly, the inner action has index $2^{O(dL)}$.
For each coset there are at most $2^{O(d)}$ candidate subsets
and at most $2^{O(dL)}$ cosets for each subset within budget.
For each such choice the sum over the at most $2^{O(d)}$
grades, even up to a failed test on the last grade, is
$2^{O(dL)}$. The requirement in Hypothesis~\ref{ds:source}(3)
is a list of readings for each grade. The list for a later grade
uses the same flag and transports as before, restricted to the
current group. Stabilizers in a subgroup have no larger linear
image, even if an orbit splits. Thus there is no new factor counting preliminary trials
at each grade. Multiplying these bounds and summing over the
section visits gives $2^{O(dL)}$ work and calls in all, using
Proposition~\ref{gr:marked} and counting the elementary comparisons
with their full returns. This proves Proposition~\ref{ic:result}.

\topic{Returning to the incidence rows.}
We now have a family of readings for each grade. The order bound
concerns the linear image on a single reading. We exploit it
within each prescribed match, keeping the base map as part of
the answer.

Proposition~\ref{ic:result} supplies Hypothesis~\ref{ds:source} in the next lemma.
\begin{lemma}\label{ds:jointlemma}
Under Hypothesis~\ref{ds:source} and the group comparisons of
Proposition~\ref{gr:marked}, the operations in
Hypothesis~\ref{mk:operations}(a),(c) hold for the above systems.
\end{lemma}
\begin{proof}
Only the elementary comparison remains after the constructions of
the slots and rows and the assumed section reduction. At a grade of
the flag retain the original list even after restricting the group.
For each prescribed match of two subspaces first take a transporter
of their positions. In the remaining stabilizer enumerate the linear
image on the reading, retaining lifts of representatives. Its kernel
acts on the reading by translations. Their image is the prime-field
span of the translation offsets on generators. Compute preimages of
a basis and the translation kernel by successive coordinate kernels.
The prime divides the order of a slot group acting on at most
$2^{O(d)}$ members, so it is at most $2^{O(d)}$. Use Schreier
generators locally on the enumerated image and then on one coordinate
at a time, recompressing in the original permutation cover.

For each representative solve the required translation equation,
and merge the valid cosets by \eqref{eq:merge}. The resulting table
tests equality of readings. It is compatible by composition and inverse
of the affine maps, also using the two self tables. Impose the table
over one base by the first part of the hypothesis. Equality on all
readings is precisely equality on the grade by spanning. The enumerated
image is used only within a prescribed match.

Continue down the flag, translating by a successful representative
at each step. In the homogeneous calculation with current origin
$v_0$ the new offset is $b(g)+gv_0-v_0$ if the original offset was
$b(g)$. After the last grade solve the common linear equation
\eqref{ds:boundary} for one witness and for its products with each
homogeneous generator. Their relative products and $\ker\partial$
give all homogeneous lifts. There are $2^{O(d)}$ positions and
coordinates in each calculation. The trials at the start of a layer
are paid once, and each layer returns its entire comparison. Thus
the asserted time follows.
\end{proof}

\begin{proof}[Proof of Theorem~\ref{ds:comparison}]
For Steiner designs compare the last ordinary closure as above,
using Proposition~\ref{ds:ordinary} for long lines. If it is proper,
keep its permitted action in each trial. Use the atoms with the
permanent marker for this closure, or the initially generated letters
in the quasigroup case. Mark all exterior orbits. The growth and
closure checks following \eqref{ds:marg}, Lemma~\ref{ds:jointlemma}
and Theorem~\ref{mk:comparison}(iii) give the full legal comparison
on the generated system. In the Steiner case the omitted points
are $o(N)$, so \eqref{ds:secant} recovers them by intersections.

Require all point identifications and the full collinearity relation,
or the full multiplication table for quasigroups. These are named
tests under the attained action. All genuine maps survive with their
true image choices, and the final tests ensure that every surviving
map is genuine. Merge by \eqref{eq:merge}. The outer choices have
log count $O(dL)$ and the completed comparisons cost $2^{O(dL)}$
each, proving the theorem.
\end{proof}

\section{Proof of Theorem~\ref{thm:main}}\label{sec:end}

It remains to explain the reduction of the smaller blocks and of transversal designs to the comparisons in Section~\ref{sec:designs}.

\topic{Steiner triples.}
A triple through two distinct points leaves exactly one point to
recover. This makes the table of the operation below another way
to record all the triples.
A quasigroup is a binary operation for which fixing either input gives a bijection in the other input. In a Steiner triple system put $x*x=x$ and let $x*y$ be the third point on the line through distinct $x,y$. Each translation is an involution. Hence this is a quasigroup, and its isomorphisms are exactly the isomorphisms of the design. Pin one point and try every possible image.

\topic{Three named groups.}
Three groups in a transversal design give a Latin square. An
isomorphism respecting the three groups could a priori use a different
bijection for the rows, the columns and the symbols. We need one
bijection of a single alphabet to use Theorem~\ref{ds:comparison}.
The row and column through a prescribed cell give the two required
identifications.

In a transversal design with groups of size $m$ and $r\ge3$, prescribe three ordered groups $X,Y,Z$ and a block $B_0$. Each pair $(x,y)\in X\times Y$ specifies a unique block. Write $f(x,y)$ for its point in $Z$ and $(x_0,y_0)$ for the address of $B_0$. The two maps
\[
       a(x)=f(x,y_0),\qquad b(y)=f(x_0,y)
\]
are bijections. On $Z$ define
\[
              u*v=f(a^{-1}(u),b^{-1}(v)).
\]
This is a quasigroup with identity $f(x_0,y_0)$, hence a loop.
Indeed, fixing the first input at $f(x_0,y_0)$ gives
$f(x_0,b^{-1}(v))=v$, and fixing the second there gives
$f(a^{-1}(u),y_0)=u$.
To see why the three bijections agree in these coordinates, consider
a design map with components $\xi,\eta,\zeta$ on $X,Y,Z$.
Reading the column through the prescribed cell gives
$\zeta a=a'\xi$, and reading the row gives $\zeta b=b'\eta$,
where primes denote the target identifications. Thus $\zeta$
determines both $\xi$ and $\eta$. The condition on an arbitrary
cell is now exactly that $\zeta$ preserve the operation $*$.

Any design map respecting the prescriptions acts by a single isomorphism of these operations under the identifications $a,b$. Conversely such an isomorphism determines all three point maps and the map on the $m^2$ addresses. We try all target prescriptions.

For each prescription apply Theorem~\ref{ds:comparison}(3)
to the two loop tables of order $m$. Keep the full coset for the
remaining tests. Since the recovered design has $N=rm$ points,
the cost at table order $m$ is within the bound at order $N$.

\topic{The other groups.}
The three named groups already determine the address of every
block. Thus the remaining information can be recorded on the
same address set. The points of one further group are the classes
of a partition, and the freedom to permute the further groups
makes the collection of partitions unordered.

Treat $m=1$ directly. Each remaining group gives a partition of the addresses by the point of that group in the corresponding block. Distinct groups give distinct partitions, since classes from different groups meet once and each class has size $m>1$. Test a proposed correspondence of two partitions by comparing their equivalence relations on ordered pairs of addresses.

Compute all these single-partition comparisons, within and between the two inputs, and use occupied comparison on the resulting unordered collections under the actual loop action. Proposition~\ref{ic:result} supplies these operations by part~1 of Hypothesis~\ref{ds:source}. The positions in the named comparisons are tuples of four loop letters under the identifications above.

\topic{Recovering the points.}
The address $(x_0,y_0)$ corresponds to two copies of the identity, so its prescribed image is automatic. Each successful map determines the image of every remaining group by the image of its partition, and each point image by the image of its class. These maps preserve all incidences since a point belongs to exactly the blocks in its class. The extension is unique and respects composition. Apply it to the successful representative and to the homogeneous generators to get the full answer for a prescription, including when there are no remaining groups. The $O(r^3m^2)$ target prescriptions cost $O(\log N)$ bits in all.

\begin{proof}[Proof of Theorem~\ref{thm:main}]
We have two decisions to make. For a primitive graph, the degree
tells us whether to use the column comparison or to run the
recognition test.
In the latter case the test tells us whether to compare lists
of neighbors or to change from vertices to points of a design.

Carry out the parameter and connectivity tests of Section~\ref{sec:prelim}. For a primitive pair with $\ell\le d/L$ use Proposition~\ref{gg:graph}. Otherwise apply Lemma~\ref{lem:recognize} on both sides. Different outcomes reject. On failure of recognition on both sides use Proposition~\ref{sp:comparison}. On success use the elementary case $r=2$, the two reductions just given, or Theorem~\ref{ds:comparison} on the recovered Steiner designs.
In each case project the result to the blocks. All graph isomorphisms induce maps on the recovered points and all accepted point maps induce graph isomorphisms.

Restore the original orientation, check the representative and generators on all ordered pairs and combine successful trials by~\eqref{eq:merge}.

The recovered points are distinct sets obtained from edges, so $N\le\binom n2$. Consequently replacing $d$ by $\lceil\log N\rceil$ in the incidence computation preserves the bound $2^{O(dL)}$. The branches are alternatives. Within a branch a family of at most $2^{O(dL)}$ completed computations of cost at most $2^{O(dL)}$ still takes time $2^{O(dL)}$. This multiplication is used only after the internal recursion of each computation has been charged in the corresponding section. Finally $dL=O(\log n\log\log n)$, as required.
\end{proof}

\clearpage
\markright{AI Disclosure}
\phantomsection
\addcontentsline{toc}{section}{AI Disclosure}
\section*{AI Disclosure}

This paper grew out of three earlier investigations. Najem and
Mouawad~\cite{NM} studied how heat diffusion can be used to compare
graphs. Germany, Al Sayed, Dbouk, Mouawad and Najem~\cite{GADMN}
developed probes for distinguishing vertex orbits. In our work
on Babai's conjectures~\cite{DGMN}, the question became how many
vertices one must prescribe to distinguish all the others. As we described
in the AI disclosure of that paper, we worked extensively with
ChatGPT on the mathematical arguments.

Here we asked whether one could improve the running time even when
the number of prescribed vertices could not be reduced. We used
ChatGPT and Codex extensively in pursuing this question. Their
contribution included proposing mathematical arguments, developing
and revising proofs, looking for counterexamples, and drafting
substantial parts of the manuscript.

\appendix
\section{A sampling lemma for unequal codegrees}
The construction in Section~\ref{sp:bounded} requires a sparse set whose pair probabilities are controlled even on edges. We adapt the arguments of~\cite[Sections 6--8]{DGMN}, keeping track of the parameter range and of the instructions needed to describe the set.
\begin{lemma}\label{sp:smooth}

Use the smaller complementary degree of a primitive SRG. Write $h=n/k\to\infty$, $D=\lceil\log_2 n\rceil$, $k=h^{x+o(1)}$, $1\le x\le5$, $\lambda\sqrt h/k=O(1)$ and $\max(\lambda,\mu)/k=h^{-y+o(1)}$ with $1/2\le y<1$. Pass to a subsequence as needed. There is a random set $T$ and a fixed $\alpha$ with
\[
 s=\mathbb E|T|=h^{1-\alpha+o(1)},\qquad 0<\alpha\le y,\qquad
 \big||T|/s-1\big|\le D^{-20}.
\]
For every vertex $u$ and every distinct $u,w$ the respective inclusion probabilities are at most $h^{o(1)}s/n$ and $h^{o(1)}(s/n)^2$. Each realization is a relabeling-equivariant instruction with a bounded number of ordered pins and integer parameters of $O(D)$ bits in total, computable in polynomial time. The constants can depend on the subsequence. Only the support of the distribution needs to be covered.

\end{lemma}

The difficulty is that one uniform pin includes two adjacent
vertices in its neighborhood with probability $\lambda/n$, compared
with $\mu/n$ for a nonadjacent pair. We need the same upper bound
for both types of pairs. We work first with weights, which allow
a larger second moment at a single vertex while keeping the mixed
moments small. The first subsection converts such weights to a
set. The remaining subsections construct the weights and explain
how to describe the resulting sets.

Throughout this appendix, $L$ can increase from line to line and denotes $h^{o(1)}$. The parameter identity gives $\mu\sim k/h$, hence $z=\lambda/k=h^{-y+o(1)}$. For $P=A/k$ the norm off constants is at most $k^{-1/2}+(\lambda+\mu)/k\le h^{-1/2+o(1)}$. Write $\omega=\min(y,x/2)$, so the norm is also at most $h^{-\omega+o(1)}$. For $u\ne w$, $(A^3)_{uw}=O(k+\lambda^2+k\mu)=O(k^2/h)$, and $(A^3)_{uu}=k\lambda$.

\subsection{Extracting a set from a random vector}

It suffices to construct a nonnegative random vector $V$ with the effective descriptions justified at the end of the appendix and with
\[
 \begin{gathered}\mathbb E\overline V\ge c>0,\quad \max_u\mathbb E V_u\le L,\\
 H=\max_u\mathbb E V_u^2\le Lh^y,\quad
 B=\max_{u\ne w}\mathbb E V_uV_w\le L,\quad
 \mathbb E|\operatorname{supp} V|/n\le h^{-\epsilon}
 \end{gathered}\tag{1}
\]
for fixed $\epsilon>0$. Bars mean vertex averages. Reduce $\epsilon$ freely.

Take a dyadic interval $[R,2R)$ carrying expected average mass at least $1/L$. Such an interval exists by discarding values below a fixed positive constant and above $Ch^y L$ for a sufficiently large $C$, using the second moment, then pigeonholing. Let $B_1$ be its set of vertices and $t=\mathbb E|B_1|/n$. Then $1/(LR)\le t\le L/R$, singles and distinct pairs have probabilities at most $Lt,Lt^2$ after increasing $L$, and on a subsequence $t=h^{-a+o(1)}$ for some $\epsilon\le a\le y$. There is no need to condition the first interval on its size.

Take $j=\lfloor x/a\rfloor+1$ independent copies and intersect. Set $\alpha=ja-x$. Then $0<\alpha\le a\le y<1$. Although $kt^j$ tends to zero, $nt^j=h^{1-\alpha+o(1)}$ grows as a positive power. For the intersection size $Z$, convexity applied to the marginal probabilities and independence give
\[
 nt^j\le \mathbb E Z\le Lnt^j,\qquad
 \mathbb E Z^2\le L\big(nt^j+(nt^j)^2\big).
\]
Paley--Zygmund and Markov give probability at least $1/L$ of lying in $[nt^j/2,Lnt^j]$, increasing $L$. Partition this interval into multiplicative bins of ratio at most $1+D^{-21}$, using $O(D^{22})$ bins. A bin of probability at least $1/L$ exists. Condition on it. Each inclusion bound inflates by at most $L$ and the required relative error follows. Only integer comparisons on realized cardinalities are involved. This extends the extraction in \cite{DGMN} Lemma 6.2 beyond $x-ja>0$.

\subsection{A moment step}

The two quantities to watch are the diagonal moment $H$ and the
mixed moment $B$ in (1). Masking by pin neighborhoods makes the
support sparse. Summing over neighbors spreads the weights again,
so the number of pins must also control this growth. In this
appendix $d$ counts pins in one step.

We adapt the argument of~\cite[Lemmas 7.1--7.2]{DGMN} in the needed range. For a fixed integer $d\ge1$ intersect the neighborhoods of $d$ fresh independent uniform pins to obtain $C$. Put
\[
 \delta=k/h^d,\qquad \kappa=x-d,\qquad
 W=\delta^{-1}A(1_C V),\qquad D_C=\delta^{-1}A1_C .
\]
Then $\mathbb E[W\mid V]=PV$ and $\overline W=h^d\overline{1_C V}$. The expected support grows by at most the factor $\delta$. We may delete entries. If we zero out each entry with $(PV)_u>T_*$ for $T_*=h^{o(1)}$, or if $B\le L$ without that test, the new moments satisfy
\[
 H'\le L(1+h^{-\kappa}H+h^{d-(d+1)y}B),\qquad
 B'\le L(1+h^{-\kappa-y}H+h^{d(1-y)-1}B). \tag{2}
\]
Indeed equal summation witnesses contribute using probability $h^{-d}$ and counts $(A^2)_{uw}$, adjacent ones using $(\lambda/n)^d$ and $(A^3)_{uw}$. For distinct nonadjacent witnesses, conditional on $V$, use $(\mu/n)^d=O(h^{-2d})$ and bound their contribution by $O((PV)_u(PV)_w)$ before the test, or take expectations termwise when $B\le L$.

If $\mathbb E(\overline V)^2\le L$ (square of the average) and $H\le h^{1+o(1)}$, the test costs $o(1)$ in expected average for some $T_*$ since
\[
 \mathbb E\overline{(PV)^2}\le \mathbb E(\overline V)^2+h^{-1+o(1)} H\le L .
\]
One may take the next power of two above $L\log h$ with $L$ bounding this expectation.

Whenever $d\le x$ and $d(1-y)\le1$, (2) on ones gives $H(D_C)\le L h^{\max(0,d-(d+1)y)}\le Lh^y$ and $B(D_C)\le L$. Either (1) already holds along a subsequence, or for each specified $F=h^{o(1)}\ge1$ there is $L_0=h^{o(1)}$ with
\[
 F\mathbb E\overline{D_C 1_{\{D_C>L_0\}}}=o(1).
 \tag{3}
\]
Indeed if a tail at $h^\gamma$ for fixed $\gamma>0$ has mass $\ge h^{-o(1)}$ on a subsequence, retain it, normalizing by that mass. Its expected relative support is at most $h^{-\gamma}$ and it satisfies (1). Otherwise the tails at each fixed power are polynomially small, so take $\gamma$ decreasing to zero sufficiently slowly. This is the alternative underlying \cite{DGMN} Lemma 7.4. We always use (3) only if the first outcome has failed.

\subsection{Nonintegral values of the degree exponent}

The factor $h^{-\kappa}$ in (2) is small when $d<x$, but then the
support can grow by a power of $h$ in each step. When $d+1>x$
we may instead have the option of starting directly with a sparse
support. The constraint $d(1-y)\le1$ controls the coefficient of
$B$ in the mixed moment estimate in (2).

Take $d$ maximal with $1\le d\le x$ and $d(1-y)\le1$. Let $\Delta=1-d(1-y)$, $b=d-(d+1)y$.

\par\smallskip\noindent If $x>1+dy$ and $(d+1)(1-y)\le1$, use one step with $d+1$ pins on ones. Then $0<d+1-x<d(1-y)\le y$. Equation (2) gives $H'\le Lh^y,\ B'\le L$, and the support loses a positive power.
\par\smallskip\noindent If $x>1+dy$ and $(d+1)(1-y)>1$, necessarily $d\ge2$. Use the clique argument below with $j_0=d+1$.
\par\smallskip\noindent Otherwise $0<\kappa\le\Delta\le y$. Start with $V_0=h1_{N(w)}$ for a uniform pin $w$ and take $J$ steps with $d$ pins, where $a_i=1-i\kappa$ and $J$ is the last positive index with $a_J>0$. At step $i$ use the test on $PV_{i-1}$ and also set the entire result to zero if $\overline W_i>M_i$ with $M_1=L_0$ from (3) at $F=1$ and $M_{i+1}=2L_0 M_i$.

For the third case, $H_i\le Lh^{\max(0,a_i,b)}$ and $B_i\le Lh^{\max(0,a_i-y)}$ by induction. At zero the diagonal moment is $h$ and the mixed moment at most $Lh^{1-y}$. In (2), $b\le1-y\le y$ and $b+a_i-y=a_i-\Delta+1-2y\le a_{i+1}$. For the mixed moment use $\Delta\ge\kappa$.

The deterministic average caps justify the $PV$ tests. At step one $\overline W_1=D_{C_1}(w)$, so the first average cap costs $o(1)$. Put $Q_i=1_{C_i}V_{i-1}1_{\{\overline W_i\le M_i\}}$. Then $h^d\overline{Q_i}\le M_i$, $\mathbb E Q_i(u)\le h^{-d}$ and symmetry gives
\[
 \overline W_{i+1}\le h^d\overline{Q_iD_{C_{i+1}}}
 \le M_i L_0+h^d\overline{Q_iD_{C_{i+1}}1_{\{D_{C_{i+1}}>L_0\}}}.
\]
The last term has expectation $o(1)$ by independence and (3), since the pointwise means of $V_i$ never exceed one by positivity and $\mathbb E[W_i\mid V_{i-1}]=PV_{i-1}$. On failure of the next cap it bounds at least half the lost mass. This proves the needed $1-o(1)$ expected average. The support bound is $h^{-a_J+o(1)}$ and $a_J\le\kappa\le y$. This is \cite{DGMN} Lemma 7.5 with $d=1$ allowed and the weaker spectral estimate already specified. It does not require $y\le x/3$.

\subsection{Integral values of the degree exponent}

At $d=x$ the support multiplier $\delta$ is only $h^{o(1)}$.
This allows us to keep a sparse starting set sparse for a bounded
number of steps. We have to supply that set separately, since the
support estimate at this value of $d$ gives no power saving when
we start from ones.

When $x(1-y)\ge1$ use the clique argument with $j_0=x$. Otherwise put $d=x,\ t_0=x(1-y)<1$. We need a starting set $S$ with expected density $p_S=h^{-a+o(1)}$, maximum density and maximum marginal at most $h^{-a+o(1)}$ for some $0<a\le y$.

Take $T_0$ to be the common neighborhood of an ordered uniform edge. For $x=1$ take $S=N(T_0)$. Here $|T_0|=\lambda=h^{1-y+o(1)}$ and
\[
 \frac{k\lambda}{1+(\lambda-1)\max(\lambda,\mu)/k}
 \ \le\ |N(T_0)|\ \le\ k\lambda.
\]
This follows from Cauchy--Schwarz on neighbor counts. The denominator is at most $h^{o(1)}$ since $2y\ge1$. All vertices have probability $\lambda/n$ to lie in $T_0$ by regularity of their local graphs. Hence the claimed starting bounds hold with $a=y$, including $y=1/2$. Using the small-overlap asymptotic at this boundary would be unjustified.

For $x\ge2$ adapt the size bias argument of~\cite[Lemma 7.6]{DGMN} as follows. Intersect $T_0$ with $j$ independent pin neighborhoods to make $T_j$ of size $s_j$, $0\le j\le x-1$. With $c_j=x-y-j$,
\[
 \mathbb E s_j=\lambda/h^j,\qquad \mathbb E s_j^2/\mathbb E s_j\le Lh^{x-y-jy},\qquad
 \Pr(u\in T_j)=\lambda/(nh^j).
\]
Use pair survival at most $(\max(\lambda,\mu)/n)^j$ for the second bound.

Under bias by $s_{x-1}/\mathbb E s_{x-1}$ select joint dyadic bins $[D_j,2D_j)$ of probability at least $1/L$. The prefix law is biased by $s_j/\mathbb E s_j$, by conditional expectation. Thus, writing $D_j=h^{b_j+o(1)}$ on a subsequence, $c_j\le b_j\le c_j+j(1-y)$ and the original probability of the prescribed prefix is $h^{c_j-b_j+o(1)}$.

If $b_{x-1}=1-y$, condition on the full prefix and take $S=N(T_{x-1})$. The preceding Cauchy--Schwarz bound with $s_{x-1}$ in place of the set size works, and the marginal bound follows by a union bound.

Otherwise let $j$ be the first index with $b_j>c_j$. On the prescribed prefix through $j-1$ use all vertices whose number of neighbors in $T_{j-1}$ lies in the $j$th bin, and use the empty set on failure of the prefix. Its expected density is the original probability of the prefix through $j$. For each fixed vertex $u$ the unconditioned expected count $|N(u)\cap T_{j-1}|$ is $\lambda/h^j$. Thus $\Pr(u\in S)\le \lambda/(h^jD_j)$. On a successful prefix,
\[
 |S|/n\le ks_{j-1}/(nD_j)\le 2D_{j-1}/(hD_j)=h^{c_j-b_j+o(1)} ,
\]
using $b_{j-1}=c_{j-1}$. These give both bounds with $a=b_j-c_j\le(x-1)(1-y)<y$.

Start with $V_0=1_S/p_S$ and take a fixed $J>a/(1-t_0)$ steps. Use (3) with $F$ bounding the initial marginal means and delete entries where $D_C>L_0$ as well as those failing the $PV$ test. The former costs $o(1)$ by $\mathbb E[W_u\mid C]\le F D_C(u)$. Since $W\le\|V\|_\infty D_C$, always $\|V_i\|_\infty\le Lh^a$ and $H_i\le Lh^a$.

For the second moment of the average, expand $h^{2x}\mathbb E(\overline{1_C V})^2$ with the three pair types. The equal term costs at most $Lh^{-1}H_i$, the nonadjacent term at most $O(1)\mathbb E(\overline V)^2$. On edges multiply the normalized quadratic form by at most $Lh^{t_0}$ and use the spectral bound. Altogether
\[
 \mathbb E(\overline W)^2\le L\big(\mathbb E(\overline V)^2+
 (h^{-1}+h^{t_0-1-\omega})H_i\big)\le L .
\]
For $x\ge2$ use $\omega=y$ and $a\le y$. For $x=1$ use $\omega=1/2,\ t_0=1-y,\ a=y$. The bound follows inductively and justifies each $PV$ test. By (2), $B_{i+1}\le L(1+h^{t_0-1} B_i)$ hence $B_J\le L$. The average loses $o(1)$ and the expected relative support is at most $Lh^{-a}$. This proves (1), extending \cite{DGMN} Lemma 7.7.

\subsection{The clique cases}

Here $x>3y$, $j_0(1-y)\ge1$, $x-j_0y\ge1-y$ and either $x>1+2y$ or $(x,y)=(2,1/2)$. These follow by substitution in the two postponed cases. These are exactly the local hypotheses in \cite[Section 8]{DGMN}. We record the argument and the incidence conditioning because a fixed-parameter refinement conclusion alone would not suffice.

The construction here has two stages. We first allow a weaker
mixed moment bound for an adjacent pair in a sample $I$. Averaging
over neighbors will bring both types of pairs within the bound
required in (1). This is where the estimates for three-step walks
at the start of the appendix enter.

It suffices to produce a nonempty set $I$ with $h^{1-y-o(1)}\le|I|\le h^{1-c_1}$ for fixed $c_1>0$, such that $Z=1_I/|I|$ has distinct mixed moments at most $L/(nk)$ on edges and $L/n^2$ on nonedges. Indeed $|I|\to\infty$ uniformly, so $Z_v\le 2\sum_{u\ne v}Z_uZ_v$ for late graphs. Summing the two mixed bounds gives $\mathbb E Z_v\le L/n$ and hence $\mathbb E Z_v^2\le Lh^{y-1}/n$.

For $V=hAZ$, the average is one, the expected relative support is at most $h^{-c_1}$ and the marginal means are at most $L$. Equal witnesses cost $Lh^{y-1}h^2(A^2)_{uw}/n$, adjacent ones at most $Lh^2(A^3)_{uw}/(nk)$, other pairs at most $L$. These give (1).

\topic{Clique alternative.} Write $-r,\theta$ for the negative and positive restricted eigenvalues. Here $\theta\sim\lambda$ and $r\sim k/\lambda=h^{y+o(1)}$. For fixed $0<2\gamma<\min(x-3y,1-y)$ let $l=\lambda h^{-\gamma}$. Then $(\mu+r)/l=o(1)$ and $kr/l^2=o(1)$. Either a positive fraction of edges have common neighborhood $C$ with $e(C)\le\lambda^2h^{-\tau}$ for some fixed $0<\tau<\gamma$ (ordered edges throughout), or almost all edges are on maximal cliques larger than $.8\lambda$ and $(x,y)=(2,1/2)$, along a subsequence.

To verify this, in a denser $C$ of average degree $d_C$ the sum of squared degrees over centers of degree at least $d_C/2$ is at least $3\lambda d_C^2/4$. At most $\lambda^2\mu=o(\lambda d_C^2)$ two-paths there have nonadjacent distinct endpoints. Some center has an almost complete neighborhood of size $b\ge d_C/2$. Its vertices of degree at least $.9b$ within it form a clique by $.8b>\mu$, containing $(1-o(1))b$ vertices. The generating edge is on a maximal clique of size at least $l$.

Two distinct such maximal cliques $J\cup X,J\cup Y$ of intersection $J$ have $|J|\le\mu$ and $e(X,Y)\le\mu |X|$ by maximality. If $J\ne\varnothing$, testing $A+rI_n$ on $1_J/|J|-1_X/|X|-1_Y/|Y|$ gives $0\le-1+(r-1)/|J|+o(1)$. Thus $|J|\le2r$. Pair subtraction in the union of $\lceil2k/l\rceil$ such cliques through any vertex bounds their number by $O(k/l)$.

If they cover all but $o(nk)$ ordered edges, their incidence matrix $B_0$ satisfies $\|B_0B_0^t-(A+rI_n)\|_F^2=o(nk)$. Indeed excess squared multiplicity per vertex is bounded by $O(r(k/l)^2)=o(k)$ using intersections, and the diagonal is cheaper.

Project on both sides to the least eigenspace by $Q$. Then $\sum_C\|Q1_C\|^4\le\|B_0^t QB_0\|_F^2=o(nk)$. The projector $(\theta I_n-A+(k-\theta)J/n)/(\theta+r)$ gives $|C|\le(1+o(1))\lambda$ and $\|Q1_C\|^2=\Omega(|C|)$ below $.8\lambda$. Thus the cliques of size at most $.8\lambda$ in this family cover $o(nk)$ edges.

Two larger ones sharing an edge would supply at least $1.6\lambda-2r-2>\lambda$ common neighbors. Hence the larger cliques cover almost all edges uniquely. Their number $M$ is of order $nk/\lambda^2$. With multiplicities $b_v$ through vertices, $\sum b_v\asymp nk/\lambda$ and $M^2\ge\sum b_v(b_v-1)\gtrsim nk^2/\lambda^2$. Hence $\lambda^2=O(n)$, forcing the asserted boundary.

We now construct $I$ in the two alternatives. In the first, the
generating edge biases the distribution of pin tuples in favor
of those whose common neighborhood contains many edges. In the
second, the large maximal cliques themselves supply a family of
lines from which we can sample.

\topic{Sparse common neighborhood.} Choose a uniform ordered edge, then $j$ independent uniform pins in its common neighborhood. Form $I_j$ by intersecting their open neighborhoods, $s_j=|I_j|$. The probability of a given pin tuple is $e(I_j)/(nk\lambda^j)$. Thus $\mathbb E(1/s_j)\le1/(kz^j)$ by $\sum s_j=nk^j$.

For $j\ge j_0$ the desired mixed bounds hold on $I_j$, by counting $\lambda^j$ tuples containing an edge and $\mu^j$ containing a nonedge and using $h(\mu/\lambda)^j\le L$. Also $\mathbb E[s_j^2/e(I_j)]\le L$ by counting the same pairs (use $s_j^2\le 2s_j(s_j-1)$ for $s_j\ge2$).

Given a prefix with this ratio $\le K_0=h^{o(1)}$, the chance of $s_{j+1}<c z s_j$ is at most $K_0 c$. Indeed the transition probability for the next pin $p$ is $e(I_j\cap N(p))/(\lambda e(I_j))$ and on the low outcomes the numerator is at most $czs_j\,d_{I_j}(p)$. One can take such a prefix bound with probability $1-o(1)$.

For a deficient generating edge choose $0<2\beta<\tau<x-2y$ reducing $\tau$ as necessary. Let $S$ be vertices seeing at least $\lambda h^{-\beta}$ members of $C$. By Cauchy--Schwarz for $A+rI_n$,
\[
 |S|^2\lambda^2 h^{-2\beta}\le (|S|^2+r|S|)(e(C)+r\lambda),
\]
so $|S|=O(rh^{2\beta-\tau})$. A large fixed $J_0$ with $\beta J_0>x+1$ gives $I_{J_0}\subseteq S$ with conditional probability $1-o(1)$.

Take the first deterministic index $j\ge j_0$ at which $s_j\le h^{1-c_1}$ with positive limsup probability for some $c_1>0$. At $j_0$ use the reciprocal bound for the lower endpoint. At a later index use minimality ($s_{j-1}\ge h^{1-o(1)}$ with probability $1-o(1)$) and the transition bound with $c=1/(K_0\log h)$. Condition on the two size bounds only, an event of positive probability bounded away from zero on a subsequence. This preserves the mixed bounds.

\topic{Line boundary.} At $(2,1/2)$ take a uniform ordered covered edge and its unique line, and an independent uniform point $p$. Let $I$ be empty on $p$ in the line and otherwise all points of the line joined to $p$ by a covered edge.

Lines are recovered from an edge $a,b$ by the closed triple intersection test $|N[a]\cap N[b]\cap N[c]|>\lambda/2$, verifying maximality and size. Indeed a point off the line sees at most $\mu$ members by maximality. The remaining closed triple hits number at most $\lambda+2-|C|$ on a line $C$, giving a total below $\lambda/2$.

The line law is within constant factors of uniform and $M=h^{2+o(1)}$. Through a point $v$ on the chosen line there are $\asymp\lambda(b_v-1)$ eligible choices of $p$ (zero if $b_v=1$). Thus $\mathbb E|I|\asymp\lambda\sum b_v(b_v-1)/(Mn)=h^{1/2+o(1)}$.

An adjacent pair must be on the one sampled line and two other lines through the endpoints meet in at most one possible $p$. Its probability is $O((k/\lambda)^2/(Mn))\le h^{-4+o(1)}$, zero for nonedges. Hence $\mathbb E|I|^2\le h^{1+o(1)}$. Conditioning on $|I|=h^{1/2+o(1)}$ in a window of probability at least $1/L$ by Paley--Zygmund and Markov gives the normalized bound $h^{-5+o(1)}=L/(nk)$ as required.

\subsection{Effective descriptions}

All sample supports use a bounded number of pins, products of vertex indicators, sums over neighbors or the whole vertex set, and cuts by values or integer counts. Only the line sample needs the stated triple test and clique verification. All random vectors are rational with polynomial-in-$n$ numerators and denominators after a common scaling since there are boundedly many steps, powers, and pinned sample points. In particular even $p_S$ is a ratio of counts over bounded tuples.

Real cutoffs used in the proof can be replaced by integer cutoffs on scaled values, with $O(D)$ bits per one. Conditioning and dyadic selection do not require implementing the biased measure. All integers in one successful template are transported unchanged. This proves the claim.

\clearpage
\phantomsection
\addcontentsline{toc}{section}{References}
\markright{References}

\end{document}